\documentclass[12pt,a4paper,openright]{book}

\usepackage[utf8]{inputenc}     %
\usepackage[T1]{fontenc}        %
\usepackage{mathptmx}           %
\usepackage{microtype}          %
\usepackage{rotating} 
\usepackage{bigints}
\usepackage[LGR,T1]{fontenc}
\usepackage[greek,english]{babel}

\newcommand{\notsobigsum}{\mathop{\scalebox{1.3}{$\displaystyle\sum$}}}
\usepackage{amsmath}
\usepackage{amssymb}
\usepackage{slashed}

\usepackage{tikz}
\usetikzlibrary{decorations.markings,backgrounds,fit}
\usepackage[dvipsnames]{xcolor}
\usepackage{graphicx}
\usepackage{caption}
\usepackage{subcaption}

\usepackage{booktabs}
\usepackage{siunitx}            %

\usepackage{geometry}
\usepackage{setspace}
\usepackage{titlesec}
\titleformat{\chapter}[display]
  {\normalfont\Huge\bfseries}{}{0pt}{\vspace{1.5cm}\Huge}

\usepackage[nottoc,notlof,notlot,numbib]{tocbibind}
\usepackage{cite}               %
\usepackage{tabularx}
\usepackage{booktabs}
\newcolumntype{C}{>{\centering\arraybackslash}X}
\usepackage{xcolor}
\usepackage{url}
\usepackage[hidelinks]{hyperref}  %

\usepackage{cleveref}
\crefname{chapter}{Chapter}{Chapters}\Crefname{chapter}{Chapter}{Chapters}
\crefname{section}{Section}{Sections}\Crefname{section}{Section}{Sections}
\crefname{subsection}{Section}{Sections}\Crefname{subsection}{Section}{Sections}
\crefname{subsubsection}{Section}{Sections}\Crefname{subsubsection}{Section}{Sections}
\crefname{figure}{Figure}{Figures}\Crefname{figure}{Figure}{Figures}
\crefname{table}{Table}{Tables}\Crefname{table}{Table}{Tables}
\crefname{equation}{Eq.}{Eqs.}\Crefname{equation}{Eq.}{Eqs.}
\usepackage{wrapfig}
\DeclareMathAlphabet{\mathcal}{OMS}{cmsy}{m}{n}
\usepackage{tikz}
\usetikzlibrary{decorations.pathmorphing, arrows.meta}
\definecolor{qred}{HTML}{D08C86}
\definecolor{qgreen}{HTML}{96B67F}
\definecolor{qblue}{HTML}{8AAAD0}
\definecolor{qared}{HTML}{87C1BB}   %
\newcommand{\diff}{\mathop{}\!\mathrm{d}}

\providecommand{\Tilde}{}\renewcommand{\Tilde}[1]{\tilde{#1}}

\DeclareRobustCommand{\hbar}{{\mathchar'26\mkern-9muh}}

  {\par\noindent\begin{center}\bfseries Abstract\end{center}\par\medskip}%
  {\par}
\newcommand{\ddt}[1]{\frac{\diff#1}{\diff x^0}}

\allowdisplaybreaks[3]        %
\usepackage{setspace}
\usepackage{titlesec}
\titleformat{name=\chapter,numberless}
  {\normalfont\Huge\bfseries\centering}{}{0pt}{}

\def\ampt{{\sc a\kern-.05em m\kern-.05em p\kern-.05em t\kern-.05em}}

\def\music{{\sc m\kern-.05em u\kern-.05em s\kern-.05em i\kern-.05em c\kern-.05em}}

\def\vhlle{v{\sc h\kern-.05em l\kern-.05em l\kern-.05em e\kern-.05em}}

\def\vishnu{{\sc v\kern-.05em i\kern-.05em s\kern-.05em h\kern-.05em n\kern-.05em u\kern-.05em}}

\def\clvisc{{\sc c\kern-.05em l\kern-.05em v\kern-.05em i\kern-.05em s\kern-.05em c\kern-.05em}}

\def\ekrt{{\sc e\kern-.05em k\kern-.05em r\kern-.05em t\kern-.05em}}

\def\mcdipper{{\sc m\kern-.05em c\kern-.05em d\kern-.05em i\kern-.05em p\kern-.05em p\kern-.05em e\kern-.05em r\kern-.05em}}

\def\kompost{{\sc k\kern-.05em ø\kern-.05em m\kern-.05em p\kern-.05em ø\kern-.05em s\kern-.05em t\kern-.05em}}

\def\ipglasma{{\sc i\kern-.05em p\kern-.05em -g\kern-.05em l\kern-.05em a\kern-.05em s\kern-.05em m\kern-.05em a\kern-.05em}}

\def\mcglauber{{\sc m\kern-.05em c\kern-.05em g\kern-.05em l\kern-.05em a\kern-.05em u\kern-.05em b\kern-.05em e\kern-.05em r\kern-.05em}}

\def\mckln{{\sc m\kern-.05em c\kern-.05em k\kern-.05em l\kern-.05em n\kern-.05em}}

\def\nexspherio{{\sc n\kern-.05em e\kern-.05em x\kern-.05em s\kern-.05em p\kern-.05em h\kern-.05em e\kern-.05em r\kern-.05em i\kern-.05em o\kern-.05em}}

\def\vusphydro{{\sc v\kern-.05em -U\kern-.05em S\kern-.05em P\kern-.05em h\kern-.05em y\kern-.05em d\kern-.05em r\kern-.05em o\kern-.05em}}

\def\NuclearConfectionery{{\sc N\kern-.05em u\kern-.05em c\kern-.05em l\kern-.05em e\kern-.05em a\kern-.05em r\kern-.05em C\kern-.05em o\kern-.05em n\kern-.05em f\kern-.05em e\kern-.05em c\kern-.05em t\kern-.05em i\kern-.05em o\kern-.05em n\kern-.05em e\kern-.05em r\kern-.05em y\kern-.05em}}
\def\iccing{{\sc i\kern-.05em c\kern-.05em c\kern-.05em i\kern-.05em n\kern-.05em g\kern-.05em}}
\def\ccake{{\sc c\kern-.05em c\kern-.05em a\kern-.05em k\kern-.05em e\kern-.05em}}
\def\frosting{{\sc f\kern-.05em r\kern-.05em o\kern-.05em s\kern-.05em t\kern-.05em i\kern-.05em n\kern-.05em g\kern-.05em}}
\def\melt{{\sc m\kern-.05em e\kern-.05em l\kern-.05em t\kern-.05em}}
\def\smsh{{\sc s\kern-.05em m\kern-.05em a\kern-.05em s\kern-.05em h\kern-.05em}}
\def\trento{{\sc t\kern-.05em \lower.4ex\hbox{r}\kern-.025em e\kern-.05em n\kern-.05em t\kern-.09em}o}

\usepackage{pdfpages}

\usepackage{placeins}
\let\origsection\section
\renewcommand\section{\FloatBarrier\origsection}
\let\origsubsection\subsection
\renewcommand\subsection{\FloatBarrier\origsubsection}
\let\origsubsubsection\subsubsection
\renewcommand\subsubsection{\FloatBarrier\origsubsubsection}

\usepackage{titlesec}
\titleformat{name=\chapter,numberless}
  {\normalfont\Huge\bfseries\centering}{}{0pt}{}

\begin{document}

\pagestyle{empty}
\makeatletter
\let\ps@savedplain\ps@plain
\let\ps@plain\ps@empty        %
\makeatother
\begin{titlepage}
    \centering

    {\large Universidade de São Paulo\par}
    {\large Instituto de Física\par}

    \vspace*{\fill}

    {\Large Explorando o diagrama de fase do plasma de quarks e glúons: efeito da difusão sobre as flutuações de cargas conservadas no Beam Energy Scan\par}

    \vspace{1.8cm}
    {\large Kevin Possendoro Pala\par}

    \vspace{1.8cm}

    \hfill
    \begin{minipage}{0.55\textwidth}
        \small
        \textbf{Orientadora:} Profa.\ Dra.\ Frédérique Marie-Brigitte Sylvie Grassi

        \vspace{0.6cm}
        Tese apresentada ao Instituto de Física da Universidade de São Paulo, como requisito parcial para a obtenção do título de Doutor em Ciências.
    \end{minipage}

    \vspace{1.4cm}

    \begin{flushleft}
        \small
        \textbf{Banca Examinadora:}\\
Prof(a).\ Dr(a).\ Frédérique Grassi\\
Prof(a).\ Dr(a).\ Matthew Luzum\\
Prof(a).\ Dr(a).\ Tereza Mendes\\
Prof(a).\ Dr(a).\ Jean-Yves Ollitrault\\
Prof(a).\ Dr(a).\ Rene Bellwied
    \end{flushleft}

    \vspace*{\fill}

    {São Paulo\par}
    {2026\par}
\end{titlepage}

\includepdf[pages=1,fitpaper=false]{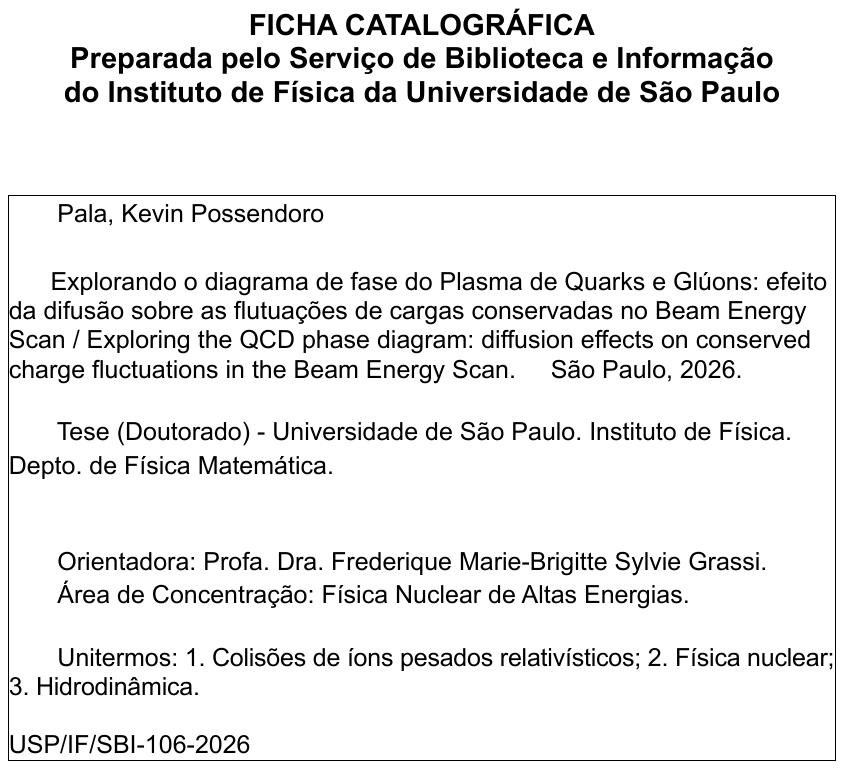}
\begin{titlepage}
    \centering

    {\large University of São Paulo\par}
    {\large Physics Institute\par}

    \vspace*{\fill}

    {\Large Exploring the QCD phase diagram: diffusion effects on conserved charge fluctuations in the Beam Energy Scan\par}

    \vspace{1.8cm}
    {\large Kevin Possendoro Pala\par}

    \vspace{1.8cm}

    \hfill
    \begin{minipage}{0.55\textwidth}
        \small
        \textbf{Supervisor:} Profa.\ Dra.\ Frédérique Marie-Brigitte Sylvie Grassi

        \vspace{0.6cm}
        Thesis submitted to the Physics Institute of the University of São Paulo in partial fulfillment of the requirements for the degree of Doctor of Science.
    \end{minipage}

    \vspace{1.4cm}

    \begin{flushleft}
        \small
        \textbf{Examining Committee:}\\
Prof.\ Dr.\ Frédérique Grassi\\
Prof.\ Dr.\ Matthew Luzum\\
Prof.\ Dr.\ Tereza Mendes\\
Prof.\ Dr.\ Jean-Yves Ollitrault\\
Prof.\ Dr.\ Rene Bellwied
    \end{flushleft}

    \vspace*{\fill}

    {São Paulo\par}
    {2026\par}
\end{titlepage}
\chapter*{Acknowledgments}
First, I would like to thank my supervisor, Frédérique Grassi, for her guidance throughout these nearly eight years of undergraduate research and doctoral work, and for being an example of how to ask the right questions and do science with integrity.

I would also like to thank Vinicius and Jonatan for nearly eight years of collaboration, friendship, and discussions about SPH. I am also grateful to my colleagues and friends in the IFUSP research group, Leo, Pedro, Diana, and Renan, for the many discussions and ideas we shared. Special thanks go to Willian, who taught me how to write good code (and how to use GitHub properly) and was always willing to help.

I thank Professor Jacquelyn Noronha-Hostler for supervising me during my time at the University of Illinois Urbana-Champaign, and for her guidance, ideas, and the many opportunities she provided. I would also like to thank the UIUC research group for the many discussions and collaborations.

I also thank Professor Fernando Gardim for our collaboration and his helpful advice, Professor Gabriel Denicol for his many new ideas, and Professor André Giannini for always making time to help.

Eu também gostaria de agradecer aos meus pais, ao meu irmão e aos meus avós por todo o apoio, investimento e preocupação com a minha educação. Nada disso seria possível sem vocês.

Above all, I am grateful to my wife, Maria Eduarda, for all her support, care, and love throughout these years. Thank you for always being there for me, for listening to me rehearse talks, and for revising and correcting my writing (including this thesis). I suspect that, after all these years, you could defend this thesis better than I can.

I acknowledge the São Paulo Research Foundation (FAPESP) for financial
support through grant \#2020/15893-4 (Direct Doctorate fellowship), linked
to the Thematic Project grant \#2018/24720-6, and through grant
\#2024/08903-4 (BEPE research internship).
I also acknowledge the National Council for Scientific and Technological
Development (CNPq) for financial support through grant
No.~140390/2021-9,
and the National Institute of Science and Technology -- Nuclear Physics
and Applications (INCT-FNA), Proc.~No.~464898/2014-5.
The opinions, hypotheses, and conclusions or
recommendations expressed in this material are the responsibility of the
author and do not necessarily reflect the views of FAPESP.

I acknowledge the National Laboratory for Scientific Computing (LNCC/MCTI, Brazil) for providing HPC resources of the SDumont supercomputer through project COL-ISO as well
as the ambassador program (UFGD), subproject FCNAE (URL: \url{http://sdumont.lncc.br}). Part of this work used the Delta system at the National Center for Supercomputing Applications through allocations PHY250117 and PHY260306 from the Advanced Cyberinfrastructure Coordination Ecosystem: Services \& Support (ACCESS) program, which is supported by National Science Foundation grants \#2138259, \#2138286, \#2138307, \#2137603, and \#2138296.
Part of this work was also completed at the NERSC Open Hackathon, part of the Open Hackathons program. The author would like to acknowledge OpenACC-Standard.org for their support, as well as the use of resources at the National Energy Research Scientific Computing Center (NERSC). NERSC is a U.S. Department of Energy Office of Science User Facility located at Lawrence Berkeley National Laboratory, operated under Contract No. DE-AC02-05CH11231.

\titlespacing*{name=\chapter,numberless}{0pt}{10pt}{20pt}

\chapter*{Abstract}
\begin{singlespace}
Exploring the Quantum Chromodynamics (QCD) phase diagram is one of the central goals of
experimental programs in heavy-ion physics. The existence of a critical point and its
location remain open questions, and finding it is one of the main objectives of this
exploration. Some of the most promising observables proposed to search for it are the
cumulants of conserved-charge distributions, which are expected to be sensitive to the presence of a critical point.
The standard tool to study the experimental results is numerical simulations using relativistic hydrodynamics, which is known to reproduce most of the observables well.

In this thesis, we present the development of a hybrid model, the
NuclearConfectionery, capable of simulating the creation and evolution of the quark--gluon
plasma from high to low beam energies, the latter being where the critical point is
expected to be detected. \ccake{} 2.0 lies at the center of the simulation chain and is responsible for
the relativistic viscous hydrodynamic evolution. We present the smoothed particle
hydrodynamics method behind it, as well as the upgrades that allow us to simulate the
lower beam energies, such as the extension of the code to $3+1$D, dynamical
initialization, and the charge diffusion,
together with extensive numerical validation and convergence tests. We also present the
initial-condition models of the chain and use them to study how the nuclear geometry of
isobar collisions affects the initial-state eccentricities and their sensitivity to the
pre-equilibrium stage.

We apply this simulation chain to 0--5\% Au+Au collisions at seven energies of the RHIC
Beam Energy Scan (BES), $\sqrt{s_{NN}} = 7.7$--$200$~GeV, first tuning the parameters to
reproduce the experimental multiplicities, flow, and mean transverse momentum. We use the
QvdW-HRG + holography equation of state (EoS) and, to isolate the effects of the critical
point, evolve the same events at each energy in three scenarios: with the critical point
predicted by the holographic model, at $T_c = 126$~MeV and $\mu_B^c = 598$~MeV, with and
without baryon diffusion, and with the same EoS but with the critical point removed. A
phenomenological critical behavior of the transport coefficients is also included in the
critical scenarios. After that, we calculate the net-proton cumulants, proton/antiproton factorial cumulants,
and the mean transverse momentum fluctuations, comparing the different scenarios to isolate the
effects of the critical point and of baryon diffusion. In addition, we investigate how the
critical point and baryon diffusion affect the thermodynamic trajectories during the
hydrodynamic evolution. 

In the comparison, we find that the critical point changes the trajectories of the fluid in the phase
diagram: the system tends to spend more time  close to the critical region and the first-order
transition line.  We also see that the fluid elements that pass close to the critical region are concentrated at
forward and backward space-time rapidities. Despite these differences in the trajectories, the critical point has no significant effect on the cumulant ratios, indicating that these observables are not sensitive to the modified evolution near the critical point. Furthermore, we see that the effects of
diffusion on the cumulant ratios are small and come mainly from the change in the proton
and antiproton multiplicities.

\vspace{\baselineskip}
\noindent\textbf{Keywords:} quark--gluon plasma; relativistic hydrodynamics; heavy-ion
collisions; QCD critical point; conserved-charge cumulants.
\end{singlespace}

\chapter*{Resumo}
\begin{singlespace}
Mapear o diagrama de fases da Cromodinâmica Quântica (QCD) é um dos principais
objetivos dos experimentos em física de íons pesados. Uma das principais questões em aberto é se um ponto
crítico existe e, caso sim, qual sua localização e encontrá-lo é uma das metas
centrais desse mapeamento. Entre os observáveis mais promissores para essa busca estão os
cumulantes das distribuições de cargas conservadas,  os quais se espera que sejam sensíveis ao ponto crítico. As principais ferramentas para estudar os resultados experimentais são simulações numéricas que utilizam hidrodinâmica relativística, as quais são capazes de reproduzir bem os observáveis. 

Nesta tese, apresentamos o desenvolvimento do framework NuclearConfectionery,
capaz de simular a formação e a evolução do plasma de quarks e glúons de altas a
baixas energias de colisão, onde se espera detectar o ponto crítico. O principal módulo da cadeia de simulação é o \ccake{} 2.0, responsável pela evolução hidrodinâmica viscosa
relativística. Aqui, descrevemos o método Smoothed Particle Hydrodynamics(SPH) -- o qual o código se baseia -- bem como as melhorias que tornam possível simular as energias mais baixas. Entre elas, a extensão do código para $3+1$D, a inicialização dinâmica e a difusão de cargas. Também mostramos as
validações numéricas e os testes de convergência realizados. Além disso, apresentamos  os modelos de condição inicial
da cadeia e os utilizamos para estudar como a geometria nuclear em colisões de isóbaros
afeta as excentricidades do estado inicial e sua sensibilidade ao estágio de
pré-equilíbrio.

Aplicamos essa cadeia de simulação para colisões centrais de Au+Au a
sete energias do Beam Energy Scan (BES) do RHIC, $\sqrt{s_{NN}} = 7.7$--$200$~GeV,
ajustando primeiro os parâmetros para reproduzir as multiplicidades, o fluxo e o momento
transversal médio medidos experimentalmente. Utilizamos a equação de estado (EoS)
QvdW-HRG + Holografia e, para isolar os efeitos do ponto crítico, evoluímos os mesmos
eventos, em cada energia, em três cenários: dois com o ponto crítico previsto pelo modelo
holográfico, em $T_c = 126$~MeV e $\mu_B^c = 598$~MeV, com e sem difusão bariônica, e um
com a mesma EoS, mas sem o ponto crítico. Nos cenários críticos, incluímos também um
comportamento crítico fenomenológico para os coeficientes de transporte. Em seguida,
calculamos os cumulantes de net-proton, os cumulantes fatoriais de prótons e
antiprótons e as flutuações do momento transversal médio, comparando os diferentes
cenários para isolar os efeitos do ponto crítico e da difusão bariônica.
Investigamos ainda como o ponto crítico e a difusão bariônica afetam as trajetórias
termodinâmicas ao longo da evolução hidrodinâmica.

A comparação mostra que o ponto crítico modifica as trajetórias do fluido no diagrama de
fases: o sistema tende a permanecer mais tempo nas proximidades da região crítica e da
linha de transição de primeira ordem. Observamos também que os elementos de fluido que
passam perto da região crítica se concentram em valores elevados de rapidez espaço-temporal,
tanto positivos quanto negativos. Apesar dessas diferenças nas trajetórias, o ponto crítico não tem efeito significativo sobre as razões de cumulantes, indicando que esses observáveis não são sensíveis à modificação da evolução causada pelo ponto crítico. Além disso, os efeitos da
difusão sobre as razões de cumulantes são pequenos e decorrem principalmente da mudança
nas multiplicidades de prótons e antiprótons.

\vspace{\baselineskip}
\noindent\textbf{Palavras-chave:} plasma de quarks e glúons; hidrodinâmica relativística;
colisões de íons pesados; ponto crítico da QCD; cumulantes de cargas conservadas.
\end{singlespace}

\titlespacing*{name=\chapter,numberless}{0pt}{50pt}{40pt}

\chapter*{List of Publications}

\begin{sloppypar}
\begin{enumerate}
  \item \textbf{K.~P.~Pala}, S.~K.~Virk, I.~Danhoni, F.~Gardim, C.~Plumberg, J.~Noronha-Hostler,
  ``Searching for the QCD critical point with relativistic viscous hydrodynamics,''
  arXiv:2609.40199 (2026).

  \item J.~Jahan, \textbf{K.~P.~Pala}, Y.~Yang, I.~Danhoni, P.~Garella, \textit{et al.},
  ``Studying the QCD matter produced in heavy-ion collisions using the
  MUSES Calculation Engine,''
  arXiv:2606.26326 (2026).

  \item \textbf{K.~P.~Pala}, S.~K.~Virk, D.~Almaalol, I.~Danhoni, N.~Yao, \textit{et al.},
  ``NuclearConfectionery: Multi-stage simulation framework for modeling
  relativistic heavy-ion collisions,''
  arXiv:2511.22852 (2025), submitted to Comput.\ Phys.\ Commun.

  \item G.~Giacalone, J.~Jia, V.~Som\`a, Y.~Zhou, A.~Afanasjev, \textit{et al.}\
  (including \textbf{K.~P.~Pala}),
  ``Nuclear physics confronts relativistic collisions of isobars,''
  arXiv:2507.01454 (2025).

  \item F.~G.~Gardim, A.~V.~Giannini, F.~Grassi, \textbf{K.~P.~Pala}, W.~M.~Serenone,
  ``Impact of the pre-equilibrium stage for the determination of nuclear geometry
  in high-energy isobar collisions,''
  Phys.\ Rev.\ C \textbf{110}, 064907 (2024).

  \item J.~V.~O.~Caetano, L.~S.~Nowacki, V.~S.~Fran\c{c}\~ao, R.~Hirayama, \textbf{K.~P.~Pala}, \textit{et al.},
  ``Nonrelativistic and relativistic simple wave problems solved with
  Smoothed Particle Hydrodynamics,''
  J.\ Phys.: Conf.\ Ser.\ \textbf{2340}, 012024 (2022).
\end{enumerate}
\end{sloppypar}

\listoffigures

\listoftables

\chapter*{Conventions}
\markboth{CONVENTIONS}{CONVENTIONS}
\subsubsection{Units and coordinates}
Natural units $\;\hbar = c = k_B = 1$ are used in this work, and
$\; \hbar c = 197.327~\mathrm{MeV\,fm}$. We also adopt the mostly minus convention unless specified otherwise. For Minkowski
\begin{equation}
  g_{\mu\nu} = \operatorname{diag}(+1,-1,-1,-1).
\end{equation}
It is also common to use the hyperbolic coordinates for heavy-ion collisions
\begin{align}
    \tau &= \sqrt{t^{2}-z^{2}} \\
    \eta_s &= \operatorname{artanh}(z/t),
\end{align}
with metric
\begin{equation}
  g_{\mu\nu} = \operatorname{diag}\!\left(1,-1,-1,-\tau^{2}\right),
\end{equation}
\subsubsection{Index convention}
Greek indices run over $0,\dots,3$, Latin over $1,2,3$, and repeated indices
are summed. Latin letters $a,b,c \; \dots$ are also used for sums over charges. Usually sums are written using Einstein conventions, even if the object being summed is not a vector/tensor. 

\subsubsection{Derivatives}

The covariant derivative of a vector is
$\nabla_\mu A^\nu = \partial_\mu A^\nu + \Gamma^{\nu}_{\mu\lambda}A^\lambda$,
with the Christoffel symbols 
\begin{equation}
  \Gamma^{\nu}_{\mu\lambda}
  = \tfrac{1}{2}\,g^{\nu\rho}
    \left(\partial_\mu g_{\rho\lambda}
        + \partial_\lambda g_{\rho\mu}
        - \partial_\rho g_{\mu\lambda}\right).
\end{equation}
The four-velocity is normalized as $u^\mu u_\mu = 1$, and the comoving derivative is defined as
\begin{equation}
     D \equiv u^\mu\nabla_\mu,
\end{equation}

It is also possible to define the spatial projector ortoghonal to the four-velocity
\begin{equation}
     \Delta^{\mu\nu} = g^{\mu\nu} - u^\mu u^\nu
\end{equation}
and its symmetric traceless extension is
\begin{equation}
  \Delta^{\mu\nu\alpha\beta}
  \equiv \tfrac{1}{2}\left(\Delta^{\mu\alpha}\Delta^{\nu\beta}
       + \Delta^{\mu\beta}\Delta^{\nu\alpha}\right)
       - \tfrac{1}{3}\Delta^{\mu\nu}\Delta^{\alpha\beta}.
\end{equation}

Angular brackets on indices denote these projections,
$A^{\langle\mu\rangle} \equiv \Delta^{\mu\nu}A_\nu$ and
$A^{\langle\mu\nu\rangle} \equiv \Delta^{\mu\nu\alpha\beta}A_{\alpha\beta}$; in
particular the spatially projected covariant derivative is
$\nabla^{\langle\mu\rangle} = \Delta^{\mu\nu}\nabla_\nu$.

\tableofcontents  %

\makeatletter
\let\ps@plain\ps@savedplain   %
\makeatother
\clearpage
\pagestyle{headings}

\chapter{Quark matter}\label{ch:quark-matter}

Two of the most fundamental questions that one could ask to understand nature are ``What is everything made of?'' and ``What existed in the beginning of the universe?'' There is no definitive answer to these questions; however, it turns out that by colliding matter, we can gain a deeper understanding of them.

\section{The structure of matter}\label{sec:structure-matter}

The concept of the atom (\textit{\foreignlanguage{greek}{>'atomos}} - indivisible) originates from the idea that a fundamental building block of matter should exist.  Until the early 19th century, the atom was just a philosophical concept, when Dalton proposed atoms with different properties as the constituents of different elements. At the end of that century, J. J. Thomson would discover what we now call the electron \cite{Thomson:1897cm}, proving that the atom was in fact divisible.\footnote{A detailed historical account of this and of the following discoveries can be found in Refs.~\cite{Pais:1986nu,particlehunters}.}

In 1911, E. Rutherford \cite{Rutherford:1911zz}, interpreting the large-angle $ \alpha$-scattering data of Geiger and Marsden \cite{GeigerMarsden1909}, suggested the existence of the atomic nucleus. In this experiment, a radioactive source was used to emit $\alpha$ particles, which were then collided with thin sheets of different materials, and the observation of the scattering angles for the $\alpha$ particles led to the discovery of the atomic nucleus.

After the discovery of the nucleus, Rutherford started to investigate its
structure. In 1919, through a series of experiments using $\alpha$ particle
scatterings, it was shown that the hydrogen nucleus, later called the proton
(\textit{pr\^{o}tos} -- first), was one of the fundamental pieces of the nucleus. Although the nucleus charge matched exactly its proton number, its mass was not equal to the sum of its protons' masses, so a neutral particle was theorized to complete the nucleus mass. This neutral particle, the neutron, was later
discovered by J.~Chadwick in 1932~\cite{Chadwick:1932ma}, slightly heavier than the proton.

\subsection{The particle zoo}\label{subsec:particle-zoo}
  \begin{wrapfigure}{R}{0.4\textwidth}
    \centering
    \includegraphics[width=0.4\textwidth]{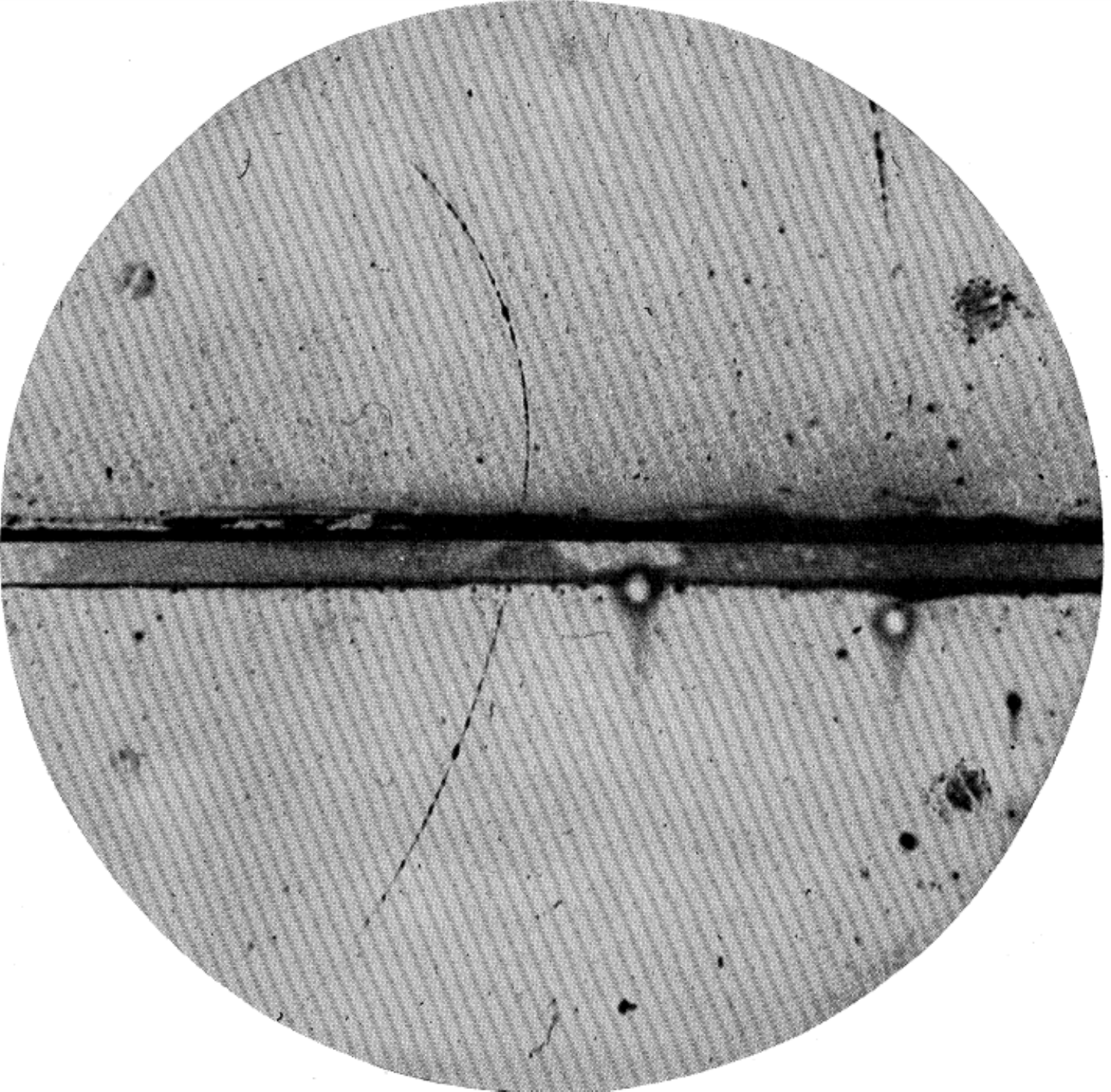}
    \captionsetup{font=footnotesize}
    \caption[Positron detection experiment]{Experimental trajectory of the positron moving in a cloud chamber in Anderson's experiment.  Taken from~\cite{Anderson:1933mb}.}
    \label{fig:positron}
\end{wrapfigure}
In the same year, C.~Anderson discovered a particle with the electron's
mass but positive charge, named the positron~\cite{Anderson:1933mb}. This particle
was identified as the electron's antiparticle -- same mass but opposite charge -- predicted by Dirac a couple of years before~\cite{Dirac:1928hu}. The positron was detected by looking at particles
produced by cosmic rays in a cloud chamber coupled to a magnet, a device filled
with vapor that allowed one to track charged-particle trajectories and extract their mass and charge from 
their curvature, as illustrated in \cref{fig:positron}.

Another particle predicted by theory was the meson, proposed by Yukawa~\cite{Yukawa:1935xg} as the mediator of the strong nuclear interaction, responsible for holding protons and neutrons together in the nucleus, which would otherwise be torn apart by the electric repulsion between protons. At the time, the interaction governing a particle was inferred from how quickly it decayed: fast decays were attributed to the strong interaction, and slower ones to the weak interaction. The muon ($\mu$)~\cite{Neddermeyer:1937md}, discovered in cosmic rays in 1937, was initially thought to be this particle, but it decayed too slowly and interacted too weakly with nuclei to be Yukawa's meson.

The actual mediator
was found by C.~Lattes, H.~Muirhead, G.~Occhialini and C.~Powell, who discovered
the charged pion ($\pi^{\pm}$) in cosmic rays in 1947~\cite{Lattes:1947mw}, in line with
Yukawa's prediction. Soon after, the neutral pion ($\pi^0$) was discovered at
Berkeley~\cite{Bjorklund:1950zz}, forming the $\pi$-meson family with masses around $140$~MeV.
Around the same time, the first strange\footnote{They were called strange due to their unusually long lifetime, a ``strange'' behavior.} particles appeared as the ``V particles''
seen by Rochester and Butler~\cite{Rochester:1947mi}, later identified as the kaon (or K-meson)
family ($K^{\pm}$, $K^0$, $\bar{K}^0$) with masses $\approx 500$~MeV.

In the following years, an explosion of particle discoveries occurred. The $\Lambda^0$, the $(\Sigma^+,\Sigma^0,\Sigma^-)$ family, the $(\Xi^0,\Xi^-)$ family\footnote{These particles, heavier than the neutron, are called hyperons, and were later unified with the protons and neutrons as the baryon family, due to their elevated masses.} and the antiproton $\bar{p}$ were discovered~\cite{hopper1950, chamberlain1955, pionstoquarks}. Furthermore, pion--nucleon scattering revealed the first resonance state\footnote{A
resonance is an extremely short-lived particle that decays through the strong
interaction, observed as a peak in the collision cross-section rather than as a
detected track.}, later identified as the $\Delta$~\cite{Anderson:1952nw}. By the
early 1960s, on the order of a hundred particles and resonances had been
cataloged~\cite{pionstoquarks}, so many that the lack of any organization was a problem. This situation was labeled by some as the ``particle zoo''.

\subsection{Finding order}\label{subsec:finding-order}

The first step towards organizing the strongly interacting particles (hadrons) was to assign properties to them. It was noticed before that the proton was stable even though the conservation of electric charge (Q) and energy-momentum allowed some decays. This motivated the idea of the baryon number (B), a quantum number that must be conserved in scattering and decays. This explained the nucleus stability: the proton -- the lightest baryon -- could not decay into anything, while the heavier baryons decayed in cascades that end in a proton.

The same kind of observation applied to the strange particles, but instead of
not being able to decay at all, it could decay only through the weak
interaction.
Therefore, a new quantum number was proposed: the strangeness ($S$), 
conserved in strong (and electromagnetic) interactions but not necessarily in weak
ones~\cite{Gell-Mann:1956iqa, Nishijima:1955gxk}. 

Two decades earlier, Heisenberg had proposed another quantum number by noticing
the similarity between the proton and the neutron under the strong interaction.
In analogy with spin, where a spin-$\tfrac{1}{2}$ particle has two states that are
distinguished by the projection $m_s = \pm\tfrac{1}{2}$ , he treated the proton
and neutron as the two projection states of a
single quantity called isospin, assigning them the isospin projection
$I_3 = \pm\tfrac{1}{2}$~\cite{heisenberg1932}. In the same way, the pion family ($\pi^+$,$\pi^0$,$\pi^-$), which has approximately the same mass and the same $S$ and $B$, could be interpreted as a single $I=1$ isospin state, with three different projections $I_3 = (1,0,-1)$. Like strangeness, $I_3$ is
conserved by the strong and electromagnetic interaction but violated by weak interactions.

\begin{figure}[h!]
    \centering
    \includegraphics[width=1.\linewidth]{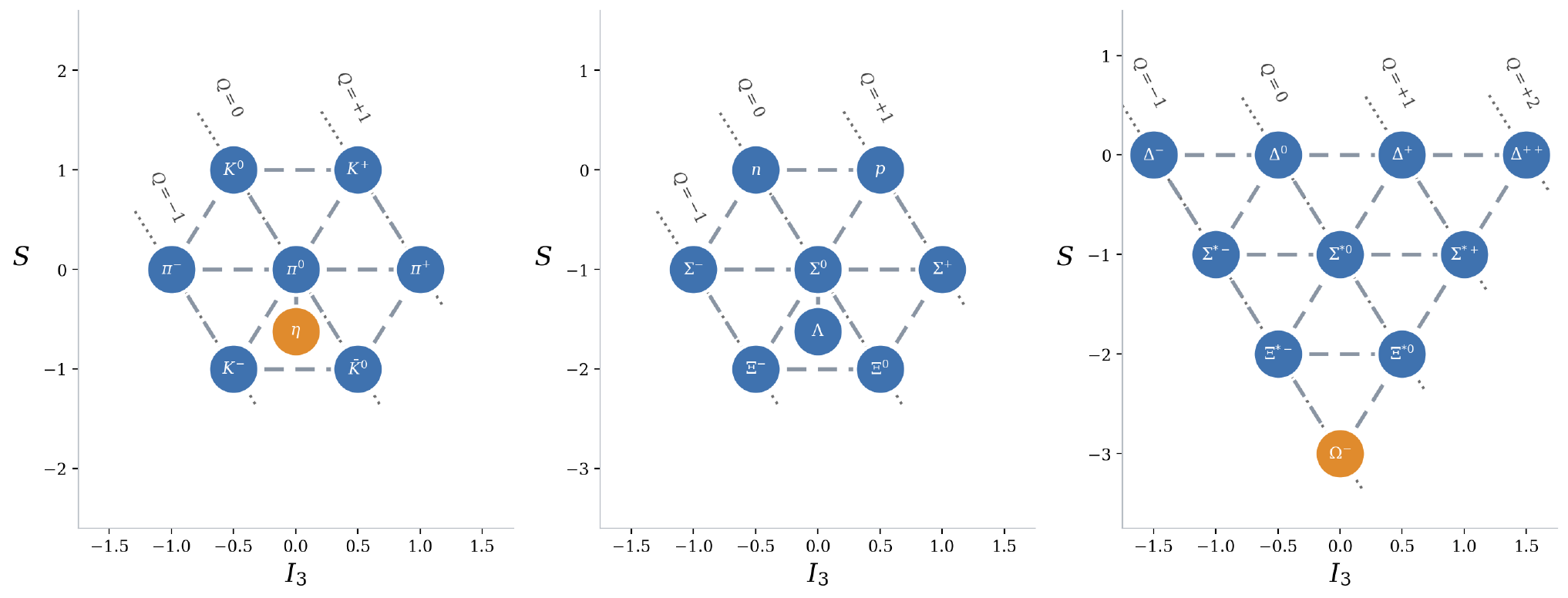}
    \captionsetup{font=footnotesize}
    \caption[The eightfold way]{From left to right: the meson octet (spin $0$), the baryon octet (spin $1/2$) and the heavy baryon decuplet (spin $3/2$). In blue are particles discovered by 1961, in orange particles predicted by the model.}
    \label{fig:eightfold}
\end{figure}

Using all of these conserved quantities, in 1961 Gell-Mann and Ne'eman independently proposed a new particle organization, the eightfold way~\cite{Gell-Mann:1961omu,Neeman:1961jhl}. The first procedure was to group the particles by spin. For spin-$0$ mesons, when plotting them in the $S \times I_3$ plane, a symmetric hexagonal structure appeared. The same structure appeared for the baryons with spin = $1/2$, and by grouping the resonance particles with spin = $3/2$, a decuplet with a triangular structure appeared, as shown in \cref{fig:eightfold}. The model predicted the existence of the $\eta^0$, which was later confirmed, and more notably, the $\Omega^-$ particles and their properties, found by the experimentalists in 1964~\cite{Barnes:1964pd}, validating the eightfold way as a classification scheme.

The original interpretation was that each group represents different states of a new quantity called unitary spin. For the mathematical formulation of this, group theory was used (which did not have many uses in physics up to this point ~\cite{particlehunters}), in a way that the unitary spin was identified with the group $SU(3)$, and the observed multiplets correspond to its representations.
\subsection{Quarks and gluons}
\label{subsec:quarks-gluons}
Given the $SU(3)$ symmetry and patterns in the eightfold way model,
Gell-Mann~\cite{Gell-Mann:1964ewy} and Zweig~\cite{zweig1964} went further and
proposed a model to explain the hadrons in terms of a triplet of particles,
the fundamental representation of the $SU(3)$ symmetry group. Gell-Mann called
them quarks, and the three quarks composing the triplet would be the up
(u), down (d) and strange (s)\footnote{Later, another three quarks were discovered, all heavier than the
proton and known as the \textit{heavy quarks}: charm ($\approx 1.27$~GeV),
bottom ($\approx 4.18$~GeV) and top ($\approx 173$~GeV).} each with its respective anti-quark, with their
properties summarized in \cref{tab:quarks}. Their combinations would form
the hadrons: mesons composed of a quark-antiquark pair (e.g., $K^+ = u\bar{s}$),
and baryons of three quarks (e.g., $p = uud$).
 
\begin{table}[h!]
    \centering
    \captionsetup{font=footnotesize}
    \caption[Quark properties]{Properties of the three lightest quarks, which
    form the $SU(3)$ flavor triplet. Each quark has a corresponding antiquark
    with opposite-sign quantum numbers.}
    \label{tab:quarks}
    \begin{tabular*}{\textwidth}{@{\extracolsep{\fill}}lccccc@{}}
        \hline
        Quark & $Q$ ($e$) & $B$ & $I_3$ & $S$ & Mass (MeV/$c^2$) \\
        \hline
        up (u)      & $+2/3$ & $1/3$ & $+1/2$ & $0$  & $\approx 2.2$ \\
        down (d)    & $-1/3$ & $1/3$ & $-1/2$ & $0$  & $\approx 4.7$ \\
        strange (s) & $-1/3$ & $1/3$ & $0$    & $-1$ & $\approx 96$ \\
        \hline
    \end{tabular*}
\end{table}
 
The quark model explained the number of observed particles and their properties, and it also explained
the resonance states as being made by different spin configurations of the
same quarks. In addition, it recovered the notion of building blocks of matter. The
existence of the quarks was later confirmed in 1968, in a deep inelastic
scattering experiment, very similar to Rutherford's, by colliding high-energy electrons with protons and observing the electrons' scattering~\cite{Bloom:1969kc, Breidenbach:1969kd}.
 \begin{wrapfigure}{R}{0.28\textwidth}
    \centering
    \resizebox{0.28\textwidth}{!}{%
    \begin{tikzpicture}[
        quark/.style={circle, draw, thick, fill=white, minimum size=8mm, inner sep=0pt},
        dot/.style={circle, draw, thick, fill=black, minimum size=3.5mm, inner sep=0pt},
        string/.style={decorate, decoration={coil, aspect=0.5, segment length=5pt, amplitude=3pt}, thick},
        taut/.style={decorate, decoration={coil, aspect=0.5, segment length=9pt, amplitude=2.4pt}, thick},
        pull/.style={-{Latex[length=3mm, width=2.5mm]}, very thick}, font=\normalsize]
      \begin{scope}[shift={(0,0)}]
        \coordinate (J) at (0,0);
        \node[quark, fill=qred]  (uTL) at (-1.3,1.3){$u$};
        \node[quark, fill=qgreen](dTR) at ( 1.3,1.3){$d$};
        \node[quark, fill=qblue] (uB)  at ( 0,-1.7){$u$};
        \draw[string](J)--(uTL);\draw[string](J)--(dTR);\draw[string](J)--(uB);
        \draw[pull](uTL)--++(-1,1);
      \end{scope}
      \begin{scope}[shift={(0,-5.4)}]
        \coordinate (J) at (0,0);
        \node[quark, fill=qred]  (uTL) at (-2.6,2.6){$u$};
        \node[quark, fill=qgreen](dTR) at ( 1.3,1.3){$d$};
        \node[quark, fill=qblue] (uB)  at ( 0,-1.7){$u$};
        \draw[taut](J)--(uTL);\draw[string](J)--(dTR);\draw[string](J)--(uB);
        \draw[pull](uTL)--++(-1,1);
      \end{scope}
      \begin{scope}[shift={(0,-11.0)}]
        \coordinate (J) at (0,0);
        \node[quark, fill=qred]  (uTL) at (-2.6,2.6){$u$};
        \node[quark, fill=qgreen](dTR) at ( 1.3,1.3){$d$};
        \node[quark, fill=qblue] (uB)  at ( 0,-1.7){$u$};
        \node[dot, fill=qared](p1) at (-1.5,1.5){};
        \node[dot, fill=qred] (p2) at (-1.15,1.15){};
        \draw[taut](uTL)--(p1);\draw[string](p2)--(J);
        \draw[string](J)--(dTR);\draw[string](J)--(uB);\draw[pull](uTL)--++(-1,1);
      \end{scope}
      \begin{scope}[shift={(0,-16.6)}]
        \node[quark, fill=qred] (uP)    at (-2.7,2.2){$u$};
        \node[quark, fill=qared](dbarP) at (-1.7,1.3){$\bar d$};
        \draw[string](uP)--(dbarP);\draw[pull](uP)--++(-1,1);
        \coordinate (Jn) at (0.35,-0.15);
        \node[quark, fill=qgreen](dTR) at ( 1.4,0.9){$d$};
        \node[quark, fill=qred]  (dnew) at (-0.5,0.35){$d$};
        \node[quark, fill=qblue] (uB)  at ( 0.2,-1.9){$u$};
        \draw[string](Jn)--(dTR);\draw[string](Jn)--(dnew);\draw[string](Jn)--(uB);
      \end{scope}
    \end{tikzpicture}}
    \captionsetup{font=footnotesize}
    \caption[String breaking in a proton]{Illustration of color confinement. Adapted
    from~\cite{particlehunters}.}
    \label{fig:string-breaking}
\end{wrapfigure}
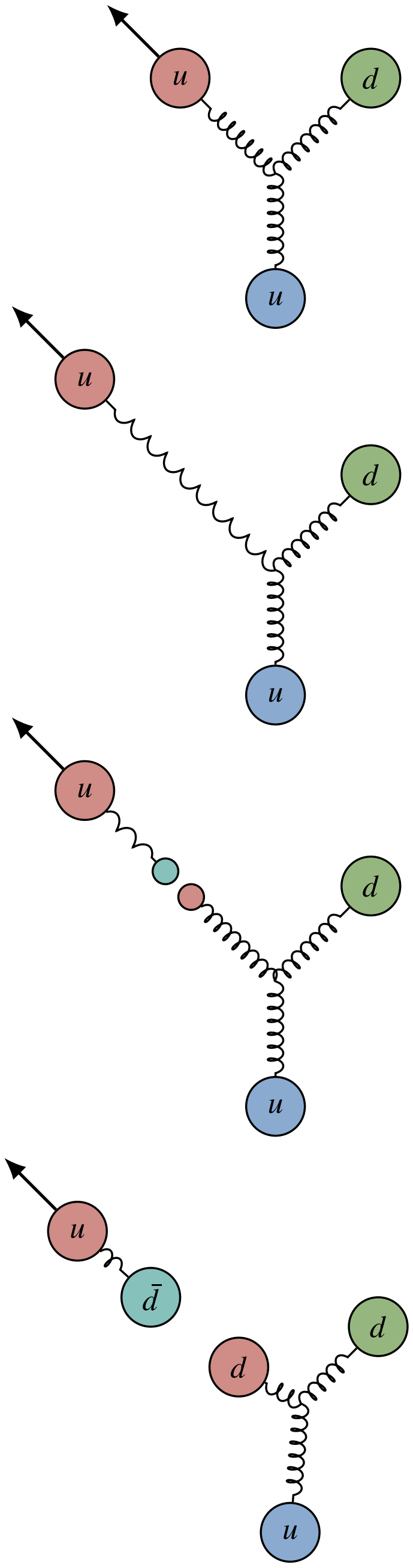
The existence of quarks explained most of the hadrons' properties, but not all.
For instance, the $\Omega^-$ baryon has spin $\frac{3}{2}$ and is composed of $sss$, which requires all of their spins to be parallel.
Since quarks have spin $\frac{1}{2}$ and are thus fermions, this would
violate Pauli's exclusion principle by having three quarks in the same state. In addition, the same problem happened for the
$\Delta^{++} = uuu$ and $\Delta^{-} = ddd$ baryons.  

One of the solutions proposed at the time was to assign a new quantum number to
quarks, called color~\cite{Greenberg:1964pe,Han:1965pf}. The color charges (called red, blue, and green)
are combined to become neutral (white). The same happens with their respective anti-colors
(cyan, magenta, and yellow). 

With that, the baryons and mesons observed would be ``white'', by respectively having: three charges adding up, or a charge-anti-charge pair which canceled their color.

Up to this point, the color charge was just a phenomenological idea to make those quark configurations obey Pauli's principle. However, it had been proposed that color could be the charge of an $SU(3)$ gauge theory~\cite{Han:1965pf}, analogous to how electric charge is the charge of quantum electrodynamics (QED). However, it was not possible to describe the observed properties using any theory similar to QED. Most importantly, quarks should behave as free particles inside the hadrons, and it was not possible to find an isolated quark. 

The missing piece of the strong interaction theory was found in 1973 by
Gross, Wilczek~\cite{Gross:1973id} and Politzer~\cite{Politzer:1973fx},
as a property of non-Abelian gauge theories~\cite{Yang:1954ek}. In such theories, the force
carriers -- named gluons -- carry color charge themselves. This causes an
anti-screening effect: due to the virtual cloud of gluons around the quark,
its effective charge depends on distance. As the quarks are brought closer
together, they probe less of this cloud, thus seeing a smaller effective
charge and a smaller force. As the quarks are separated, the effective
charge, and with it the force, increases. This property was named
asymptotic freedom, and the $SU(3)$ gauge theory behind the strong
interaction became known as Quantum Chromodynamics (QCD).

Asymptotic freedom explained why quarks behave as free particles inside a hadron, where they are close together and the force is small. It is also consistent with the fact that no quark is ever found alone: when one tries to separate two quarks, the force becomes so strong that the energy stored in the color field is enough to create a new quark--antiquark pair, recombining into new hadrons. This is known as color confinement, illustrated in \cref{fig:string-breaking}, and it states that only color-neutral particles can be found in nature.

\subsection{A new state of matter}\label{subsec:new-state-matter}

Well before the discovery of asymptotic freedom, in 1950, Fermi proposed a
statistical model to treat particle production in high-energy
collisions~\cite{Fermi:1950frz}. In this model, the temperature of the system rises
with the collision energy without any upper limit. 
Some years later, however, Hagedorn found by analyzing the hadron spectrum, that there exists, in fact, a maximum temperature ($T_H \approx 158$~MeV)~\cite{Hagedorn:1965st}. As this temperature is approached,
adding energy to the system produces more and heavier hadrons rather than
increasing its temperature, so that $T_H$ cannot be exceeded. In his interpretation, hadronic matter could not exist above this limiting temperature, which indicated that something qualitatively new ought to happen to strongly interacting matter at high temperatures.

  \begin{wrapfigure}{R}{0.4\textwidth}
    \centering
    \includegraphics[width=0.4\textwidth]{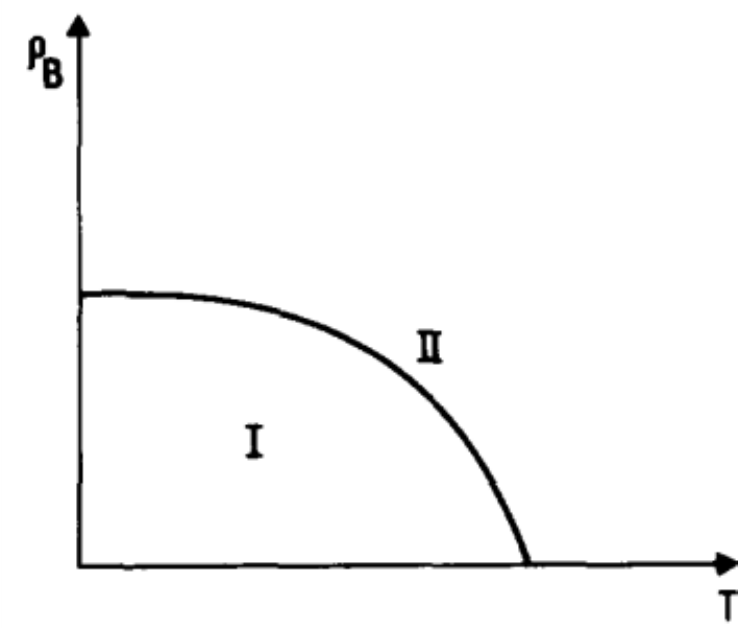}
    \captionsetup{font=footnotesize}
    \caption[First phase diagram]{Phase diagram proposed by Cabibbo and Parisi. $\rho_B$ is the baryon number density. $I$ represents confined and $II$ deconfined matter.  Taken from~\cite{Cabibbo:1975ig}.}
    \label{fig:cabibbo-pd}
\end{wrapfigure}

The Hagedorn temperature was reinterpreted in 1975 by Cabibbo and Parisi~\cite{Cabibbo:1975ig}, who argued that $T_H$ was not an absolute limit but the signature of a phase transition: when heating, hadronic matter is transformed into a new state of deconfined quarks and gluons. They also noted that this transition could be reached by either increasing the temperature or the density, sketching the first phase diagram of strongly interacting matter, shown in \cref{fig:cabibbo-pd}.

In the same year, Collins and Perry~\cite{Collins:1974ky} reached the same conclusion from the side of density, using the asymptotic freedom of QCD to argue that matter when compressed to very high densities should consist of deconfined quarks, and that this matter would be present in neutron stars and in the very first instants of the universe. In their words:
\begin{quotation}
\setlength{\leftskip}{4cm} %
\fontsize{10}{12}\selectfont %
    A neutron has a radius of about $0.5-1~\mathrm{fm}$, and
so has a density of about $8 \times 10^{14}\ g \ cm^{-3}$, whereas
the central density of a neutron star can be as
much as $10^{16}-10^{17}\ g\ cm^{-3}$ In this case, one must
expect the hadrons to overlap, and their individuality to be confused. Therefore, we suggest that
matter at such high densities is a \textit{quark soup}. [...] \textit{An obvious candidate for a detailed model is an
asymptotically free quantum field theory}.  
\end{quotation}

This state of matter was dubbed the quark-gluon plasma (QGP) \cite{Shuryak:1980tp}, and it sparked great interest among physicists. It opened the possibility of studying quarks and gluons -- the elementary particles of the strong interaction -- in what was then expected to be an asymptotically free regime, as well as with the possible connections to astrophysics in neutron stars and in the primordial universe.

\section{Particle accelerators}\label{sec:particle-accelerators}

In parallel with the discovery of the particles, great milestones were being achieved in the experimental field, and more importantly for investigating the QGP, the advancement in particle accelerators.

Rutherford's 1911 experiment illustrated the way that particle collisions could probe the structure of matter. At the time of that experiment, the only available source of particle projectiles was radioactive materials. Still, a more energetic and consistent method of colliding particles was necessary to study the nuclear structure consistently. In 1927, at the Royal Society anniversary meeting, Rutherford said \cite{rutherford1927}:   
\begin{quotation}
\setlength{\leftskip}{4cm} %
\fontsize{10}{12}\selectfont %

It would be of great scientific interest if it were possible in laboratory experiments to have a supply of electrons and atoms of matter in general, of which
the individual energy of motion is greater even than that of the $\alpha$-particle.
This would open up an extraordinarily interesting field of investigation which
could not fail to give us information of great value, not only on the constitution
and stability of atomic nuclei but in many other directions.

\end{quotation}
Five years later, Cockcroft and Walton developed an electrostatic generator that could reach 700 kV  \cite{Cockcroft:1932zz}, which is considered by some as the first high-energy accelerator. This accelerator performed the first human-made nuclear splitting by accelerating protons and colliding them with a lithium target.
\subsection{Cyclotrons}\label{subsec:cyclotrons}
\begin{wrapfigure}{L}{0.4\textwidth}
    \centering
    \includegraphics[width=0.42\textwidth]{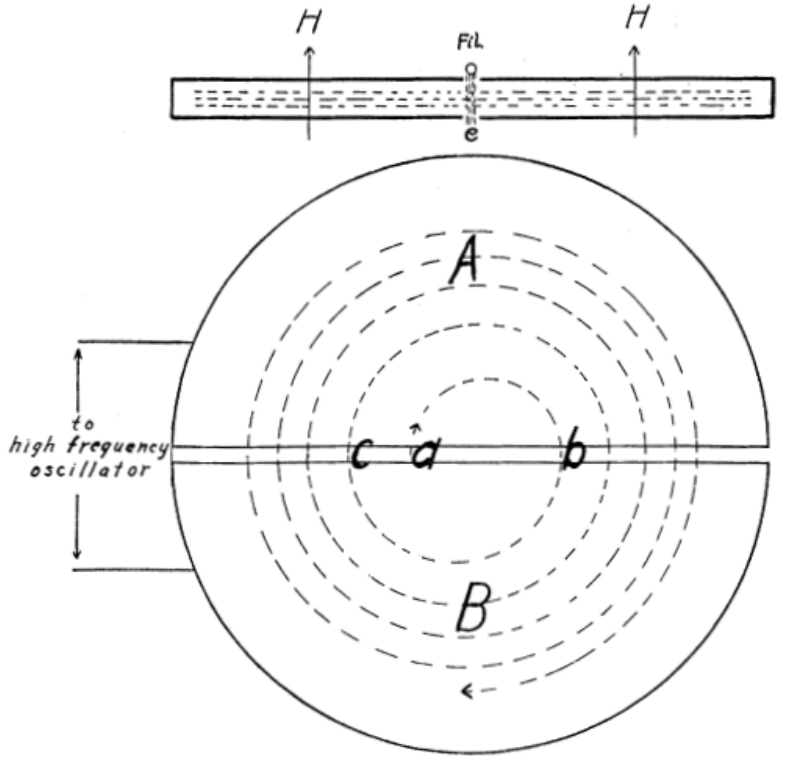}
    \captionsetup{font=footnotesize}
    \caption[Cyclotron diagram]{Diagram showing the cyclotron accelerator. A and B are the two hollow semi-circular electrodes. The system is placed in a vacuum tube and between the poles of a magnet yoke. Taken from \cite{Lawrence:1932cc}.}
    \label{fig:cyclotron-label}
\end{wrapfigure}
The beam energy in electrostatic generators is proportional to the electric potential difference generated, and keeping very high potential differences can be challenging due to electrical breakdown\footnote{Electrostatic generators continued to be improved, and newer technologies were able to increase the beam energies in this type of accelerator, and currently their use is widespread across different fields of knowledge \cite{Sessler:2008beq}.}. To reach nuclear energies without facing the high potential difference needed, E. Lawrence and M.~S. Livingston combined magnets and an oscillating electric potential to accelerate particles in a spiral trajectory, creating the cyclotron \cite{Lawrence:1932cc}.

In the cyclotron, schematized in \cref{fig:cyclotron-label}, the beam is continuously injected between the electrodes (at point \textit{a}). Then, the electric field between the plates makes the particles move from the interior of one electrode to the other, in a circular path due to the magnetic field. It is possible to accelerate the particles in a spiral motion with constant revolution frequency by repeating this process together with an oscillating field, thus increasing the particle energy every time that it enters one of the electrodes.

The energy of the accelerated particle is heavily dependent on the number of loops that it does, or in other words, on the cyclotron diameter. Using the cyclotron described in \cite{Lawrence:1932cc}, which had a diameter of 11 inches, it was possible to accelerate a proton up to $1.22$~MeV, and in the following years, the cyclotrons increased in size and in the energy of the particles they produced.

Even though the increase in size represented an increase in cost, the main limitation for the cyclotron is that as particles start to approach the speed of light, the momentum becomes relativistic, making the revolution frequency decrease. This breaks the synchronization of trajectory and electric field. The solution found was to vary the electric potential oscillating frequency down to match the relativistic particle frequency, and inject particles in pulses instead of continuous acceleration. 

This machine was named synchrocyclotron, and it made it possible to reach relativistic energies. By using a 184-inch accelerator, deuterons were accelerated to 190~MeV in 1946~\cite{brobeck1947}. As with the regular cyclotron, the energy depended on the trajectory diameter, so to double the particle maximum energy, it was necessary to increase the volume of steel in the magnet yoke by eight times, which would eventually become infeasible , or even impossible, when trying to reach higher energies.\footnote{A rough estimate is that for LHC energies, one would need $10^{11}$ tons of steel, equivalent to a century of full global production.} 
\subsection{Synchrotrons}\label{subsec:synchrotrons}
A possible solution for this was proposed by M. Oliphant, the synchrotron~\cite{oliphant1947}, which relies on the phase stability principle discovered independently by V. Veksler and E. McMillan~\cite{veksler1945,McMillan:1945zz}. This type of accelerator constrains the motion in a ring, making the trajectories circular instead of spiral, by synchronizing a variable magnetic field with the particle's energy. The particle acceleration is achieved by an oscillating electric field in the accelerating cavities, where the particle passes through several times. 

\begin{figure}[h!]
    \centering
    \includegraphics[width=0.33\linewidth]{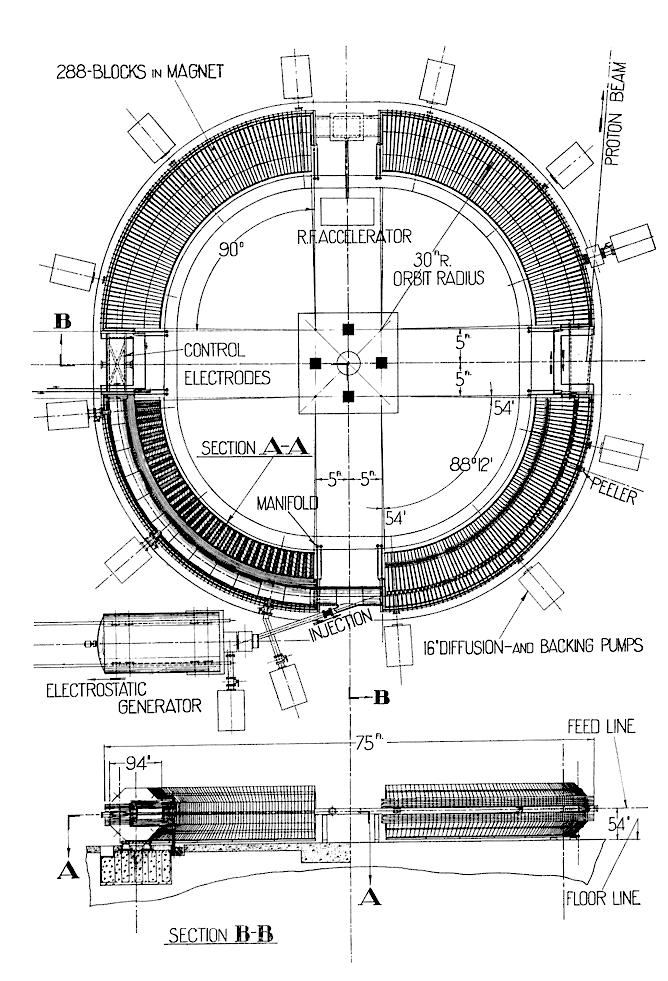}%
    \hspace{3pt}%
    \includegraphics[width=0.6\linewidth]{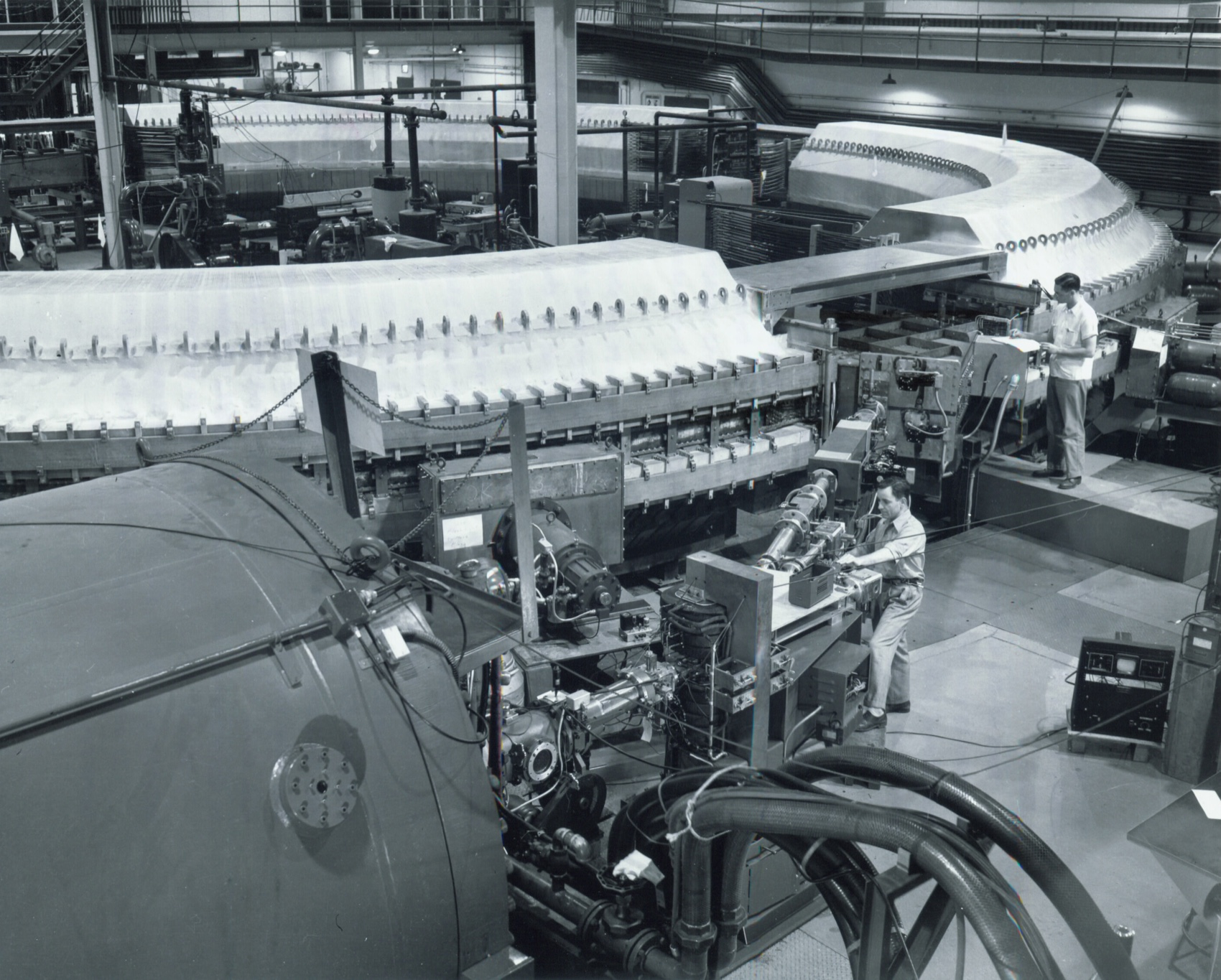}%
    \captionsetup{font=footnotesize}
    \caption[Cosmotron synchrotron]{On the left, a schematic drawing of the Cosmotron synchrotron, showing the magnets around the vacuum tube and the accelerating cavities. On the right, the Cosmotron and its beam injector. Both images are courtesy of Brookhaven National Laboratory~\cite{bnl_cosmotron_schematic, bnl_cosmotron_injector}.  }

    \label{fig:cosmotron}
  \end{figure}%

Nevertheless, the synchrotron needs the particles to be accelerated first, so it must be coupled to some other accelerator. As shown in \cref{fig:cosmotron}, the Cosmotron - BNL, which was the first proton synchrotron to operate, used an electrostatic accelerator to inject particles already accelerated, being able to reach 3~GeV for protons. 

A challenge faced by this type of accelerator is to keep the beam focused: since many turns are needed to  accelerate it, small deviations can grow, causing the particles to collide with the accelerator wall. The first synchrotrons used weak-focus in order to mitigate this effect (including the aforementioned Cosmotron), which consisted of shaping the magnet poles in a way that would create a decreasing gradient towards the outside. With this focusing mechanism, the C-shaped magnets at the Cosmotron would have the outer parts of the pole saturated, increasing the gradients and breaking stability, limiting the maximum energies.

To overcome this limitation, in 1952 a new scheme was introduced in which magnets that alternately focus and defocus the beam were arranged in sequence, producing net focusing in both transverse planes; this became known as alternating-gradient, or strong focusing~\cite{Courant:1952rn,christofilos1950}. By using strong focusing, CERN built the PS (Proton Synchrotron), inaugurated in 1959, which reached 24~GeV, and BNL built the AGS (Alternating Gradient Synchrotron), inaugurated in 1960, which reached 33~GeV. By splitting the bending and the focusing magnets, energy was increased even more in the newly built Fermi National Accelerator Laboratory (FNAL), and CERN's SPS (Super Proton Synchrotron) around the 70s. 

The next leap in energy reach came with superconducting magnets, which allowed much higher magnetic fields. In addition, the move from fixed-target to
collider geometry, pioneered by the AdA electron--positron ring proposed by B.~Touschek in Frascati~\cite{Bernardini:1960osh}, was also an achievement: by accelerating both projectile and target, the center of mass is at rest, so that the full beam energy is available for the
collision instead of being spent on the center of mass motion. This is
what made the modern colliders possible, especially the Relativistic Heavy Ion
Collider (RHIC) at BNL and the Large Hadron Collider (LHC) at CERN.

\section{The search for the QGP}\label{sec:search-qgp}

As mentioned before, in the 70's, parallel developments were happening. On the theoretical side, the
Quark--Gluon Plasma formulation, which had in mind the astrophysical high density
states. On the experimental side, the new technologies in the accelerators, which
allowed the first experiments with $A+A$ collisions at relativistic energies at
the Synchrophasotron at JINR Dubna and the Bevalac at LBL Berkeley in the early
seventies~\cite{Gazdzicki:2020jte}. It was in this second context that the idea of
using $A+A$ collisions to investigate new physics was already being discussed in
the 1974 Bear Mountain workshop ``BeV/nucleon collisions of heavy ions: how and
why''~\cite{Baym:2001in,bearmountain}, although the physics in mind at the time was
the nuclear equation of state, and not quarks and gluons~\cite{Busza:2025gpg}.

Towards the end of the decade, these ideas converged, and it was speculated that
this new state of matter could be produced in high-energy heavy-ion
collisions~\cite{Freedman:1977gz}. However, there were still a lot of questions. For
example, if that state indeed existed, or if it would be possible to create this
kind of matter in the laboratory. At the first Berkeley workshop on
ultra-relativistic nuclear collisions in 1979, Gross summarized the concerns
regarding whether states of sufficiently high density would be formed at all in a
nuclear collision and whether, if formed, they would have time to reach thermal
equilibrium~\cite{gross1979}.

The year 1983 is considered the foundational year for the field by
some~\cite{Busza:2025gpg}. In this year, Bjorken applied relativistic
hydrodynamics to describe the QGP~\cite{Bjorken:1982qr}, and found that a
center-of-mass energy per nucleon pair of $\sqrt{s_{NN}} \sim 100$~GeV would be
enough to create the quark--gluon plasma. In the same year, the U.S. Long Range Plan for Nuclear Science recommended the construction of a new facility focused on heavy-ion collisions, which would lead to the Relativistic Heavy Ion Collider (RHIC) at BNL proposal. In addition, Quark Matter 1983
conference at BNL~\cite{Ludlam:1984klg} discussed the future of the field, which led to the RHIC experimental program
and later to the heavy-ion program at the Large Hadron Collider (LHC) at
CERN~\cite{Busza:2025uid}.

The search for QGP signals started with ultrarelativistic collisions at the Super Proton Synchrotron (SPS) at CERN in 1986 with accelerated $O$ and $S$ ions \cite{Gazdzicki:2020jte}, and soon after at the Alternating Gradient Synchrotron (AGS) at BNL \cite{Heinz:2008ds}.

\begin{figure}[h!]
    \centering
    \includegraphics[width=0.9\linewidth]{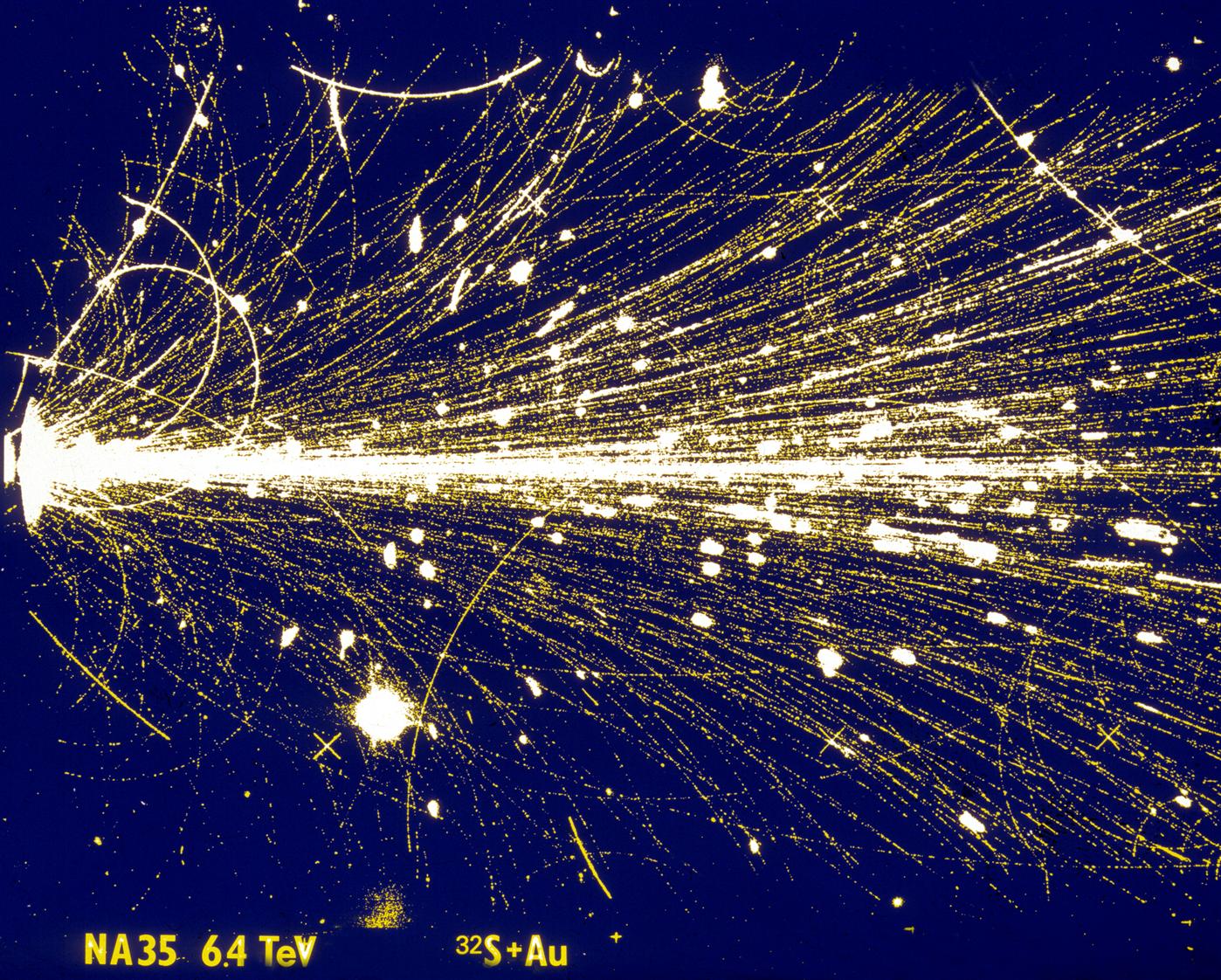}
    \captionsetup{font=footnotesize}
    \caption[$S+Au$ Collision at SPS]{$S+Au$ collision (fixed target) produced particles as they go through a streamer chamber, at SPS experiment NA35 (1991). Image taken from https://cds.cern.ch/record/39453 under CC-BY-4.0 license.}
    \label{fig:cern}
\end{figure}

In 2000, CERN released a press note indicating that there was strong evidence that a new state of matter (hinting at the QGP) was created at the SPS \cite{cernpr}:

\begin{quotation}
\setlength{\leftskip}{4cm} 
\fontsize{10}{12}\selectfont
    At a special seminar on 10 February, spokespersons from the experiments on CERN's Heavy Ion program presented compelling evidence for the existence of a new state of matter in which quarks, instead of being bound up into more complex particles such as protons and neutrons, are liberated to roam freely.
\end{quotation}

The Relativistic Heavy Ion Collider (RHIC) at BNL started operating in 2000. Soon after, a stronger statement was made in 2005, RHIC's press release \cite{bnlpr}:
\begin{quotation}
    \setlength{\leftskip}{4cm} 
\fontsize{10}{12}\selectfont
These summaries indicate that some of the observations at RHIC fit with the theoretical predictions for a quark-gluon plasma (QGP), the type of matter postulated to have existed just microseconds after the Big Bang. Indeed, many theorists have concluded that RHIC has already demonstrated the creation of quark-gluon plasma.
\end{quotation}

The results obtained by RHIC on the azimuthal momentum anisotropy of the
produced particles indicated an almost ideal hydrodynamic behavior, and particle production at high transverse momentum was strongly suppressed relative
to proton--proton collisions, indicating that the high momentum particles were losing energy when traveling through the medium\footnote{Both observables will be defined and discussed further in \cref{ch:heavy-ion-collisions} } ~\cite{BRAHMS:2004adc,PHOBOS:2004zne,STAR:2005gfr,PHENIX:2004vcz}. Both observations pointed at a strongly coupled liquid, contrary to the expectations of a weakly coupled gas of free quarks and gluons in the asymptotically free regime. The observation of this nearly perfect liquid was chosen by the American Institute of Physics as the top physics story of 2005~\cite{aiptop2005}.

Nowadays, ultrarelativistic heavy-ion collision experiments are performed at the
LHC at CERN, and at lower energies by HADES at GSI and NA61/SHINE at the SPS,
with CBM at FAIR to come. RHIC completed its final run in February
2026~\cite{bnlfinalrun2026}, but its data are still being analyzed.

\section{Open questions and outline}\label{sec:open-questions-outline}

Despite this progress, many open questions remain about the quark-gluon plasma, its formation, and its evolution.

One of the most important questions is how the transition between the hadron gas and the quark-gluon plasma occurs. At zero chemical potential, first-principles lattice QCD calculations (see \cref{subsubsec:lattice-formulation}) find a crossover~\cite{Aoki:2006we}, but a first-order transition line ending at a critical point is expected at higher chemical potentials. Whether this critical point exists and, if so, where it lies remains an open question.

A second issue is whether, if it exists, its signatures survive to the final-state particles. Experimentally, it is only possible to measure these final-state particles,  and, due to the quark-gluon plasma's quick expansion and short lifetime, it is not clear if the critical point can leave any imprints on the observables calculated with the final-state particles. It is also not clear how the charge diffusion -- responsible for the out-of-equilibrium charge transport -- acts on the fluid in the vicinity of the critical point and how it affects the cumulants of conserved charges.

The standard tool to study the experimental results and investigate these questions is simulation models, with relativistic dissipative hydrodynamics at its core. The construction of these models to describe the matter near the critical point is itself an open problem.

Thus, this thesis objective is to show the developments made in the numerical simulation codes to improve the description of the quark-gluon plasma near the critical point and at lower energies (where the critical point is expected). The model is then applied to several energies studied by the Beam Energy Scan to investigate the effects of the critical point and diffusion on the conserved charged cumulants. 

The remainder of this thesis is organized as follows.
\Cref{ch:qcd-phase-diagram} introduces the thermodynamics of strongly interacting
matter and the equations of state employed in
this work. \Cref{ch:heavy-ion-collisions} describes how the measurements at heavy-ion collision experiments are done and how to construct the observables from the final state particles. It also introduces the standard simulation model used to describe the quark-gluon plasma, and the 
\textsc{NuclearConfectionery} framework developed during this work to this end.  \Cref{ch:initial-conditions-pre-equilibrium} covers the initial-state and
pre-equilibrium models which are the first models used in the simulation chain. Then, we apply them to isobar collisions to
study how nuclear geometry and the duration of the pre-equilibrium stage affect
the initial-state observables. \Cref{ch:theory-relativistic-hydrodynamics}
presents relativistic viscous hydrodynamics theory and the different transport coefficient choices that can be made.

\Cref{ch:smoothed-particle-hydrodynamics} discusses the implementation of the relativistic hydrodynamic theory in a numerical code. It introduces the Smoothed Particle
Hydrodynamics (SPH) method and \ccake{}~2.0, the hydrodynamic module of the chain, which is built on top of it. The chapter also presents the code upgrades and its extensions implemented for the Beam Energy Scan as well as the
numerical validation and convergence tests used to validate \ccake{} 2.0. \Cref{ch:particlization-afterburner} describes the
particlization stage and the BQSSampler code algorithm and the hadronic
afterburner.

\Cref{ch:diffusion-fluctuations} applies the \textsc{NuclearConfectionery} framework  to central Au+Au
collisions at seven Beam Energy Scan energies, comparing scenarios with and
without a critical point and with and without baryon diffusion. It investigates the effects of the critical point and baryon diffusion on the fluid trajectories across the phase diagram, on the bulk observables, and on the conserved-charge
cumulants. \Cref{ch:conclusions} summarizes the results and discusses the conclusions.

\chapter{The QCD phase diagram}\label{ch:qcd-phase-diagram}

The idea that the QCD matter would go through a phase transition was present in the foundational papers of the field (\cref{fig:cabibbo-pd}). The discovery of quark-gluon plasma confirmed the predictions of this new phase of QCD matter that exists under extreme conditions. However, the full QCD phase diagram is still unknown.

Up to this point, phases of matter and transitions were mentioned but not properly defined. Therefore, to better understand the QGP formation, it is useful to go carefully through these definitions.

\section{Thermodynamical definitions}\label{sec:thermodynamical-definitions}

In a sense, the thermodynamic description of a system can be thought of as a
coarse graining of its microscopic interactions in equilibrium. The
thermodynamic functions can be derived from statistical mechanics, which contains
the microscopic description of the system, through the partition function $\mathcal{Z}$ (originally in German \textit{Zustandssumme} --- sum-over-states).

In the grand-canonical ensemble, where the system can exchange energy and
conserved charges with a reservoir\footnote{In a relativistic system, particle
number is not conserved, since particles can be created and annihilated. The grand-canonical ensemble, in which particles are exchanged with the reservoir, is therefore the appropriate
description.}, the partition function of a system with Hamiltonian $\mathcal{H}$ and
conserved charges $N_i$ is the sum over all states $n$~\cite{Kapusta:2006pm},
\begin{equation}
\mathcal{Z} = \sum_n e^{-\left(E_n - \sum_i \mu_i N_i^{(n)}\right)/T},
\end{equation}
where $E_n$ and $N_i^{(n)}$ are the energy and the conserved charges of the state
$n$, and $\mu_i$ are the corresponding chemical potentials. For a quantum system, the energy is promoted to the Hamiltonian operator
$\mathcal{\hat{H}}$, and $N_i$ is also promoted to  operator $\hat{N}_i$. Then, the sum over states becomes a trace:
$\mathcal{Z} = \mathrm{Tr}\;\exp[-(\hat{\mathcal{H}} - \mu_i\hat{N}_i)/T]$. From now on, the
sum over conserved charges is left implicit.

All thermodynamic relations can be obtained from $\mathcal{Z}$. We first define
the grand-canonical potential
\begin{equation}
    \Omega = - T \ln \mathcal{Z},
\end{equation}
from which follow 
\begin{equation}
\begin{aligned}
    P        &= - \frac{\partial \Omega }{\partial V} = -\frac{\Omega}{V}, \\
    n_i      &= -\frac{1}{V}\frac{\partial \Omega}{\partial \mu_i}
              = \frac{\partial P}{\partial \mu_i}, \\
    s        &= - \frac{1}{V}\frac{\partial \Omega}{\partial T}
              = \frac{\partial P}{\partial T}, \\
    \varepsilon &= -P + Ts + \mu_i n_i,
\end{aligned}
\label{eq:grand-canonical-relations}
\end{equation}
where the relation $P = -\Omega/V$ holds in the thermodynamic limit of large
volume. Higher derivatives with respect to the chemical potentials define the
susceptibilities,
\begin{equation}
  \chi^{\,i_1 i_2 \dots}_{\,n_1 n_2 \dots} =
  \frac{\partial^{\,n_1 + n_2 + \dots}\left(P/T^{4}\right)}
       {\partial\left(\mu_{i_1}/T\right)^{n_1}\,
        \partial\left(\mu_{i_2}/T\right)^{n_2} \cdots}
  \label{eq:susceptibilities}
\end{equation}
which measure the response of the system to a change in the chemical
potentials. The other second derivatives of the pressure generally quantify how the system responds to changes in its state.

First, we have the specific heat at fixed volume \cite{volodyanotes}\footnote{Here all second derivatives will be written for a single charge $n$ and a single chemical potential $\mu$ for simplicity; the generalization for $N$ charges can be found in Ref.~\cite{volodyanotes}.}
\begin{equation}
    c_{V} = T \left(\frac{\partial s}{\partial T}\right)_{n}
            =T\left[
  \frac{\partial^{2} P}{\partial T^{2}}
  - \frac{1}{T^2\chi_2}\left(\frac{\partial^{2} P}{\partial T\,\partial \mu}\right)^{2}
\right]
    \label{eq:specific-heat}
\end{equation}
which measures the entropy stored per unit of heating. The isothermal compressibility
\begin{equation}
    \kappa_{T} = -\frac{1}{V}\left(\frac{\partial V}{\partial P}\right)_{T,N}
               = \frac{1}{n^{2}}\left(\frac{\partial n}{\partial \mu}\right)_{T}
               = \frac{T^{2}\chi_{2}}{n^{2}},
    \label{eq:kappa-t}
\end{equation}
measures the mechanical response to compression. We can also define the speed of sound along an adiabat
\begin{equation}
    c_{s}^{2} =
    \left(\frac{\partial P}{\partial \varepsilon}\right)_{n/s} =
    \frac{n^{2}\,\partial_{T}^{2}P
        - 2\,s\,n\,\partial_{T}\partial_{\mu}P
        + s^{2}\,\partial_{\mu}^{2}P}
         {(\varepsilon + P)
          \left[\partial_{T}^{2}P\,\partial_{\mu}^{2}P
              - \left(\partial_{T}\partial_{\mu}P\right)^{2}\right]},
    \label{eq:cs2}
\end{equation}
which quantifies the velocity at which small perturbations propagate through the medium.
From $c_s^2$ we can also define the adiabatic compressibility
\begin{equation}
    \kappa_s = \frac{1}{(\varepsilon+P)c_s^2}.
\end{equation}

Therefore, a thermodynamic state of the system is
specified by a point in the space $(T,\mu_i)$. From the relations above, it is possible to see that by specifying
the pressure as a function of these variables $P(T,\mu_i)$ the thermodynamics of the
system is completely determined. This function can be identified as the equation of state (EoS) of the system. The equilibrium state requires $\Omega$ to be a minimum at a given $(T,\mu_i)$, and for the system to be thermodynamically and mechanically stable against small fluctuations, $\Omega$ needs to be a concave function of $T$ and $\mu_i$ or, equivalently, $P(T,\mu_i)$ needs to be convex. Thus, $\kappa_T \geq 0$, $c_V \geq 0$ and $c_s^2 > 0$ \cite{callen}.

\subsection{Transitions, crossovers and critical points}\label{subsec:transitions-crossovers-critical-points}
\begin{wrapfigure}{R}{0.43\textwidth}
    \centering
    \includegraphics[width=0.43\textwidth]{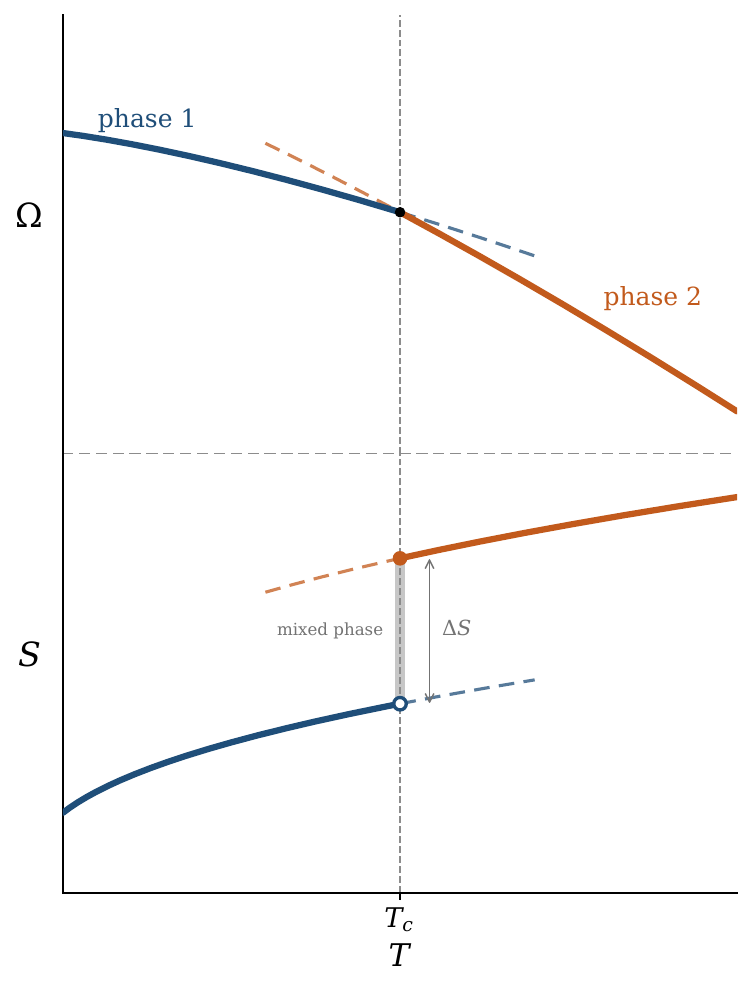}
    \captionsetup{font=footnotesize}
    \caption[Entropy discontinuity]{Illustration of a first-order phase transition minimizing the grand potential $\Omega$, and the discontinuity in $S$ for fixed particle number. The dashed lines represent the metastable branches, defined in the text. The shaded strip marks the mixed phase, where the entropy takes any value between the two branches; its extent $\Delta S$ fixes the latent heat. Adapted from \cite{eugenestanley}.}
    \label{fig:omega}
\end{wrapfigure}
Considering that the thermodynamics is specified by $P(T,\mu_i)$, the phases of the system can be defined as regions of the $(T,\mu_i)$ space where the pressure (or the grand potential) is an analytic function of these variables \cite{Goldenfeld:1992qy}. The different regions also have different thermodynamic properties, especially the response functions, which are given by the second derivatives of the pressure, such as the compressibility and the heat capacity.

If the first derivatives of the pressure are discontinuous across the boundary of
a region of analyticity, the boundary is a first-order phase transition; if they
are continuous but the second derivatives are not, it is a continuous (or
second-order) phase transition\footnote {This is the classical definition from Ehrenfest. There are more modern
classifications, see e.g.~\cite{Fisher:1967ttr,Jaeger:1998ehr}.}. Some examples of first-order phase transitions are water solidification and boiling, while for continuous transitions we have the ferromagnetic transition, where a material loses its magnetization when heated.

Phase transitions can be better understood by considering that the equilibrium state requires a minimum of the grand potential $\Omega$. The phase transition will occur exactly at the point where the global minimum of $\Omega$ switches from one phase to the other. This is illustrated for a first-order phase transition in \cref{fig:omega}, where it is possible to see the kink in $\Omega$ as well as the discontinuity caused by this in the entropy $S$ (its first derivative).

The discontinuity of the entropy is used to define the latent heat $L = T_c \Delta S$, which can be understood as follows: approaching the transition temperature $T_c$, an increase in entropy (or energy) causes an increase in temperature \footnote{It is more usual to consider that increasing the temperature  increases the energy; however, when doing an experiment it is not possible to control the temperature, only the energy transfered to the system.}
, but once $T_c$ is reached, the system enters a mixed phase, where both phases coexist, and the increase in entropy will not increase the temperature, but will rather be used to convert the system to the new phase. As an example, this is commonly observed when boiling water, where the temperature stays constant at the transition temperature until all of the water has turned into vapor.

The dashed continuation lines in \cref{fig:omega} represent the metastable branches of $\Omega$. Past $T_c$ each branch survives as a local minimum of $\Omega$, no longer the
global one. A system in such a state
is stable against small fluctuations but not against sufficiently large ones, which take it
over to the true minimum. If the state is such that even infinitesimal
fluctuations grow, it is actually unstable \cite{sethna}.

This distinction is useful for understanding the dynamics of the phase transition, in which domains of the ``new'' phase must appear inside the previous one. It is also what allows metastable states to exist: unless a domain is formed large enough to grow (rather than shrink) --- a process called nucleation --- the system stays in the local minimum.\footnote{Everyday water shows this,
as it can be superheated above its boiling point or supercooled below its freezing
point without changing phase. A water bottle left in the freezer can remain liquid even though its temperature is below freezing, and will solidify once disturbed.} If the system is on the unstable branch, there is no barrier: long-wavelength fluctuations grow on their own, and the system separates into interconnected domains of the two phases \cite{sethna,kbinder}. This is known as spinodal decomposition.

 \begin{figure}[h!]
    \centering
    \includegraphics[width=0.8\textwidth]{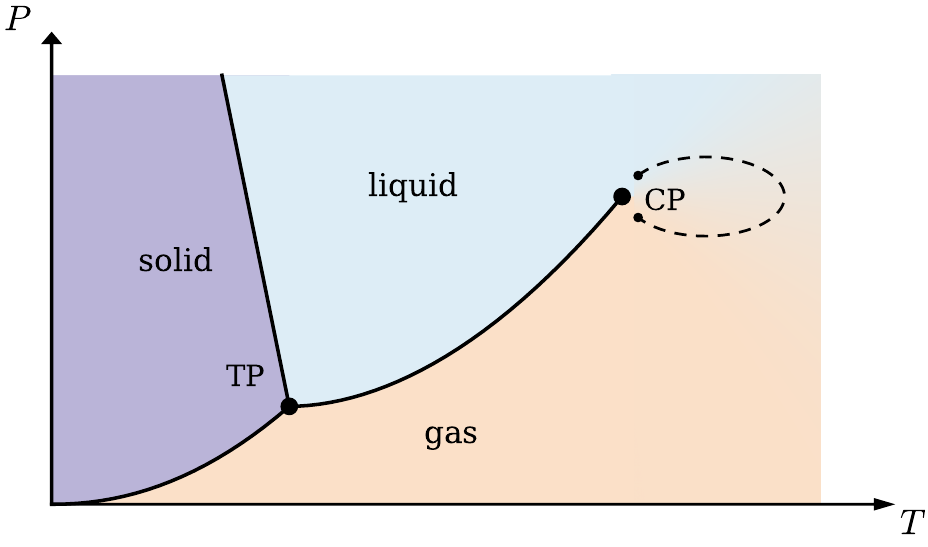}
    \captionsetup{font=footnotesize}
    \caption[Water phase diagram sketch]{Simplified water phase diagram sketch. The figure shows the transition lines, the triple point (TP) -- where all the phases coexist -- and the critical point in the liquid-gas phase transition line. The figure illustrates a path between gas and liquid where no phase transition occurs, only a crossover. Adapted from \cite{Goldenfeld:1992qy}.}
    \label{fig:wpd}
 \end{figure}

In addition, different phases can be distinguished by an order parameter, a quantity defined so
that it vanishes in one phase and not in the other \cite{Landau:1980mil}. The order parameter can be
exactly zero only if a symmetry of the Hamiltonian forbids any other value, and
it acquires a non-zero value in the phase where this symmetry is spontaneously
broken. In first-order phase transitions, the order parameter
changes discontinuously between the two phases, while at a continuous transition it
goes to zero continuously as the boundary is approached.

The existence of such a symmetry constrains the phase diagram itself. If the symmetry
is unbroken in one phase and spontaneously broken in the other, no path can connect
them without crossing a transition, and the boundary between them is a line of either
first-order or second-order transitions, which continues until it meets another
boundary. If no exact symmetry is available, a first-order line can end at
some point instead. This endpoint is called the critical point (CP), or critical end-point (CEP), of the
system.

Moving along the first-order line towards the CP, the differences between the two
phases progressively disappear; exactly at the critical point the first derivatives of
the pressure become continuous while the second derivatives, such as the susceptibilities
$\chi$, diverge, so that the transition there is continuous.
Beyond the critical point
the two phases are no longer distinguishable and can be continuously connected, and the transition is a
crossover. There, the thermodynamic quantities vary over a narrow range of temperature,
but no boundary is crossed, no unique transition temperature can be defined, and the
pressure remains analytic with continuous derivatives.

This is illustrated in
\cref{fig:wpd} for the case of water, where a path can be taken around the critical
point connecting a vapor state to a liquid state without ever crossing a boundary. The
solid-liquid and solid-gas lines, on the other hand, cannot terminate in this way, and
continue until they meet another boundary. This happens because the ice crystal breaks translational and
rotational symmetries that are present in the other two phases, whereas water and vapor differ
only in density.

\subsection{Ising model}\label{subsec:ising-model}
Critical phenomena and criticality have been extensively studied by physicists. One of the simplest (and most important) examples for understanding it is the Ising model for a ferromagnet \cite{Ising:1925em}.

The model starts by discretizing the spin states in a lattice with $d$ dimensions and $N$ sites. Each site $i$ is assigned $s_i = \pm 1$ to represent spin up and down, respectively.
The Hamiltonian of a configuration $\{s_i\}$ of this system is given by
\begin{equation}
    \mathcal{H}_{\{s_i\}} = -J \sum_{\langle ij \rangle} s_i s_j - H \sum_i s_i,
    \label{eq:isingham}
\end{equation}
where the first sum is taken over neighboring sites, $J > 0$ is the coupling between sites, and $H$ is the external field. 
The partition function in the canonical ensemble is given by the sum over all $2^N$ states
\begin{equation}
\mathcal{Z}(T,H) = \sum_{\mathrm{states}} e^{-\mathcal{H}_{\{s_i\}}/T},
\label{eq:ising-partition}
\end{equation}
and the Helmholtz free energy \footnote{Since for this problem the number of particles is fixed, the canonical ensemble is the natural choice. In this ensemble, the relevant potential is the Helmholtz free energy. } is 
\begin{equation}
    F(T,H) = - T \ln  \mathcal{Z}(T,H).
\end{equation}
From the first derivative, we can define the magnetization
\begin{equation}
        M  = - \frac{\partial F}{\partial H}
           = \frac{\sum_{\mathrm{states}} \left(\sum_i s_i\right) e^{-\mathcal{H}_{\{s_i\}}/T}}
                  {\sum_{\mathrm{states}} e^{-\mathcal{H}_{\{s_i\}}/T}}
           = \left\langle \sum_i s_i \right\rangle
\end{equation}
and the magnetization per site $m = M/N = \langle s_i \rangle$.

From the second derivatives, we have the magnetic susceptibility and the specific heat
\begin{align}
    \chi &= - \frac{\partial^2 F}{ \partial H^2} ,\\
    C_H &= -T \frac{\partial^2 F}{ \partial T^2} .
\end{align}
For a vanishing external field ($H=0$), at very high temperatures, entropy dominates and the average spin vanishes, so that the system is in a paramagnetic phase
\begin{equation}
    m = 0
\end{equation}
for $T > T_c$, where $T_c$ is the transition temperature. If $T < T_c$, the system minimizes the free-energy by aligning the spins, and will have 
\begin{equation}
    m \neq 0,
\end{equation}
and thus, it will show spontaneous magnetization and be in a ferromagnetic phase. Therefore, the magnetization per site $m$ can be regarded as the order parameter for this kind of phase transition. 
In the same $H=0$ regime, the Hamiltonian in \cref{eq:isingham} has only the $s_i s_j$ term. Thus, flipping the sign of all spins leaves each of these products unchanged. Therefore, the Hamiltonian has the symmetry
\begin{equation}
    \mathcal{H} [ \{ s_i\} ] = \mathcal{H} [\{-s_i\}].
\end{equation}

The magnetization, in the infinite lattice regime, follows
\begin{equation}
    m = \lim_{H \to 0^{\pm}}\lim_{N \to \infty } \langle s_i \rangle \neq 0,
\end{equation}
and thus does not obey the Hamiltonian symmetry. Therefore, the symmetry is spontaneously broken in the ferromagnetic phase. It is important to notice that the order of the limits matters for the definition of the order parameter: at finite $N$ both ordered states contribute equally to the sum and $\langle s_i \rangle = 0$ at every temperature, but if $N \to \infty$ is taken first, it allows an infinitesimal field to select one of them. As the system moves closer to $T_c$, $m\rightarrow 0$, being zero exactly at $T_c$, characterizing ($T= T_c$, $H=0$) as the critical point. Along $H=0$ the
magnetization vanishes continuously as $T_c$ is approached, so the transition there
is second order, where the susceptibility $\chi$ diverges.

 \begin{figure}[h!]
    \centering
    \includegraphics[width=1\textwidth]{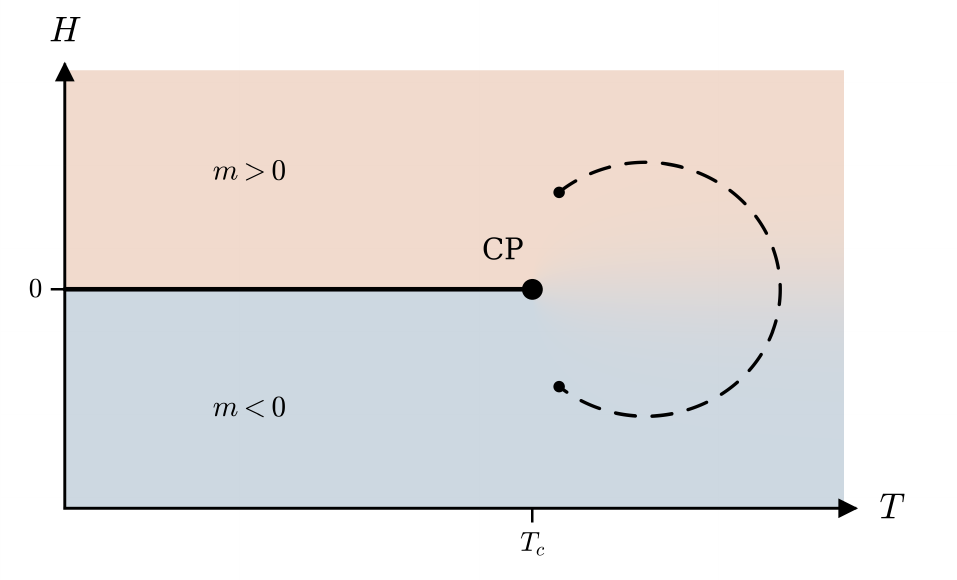}
    \captionsetup{font=footnotesize}
    \caption[Ising model phase diagram]{Phase diagram of the Ising model in the $(T,H)$ plane.
    The first-order line lies at $H=0$ and terminates at the critical point (CP), where $T = T_c$.
    Crossing it below $T_c$ flips the magnetization discontinuously between the two ordered states,
    while above $T_c$ the magnetization passes through zero continuously and no boundary remains.
    The dashed path illustrates that a state with $m>0$ can be connected to one with $m<0$ without
    ever crossing a transition.}
    \label{fig:isingpd}
 \end{figure}
 
When the external field is not zero, the Hamiltonian symmetry ceases to exist, and thus, the symmetry is explicitly broken. For a given temperature below $T_c$, the ferromagnetic phase has $m = \pm m_0$, so a small field $H$ that starts negative and becomes positive, crossing the $H=0$ line, will cause a jump in the order parameter of $\Delta m = 2m_0$, characterizing a first-order phase transition. As $T\rightarrow T_c$, the difference decreases, and it is exactly zero at the critical point. Above that temperature, moving $H$ from negative to positive will smoothly change the magnetization sign, characterizing a crossover. The phase diagram of the Ising model is illustrated in \cref{fig:isingpd}.

\subsubsection{Mean-field approximation}\label{subsubsec:mean-field-approximation}

Up to this point, the discussion was qualitative, but no solution for the Ising model was presented. The original Ising paper solved the model for $d=1$ and found no transition at finite temperature, concluding incorrectly that the same would hold in higher dimensions~\cite{Ising:1925em}. Later, Onsager solved it for $d=2$ at $H=0$ and found that the model in fact presents a phase transition~\cite{Onsager:1943jn}, proving that a transition can emerge from a microscopic Hamiltonian with only short-range interactions. For $d=3$, there is no analytical solution, and the critical behavior is obtained from numerical methods such as Monte Carlo simulations~\cite{Pelissetto:2000ek,Binney:1992vn}. However, it is possible to obtain an approximate solution for any dimension using a mean-field model \cite{Weiss:1907mfh,Bragg:1934eta}.

It is possible to rewrite the Ising model Hamiltonian \labelcref{eq:isingham} as
\begin{equation}
      \mathcal{H}_{\{s_i\}} = -J \sum_{\langle ij \rangle} s_i s_j - H \sum_i s_i = - \sum_i s_i \left(H+J\sum_{j \in n(i)} s_j\right) =  - \sum_i s_i H^{\mathrm{eff}}_i,
\end{equation}
where $n(i)$ denotes the nearest neighbors of the site $i$, with the interpretation that each site is interacting with an effective field $H^{\mathrm{eff}}_i$ caused by the external field and the other sites.\footnote{Written in this way each bond is counted twice, so the last expression is not the total energy of the configuration. It is used only to identify the field acting on a single spin, which is what determines $\langle s_i \rangle$.} Then we rewrite the effective field as
\begin{equation}
    H^{\mathrm{eff}}_i = H + J\sum_{j \in n(i)} \langle s_j \rangle + J\sum_{j \in n(i)} ( s_j -\langle s_j \rangle ).
\end{equation}

In this equation, the second term is precisely the mean field caused by the spin sites, and the third term is the deviation from that mean. Thus, the mean-field approximation is obtained by discarding the fluctuations
\begin{equation}
     H^{\mathrm{eff}} =  H + J\sum_{j \in n(i)} \langle s_j \rangle   = H + zJm,
\end{equation}
where we performed the neighbor sum using $m = \langle s_j \rangle $ and defined the coordination number $z$, the number of nearest neighbors of each site, equal to $2d$ on a hypercubic lattice. In the approximation, the effective field is the same at every site, the spins become independent, and the partition function factorizes,
\begin{equation}
    \mathcal{H} = -  H^{\mathrm{eff}} \sum_i s_i \rightarrow \mathcal{Z} = \left(2\cosh{\left(\frac{  H^{\mathrm{eff}}}{T}\right)}\right)^N ,
\end{equation}
which gives the per-site magnetization equation
\begin{equation}
    m = \tanh \left(\frac{H^{\mathrm{eff}}}{T}\right) = \tanh \left(\frac{H+zJm}{T}\right).
    \label{eq:selfconsistency}
\end{equation}

In the limit where $H=0$, the magnetization per site equation becomes
\begin{equation}
    m = \tanh \left(\frac{zJm}{T}\right),
    \label{eq:magmean}
\end{equation}
which can be solved graphically \cite{Goldenfeld:1992qy}. For $T>zJ$, it has only the $m=0$ solution, while for $T<zJ$, it has two extra $\pm m(T)$ solutions. Thus, we identify the critical temperature
\begin{equation}
    T_c = zJ.
\end{equation}

Taking the inverse hyperbolic
tangent of \cref{eq:selfconsistency} gives
\begin{equation}
    \frac{H}{T} = \operatorname{arctanh}(m) - \tau m,
    \qquad \tau \equiv \frac{T_c}{T}.
    \label{eq:mf-eos-exact}
\end{equation}
For
small $m$, it is possible to expand this equation
\begin{equation}
    \frac{H}{T} = m\,(1-\tau) + \frac{m^{3}}{3} + \frac{m^{5}}{5} + \dots
    \label{eq:mf-eos-expanded}
\end{equation}
For $H = 0$ and $T \to T_c^{-}$, the non-trivial solution gives the spontaneous magnetization
near the transition,
\begin{equation}
    m \simeq \sqrt{3}\left(1 - \frac{T}{T_c}\right)^{1/2}.
    \label{eq:mf-beta}
\end{equation}
Exactly at the critical temperature, $\tau = 1$, the linear term vanishes and we find for the critical isotherm
\begin{equation}
    \frac{H}{T_c} \approx \frac{m^{3}}{3}.
    \label{eq:mf-delta}
\end{equation}

It is also possible to differentiate \cref{eq:mf-eos-expanded} with respect to $H$, which gives the susceptibility
\begin{equation}
    \chi = N\frac{\partial m}{\partial H} = \frac{N}{T\left[(1-\tau) + m^2\right]}.
\end{equation}
Substituting the solutions found for $m$, we find above the transition, where $m=0$,
\begin{equation}
    \chi = \frac{N}{T(1-\tau)} = N\,(T -T_c)^{-1},
    \qquad T > T_c,
\end{equation}
and below, where $m^2 = 3(\tau-1)$,
\begin{equation}
    \chi = \frac{N}{2\,(T_c - T)} = \frac{N}{2} (T_c -T)^{-1},
    \qquad T < T_c.
\end{equation}
The susceptibility therefore diverges on both sides of the transition with the same power, the
amplitude below $T_c$ being half of the one above.
It is also possible to show that the heat capacity has a discontinuity at the critical point in the mean-field model \cite{pathria}.

\subsection{Critical exponents and universality}\label{subsec:critical-exponents-universality}

From the equations above, it is possible to notice that various quantities either vanish or diverge following power laws. The exponents of these power laws are called critical exponents, and provide a way of characterizing the behavior of the system near the critical point. By defining the order parameter $m$ for the system and the corresponding ordering field $H$ (in analogy with the Ising model), we first define the reduced temperature 
\begin{equation}
    t = \frac{T-T_c}{T_c}
\end{equation}
which is negative below $T_c$ and positive above it. Then
\begin{align}
    m   &\sim (-t)^{\beta},      &  &H \to 0, \quad t < 0, \label{eq:exp-beta}\\
    \chi &\sim t^{-\gamma},      &  &H \to 0, \quad t > 0, \label{eq:exp-gamma}\\
    \chi &\sim (-t)^{-\gamma'},  &  &H \to 0, \quad t < 0, \label{eq:exp-gammap}\\
    m   &\sim H^{1/\delta},      &  &H \to 0, \quad t = 0, \label{eq:exp-delta}\\
    c_H &\sim t^{-\alpha},       &  &H \to 0, \quad t > 0, \label{eq:exp-alpha}\\
    c_H &\sim (-t)^{-\alpha'},   &  &H \to 0, \quad t < 0, \label{eq:critical-exp1}
\end{align}
where all the relations hold in the limit $t \to 0$ and $c_H$ is the heat capacity at constant $H$. Thus, the  mean-field model Ising has critical exponents
\begin{equation}
    \beta = \frac{1}{2}, \qquad \gamma =\gamma'=1 ,\qquad \delta = 3, \qquad \alpha=\alpha'=0.  
\end{equation}

\subsubsection{Correlation length}\label{subsubsec:correlation-length}

The quantities considered so far are averages over the whole system, and say nothing
about how different regions of it are related. To describe this, it is useful to allow
the external field to vary from site to site, replacing $H \sum_i s_i$ by
$\sum_i H_i s_i$ in \cref{eq:isingham}. The two-point correlation function is then defined as
\begin{equation}
    G(\vec{r}_i,\vec{r}_j) = \langle s_i\,s_j \rangle
                             - \langle s_i \rangle \langle s_j \rangle ,
\end{equation}
or in terms of the partition function \cite{Goldenfeld:1992qy}
\begin{equation}
    G(\vec{r}_i,\vec{r}_j) = \frac{T^2}{\mathcal{Z}} \frac{\partial^2 \mathcal{Z}}{\partial H_i \partial H_j} - \frac{T^2}{\mathcal{Z}^2} \frac{\partial \mathcal{Z}}{\partial H_i }\frac{\partial \mathcal{Z}}{\partial H_j } = T^2 \frac{\partial^2 \ln \mathcal{Z}}{\partial H_i \partial H_j},
\end{equation}
where the uniform limit $H_i \to H$ is taken at the end. This is a general expression for any ordering field $H$ conjugate to
the order parameter. For a translationally invariant system, the correlation function depends only on the difference $G = G(\vec{r}_i-\vec{r}_j)$.

Using the $G = G(\vec{r}_i-\vec{r}_j)$ definition in terms of the derivatives, it is possible to express the susceptibility generically as~\cite{kardar}
\begin{equation}
    \chi = \frac{V}{T} \int \diff^3 r\; G(\vec{r}). 
    \label{eq:sucg}
\end{equation}
If the system is also isotropic, $G$ depends only on the distance $r = |\vec{r}|$,
and at large separations it decays exponentially~\cite{Goldenfeld:1992qy},
\begin{equation}
    G(r) \sim \frac{e^{-r/\xi}}{r^{\,d-2}},
    \qquad r \gg \xi.
    \label{eq:correlation-critical}
\end{equation}
where $\xi$ is the correlation length. This length measures the
range over which a fluctuation at one point of the system affects another:
$G(r)$ is significant for $r < \xi$ and becomes negligible for $r \gg \xi$.

Substituting \cref{eq:correlation-critical} in \cref{eq:sucg}, for $d=3$, we find
\begin{equation}
    \chi \sim \frac{V}{T} \xi^{2},
\end{equation}
and since $\chi$ diverges at the critical point, $\xi$ must also diverge there. In fact, the divergence of the susceptibilities is caused by the divergence of the correlation length. From that, it is possible to define two other critical exponents, for the correlation
length and for the two-point correlation function,
\begin{align}
    \xi    &\sim |t|^{-\nu},                 &  &H \to 0, \label{eq:exp-nu}\\
    G(r)   &\sim \frac{1}{r^{\,d-2+\eta}},   &  &H \to 0, \quad t = 0,     \label{eq:critical-exp2}
\end{align}
where the second relation holds at the critical point: since $\xi \rightarrow \infty$, the exponential behavior in \cref{eq:correlation-critical} is lost, and the correlation function becomes a pure power law.

\begin{figure}[h!]
    \centering
    \includegraphics[width=0.9\linewidth]{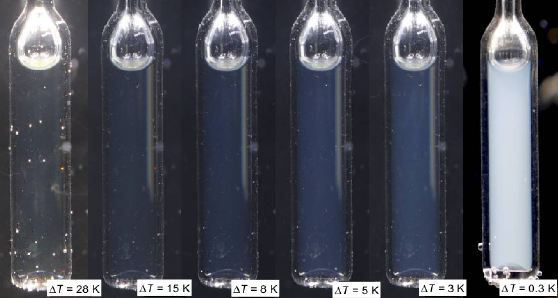}
    \captionsetup{font=footnotesize}
    \caption[Critical opalescence]{Critical opalescence observed cooling an MBBA--isooctane mixture. Here, $\Delta T =  T - T_c$ where $T_c$ is the critical temperature. Image taken from \cite{critical_op}.}
    \label{fig:critical-opalescence}
\end{figure}

One way to probe the correlation length for some substances is through light scattering. As $\xi$ approaches
the wavelength of visible light, fluctuations of that order cause the light to scatter, turning the sample opaque. This is called critical opalescence and can be observed in \cref{fig:critical-opalescence} as the temperature approaches the critical temperature in an MBBA-isooctane mixture.

\subsubsection{Universality}\label{subsubsec:universality}

The divergence of the correlation length is regarded by some as one of the most important features of the critical point \cite{pathria}:  as the system gets closer to the critical point from the first-order transition line, $\xi$ increases and diverges exactly at the CP.

Therefore, at the critical point, the entire system is correlated: a fluctuation in one
point affects the whole system, and as shown by critical opalescence, the correlations
can reach macroscopic scales. Since $\xi$ becomes much larger than any microscopic scale, such as the lattice spacing or the range of the interaction, it is the only relevant length left in the problem. Thus, the microscopic differences between systems are smeared out by the long-range fluctuations, leading to a universal behavior of the critical phenomena, which is known as universality.

The dynamics of the system in the vicinity of the critical point is then not controlled by the system composition, but rather the relevant quantities will follow the power laws defined in \crefrange{eq:exp-beta}{eq:critical-exp1} and \labelcref{eq:exp-nu}--\labelcref{eq:critical-exp2} --- known as scaling --- with exponents fixed by their universality class. The critical exponents of some universality classes are listed in \cref{tab:exponents}.

\begin{table}[htbp]
    \centering

    \captionsetup{font=footnotesize}
    \caption[Critical exponents]{Critical exponents for the mean-field
    approximation and for the Ising universality class in two and three
    dimensions. Adapted from \cite{Goldenfeld:1992qy}, with more recent values from Ising 3D simulations from \cite{Pelissetto:2000ek}.}
    \label{tab:exponents}
    \begin{tabular*}{\textwidth}{@{\extracolsep{\fill}}lccc@{}}
        \hline\hline
        & Mean-field Ising & Ising $d=2$ & Ising $d=3$ \\
        \hline
        $\alpha = \alpha'$  & $0$ (disc)        & $0$ (log)   & $0.110$ \\
        $\beta$             & $1/2$      & $1/8$       & $0.326$ \\
        $\gamma = \gamma'$  & $1$        & $7/4$       & $1.237$ \\
        $\delta$            & $3$        & $15$        & $4.790$ \\
        $\nu$               & $1/2$      & $1$         & $0.630$ \\
        $\eta$              & $0$        & $1/4$       & $0.036$ \\
        \hline\hline
    \end{tabular*}
\end{table}

 The universality class arises only from properties such as the dimension of the system and the symmetry of the order parameter~\cite{Goldenfeld:1992qy,Binney:1992vn,LeBellac:1991cq}, and the universality near critical points allows us to apply the same ideas developed for a ferromagnet to other systems, including QCD matter, which is expected to have a critical point belonging to the $3d$-Ising universality class \cite{Halasz:1998qr,Stephanov:1998dy}.
\newpage
\section{Approaches to QCD thermodynamics}\label{sec:approaches-qcd-thermodynamics}

The quark--gluon plasma is described by the QCD Lagrangian 
\begin{align}
  \mathcal{L}_{\mathrm{QCD}}
  &= \sum_{f}\bar{\psi}_{f}\left(i\gamma^{\mu}D_{\mu}-m_{f}\right)\psi_{f}
     -\tfrac{1}{4}G^{a}_{\mu\nu}G^{a\,\mu\nu},
\end{align}
where the sum runs over the quark flavors $f$, $\gamma^{\mu}$ are the Dirac
matrices, $\psi_{f}$ are the quark fields, and $m_{f}$ the quark masses. The covariant derivative is
\begin{equation}
    D_{\mu} = \partial_{\mu}-i g_{s}T^{a}A^{a}_{\mu},
    \label{eq:covariant-gauge}
\end{equation}
with $[T^{a},T^{b}]=if^{abc}T^{c}$, $a=1,\dots,8$, where $A^{a}_{\mu}$ are the
gauge fields (gluons) and $g_{s}$ the strong coupling. The $f^{abc}$ are the structure
constants of $SU(3)$ and $T^{a}=\lambda^{a}/2$, where $\lambda^{a}$ are the
Gell-Mann matrices. The gluon field strength tensor is
\begin{equation}
  G^{a}_{\mu\nu} = \partial_{\mu}A^{a}_{\nu}-\partial_{\nu}A^{a}_{\mu}
     + g_{s}f^{abc}A^{b}_{\mu}A^{c}_{\nu}.
\end{equation}

Generically, the transition amplitude from a state $q_{i}$ to a state $q_{f}$ in a
time $t$ can be written in the path integral formalism as the integral over all possible paths \cite{peskin}, 
\begin{equation}
    \langle q_{f} | e^{-i\hat{\mathcal{H}}t} | q_{i} \rangle
    = \int_{q(0)=q_{i}}^{q(t)=q_{f}} \mathcal{D}q \;\, e^{\,i S[q]},
    \label{eq:amplitude}
\end{equation}
where $\mathcal{D}q$ is the measure over all paths with fixed endpoints
$q(0)=q_{i}$ and $q(t)=q_{f}$, each contributing a phase determined by its
classical action
\begin{equation}
        S = \int_{0}^{t} \diff t'\, \int \diff^3 x\; \mathcal{L}.
\end{equation}

The connection to thermodynamics is obtained by noticing the similarity between the time evolution operator $e^{-i\hat{\mathcal{H}}t}$ and the Boltzmann factor $e^{-\mathcal{H}\beta}$ in the (canonical) partition function \cref{eq:ising-partition}, where $\beta = \frac{1}{T}$ \cite{Kapusta:2006pm}. By performing a Wick rotation in \cref{eq:amplitude}
\begin{equation}
    t \to -i\tau, \qquad \tau \in [0,\, \beta ],
\end{equation}
it is possible to write the partition function for quark-gluon configurations $A^{a}_{\mu}, \bar{\psi}_{f}, \psi_{f}$
\begin{equation}
    \mathcal{Z} = \int \mathcal{D}A^{a}_{\mu}\,
    \mathcal{D}\bar{\psi}_{f}\,\mathcal{D}\psi_{f}\;\;
    e^{-S_{E}},
    \label{eq:euclidean-z}
\end{equation}
where $S_E$ is the Euclidean action
\begin{equation}
    S_{E} = \int_{0}^{\beta}\!\!\diff \tau \int \diff^{3} x \left[
      \sum_{f}\bar{\psi}_{f}\left(\gamma_{\mu}D_{\mu} + m_{f}\right)\psi_{f}
      + \tfrac{1}{4}G^{a}_{\mu\nu}G^{a}_{\mu\nu}
    \right],
    \label{eq:euclidean-action}
\end{equation}
obtained from $\mathcal{L}_{\mathrm{QCD}}$ under the same rotation
\begin{equation}
   \partial_t \to -i \partial_\tau, \qquad A_0 \to i A_4,
\end{equation}
where $\gamma_\mu$ are the Euclidean gamma matrices, related to the Dirac ones by
\begin{equation}
    \gamma_4 = \gamma^0, \qquad \gamma_j = -i\gamma^j,
    \label{eq:euclidean-gammas}
\end{equation}
and the gluon and quark fields must obey, respectively, periodic and antiperiodic boundary conditions
\begin{equation}
    A^a_\mu(x,\tau+\beta) = A^a_\mu(x,\tau), \; \qquad \,   \psi(x,\tau+\beta) = -\psi(x,\tau).
\end{equation}

The generalization to the
grand-canonical ensemble follows by replacing
$\hat{\mathcal{H}} \to \hat{\mathcal{H}} - \mu_{f}\hat{N}_{f}$ in the Boltzmann
factor, where $\hat{N}_{f} = \int \diff^{3} x\,\bar{\psi}_{f}\gamma^{0}\psi_{f}$ is the
conserved number operator of flavor $f$ and $\mu_f$ its chemical potential. Then, the thermodynamical quantities will follow from relations in \cref{eq:grand-canonical-relations}, and thus, the objective is to determine the QCD partition function and, consequently, the pressure $P(T,\mu)$ which defines the equation of state. The flavor chemical potentials can be written in terms of the ones of the conserved charges, $\mu_f = B_f\,\mu_B + S_f\,\mu_S + Q_f\,\mu_Q$, of which the standard and most important is the baryon chemical potential $\mu_B$. However, more importance has been given to the $S$ and $Q$ charges recently, and the equations of state are being generalized to include all conserved charges. Such equations of state are commonly called $4D$.

\subsection{Symmetries and order parameter}\label{subsec:symmetries-order-parameter}

In the limit of massless quarks, the QCD Lagrangian is invariant under rotations in the flavor space. The transformations on the fermionic fields \cite{Koch:1997ei}
\begin{align}
    \Lambda_V: \qquad \psi &\rightarrow e^{-i\frac{\tau}{2} \Theta} \psi \\
    \Lambda_A: \qquad \psi &\rightarrow e^{-i\gamma_5 \frac{\tau}{2} \Theta} \psi ,
\end{align}
 -- where $\tau$ are the Pauli matrices in flavor space, $\Theta$ the rotation angle and $\gamma_5 = i \gamma^0\; \gamma^1 \;\gamma^2 \;\gamma^3$ -- will transform the fermion Lagrangian as
 \begin{equation}
     \Lambda_V,  \Lambda_A: \qquad \bar{\psi} \gamma^\mu D_\mu \psi \rightarrow  \bar{\psi} \gamma^\mu D_\mu \psi.
 \end{equation}
 This is known as the chiral symmetry, which the QCD Lagrangian possesses at zero masses. 

In the QCD vacuum, the flavor rotations transform hadrons into one another. To keep the chiral symmetry, the masses of rotated hadrons should be the same, which is clearly not the case. Therefore, the QCD chiral symmetry is spontaneously broken by its vacuum, and a phase transition between the chiral symmetric state and the one with broken symmetry is expected.

The order parameter for this transition can be chosen as the quark chiral condensate 
\begin{equation}
    \langle \bar{\psi} \psi \rangle = \langle 0 | \bar{\psi}_L \psi_R + \bar{\psi}_R \psi_L| 0  \rangle \neq 0 ,
\end{equation}
in the vacuum, and zero when the chiral symmetry is restored. Here, $\psi_{L,R} = P_{L,R}\,\psi$, with $P_{L,R} = \tfrac{1}{2}(1 \mp \gamma_5)$,
are the left- and right-handed components of the quark field. If the quarks have masses, the symmetry is then explicitly broken by the $\bar{\psi} m \psi$ term on the Lagrangian, analogously to the way the $H$ field breaks the symmetry in the Ising model. Since the $u,d$ quark masses are really small, the chiral symmetry is considered approximate.

Besides the chiral phase transition, another transition between the confined and
deconfined states is also expected, not necessarily coinciding with the chiral
restoration. To analyze it, we define the Polyakov loop~\cite{Polyakov:1978vu}, which in Euclidean space
can be written as~\cite{Fukushima:2010bq}
\begin{equation}
    L(\vec{x}) = \frac{1}{N_c}\,\mathrm{Tr}\;\mathcal{P}\;
    e^{\,i g_s \int^\beta_0 dx_4 \; A_4(\vec{x},x_4)},
    \label{eq:polyakov}
\end{equation}
where $\mathcal{P}$ denotes the path ordered product.

It is possible to
show~\cite{McLerran:1981pb,Gattringer:2010zz} that
\begin{equation}
    |\langle L \rangle| \sim e^{-\beta F_q},
\end{equation}
where $F_q$ is the free energy of a single color charge. In the pure-gauge theory, in the confined state
$F_q \to \infty$, while it has a finite value in the deconfined one, so that
\begin{align}
    |\langle L \rangle| &= 0 \qquad \mathrm{Confined\ phase,} \\
    |\langle L \rangle| &\neq 0 \qquad \mathrm{Deconfined\ phase.}
\end{align}
Thus, $|\langle L \rangle|$ can be used as an order parameter for the
confinement--deconfinement transition, and is related to the spontaneous breaking
of the center symmetry of $SU(3)$ in the deconfined phase~\cite{Fukushima:2010bq}.
Again, this symmetry is not exact, being explicitly broken by the quark action.

\subsection{Lattice and perturbative QCD }\label{subsec:lattice-perturbative-qcd}

The simplest way of evaluating \cref{eq:euclidean-z} is to do perturbative theory, like in other quantum field theories. As discussed in
\cref{subsec:quarks-gluons}, the coupling is large for longer distances (low momentum) and small for shorter distances (high momentum). At one
loop, the expression for $\alpha_s = g^2_s/4\pi$ for a momentum scale $Q$ is given by \cite{peskin}
\begin{equation}
    \alpha_s(Q^{2}) =
    \frac{12\pi}{(11N_c -2 N_f)\ln\left(Q^2/\Lambda^2_{\mathrm{QCD}}\right)},
    \label{eq:running}
\end{equation}
where $N_c$ is the number of colors, $N_f$ the number of flavors and $\Lambda_{\mathrm{QCD}} \sim 200 \;\mathrm{MeV}$ \cite{
Muller:1994rb} . Therefore, it seems reasonable that perturbative quantum chromodynamics (pQCD) should work at very high temperatures where $g_s \ll 1$.

Indeed, it is possible to write a regular perturbation theory, truncating at some desired order of $g_s$.  At zero order, the result is the equation of state $P(T,\mu)$ for a non-interacting gas of quarks and gluons, and the thermodynamic properties are obtained analytically \cite{Kapusta:2006pm}. However, a naive expansion in the coupling constant for higher orders faces infrared divergences,
coming from the gluon fields at finite $T$. 

Thus, the problem is separated by thermal fluctuation scales: the hard scale with momenta $Q \sim T$, the soft $Q \sim g_s T$, and the ultra-soft $ Q \sim  g_s^2 T$ \cite{Haque:2024gva}. In the hard scales, the contributions of order $g^{2n}$ are generated by the $n$-loop diagrams and are purely perturbative. On the other hand, in the soft scale, several different numbers of loops contribute in the same order, and an infinite number of diagrams need to be resummed to cancel the infrared divergences, which is usually done by the  hard thermal loop (HTL)
approximation~\cite{Braaten:1989mz}. Finally, the ultra-soft scale cannot be treated perturbatively, and will always be infrared divergent -- known as the Linde problem~\cite{Linde:1980ts}.

Besides that, for the coupling constant to be small, $T \gg \Lambda_{\mathrm{QCD}} \sim 200 $ MeV is required, which is not always true for the quark-gluon plasma, and the separation of scales is lost\footnote{The chemical potentials enter in the expansion analytically, so that the treatment
above holds at finite $\mu_B$ as well, and perturbation theory remains applicable
in the limit of high densities and low temperatures \cite{Kurkela:2009gj}.}. Therefore, a non-perturbative approach is needed.

\subsubsection{Lattice formulation}\label{subsubsec:lattice-formulation}

To study QCD in the non-perturbative regime, the main tool is lattice quantum
chromodynamics (lQCD). The first step towards the lattice description is to
discretize Euclidean spacetime into a $d=4$ hypercubic lattice. The spacing
between neighboring sites is $a$, so the total extent is $\beta = a N_\tau$ in
the temporal direction and $L = a N_\sigma$ in each spatial direction, giving
$N_\tau N_\sigma^3$ sites in total. $N_\tau$ follows directly from the
temperature, $T = 1/(a N_\tau)$, while $N_\sigma$ is chosen to ensure $L \gg 1/T$. The observables can then be calculated in the limit $a \to 0 $, $N\to \infty$.

The next step is to discretize the action on the lattice. For the gluon action, we first note that the covariant
derivative in \cref{eq:covariant-gauge} is defined in such a way that
$\bar{\psi}\gamma^\mu D_\mu \psi$ is gauge invariant,
which is obtained by taking the limit \cite{peskin,Serenone:2019htf}
\begin{equation}
    D_\mu \psi(x) \equiv \lim_{a \to 0}
    \frac{\psi(x + a\hat{\mu}) - e^{\,i g a A^a_\mu(x) T^a}\,\psi(x)}{a}
    = \left[\partial_\mu - i g A_\mu(x)\right]\psi(x),
    \label{eq:covariant-limit}
\end{equation}
where $\hat{\mu}$ is the unit vector pointing in the $\mu$ direction. From the definition, it can be understood that the exponential term is rotating the fermion at $x$ to the same color basis as the one in $x+a\hat{\mu}$, which will preserve the gauge invariance.

On the lattice, however, the limit in
\cref{eq:covariant-limit} cannot be taken, since the smallest available
separation between two sites is $a$. By putting the fermions on sites, what relates the bases of neighboring fermions is
then the finite rotation itself~\cite{Wilson:1974sk},
\begin{equation}
    U_\mu(x) = e^{\,i a g_s A^a_\mu(x) T^a},
    \label{eq:link}
\end{equation}
known as the link variable. Therefore, it can be understood that while the fermions are at the sites themselves, the gluons live in the links between them.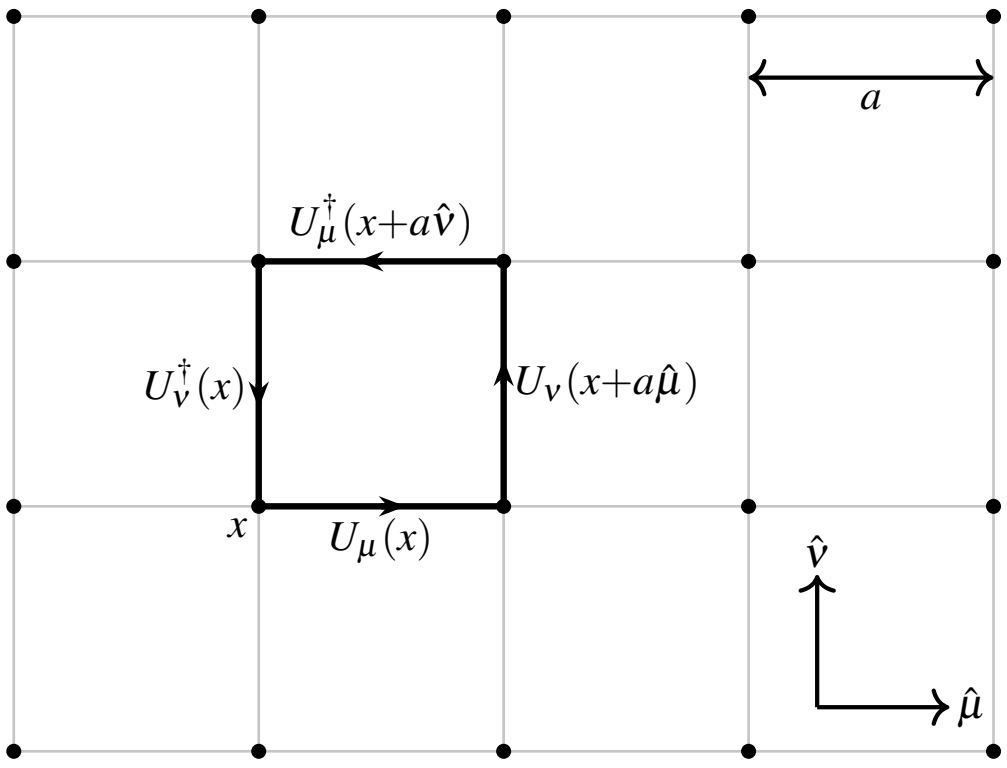
\begin{wrapfigure}{L}{0.43\textwidth}
    \centering
    \begin{tikzpicture}[
        scale=1.62,
        link/.style={gray!45, line width=0.5pt},
        plaq/.style={-{Stealth[length=5pt]}, black, line width=1.2pt},
        site/.style={circle, fill=black, inner sep=1.0pt}
    ]
        \def\Nx{4}
        \def\Nt{3}
        \foreach \i in {0,...,\Nx} { \draw[link] (\i,0) -- (\i,\Nt); }
        \foreach \j in {0,...,\Nt} { \draw[link] (0,\j) -- (\Nx,\j); }

        \draw[plaq] (1,1) -- (1.6,1);
        \draw[black, line width=1.2pt] (1.5,1) -- (2,1);
        \draw[plaq] (2,1) -- (2,1.6);
        \draw[black, line width=1.2pt] (2,1.5) -- (2,2);
        \draw[plaq] (2,2) -- (1.4,2);
        \draw[black, line width=1.2pt] (1.5,2) -- (1,2);
        \draw[plaq] (1,2) -- (1,1.4);
        \draw[black, line width=1.2pt] (1,1.5) -- (1,1);

        \node[font=\scriptsize, below, inner sep=2pt] at (1.5,1) {$U_\mu(x)$};
        \node[font=\scriptsize, right, inner sep=2pt] at (2,1.5)
              {$U_\nu(x{+}a\hat{\mu})$};
        \node[font=\scriptsize, above, inner sep=2pt] at (1.5,2)
              {$U^\dagger_\mu(x{+}a\hat{\nu})$};
        \node[font=\scriptsize, left, inner sep=2pt] at (1,1.5) {$U^\dagger_\nu(x)$};

        \foreach \i in {0,...,\Nx} {
            \foreach \j in {0,...,\Nt} { \node[site] at (\i,\j) {}; }
        }
        \node[font=\scriptsize, below left, inner sep=2pt] at (1,1) {$x$};

        \draw[->, thick] (3.28,0.18) -- (3.28,0.72)
              node[above, font=\scriptsize, inner sep=1pt] {$\hat{\nu}$};
        \draw[->, thick] (3.28,0.18) -- (3.82,0.18)
              node[right, font=\scriptsize, inner sep=1pt] {$\hat{\mu}$};

        \draw[<->, thick] (3,2.75) -- (4,2.75)
              node[midway, below, font=\scriptsize, inner sep=2pt] {$a$};
    \end{tikzpicture}
    \captionsetup{font=footnotesize}
    \caption[Lattice discretization]{Schematic of the discretized Euclidean
    spacetime, with spacing $a$ between neighboring sites. The quark fields are
    defined as the dots, while the gluon fields are defined on the links.
    The highlighted square is a plaquette. Adapted from \cite{Serenone:2019htf}.}
    \label{fig:lattice}
\end{wrapfigure}

Since the action is local, for the gluon, it must be discretized in terms of the smallest possible object which is gauge invariant. This is known as the plaquette, a closed loop on the elementary square of the lattice, illustrated in \cref{fig:lattice} and  defined by
\begin{equation}
    U_{\mu\nu}(x) = U_\mu(x)\,U_\nu(x+a\hat{\mu})\,
                    U^\dagger_\mu(x+a\hat{\nu})\,U^\dagger_\nu(x),
    \label{eq:plaquette}
\end{equation}
Then the action is obtained by summing over all possible plaquettes
as~\cite{Wilson:1974sk,Gattringer:2010zz}
\begin{equation}
    S_G = \frac{2N_c}{g_s^2}\sum_{x}\sum_{\mu\nu}
    \left[1 - \frac{1}{N_c}\,\Re\;\mathrm{Tr}\; U_{\mu\nu}(x)\right].
    \label{eq:wilson-action}
\end{equation}

The fermionic action is simpler, and is obtained by applying the definition in
\cref{eq:covariant-limit} for the covariant derivative and evaluating it at the
middle point~\cite{Gattringer:2010zz},
\begin{equation}
    D_\mu \psi(x) \;\longrightarrow\;
    \frac{U_\mu(x)\,\psi(x+a\hat{\mu})
        - U^\dagger_\mu(x-a\hat{\mu})\,\psi(x-a\hat{\mu})}{2a}.
    \label{eq:symmetric-derivative}
\end{equation}
Then the action is
\begin{equation}
    S_F = a^4 \sum_{x,y} \sum_{f} \bar{\psi}_f(x)\, D_f(x,y)\, \psi_f(y),
    \label{eq:fermion-action-matrix}
\end{equation}
where
\begin{equation}
    D_f(x,y) = m_f\,\delta_{x,y}
    + \frac{1}{2a}\sum_{\mu}\gamma_\mu
    \left[
        U_\mu(x)\,\delta_{x+a\hat{\mu},\,y}
      - U^\dagger_\mu(x-a\hat{\mu})\,\delta_{x-a\hat{\mu},\,y}
    \right],
    \label{eq:dirac-operator}
\end{equation}
is the Dirac operator, which connects only neighboring sites. This is
the simplest possible lattice action; however, it suffers from discretization artifacts known as doublers. They can be removed in several different ways by modifying $D_f$ ~\cite{Gattringer:2010zz}, each with its own drawbacks and computational costs.

The total lattice action is then
$S = S_G + S_F$, reducing to \cref{eq:euclidean-action} in the limit $a \to 0$.
 Thus, the partition function at zero chemical potential can be written as
\begin{equation}
    \mathcal{Z} = \int \mathcal{D}U\,
    \mathcal{D}\bar{\psi}\,\mathcal{D}\psi\;\;
    e^{-S}
    = \int \mathcal{D}U\;\prod_{f}\det D_f\;\; e^{-S_G},
    \label{eq:lattice-z}
\end{equation}
where the fermionic field was integrated out, and the integral is taken over all possible link configurations.

To solve this integral numerically, it is necessary to do Monte Carlo integration. This is done by interpreting the probability of a given configuration as
\begin{equation}
    P(U) \propto \prod_{f}\det D_f\;\; e^{-S_G},
    \label{eq:weight}
\end{equation}
which requires this term to be positive and real. Since most configurations have a very low weight and barely contribute to the total integral, the configurations are sampled exactly according to the distribution in \cref{eq:weight}, a process known as importance sampling, and the observables are calculated by averaging over the sampled configurations
\begin{equation}
    \langle \mathcal{O} \rangle
    = \frac{1}{\mathcal{Z}}\int \mathcal{D}U\;\mathcal{O}[U]
      \prod_{f}\det D_f\;e^{-S_G}
    =
    \frac{1}{N}\sum_{i=1}^{N} \mathcal{O}\!\left[U^{(i)}\right] \pm \Delta\mathcal{O},
    \label{eq:mc-average}
\end{equation}
where $\Delta\mathcal{O}$ is the statistical error, as in an experimental measurement.

The pressure is then obtained by integrating the trace anomaly $(\varepsilon-3P)/T^4$, which is calculated as in \cref{eq:mc-average}.

\begin{figure}[h]
    \centering
        \captionsetup{font=footnotesize}
    \includegraphics[width=\linewidth]{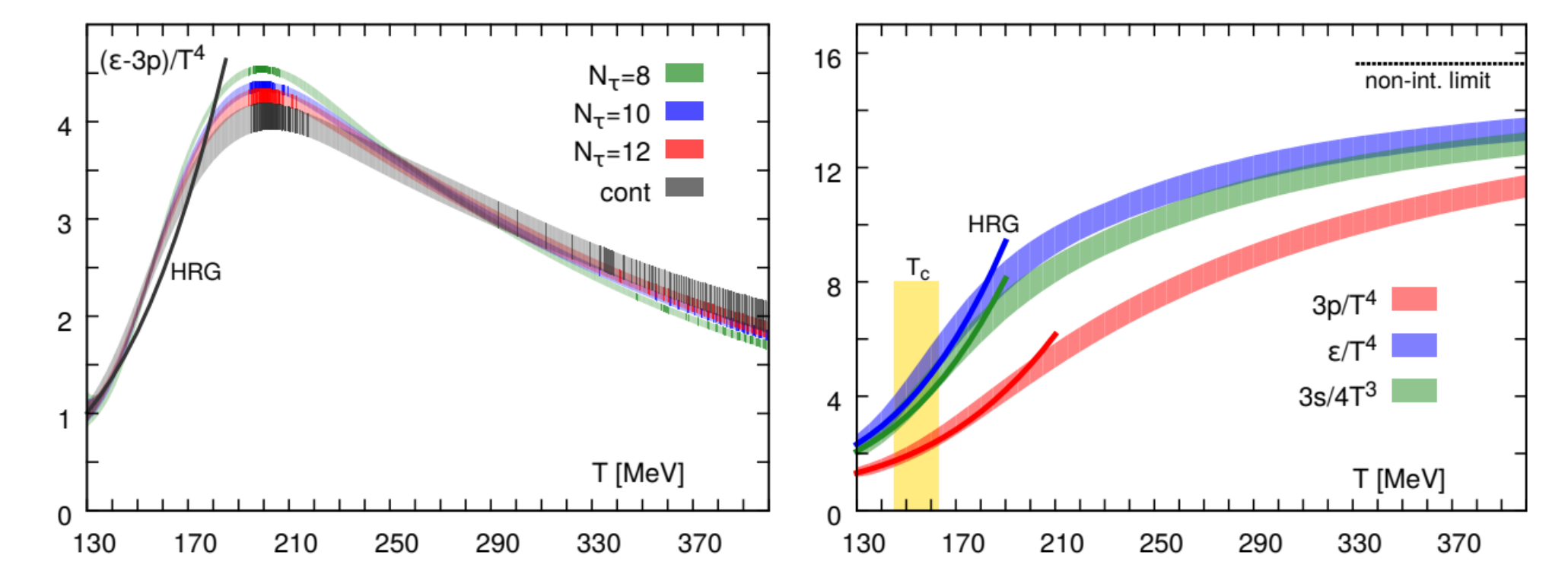}
    \caption[HotQCD results]{Results from lattice simulations at zero chemical potential from the HotQCD collaboration. On the left, the trace anomaly is compared for different spacings in the lattice. On the right, the pressure, energy, and entropy as functions of the temperature. They are compared to hadron resonance gas, which should be valid for lower temperatures and will be discussed in the next subsection. The black dashed line shows the non-interacting quark--gluon gas limit. Taken from \cite{HotQCD:2014kol}.}
    \label{fig:hotqcd}
\end{figure}

Results from lattice simulations are shown in \cref{fig:hotqcd}, where it is possible to see the comparison of the trace anomaly for different lattice spacings, given by the relation $aT = 1/N_\tau$. The thermodynamical relations which define the equation of state are also shown in the figure. 

A general feature of the QCD phase diagram, found by the lattice, is that at zero chemical potential the transition between the hadron gas and the quark-gluon plasma is not a phase transition, but a crossover \cite{Aoki:2006we}. This is illustrated in \cref{fig:hotqcd}, where for lower regions there is a sharp rise in the thermodynamical quantities, but no discontinuity. The pseudo-critical temperature found by the HotQCD collaboration is shown as a yellow band around $T_c = 156.5 \pm 1.5 \; \mathrm{MeV}$~\cite{HotQCD:2018pds}.

\subsubsection{Sign problem}\label{subsubsec:sign-problem}

The partition function above was evaluated at vanishing chemical potential. In this
case the Dirac operator obeys the property~\cite{Gattringer:2010zz},
\begin{equation}
    \gamma_5 \, D_f \, \gamma_5 = D_f^\dagger,
    \label{eq:gamma5-hermiticity}
\end{equation}
and since $\gamma_5^2 = 1$, taking the determinant of both sides gives
$\det D_f = \left(\det D_f\right)^*$, so that the determinant is real. For the
standard discretizations it is also positive, and the weight in
\cref{eq:weight} can therefore be interpreted as a probability without any problem.

At finite chemical potential, the Dirac operator acquires a new term dependent on
$\mu$, and then it can be shown that \cref{eq:gamma5-hermiticity}
becomes~\cite{Gattringer:2010zz}
\begin{equation}
    \gamma_5 \, D_f(\mu) \, \gamma_5 = D_f^\dagger(-\mu^*)
    \qquad \longrightarrow \qquad
    \left[\det D_f(\mu)\right]^{*} = \det D_f(-\mu^{*}),
    \label{eq:sign-problem}
\end{equation}
so that the determinant is real only for a purely imaginary chemical potential. For
a real $\mu$ it is complex, the weight cannot be interpreted as a probability, and
the importance sampling of \cref{eq:mc-average} is no longer
applicable~\cite{Gattringer:2010zz}. This is known as the sign problem, and it restricts
direct lattice calculations to $\mu = 0$. Results at finite $\mu$ can still be
obtained, but only through extrapolations from the region where the calculation is
well defined.

As mentioned above, the sign problem does not occur for imaginary chemical
potentials, which can therefore be simulated and analytically continued to real
$\mu$. The standard approach, however, is to perform a Taylor expansion of the
pressure using the susceptibilities calculated at zero chemical
potential~\cite{Allton:2002zi}. For the three conserved charges $B$, $S$ and $Q$,
\begin{equation}
    \frac{P(T,\hat{\mu}_B,\hat{\mu}_S,\hat{\mu}_Q)}{T^4}
    = \sum_{i,j,k \geq 0}
      \frac{\chi^{BSQ}_{ijk}(T)}{i!\,j!\,k!}\,
      \left(\hat{\mu}_B\right)^i \left(\hat{\mu}_S\right)^j \left(\hat{\mu}_Q\right)^k,
    \label{eq:taylor-expansion}
\end{equation}
where $\hat{\mu}_X \equiv \mu_X/T$ are the reduced chemical potentials and
$\chi^{BSQ}_{ijk}(T)$ are the susceptibilities, evaluated at vanishing chemical
potential. The expansion is limited by the maximum order of the susceptibilities that can
be reliably computed on the lattice, so the resulting equation of state is
reliable only up to $\mu_B/T \lesssim 2.5$.

More recently, novel expansion schemes have been proposed. In the $T'$-expansion
scheme~\cite{Borsanyi:2021sxv}, instead of expanding the pressure directly, the baryon
density at finite $\mu_B$ is written in terms of the susceptibility evaluated at an
effective temperature,
\begin{equation}
    \frac{n_B(T,\mu_B)}{T^3} = \hat{\mu}_B\,
    \chi^{B}_{2}\!\left(T'(T,\hat{\mu}_B),\,0\right),
    \label{eq:texs}
\end{equation}
so that the expansion is performed on the temperature shift rather than on the
observable itself,
\begin{equation}
    T'(T,\hat{\mu}_B) = T\left[1 + \kappa^{B}_{2}(T)\,\hat{\mu}_B^2
                                 + \kappa^{B}_{4}(T)\,\hat{\mu}_B^4 + \dots\right],
    \label{eq:tprime}
\end{equation}
with the coefficients $\kappa^{B}_{2,4}(T)$ obtained directly on the lattice from
imaginary-$\mu_B$ data, or matched order by order to the Taylor susceptibilities.
This resummation converges considerably faster, extending the reach of the lattice
results to $\mu_B/T \lesssim 3.5$~\cite{Borsanyi:2022qlh}, and has recently been
extended to the $BSQ$ charges~\cite{Kahangirwe:2024cny,Jahan:2026hvs}.

\begin{figure}[h!]
    \centering
        \captionsetup{font=footnotesize}
    \includegraphics[width=\linewidth]{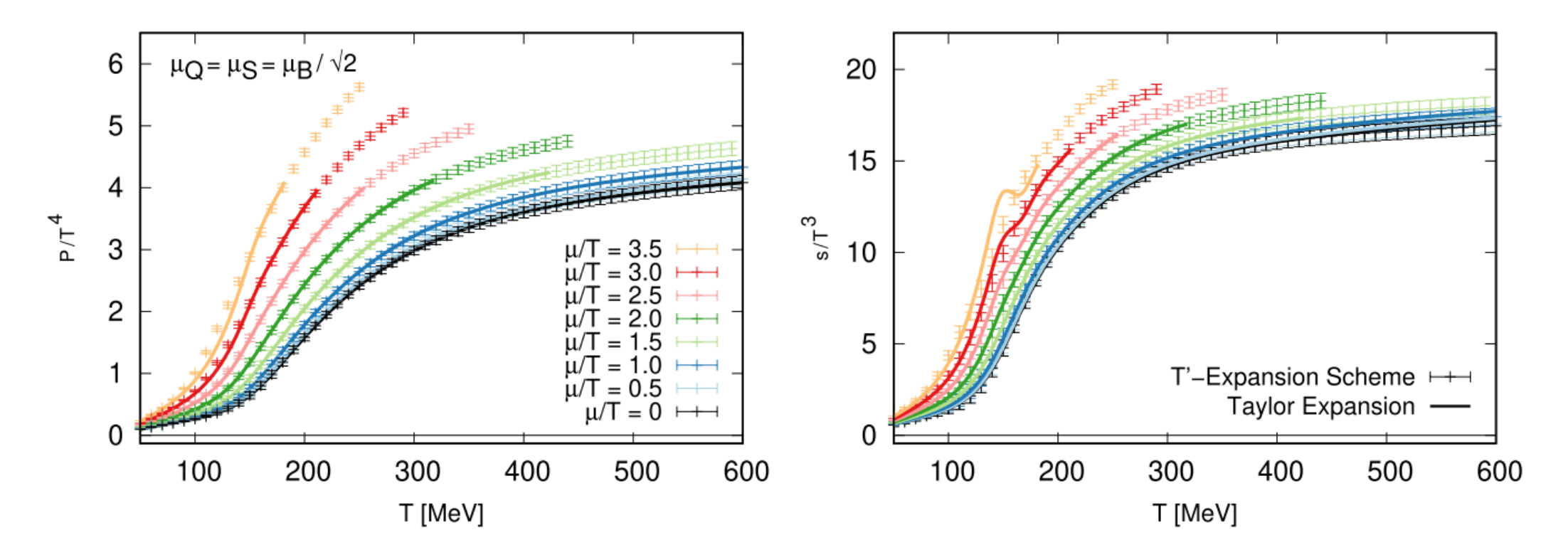}
    \caption[Finite density lQCD]{Results from the MUSES collaboration. The lattice results are expanded in the $\mu_B,\mu_S,\mu_Q$: the continuous line is the regular Taylor expansion, and the dots are the $T'$-expansion scheme. Adapted from \cite{Jahan:2026hvs}}
    \label{fig:finite}
\end{figure}

This is shown in \cref{fig:finite}, where the lattice results for pressure and entropy are extended to finite chemical potentials using different schemes. It is possible to see that for $\mu/T > 2.5$, the regular expansion begins to break down, developing oscillations, while the $T'$-expansion scheme remains stable. In this region where lattice calculations are available, no critical point was found, and the transition is a crossover.

\subsection{Effective models}\label{subsec:effective-models}

Up to now, it was shown that first-principles approaches can describe QCD matter only at very high temperature or chemical potential (pQCD), or at zero (or at most small) chemical potential (lQCD). For the other regions of the $T,\mu_B$ phase space, other models that are not from first principles are necessary, with different regions of validity and different advantages.

Some of these models still have the quarks as the basic degrees of freedom and are able to cover finite chemical potential. The
Nambu--Jona-Lasinio (NJL) model~\cite{Nambu:1961tp} describes the quark interactions
through four-fermion diagrams, and can be used to investigate the chiral
transition, while its extension, the Polyakov-Nambu-Jona-Lasinio (PNJL)
model~\cite{Fukushima:2003fw}, additionally incorporates the Polyakov loop, so that
both order parameters are described within the same model. On the other hand, it is also possible to model the strong interaction using hadronic degrees of freedom, such as the linear and the non-linear $\sigma$-models~\cite{Gell-Mann:1960mvl}, where the chiral dynamics are described in terms of pions and $\sigma$ particles~\cite{Scavenius:2000qd}. 

These models generally predict that the crossover found on the lattice at
$\mu_B = 0$ turns into a first-order transition at large chemical potentials, ending
in a critical point. Their predictions for its location, however, vary considerably
between models and parametrizations, and are discussed in \cref{sec:current-picture}.

\subsubsection{Hadron resonance gas}\label{subsubsec:hadron-resonance-gas}

Throughout this work, however, the most relevant effective model is the hadron resonance gas (HRG), which describes QCD matter in the confined phase in terms of its physical degrees of freedom, the hadrons. In this confined phase, the strong interaction between the hadrons is modeled by noting that interactions between ground-state hadrons result in the creation of resonance states~\cite{Dashen:1969ep}, so the system can be treated as composed of non-interacting hadrons together with resonance states.

Thus, the partition function of the system is simply the sum of the partition function of the ideal relativistic gas for each particle species among the hadrons and resonances. Then, the individual pressures are given by \cite{Kapusta:2006pm}
\begin{equation}
    p^{id}(T,\mu)_i = \frac{g_i}{6\pi^2}
\bigintsss_0^\infty\frac{k^4\,\diff k}{\sqrt{k^2+m_i^2}}
\left[\exp\!\left(\frac{\sqrt{k^2+m_i^2}-\tilde{\mu}_i}{T}\right)+\theta_i\right]^{-1},
\end{equation}
and
\begin{equation}
    P^{id}(T,\mu) = \sum_i  p^{id}(T,\mu)_i 
\end{equation}
where the sum runs over all hadrons and resonances $i$ \footnote{The hadrons and resonances that one must sum are specified by a particle list, which contains all the species information from the Particle Data Group.}, $g_i$ is the degeneracy of
the species, $m_i$ its mass, and $\theta_i = \pm 1$ for fermions and bosons,
respectively. The chemical potential of each species,
\begin{equation}
    \tilde{\mu}_i = \sum_{X} X_i\,\mu_X,
    \label{eq:hrg-mu}
\end{equation}
where $X = B, S, Q$ for the light and strange sectors, but it is also possible to include the charm and heavier particles' charges.

It is also possible to include the repulsion between the hadrons through an excluded volume approximation~\cite{Rischke:1991ke}, as well as including both repulsive and attractive interactions using the Quantum van der Waals HRG (QvdW-HRG) model~\cite{Vovchenko:2017zpj,Vovchenko:2016rkn}. In this approximation, the pressure and chemical potentials are shifted~\cite{Vovchenko:2017zpj}
\begin{equation}
    P(T,\mu ) = \sum_i p^{*}_i - \sum_{i,j} a_{ij}\,n_i n_j,
    \qquad
    \mu^{*}_i = \mu_i - \sum_j \tilde{b}_{ij}\,p^{*}_j
              + \sum_j \left(a_{ij}+a_{ji}\right) n_j,
    \label{eq:qvdw}
\end{equation}
where $p^{*}_i \equiv  p^{\mathrm{id}}_i(T,\mu^{*}_i)$ is the ideal-gas pressure of
species $i$ evaluated at the shifted chemical potential, and $a_{ij}$ and
$\tilde{b}_{ij}$ parametrize the attractive and repulsive interactions between each
pair of species. The number densities then follow from the linear system
\begin{equation}
    \sum_j \left(\delta_{ij} + \tilde{b}_{ji}\,n^{*}_i\right) n_j = n^{*}_i,
    \qquad n^{*}_i \equiv n^{\mathrm{id}}_i(T,\mu^{*}_i).
    \label{eq:qvdw-linear}
\end{equation}
 \begin{figure}
     \centering
    \begin{subfigure}[b]{0.46\textwidth}
        \centering
        \includegraphics[width=\textwidth]{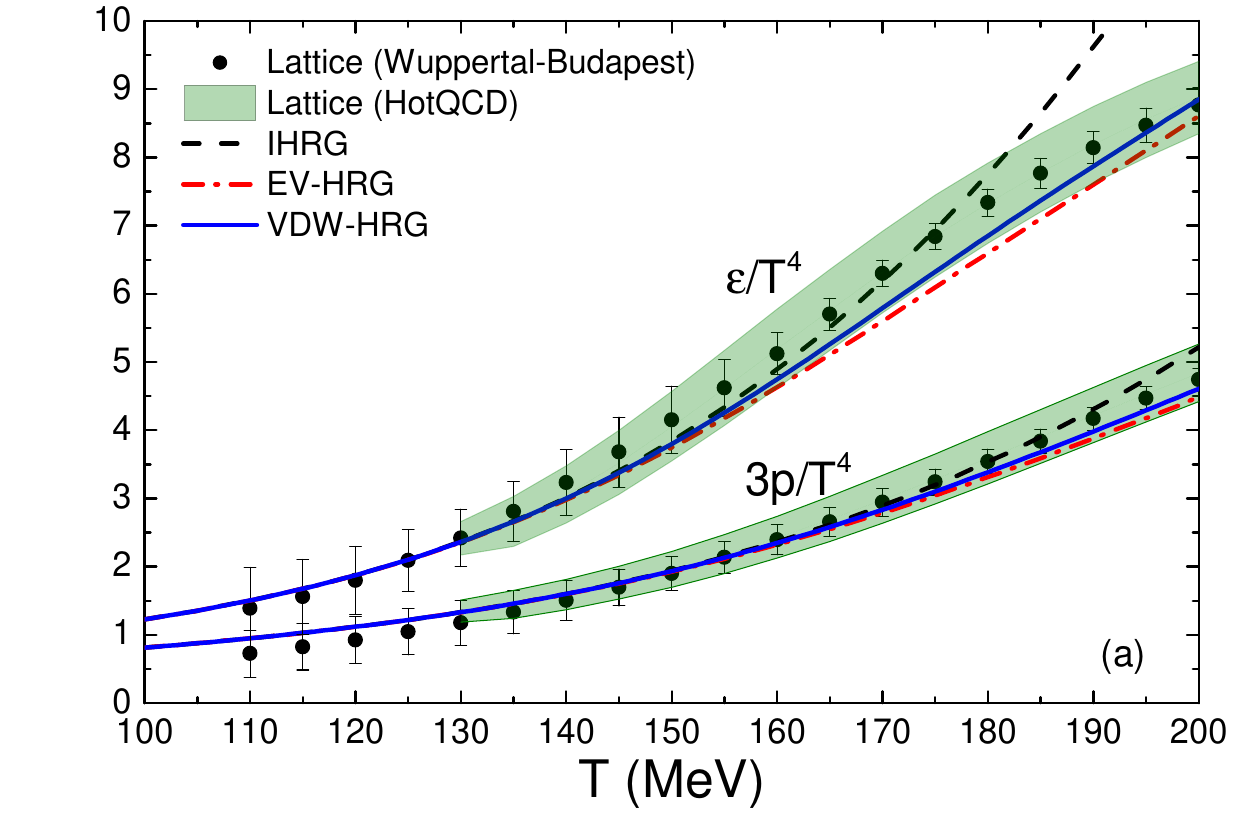}
        \label{fig:hrg-a}
    \end{subfigure}
    \hfill
    \begin{subfigure}[b]{0.46\textwidth}
        \centering
        \includegraphics[width=\textwidth]{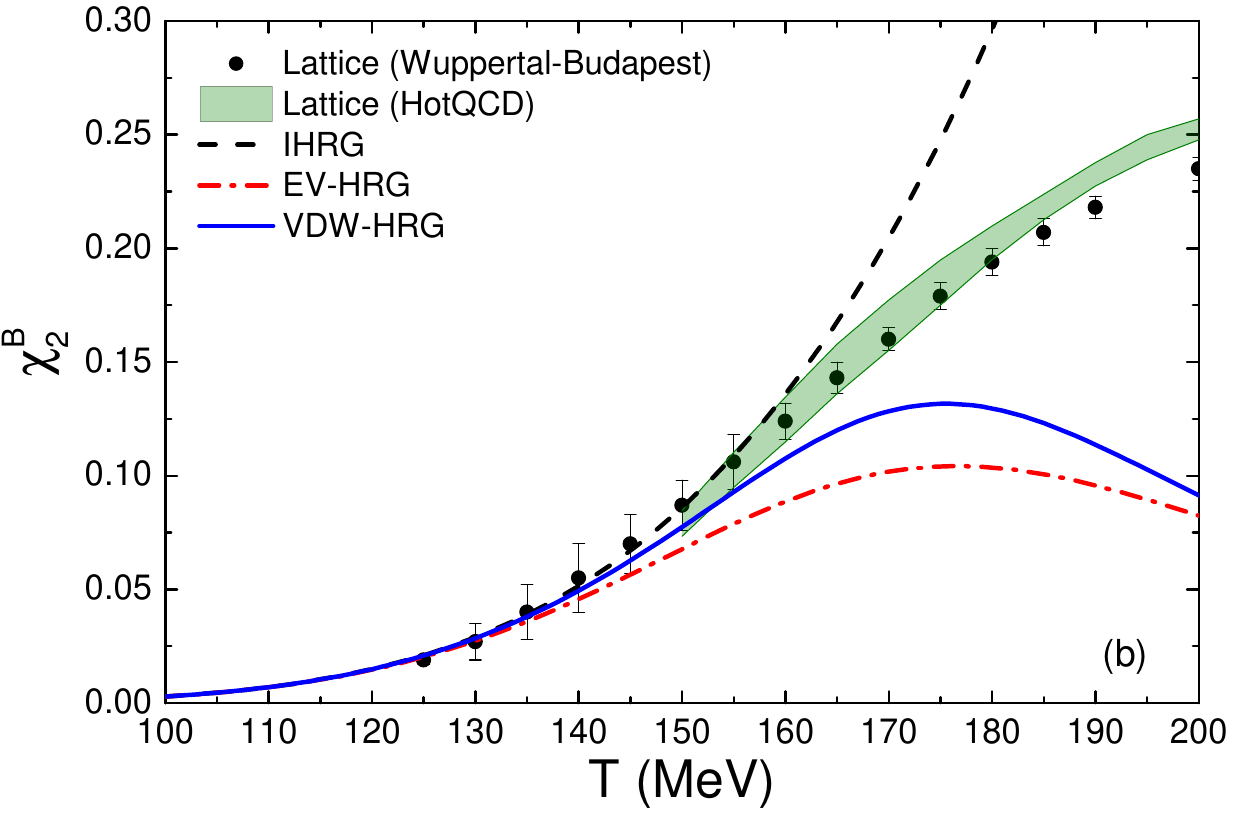}
        \label{fig:hrg-b}
    \end{subfigure}
    \captionsetup{font=footnotesize}
    \caption[Hadron resonance gas]{Comparison between lattice results and the three variants of the HRG model: Ideal (IHRG), repulsive only (EV-HRG) and all interactions (VDW-HRG). It is possible to observe that with the full model, the compatibility with lattice extends further into higher temperatures. The right panel shows the baryon susceptibility. Taken from \cite{Vovchenko:2016rkn}.}
    \label{fig:hrg}
 \end{figure}
The simplest formulation assumes that attraction and repulsion happen only for baryons-baryon and antibaryons-antibaryons, and that the interaction parameters are universal $a_{ij} =a$ and $b_{ij} =b$ \cite{Jahan:2026hvs}. The parameters are then fixed by reproducing the nucleon properties at saturation density~\cite{Vovchenko:2017zpj,Vovchenko:2016rkn}, with $a= 329\; \mathrm{MeV}\,\mathrm{fm}^3$ and $b=3.42 \;\mathrm{fm}^3$.

By setting $a=b=0$, one recovers the ideal HRG, and with only $a=0$ the excluded volume HRG. The comparison between models is shown in \cref{fig:hrg}. The full model is capable of matching the lattice better than the ideal HRG, especially for the higher-order susceptibilities.  In addition, the QvdW-HRG model exhibits a first-order liquid-gas phase transition line for the nuclear matter, which ends at a critical point around $T\approx 20 \; \mathrm{MeV}, \mu_B \approx 907 \;\mathrm{MeV}$, which might affect fluctuations for lower-energy collisions \cite{Vovchenko:2017zpj,Vovchenko:2020lju}.

\subsection{Holography}\label{subsec:holography}

A different approach to describe quark matter at high temperature and finite
chemical potential is provided by the holographic gauge-gravity
duality~\cite{Maldacena:1997re}, which is well suited to the strongly coupled nature
of the quark-gluon plasma formed under these conditions.

The original formulation of the duality relates a $\mathcal{N}=4$ super-Yang-Mills
$SU(N_c)$ gauge theory in flat spacetime to classical gravitational solutions in a
$d=5$ Anti-de Sitter space, the gauge theory living on its boundary. This is known
as the Anti-de Sitter/Conformal Field Theory correspondence
(AdS/CFT)~\cite{Maldacena:1997re,Casalderrey-Solana:2011dxg}. In this approach, the properties of
the strongly coupled plasma can be extracted from a black hole solution, in the
limit of a large number of colors $N_c$ and large 't Hooft coupling
$\lambda = g^2 N_c$, for which the gravitational description becomes classical. A well-known example is the extraction of the QGP specific shear viscosity~\cite{Kovtun:2004de},
\begin{equation}
    \frac{\eta}{s} = \frac{1}{4\pi},
\end{equation}
which is universal for theories with a gravity dual in this limit, and which is
remarkably close to the values extracted from heavy-ion data.

However, the super-Yang-Mills Lagrangian is not the QCD one, even though they have
similarities. One of the main differences is the conformal symmetry~\cite{Rougemont:2023gfz}, which
requires the trace anomaly $\varepsilon - 3P$ to vanish, and which QCD does not
possess. Thus, the traditional AdS/CFT approach does
not correspond to the physics of the quark-gluon plasma.

To build a more realistic description of the QGP using the holographic gauge-gravity duality, one possible approach is to explicitly include a field that breaks the conformal invariance of the theory. One way of doing this is to use the Einstein-Maxwell-Dilaton (EMD) model \cite{Grefa:2021qvt}, which is given in the mostly plus metric by the action~\cite{DeWolfe:2010he}
\begin{equation}
    S = \int_{\mathcal{M}_5} \diff^5 x\, \mathcal{L}
      = \frac{1}{2\kappa_5^2}\int_{\mathcal{M}_5} \diff^5 x \sqrt{-g}
        \left[ R - \frac{\left(\partial_\mu \phi\right)^2}{2}
                 - V(\phi)
                 - \frac{f(\phi)\,F_{\mu\nu}^2}{4} \right],
    \label{eq:emd-action}
\end{equation}
where $\mathcal{M}_5$ is the five-dimensional spacetime, $g_{\mu\nu}$ the $d=5$ metric tensor, $R$ the Ricci scalar and $\kappa_5^2 = 8\pi G_5$ the gravitational coupling
with $G_5$ the five-dimensional Newton constant. $\phi$ is called the dilaton field, and it is responsible for breaking the conformal invariance. It has
potential $V(\phi)$, and $F_{\mu\nu} = \nabla_\mu A_\nu - \nabla_\nu A_\mu$ is the field strength of the Maxwell field
$A_\mu$, coupled to the dilaton through the function $f(\phi)$.

Then, the potential $V(\phi)$ is fitted so that the model reproduces the lattice pressure at zero chemical potential, and the function $f(\phi)$ is tuned to reproduce the lattice susceptibilities \cite{Grefa:2021qvt}. Since the constraints are only at $\mu_B =0$, the choice is not unique, and the different parametrizations were recently investigated by Bayesian analysis~\cite{Hippert:2023ndj,Hippert:2023bel}. With this, it is possible to solve the equations of motion numerically for a charged black hole, and map the black hole properties to the thermodynamics of the quark-gluon plasma. The model works over a large range of chemical potentials, but can only describe a single charge and single potential, which is chosen to be the baryon potential $\mu_B$.

\begin{figure}[h!]
    \centering
    \includegraphics[width=1\linewidth]{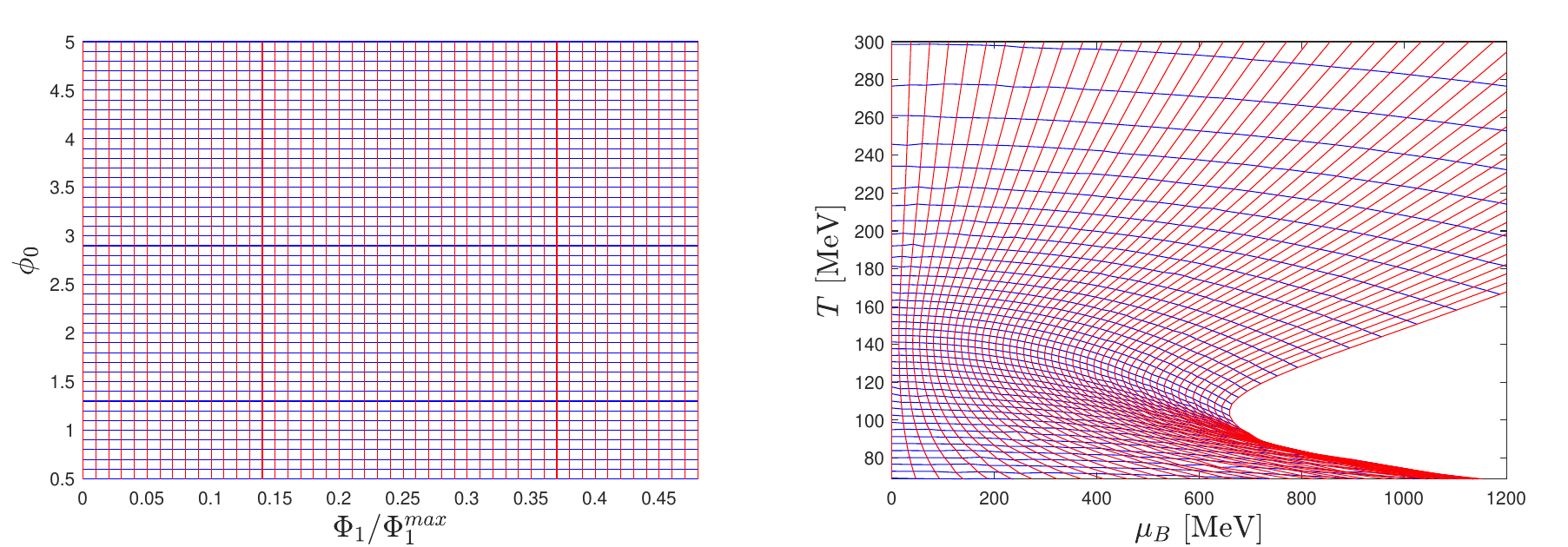}
    \captionsetup{font=footnotesize}
    \caption[Mapping of black hole solutions]{Mapping of a regular grid of initial
    conditions at the black hole horizon into the $(T,\mu_B)$ plane. Each initial condition is defined by the dilaton field $\phi_0$ and the
    derivative of the Maxwell field $\Phi_1$ at the horizon, and the 
    black hole solution for each of them corresponds to a single thermal state of the plasma. Taken
    from \cite{Grefa:2021qvt}.}
    \label{fig:emd-mapping}
\end{figure}

To obtain the full thermodynamics, several initial conditions are generated and then solved numerically, and each black hole solution maps to a point in the $T,\mu_B$ plane. This is illustrated in \cref{fig:emd-mapping}. Each solution also gives a well-defined $s,n_b$, and with that, it is possible to calculate the other thermodynamical quantities. 

\begin{wrapfigure}{l}{0.46\textwidth}
    \centering
    \includegraphics[width=0.46\textwidth]{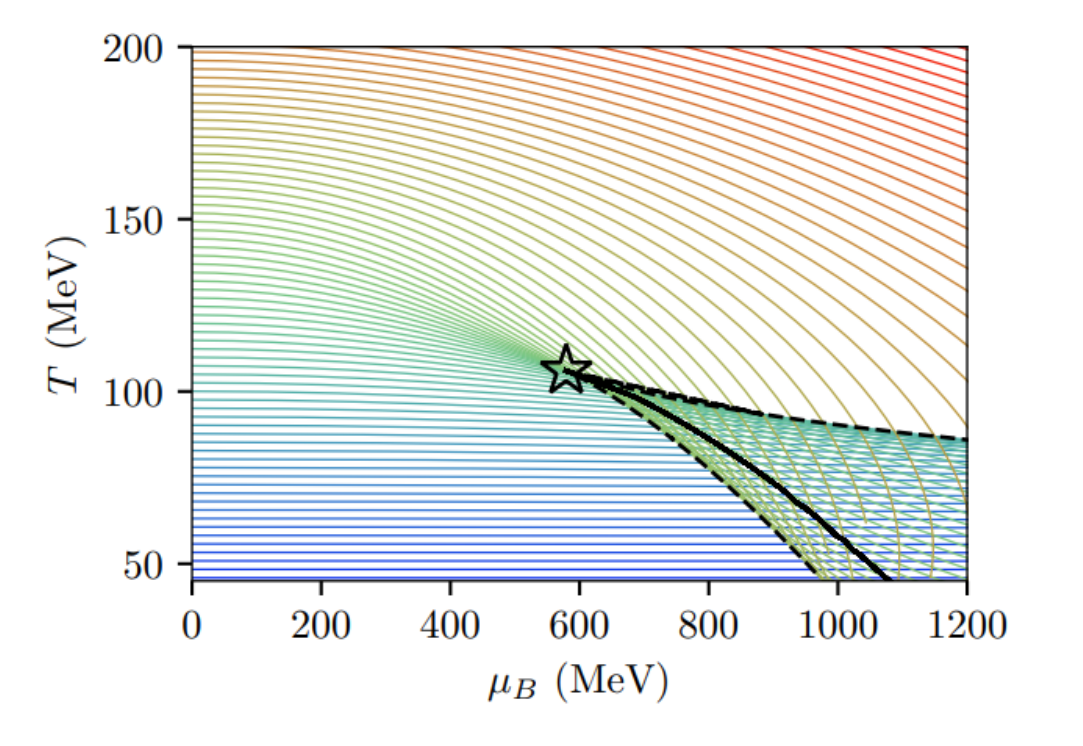}
    \captionsetup{font=footnotesize}
    \caption[Holography critical point determination]{Critical point location determination from the constant $\phi_0$ lines, which are colored in the plot. The critical point is denoted with a star, the first-order line in black and the dashed lines mark the region where the lines are crossing. Taken from \cite{Hippert:2023bel}.}
    \label{fig:holocp}
\end{wrapfigure}

In addition, the EMD model for holography also predicts the existence of a first-order line ending in a critical point, belonging to the mean-field Ising universality class. The critical point location can be extracted by observing the location where the lines of constant $\phi_0$ (varying $\Phi_1$) first cross \cite{Hippert:2023bel}, as illustrated in \cref{fig:holocp}. In the figure, it is also possible to observe that for the first-order line, each $T,\mu_B$ point can be obtained from up to three different initial conditions for the gravitational equations, which will correspond to the stable, metastable, and unstable branches of the first-order line.

To consider the effects of the hadronic degrees of freedom, the Holography equation of state can be matched to the hadron resonance gas EoS, which is valid for the low-$T$ region. Matching two different EoS while preserving the thermodynamical stability is not trivial, but it was recently done in \cite{Yang:2026brr} by combining the Holography and the QvdW-HRG using a statistical mixture approach. In this approach, each EoS is treated as a different fluid, then the grand-canonical potential is calculated from the combination, and the fraction of each fluid is determined through the minimization of the potential.

The second-order susceptibilities of the merged equation and the unstable and metastable branches are shown in the figure. On the left, it is possible to see clearly the first-order line and the critical end point, which is predicted to be at $ T_c = 126 \; \mathrm{MeV}, \mu^c_B = 598 \; \mathrm{MeV}$ in the merged EoS. It is also possible to see the liquid-gas phase transition from the QvdW-HRG model. On the right, one can observe the critical point on the $(s,n_b)$ plane, and the discontinuity in these quantities, which is filled by the metastable and unstable solutions. The small gap close to $s=0$ is the discontinuity caused by the liquid-gas first-order line. 

\begin{figure}[h!]
    \centering
    \includegraphics[width=0.49\textwidth]{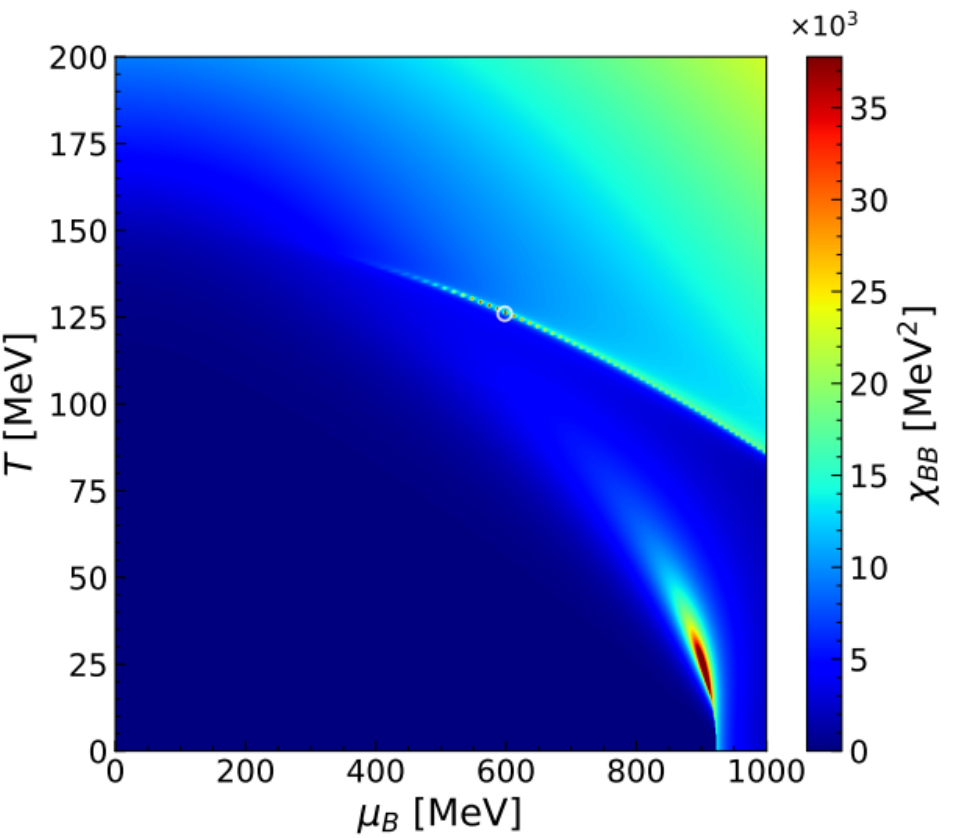}
    \hfill
    \includegraphics[width=0.49\textwidth]{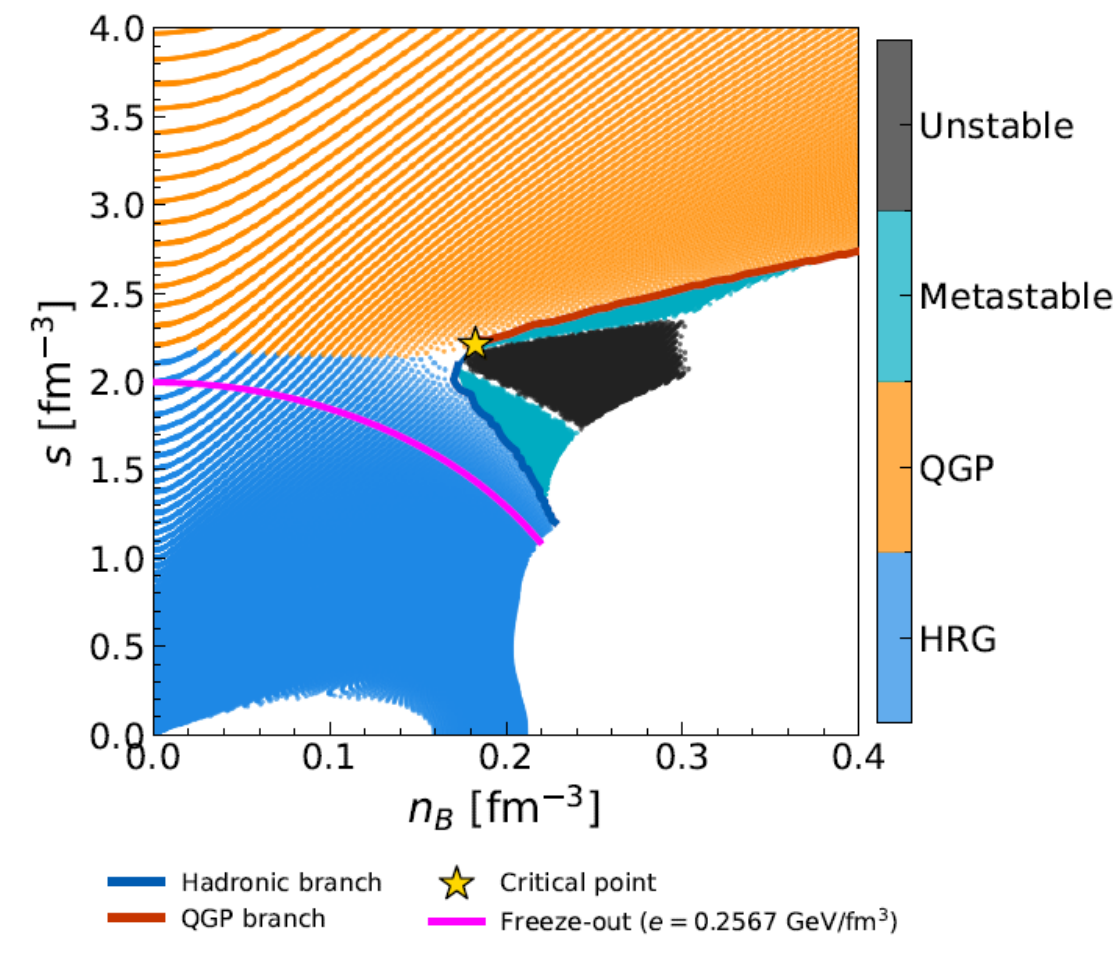}
    \captionsetup{font=footnotesize}
    \caption[Holography phase transition]{On the left, the second-order baryon susceptibilities for the merged Holography EMD + QvdW-HRG, where it is possible to observe this quantity going to very high values on the critical point and first-order line. The QCD critical point is represented by the white circle, and it is also possible to observe the nuclear liquid-gas phase transition from the QvdW-HRG. On the right, the different solutions of the EoS on $(s,n_b)$, the critical point is marked with a star, and the two branches of the critical line are plotted in red/blue, and in red a typical freeze-out energy density.  }
    \label{fig:holography-phase-transition}
\end{figure}

\section{The current picture}\label{sec:current-picture}

As shown throughout the chapter, the nature of the strong interaction only allows a first-principles description to be applied: at very high temperatures and chemical potentials (pQCD), which are far away from the transition, or in low chemical potential regions (lQCD). 

In the regions where lattice QCD is valid, it was shown that the transition is actually a crossover \cite{Aoki:2006we}, and the pseudo-critical temperature of $T \approx 158 \; \mathrm{MeV}$ \cite{HotQCD:2018pds,Borsanyi:2020fev} was found. Moreover, the extensions to finite chemical potentials show that the crossover continues throughout the whole expansion region of $\mu_B/T \lesssim 3.5$.

As mentioned previously, several models predict a first-order transition line
ending at a critical point at higher chemical potentials. Symmetry arguments and
the counting of degrees of freedom suggest that this critical point, if it
exists, belongs to the static universality class of the $3d$-Ising model.
When the
time evolution of fluctuations is also considered, the critical behavior falls into the dynamical
universality class of model H in the Hohenberg--Halperin classification
\cite{Hohenberg:1977ym,Son:2004iv}.

\begin{figure}[h!]
    \centering
    \includegraphics[width=1\linewidth]{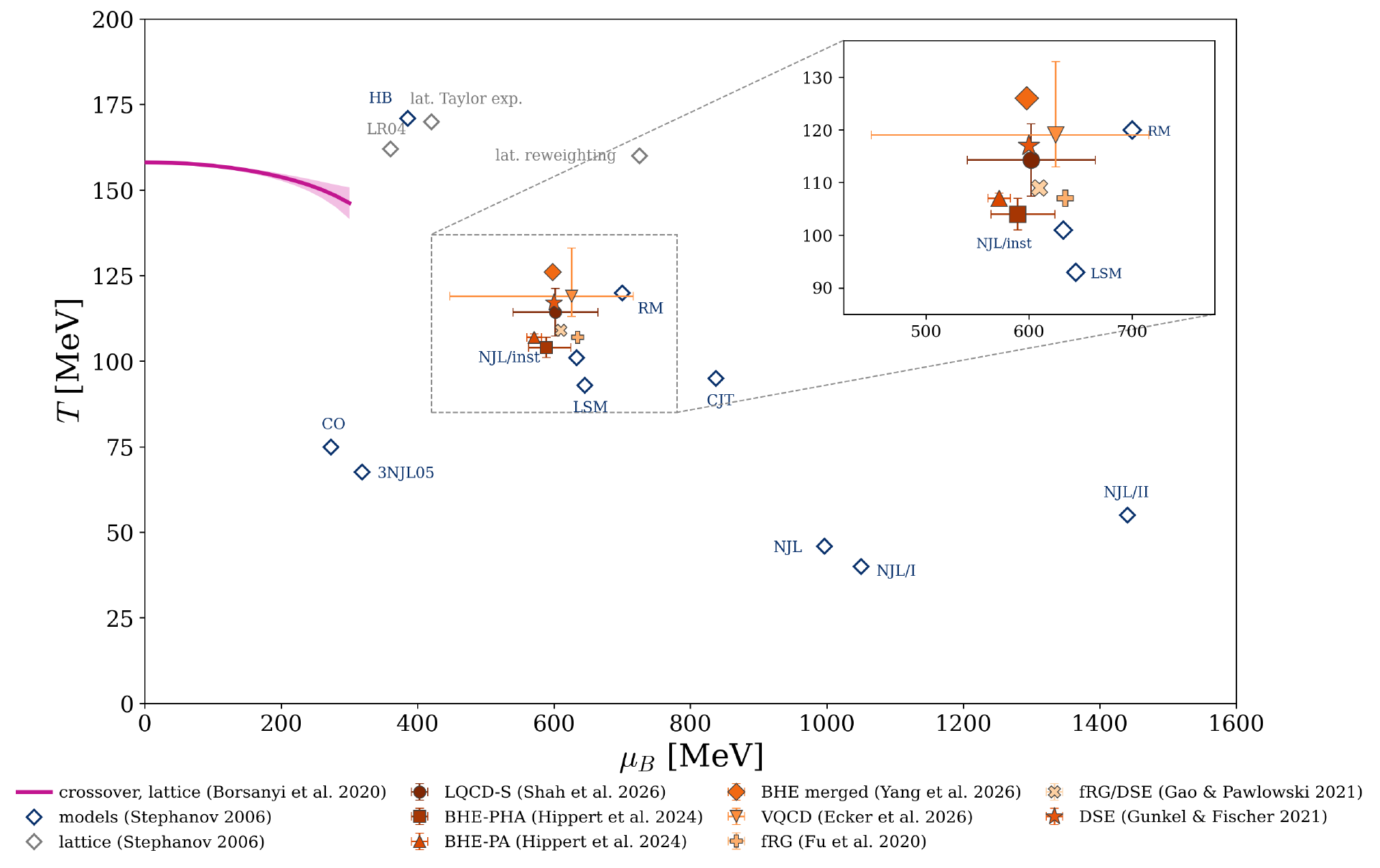}
    \captionsetup{font=footnotesize}
    \caption[Critical point predictions]{Several critical point predicted locations in the $T,\mu_B$ plane. Past predictions compiled in \cite{Stephanov:2006zvm} are shown in grey (extended lattice) and blue (effective models), and scatter over a wide range. Modern predictions compiled in \cite{Koch:2025cog} are shown in orange tones (with each specific submodel), and show the predictions converging towards the $100 \lesssim T_c \lesssim  130 \; \mathrm{MeV}$ and $ 550 \lesssim \mu^c_B \lesssim  650 \; \mathrm{MeV}$ region. In magenta, results for the crossover obtained from the lattice \cite{Borsanyi:2020fev}. Adapted from \cite{Stephanov:2006zvm,Koch:2025cog}.}
    \label{fig:cpprediction}
\end{figure}

Several models also predict the location of the critical point~\cite{Stephanov:2006zvm}. In the past, effective models and lattice extensions gave predictions scattered over a wide range, depending on the model and parameters. However, modern estimates from independent methods have converged: functional approaches (fRG~\cite{Fu:2019hdw}, DSE~\cite{Gunkel:2021oya}, fRG/DSE~\cite{Gao:2020fbl}), holographic black-hole engineering (BHE~\cite{Hippert:2023bel,Yang:2026brr}, V-QCD~\cite{Ecker:2025vnb}), and lattice extrapolations (LQCD-S~\cite{Shah:2024img}) all place the critical point at $100 \lesssim T_c \lesssim  130 \; \mathrm{MeV}$, $ 550 \lesssim \mu^c_B \lesssim  650 \; \mathrm{MeV}$ \cite{Koch:2025cog}. These are shown in \cref{fig:cpprediction} alongside the past compilation of Ref.~\cite{Stephanov:2006zvm}, which scattered over a far wider range.

Nevertheless, the existence of the critical point and the first-order line remains unknown, both experimentally and from first principles. On the experimental side, additional concerns arise: if a critical point exists, is it possible to detect it given the small size and short lifetime of the system? Could any signal be smeared out by the violent expansion of the fireball? Are the observables available capable of probing it? These questions prompted great effort on the experimental side, such as the Beam Energy Scan program at RHIC, and also on the phenomenological side, where the effects of the critical point on observables can be calculated by numerical simulations, which is precisely one of the topics of this work.

\begin{figure}[p]
    \begin{minipage}[t][\textheight][t]{\textwidth}
    \centering
    \includegraphics[width=1\linewidth]{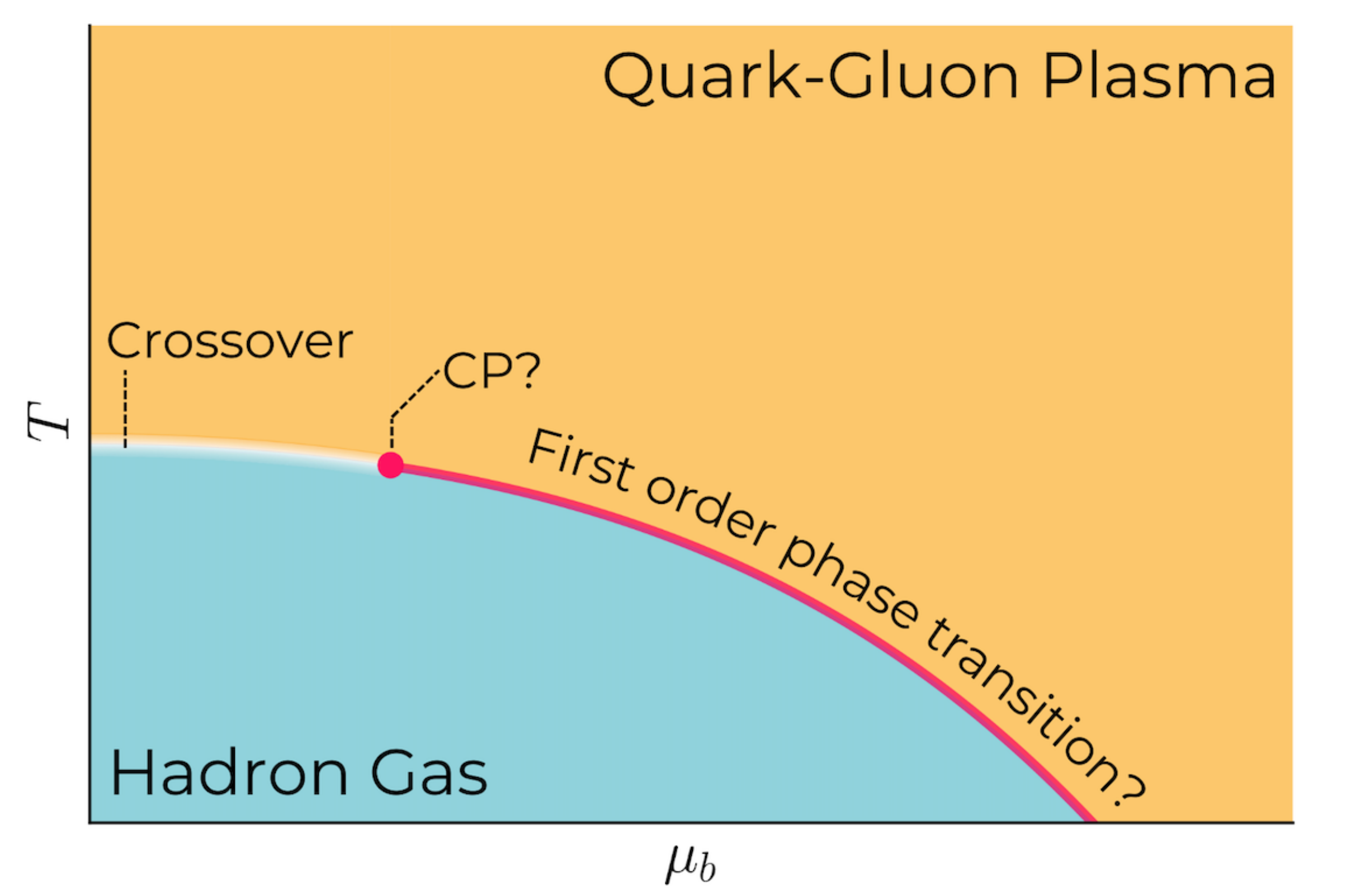}
    \captionsetup{font=footnotesize}
    \caption[QCD phase diagram sketch]{ Sketch of the QCD phase diagram, showing the crossover region and representing the unknown existence of the critical point and the first-order transition line.}
    \label{fig:qcdphasediagram}
    \end{minipage}
\end{figure}

Given the uncertainties about the behavior of the transition at higher chemical potentials, the simplest possible QCD phase diagram is sketched in \cref{fig:qcdphasediagram}, where the only piece that is actually known and has been experimentally observed is the crossover region.
\newpage

\chapter{Heavy-ion collisions}\label{ch:heavy-ion-collisions}

The only way of consistently investigating the quark-gluon plasma experimentally is through heavy-ion collisions, where, at sufficient energies, the QGP is formed and can have its properties studied.

\section{Experimental setup}\label{sec:experimental-setup}

In heavy-ion collision experiments, there are only two things that can be controlled: the beam energy and the species being accelerated. The first is specified in terms of the center-of-mass energy $\sqrt{s}$, usually given per nucleon pair, $\sqrt{s_{NN}}$.

This parameter can be varied depending on the experiment and can reach, on the upper end $\sqrt{s_{NN}} \sim 5 \; \mathrm{TeV}$ in the LHC, and $\sqrt{s_{NN}} = 7.7 \; \mathrm{GeV}$ on the lower end for the collider mode in RHIC. Usually, lower energies can only be reached in the fixed-target mode, and as the energy decreases, it becomes unclear if the quark-gluon plasma will even be formed. However, lower energies can access the higher $\mu_B$ region of the phase diagram, and thus be used to investigate any possible effect of a first-order phase transition and critical point, which motivated the STAR Beam Energy Scan (BES) programme. The very high energies at LHC, on the other hand, produce matter that is
essentially baryon-free ($\mu_B \simeq 0$), much more long-lived, and also generate hard processes that are absent at lower energies.

The nucleus species is also limited by experimental viability. The maximum energy for each species will depend on the $Z/A$ ratio for the nuclei, and the species must also be stable and available to produce in the beam injector. Most of the data is produced with very heavy nuclei, such as $^{197}$Au and $^{208}$Pb, where there is plenty of matter to collide, but the species can also be varied to investigate different properties. An example can be found in the LHC, where $\mathrm{O}+\mathrm{O}$ and $\mathrm{Ne}+\mathrm{Ne}$ collisions were executed to investigate QGP formation in smaller systems, as well as the isobar runs in RHIC, which collided $\mathrm{Ru}+\mathrm{Ru}$ and $\mathrm{Zr}+\mathrm{Zr}$ and ended up being used to study nuclear geometry.

\subsection{What can be measured?}\label{subsec:what-can-be-measured}

Given a species and beam energy, the ions are then accelerated and the collision
--- called an event --- happens at the interaction point, inside the beam pipe at the
center of the detector. During the collision, it is not possible to measure any
properties of the matter being produced, only the final state particles, which are
detected when the medium no longer exists.

\begin{wrapfigure}{r}{0.55\textwidth}
  \centering
  \captionsetup{font=footnotesize}
  \begin{subfigure}[t]{\linewidth}
    \centering
    \includegraphics[width=\textwidth]{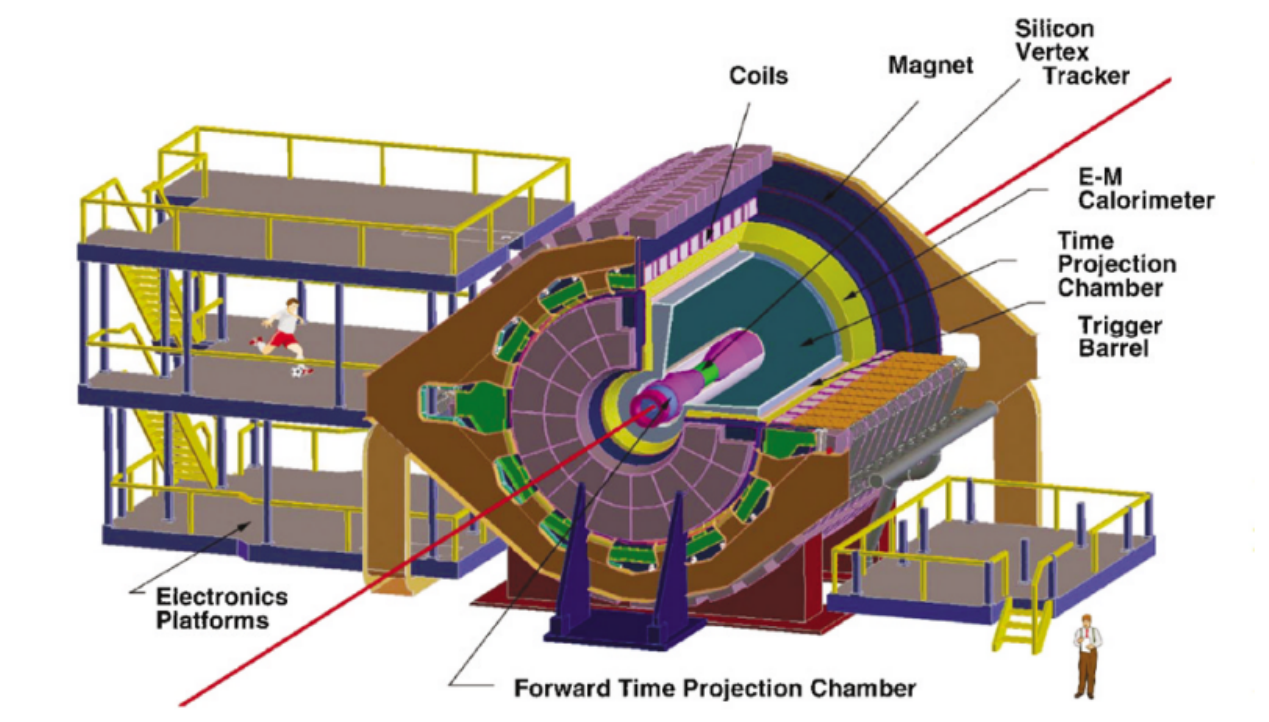}
    \caption{STAR detector, at RHIC.}
    \label{fig:det-star}
  \end{subfigure}

  \vspace{\baselineskip}

  \begin{subfigure}[t]{\linewidth}
    \centering
    \includegraphics[width=\textwidth]{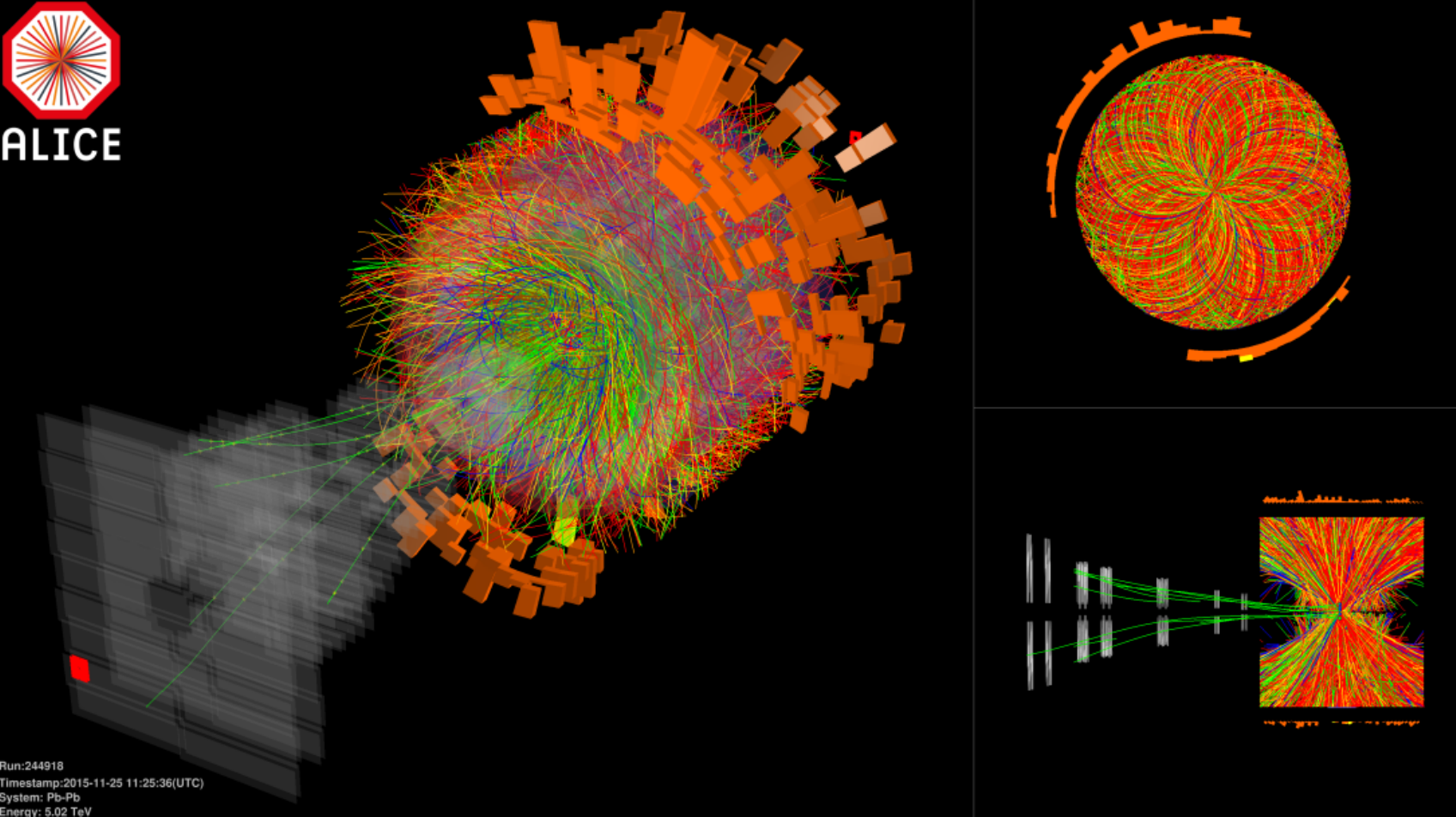}
    \caption{Pb--Pb collision recorded in the ALICE detector, at the LHC.}
    \label{fig:det-alice}
  \end{subfigure}
  \caption[Detector layouts and recorded event]{On the top, the STAR detector
  schematics, where it is possible to see the several detector subsystems arranged
  around the beam pipe. Details about each subsystem can be found
  in~\cite{STAR:2002eio}. On the bottom, a Pb--Pb collision recorded in the ALICE
  detector: the tracks are shown as the colored lines, and the energy deposited in
  the calorimeter is shown in the orange bars on top of them. Figures adapted
  from~\cite{STAR:2002eio} and~\cite{ALICE:2022wpn}.}
  \label{fig:detectors}
\end{wrapfigure}

The detector consists of several subsystems, arranged in layers around the point
where the collision occurs, as illustrated in \cref{fig:detectors}. The
momentum and charge of the produced charged particles can be determined by tracking
their trajectories in a magnetic field, and the mass (thus, the
species) can be obtained by combining this momentum with a measurement of the
particle velocity.

Calorimeters are placed at the end of the detection system, after
the trackers, and determine the particle energy through their absorption. Thus,
calorimeters are sensitive to both neutral and charged particles.
\Cref{fig:detectors} also shows a Pb--Pb event detection, where it is possible
to see the charged particle tracks in the center and the energy deposited in the
calorimeter around them. 

Thus, all information about the quark-gluon plasma must be
reconstructed and inferred from the particles that are measured by these detectors
and their properties.

\subsection{Kinematic variables}\label{subsec:kinematic-variables}

The measured particles usually have their momenta expressed in terms of other variables which makes grouping them easier in the collision system coordinates. These can be defined by putting the $z$ axis parallel to the beam, and $x,y$ defines the transverse plane. 

\clearpage
A detected particle with four-momentum $p^\mu = \left(E,p^x,p^y,p^z\right)$ and
mass $m$ usually has its components projected in the transverse plane, defining
the transverse momentum and the azimuthal angle
\begin{align}
    p_T &= \sqrt{(p^x)^2+(p^y)^2},\\
    \varphi &= \mathrm{atan2} \left(p^y,p^x\right).
\end{align}
It is also possible to define the particle rapidity and the transverse mass
\begin{align}
    y &= \frac{1}{2} \ln \left(\frac{E+p^z}{E-p^z}\right),\\
    m_T &= \sqrt{m^2+p_T^2},
\end{align}
which allows one to write the momentum as
\begin{equation}
    p^\mu = \left( m_T \cosh y,\; p_T \cos\varphi,\; p_T \sin\varphi,\; m_T \sinh y \right),
\end{equation}
and thus, the momentum is specified by $m$, $p_T$, $\varphi$ and $y$. The rapidity
is particularly useful since, when performing a Lorentz boost along the beam axis
with velocity $\beta$, it transforms by a simple sum, $y \to y - \operatorname{artanh} \beta$.
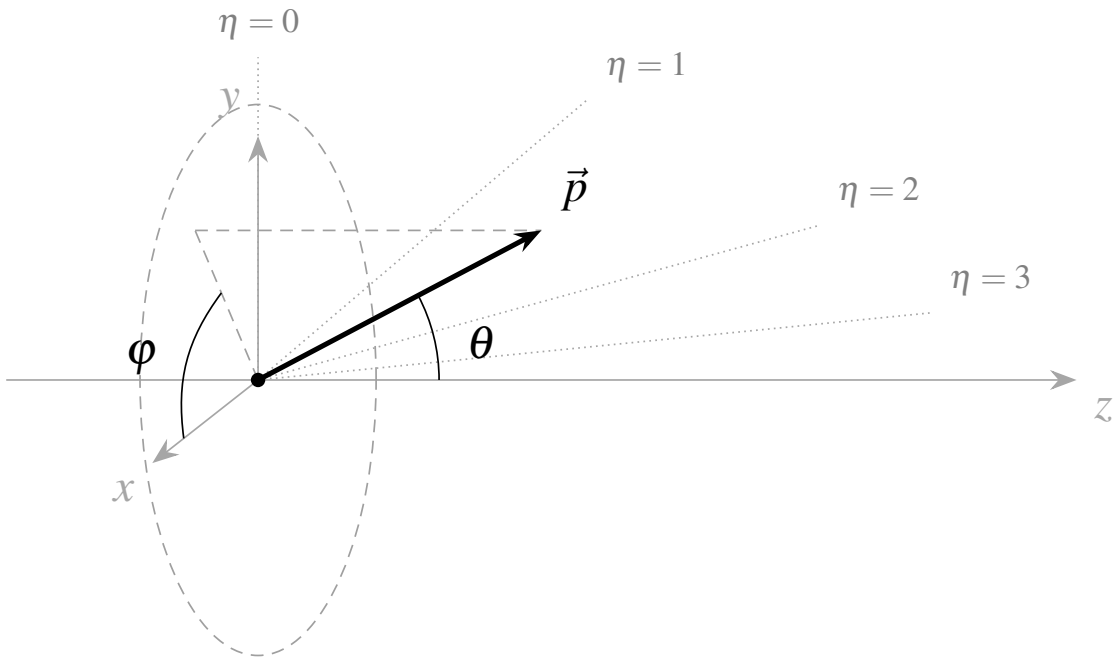
\begin{figure}[tpb]
  \centering
  \captionsetup{font=footnotesize}
  \resizebox{0.47\textwidth}{!}{
  \begin{tikzpicture}[
      >={Stealth[length=2.2mm]},
      scale=1.3,
      axis/.style   = {gray!70, thin},
      guide/.style  = {densely dashed, gray!75, thin},
      etaray/.style = {thin, black!35, densely dotted},
      lbl/.style    = {font=\small},
      slbl/.style   = {font=\scriptsize}
    ]

    \draw[etaray] (0,0) -- (90:2.05)   node[slbl,black!50,above]       {$\eta = 0$};
    \draw[etaray] (0,0) -- (40.4:2.75) node[slbl,black!50,above right] {$\eta = 1$};
    \draw[etaray] (0,0) -- (15.4:3.70) node[slbl,black!50,above right] {$\eta = 2$};
    \draw[etaray] (0,0) -- (5.7:4.30)  node[slbl,black!50,above right] {$\eta = 3$};

    \draw[axis,->] (-1.6,0) -- (5.2,0) node[below right,lbl] {$z$};

    \draw[guide] (0,0) ellipse (0.75 and 1.75);

    \draw[axis,->] (0,0) -- (-0.672,-0.528) node[below left,lbl] {$x$};
    \draw[axis,->] (0,0) -- (0,1.55)        node[above left,lbl] {$y$};

    \coordinate (O) at (0,0);
    \coordinate (P) at (1.8,0.95);          %

    \draw[guide] (O) -- (-0.4,0.95);        %
    \draw[guide] (-0.4,0.95) -- (P);

    \draw[->,very thick] (O) -- (P) node[above right,lbl] {$\vec{p}$};

    \draw[thin] (1.15,0) arc (0:27.83:1.15);
    \node[lbl] at (1.42,0.24) {$\theta$};

    \draw[thin] (-0.472,-0.371) to[bend left=22] (-0.233,0.553);
    \node[lbl] at (-0.74,0.14) {$\varphi$};

    \fill (O) circle (1.3pt);

  \end{tikzpicture}}

  \caption[Kinematic variables]{Angles describing the direction of a produced particle. The beam defines
the $z$ axis, $\theta$ is the polar angle and $\varphi$ the azimuthal angle of
$\vec{p}$ projected onto the transverse plane. The dotted lines relate $\theta$
to the pseudorapidity}
  \label{fig:kinematics}
\end{figure}

It is also useful to define the pseudo-rapidity
\begin{align}
    \eta &= \frac{1}{2} \ln \left(\frac{|\vec{p}|+p^z}{|\vec{p}|-p^z}\right),
\end{align}
which is used to specify the three-momentum in terms of ($p_T$, $\varphi$, $\eta$) when the particles mass is unknown. The pseudorapidity is also related to the polar angle $\theta$
\begin{equation}
    \eta = -\ln \left (\tan \left(\frac{\theta}{2}\right) \right),
\end{equation}
and it is illustrated together with the other angles in \cref{fig:kinematics}.

\subsection{Centrality classification}\label{subsec:centrality-classification}

Different events will have a different volume and shapes for the interacting region, which will change the observed particle production.
Thus, the events are grouped by how much the nuclei overlap in the collision, and those groups are called centrality classes. 

\begin{figure}[h!]
    \centering
    \includegraphics[width=0.85\linewidth]{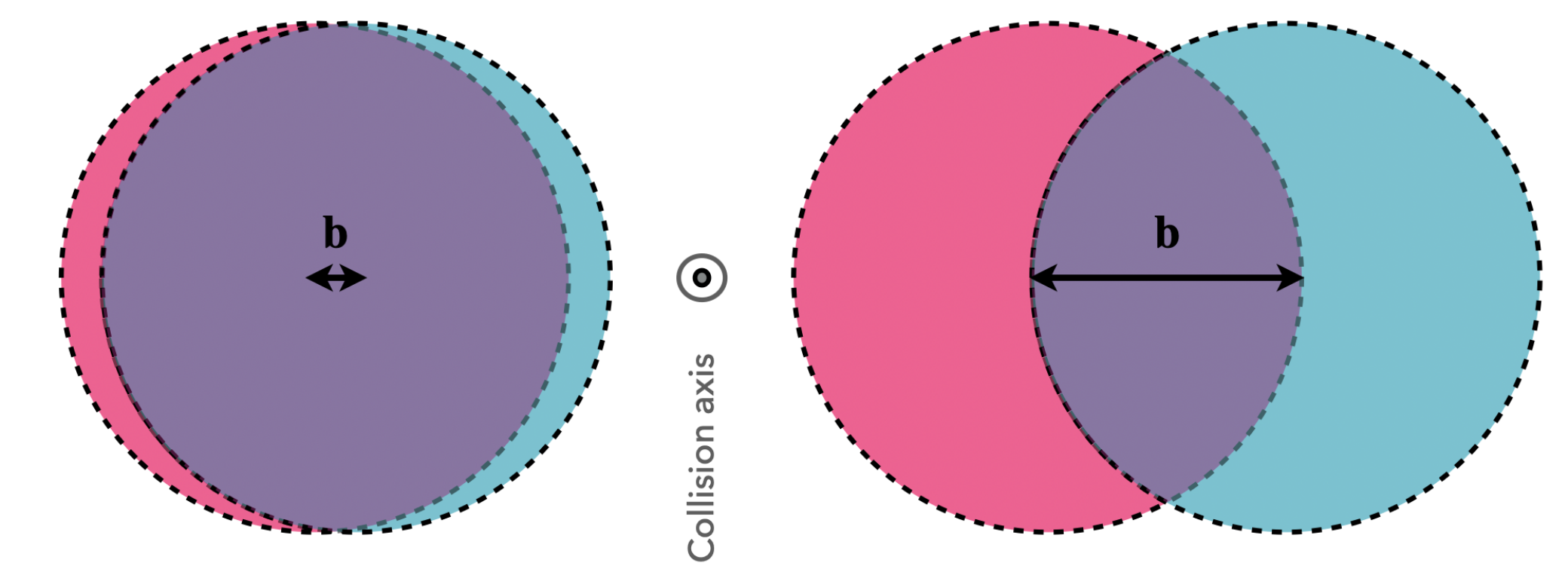}
    \captionsetup{font=footnotesize}
    \caption[Overlapping nuclei illustration]{Illustration comparing two possible overlapping nuclei configurations seen along the collision axis. On the left, a more central collision; on the right, a more peripheral one.}
    \label{fig:overlap}
\end{figure}

The natural parameter that quantifies the overlap between nuclei is the impact parameter, as illustrated in \cref{fig:overlap}. Then, the ``true'' centrality for a collision with impact parameter $b$ can be defined as \cite{ALICE:2013hur}
\begin{equation}
    c = \frac{1}{\sigma}\; \int^b_0 \; \frac{\diff\sigma}{\diff b'}\,\diff b',
\end{equation}
where $\sigma$ is the nucleus--nucleus cross section and $\diff\sigma/\diff b$ its distribution. Thus, the centrality $c$ represents the fraction of the total cross section originating from impact parameters smaller than $b$.

However, in the experiment it is not possible to measure the impact parameter directly, and then other quantities are used to classify the centrality. Usually, the centrality is defined in terms of the final multiplicity (particle count) $N_\mathrm{ch}$:
\begin{equation}
    c = \frac{1}{\sigma}\; \int^\infty_{N_\mathrm{ch}} \;
    \frac{\diff\sigma}{\diff N'_\mathrm{ch}}\,\diff N'_\mathrm{ch},
\end{equation}
which correlates well with the impact parameter \cite{Broniowski:2001ei}, since a small impact parameter will correspond to a large volume and a large number of produced particles.

Then, the $x\%$ of events with the highest multiplicity are said to be in the $0$--$x\%$ centrality group, so the centrality class $0$--$5\%$ corresponds to the $5\%$ of collisions with the largest particle production, the $5$--$10\%$ class to the next $5\%$, and so on.

\section{Observables}\label{sec:observables}

Observables are the tools used to study the quark--gluon plasma properties, and need to be constructed from the available information for the events, i.e., the detected particles' four-momenta.

Two collisions of the same nuclei at the same beam energy and the same impact
parameter do not produce the same final state, since the physical processes involved are
stochastic due to the quantum nature of the system. These are known as
event-by-event fluctuations.

Thus, an observable is constructed by averaging some quantity over an ensemble of events in a given centrality bin
\begin{equation}
    \langle \mathcal{O}\rangle =\frac{\sum_{i=1}^{N_{\mathrm{ev}}}w_i \mathcal{O}_i}{\sum_{i=1}^{N_{\mathrm{ev}}}w_i},
\end{equation}
where the weights $w_i$ depend on the observable.\footnote{In addition, experimental corrections can be included to account for detector effects.} Besides that, it is also possible to construct other observables by performing operations with $\langle \mathcal{O}\rangle$, and it is also possible to construct observables from the full distribution by analyzing its properties, such as width and shape.

\subsection{Multiplicity and particle distributions}\label{subsec:multiplicity-particle-distributions}

The simplest observables are the produced particle numbers (multiplicities), calculated by just counting particles in a determined phase space window defined by the kinematic cuts. The cuts are specified by 
\begin{equation}
    \mathcal{C} = \left\{ (p_T, y) \;\middle|\;
    p_T^\mathrm{min} \leq p_T \leq p_T^\mathrm{max}, \;\;
    y^\mathrm{min} \leq y \leq y^\mathrm{max} \right\},
\end{equation}
and when the mass of the particle is unknown or for all charged particles, $y$ can be replaced by $\eta$.

In addition, multiplicities can be of some determined particle species or the total (charged) particle number, and in the average, the weight is $w_i = 1$. As an example, the total charged multiplicity for a given cut $\mathcal{C}$ is then
\begin{equation}
    \left\langle N_\mathrm{ch} \right\rangle
    = \frac{1}{N_\mathrm{ev}} \sum_\mathrm{ev} \sum_{s} N_s(\mathcal{C}),
\end{equation}
where $N_s(\mathcal{C})$ is the number of particles of species s inside $\mathcal{C}$ and s runs over the charged species $\pi^\pm$, $K^\pm$, $p$, $\bar{p}$, \dots

\subsubsection{Rapidity and pseudorapidity distribution}\label{subsubsec:rapidity-pseudorapidity-distribution}

Other simple observables are the particle distributions, where particles of some species are counted and distributed according to a desired property. It is possible to count particles and bin them according to their rapidity and then construct the rapidity distribution $\diff N/\diff y$.

Since the rapidity depends on the mass, $\diff N/\diff y$ is usually calculated for identified particles, where the mass is known. It is also possible to calculate distributions in the pseudorapidity, which is useful for groups of particles with different masses or when the mass is unknown. It is usual to calculate $\diff N_\mathrm{ch}/\diff \eta$, the distribution of all charged particles. The two distributions are related by the Jacobian of the transformation
$y \to \eta$,
\begin{equation}
    \frac{\diff N}{\diff \eta}
    = \sqrt{1 - \frac{m^2}{m_T^2 \cosh^2 y}} \; \frac{\diff N}{\diff y},
\end{equation}
which reduces to unity in the massless limit $m \ll p_T$, where $y \to \eta$.

\subsubsection{Transverse momentum distribution}\label{subsubsec:transverse-momentum-distribution}
The Lorentz invariant particle momentum distribution is given by
$E \diff^3N/\diff p^3$. Writing the momentum volume element in cylindrical
coordinates, $\diff^3 p = p_T \diff p_T \diff p_z \diff \varphi$, this quantity becomes
\begin{equation}
    E\frac{\diff^3 N}{\diff p^3}
    = E \frac{\diff^3 N}{p_T \diff p_T \diff p_z \diff \varphi}.
\end{equation}
Using that
\begin{equation}
    \frac{\diff p_z}{\diff y} = E,
\end{equation}
which follows directly from $p_z = m_T \sinh y$ and $E = m_T \cosh y$, one finds the
invariant distribution
\begin{equation}
    E \frac{\diff^3 N}{\diff p^3}
    = \frac{\diff^3 N}{p_T \diff p_T \diff y \diff \varphi}.
\end{equation}
If the distribution is azimuthally symmetric, the integration over $\varphi$ yields a
factor of $2\pi$, and one obtains the invariant
yield\footnote{Sometimes this expression is written as
$\diff^2 N / 2\pi m_T \diff m_T \diff y$.}
\begin{equation}
    \label{eq:dndpt-distr}
    \frac{\diff^2 N}{2\pi p_T \diff p_T \diff y},
\end{equation}
obtained by counting particles in a given $y$ window and binning them in transverse
momentum. The shape of the curve is strongly correlated with the effective temperature of decoupling \cite{Schnedermann:1993ws}.

\subsubsection{Mean transverse momentum}\label{subsubsec:mean-transverse-momentum}

It is also important to define the mean transverse momentum $\langle p_T \rangle$,
which is the first moment of the distribution in \cref{eq:dndpt-distr}. For a
particle species $s$ within a kinematic cut $\mathcal{C}$, the mean $p_T$ of a
single event $e$ is
\begin{equation}
    \langle p_T \rangle^{(e)}_s =
    \frac{1}{N_s^{(e)}(\mathcal{C})} \sum_{i \,\in\, \mathcal{C}} p_T^{\,i},
    \label{eq:meanpt-event}
\end{equation}
where the sum runs over the particles of species $s$ that fall inside the cut in
that event, and $N_s^{(e)}(\mathcal{C})$ is the corresponding multiplicity.

\begin{figure}[h!]
    \centering
    \includegraphics[width=1\linewidth]{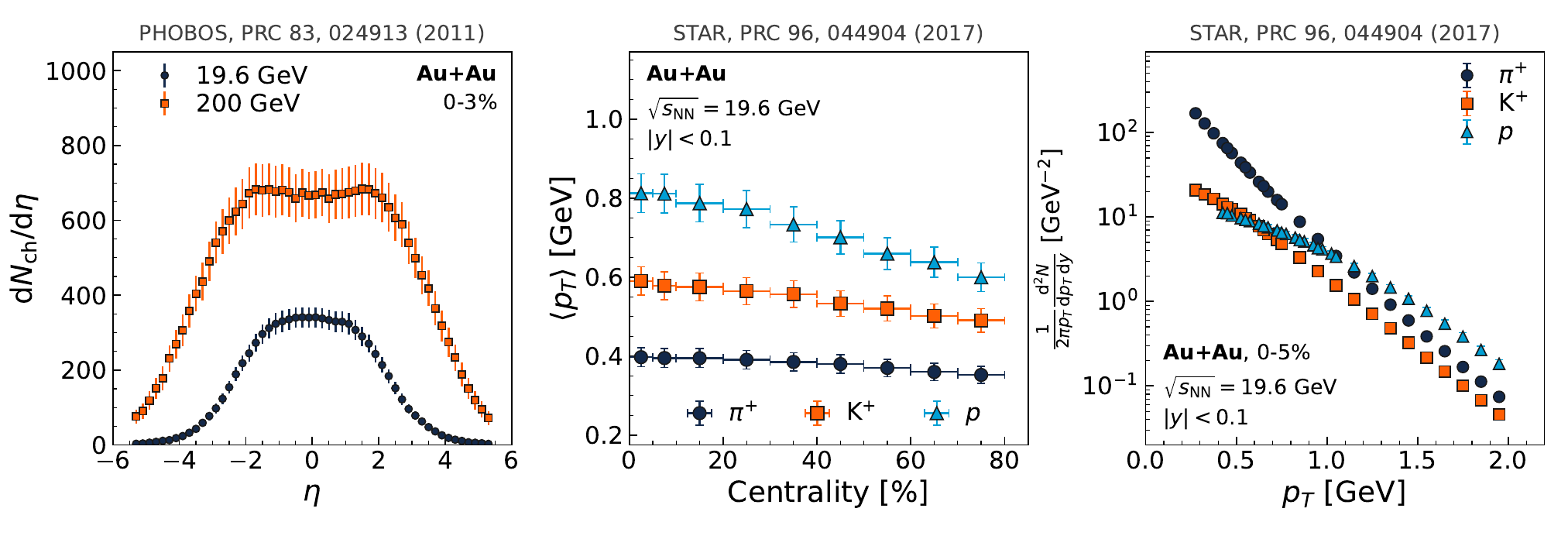}
    \captionsetup{font=footnotesize}
    \caption[Experimental observables]{Experimental data for Au--Au collisions. On the left, the pseudorapidity
distribution for two energies, where at the higher energy the distribution
develops a flat plateau, which narrows as the energy decreases. In the center,
the $\langle p_T \rangle$ for different species, showing the mass ordering
between them. On the right, the $p_T$ distribution of \cref{eq:dndpt-distr}
and the different shapes for different species. Data from PHOBOS~\cite{PHOBOS:2010eyu} and STAR~\cite{STAR:2017sal}.}
    \label{fig:rhic-observables}
\end{figure}

The
ensemble value is then V by averaging over events, 
\begin{equation}
    \langle p_T \rangle_s =
    \frac{\displaystyle \sum_{e} N_s^{(e)}(\mathcal{C}) \,
          \langle p_T \rangle^{(e)}_s}
         {\displaystyle \sum_{e} N_s^{(e)}(\mathcal{C})} ,
    \label{eq:meanpt-ensemble}
\end{equation}
where the weight is the event multiplicity. Examples of some of these quantities measured at RHIC for Au+Au collisions can be found in \cref{fig:rhic-observables}.

\subsection{Anisotropic flow}\label{subsec:anisotropic-flow}

The strongly interacting nature of the quark-gluon plasma also has the effect of carrying the information about the initial state of the collision to the final particles. The differences in the fireball shape will cause different pressure gradients in the matter, which will accelerate the QGP unevenly, resulting in azimuthal momentum anisotropy.

\begin{wrapfigure}{L}{0.48\textwidth}
    \centering
    \includegraphics[width=1\linewidth]{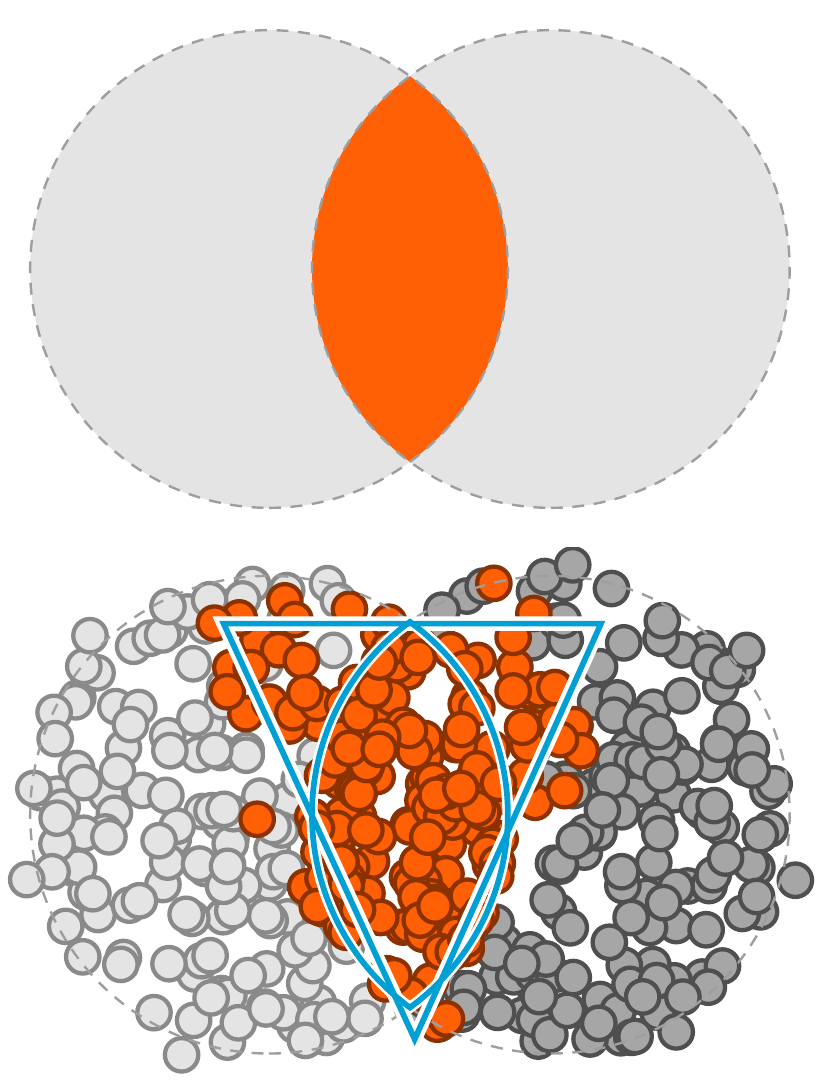}
    \captionsetup{font=footnotesize}
    \caption[Anisotropic flow origin illustration]{Illustration of nuclei colliding seen in the transverse plane. On the top, the shape of the fireball is approximated by the geometrical superposition of two spheres. On the bottom, the nuclei are represented in the Glauber approximation. In blue, it is possible to see the overlap region shape and nucleon fluctuations which will originate $v_2$ and $v_3$.}
    \label{fig:v2v3}
\end{wrapfigure}
This effect can be quantified by expanding the invariant particle distribution in
$\varphi$ in a Fourier series
\begin{equation}
    E \frac{\diff^3N}{\diff p^3}
    = \frac{\diff^3 N}{p_T \diff p_T \diff y \diff\varphi}
    = \frac{\diff^2 N}{2\pi p_T \diff p_T \diff y}
      \left[1 + \sum\limits_{n=1}^\infty 2v_n
      \cos\left(n\left(\varphi_p - \psi_n\right)\right)\right],
\end{equation}
where the coefficients $v_n$ are the anisotropic flow, $\varphi_p$ the particle
azimuthal angle and $\psi_n$ the reference plane angle.

For $n \geq 2$, the order of the harmonic is associated with different geometric
shapes present in the initial condition: $v_2$ is associated with the elliptic deformation of the overlap region, $v_3$ with the triangular, $v_4$ with a quadrangular deformation, and so on. The higher the order of the harmonic, the more complex it gets, since the different geometric shapes start to mix; $v_4$ itself will get contributions from the almond shape that generated $ v_2$. The $v_1$ coefficient has a different origin from the others, being generated by a longitudinal asymmetry of the fireball.

For non-central collisions, as illustrated in \cref{fig:v2v3}, it is evident that for spherical nuclei, $v_2$ is generated by the shape of the overlapping region. On the other hand, it is also clear that, for ultracentral collisions ($b\approx 0$), $v_2$ should be zero in this simplified model of considering just the geometrical superposition. However, this is not what is observed: the measured $v_2$ remains finite and becomes comparable to $v_3$ in the most central events \cite{CMS:2013wjq}. The same argument could be made for $v_3$ and all odd harmonic flows, which are related to shapes that cannot be generated by this overlapping region simplification. The non-zero values of odd harmonics and central collisions even harmonics can be explained as generated by the fluctuations of the initial shape of the collision.

This can be better understood using the Glauber approximation \cite{Glauber1959,Miller:2007ri},\footnote{The details of the Glauber model will be discussed in the next chapter.} where it is possible to define the spectator nucleons as the nucleons
which do not interact and the participant nucleons as the ones 
which have interacted at least once. Thus, the fluctuations in initial shape have their origin in fluctuations in the nucleon positions, as illustrated in \cref{fig:v2v3}, which are one of the sources of the event-by-event fluctuations discussed above. In addition, nuclei that are not spherical (deformed) can also have non-trivial contributions to the flow due to their geometry.

The existence of a positive elliptic flow is a signal of quark-gluon plasma
collectivity and its strongly interacting nature, and it was one of the main pieces
of evidence of the QGP formation \cite{STAR:2004jwm}.

There are two main ways to calculate the anisotropic flow, the event plane method and the cumulants method.

\subsubsection{Event plane method}\label{subsubsec:event-plane-method}
The event
plane (EP) method is the most direct one. First, it is necessary to calculate
the reference plane angle summing over the desired particles
\begin{equation}
    \psi_n = \frac{1}{n} \arctan
    \left[\frac{\sum\limits_{i \in \mathcal{C}} \sin (n\varphi_i)}
               {\sum\limits_{i \in \mathcal{C}} \cos (n\varphi_i)}\right],
\end{equation}
and then it is possible to write $v_n$ as
\begin{equation}
    v_n = \frac{1}{M} \sum\limits_{i \in \mathcal{C}}
    \cos \left(n\left(\varphi_i - \psi_n \right)\right),
\end{equation}
where $M$ is the multiplicity of the desired particles.

The disadvantage of this method is carrying uncertainties from the $\psi_n$
calculation, which is reconstructed from a finite number of particles and therefore
requires a resolution correction, and being sensitive to non-flow effects, such
as jets and particle decays. The event plane method can also be generalized for  the differential flow $v_n(p_T)$ and $v_n(\eta)$.

\subsubsection{Cumulant method}\label{subsubsec:cumulant-method}

The difference in the pressure gradients will correlate particles in $\varphi$, and
this can be used to extract the flow information using the cumulant method
\cite{Bilandzic:2010jr}. For that, it is useful to calculate the flow vector
($Q_n$) for each event summing over particles in a given cut $\mathcal{C}$,
\begin{equation}
    Q_n = \sum\limits_{i \in \mathcal{C}} e^{in\varphi_i}.
\end{equation}

Then, the $2$-particle and $4$-particle correlations are defined by
\begin{align}
    \langle 2 \rangle_n &= \left\langle e^{in(\varphi_1-\varphi_2)}\right\rangle
    = \frac{|Q_n|^2-M}{M(M-1)}, \\
    \langle 4 \rangle_n &=
    \left\langle e^{in(\varphi_1+\varphi_2-\varphi_3-\varphi_4)}\right\rangle
    \nonumber \\
    &= \frac{|Q_n|^4 + |Q_{2n}|^2
       - 2 \,\mathrm{Re}\!\left[Q_{2n}(Q_n^*)^2\right]}
      {M(M-1)(M-2)(M-3)}
    - \frac{2\left[2(M-2)|Q_n|^2 - M(M-3)\right]}{M(M-1)(M-2)(M-3)},
\end{align}
where $M$ is the multiplicity of the desired particles within $\mathcal{C}$. The average here is the average over all particles from the same event. It is
also possible to extend this to correlations of any other even number of particles.

The average $m$-particle correlation over multiple events can be calculated as
\begin{equation}
    \left\langle \langle m \rangle_n \right\rangle =
    \frac{\sum_{i=1}^{N_{\mathrm{ev}}}\; w_i \; \langle m \rangle_n}
         {\sum_{i=1}^{N_{\mathrm{ev}}}\; w_i},
\end{equation}
where the outer average represents the average over events and the inner average over particles from the same event. The weight in the equation is not universal: some experiments and data have $w_i=1$, but it is
also common to find \cite{Bilandzic:2010jr,Gardim:2016nrr}
\begin{align}
    w_i &= M(M-1) \qquad &&\mathrm{if\ calculating\ } \langle 2 \rangle,\\
    w_i &= M(M-1)(M-2)(M-3) \qquad &&\mathrm{if\ calculating\ } \langle 4 \rangle.
\end{align}

In the absence of non-flow correlations, the $\left\langle \langle m \rangle_n
\right\rangle$ can be identified as the $m$-th moment of the $v_n$ distribution over
events \cite{Borghini:2001vi}. Then, the flow is given by the cumulants of the
distribution
\begin{align}
    v_n\left\{2\right\}&=\sqrt{\langle v_n^2\rangle},\\
    v_n\left\{4\right\}&=\sqrt[4]{2\langle v_n^2\rangle^2-\langle v_n^4\rangle},
\end{align}
and can be extended to higher order cumulants.

\subsubsection{Particles of interest}\label{subsubsec:particles-interest}

The correlations shown so far were built from all the particles inside some
kinematic cut, but in principle it is possible to construct any desired correlation, such as correlating particles from different
cuts, one particle with multiple particles and so on. Thus, it is possible to
generalize the method to calculate the flow for a particle of interest (POI), which
can be a particle within a specific pseudorapidity $\eta$ or $p_T$ window, or of a
given species $P$ \cite{Bilandzic:2013kga}.

Then, it is possible to correlate the POI with some reference (REF). As an example,
generically it is possible to write for the $2$-particle correlation
\begin{equation}
    v_n^\mathrm{POI}\{2\} =
    \frac{\left\langle v_n^\mathrm{POI} \, v_n^\mathrm{REF} \,
          \cos \left[n \left(\psi_n^\mathrm{REF} - \psi_n^\mathrm{POI}\right)\right]
          \right\rangle}
         {v_n^\mathrm{REF}\{2\}}.
    \label{eq:vn-poi}
\end{equation}
Taking the POI to be the particles within a given $p_T$ bin and the REF to be all
the particles within the cut $\mathcal{C}$, one obtains the $p_T$ differential flow
\begin{equation}
    v_n(p_T)\{2\} =
    \frac{\left\langle v_n(p_T) \, v_n \,
          \cos \left[n \left(\psi_n - \psi_n(p_T)\right)\right]\right\rangle}
         {v_n\{2\}}.
    \label{eq:vn-differential}
\end{equation}
The same holds for any other choice of POI, such as a rapidity window or a given
particle species. It is also possible to correlate two particles of interest and
calculate $v_n^\mathrm{2POI}$, as well as to construct the
$4$-particle correlation using different combinations (such as $1$ POI and $3$ REF,
$2$ POI and $2$ REF, and so on).

It is also possible to generalize the expressions for the POI flow using flow
vectors, by calculating the POI flow vector for particles of species $P$ within a
given $\eta$ and $p_T$ bin as $Q_n(p_T,\eta,P)$, and correlating it with the
reference flow vector $Q_n$ \cite{Bilandzic:2013kga}.

\subsubsection{Flow correlations}\label{subsubsec:flow-correlations}

It is also possible to construct other observables using the flow. The simplest ones
are just ratios between different quantities, and the most common are
\cite{Gardim:2016nrr}
\begin{equation}
    \frac{v_n\{2\}}{v_m\{2\}}, \qquad \qquad \frac{v_n\{2\}}{v_n\{4\}}.
\end{equation}

Other observables that contain information about the flow distribution
\cite{Bilandzic:2013kga,Gardim:2016nrr} are the symmetric cumulants
\begin{equation}
    \mathrm{SC}(n,m) = \langle v^2_n v^2_m \rangle
    - \langle v^2_n \rangle \langle v^2_m \rangle,
\end{equation}
and the normalized symmetric cumulants
\begin{equation}
    \mathrm{NSC}(n,m) = \frac{\langle v^2_n v^2_m \rangle
    - \langle v^2_n \rangle \langle v^2_m\rangle}
    {\langle v^2_n\rangle \langle v^2_m\rangle},
\end{equation}
both defined for $n \neq m$. In addition, plane correlations can also be constructed
and have been measured experimentally \cite{ATLAS:2014ndd}. One example of a
$2$-plane correlation is \cite{Gardim:2016nrr,Bilandzic:2020csw}
\begin{equation}
    \left\langle \cos\left[4\left(\Psi_2 - \Psi_4\right)\right]\right\rangle_\mathrm{SP}
    = \frac{\left\langle v_2^2\, v_4\,
      \cos\left[4\left(\Psi_2 - \Psi_4\right)\right]\right\rangle}
      {\sqrt{\left\langle v_2^4 \right\rangle \left\langle v_4^2 \right\rangle}}.
\end{equation}

Besides the correlations between flow harmonics, it is also possible to correlate
the flow with the transverse momentum. One interesting correlator is the Pearson
correlator between $v^2_n$ and $[p_T]$, since it is very sensitive to the nuclear
geometry \cite{Jia:2021qyu,Giacalone:2020dln},
\begin{align}
\label{eq:rhon}
    \rho_n = \frac{\langle v^2_n [p_T] \rangle
    - \langle v_n^2 \rangle \langle [p_T]\rangle}{\sigma_{v_n^2}\sigma_{p_T}}\,,
\end{align}
where $[p_T]$ is the mean transverse momentum of a single event, and
\begin{equation}
\label{eq:sigmavn}
    \sigma_{v_n^2} = \sqrt{\langle v^4_n\rangle - \langle v^2_n\rangle^2},
\end{equation}
\begin{equation}
\label{eq:sigmapt}
    \sigma_{p_T} = \sqrt{\langle [p_T]^2\rangle - \langle [p_T]\rangle^2}.
\end{equation}

\subsection{Cumulants and fluctuations}\label{subsec:cumulants-fluctuations}

Besides the averages, there is much information on the distribution functions of the observables, such as discussed for the flow cumulants. The same idea can be applied to other quantities, and observables related to fluctuations are expected to show sensitivity to the critical point, since long-range fluctuations caused by the large correlation length should appear.

\subsubsection{Conserved charge cumulants}\label{subsubsec:conserved-charge-cumulants}

Due to the event-by-event fluctuations, an observable will follow a probability distribution; here, we are particularly interested in the multiplicity distribution over events. Information about the shape of a statistical distribution can be quantified by the moments of the distribution
\begin{equation}
    \mu_n = \langle N^n\rangle_{\mathrm{events}},
\end{equation}
where $N$ is the multiplicity of the desired particle species.

The moments of the distribution can also be understood as the coefficients of the moment generating function expansion, defined as \cite{Asakawa:2015ybt}
\begin{equation}
\label{eq:mgf}
    \langle e^{zN}\rangle_{\mathrm{events}} = \sum\limits^\infty_{n=0} \mu_n \frac{z^n}{n!}.
\end{equation}
However, it is more common to quantify the shape through the cumulants. For that, we define the cumulant generating function
\begin{equation}
    \mathrm{CGF}(z) = \ln \left\langle e^{zN}\right\rangle_\mathrm{ev}
    =  \sum\limits^\infty_{n=1} C_n \frac{z^n}{n!}.
\end{equation}

Then, the cumulants can be calculated by
\begin{equation}
    C_n = \frac{\diff^n \mathrm{CGF}(z)}{\diff z^n} \bigg |_{z=0}.
\end{equation}
Calculating the derivatives, it is possible to write an explicit expression for the cumulants in terms of the moments

\begin{align}
    C_1 &= \mu_1 = \left\langle N \right\rangle_\mathrm{ev}, \\
    C_2 &= \mu_2 - \mu_1^2
         = \left\langle \delta N^2 \right\rangle = \sigma^2, \\
    C_3 &= \mu_3 - 3\mu_2\mu_1 + 2\mu_1^3
         = \left\langle \delta N^3 \right\rangle, \\
    C_4 &= \mu_4 - 4\mu_3\mu_1 - 3\mu_2^2 + 12\mu_2\mu_1^2 - 6\mu_1^4
         = \left\langle \delta N^4 \right\rangle
           - 3\left\langle \delta N^2 \right\rangle^2,\\
        &\dots \nonumber
\end{align}
In the equations, $\delta N \equiv N - \langle N \rangle_\mathrm{ev}$ is the deviation from average, and the calculation can be extended for higher orders.

\begin{figure}[h!]
    \centering
    \includegraphics[width=1\linewidth]{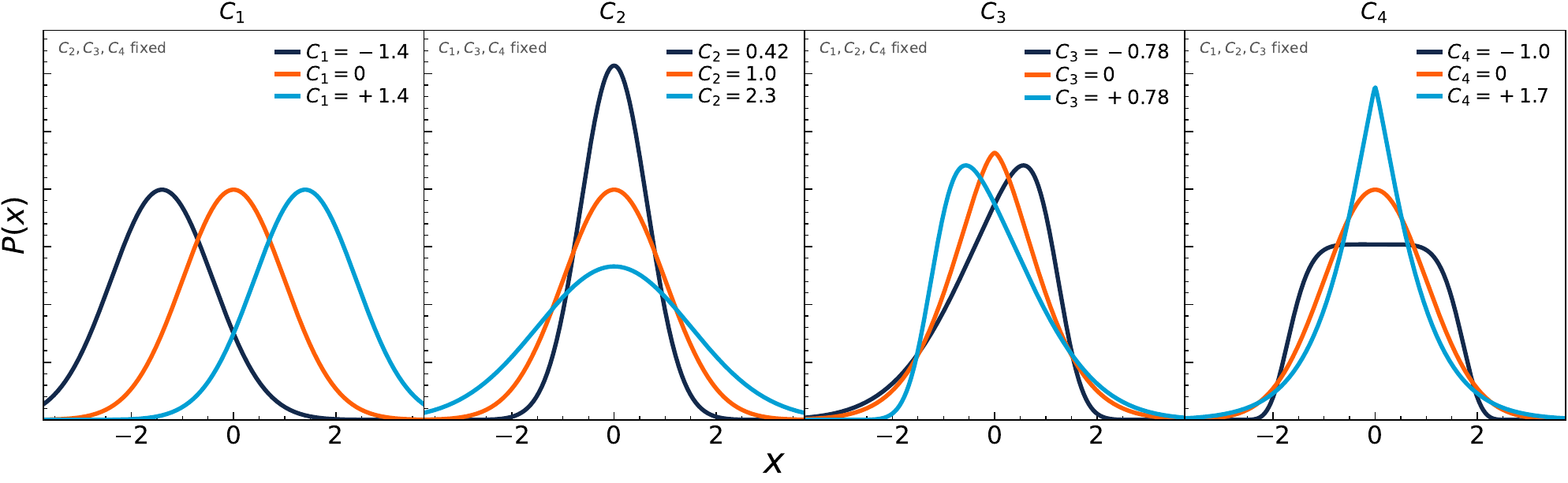}
    \captionsetup{font=footnotesize}
    \caption[Cumulants and distribution shape]{Illustration showing different generic probability distributions and their shape relation to the cumulants. On the first panel, $C_1$ shows the same distribution with different means, and the second shows how $C_2$ is related to the width. The third panel shows $C_3$ and the distribution skewness and $C_4$ the different relation between peak and tails. In all panels, the distributions share all cumulants except the one being varied. }
    \label{fig:cumu-shape}
\end{figure}

Each cumulant can be related to specific information about the underlying distribution. $C_1$ is the regular average, and $C_2$ the variance, which is related to the width of the distribution. $C_3$ is a measure of the distribution skewness, and $C_4$ about its tail behavior, as illustrated in \cref{fig:cumu-shape}.

The net-baryon cumulant -- which can be calculated using protons and antiprotons distributions as a proxy  -- can be shown to be related to the baryon susceptibilities \cite{Asakawa:2015ybt,renan,Hirayama:2022jhv}:
\begin{equation}
    C_n = VT^3 \chi_n,
    \label{eq:cumu-volume}
\end{equation}
and thus it is expected to be highly sensitive to the presence of the critical point and to the divergence of the correlation length, with the sensitivity increasing with the order of the cumulant. As an example, it can be estimated that $C_3 \sim \xi^{4.5}$ and $C_4 \sim \xi^7$ for the $\sigma$-field model \cite{Stephanov:2008qz}.

The raw cumulants in \cref{eq:cumu-volume} carry a dependence on the volume, while the critical point dependence is on $\chi$. Thus, these kinds of cumulants will carry information about the event-by-event volume fluctuations and the regular fluctuations due to the finite particle number, which can overshadow any possible critical point effect \cite{Skokov:2012ds}.

Thus, it is also useful to calculate cumulant ratios, which cancel the volume dependence. Among them, the most common are the skewness ($S \sigma$) and the kurtosis ($K$) \cite{Luo:2017faz}
\begin{equation}
    S\sigma = \frac{C_3}{C_2}, \qquad
    \kappa\sigma^2 = \frac{C_4}{C_2},
    \label{eq:cumulant_ratios}
\end{equation}
where $S = C_3/C_2^{3/2}$ and $\kappa = C_4/C_2^{2}$ are the skewness and
kurtosis.  Other ratios can also be calculated, such as
\begin{equation}
    \frac{C_3}{C_1}, \qquad \frac{C_2}{\langle p + \bar{p} \rangle},
\end{equation}
which are measured by STAR.

\subsubsection{Factorial cumulants}\label{subsubsec:factorial-cumulants}

Another way of quantifying a distribution is through factorial cumulants, which recently have been studied in the STAR experiment to investigate the critical point \cite{STAR:2021iop}. 

The factorial cumulants can be defined similarly to the regular cumulants, and are
obtained by making $e^{z} \to 1+z$ in \cref{eq:mgf}. The factorial moment
generating function is then \cite{Bzdak:2016sxg}
\begin{equation}
\label{eq:fmgf}
    \left\langle (1+z)^N \right\rangle_\mathrm{ev}
    = \sum\limits^\infty_{n=0} F_n \frac{z^n}{n!},
\end{equation}
where $F_n = \langle N(N-1)\cdots(N-n+1)\rangle$ are the factorial moments. The
factorial cumulants are then obtained in the same way
\begin{equation}
    \hat{C}_n = \left. \frac{\diff^n}{\diff z^n}
    \ln \left\langle (1+z)^N \right\rangle_\mathrm{ev} \right|_{z=0}.
\end{equation}
Then
\begin{align}
    \hat{C}_1 &= F_1, \\
    \hat{C}_2 &= F_2 - F_1^2, \\
    \hat{C}_3 &= F_3 - 3F_1F_2 + 2F_1^3, \\
    \hat{C}_4 &= F_4 - 4F_1F_3 - 3F_2^2 + 12F_1^2F_2 - 6F_1^4,
\end{align}
and so on.

Factorial cumulants have the advantage of being exactly zero for $n>1$ when the underlying distribution is Poisson, which is the no-correlation scenario. Therefore, any small deviation from it is easily seen \cite{Bzdak:2016sxg}.
\subsubsection{Mean $p_T$ correlations}\label{subsubsec:mean-correlations}

In addition to multiplicity fluctuations, it is also possible to look at $\langle p_T \rangle$ fluctuations, which also might be sensitive to the presence of a critical point \cite{STAR:2019dow}. This observable can also be used to extract other properties of the QGP in addition to the expected critical sensitivity.

This observable can be defined in a given cut as \cite{STAR:2019dow}
\begin{equation}
    \left\langle \delta p_{T,i}\; \delta p_{T,j} \right\rangle
    = \frac{1}{N_\mathrm{ev}} \sum_{k=1}^{N_\mathrm{ev}}
      \frac{1}{N_k \left( N_k - 1 \right)}
      \sum_{i=1}^{N_k} \sum_{\substack{j=1 \\ j \neq i}}^{N_k}
      \left( p_{T,i} - \langle\langle p_T \rangle\rangle \right)
      \left( p_{T,j} - \langle\langle p_T \rangle\rangle \right),
\end{equation}
where $N_\mathrm{ev}$ is the number of events, $N_k$ the multiplicity in the cut for the
$k$-th event, and $p_{T,i}$ the transverse momentum of the $i$-th particle in a given
event. The restriction $j \neq i$ excludes the self-correlation of each particle,
which would otherwise contribute the width of the single-particle spectrum rather
than a genuine correlation between distinct particles. The event-averaged transverse momentum is
\begin{equation}
    \langle\langle p_T \rangle\rangle =
    \frac{\sum_{k=1}^{N_\mathrm{ev}} \langle p_T \rangle_k}{N_\mathrm{ev}},
\end{equation}
with $\langle p_T \rangle_k$ the mean transverse momentum of event $k$.

Usually, what is shown is the ratio
\begin{equation}
    \frac{\sqrt{C_{p_T}}}{\langle\langle p_T \rangle\rangle}\,, \qquad
    C_{p_T} \equiv \left\langle \delta p_{T,i}\; \delta p_{T,j} \right\rangle .
    \label{eq:pt-correlator}
\end{equation}

\subsubsection{HBT interferometry}\label{subsubsec:hbt-interferometry}

Hanbury--Brown--Twiss (HBT) interferometry \cite{HanburyBrown:1956bqd}, in contrast to all the other observables presented here, gives access to the spacetime information of the final state particles. This is done by measuring correlations of identical particles originating from quantum interference \cite{Lisa:2005dd}. 

The HBT calculations provide the so-called HBT radii, which contains information about the fireball lifetime, and thus, are possibly sensitive to the effects of a first-order phase transition, where the system would
spend more time in the mixed phase, since the energy released is converted into
latent heat instead of cooling the system \cite{Rischke:1996em}.

\subsection{Hard probes}\label{subsec:hard-probes}

In the very early stages of the evolution, hard scatterings with very large
momentum transfer can happen between quarks or gluons \footnote{Parts of the physics in the hard processes can be modeled using pQCD, since the momentum scale is large.}. These interactions can
generate highly energetic particles (light quarks, gluons, photons and lepton
pairs), as well as heavy quarks, such as charm. 

The very energetic light quarks and gluons are produced in pairs, which are
back-to-back in the transverse plane due to momentum
conservation\footnote{The pair can be quark--quark, quark--gluon or gluon--gluon, and it is
also possible to produce an electroweak boson together with a quark or a gluon.}. They move through the quark--gluon plasma, losing energy
through gluon radiation and scatterings, and eventually fragment into clustered particles in a cone \cite{Pala:2025qoa}.

This is known as a jet, and the pair
production is usually referred to as a dijet. Hard scatterings are rare compared to the soft processes, and experimentally the particles originating from a jet appear as
localized deposits of energy in the calorimeters. The original jet is then reconstructed from the particles using reconstruction algorithms \cite{Cacciari:2008gp}.
  
 \subsubsection{Nuclear modification and flow}\label{subsubsec:nuclear-modification-flow}

The jet energy loss itself presupposes that a medium exists to which the particles can lose energy. One way of quantifying the medium effect is through the nuclear modification factor $R_{AA}$. 

To construct this observable, we first consider that an $A$+$A$ collision can be thought of as $N_\mathrm{coll}$ proton--proton ($p$+$p$) collisions. Then, the nuclear modification factor is 
\begin{equation}
    R_{AA}(p_T)=\frac{\diff^2 N_{AA}/\diff p_T \diff\eta}
    {N_\mathrm{coll}\,\diff^2 N_{pp}/\diff p_T \diff\eta},
\end{equation}
which can be understood as comparing the jet-produced particles in the $A$+$A$ collisions and the particles produced in a $p$+$p$ collision scaled to the $A$+$A$ event. If $R_{AA} = 1$, the jets in the ion-ion collision are just the superposition of $N_\mathrm{coll}$ $p$+$p$ collisions, while if $R_{AA} < 1$, the medium interacts with the jet, which loses energy, and this is what is observed experimentally \cite{ATLAS:2015qmb,CMS:2016xef,ALICE:2018vuu,ATLAS:2018gwx,CMS:2021vui,ALICE:2023waz}.

\begin{figure}[h!]
    \centering
    \includegraphics[width=0.85\linewidth]{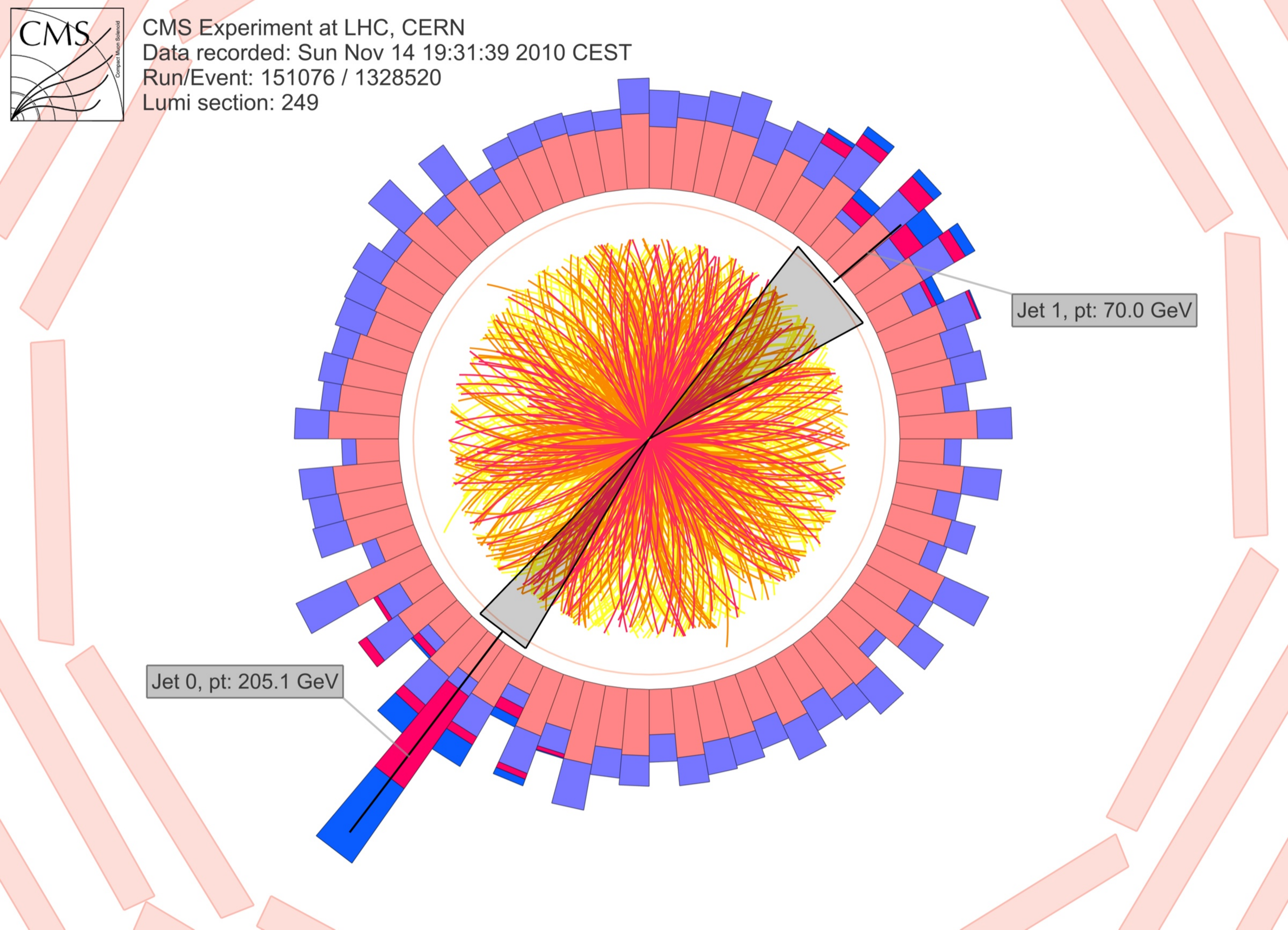}
    \captionsetup{font=footnotesize}
    \caption[Di-jets at CMS]{Experimental data of a Pb--Pb collision showing the charged particles' trajectories and the calorimeter data. There, it is possible to see the high-momentum particles of the jet. It is also possible to see the jet quenching phenomenon when comparing the two jets of the pair. Taken from~\cite{CMS:2010dijetdisplay}.}
    \label{fig:jet-cms}
\end{figure}

Since the jets originate in pairs in positions that fluctuate, each one of the jets will travel different distances and take different paths through the medium. Thus, the jet that travels more through the medium will lose more energy, and the generated particles will have lower momentum compared to the other jet. This is known as jet quenching, and it is shown experimentally in \cref{fig:jet-cms}. The jet quenching and $R_{AA} < 1$ are also evidence of the formation of the quark-gluon plasma and of its strongly interacting nature.

It is also possible to calculate flow observables for the jet particles by considering these particles as particles of interest in \cref{eq:vn-poi}, and considering the soft particles as references \cite{Noronha-Hostler:2016eow,Betz:2014cza}.

\subsubsection{Jet wake}\label{subsubsec:jet-wake}

The observables above are related to how the medium will affect the jet, but it is also interesting to look at how the jet will change the medium. As the jet moves through the medium, the energy deposited will push the matter in the jet direction due to the collective nature of the quark-gluon plasma. However, this displaced matter will create a lower-energy wake behind the jet \cite{Yang:2025dqu}. Therefore, an enhancement in particle production is expected in the jet direction, and a depletion on the opposite side. 

\begin{wrapfigure}[23]{r}{0.42\textwidth}
    \centering
    \includegraphics[width=0.40\textwidth]{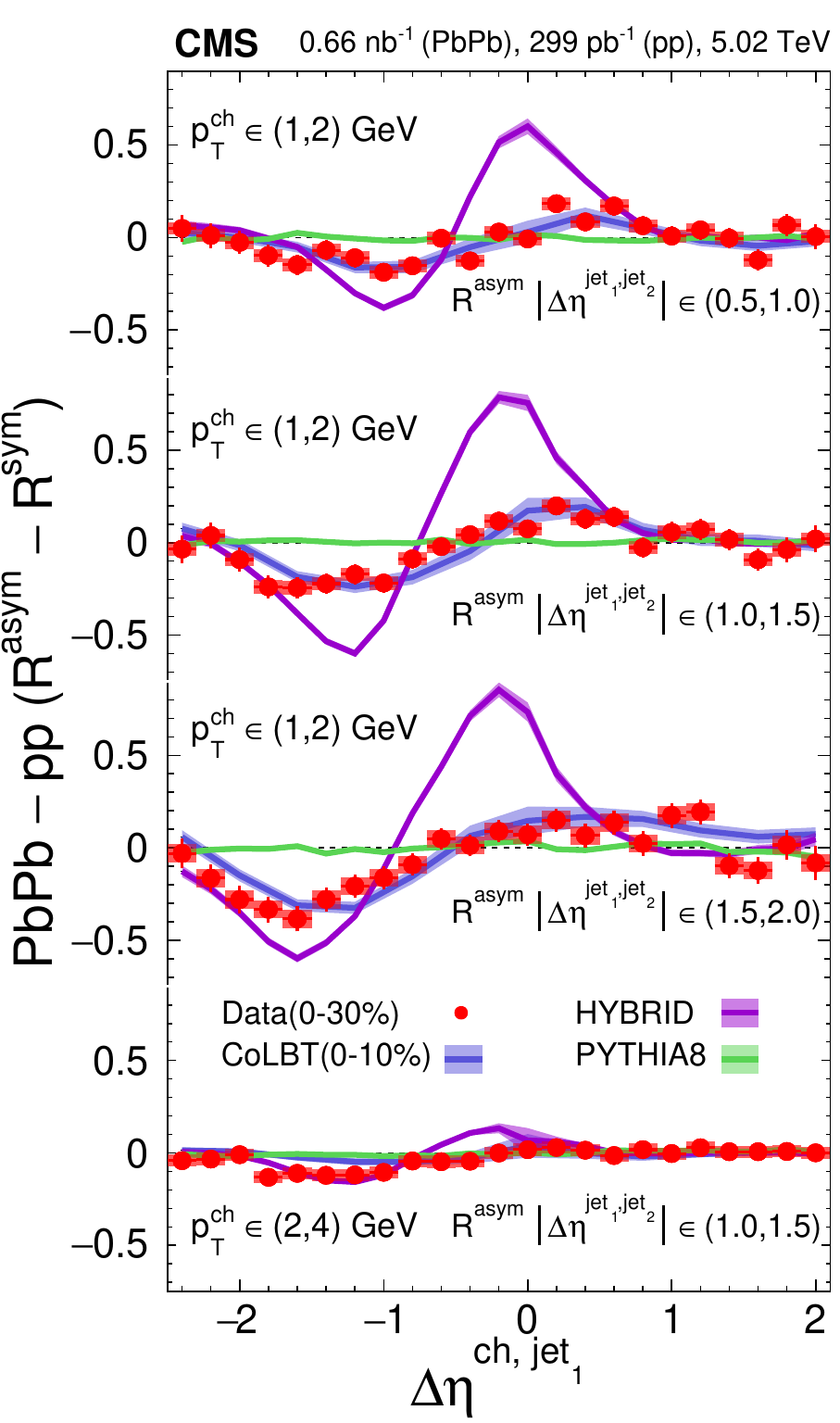}
    \captionsetup{font=footnotesize}
    \caption[Jet hadron correlation]{Difference between asymmetry measured in Pb--Pb
    and pp collisions, for dijets with a large and a small rapidity separation. The
    antisymmetric structure in the upper panels is the signal of the wake in the soft particles, which
    disappears for high $p_T$ particles (bottom
    panel). Figure from~\cite{CMS:2026mur}.}
    \label{fig:jetwake}
\end{wrapfigure}
This is not easy to observe experimentally: since the two jets are back-to-back
in azimuth, the depletion caused by one jet falls on top of the enhancement
produced by the other. An observable capable of separating them is the
jet--hadron correlation applied to dijets with a rapidity
gap~\cite{Yang:2025dqu,CMS:2026mur}.

Once the jet is determined by the reconstruction
algorithm, the remaining particles in the event are distributed in the relative
angles $\Delta\eta = \eta - \eta_{\mathrm{jet}}$ and $\Delta\varphi = \varphi -
\varphi_{\mathrm{jet}}$, and the observable is given by the distribution
\begin{equation}
    \frac{1}{N_{\mathrm{jet}}}
    \frac{\diff^2 N^{\mathrm{pair}}}{\diff \Delta\eta \, \diff \Delta\varphi},
\end{equation}
where $N_{\mathrm{jet}}$ is the number of jets. Experimentally, it needs extra
corrections to account for detector effects. Selecting dijets with a large
rapidity separation displaces the wake of one jet away from the other, and
subtracting the distribution obtained for dijets with a small separation isolates
an asymmetric structure in $\Delta\eta$. The jet wake structure should appear for soft particles, and this has recently been
measured~\cite{CMS:2026mur} and is shown in \cref{fig:jetwake}.

\section{The standard model for heavy-ion collisions}\label{sec:standard-model-heavy-ion-collisions}

The equations of state defined in the previous chapter describe QCD matter in equilibrium, and, as shown in this chapter, all observables are constructed from the final-state particles. Thus, a model describing the formation and evolution of the quark-gluon plasma and the hadronic emission is necessary to connect the equilibrium calculations to the experimental observables.

One of the main tools to explain the dynamical expansion of the quark-gluon plasma is relativistic hydrodynamics, and it is at the core of the standard model for heavy-ion collisions. The later confirmation of the strongly interacting nature of the quark-gluon plasma through the elliptic flow was considered a strong indication of the hydrodynamical behavior.

In addition to the hydrodynamical modeling of the QGP expansion, it is also necessary to model how the quark-gluon plasma is formed with all the initial state fluctuations, its thermalization, and its conversion into hadrons. The current picture of the full evolution is the following:

The nuclei are accelerated to ultra-relativistic velocities and become Lorentz contracted. Then, the nuclei collide, and there is a brief moment of pre-equilibrium dynamics until the system is assumed to thermalize. Thereafter, a hydrodynamic description is applicable and used to describe the quark-gluon plasma evolution. The QGP then goes through the hydrodynamic expansion and as the system starts cooling down, fluid regions that fall below the deconfinement temperature go from the QGP phase to the hadron gas phase. The system then enters a mixed phase (first-order phase transition) or transforms directly (Crossover), until all the QGP has transformed into Hadronic Gas.

Then, the unstable particles formed decay, and particles interact by scattering processes. Eventually, the inelastic scattering processes stop, which is called the chemical freeze-out, where abundances become fixed. After this, the system reaches a point where it is so diluted that it no longer interacts at all, which is the kinetic freeze-out, and then the particles just free-stream until they reach the detectors.
\begin{figure}[h!]
    \centering
    \includegraphics[width=\linewidth]{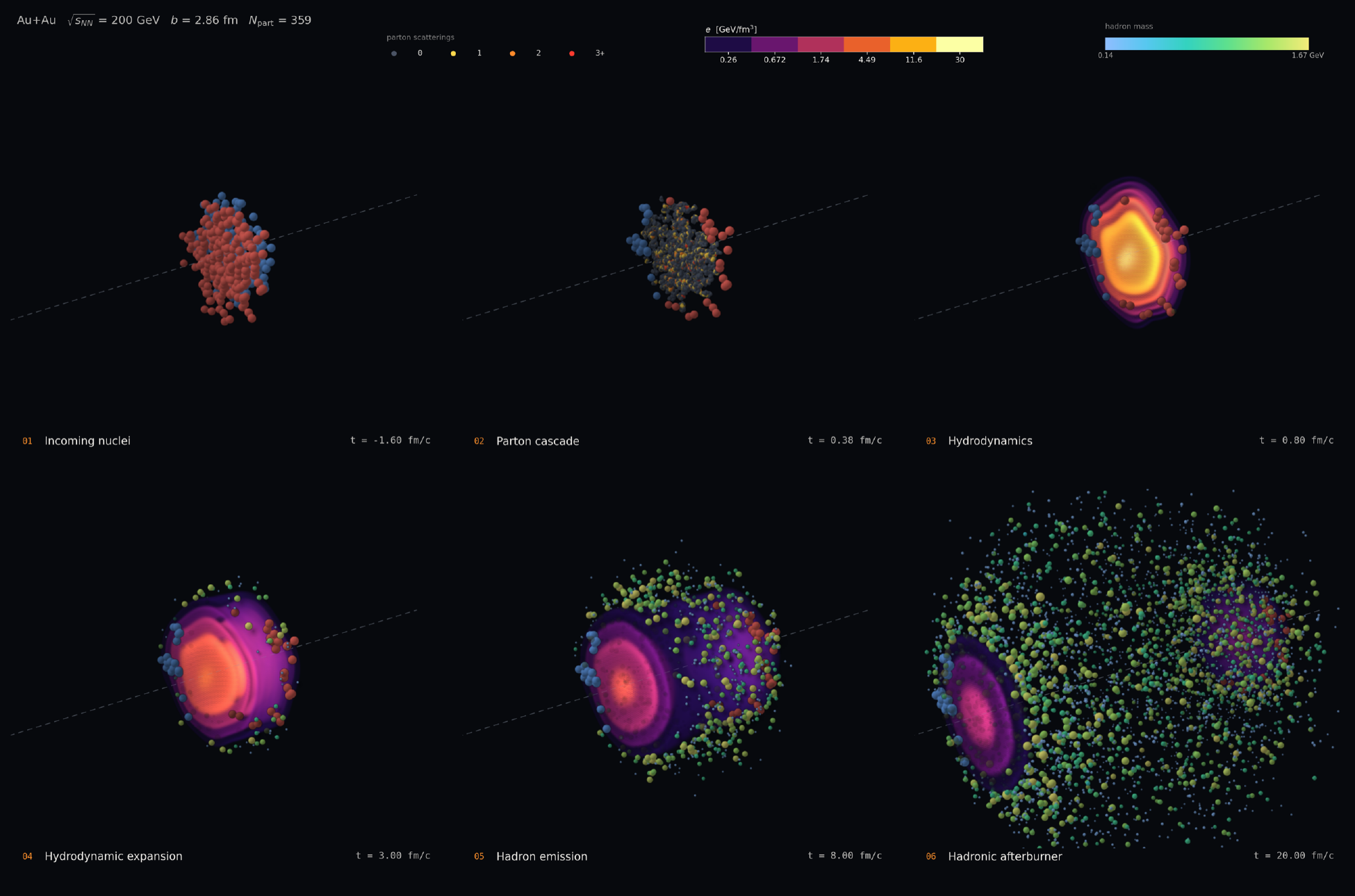}
    \captionsetup{font=footnotesize}
    \caption[Stages of a heavy-ion collision]{Stages of a heavy-ion collision simulated with The NuclearConfectionery simulation chain \cite{Pala:2025qoa}. The event shown consists of a central $Au$+$Au$ collision at $\sqrt{s_{NN}} = 200$~GeV. In the first panel, the initial nucleon positions are shown, and in the second, the partonic interactions, both generated with the Smeared-\ampt{} module. Then, the fluid goes through a hydrodynamic expansion in \ccake{} 2.0 and starts emitting particles that are sampled using BQSSampler. Parallel to this, the hadrons that were already emitted decay and interact following the \smsh{} model. At the end, the matter is almost completely made of hadrons that will travel to the detectors.}
    \label{fig:evo}
\end{figure}

\subsection{Hybrid models}\label{subsec:hybrid-models}

It is not possible to solve the equations that govern all of these processes analytically; thus, numerical models are needed to simulate the evolution of the quark-gluon plasma. These simulations try to replicate what is observed by the experiment: given a beam energy and species, the simulation goes through each one of the stages to generate the final particles.

For each one of the stages, different physics models can be used, and each of the models is usually implemented by a different code. The complete simulation chain, obtained by simulating each step separately and linking the results, is called a hybrid model. The simulations are also done in a way to simulate the event-by-event nature of the measurements~\cite{Aguiar:2000hw,Hama:2004rr,Andrade:2006yh,Takahashi:2009na,Gardim:2011qn,Gardim:2012yp,Gardim:2011xv,Noronha-Hostler:2013gga,Noronha-Hostler:2014dqa,Gardim:2016nrr}, so one needs multiple simulations to calculate observables. A full simulation chain usually consists of the following modules:
\begin{itemize}
    \item 
    \textbf{Initial state.--} The first step is the construction of an initial condition, which represents the system right after the nuclear collision. It is responsible for generating the initial condition geometry, overlap region, and determining the impact parameter, and its output is the initial value for some of the thermodynamical fields or the initial energy-momentum tensor, and it can also include the conserved charges. Usually, the collision defines the initial time in Milne coordinates, $\tau=0$.
    \item 
    \textbf{Pre-hydrodynamic stage.--} Next, there is the pre-hydrodynamics or pre-equilibrium stage. The produced system is considered to be out-of-equilibrium, and thus this step is applied so the system gets closer to equilibrium and can be better approached by a thermalized medium, where hydrodynamics can be applied. How long this stage lasts is set by the collision energy, the system size, the choice of
    initial state, and the pre-hydrodynamical model employed. This time is labeled $\tau_\mathrm{hydro}$ ( for a more detailed discussion, see \cite{Kurkela:2018vqr, NunesdaSilva:2020bfs, Gardim:2023ksn}). 
    \item 
    \textbf{Hydrodynamics.--} Then, we apply the relativistic hydrodynamic formulation, which evolves the system by solving the conservation equations for the energy-momentum tensor, charge currents, and dissipative quantities. In addition to the fields generated in the pre-equilibrium, the hydrodynamics will need the equation of state, which contains the microscopic information, as well as the transport coefficients, such as the specific shear viscosity $\eta/s$, which also comes from microscopic models, and the output is an isothermal or isoenergetic hypersurface called the switching or freeze-out surface. 
    \item
    \textbf{Particlization.--} Once the system is dilute enough, hydrodynamics is no longer valid, and the description of the system needs to switch from hydrodynamics to discrete hadrons. Usually this point is correlated with the transition temperature from the equation of state.
    To perform this switching, we apply the Cooper--Frye \cite{Cooper:1974mv} method in the switching surface to describe the particlization stage (also called hadronization sometimes). This can be solved semi-analytically by solving integrals over the surface, but most of the time the particles are actually sampled using Monte-Carlo methods from the surface.
    \item
    \textbf{Scattering and decays.--} The hadrons formed interact and decay in this hadron gas phase. Some simulations only decay the unstable particles, but it is also possible to simulate the hadronic interactions and the gas expansion until it reaches the detectors. Both approaches yield a particle list, in which the final particle species and momentum are listed. In simulations, in contrast to the experiment, we have the full information such as all the species as well as the emission positions and times. 
    \item
    \textbf{Jet energy loss.--} It is also possible to simulate the jet production and its interaction with the medium. The back-to-back jets are formed in the initial stages of the collision, and it begins to interact with the medium at $\tau_\mathrm{form}$, known as the formation time. Then, the jets will travel and lose energy to the medium, and will decouple at a given temperature, and their final particles will be generated by the simulation. The way that the energy is lost to the medium is model dependent, and several models exist for this \cite{Zapp:2013vla,Cao:2016gvr,Schenke:2009gb,Betz:2014cza}. As discussed before, the jet will also affect the medium, and the fluid back-reaction can be coupled to the jet energy loss model and included in the hydrodynamical evolution.
    \item 
    \textbf{Observables.--} Given a particle list generated by the numerical modules, the observables are calculated following the experimental methods \begin{equation}
    \langle \mathcal{O}\rangle =\frac{\sum_{i=1}^{N_{\mathrm{ev}}}w_i \mathcal{O}_i}{\sum_{i=1}^{N_{\mathrm{ev}}}w_i},
\end{equation}
and the errors are estimated by the jackknife variance
\begin{equation}
    \sigma^2\!\left(\langle \mathcal{O}\rangle\right)
    = \frac{N_\mathrm{ev}-1}{N_\mathrm{ev}}
      \sum_{j=1}^{N_\mathrm{ev}}
      \left( \langle \mathcal{O}\rangle_j
      - \overline{\langle \mathcal{O}\rangle}\right)^2,
\end{equation}
where
\begin{equation}
    \langle \mathcal{O}\rangle_j
    = \frac{\sum_{i\neq j}^{N_\mathrm{ev}} w_i \mathcal{O}_i}
           {\sum_{i\neq j}^{N_\mathrm{ev}} w_i}
\end{equation}
is the average calculated by removing a single event $j$, and
\begin{equation}
    \overline{\langle \mathcal{O}\rangle}
    = \frac{1}{N_\mathrm{ev}}\sum_{j=1}^{N_\mathrm{ev}}
      \langle\mathcal{O}\rangle_j
\end{equation}
is the mean of the jackknife replicates.
\end{itemize}

One can install modules for each one of the stages, but there are also frameworks to perform hybrid simulations. Some of the available frameworks are JETSCAPE and X-SCAPE \cite{Putschke:2019yrg}, iEBE-VISHNU \cite{Shen:2014vra}, \smsh{}-vHLLE \cite{Schafer:2021csj}, EPOS4
\cite{Werner:2023zvo,Werner:2023fne}, and the newly developed \textsc{NuclearConfectionery} framework \cite{Pala:2025qoa}, of which I was one of the lead developers and which is used extensively in the results shown here in this thesis.

It is also important to mention that the simulations are usually executed in High-Performance Computing (HPC) systems, since a high number of simulations are needed due to the event-by-event fluctuations that need to be simulated, which are time-consuming and consume storage space intensely, and part of the work was optimizing codes and simulation pipelines to increase the execution speed and memory usage of different codes.

\subsubsection{The \textsc{NuclearConfectionery} framework}\label{subsubsec:nuclearconfectionery-framework}

The \textsc{NuclearConfectionery} framework \cite{Pala:2025qoa} was developed to
simulate all beam energies within the same framework, including the energy loss of
jets, and aiming at full BSQ charge conservation. Several challenges need to be
addressed. For higher energies, the collision is almost instantaneous, and the
evolution can be simulated in Milne coordinates using only two dimensions. For lower
energies, the full three-dimensional simulation is needed, and it is necessary to
start the simulation dynamically, through source terms in the equations of motion,
due to the finite collision time. The conservation of the BSQ charges also requires
special numerical methods to handle the full 4D equation of state, in particular its
inversion into the natural hydrodynamic variables. Finally, the jet-medium coupling requires source
terms as well, since the jets deposit energy into the fluid while their energy loss
depends on the local medium.

\begin{figure}[tbp]
  \centering
  \includegraphics[width=0.9\textwidth]{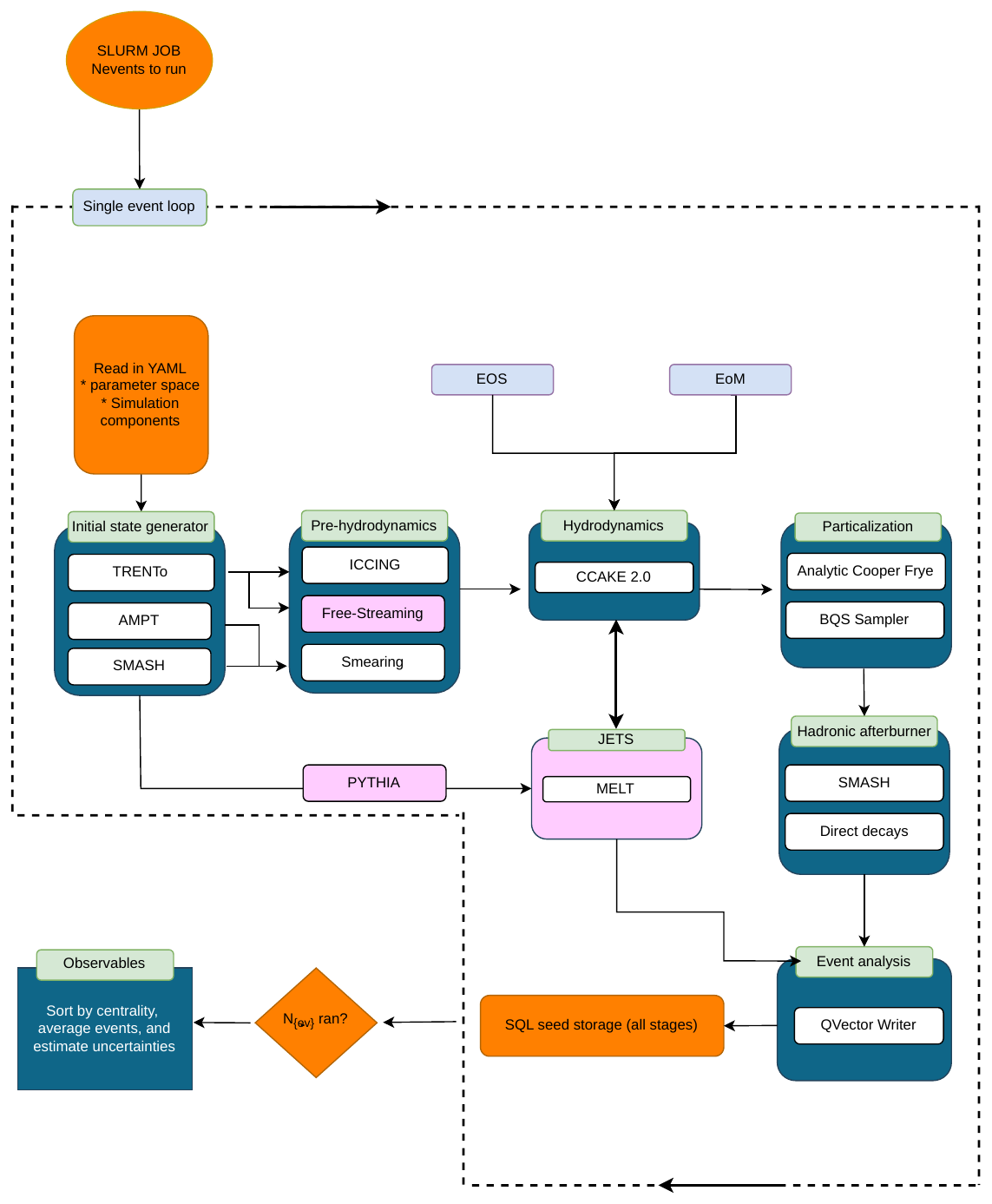}
  \caption[The \textsc{NuclearConfectionery} simulation chain]{\footnotesize%
    Schematic of the \textsc{NuclearConfectionery} hybrid simulation chain.
    A YAML configuration sets the parameters and modules used for a given simulation. For each event then runs through initial state, an optional pre-hydrodynamic stage, hydrodynamic
    evolution with \ccake{}~2.0, particlization, and hadronic
    afterburner for scatterings and decays. Jet--medium source terms enter through the MELT modules. Each event generates a Qvector file, which contains all the information needed for the observables calculation in a reduced size, and the metadata and random seed information are stored in a SQL database for reproducibility and file organization. 
    The events are then submitted through a Slurm script designed for HPC systems, and once all events are complete, they are sorted by centrality and averaged to
    yield the final observables by an analysis script. Updated from the version published in Ref.~\cite{Pala:2025qoa}}
  \label{fig:nuclear-confectionery-pipeline}
\end{figure}

In general, hydrodynamic simulations take a long time (especially in 3D), and when
including all of these effects, the execution time and memory requirements increase
even further. Thus, besides the physics challenges, the framework was also designed
to maximize efficiency in execution time and memory allocation. Other design goals
were portability across different systems, modularity, so that each stage of the
simulation can be replaced independently, and ease of use. The several models and simulation pipeline can be found in \cref{fig:nuclear-confectionery-pipeline}.

The next chapters will explain in detail the modules and results obtained with different simulation configurations, aimed at studying different physical questions. Besides the observables, estimators and code validation will also be presented.
\chapter{Initial conditions and Pre-equilibrium}\label{ch:initial-conditions-pre-equilibrium}

The formation of the quark-gluon plasma and its subsequent thermalization are among the least understood stages of the standard model for heavy-ion collisions. This happens for several reasons: the most obvious is that it is the very first stage,  which leads to the initial condition processes being smeared out by the hydrodynamic expansion and hadronization, but also because it needs to encode most of the observed fluctuations. Thus, there are several different models for the initial condition, each with its own range of validity, features, and drawbacks, that can be used to simulate different systems and to study different observables.

\section{Low energies and high energies initial state }\label{sec:low-energies-high-energies-initial}

The main division between the available models is the range of collision energies
they are designed for, since the physics of the initial state is completely different between an extremely energetic collision and a lower-energy one. 

\subsubsection{Nuclear passing time}\label{subsubsec:nuclear-passing-time}

The collision energy is directly related to how much the nuclei are Lorentz contracted, and the contracted radius is given by
\begin{equation}\label{eq:rbeam}
    R_\mathrm{beam}=\frac{2R_0m_p}{\sqrt{s_{NN}}},
\end{equation}
where $m_p$ is the proton mass. Then, the passing time between the nuclei is given by 
\begin{eqnarray}
    t_\mathrm{pass}&=&\frac{2R_{\mathrm{beam}}}{v_{\mathrm{beam}}}\\
    &=&\frac{2 R_0}{\sqrt{{\left(\frac{\sqrt{s_{NN}}}{2 m_p}\right)^2-1}}}.
\end{eqnarray}

\begin{figure}[h!]
    \centering
    \includegraphics[width=1\linewidth]{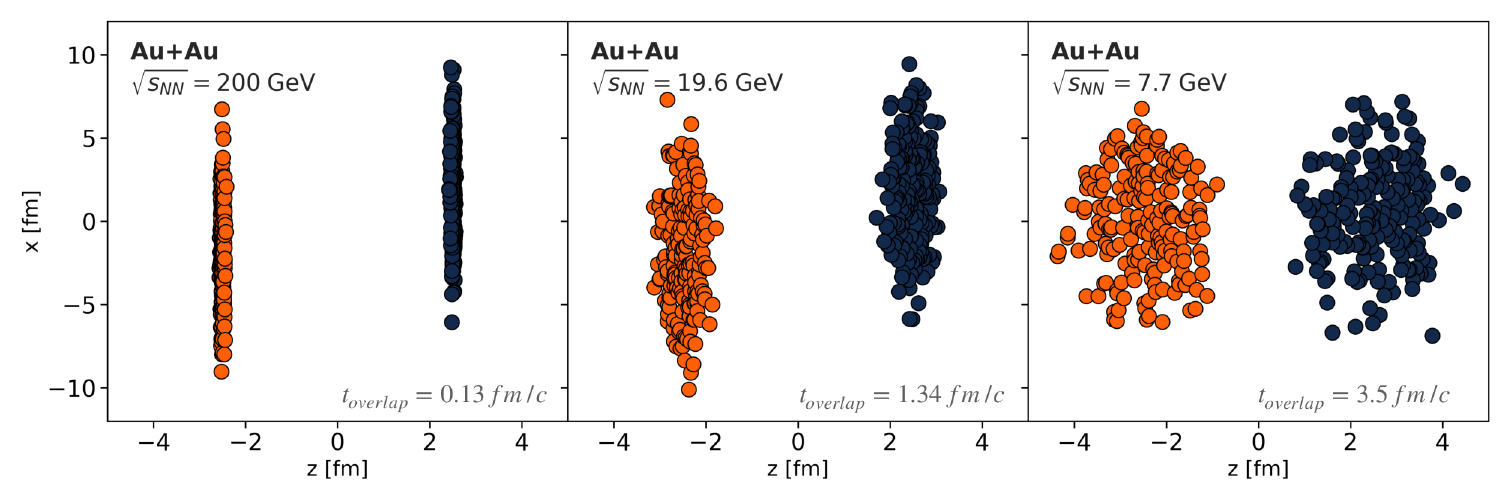}
    \captionsetup{font=footnotesize}
    \caption[Nuclear Lorentz contraction]{Illustration showing the incoming nuclei in the Glauber approximation for different energies projected in the $z \times x$ plane. The first panel shows $200$~GeV, where the passing time is $\sim 0.1 $~fm/c, and the nuclei are approximately flat. The second shows $19.6$~GeV with passing time $ \sim 1.3$~fm/c. The third $7.7$~GeV, where the passing time $\sim 3.5$~fm/c and the nuclei show a $3D$ structure. }
    \label{fig:nuc-contraction}
\end{figure}

Thus, for high energies ($\sqrt{s_{NN}} \gtrsim 200 \; \mathrm{GeV}$) the nuclei are approximately flat and the passing time is small, and the collision can be regarded as instantaneous. At $7.7 \; \mathrm{GeV} $, the passing time is $t \sim 3.5 \; \mathrm{fm}$, which means that the collision happens in a large time window, and the QGP will be created at different times and points of space. This is illustrated in \cref{fig:nuc-contraction}.

\subsubsection{Boost invariance}\label{subsubsec:boost-invariance}

In addition, at very high energies the fluid expands so quickly that if an observer moves in rapidity, it will observe the exact same expansion \cite{Bjorken:1982qr}. The system can be considered invariant under boosts along the beam, which act on
the spatial rapidity
\begin{equation}
    \eta_s = \operatorname{artanh}\left(\frac{z}{t}\right)
\end{equation}
as a simple shift.

All the information is then contained in a single slice, taken
at $\eta_s = 0$, and it is usual to model the quark-gluon plasma as being boost-invariant and
$(2+1)$D, evolving one transverse slice starting from the flat Lorentz contract disk and replicating it along $\eta_s$. At lower energies, the boost-invariance hypothesis breaks down, and combined with the finite passing time and $3D$ structure of the not-so-contracted nuclei, makes full three-dimensional simulations necessary.

\subsubsection{Quarks and gluons distributions}\label{subsubsec:quarks-gluons-distributions}

The small passing time also means that the nuclei have less time to interact; therefore, at very high energies, the valence quarks, which carry a large fraction $x$ of the total nucleon momentum, do not interact and pass directly through each other, and will stay at rapidity $\sim y_{\mathrm{beam}}$. Thus, at mid-rapidity, the collision is dominated by gluons (and the quark-antiquark pairs created by them), which carry a small $x$. Since the valence quarks also carry most of the baryon and electric charge, at mid-rapidity the matter has almost no charge. In addition, as the energy increases, more and more gluons start to appear, and at very high energies ( $\sqrt{s_{NN}} > 200 \; \mathrm{GeV}$), the gluons start to recombine at the same rate as they split -- which is known as saturation -- and semi-classical approximations are valid \cite{Gelis:2010nm}.

On the other hand, at lower energies, the valence quarks interact and are almost completely stopped close to mid-rapidity, depositing their baryonic and electric charge, which will then affect the observables. This is known as baryon stopping, and it is the reason why lower energies are needed to access the high chemical potential regions of the phase diagram that can probe the critical point. Besides that, the quark-gluon plasma is also subject to quark interactions, and the saturation picture is not applicable.

Thus, the more physical models for higher energies take advantage of saturation and boost
invariance to model the initial condition. In these models, the incoming nuclei are described by
the Color Glass Condensate (CGC) \cite{Gelis:2010nm}, and the subsequent stage is the Glasma
\cite{Lappi:2006fp}. Some of the simulation codes that use this approach are IP-Glasma
\cite{Schenke:2012wb,Schenke:2012hg} and MC-KLN \cite{Drescher:2006ca} (boost-invariant and
generating no charges), and McDipper \cite{Garcia-Montero:2023gex} (full $3D$ saturation and
charges).

There are also parametric models, which make weaker physical assumptions and are well suited to
high energies but can be extended to lower ones. Most of the models belong to the Glauber family
\cite{Miller:2007ri}, implemented in codes such as GLISSANDO \cite{Broniowski:2007nz} and superMC
\cite{Shen:2014vra}, as well as the boost-invariant \trento{} \cite{Moreland:2014oya}, its
three-dimensional extension \cite{Ke:2016jrd}, and the 3D-Glauber model with baryon stopping
\cite{Shen:2020jwv}.

The other family of models are the transport models, where the interactions are computed
microscopically. Usually these models are designed to simulate the phase space evolution
without necessarily resorting to hydrodynamics, but by taking their profile at a given time it is
possible to generate an initial condition. Examples of these models are: \ampt{} \cite{Lin:2004en},
where strings are generated and melted, resulting in interacting partons; \smsh{}
\cite{SMASH:2016zqf}, where the basic degrees of freedom are hadrons which interact in a hadron
resonance gas; EPOS4 \cite{Werner:2023zvo} and NeXus \cite{Drescher:2000ha}, which are based on
Gribov--Regge theory \cite{Gribov:1968nmj} and describe the matter in terms of pomerons and string
interactions. These models can be used for lower energies, since they are $3D$ and generate all the conserved
charges which are required in this kind of simulations.

\section{Kinetic theory and pre-equilibrium}\label{sec:kinetic-theory-pre-equilibrium}

Right after the collision, the system is far from local equilibrium, and hydrodynamics is not necessarily applicable; therefore, some simulations include a pre-equilibrium stage between the initial condition and the hydrodynamics. The main tool for modeling this stage is the relativistic kinetic theory, which describes the system in terms of microscopic constituents that are approximated as classical, well-localized particles \cite{Romatschke:2017ejr}.

In addition to the pre-equilibrium, relativistic kinetic theory is extensively used in the field to describe matter when hydrodynamics is not valid. This includes the particlization and afterburner stages, as well as understanding viscosity in hydrodynamics theory. 

\subsection{Relativistic Boltzmann equation}\label{subsec:relativistic-boltzmann-equation}

The description of the classical particles in this approximation is done in terms of the
single-particle distribution function $f\left(x^\mu,p^\mu\right)$, which is the particle density
in phase space, thus, it is related to the particle number by \cite{degroot1980,cercignani2002}
\begin{equation}\label{eq:fdef}
    N = g \int \frac{\diff^3 x\, \diff^3 p}{(2\pi)^3}\, f\left(x^\mu,p^\mu\right),
\end{equation}
where $g$ is the degeneracy of the species. Information about the system is contained in the
moments of the distribution, such as the particle current
\begin{equation}\label{eq:nmu}
    N^\mu = g \int \frac{\diff^3 p}{(2\pi)^3 p^0}\, p^\mu \, f\left(x^\mu,p^\mu\right),
\end{equation}
and the energy-momentum tensor
\begin{equation}
    T^{\mu \nu} = g \int \frac{\diff^3 p}{(2\pi)^3 p^0}\, p^\mu p^\nu \, f\left(x^\mu,p^\mu\right).
    \label{eq:tmunu-kin}
\end{equation}

The particles can then be modeled as interacting through collisions as they move, and the distribution obeys the relativistic Boltzmann equation \cite{degroot1980,Denicol:2021clh}
\begin{equation}\label{eq:boltzmann}
    p^\mu \partial_\mu f + F^\mu \frac{\partial f}{\partial p^\mu} = \mathcal{C}[f],
\end{equation}
where $ F^\mu  $ is an external or mean-field force and $\mathcal{C}[f]$ is the
collision kernel, which encodes all the information about the particles' interactions. At the limit of $\mathcal{C}[f] \to 0$ (no interactions), the left-hand side is just the conservation of $f$ along the geodesic trajectory. 

In the absence of any $F^\mu$ the equations reduce to 
\begin{equation}
    \label{eq:boltz-noforce}
    p^\mu \partial_\mu f  = \mathcal{C}[f],
\end{equation}
and the challenge becomes modeling the collision kernel. Once the model is defined, there are two main strategies to solve the equation. The first one is solving it numerically for $f$, where the equation is integrated in an $x^i \times p^i$ grid for different times, which is usually numerically expensive and needs symmetries to reduce dimensionality. The second one is to sample classical particles and simulate their motion, where interactions are simulated probabilistically using the cross-sections, which is known as the cascade method. 

Pre-equilibrium models can be constructed by using an adequate collision kernel, and the system state after it can be obtained by solving the relativistic Boltzmann equation. The simplest model for the collision kernel is to just make it zero, which is the free-streaming model \cite{Liu:2015nwa}, where the solution is obtained analytically. 
For very high energies, in the saturation picture, it is possible to apply pQCD to calculate the collision term \cite{Arnold:2002zm}, which is known as Effective Kinetic Theory, and then solve the Boltzmann equation numerically for the boost-invariant scenario, which is done in KøMPøST \cite{Kurkela:2018vqr}. On the other hand, \smsh{} and \ampt{} solve the Boltzmann equation with the cascade method for hadrons and partons, respectively, when used as an initial state module. 

In this work, we use different models to investigate different systems at different energies. At higher energies, for $2D$ simulations we employ  \trento{} as an initial condition, coupled to Free-streaming as pre-equilibrium, as well as coupled to \iccing{} \cite{Martinez:2018ygo,Carzon:2019qja}, which can generate charges from an energy profile. In addition, \ampt{} is used as Initial condition + Pre-equilibrium module for the Beam Energy Scan simulations ($7.7$~GeV - $200$~GeV). All of these are based some form of Glauber approximation, 

\section{The Glauber model}\label{sec:glauber-model}

The Glauber model \cite{Glauber1959,Miller:2007ri} is one of the most basic models that can be
built for the initial condition. The nucleus is described by the Woods--Saxon nucleon density
\footnote{This distribution assumes spherical symmetry; a version treating deformed nuclei will
be discussed later.}
\begin{equation}\label{eq:woodssaxon}
    \rho(r) = \frac{\rho_0}{1+\exp\left[\frac{r-R}{a}\right]},
\end{equation}
where $\rho_0$ is a normalisation constant and $R$ and $a$ are the nuclear radius and diffuseness.

\begin{wrapfigure}{r}{0.4\textwidth}
    \centering
    \vspace{-0.5\baselineskip}
    \includegraphics[width=\linewidth]{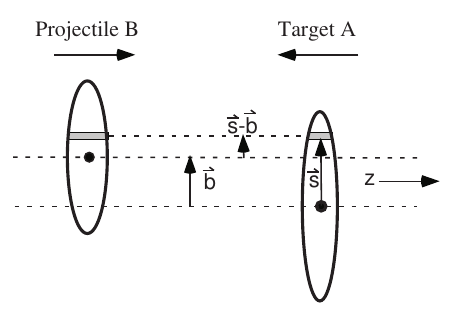}
    \captionsetup{font=footnotesize}
    \caption[Glauber model]{Side view of the colliding nuclei, indicating a tube at $\vec{s}$ on
    $A$ that will overlap with a tube at $\vec{s}-\vec{b}$ on $B$ in the collision. Taken from
    \cite{Miller:2007ri}.}
    \label{fig:glauber-geometry}
    \vspace{-0.5\baselineskip}
\end{wrapfigure}

Then, in the optical limit, where the incoming nucleus sees the target as a smooth object, it is
possible to define the probability per unit transverse area, called the thickness function
\cite{Miller:2007ri}, for the target nucleus $A$
\begin{equation}\label{eq:thickness}
    T_A(\vec{s}) = \int \rho_A(\vec{s}, z_A)\, \diff z_A,
\end{equation}
where $\rho_A(\vec{s}, z)$ is the normalised probability per unit volume of finding a nucleon at
that position, and the same expression is valid for the projectile nucleus $B$, as sketched in
\cref{fig:glauber-geometry}. Then, the joint probability is given by
\begin{equation}\label{eq:overlap}
    T_{AB}(\vec{b}) = \int T_A(\vec{s})\, T_B(\vec{s}-\vec{b})\, \diff^2s.
\end{equation}

The probability of a given nucleon--nucleon pair interacting is then
$T_{AB}(\vec{b})\,\sigma^{NN}_{\mathrm{inel}}$. The number of participant nucleons
$N_\mathrm{part}$ (nucleons that interacted at least once) and the number of binary collisions
$N_\mathrm{coll}$ can be determined from that.

It is also possible to generalise this method in the so-called Monte Carlo Glauber
\cite{Loizides:2014vua}, where fluctuations are included. The first step is to sample the impact
parameter and the nucleon positions from the Woods--Saxon distribution, \cref{eq:woodssaxon},
now read as the probability of finding a nucleon at $r$ (given some proper normalization). In the simplest approach, each
nucleon free-streams, and if its distance to another nucleon satisfies
\begin{equation}\label{eq:blackdisk}
    d \leq \sqrt{\sigma^{NN}_{\mathrm{inel}}/\pi},
\end{equation}
it will collide and be considered a participant, and the full collision will be the sequence of
binary collisions. The integrals can be replaced with sums over participants.

\section{\texorpdfstring{\trento{}}{TRENTo}}\label{sec:trento}

As mentioned before, one of the models used in this work is \trento{}
\cite{Moreland:2014oya,trentogithub}, which is a simple and fast parametric initial condition generator
for $(2+1)$D hydrodynamics with no charges. The \trento{} model is based on the
Monte Carlo Glauber model, and thus the first step is to sample the nucleons from the
Woods--Saxon distribution, \cref{eq:woodssaxon}.

Then, the probability of two nucleons separated by an impact parameter $\vec{b}$ colliding is
given by
\begin{equation}\label{eq:probcoll}
    P = 1 - \exp \left[-\sigma_{gg}\int \diff x \, \diff y \;
    \rho_p\left(x+\frac{b_x}{2}, y+\frac{b_y}{2}\right)
    \rho_p\left(x-\frac{b_x}{2}, y-\frac{b_y}{2}\right) \right],
\end{equation}
where $\sigma_{gg}$ \footnote{Some typical values for $\sigma_{gg}$ can be found at
\cite{PHENIX:2015tbb,ALICE:2012fjm,ALICE:2012xs}} is an effective parton--parton cross section fixed by the proton--proton
inelastic cross section, and $\rho_p$ is given by
\begin{equation}\label{eq:nucleonprofile}
    \rho_p(x,y) = \int \diff z \; \frac{1}{(2\pi w^2)^{3/2}}
    e^{-\frac{x^2+y^2+z^2}{2w^2}},
\end{equation}
where $w$ is an adjustable parameter, and thus the nucleon is understood as following a Gaussian
distribution instead of a hard sphere.

\Cref{eq:probcoll} is used to sample which nucleons will collide, and then it is possible
to calculate for each nucleus its participant thickness function
\begin{equation}\label{eq:participantthickness}
    T_A(x,y) = \sum^{N_\mathrm{part}}_{i=1} \gamma_i \, T_p(x-x_i, y-y_i),
\end{equation}
where $\gamma_i$ is a random weight sampled from a $\Gamma$ distribution \footnote{This
distribution has unit mean and its standard deviation $\sigma_k$ can be adjusted to fit data.}
--- which includes fluctuations in the thickness function --- calculated for the participant
nucleon $i$, and $(x_i,y_i)$ are the nucleon coordinates. The same expression holds for the
projectile nucleus $B$.

\begin{figure}[h!]
    \centering
    \includegraphics[width=\linewidth]{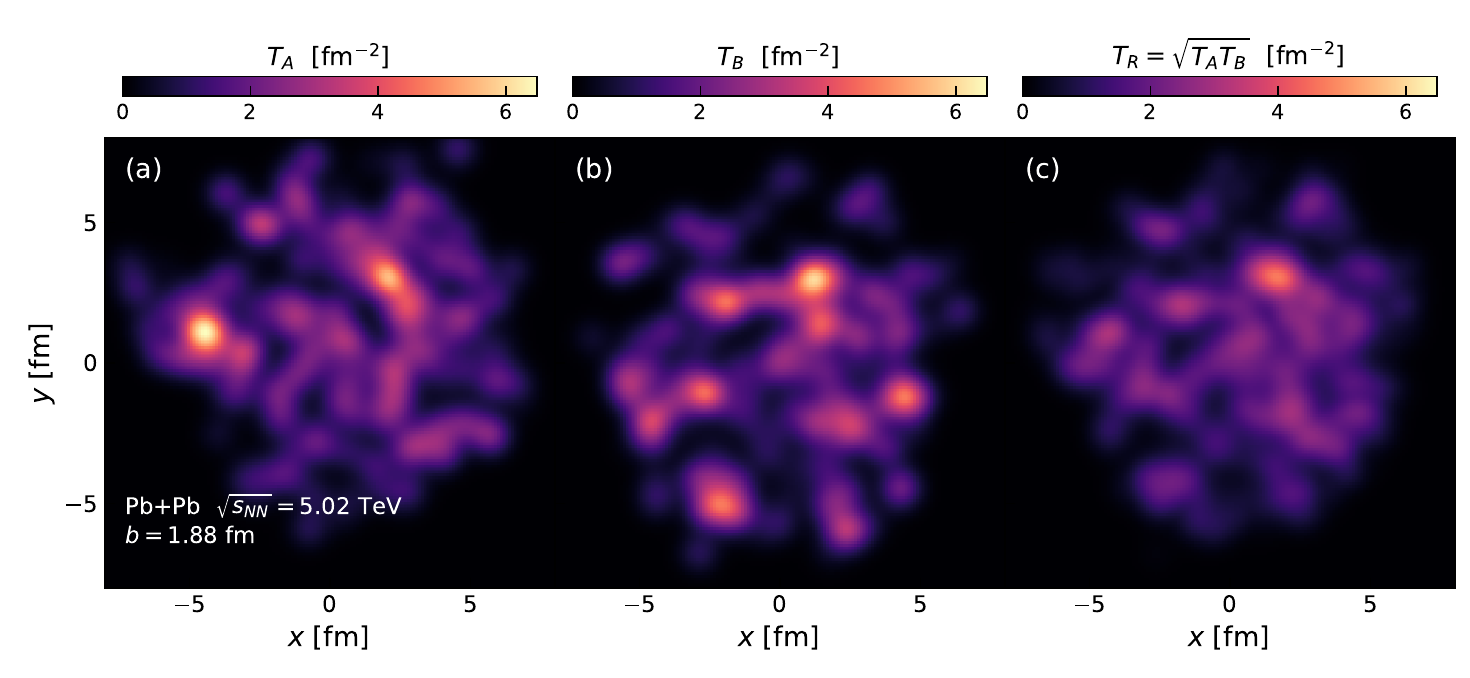}
    \captionsetup{font=footnotesize}
    \caption[ \trento{} thickness functions]{Single $Pb+Pb$ event showing the unnormalized thickness function for each nucleus, as well as the reduced thickness $T_R(x,y)$ calculated for $p=0$.}
    \label{fig:trento-thiok}
\end{figure}

Then, it is possible to calculate the reduced thickness function
\begin{equation}\label{eq:reducedthickness}
    T_R(x,y) = T_R(p;T_A,T_B) = \left(\frac{T^p_A(x,y) + T^p_B(x,y)}{2}\right)^{\frac{1}{p}},
\end{equation}
where $p$ is an adjustable parameter and the main feature of the \trento{} model.
This parameter is chosen to fit data, and each value can reproduce the behaviour of different
models. For instance, $p=1$ (regular average) corresponds to wounded nucleon scaling, $p=0$ gives
results similar to IP-Glasma, and  $p \approx -0.67$ reproduces the KLN model \cite{Bernhard:2016tnd}. Examples of the thickness function for a single event are shown in \cref{fig:trento-thiok}.

The final output of \trento{} is the reduced thickness, and its meaning has two
interpretations. Some models assume that $T_R$ is proportional to the energy density $\varepsilon$
\cite{JETSCAPE:2020mzn}, but it is more commonly considered that $T_R$ is proportional to the entropy density $s$ 
\cite{Moreland:2014oya}. The final thermodynamic field can be written as
\begin{equation}\label{eq:entropytrento}
    \bar{s}(\vec{x}_T) = \bar{s}(x,y) = \lim_{\tau \to 0^+} \tau\, s(\tau,x,y,\eta = 0)
    = N\, T_R(x,y),
\end{equation}
where $N$ is a normalisation constant chosen to better fit experimental data, and
$s \to \varepsilon$ if one desires to interpret the output as the energy density \footnote{Both
approaches can reproduce data, but the normalisation constant will be different between them.}.

\subsection{\texorpdfstring{\iccing{}}{ICCING}}\label{subsec:iccing}

\iccing{} (Initial Conserved Charges in Nuclear Geometry) \cite{Martinez:2018ygo,Carzon:2019qja} is
capable of adding conserved-charge fluctuations to boost-invariant chargeless initial conditions
such as those generated by \trento{}.

At high energies, in the gluon saturation regime, one can consider the energy density profile
generated by any initial state model as being produced by gluons. By assuming a CGC model, it is
possible to calculate the probability of the splitting process $g \to q\bar{q}$ with a given
kinematics, $\frac{\diff P}{\diff r_\perp \diff \alpha}$, where $r_\perp$ is the separation
between the quark and the antiquark in the transverse plane and $\alpha$ the fraction of the
energy carried by the quark. This differential probability depends on the
underlying CGC model and is one of the inputs of \iccing{}, with the total splitting probability
obtained by integrating over $r_\perp$ and $\alpha$.

\begin{figure}[h!]
    \centering
    \includegraphics[width=\linewidth]{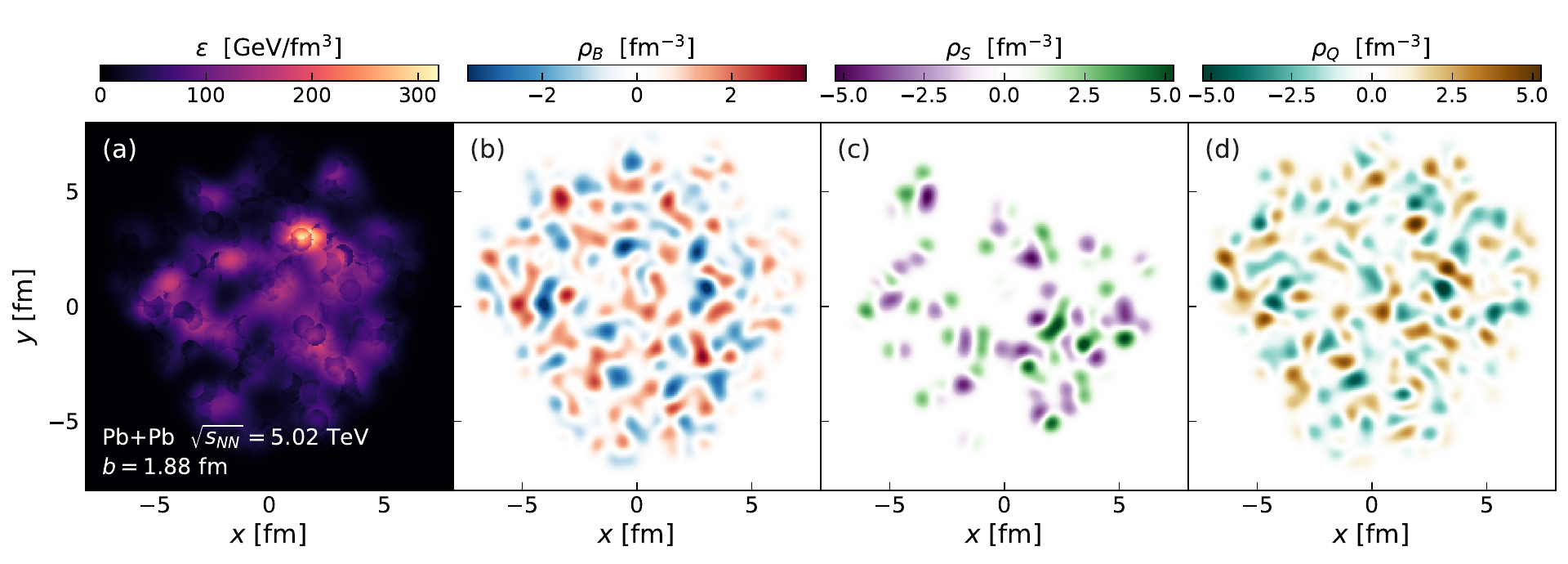}
    \captionsetup{font=footnotesize}
    \caption[ \iccing{} output]{Single $Pb+Pb$ event showing the \iccing{} output for energy density and charge density using the normalization $N=125$ and $\tau = 0.6$~fm/c. It is possible to see the charge fluctuations coming from the gluon splitting. }
    \label{fig:iccing-ic}
\end{figure}

Using Monte Carlo sampling, \iccing{} draws the gluon positions from the input energy density
profile, then for each gluon samples whether it splits and, if so, the flavours, positions and
energy fractions of the resulting pair. The charges are then smeared around the quark and
antiquark positions with a Gaussian or cubic spline profile, generating the charge fluctuations. The \iccing{} output for energy and charges is shown in \cref{fig:iccing-ic}, using the same event shown in \cref{fig:trento-thiok}.

\subsection{Free-streaming}\label{subsec:free-streaming}

One of the possible pre-equilibrium phases that can be combined with  \trento{} is the free-streaming \cite{Liu:2015nwa, dukefreestream, Bernhard:2018hnz}\footnote{To use free-streaming one needs to interpret \trento{} output as energy. }. It is possible to interpret the initial profile as representing massless partons that have a locally isotropic momentum distribution $ f(\tau,\vec{x}_{T},\eta_s;\vec{p}_{T},y)$, and since they are free-streaming, they evolve following the collisionless Boltzmann equation
\begin{equation}
    p^\mu \partial_\mu f = 0.
    \label{eq:boltf}
\end{equation}
The solution of \cref{eq:boltf} is simply
\begin{equation}
    f(\tau,\vec{x}_{T},\eta_s;\vec{p}_{T},y) = f(\tau_0,\vec{x}_{T}-(\tau_{\mathrm{switch}} -\tau_0) \hat{p}_{T},\eta_s;\vec{p}_{T},y),
    \label{eq:solbolt}
\end{equation}
where $\tau_{\mathrm{switch}}$ is the time where the system switches to hydrodynamics, $\tau_0$ the initial time and $\hat{p}_{T} = \vec{p}_{T}/p_T = \left(\cos \phi_p , \sin \phi _p\right)$, with $\phi_p$ being the azimuthal angle  in the transverse plane.

When in the boost-invariant case, it is possible to rewrite the distribution with constraints on $\eta_s$ and $y$ for a massless parton
\begin{equation}
    f(\tau,\vec{x}_{T},\eta_s;\vec{p}_{T},y) = \frac{\delta(y-\eta_s)}{\tau p_T \cosh{(y-\eta_s)}} \Tilde{f}(\tau,\vec{x}_{T};\vec{p}_{T},y),
\end{equation}
where $\Tilde{f}$ is the constrained distribution.
Then using \cref{eq:tmunu-kin}, that the initial distribution is isotropic, and the solution~\labelcref{eq:solbolt}, it is possible to write the energy-momentum tensor for massless partons at $\eta_s = 0$ as 

\begin{equation}
    T^{\mu \nu}(\tau,\vec{x}_{T},\eta_s = 0) = \frac{1}{\tau } \int^\pi_{-\pi} \diff \phi_p \; \hat{p}^\mu \hat{p}^\nu F(\tau,\vec{x}_{T};\phi_P),
    \label{eq:tmunufs}
\end{equation}
where  
\begin{equation}
    F(\tau,\vec{x}_{T};\phi_P) = F_0(\vec{x}_{T}-(\tau -\tau_0) \hat{p}_{T}) =  \frac{g}{(2\pi)^3}\int p^2_T \, \diff p_T \; \Tilde{f}(\tau_0,\vec{x}_{T}-(\tau_{\mathrm{switch}} -\tau_0) \hat{p}_{T};\vec{p}_{T},0),
\end{equation}
and for a massless particle 
\begin{equation}
    \hat{p}^\mu = \frac{p^\mu}{p_T} \Big |_{y=0} =  (\cos y, \cos \phi_p, \sin \phi_p, \sin y)|_{y=0} = (1, \cos \phi_p, \sin \phi_p, 0)  .
\end{equation}
And one identifies 
\begin{equation}
    \tau_ 0 T^{\tau \tau}(\tau_0,\vec{x}_{T}) = \bar \varepsilon(\vec{x}_{T}) = \lim_{\tau \to 0^+} \tau\, \varepsilon(\tau,\vec{x}_{T})) = 2\pi F_0(\tau_0,\vec{x}), 
    \label{eq:icfs}
\end{equation}
by using the isotropy at the initial time, and $\bar \varepsilon$ is the output from the initial state module.

Since $F_0$ is obtained from the initial condition using \cref{eq:icfs}, $F(\tau)$ is then determined by using the solution $F(\tau,\vec{x}_{T};\phi_P) = F_0(\vec{x}_{T}-(\tau -\tau_0) \hat{p}_{T})$. Then it is possible to calculate $T^{\mu\nu}$ for any $\tau$ by \cref{eq:tmunufs}.

\begin{figure}[h!]
    \centering
    \includegraphics[width=0.8\linewidth]{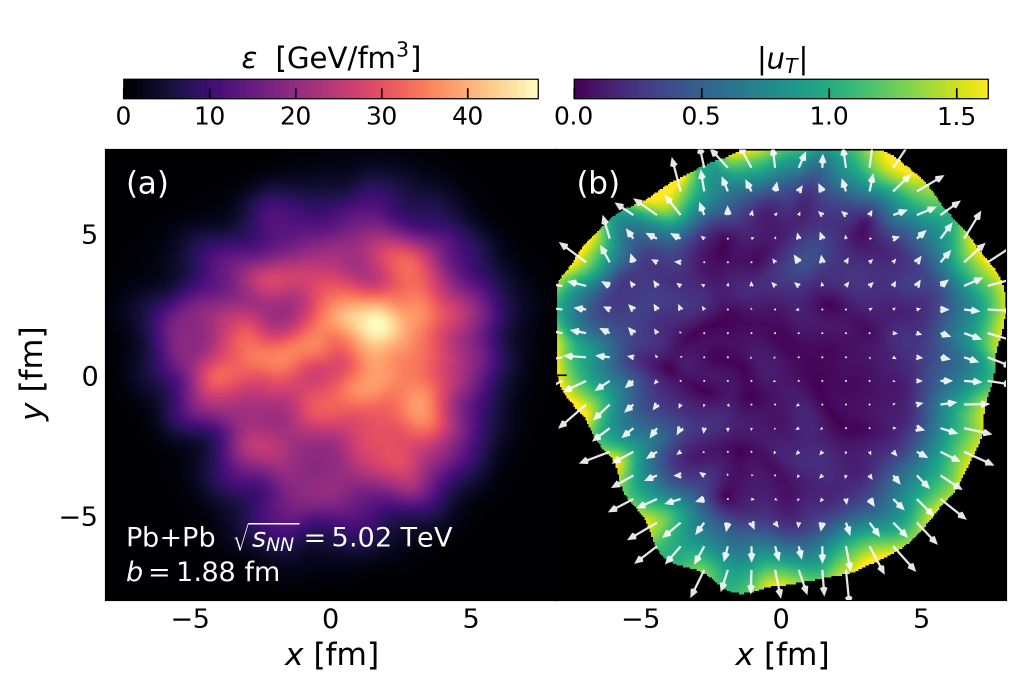}
    \captionsetup{font=footnotesize}
    \caption[ Free-streaming output]{Single $Pb+Pb$ event showing the energy density and four-velocity after free-streaming it to $\tau = 1.4$~fm/c, interpreting the output as energy and using $N=25.89$~GeV.  }
    \label{fig:ic-fs}
\end{figure}

To recover the other fields from the energy-momentum tensor, it is necessary to perform the Landau matching, described in \cref{ch:theory-relativistic-hydrodynamics}. An example of initial condition after free-streaming is show in \cref{fig:ic-fs}.

\section{\texorpdfstring{\ampt{}}{AMPT}}\label{sec:ampt}

A Multi-Phase Transport (\ampt{}) model \cite{Zhang:1999bd} was developed to simulate the entire evolution of the system, but it can also be used to model the initial state and pre-equilibrium phase as an event generator \cite{Fu:2020oxj}.

The first step in the full \ampt{} model consists of using the Heavy Ion Jet
Interaction Generator (HIJING) \cite{Wang:1991hta} to generate the initial matter distribution. HIJING, as \trento{} and Monte-Carlo Glauber, starts by sampling the impact parameter as well as the nucleon positions from a Woods-Saxon distribution, and the binary collisions are determined by Glauber model. Then, the generated matter is treated in terms of its partonic content, and the overlap function for the nucleon is written as \cite{Gyulassy:1994ew}
\begin{equation}\label{eq:partonoverlap}
    T_N(b) = \frac{\mu_0^2}{48\,\sigma_\mathrm{soft}}\,(\mu_0 \xi)^3\, K_3(\mu_0 \xi),
    \qquad \xi = b/b_0,
\end{equation}
where $K_3$ is a modified Bessel function, $\sigma_\mathrm{soft}$ the soft cross section chosen to reproduce data, $\mu_0 = 3.9$, and $\pi b_0^2 = \sigma_\mathrm{soft}/2$  sets the geometrical size of the nucleon.

The total cross section is modeled considering contributions from two sources: hard process with momentum transfer above some scale $p_0$ \footnote{In \ampt{}, the standard parametrization is $p_0 = 2 \; \mathrm{GeV}$.} which can be treated perturbatively and a soft sector which needs a phenomenological approach. Then, in the Eikonal formalism, the Eikonal function  $\chi(b)$ can be written as \cite{Gyulassy:1994ew} \footnote{These factors depends on the collision energy, but this dependence is left implicit in the notation. }
\begin{equation}\label{eq:eikonal}
    \chi(b) \equiv \frac{1}{2}\sigma_\mathrm{soft}\, T_N(b)
                 + \frac{1}{2}\sigma_\mathrm{hard}\, T_N(b),
\end{equation}
where $\sigma_\mathrm{hard}$ is the hard cross-section, and $\chi(b)$ is used to draw the hard and soft parton collisions for each binary collision. The hard collisions are determined first, and produce objects known as minijets, and have their energy subtracted from the partons. 

The system is then understood in terms of color strings \cite{Andersson:1983ia}, where the color
field between the valence quarks and diquarks is approximated as a longitudinal string with
tension $\kappa$, creating a confining potential $V(r) \approx \kappa r$. After all nucleon-nucleon binary collisions
have been processed, the scattered partons are connected to the valence quarks and diquarks of
their associated nucleons to form the string systems, appearing as kinks along the strings, or
alternatively forming independent $q\bar{q}$ strings of their own \cite{Gyulassy:1994ew}.

In the standard \ampt{}, the string formation is done at $z=t=0$, but here a modified version is used where each string is
assigned its own longitudinal position and creation time, so that the partons are produced over
an extended time interval \cite{Lin:2021mdn}, which is especially relevant for lower-energy collisions.

In the \ampt{} version that is used as an initial condition model, the formed strings are fragmented into hadrons following the Lund model \cite{Andersson:1983ia}, and then these hadrons are broken in terms of their quark content, known as string melting mode \cite{Lin:2001zk}. Then the interaction of these partons is modelled by Zhang’s parton cascade (ZPC) \cite{Zhang:1997ej} \footnote{In the default \ampt{}, the strings are not broken but rather evolved in time, with only the hard partons going through the ZPC. The hard partons then are recombined with the strings at the end. }.

The ZPC solves the Boltzmann \cref{eq:boltz-noforce} using the cascade method. Thus, the partons are considered as free-streaming particles until a collision happens, and a binary collision may happen if their distance follows
\begin{equation}
    d \leq \sqrt{\sigma / \pi},
\end{equation}
where $\sigma$ is the cross-section. In ZPC, the cross-section is taken as the one coming from $gg\, \to \, gg$ process even in the string melting mode, where the partons are all quarks. The value is approximated by
\begin{equation}
    \sigma = \sigma_{gg} \approx \frac{9\pi\alpha_s^2}{2\mu^2},
\end{equation}
where $\alpha_s$ is the coupling constant, taken as $\sim 0.47$ here, and $\mu$ is a Debye screening mass that can be tuned.

When running the full \ampt{}, the partonic matter is then hadronized, and the hadrons evolve following a relativistic transport (ART) model \cite{Li:1995pra}. When in the default mode, strings fragment into hadrons, and when using string melting, hadronization occurs by quark coalescence.

\subsection{Smearing}\label{subsec:smearing}

\begin{figure}[h!]
    \centering
    \includegraphics[width=.65\linewidth]{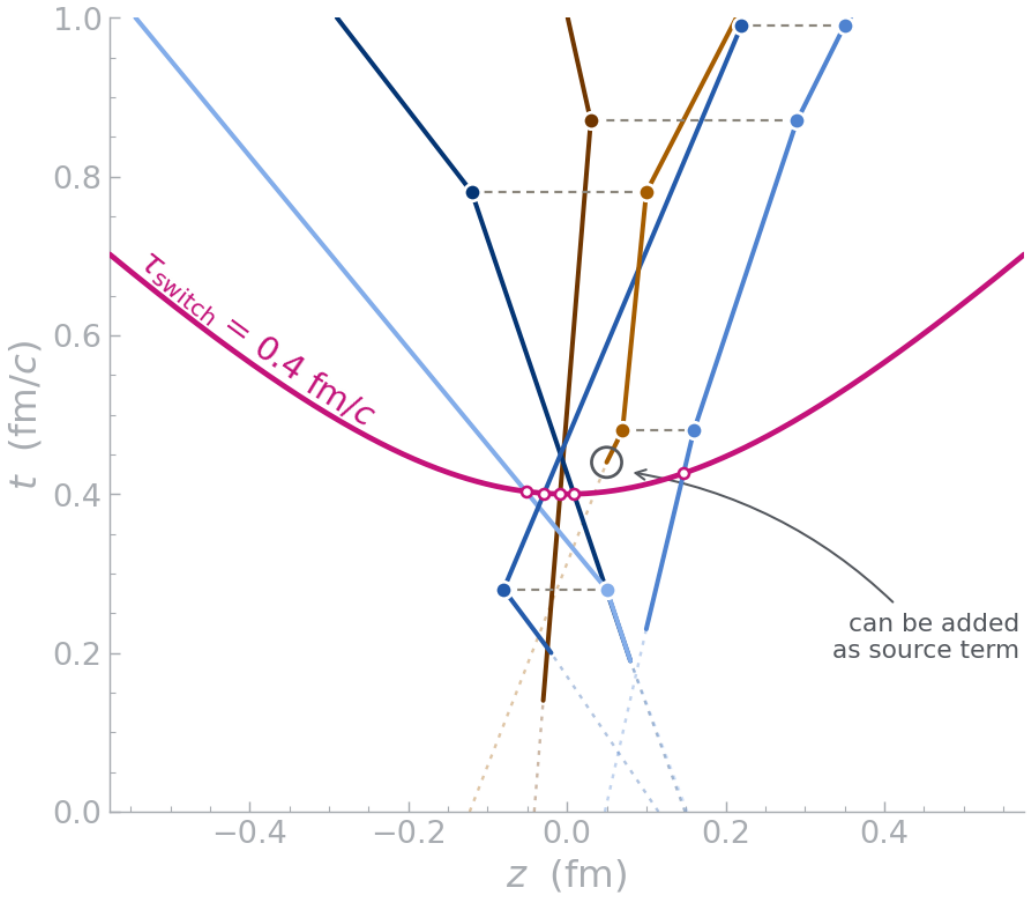}
    \captionsetup{font=footnotesize}
    \caption[\ampt{} parton selection ]{Some parton trajectories from a $Au+Au$ $200$~GeV event. The parton formation is illustrated by the trajectory line becoming solid. The circles in the trajectories represent interactions, and the interacting pair is connected by the dashed grey line. The figure also illustrates a switching-time hyperbola, and the selected parton positions are represented by the circles on the hyperbola. The figure also shows one parton being formed after $\tau_{\mathrm{switch}}$, which can be added as a source term or back-propagated.}
    \label{fig:ampt-spacetime}
\end{figure}

To use \ampt{} as an initial condition and pre-equilibrium module, it is considered that the initial
condition is generated by HIJING and that the pre-equilibrium dynamics stage is represented by the
ZPC.  One then follows a full \ampt{} event evolution only until a certain time,
$\tau_\mathrm{switch}$, when the system is assumed to switch to hydrodynamics, as illustrated in
\cref{fig:ampt-spacetime}. At that time, all formed partons are taken from their last collision position
and free-streamed until the exact desired time.

Due to the finite passing time and string time formation in lower energies, partons that are formed after  $\tau_{\mathrm{switch}}$ or $t_{\mathrm{switch}}$ (depending on the coordinate system) can be added dynamically as source terms during the hydrodynamic expansion in lower energies, where late-time formation is a high percentage of the system. For higher energies, a small fraction is formed late, but to conserve energy and charge the partons can be backpropagated to  $\tau_{\mathrm{switch}}$ using free-streaming.

The partons are discrete and described by their position $x^\mu$, momentum $p^\mu$, and BSQ charge; thus, it is necessary to transform them into a continuous $T^{\mu \nu}$ and a continuous charge current $N^{\mu}_X$. To do so, a process called smearing is used \cite{Fu:2020oxj}, and it is possible to write 

\begin{equation}
    T^{\mu \nu} (x^1,x^2,x^3) = \sum_{i= partons} K \frac{p^\mu p^\nu}{p^0} \phi_i (x^1,x^2,x^3),
\end{equation}

\begin{equation}
    N^\mu_X (x^1,x^2,x^3) = \sum_{i= partons} Q^i_X  \frac{p^\mu}{p^0} \phi_i (x^1,x^2,x^3),
\end{equation}
where $Q^{i}_X$ is the parton $X$ charge and $X=$BSQ , $\phi_i$ is the smearing factor and $K$ a normalization factor that is chosen to fit data. 

\begin{figure}[h!]
    \centering
    \includegraphics[width=1\linewidth]{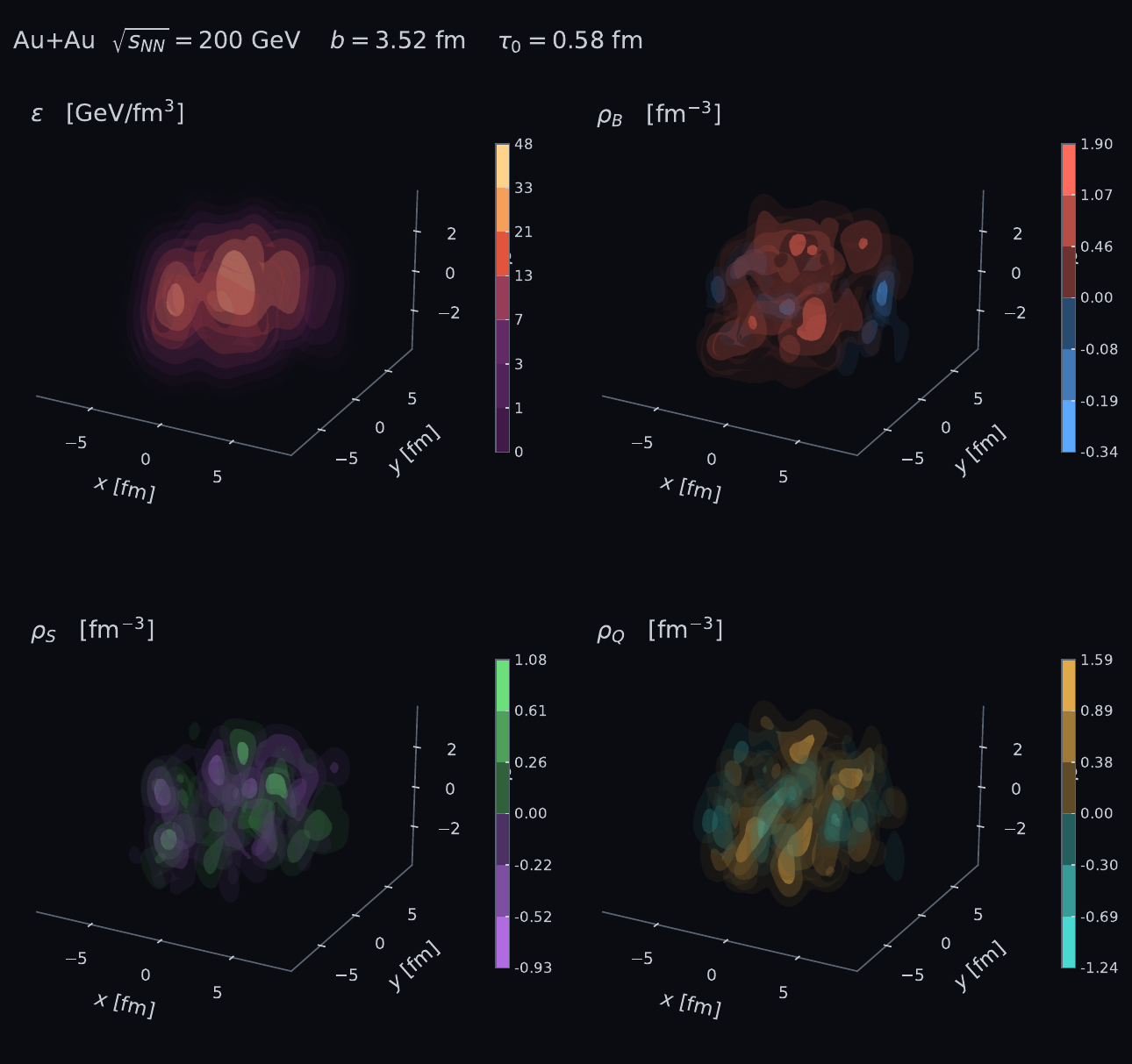}
    \captionsetup{font=footnotesize}
    \caption[\ampt{} initial condition ]{\ampt{} initial condition for $Au$+$Au$ at $\sqrt{s_{NN}} = 200$~GeV. Here the plot shows the initial energy density and the conserved BSQ charge densities.}
    \label{fig:ampt-ic}
\end{figure}

The smearing factor is responsible for spreading the parton properties in space. The simplest option is to use a Gaussian, but it creates rough edges since it needs some cutoff, so in the smearing code we chose to use a cubic spline defined by
\begin{equation}
  W(q)=\begin{cases}
    (2-q)^3-4(1-q)^3, & 0\le q\le 1,\\
    (2-q)^3,          & 1<q\le 2,\\
    0,                & q>2.
  \end{cases}
  \label{eq:m4}
\end{equation}
where
$q_\perp = \sqrt{(x^1-x^1_i)^2+(x^2-x^2_i)^2}\,/\,\sigma_\perp$ and
$q_\parallel = |x^3-x^3_i|\,/\,\sigma_\parallel$. Then, the smearing function 
\begin{equation}
  \phi_i(x^1,x^2,x^3)
  =\frac{5}{14\pi\sigma_\perp^{2}}\,\frac{1}{6\sigma_\parallel}\,
   W(q_\perp)\,W(q_\parallel),
  \label{eq:kernel}
\end{equation}
 and it normalized so that $\int\phi\,\diff^3 x=1$, with compact support on the cylinder
$q_\perp\le 2$, $q_\parallel\le 2$. The parameters  $\sigma_\perp$ and $\sigma_{\parallel}$ are chosen to better fit experimental data.

Then, the fields are obtained by Landau matching in both $T^{\mu\nu}$ and $N^\mu$. Thus, the smeared \ampt{} initial condition produces energy, velocities, shear and bulk viscosities, charge densities, and their diffusion
current. An example of a smeared-\ampt{} initial condition is shown in \cref{fig:ampt-ic}.

\section{Jet initialization}\label{sec:jet-initialization}

The simplest jet that can be initialized in a simulation is a hard parton--parton scattering
producing a back-to-back pair of outgoing partons. To initialize this process, it is necessary to
sample the position of the hard scattering, the momentum of the outgoing partons, and their
flavor.

For the hard scattering position, the simplest approach is to choose at random one of the binary
collisions generated by the Monte Carlo Glauber formalism --- which is present in both
\trento{} and \ampt{} --- and treat it as the location of the hard process.
In the case of \ampt{}, one can
alternatively choose one of the minijet positions generated by HIJING. 

The momentum and flavor of the hard partons are then sampled using PYTHIA \cite{Sjostrand:2014zea}, which
computes the leading-order cross sections for the $2\to2$ processes occurring in a hard $p+p$
collision, and uses them to draw the transverse momentum, rapidity and flavor of the outgoing
pair.

\section{Initial condition mapping}\label{sec:initial-condition-mapping}

The initial state geometry and energy distribution drive the hydrodynamic expansion, and thus it
is expected that quantities from the initial state will be related to the final state observables.
These relations are particularly useful since they allow us to understand the final state
particles in terms of the initial state thermodynamic fields. In addition, hydrodynamics is the
most computationally intensive stage of the simulation, so,  by using initial state observables, one
can learn about the system without having to execute the full simulation chain.

The most important relation is that between the final state momentum anisotropy and the initial state
spatial geometry through the eccentricities $\varepsilon_n$ \cite{Gardim:2011xv}
\begin{equation}\label{eq:vnkappa}
    v_n = \kappa_n \varepsilon_n,
\end{equation}
where
\begin{align}
    \varepsilon_n &= \frac{\left|\{r^n e^{in\phi}\}\right|}{\{r^n\}},
    \label{eq:ecc} \\[4pt]
    \{a\} &= \frac{\int \diff x \, \diff y \; \bar\varepsilon(x,y)\, a(x,y)}
                  {\int \diff x \, \diff y \; \bar\varepsilon(x,y)},
    \label{eq:weightedavg}
\end{align}
with $r=\sqrt{x^2+y^2}$ and $\phi$ the azimuthal angle in the transverse plane, so that
$\{\cdot\}$ denotes an energy-density-weighted spatial average for a single event. This relation
is a good approximation for $n=2,3$, but it starts to break down as the order increases. The estimator for the two-particle cumulant is
\begin{equation}
    \varepsilon_n\{2\} = \sqrt{\langle\varepsilon^2_n \rangle}
\end{equation}

\begin{figure}[h!]
    \centering
    \includegraphics[width=\linewidth]{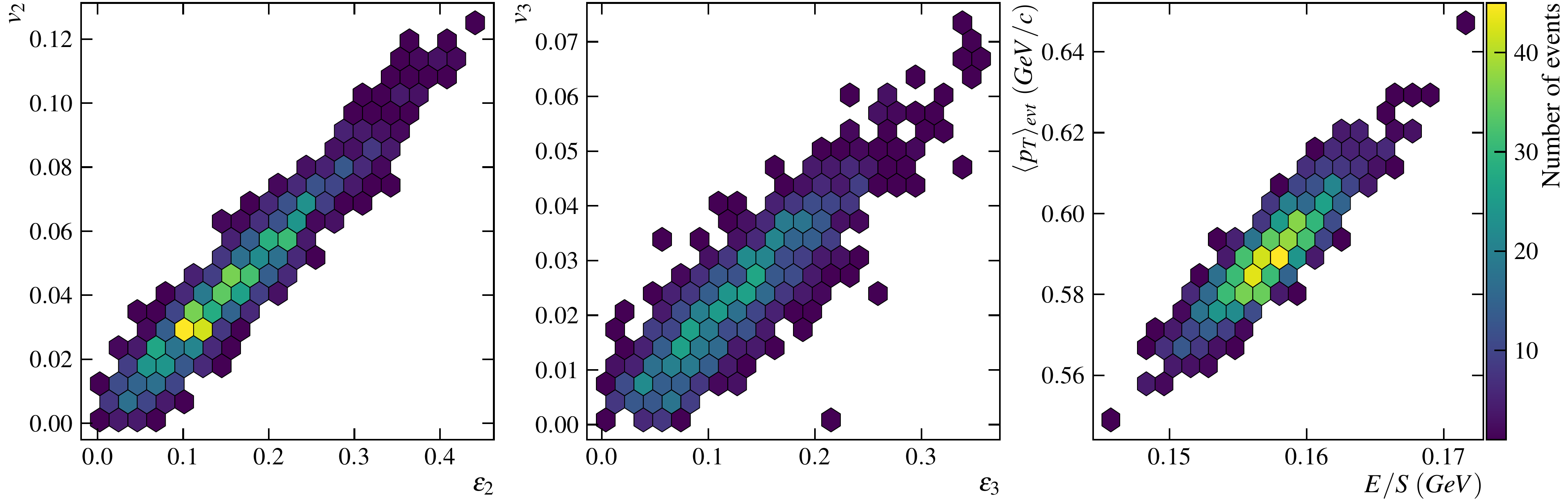}
    \captionsetup{font=footnotesize}
    \caption[Initial condition mapping]{Histogram of number of events showing the relationship
    between the initial state and final state for flow variables plotted for 20k events
    ($Zr$-$Zr$ at $\sqrt{s_{NN}} = 200$~GeV, $5$--$10\%$ centrality).}
    \label{fig:correlationmapping}
\end{figure}

There is also a connection between the final state transverse momentum and the initial state
energy and entropy \cite{Giacalone:2020dln}
\begin{equation}\label{eq:ptkappa}
    \langle p_T \rangle_\mathrm{event} = \kappa_{p_T} \frac{E}{S},
\end{equation}
where $E$ is the total energy in the initial condition, obtained by integrating the energy
density in the mid-rapidity slice, and the total entropy $S$ is calculated from the equation of state. The quality of both
estimators is illustrated in \cref{fig:correlationmapping}.

By using these estimators, it is also possible to construct an initial state estimator for the
Pearson correlator $\rho_n$ \cite{Giacalone:2020dln}. Taking the definitions in
\cref{eq:rhon,eq:sigmavn,eq:sigmapt} and substituting
$v_n \to \kappa_n \varepsilon_n$ and $\langle p_T \rangle \to \kappa_{p_T} E/S$, the
proportionality constants cancel out and one can write
\begin{equation}\label{eq:rhoic}
    \rho^{IC}_n = \frac{\langle \varepsilon_n^2\, E/S\rangle
                      - \langle \varepsilon_n^2 \rangle \langle E/S\rangle}
                      {\sigma_{\varepsilon_n^2}\,\sigma_{E/S}},
\end{equation}
with
\begin{equation}\label{eq:sigmaecc}
    \sigma_{\varepsilon_n^2} = \sqrt{\langle \varepsilon^4_n\rangle - \langle \varepsilon^2_n\rangle^2},
    \qquad
    \sigma_{E/S} = \sqrt{\langle (E/S)^2\rangle - \langle E/S \rangle^2},
\end{equation}
for $n=2,3$. 

A similar process can be applied to the normalized symmetric cumulants \cite{Gardim:2011xv}
\begin{equation}\label{eq:nscic}
    \varepsilon\mathrm{NSC}(2,3) = \frac{\langle \varepsilon_2^2 \varepsilon_3^2 \rangle
                                       - \langle \varepsilon_2^2 \rangle \langle \varepsilon_3^2 \rangle}
                                       {\langle \varepsilon_2^2 \rangle \langle \varepsilon_3^2 \rangle},
\end{equation}
where the approximation $v_n \to \kappa_n \varepsilon_n$ was taken.

\section{Results -- Isobar}\label{sec:results-isobar}

In 2022, STAR released results from $^{96}_{44}$Ru $+$ $^{96}_{44}$Ru and $^{96}_{40}$Zr + $^{96}_{40}$Zr collisions at $\sqrt{s_{NN}} = 200~\mathrm{GeV}$ \cite{STAR:2021mii,Xu:2022ikx}, and these results show small differences in observables from each system. Since those nuclei have the same atomic mass, differences are attributed to different nuclear structures, bridging high-energy nuclear physics and low-energy nuclear physics.

The possibility of studying nuclear structures at high energies and this connection with low-energy nuclear physics raised a great number of theoretical activities, and motivated the study of nuclear geometry effects on observables through hybrid simulations. I took part in this effort \cite{Giacalone:2025vxa} and, in addition, we wrote a more detailed paper on this topic\cite{Gardim:2023ksn}.

The objective of our work is to perform a systematic analysis of how differences in initial state geometry will change the initial state observables, as well as the effects of the pre-equilibrium stage in the observables related to the initial state geometry. All the results shown here were published in \cite{Gardim:2023ksn,Giacalone:2025vxa} and the figures are from \cite{Gardim:2023ksn} .

\subsection{Simulation setup}\label{subsec:simulation-setup}

The simulation is performed using hybrid models, as a $(2+1)$ boost invariant expansion at $\mu_b= 0$. The initial condition is generated by \trento{} model,  and free streaming is used as pre-equilibrium. 

\subsubsection{Nuclear deformation on initial condition}\label{subsubsec:nuclear-deformation-initial-condition}

 The nucleon sampling process can be used to include geometrical effects, which include different kinds of deformation, as well as neutron-skin , where neutrons are more probable than protons close to the nuclei edge \cite{Xu:2017zcn}. It is also possible to use the nucleon sampling to add $\alpha$-clustering in the initial state, which is expected for oxygen nuclei \cite{Rybczynski:2019adt}.

 Here, the nuclear deformation on the isobars is added by sampling the nucleon position from a deformed Woods-Saxon distribution instead of a regular one, which is then  used as an input for \trento{}.

The deformed Woods-Saxon is 
\begin{equation}
    P(r,\, \theta,\, \varphi)  =  \frac{\rho_0}{1+\exp\left\{[r-\mathcal{R}(\theta,\, \varphi)]/\textcolor[HTML]{1094ab}{ a}\right\}},
\end{equation}
where 
\begin{equation}
    \mathcal{R}(\theta,\, \varphi)  =\textcolor[HTML]{1094ab}{ R_0} \left\{1+\textcolor[HTML]{1094ab}{\beta_2}\left[Y^0_2\left(\theta,\, \varphi\right)\cos\textcolor[HTML]{1094ab}{ \gamma } + \frac{2}{\sqrt{2}}\sin \textcolor[HTML]{1094ab}{ \gamma } \; \Re Y^2_2\left(\theta,\, \varphi\right) \right]+ \textcolor[HTML]{1094ab}{ \beta_3 }Y^0_3 (\theta,\phi)\right\},
\end{equation}
with $\rho_0$ being the normalization constant and the geometric parameters, highlighted in blue, are: the diffuseness $a$, the nuclear radius $R_0$, the quadrupole deformation $\beta_2$, the octupole $\beta_3$ and the triaxiality deformation parameter $\gamma$.

\begin{figure}[h!]

\centering
\includegraphics[width=.3\textwidth]{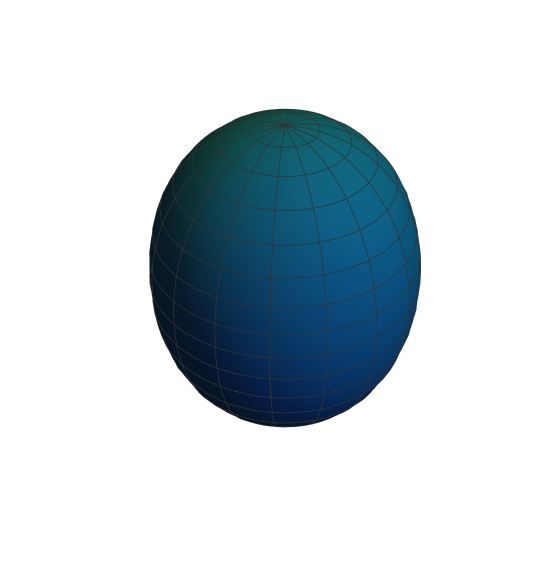}\hfill
\includegraphics[width=.3\textwidth]{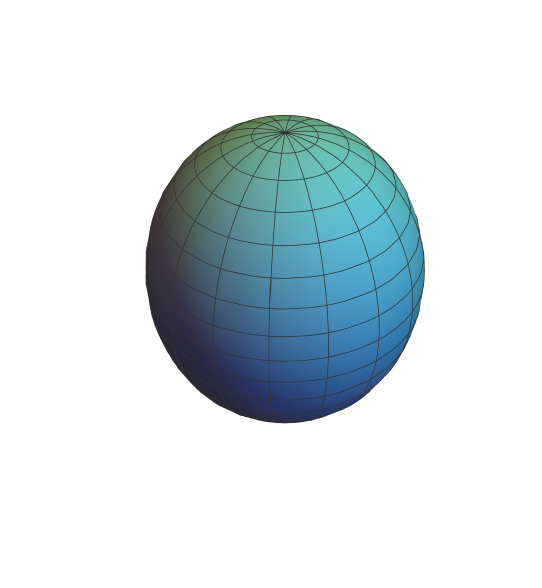}\hfill
\includegraphics[width=.3\textwidth]{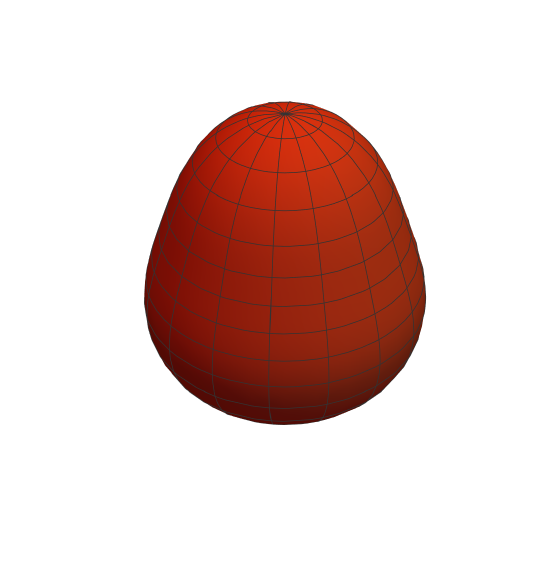}
\newline
\includegraphics[width=.3\textwidth]{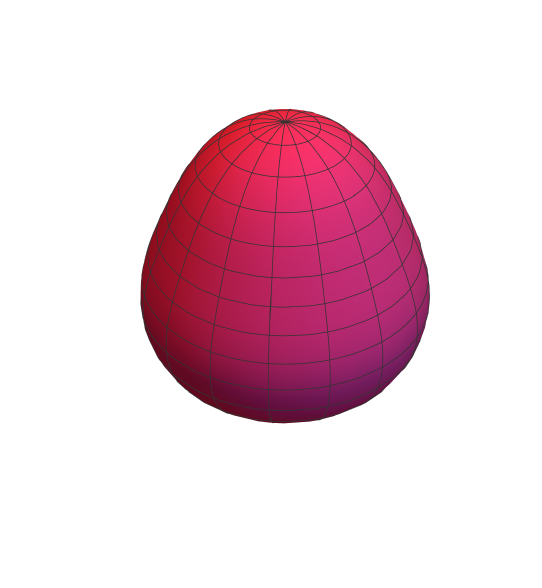}\hfill
\includegraphics[width=.3\textwidth]{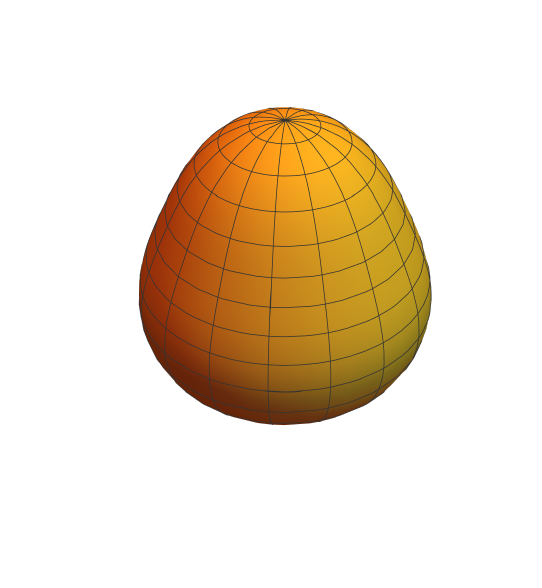}\hfill
\includegraphics[width=.3\textwidth]{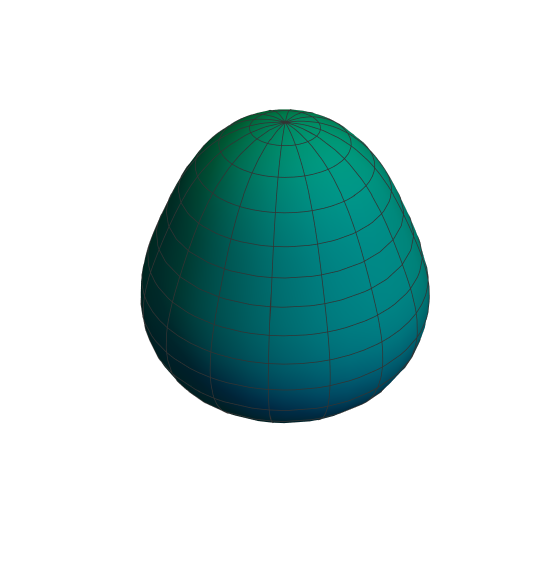}

\caption[Geometric representation of isobar nuclei]{Geometric representation of each nucleus before Lorentz contraction. In the first row: Case 1; Case 2; Case 3, in the second row: Case 4; Case 5; Case 6.}
\label{fig:cases}

\end{figure}

To study the nuclear deformation, 6 different configurations are generated, each one with different values of the geometric parameters. The parameters are systematically changed from Ru (called case 2) to Zr (called case 6), with one additional case to study triaxiality effects (called case 1). The geometric representation of each case can be found in \cref{fig:cases}.

The values for each parameter used in each case can be found in \cref{tab:nuclear-param}.
\begin{table}[htbp]
  \small
  \centering
  \captionsetup{font=footnotesize}
  \caption{Table with nuclear parameters from each case.}
  \vspace{6pt}
  \begin{tabularx}{\textwidth}{CCCCCC}
    \toprule
    \textbf{Case} & \boldmath{$R_0$ (fm)} & \boldmath{$a$ (fm)} & \boldmath{$\beta_2$} & \boldmath{$\beta_3$} & \boldmath{$\gamma$} \\
    \midrule
    1 & 5.09 & 0.46 & 0.16 & 0    & $\pi/6$ \\
    2 & 5.09 & 0.46 & 0.16 & 0    & 0 \\
    3 & 5.09 & 0.46 & 0.16 & 0.20 & 0 \\
    4 & 5.09 & 0.46 & 0.06 & 0.20 & 0 \\
    5 & 5.09 & 0.52 & 0.06 & 0.20 & 0 \\
    6 & 5.02 & 0.52 & 0.06 & 0.20 & 0 \\
    \bottomrule
  \end{tabularx}
  \label{tab:nuclear-param}
\end{table}

Case $1$ has a nonzero $\beta_2$ that deforms the nuclei to an ellipsoid, and the triaxiality $\gamma$ deforms the ellipsoid so that the three axes are different from one another.  When $\gamma$ is zero (case 2), the ellipsoid has two axes that are equal and one that is different from the other two. In case 3, $\beta_3$ is turned on, 
which causes a pear-like shape to appear. Then, $\beta_2$ is reduced in case $4$, the diffuseness $a$ is raised to achieve case $5$, and from case $5$ to $6$, the nuclear radius is reduced. Therefore, by comparing the different cases, it is possible to observe the effect of varying each parameter individually.

\subsubsection{JETSCAPE parametrization}\label{subsubsec:jetscape-parametrization}

The other parameters of the simulation, such as the \trento{} parameters and free-streaming parameters follow the Grad JETSCAPE parametrization \cite{JETSCAPE:2020mzn}. This parametrization is obtained by Bayesian analysis, and the values are collected in \cref{tab:is-fs-param}. 
\begin{table}[htbp]
  \centering
  \captionsetup{font=footnotesize}
  \caption{Initial-state and free-streaming parameters of the JETSCAPE Grad parametrization.}
  \begin{tabularx}{\textwidth}{@{}Xcr@{}}
    \toprule
    \textbf{Parameter} & \textbf{Symbol} & \textbf{Value} \\
    \midrule
    \multicolumn{3}{@{}l}{\emph{Initial condition (T\raisebox{-0.5ex}{R}ENTo)}} \\
    Normalization (GeV/fm$^2$)          & $N$            & 5.73  \\
    Nucleon width (fm)                  & $w$            & 1.12  \\
    Cross-section (fm$^2$)              & $\sigma_c$     & 4.23  \\
    Fluctuation                         & $k$            & 0.907 \\
    Reduced thickness parameter         & $p$            & 0.063 \\
    \addlinespace
    \multicolumn{3}{@{}l}{\emph{Free streaming}} \\
    Free-streaming time (fm/$c$)        & $\tau_R$       & 1.46  \\
    Energy-dependence exponent          & $\alpha$       & 0.031 \\
    \bottomrule
  \end{tabularx}
  \label{tab:is-fs-param}
\end{table}

In JETSCAPE parametrization, the switching time is parametrized as 
\begin{equation}
\label{eq:fstime}
    \tau_{\mathrm{switch}} = \tau_R\left(\frac{\{\bar \varepsilon\}}{4\;\mathrm{GeV}/\mathrm{fm}^2}\right)^{\alpha},
\end{equation}
where 
\begin{equation}
  \{\bar \varepsilon\} = 
   \frac{\int \diff x \,\diff y \; \bar \varepsilon(x,y) \{\bar \varepsilon\}(x,y) }{\int \diff x \,\diff y \;  \bar \varepsilon(x,y) }.
\end{equation}

\subsubsection{Centrality selection}\label{subsubsec:centrality-selection}

The centrality selection is done in terms of the integrated initial state energy as a proxy for the final multiplicity. Here, to perform an apples-to-apples comparison all cases are combined to define the centrality bins, and the bins are then universal to all cases. In the experiment, on the other hand, each system will have different bins, defined by their own energy.

\subsection{Simulation results}\label{subsec:simulation-results}

To have enough statistics, 10M minimum-bias\footnote{Minimum-bias in this context means that events are sampled without restriction with all possible impact parameters, and the centralities are defined later.  } initial conditions are generated and used to calculate the initial state and free-streaming estimators. 

The free-streaming time in \cref{eq:fstime} is called the variable time in the figures, since it depends on the energy, and it has an approximate value $\tau_{\mathrm{FS}} \sim 1.4$. In addition to this time, a constant free-streaming time of $\tau_s = 1.0~\mathrm{fm}/c$ is used to compare the effects of different free-streaming times. 

\begin{figure}[h!]
  \centering
   \includegraphics[width=\linewidth]{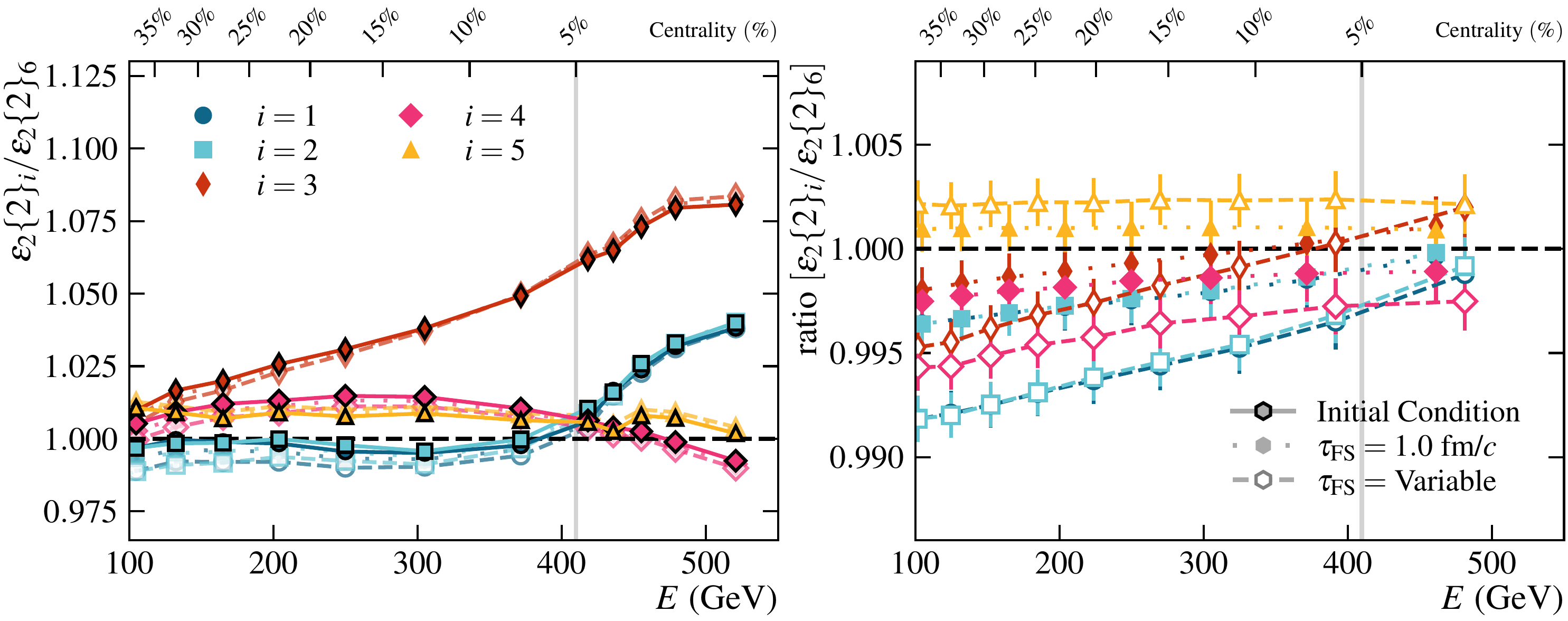}
  \captionsetup{font=footnotesize}
  \caption[$\varepsilon_2$  ratios for initial conditions and after free-streaming  ]{$\varepsilon_2$ ratios on the left and double ratios on the right for initial conditions and after free-streaming for two different free-streaming times.}
  \label{fig:isobareps}
\end{figure}

The first interesting comparison is between $\varepsilon_2$ ratios. They are calculated for initial conditions and also after free streaming, for two different free-streaming times in \cref{fig:isobareps}. On the left, the regular ratio between systems is shown. On the right, the notation \textit{ratio} represents a double ratio, where the first ratio is system $i$ over system $6$, before and after free-streaming. For a quantity $a$ 
\begin{equation}
    \mathrm{ratio}[a_i/a_6] = \frac{(a_i/a_6)_{\mathrm{FS}}}{(a_i/a_6)_{IC}}.
\end{equation}

Looking at the right-hand side figure, it is possible to see that for all cases, the impact of the free-streaming time is not greater than 1\%  for the $\varepsilon_2$ ratios, and the two different times are almost indistinguishable. 

On the left-hand side, comparing cases 1 and 2, it is possible to see that $\varepsilon_2$ ratios are not sensitive to the triaxiality $\gamma$. The comparison between cases 2 and 3 on the figure on the left evidences the non-trivial interplay between $\beta_2$ and $\beta_3$ in $\varepsilon_2$ ratios. Looking at cases 3 and 4, on the left, it is possible to see that when $\beta_2$ decreases, the $\varepsilon_2$ ratio also decreases, showing this observable's extreme sensitivity to this parameter, which is expected given the connection between $\varepsilon_2$ and the elliptical shape of the underlying events.  Comparing cases 4 and 5 it is observed that $\varepsilon_2$ ratios are not sensitive to the diffuseness $a$. 

\begin{figure}[h!]
  \centering
   \includegraphics[width=\linewidth]{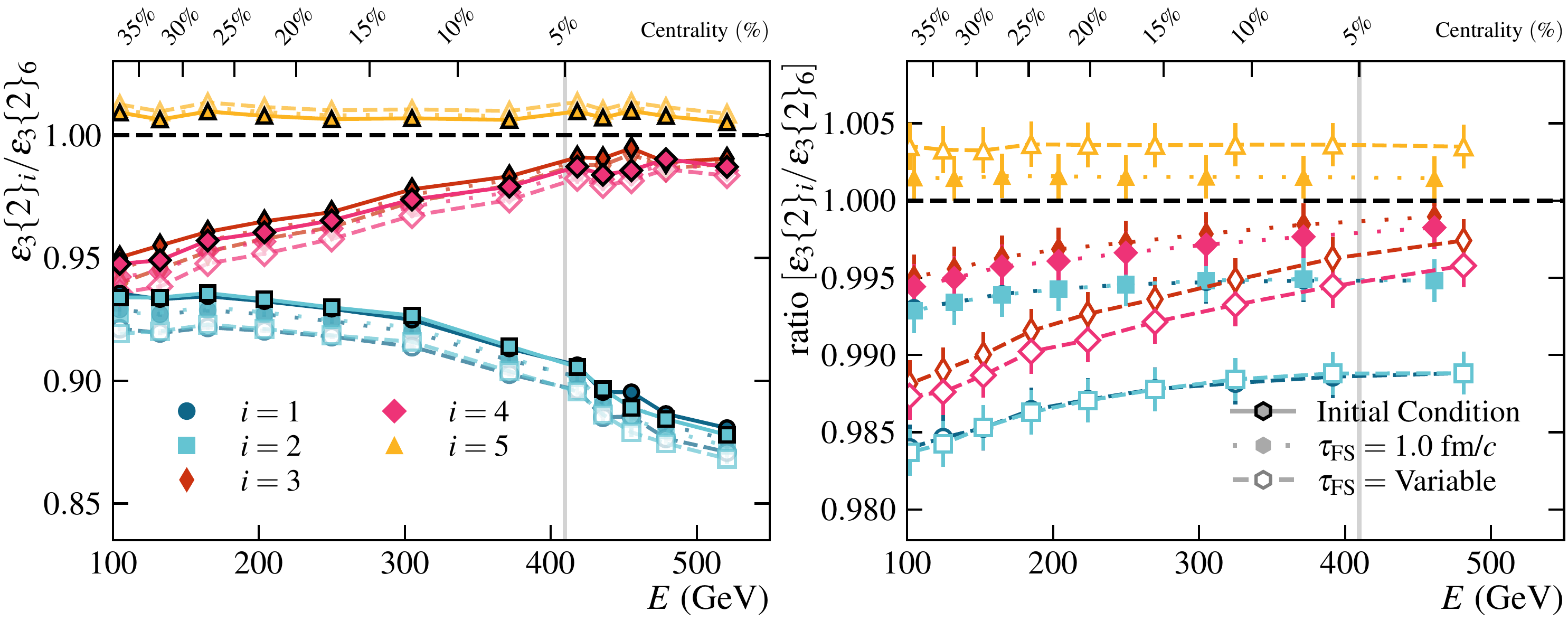}
  \captionsetup{font=footnotesize}
  \caption[$\varepsilon_3$  ratios for initial conditions and after free-streaming  ]{$\varepsilon_3$ ratios on the left and double ratios on the right for initial conditions and after free-streaming for two different free-streaming times. }
  \label{fig:isobareps3}
\end{figure}

For $\varepsilon_3$, it is now possible to see on the right-hand side of \cref{fig:isobareps3} that free-streaming effects on the ratios increase when comparing to $\varepsilon_2$, reaching up to $2\%$ for the larger free-streaming time. The different free-streaming times also become distinguishable for cases one and two.  On the left-hand side, the effects of $\beta_3$ are evident, where the two cases (1 and 2) which have a zero $\beta_3$ split from the others. Comparing cases $3$ and $4$, it is possible to see that this ratio cannot see the difference in $\beta_2$. In addition, for mid-central collisions, it is possible to see the large effects of $a$ by looking at case $5$. 

\begin{figure}[h!]
  \centering
   \includegraphics[width=\linewidth]{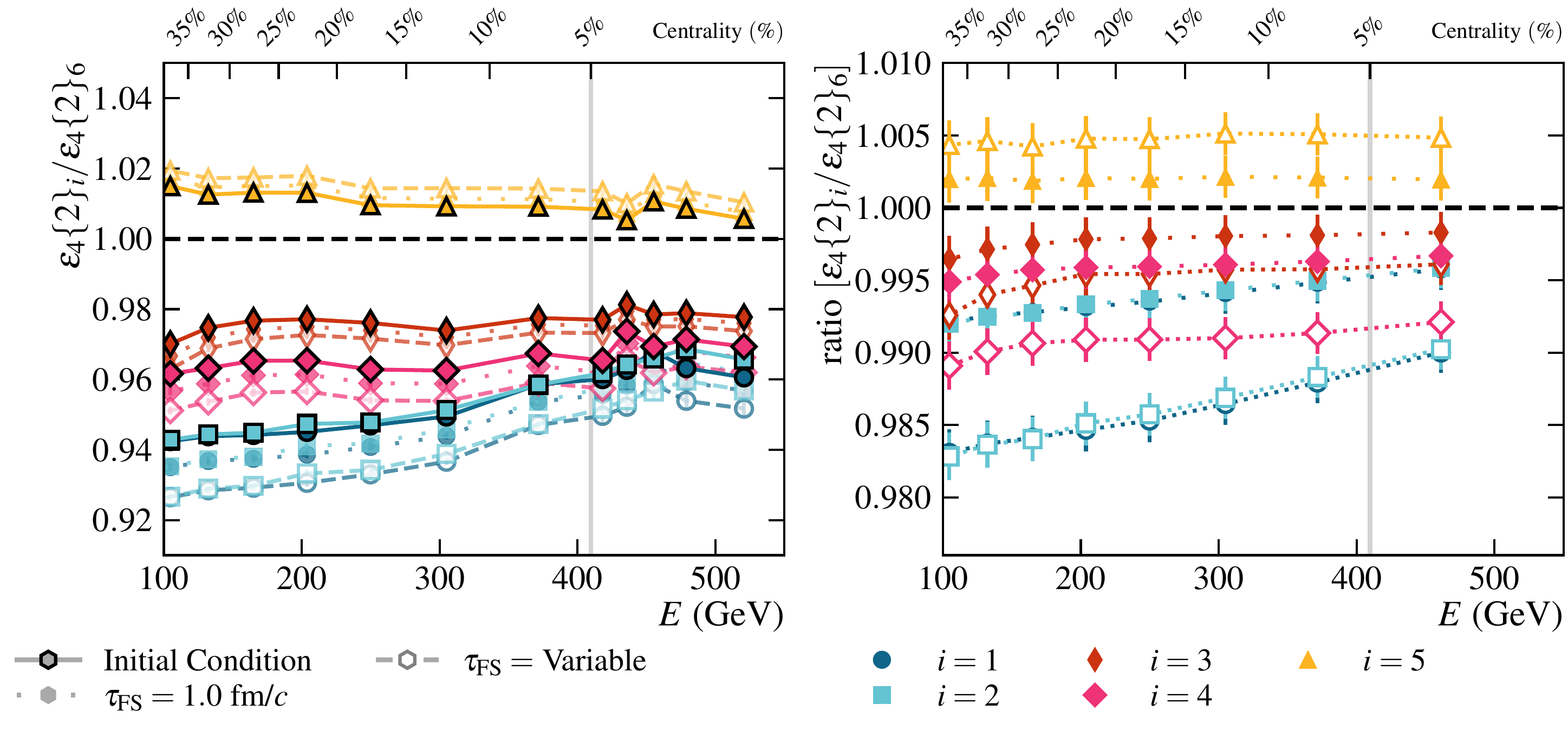}
  \captionsetup{font=footnotesize}
  \caption[$\varepsilon_4$  ratios for initial conditions and after free-streaming  ]{$\varepsilon_4$ ratios on the left and double ratios on the right for initial conditions and after free-streaming for two different free-streaming times.}
  \label{fig:isobareps4}
\end{figure}

In \cref{fig:isobareps4}, on both panels it is possible to see an increase in the free-streaming effects on the $\varepsilon_4$ ratios when compared to $\varepsilon_2$ and $\varepsilon_3$, showing that the free-streaming effects increase with the harmonic order. Besides that, $\varepsilon_4$ shows an extremely large sensitivity to the diffuseness $a$ for all centralities, which can be observed by looking at case $5$. Thus, by combining the different $\varepsilon$ it is possible to constrain all the different nuclear geometry parameters except for $\gamma$.

\begin{figure}[h!]
  \centering
   \includegraphics[width=\linewidth]{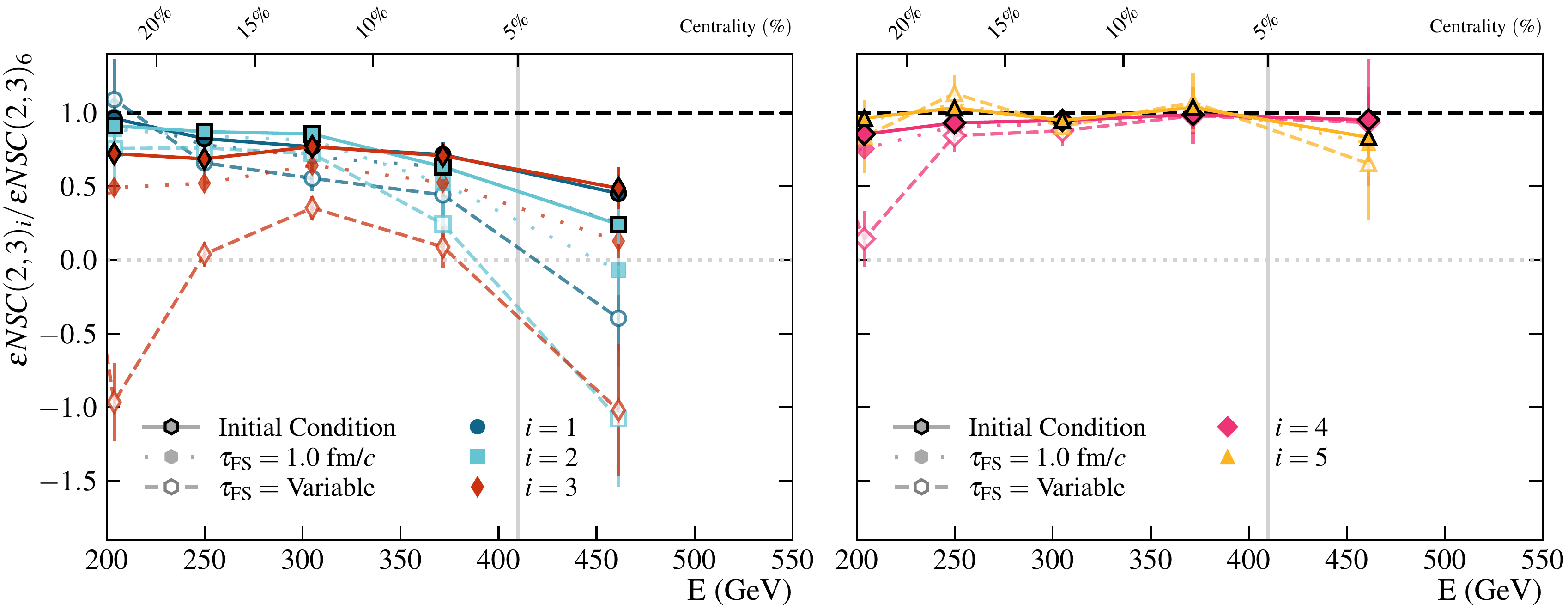}
  \captionsetup{font=footnotesize}
  \caption[$\varepsilon NSC (2,3)$  ratios for initial conditions and after free-streaming  ]{$\varepsilon NSC (2,3)$ ratios on the left and right for the different cases. }
  \label{fig:isobarnsc}
\end{figure}

Larger effects of free-streaming can be found in the normalized symmetric cumulant estimator $\varepsilon NSC (2,3)$, shown in \cref{fig:isobarnsc}. For this observable, it is possible to see comparing cases $1$,$2$,$3$ with $4$,$5$ that free-streaming has large effects on this observable when $\beta_2 \neq 0$. For $i=3$, it is possible to distinguish the IC and the two different free-streaming times lines, and in addition, there is a double sign change for this case. Thus, this observable could be used to constrain the pre-equilibrium phase duration due to its high sensitivity to it.

\begin{wrapfigure}{r}{0.49\linewidth}
  \centering
  \includegraphics[width=\linewidth]{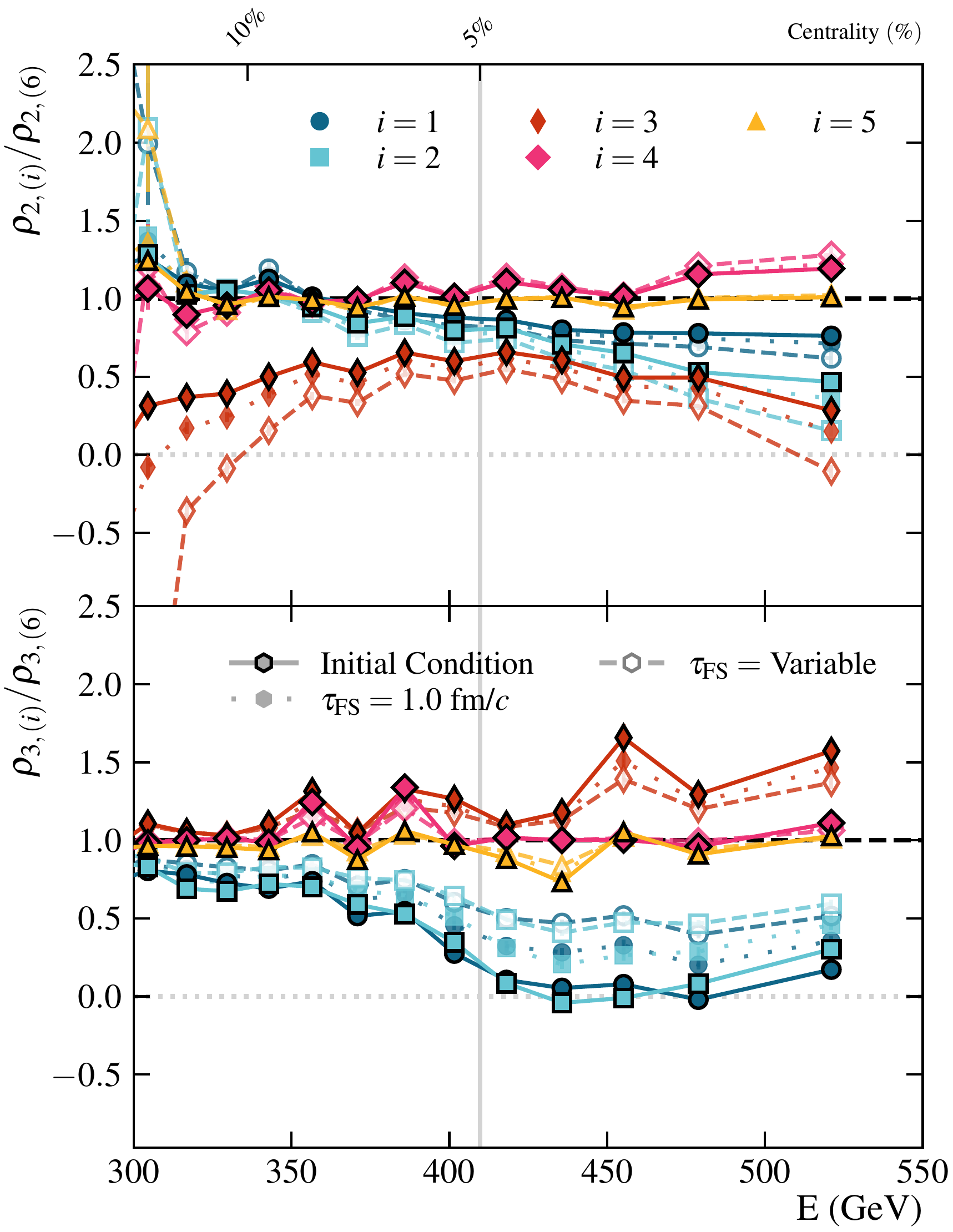}
  \captionsetup{font=footnotesize}
  \caption[$\rho_2$ and $\rho_3$ ratios for initial conditions]{$\rho_2$ ratios on the left and $\rho_3$ ratios on the right for initial condition.}
  \label{fig:isobarrhon}
\end{wrapfigure}

Another interesting quantity that can be calculated using the initial condition is the Pearson Correlator $\rho^{IC}_n$, shown in \cref{fig:isobarrhon}.
By looking the $\rho^{IC}_2$ ratios, comparing cases 1 and 2, it is possible to see the effect of the triaxiality $\gamma$ on this observable, while $\rho^{IC}_3$ does not show sensitivity to $\gamma$. Moreover, the figures also show that the free-streaming effect is enhancing the triaxiality effect on $\rho_2$ ratios, causing the split to increase from $\approx 0.3$ from the initial condition to $\approx 0.5$ after the pre-equilibrium.

Comparing cases 2 and 3, the strong effect of $\beta_3$ on $\rho^{IC}_2$ ratios becomes evident for the centralities close to $10\%$. For case $3$, it is also possible to see that without free-streaming, the correlator is always positive. Once free-streaming is turned on with $\tau_{\mathrm{FS}} = 1$~fm/c, there is a sign change for mid-central collisions, and by increasing the free-streaming time to the variable one, this becomes a double sign change.

For the $\rho^{IC}_3$ ratios, it is possible to observe the effect of a non-zero $\beta_3$. In addition, free-streaming suppresses the differences for this observable, in opposition to its effect in $\rho_2$.
Moreover, by comparing cases 3 and 4, one observes the great effect of reducing $\beta_2$ on the $\rho^{IC}_2$ ratios, while the $\rho^{IC}_3$ ratios are not very sensitive to this parameter. Additionally, comparing cases 4 and 5, neither $\rho^{IC}_2$ ratios nor $\rho^{IC}_3$ ratios show sensitivity to the diffuseness $a$, and free-streaming effects are close to zero.

These results indicate that the correlator $\rho_{2,3}$ can be used together with $\varepsilon_{2,3,4}$ to place 
constraints on the nuclear structure parameters, since they have different sensitivities to the different nuclear geometry parameters. In addition, the results show a
strong dependence of both $\rho_{2,3}$ and $\varepsilon\mathrm{NSC}(2,3)$ on the free-streaming
time, which may in turn be used to constrain the duration of the pre-equilibrium phase.

In addition to the isobars, there is a lot of interest in nuclear deformation and its connection
to final-state particles. More recently, the LHC has conducted light-ion runs
\cite{ALICE:2025luc, ATLAS:2025nnt, CMS:2025tga}, colliding $^{16}$O+$^{16}$O and
$^{20}$Ne+$^{20}$Ne, both which have non-trivial shapes: an $\alpha$-cluster structure
for $^{16}$O and an ``bowling-pin'' shape for $^{20}$Ne.
\chapter{Theory of relativistic hydrodynamics}\label{ch:theory-relativistic-hydrodynamics}

The idea of using hydrodynamics to describe collisions goes back to Landau \cite{Belenkij:1955pgn}, building on Fermi's statistical model \cite{Fermi:1950frz}, and was later developed further by Bjorken's boost-invariant solution \cite{Bjorken:1982qr}. Currently, it is the main theory used to describe the quark-gluon plasma expansion and cooling. This chapter introduces the theory behind relativistic hydrodynamics, which will be at the core of the simulation model.

The hydrodynamical description of a system can be understood as an effective field theory which describes the long-distance and long-time behavior of many-body systems \cite{Denicol:2021clh,Kovtun:2012rj,Romatschke:2017ejr}. In the traditional approach, the system can be regarded as a continuum composed of fluid elements, each of which is in local thermodynamic equilibrium, although each element can be in a different thermodynamic state. Thus, the thermodynamic quantities are promoted to fields and the system can be described by the fundamental hydrodynamical variables $T(x)$, $\mu_X(x)$ and a four-velocity field $u^\mu(x)$.

Hydrodynamics can also be thought of as a coarse-graining of the microscopic degrees of freedom, and relies on a separation of scales between the microscopic interactions and the variation of the relevant macroscopic fields. Therefore, to ensure the validity of the hydrodynamical description, each of the fluid elements needs to be large enough to ensure the local thermodynamical equilibrium, but small enough to be an infinitesimal element of the continuous fluid. For a given microscopic scale $\lambda$ and a macroscopic scale $L$, the separation of scales is quantified by the Knudsen number
\begin{equation}
    \mathrm{Kn} = \frac{\lambda}{L}.
\end{equation}
Thus, hydrodynamics can be safely applied when $ \mathrm{Kn} \ll 1$.
\newpage

\section{Equations of motion}
\label{sec:equations-motion}
The equations that govern the fluid evolution are just the energy-momentum and charge conservation equations,
\begin{align}
    \nabla_\mu T^{\mu \nu} &= j^\nu,\\
   \nabla_\mu N^\mu_X &= \rho_X,
    \label{eq:tmunuhydrocon}
\end{align}
where $\nabla_\mu$ is the covariant derivative. In the equations, $j^\mu$ is a source of energy-momentum and $\rho_X$ a source of charge $X$. The source terms can be used to model the jet-medium interaction, where the jet is constantly depositing energy and momentum, and might deposit charge if fully absorbed. Moreover, they can also be used to introduce dynamical initial conditions, where new fluid arrives through the source, as well as to add interactions with electromagnetic fields. In the absence of any source term, the equations simplify to 
\begin{align}
    \nabla_\mu T^{\mu \nu} &=0,\\
   \nabla_\mu N^\mu_X &= 0.
    \label{eq:conservation-nosource}
\end{align}

For ideal hydrodynamics, the local rest-frame of the fluid is defined to be the one where there is no energy flow and no charge current. Then, in the LRF, $T^{\mu\nu} = \mathrm{diag}(\varepsilon,P,P,P)$ and $N^\mu_X =  (n_X,\vec{0})$, where $\varepsilon$ is the energy density, $P$ the pressure and $n_X$ the charge $X$ density.
By  considering that, for each point $x$, the fluid moves with four-velocity $u(x)$ the general energy-momentum tensor and  charge current can be written as
\begin{align}
    T^{ \mu \nu} &= \varepsilon u^\mu u^\nu - \Delta^{\mu \nu}P , \label{eq:ideal-line1} \\
    N^{\mu}_X &= n_X u^\mu \label{eq:ideal-line2},
\end{align}
where $\Delta^{\mu \nu} = g^{\mu \nu} - u^\mu u^\nu$ is the projector that is orthogonal to the four-velocity.

By substituting \cref{eq:ideal-line1} and~\labelcref{eq:ideal-line2} into the conservation equations and taking the parallel and orthogonal projections, it is possible to rewrite these equations as 
\begin{align}
   D\varepsilon + \left(\varepsilon+P\right) \theta &= 0, \label{eq:eq-motion1} \\
   \left(\varepsilon+P\right) Du^\mu - \nabla^{\langle\mu\rangle} P &= 0, \label{eq:eq-motion2} \\
   Dn_X + n_X \theta &=0, \label{eq:eq-motion3}
\end{align}
where  $\nabla^{\langle\mu\rangle} = \Delta^{\mu\nu}\nabla_\nu$, $D = u^\mu \nabla_\mu $ are the orthogonal and parallel derivatives, and $\theta = \nabla_\mu u^\mu$ the expansion rate.
In this form, the equations can be respectively identified as energy conservation, momentum conservation, and charge conservation. By using the thermodynamical relations in the equations above, it is also possible to find the entropy conservation equation
\begin{equation}
     \nabla_\mu (su^\mu) = D s + s \theta =0.
\end{equation}

Thus, there are $4+N_{\mathrm{charges}}$ independent equations in the set~\labelcref{eq:eq-motion1,eq:eq-motion2,eq:eq-motion3} (the momentum equation has only three independent components, since $u_\mu Du^\mu = 0$) and $6+N_{\mathrm{charges}}$ variables, $\varepsilon,P, u^\mu, n_X$. The four-velocity normalization $u^\mu u_\mu = 1$ allows us to eliminate one of the variables, reducing it to $5+N_{\mathrm{charges}}$.  To close the set, an equation of state needs to be provided, which will then give $P(\varepsilon,n_X)$,  connecting the hydrodynamic description with the underlying theory. 

\section{Dissipative corrections}\label{sec:dissipative-corrections}

In the ideal case, the local fluid element is in thermodynamic equilibrium, and its
movement is caused by the other fluid elements pushing it, causing the charge and
energy to just be transported in the direction of the fluid velocity. However, the
underlying microscopic interactions can transfer energy, charge, and momentum in
all directions. This transport acts to bring the thermodynamic state of neighboring
fluid elements closer, moving the whole system towards global equilibrium, and at
the same time preventing each element from being exactly in local equilibrium \cite{Denicol:2021clh}.

Since the dissipative process originates from the microscopic interactions, for a system where hydrodynamics is a good approximation (small Knudsen), the dissipation should be a small correction on top of the ideal fluid equations. The energy-momentum and charge currents with the dissipative relations are given by 
\begin{align}
    T^{ \mu \nu} &= \varepsilon u^\mu u^\nu - \Delta^{\mu \nu}P +\tau^{\mu\nu}, \label{eq:conserv-line1} \\
    N^{\mu}_X &= n_X u^\mu  + q_X^{\mu}\label{eq:conserv-line2},
\end{align}
where $q^\mu_X$ is the $X$ charge diffusion current and $\tau^{\mu \nu}$ the energy-momentum dissipative correction. The latter can be further decomposed in terms of its irreducible components
\begin{equation}
    \tau^{\mu\nu} = -\Pi\Delta^{\mu\nu} + u^\mu h^\nu + u^\nu h^\mu + \pi^{\mu\nu} ,
\end{equation}
where we need to impose  $u_\mu u_\nu T^{\mu \nu} = \varepsilon$ and $u_\mu N^\mu_X = n_X$. In addition, the dissipative corrections must obey
\begin{equation}
    q^\mu_X u_\mu = 0, \qquad
    h^\mu  u_\mu = 0 , \qquad
    \pi^{\mu \nu} u_\mu = 0 ,
\end{equation}
and $\pi^{\mu \nu}$ must be symmetric and traceless.

Thus, it is possible to identify each term with its physical role. As mentioned
before, $q^\mu_X$ is the charge diffusion current, which transports charge in the
directions that are orthogonal to the fluid velocity. Similarly, $h^\mu$ is the heat flow, which transports energy
orthogonally to $u^\mu$. 
$\Pi$ is the bulk viscous pressure, corresponding to an isotropic contribution to
the momentum transport, while
$\pi^{\mu\nu}$ is the shear-stress tensor, which accounts for the anisotropic part. 

\subsection{Local rest frame}\label{subsec:local-rest-frame}

For ideal hydrodynamics, in the rest frame, both energy and charge flow were absent, but the heat and diffusion currents break this definition; thus, the LRF needs to be redefined. The usual choice for heavy-ion collisions is the Landau frame \cite{landau_hydro},
where the four-velocity is defined as following the energy flow
\begin{equation}
    u_\mu T^{\mu \nu} = \varepsilon u^\nu,
\end{equation}
which implies that in this frame, $h^\mu = 0$. This frame will be adopted in this work.

In addition, it is also possible to choose the Eckart frame \cite{Eckart:1940te}, where the four-velocity is defined as following one of the conserved charge flow
\begin{equation}
    N^\mu_{X} = n_X u^\mu,
\end{equation}
and then in this frame $q^\mu_X = 0$, and $X$ is chosen as one of the conserved charges. This frame is mostly used in astrophysics, where the baryon charge is used to define the flow due to the baryon-rich matter that is studied in these systems \cite{Font:2008fka}.

\subsection{Navier-Stokes approximation}\label{subsec:navier-stokes-approximation}

In the presence of dissipation, the equations of motion in the Landau frame can be written as 
\begin{align}
    D\varepsilon + \left(\varepsilon + P + \Pi\right)\theta - \pi^{\mu\nu}\sigma_{\mu\nu} &= 0, \\
    \left(\varepsilon + P + \Pi\right)Du^\mu - \nabla^{\langle\mu\rangle}\left(P+\Pi\right) + \Delta^{\mu}_{\ \nu}\nabla_\alpha \pi^{\alpha\nu} &= 0, \\
    Dn_X + n_X \theta + \nabla_\mu q^\mu_X &= 0,
    \label{eq:eq-motion-diss}
\end{align}
where the shear tensor is given by \footnote{Note that this term appears due to the shear orthogonality, making $\pi^{\mu\nu}\nabla_\mu u_\nu =  \pi^{\mu\nu}\sigma_{\mu\nu}$.}
\begin{equation}
    \sigma^{\mu\nu} = \frac{1}{2}\left(\nabla^{\langle \mu \rangle} u^\nu + \nabla^{\langle \nu \rangle} u^\mu\right)
    - \frac{1}{3}\Delta^{\mu\nu}\theta .
    \label{eq:shear-tensor}
\end{equation}
From the thermodynamical relations, the entropy production with the new terms becomes 
\begin{equation}
     \nabla_\mu (su^\mu) = D s + s \theta = \alpha_X \nabla_\mu q^\mu_X -\frac{1}{T}\Pi \theta + \frac{1}{T} \pi^{\mu\nu}\sigma_{\mu\nu},
     \label{eq:dissipative-entropy-prod}
\end{equation}
where $\alpha_X = \mu_X/T$.

Given the constraints on the shear-stress tensor and diffusion currents, the equations now have: $5$ independent shear-stress tensor components, the bulk pressure, and $3 \times N_{\mathrm{charges}}$ independent diffusion components as additional variables. Therefore, to solve the equations of motion, these quantities need to be specified.

The simplest approach is the generalization of the Navier-Stokes equations for the relativistic case for a single charge \cite{landau_hydro}. For this, it is possible to rewrite the entropy production equation 
\begin{equation}
     \nabla_\mu (su^\mu - \alpha q^\mu) = -q^\mu \nabla_{\langle \mu \rangle} \alpha-\frac{1}{T}\Pi \theta + \frac{1}{T} \pi^{\mu\nu}\sigma_{\mu\nu},
\end{equation}
and the term $S^\mu = su^\mu - \alpha q^\mu$ is identified as a generalized entropy current. Then, assuming that the dissipative fields are functions of the fundamental quantities, the simplest choice that ensures positive entropy production is to take \footnote{The diffusion current is a space-like vector and obeys $q^\mu q_\mu \leq 0$.}
\begin{align}
    \Pi &= -\zeta \theta, \\
    \pi^{\mu\nu} &= 2\eta\, \sigma^{\mu\nu}, \\
    q^\mu &= \kappa\, \nabla^{\langle\mu\rangle} \alpha,
    \label{eq:navier-stokes}
\end{align}
where the shear viscosity $\eta$, the bulk viscosity $\zeta$, and the diffusion coefficient $\kappa$ are the proportionality constant  known as transport coefficient) which multiply the quantity known as the thermodynamical force. Each force is the main driver of the given dissipative current. Moreover, the transport coefficients are inputs for the model and depend on the underlying microscopical model. Positive entropy production requires $\eta, \zeta, \kappa \geq 0$.

For more than one charge, the diffusion couples with the gradients of the other chemical potentials
\begin{equation}
    q^\mu_X = \sum_Y \kappa_{XY}\, \nabla^{\langle\mu\rangle} \alpha_Y ,
    \label{eq:diffusion-matrix}
\end{equation}
and the diffusion coefficient is promoted to a diffusion matrix \cite{Fotakis:2019nbq,Greif:2017byw}.

\subsection{Israel-Stewart theories}\label{subsec:israel-stewart-theories}

However, it can be shown that the Navier-Stokes formulation is acausal and unstable \cite{Hiscock:1985zz, Denicol:2008ha}, and it cannot be used to describe the hydrodynamic expansion correctly. As an example, for the diffusion current: any small spatial perturbation in the $\alpha_X$ will create a diffusion current instantaneously, which means that information propagates faster than light and create instabilities. 

The simplest fix is to promote the dissipative fields to dynamical variables, and add a relaxation time in their equations \cite{muller1967,Israel:1976tn}
\begin{align}
   \tau_\Pi D\Pi + \Pi &= -\zeta \theta, \\
   \tau_\pi \Delta^{\mu\nu}_{\alpha\beta} D \pi^{\alpha\beta} + \pi^{\mu\nu} &= 2\eta\, \sigma^{\mu\nu}, \\
    \tau^q_{XY} \Delta^{\mu}_{\ \nu} D q^\nu_Y + q^\mu_X &= \kappa_{XY}\, \nabla^{\langle\mu\rangle} \alpha_Y ,
    \label{eq:israel-stewart}
\end{align}
where now, instead of responding instantaneously to the fields, the currents will relax towards their Navier-Stokes values on the timescales $\tau_\Pi$, $\tau_\pi$ and $ \tau^q_{XY}$, which are additional transport coefficients, and the resulting equations can be proven to be causal for small perturbations (see \cref{subsec:causality-stability}).

The full Israel-Stewart theory can be obtained by adding quadratic (or second-order) \footnote{Since the Navier-Stokes entropy has only linear terms in the dissipative currents, the Navier-Stokes theory is also known as a first-order theory.} terms in the dissipative currents to the generalized entropy current (for a single charge) \cite{Israel:1979wp}
\begin{equation}
    S^\mu = su^\mu - \alpha q^\mu  -\frac{1}{2} u^{\mu} \left( \delta_{0} \Pi^{2} - \delta_{1} q_{\alpha} q^{\alpha} + \delta_{2} \pi_{\alpha\beta} \pi^{\alpha\beta} \right) - \gamma_{0} \Pi q^{\mu} - \gamma_{1} \pi^{\mu}_{\ \nu} q^{\nu},
\end{equation}
where the $\delta $ and $\gamma$ coefficients are new transport coefficients that need to be inputs, and the equation for each dissipative field is obtained from the entropy production. In addition, a similar approach can be used to derive the ADNH formalism \cite{Almaalol:2022pjc}, which generalizes the entropy production to multiple charges and adds new second-order terms with the shear-bulk coupling. 

\subsection{14-moment expansion}\label{subsec:14-moment-expansion}

Assuming a weakly interacting fluid, the microscopic dynamics can also be described by the relativistic Boltzmann equation, and equations similar to the Israel--Stewart ones can be derived directly from kinetic theory. For the relativistic Boltzmann equation
\begin{equation}
    k^\mu \partial_\mu f_k = C[f],
\end{equation}
the non-equilibrium single particle distribution with mass $m$ can be written as \cite{Israel:1979wp,Denicol:2012cn}
\begin{equation}
    f_k = \frac{1}{\exp(-y_k) + a},
\end{equation}
where $a = -1$ for bosons, $+1$ for fermions and $0$ for the classical gas. In equilibrium $f_k \to f_{0k}$, with
\begin{equation}
    y_{0k} = \alpha - \frac{1}{T} u_\mu k^\mu ,
\end{equation}
which reduces to the regular particle distribution.

The distribution function is then expanded around the equilibrium value
\begin{equation}
    f_k = f_{0k} + f_{0k}(1 - a f_{0k}) \delta y_{k} + \dots ,
\end{equation}
where 
\begin{equation}
    \delta y_{k} = \lambda + \lambda_\mu k^\mu + \lambda_{\mu \nu} k^{\mu} k^{\nu} + \dots
\end{equation}
is the expansion in terms of the particle momentum. The equations are then obtained by truncating the expansion to second order in the momenta, generating 14 independent moments \cite{Grad:1949zza,Israel:1979wp}. 

The energy-momentum tensor and charge current are then given by \cref{eq:tmunu-kin,eq:nmu}. Then the dissipative currents are identified by applying the Landau reference frame definition and matching it with the hydrodynamic energy-momentum tensor and charge current \footnote{This is done carefully in \cref{app:deltaf} for a multi-charge system.}
\begin{equation}
    \Pi = -\frac{m^2}{3}\int \diff K\, \delta f_{\vec{k}} ,
    \qquad
    q^{\mu} = \int \diff K\, k^{\langle\mu\rangle}\, \delta f_{\vec{k}} ,
    \qquad
    \pi^{\mu\nu} = \int \diff K\, k^{\langle\mu}k^{\nu\rangle}\, \delta f_{\vec{k}} .
\end{equation}

Thus, the evolution equation for these quantities can be obtained by differentiating these expressions and substituting the Boltzmann equation. Then, the equations will depend on the collision term, which can also be approximated by the 14-moment truncation. In addition to the equations for the fields, it is also possible to obtain the transport coefficients, since the equations are already derived from a microscopic model, in contrast to the entropy current derivation.

\subsection{The DNMR formalism}\label{subsec:dnmr-formalism}

The truncation in the second order of moments is somewhat arbitrary, and there is no physical reason to assume that the higher order terms contribute less than the ones that were chosen.

The Denicol--Niemi--Moln\'ar--Rischke (DNMR) formalism \cite{Denicol:2012cn,Molnar:2013lta} uses a similar approach of expanding the microscopic distribution function around the equilibrium value in an irreducible moments basis without any truncation in the distribution function 
\begin{equation}
    \rho_r^{\mu_1 \cdots \mu_\ell} = \int \diff K \, (k \cdot u)^{r} \,
    k^{\langle \mu_1} \cdots k^{\mu_\ell \rangle} \, \delta f_{\vec{k}} .
\end{equation}

Then, similar to the 14-moments expansion, the dissipative currents are identified, and the Landau matching is done, yielding an exact but infinite equation for the fields. What is then  truncated is not the distribution, but the equations, which are truncated in the Knudsen number and in the inverse Reynolds number:
\begin{equation}
    \mathrm{R}^{-1}_{\Pi} = \frac{|\Pi|}{P} \ , \qquad
    \mathrm{R}^{-1}_{q_X} = \frac{\sqrt{\bigl|q_X^{\mu}\,q_{X,\mu}\bigr|}}{|n_X|} \ , \qquad
    \mathrm{R}^{-1}_{\pi} = \frac{\sqrt{\bigl|\pi^{\mu\nu}\pi_{\mu\nu}\bigr|}}{P} \ ,
    \label{eq:inv-reynolds}
\end{equation}
and measure the size of the dissipative fields compared to the equilibrium ones.

Thus, the equation is truncated in second order in Knudsen, inverse Reynolds and their product, then including the terms in $\mathcal{O}(\mathrm{Kn}^2)$, $\mathcal{O}(\mathrm{Kn}\,\mathrm{R}^{-1})$
and $\mathcal{O}(\mathrm{R}^{-2})$, which are grouped in $\mathcal{K}$,
$\mathcal{J}$ and $\mathcal{R}$ respectively.  The resulting equations of motion take the form \cite{Denicol:2021clh}
\begin{align}
    \tau_\Pi \dot{\Pi} + \Pi &= -\zeta\theta + \mathcal{J} + \mathcal{K} + \mathcal{R} , \label{eq:dnmr-bulk}\\
    \tau_q \Delta^{\mu}_{\ \nu}\dot{q}^{\nu} + q^\mu &= \kappa \nabla^{\langle\mu\rangle}\alpha
        + \mathcal{J}^\mu + \mathcal{K}^\mu + \mathcal{R}^\mu , \label{eq:dnmr-diffusion}\\
    \tau_\pi \Delta^{\mu\nu}_{\alpha\beta}\dot{\pi}^{\alpha\beta} + \pi^{\mu\nu}
        &= 2\eta\sigma^{\mu\nu} + \mathcal{J}^{\mu\nu} + \mathcal{K}^{\mu\nu}
        + \mathcal{R}^{\mu\nu} , \label{eq:dnmr-shear}
\end{align}
where the tensors $\mathcal{J}$ are given by
\begin{align}
    \mathcal{J} &= - \ell_{\Pi q}\nabla_{\langle\mu\rangle} q^\mu
        - \tau_{\Pi q} q_\mu \dot{u}^\mu
        - \delta_{\Pi\Pi}\Pi\theta
        - \lambda_{\Pi q} q_\mu \nabla^{\langle\mu\rangle} \alpha
        + \lambda_{\Pi\pi}\pi^{\mu\nu}\sigma_{\mu\nu} , \nonumber \\
    \mathcal{J}^\mu &= - q_\nu \omega^{\nu\mu}
        - \delta_{qq} q^\mu \theta
        - \ell_{q\Pi}\nabla^{\langle\mu\rangle}\Pi
        + \ell_{q\pi}\Delta^{\mu\nu}\nabla_{\langle\lambda\rangle} \pi^{\lambda}_{\ \nu}
        + \tau_{q\Pi}\Pi \dot{u}^\mu
        - \tau_{q\pi}\pi^{\mu\nu}\dot{u}_\nu \nonumber \\
        &\quad - \lambda_{qq} q_\nu \sigma^{\mu\nu}
        + \lambda_{q\Pi}\Pi\nabla^{\langle\mu\rangle}\alpha
        - \lambda_{q\pi}\pi^{\mu\nu}\nabla_{\langle\nu\rangle}\alpha , \nonumber \\
    \mathcal{J}^{\mu\nu} &= 2\pi^{\langle\mu}_{\ \lambda}\omega^{\nu\rangle\lambda}
        - \delta_{\pi\pi}\pi^{\mu\nu}\theta
        - \tau_{\pi\pi}\pi^{\lambda\langle\mu}\sigma^{\nu\rangle}_{\ \lambda}
        + \lambda_{\pi\Pi}\Pi\sigma^{\mu\nu}
        - \tau_{\pi q} q^{\langle\mu}\dot{u}^{\nu\rangle} \nonumber \\
        &\quad + \ell_{\pi q}\nabla^{\langle\mu}q^{\nu\rangle}
        + \lambda_{\pi q} q^{\langle\mu}\nabla^{\nu\rangle}\alpha ,
    \label{eq:dnmr-J}
\end{align}
the $\mathcal{K}$ by
\begin{align}
    \mathcal{K} &= \tilde{\zeta}_1 \omega_{\mu\nu}\omega^{\mu\nu}
        + \tilde{\zeta}_2 \sigma_{\mu\nu}\sigma^{\mu\nu}
        + \tilde{\zeta}_3 \theta^2
        + \tilde{\zeta}_4 I_\mu I^\mu
        + \tilde{\zeta}_5 F_\mu I^\mu
        + \tilde{\zeta}_6 F_\mu F^\mu \nonumber \\
        &\quad + \tilde{\zeta}_7 \nabla_{\langle\mu\rangle} I^\mu
        + \tilde{\zeta}_8 \nabla_{\langle\mu\rangle} F^\mu , \nonumber \\
    \mathcal{K}^\mu &= \tilde{\varkappa}_1 \sigma^{\mu\nu} I_\nu
        + \tilde{\varkappa}_2 \sigma^{\mu\nu} F_\nu
        + \tilde{\varkappa}_3 I^\mu \theta
        + \tilde{\varkappa}_4 F^\mu \theta
        + \tilde{\varkappa}_5 \omega^{\mu\nu} I_\nu \nonumber \\*
        &\quad + \tilde{\varkappa}_6 \Delta^{\mu}_{\lambda}\nabla_{\langle\nu\rangle} \sigma^{\lambda\nu}
        + \tilde{\varkappa}_7 \nabla^{\langle\mu\rangle}\theta , \nonumber \\
    \mathcal{K}^{\mu\nu} &= \tilde{\eta}_1 \omega^{\langle\mu}_{\ \lambda}\omega^{\nu\rangle\lambda}
        + \tilde{\eta}_2 \theta\sigma^{\mu\nu}
        + \tilde{\eta}_3 \sigma^{\lambda\langle\mu}\sigma^{\nu\rangle}_{\ \lambda}
        + \tilde{\eta}_4 \sigma^{\langle\mu}_{\ \lambda}\omega^{\nu\rangle\lambda}
        + \tilde{\eta}_5 I^{\langle\mu} I^{\nu\rangle} \nonumber \\
        &\quad + \tilde{\eta}_6 F^{\langle\mu} F^{\nu\rangle}
        + \tilde{\eta}_7 I^{\langle\mu} F^{\nu\rangle}
        + \tilde{\eta}_8 \nabla^{\langle\mu} I^{\nu\rangle}
        + \tilde{\eta}_9 \nabla^{\langle\mu} F^{\nu\rangle} ,
    \label{eq:dnmr-K}
\end{align}
and the tensors $\mathcal{R}$ by 
\begin{align}
    \mathcal{R} &= \varphi_1 \Pi^2 + \varphi_2 q_\mu q^\mu
        + \varphi_3 \pi_{\mu\nu}\pi^{\mu\nu} , \nonumber \\
    \mathcal{R}^\mu &= \varphi_4 q_\nu \pi^{\mu\nu} + \varphi_5 \Pi q^\mu , \nonumber \\
    \mathcal{R}^{\mu\nu} &= \varphi_6 \Pi \pi^{\mu\nu}
        + \varphi_7 \pi^{\lambda\langle\mu}\pi^{\nu\rangle}_{\ \lambda}
        + \varphi_8 q^{\langle\mu} q^{\nu\rangle} .
    \label{eq:dnmr-R}
\end{align}

In these equations $I^\mu = \nabla^{\langle\mu\rangle}\alpha$ and $F^\mu = \nabla^{\langle\mu\rangle}P$ are the
gradients of the thermal potential and of the pressure,
$\omega^{\mu\nu} = \tfrac{1}{2}(\nabla^{\langle\mu\rangle} u^\nu - \nabla^{\langle\nu\rangle} u^\mu)$ is the
vorticity tensor, and $\dot{u}^\mu = Du^\mu$ the acceleration. In total, there are 57 transport coefficients: three first-order ones, three relaxation times, and 51 second-order ones.

 All of those can be determined by evaluating the collision integral with different truncations for the distribution function. The simplest one will reproduce the Israel-Stewart 14-moment approximation \cite{Denicol:2021clh}, but it is also possible to truncate using a 23-moments approximation and higher-order ones. In addition, the formulation can be generalized to $N_{\mathrm{charges}}$ charges by promoting the diffusion current and its coefficients to matrices \cite{Fotakis:2022usk}.

The DNMR formalism is the most used in the hydrodynamic models for heavy-ion physics, since it generates the equations in a well-defined expansion with a clear scale in Knudsen and Reynolds, and it is the one adopted in this work. In practice, the $\mathcal{O}(\mathrm{Kn}^2)$ terms collected in $\mathcal{K}$ are dropped in numerical simulations, since they make the equations acausal \cite{Molnar:2013lta}. 

\newpage

\section{Transport coefficients}\label{sec:transport-coefficients}

Since the microscopic interactions determine how the medium responds to gradients, and thus, how far it departs from local equilibrium, all the information about how energy, charge and momentum are
transferred out of equilibrium must be encoded in the transport
coefficients.

Thus, the equation of state and the transport coefficients are the connection between a general hydrodynamic theory and the underlying microscopic model. This
means that hydrodynamic simulations can be executed with different microscopic
models as input and compared to experiment, in order to better understand and
constrain the microscopic properties of the medium.

The main transport coefficients are the first-order ones: shear viscosity
$\eta$, the bulk viscosity $\zeta$, and the diffusion matrix $\kappa_{XY}$.
More usually, what is specified are the ratios $\eta T/w$, $\zeta T/w$ and
$\kappa_{XY}/T^2$, where $w = \varepsilon + P$ is the enthalpy density \footnote{This reduces to $\eta/s$ and $\zeta/s$ at zero charge.}. Of
these, the shear viscosity is the best known, followed by the bulk
viscosity and then the diffusion matrix.

\subsection{Shear viscosity}\label{subsec:shear-viscosity}

The shear viscosity measures how easily the medium can transport momentum,
and its effects on observables can be mostly seen on the anisotropic flow,
where shear suppresses the momentum anisotropy generation
\cite{Romatschke:2007mq, Heinz:2013th}. Thus, the experimental data on flow can
be used to constrain shear viscosity.

This coefficient can be estimated from different models, and the ratio $\eta T/w$ is
expected to have a weak temperature dependence, with a minimum near the transition \cite{Csernai:2006zz}. One option
is to use kinetic theory, with the degrees of freedom and collision kernel
depending on the regime: a hadron resonance gas with a hard-sphere collision
kernel at low temperatures, and perturbative QCD in the EKT-AMY formalism at
high temperatures. The latter at zero chemical potential and for three quark flavors yields \cite{Arnold:2000dr, Arnold:2003zc, Csernai:2006zz}
\begin{equation}
    \frac{\eta}{s} = \frac{5.12}{g^4 \ln (2.42/g)},
\end{equation}
where $g = g(T)$ is the running coupling, and the expression, being perturbative, is only valid at high temperatures. Recently, both approaches were computed at
finite densities and interpolated across the intermediate region
\cite{Danhoni:2024kgi}.

Generally, it is possible to apply the Green--Kubo formalism
\cite{Kubo:1957mj} to extract the shear viscosity, as done for  some cascade models 
(\smsh{} \cite{Rose:2017bjz}, BAMPS \cite{Wesp:2011yy}, ZPC \cite{Ross:2026qxu}) and for the lattice \cite{Meyer:2007ic,Astrakhantsev:2017nrs}. It is also possible to
use holography to estimate the shear viscosity in the strongly coupled
regime, yielding the aforementioned \cite{Kovtun:2004de}
\begin{equation}
    \frac{\eta}{s} = \frac{1}{4\pi},
\end{equation}
for all temperatures and chemical potentials (for gravity duals with two-derivative actions). For a baryon-rich fluid, it is
usual to rewrite this expression as
\begin{equation}
    \frac{\eta T}{w}(T,\mu_B) = \frac{1}{4\pi\left(1 + \frac{\mu_B n_B}{Ts}\right)} ,
\end{equation}
which predicts a shear that decreases with $\mu_B$ \cite{Grefa:2022sav}, in agreement with calculations from a baryon-rich hadron resonance gas \cite{Denicol:2013nua}.

However, these results are mostly used to provide bounds, and the shear parameter is
chosen in the simulations to reproduce data. The simplest choice is to take
$\eta T/w = \mathrm{constant}$, and change it during the simulations to
reproduce the data. More recently, Bayesian analysis were used to constrain
the temperature dependence of $\eta/s$ directly from data, yielding posterior
distributions rather than single tuned values
\cite{Bernhard:2019bmu, JETSCAPE:2020mzn, JETSCAPE:2020shq, Nijs:2020roc}.

In the analysis, the shear viscosity has some functional form controlled by
different parameters. In the Duke Bayesian analysis \cite{Bernhard:2019bmu}
\begin{equation}
    \frac{\eta}{s}(T) = \left(\frac{\eta}{s}\right)_{\min}
      + \left(\frac{\eta}{s}\right)_\mathrm{slope} (T - T_c)
        \left(\frac{T}{T_c}\right)^{(\eta/s)_\mathrm{crv}}
\end{equation}
is used, where the minimum is at the transition temperature, held fixed at
$T_c = 154$~MeV, followed by a rise, with $(\eta/s)_{\min}$,
$(\eta/s)_\mathrm{slope}$, and $(\eta/s)_\mathrm{crv}$ as free parameters. A similar parametrization is used in the Trajectum \cite{Nijs:2020roc} analysis. The JETSCAPE analysis \cite{JETSCAPE:2020mzn, JETSCAPE:2020shq} use
\begin{equation}
    \frac{\eta}{s}(T) = \left(\frac{\eta}{s}\right)_\mathrm{kink}
      + \begin{cases}
        a_{\eta,\mathrm{low}}\,(T - T_{\eta,\mathrm{kink}}) , & T < T_{\eta,\mathrm{kink}} \\[1mm]
        a_{\eta,\mathrm{high}}\,(T - T_{\eta,\mathrm{kink}}) , & T > T_{\eta,\mathrm{kink}}
      \end{cases}
\end{equation}
with similar behavior.
\begin{figure}[htpb]
\centering
\includegraphics[width=\linewidth]{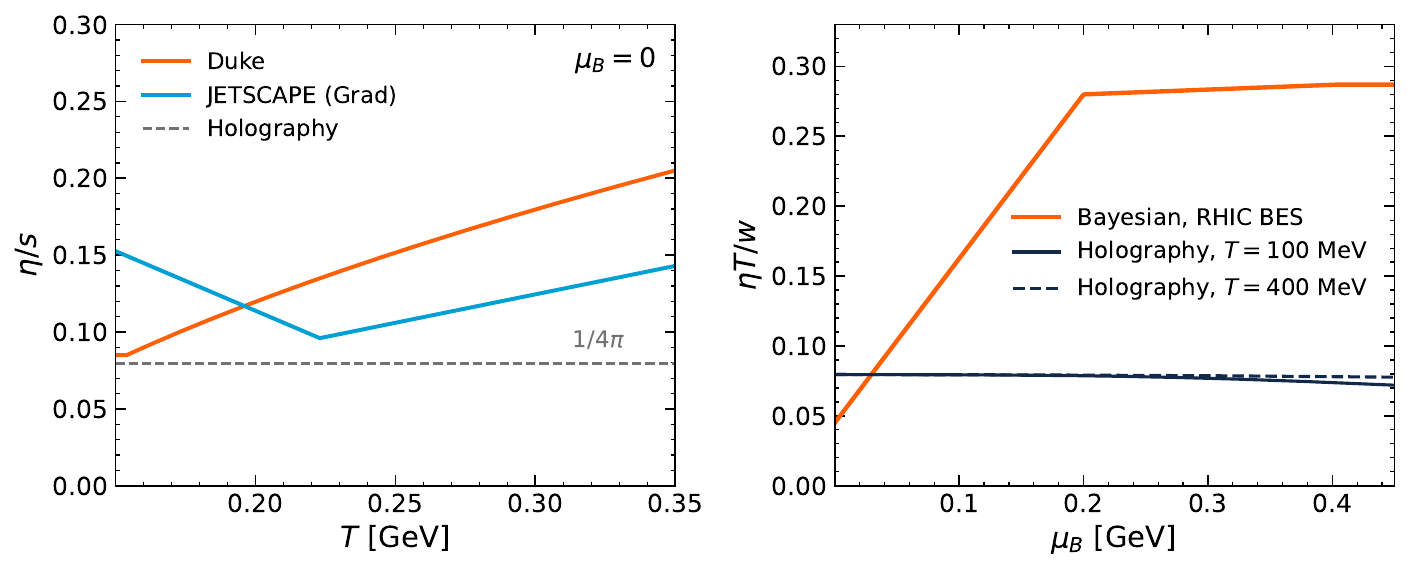}
    \captionsetup{font=footnotesize}
\caption[Shear viscosity calculations]{On the left, estimates for $\eta/s$ at zero chemical potential are shown. In grey is the holography calculation, and in orange and blue the MAP (Maximum a posteriori) values for Bayesian analysis formulations of Duke \cite{Bernhard:2019bmu} and JETSCAPE \cite{JETSCAPE:2020mzn,JETSCAPE:2020shq}. On the right, the same holography viscosity is plotted, but showing the true specific viscosity  $\eta T/w$ as a function of $\mu_B$ . In addition, the values estimated using the formula~\labelcref{eq:bayesian-mub-shear} with MAP from \cite{Shen:2023awv} are shown.  }
\label{fig:shear}
\end{figure}

These
values were estimated for high energies and thus ,at vanishing chemical
potentials. More recently a Bayesian analysis which considered the charge
at Beam Energy Scan energies parametrized the shear viscosity as
\cite{Shen:2023awv}
\begin{equation}
    \label{eq:bayesian-mub-shear}
    \frac{\eta T}{w}(\mu_B) =
    \begin{cases}
        \eta_0 + (\eta_2 - \eta_0)\dfrac{\mu_B}{0.2} ,
            & 0 \leq \mu_B \leq 0.2~\mathrm{GeV} \\[2mm]
        \eta_2 + (\eta_4 - \eta_2)\dfrac{\mu_B - 0.2}{0.2} ,
            & 0.2 < \mu_B < 0.4~\mathrm{GeV} \\[2mm]
        \eta_4 , & \mu_B \geq 0.4~\mathrm{GeV}
    \end{cases}
\end{equation}
where $\eta_0$, $\eta_2$ and $\eta_4$ are the values of $\eta T/w$ at
$\mu_B = 0$, $0.2$ and $0.4$~GeV, with no explicit temperature dependence
assumed. The posterior distributions of Ref.~\cite{Shen:2023awv}  found that data favor a shear that increases
with chemical potential,
in contrast to the results above. Some of the results are shown in \cref{fig:shear}.

\subsection{Bulk viscosity}\label{subsec:bulk-viscosity}
Bulk viscosity can only exist for a non-conformal system, and it is therefore connected to how far from the conformal limit the system is. In addition, as
opposed to the expected behavior of the shear, which has a minimum near the
transition, the bulk viscosity should have a peak there, where the trace
anomaly peaks (as shown in \cref{fig:hotqcd}), and should go to zero as
the system approaches the conformal limit
\cite{Karsch:2007jc, Kharzeev:2007wb}. In the observables, the main effect of bulk
viscosity is to reduce the radial flow, softening the transverse momentum
spectra and lowering $\langle p_T \rangle$
\cite{Noronha-Hostler:2013gga, Ryu:2015vwa, Ryu:2017qzn}. It also affects the
anisotropic flow, and thus has a non-trivial interplay
with shear viscosity \cite{Denicol:2009am,Song:2009rh, Noronha-Hostler:2014dqa}.

The same kind of calculation for kinetic theory, or applying the Green-Kubo
formulas used for the shear viscosity, can be applied for the bulk viscosity.
In the weakly-coupled scenario, kinetic theory gives a relation between shear
and bulk \cite{Arnold:2006fz, Denicol:2014vaa}
\begin{equation}
\label{eq:zeta-pqcd}
    \zeta \simeq 15\, \eta \left( \frac{1}{3} - c^2_s \right)^2 ,
\end{equation}
where the peak in the trace anomaly causes a minimum in $c^2_s$, which
translates into a peak in the bulk viscosity. It is also possible to
calculate the bulk viscosity from holography for a strongly coupled fluid.
Early approaches proposed a lower bound relating shear and bulk
\cite{Buchel:2007mf}
\begin{equation}
\label{eq:zeta-holo}
    \zeta \geq 2\, \eta \left( \frac{1}{3} - c^2_s \right) .
\end{equation}
There are also more recent calculations using the EMD model discussed in
\cref{subsec:holography}, which were also matched to lattice data and are able to
calculate the numerical values of $\zeta T/w$ for finite chemical potential
\cite{Grefa:2022sav,Khan:2026uqc}.

As is the case for shear, the bulk viscosity is usually treated as a free
parameter that is tuned to reproduce the data. The expressions from kinetic
theory and holography motivate a general form
\begin{equation}
    \label{eq:general_bulk}
    \frac{\zeta T}{w} = A \left( \frac{1}{3} - c^2_s \right)^{p} ,
\end{equation}
where $A$ controls the bulk strength, $p$ its behavior ($1$ for strongly
coupled, $2$ for weakly coupled), and the $\mu_B$ dependence is included
through the EoS in the $c^2_s$ term.

The Bayesian analysis also have estimations for the bulk viscosity extracted from the data, where the $\zeta/s$ (or $\zeta T/w$) parametrizations that are used are constructed to show a peak near the transition temperature. The Duke analysis \cite{Bernhard:2019bmu} uses a symmetric peak
\begin{equation}
    \frac{\zeta}{s}(T) = \frac{(\zeta/s)_{\max}}
        {1 + \left( \dfrac{T - (\zeta/s)_{T_0}}{(\zeta/s)_\mathrm{width}} \right)^{2}} ,
\end{equation}
while the JETSCAPE analysis \cite{JETSCAPE:2020mzn, JETSCAPE:2020shq} allows
the peak to be skewed,
\begin{equation}
    \frac{\zeta}{s}(T) = \frac{(\zeta/s)_{\max}}
        {1 + \left( \dfrac{T - T_{\zeta}}
        {w_{\zeta}\left[1 + \lambda_{\zeta}\,\mathrm{sgn}(T - T_{\zeta})\right]} \right)^{2}} ,
\end{equation}
with $\lambda_\zeta$ controlling the asymmetry between the low- and
high-temperature sides.

\begin{figure}[htpb]
\centering
\includegraphics[width=\linewidth]{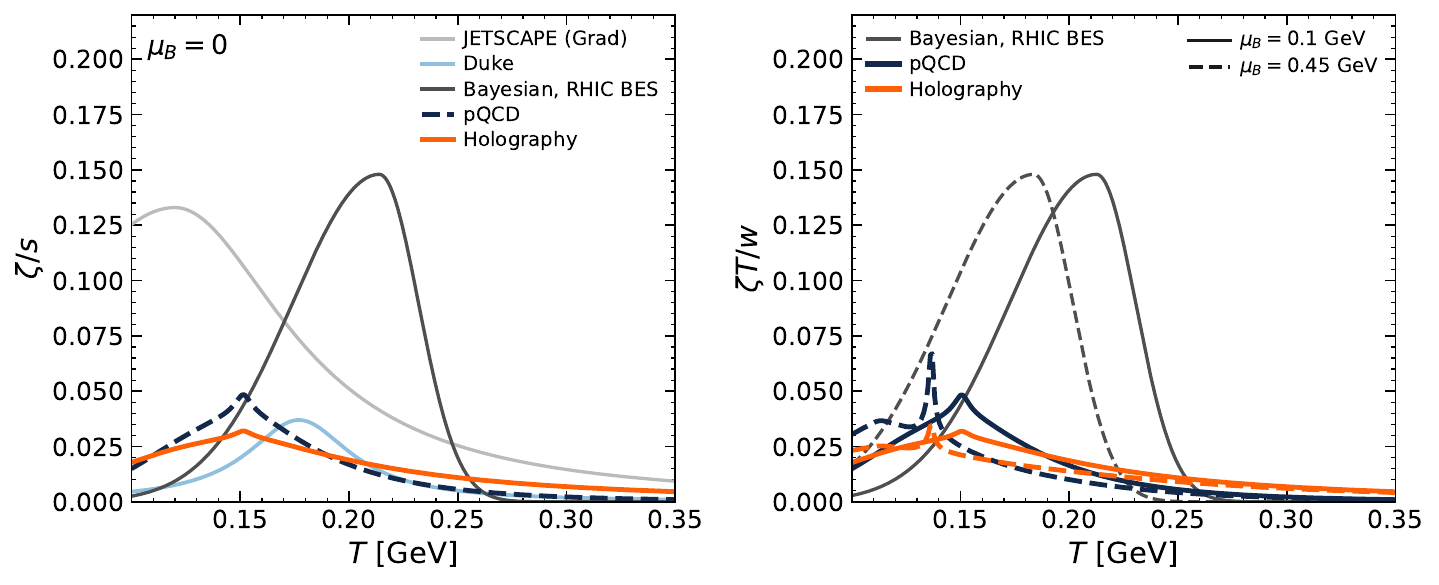}
    \captionsetup{font=footnotesize}
\caption[Bulk viscosity calculations]{On the left, estimates for $\zeta/s$ at zero chemical potential are shown. In light grey, the MAP values for JETSCAPE Bayesian analysis; in light blue, the Duke MAP; and in dark grey, the finite-$\mu_B$ Bayesian \cite{Shen:2023awv,Jahan:2024wpj} MAP.  The dark blue shows \cref{eq:zeta-pqcd} from pQCD and \cref{eq:zeta-holo} from holography, estimated by substituting $\eta/s = 1/4\pi$. On the right, the same holography, pQCD and  finite-$\mu_B$ Bayesian estimates are plotted, showing  $\zeta T/w$ as a function of $\mu_B$. The underlying EoS is the merged EMD \cite{Yang:2026brr}, discussed in \cref{subsec:holography}.}
\label{fig:bulk}
\end{figure}

In the finite $\mu_B$ analysis of \cite{Shen:2023awv,Jahan:2024wpj}, the shape is an asymmetric Gaussian, and the chemical potential dependence is explicitly included in the peak position,
\begin{equation}
    \frac{\zeta T}{w}(T,\mu_B) = \zeta_{\max}
        \exp\left[ -\frac{\left(T - T_\zeta(\mu_B)\right)^2}
        {2\,\sigma_{\zeta,\pm}^2} \right] ,
    \qquad
    T_\zeta(\mu_B) = T_{\zeta,0} - \frac{0.15}{1~\mathrm{GeV}}\,\mu_B^2 ,
\end{equation}
where $\sigma_{\zeta,-}$ and $\sigma_{\zeta,+}$ are the widths applied for
$T < T_\zeta$ and $T > T_\zeta$, respectively. Some of the formulations are shown in \cref{fig:bulk}.

\subsection{Diffusion matrix}\label{subsec:diffusion-matrix}
The diffusion matrix, as mentioned before, is the least known when compared to the shear and bulk viscosities. On the theory side, to get the full matrix, it is necessary to include all $BSQ$ charges in the equations that need to be solved; thus, it is more common to find calculations for the baryon sector only.
Charge diffusion transports charge from high-density regions to lower-density ones, and its effects on observables are clearer when considering baryon charge only, where it was shown that it affects the $p/\bar{p}$ rapidity distribution, changing its shape \cite{Denicol:2018wdp}.
In addition, most of the available simulations and Bayesian analysis target very high energies, where the baryon sector is discarded\footnote{Even though the baryon charge is negligible, it is expected that even in that limit diffusion still exists and plays a role.}. For the lower-energy Bayesian estimates, the effects of diffusion are similar to changing baryon stopping in the initial condition, and thus hard to isolate.

Nevertheless, it is possible to calculate estimates for the diffusion matrix. In the
kinetic theory limit it is possible to compute the full matrix; for a massless
quark--gluon gas at vanishing chemical potentials it can be written as ~\cite{Fotakis:2019nbq},
\begin{equation}
\frac{\kappa_{XY}}{T^2} = 
\frac{1}{T^2}
\begin{pmatrix}
\kappa_{BB} & \kappa_{BS} & \kappa_{BQ} \\
\kappa_{SB} & \kappa_{SS} & \kappa_{SQ} \\
\kappa_{QB} & \kappa_{QS} & \kappa_{QQ}
\end{pmatrix}
\approx
\frac{1}{T^2}
\begin{pmatrix}
 0.0482 & -0.0482 & 0.0000 \\
-0.0482 &  0.1447 & 0.0147 \\
 0.0000 &  0.0147 & 0.0088
\end{pmatrix} ,
\end{equation}
and using a similar formalism it is also possible to find equations for a full hadron resonance gas, which must be solved numerically \cite{Fotakis:2019nbq,Fotakis:2022usk}.
Considering only the baryon charge at finite chemical potential, the equations simplify, and an expression for a single-charge massless gas in the relaxation time approximation, with relaxation time $C_B/T$, can be found~\cite{Denicol:2018wdp,Fotakis:2019nbq},
\begin{equation}
\label{eq:rta-diffusion}
\kappa_{BB} = \frac{C_B}{T}\, n_B
\left[ \frac{1}{3} \coth\!\left(\frac{\mu_B}{T}\right)
- \frac{n_B T}{\varepsilon + P} \right],
\end{equation}
where $C_B$ is a free constant to fit the data, usually taken in the $\sim 0.2 - 0.5$ range.

\begin{figure}[h!]
\centering
\includegraphics[width=0.85\linewidth]{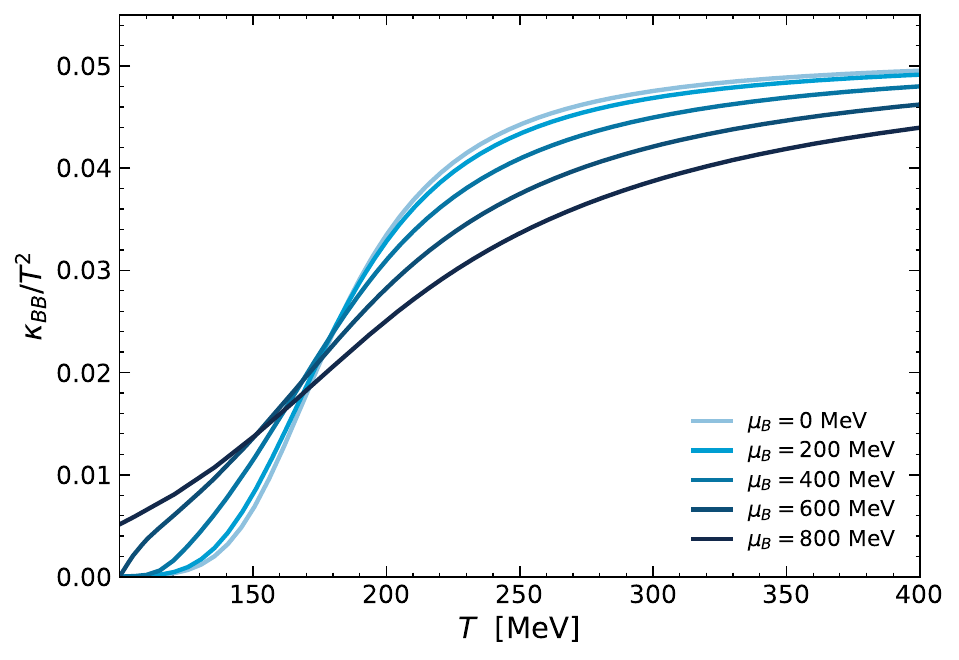}
    \captionsetup{font=footnotesize}
\caption[Baryon diffusion coefficient from holography] {The baryon diffusion coefficient estimated from the holographic EMD model \cite{Khan:2026uqc} is shown for different chemical potentials.  }
\label{fig:holodiff}
\end{figure}

In addition, it is also possible to extract the diffusion coefficient from the holographic EMD model. The most recent results \cite{Khan:2026uqc} are shown in \cref{fig:holodiff}.

For the diffusion, it is also common to find the results in terms of the conductivity $\sigma_{XY}$, which is related to the diffusion by $\kappa = T\sigma$ \cite{Fotakis:2019nbq}, as well as the diffusivity constant $D_{XY}$. For a single charge 
\begin{equation}
    \label{eq:diffusivity}
    D_{XX} =   \kappa_{XX}/\left(T^3 \chi^X_{2}\right)
\end{equation}
where $\chi^X_{2}$ is the susceptibility, and it can be generalized for multiple charges.

\subsection{Second-order coefficients}\label{subsec:second-order-coefficients}

The second-order coefficients can also be calculated from the microscopic model or modeled, but usually have a small effect on the observables. In kinetic-theory-based formulations of dissipative hydrodynamics, such as the 14-moment approximation and DNMR, the second-order transport coefficients follow directly from the theory.

Among these coefficients, the most important are the relaxation times, which control the information speed, and are closely related to causality. For the shear relaxation time, the 14-moments for a massless gas give \cite{Denicol:2012cn,Denicol:2010xn}
\begin{equation}
    \label{eq:tau-14moment}
    \tau_\pi = \frac{5\,\eta}{(\varepsilon+P)}.
\end{equation}
This motivates a general form that can be tuned as 
\begin{equation}
    \label{eq:tau-shear-general}
    \tau_\pi = b_{\pi}\frac{\eta}{(\varepsilon+P)},
\end{equation}
and $b_\pi$ can be varied between models. For the massless 14-moments (Israel-Stewart/ 14-moments DNMR) $b_\pi = 5$, and for DNMR 23-moments, $ b_\pi = 6.29$ \cite{Denicol:2012cn}. 

In the massless limit, bulk viscosity vanishes, so it is necessary to include a mass in the kinetic theory calculations. The result for the bulk relaxation time in the small-mass 14-moments approximation is \cite{Denicol:2014vaa}
\begin{equation}
    \tau_\Pi =  \frac{\zeta }{14.55 (\varepsilon + P )\left(\frac{1}{3} - c_s^2\right)^2},
\end{equation}
which also motivates the general expression
\begin{equation}
    \tau_\Pi = b_\Pi \frac{\zeta }{(\varepsilon + P )\left(\frac{1}{3} - c_s^2\right)^2},
    \label{eq:tau-bulk-general}
\end{equation}
where $b_\Pi$ can be varied.

For the diffusion current, the massless 14-moment approach motivates, for a single charge taken as the baryonic one, 
\begin{equation}
    \label{eq:tau-diff-general}
    \tau_q = b_q \frac{\kappa_{BB}}{n_B} ,
\end{equation}
with $b_q = 12$ for the massless 14-moment approximation, and $b_q \simeq 15.78$ for the 23-moment \cite{Denicol:2012cn}. Another option for the diffusion relaxation time, which is also taken when using \cref{eq:rta-diffusion}, is
\begin{equation}
    \tau_q =  \frac{C_B}{T},
\end{equation}
where $C_B$ is the same as in \cref{eq:rta-diffusion}. One could also generalize this for other choices of $\kappa$ by making $C_B$ a free parameter. 

Alternatively, it is possible to define the relaxation time from the diffusivity to ensure causality \cite{Kapusta:2014dja}. The information speed bound is $v_0 = \sqrt{D/\tau_q}$; thus, it is possible to fix $\tau_q$ by specifying $v_0$
\begin{equation}
    \label{eq:tau-q-cattaneo}
    \tau_q = \frac{1}{v_0^2}\,\frac{\kappa_{BB}}{T^3\,\chi^B_{2}}.
\end{equation}
For a single-component classical gas, $T^3\chi^B_2 = n_B$, and the expression reduces to \cref{eq:tau-diff-general} with $\frac{1}{v^2_0} = b_q$. In addition, for a general system, one can also take $v^2_0 = c^2_s$, and taking $v_0=1$ creates a lower bound to the relaxation time which preserves causality. All of these can be generalized to multiple charges.

The other second-order transport coefficients are usually given in terms of the
relaxation times. For the 14-moment DNMR the non-zero coefficients are, in the
massless limit \cite{Denicol:2012cn},
\begin{align}
    \delta_{\pi\pi} &= \frac{4}{3}\,\tau_\pi ,
    & \tau_{\pi\pi} &= \frac{10}{7}\,\tau_\pi , \\
    \delta_{qq} &= \tau_q ,
    & \lambda_{qq} &= \frac{3}{5}\,\tau_q , \\
    \ell_{q\pi} =\lambda_{q\pi} &= \frac{\tau_q}{20\,T} ,
    & \tau_{q\pi} &= \frac{\tau_q}{80\,T \, P} .
\end{align}
To get the bulk contributions, it is necessary to use the small-mass 14-moment DNMR approximation  \cite{Denicol:2014vaa}
\begin{align}
    \delta_{\Pi\Pi} &= \frac{2}{3}\,\tau_\Pi ,
    & \lambda_{\Pi\pi} &= \frac{8}{5}\left(\frac{1}{3} - c_s^2\right)\tau_\Pi ,
    & \lambda_{\pi\Pi} &= \frac{6}{5}\,\tau_\pi.
\end{align}
In the DNMR calculation in Ref~\cite{Denicol:2014vaa}, the coupling between bulk and diffusion was discarded, but there are estimates of that \cite{Denicol:2021clh,Ambrus:2023qcl}. It is also possible to calculate the second-order in inverse Reynolds coefficients for the massless case \cite{Molnar:2013lta}
\begin{equation}
    \varphi_4 = \frac{1}{25\,P} , \qquad
    \varphi_7 = \frac{9}{70\,P} , \qquad
    \varphi_8 = \frac{8\,T^2}{5\,P} ,
\end{equation}

In the simulations here, there is also a set of parameters known as the Minimum Israel-Stewart, which is the simplest yet stable choice, given by 
\begin{equation}
    \delta_{\pi \pi} = \frac{4}{3} \tau_\pi \qquad \delta_{qq} = \tau_q \qquad \delta_{\Pi\Pi} =  \tau_\Pi,
    \label{eq:min-israel-stewart}
\end{equation}
and all other coefficients are set to zero.

\subsubsection{Critical scaling}\label{subsubsec:critical-scaling}

The behavior of the coefficients changes in the vicinity of the critical point and can get additional contributions near the critical point. For the QCD critical point, which belongs to the model H dynamic universality class, it can be shown that \cite{Monnai:2016kud,Hohenberg:1977ym,Du:2021zqz}
\begin{equation}
    \eta \sim \xi^{\frac{1}{19}}, \qquad \zeta \sim \xi^3, \qquad \kappa \sim \xi
\end{equation}
where $\xi$ is the correlation length. Thus, the shear shows almost no scaling, while the bulk has the strongest one. Moreover, the relaxation times also show scaling $ \tau_\Pi \sim \xi^3$ , $ \tau_q \sim \xi^2$ .

This motivates the phenomenological critical scaling of the bulk viscosity \cite{Monnai:2016kud}
\begin{equation}
     \zeta  =  \zeta_0 \;\;\frac{1}{2}\left(1+\left(\frac{\xi}{\xi_0}\right)^3\right) ,\qquad  \tau_\Pi =\tau^0_{\Pi}\;\; \frac{1}{2}\left(1+\left(\frac{\xi}{\xi_0}\right)^3\right) ,
    \label{eq:crit-scaling-bulk}
\end{equation}
where $\xi_0$ is a reference correlation length far from the critical point. $\zeta_0$ and $\tau^0_{\Pi}$ are the regular bulk viscosity and relaxation time. Since the bulk viscosity parametrization depends on $c^2_s$, it already peaks at the critical point where the speed of sound is a minimum, so the critical scaling will increase the response to the CP in this transport coefficient. 

A similar approach can be done for the phenomenological critical scaling of the diffusion, which for the baryon charge is \cite{Du:2021zqz}
\begin{equation}
     \kappa_{BB}  =\kappa^0_{BB}   \;\;\frac{1}{2}\left(1+\left(\frac{\xi}{\xi_0}\right)\right) , \qquad  \tau_q =\tau^0_{q} \;\; \frac{1}{2}\left(1+\left(\frac{\xi}{\xi_0}\right)^2\right) ,
    \label{eq:crit-scaling-diffusion}
\end{equation}
where $\kappa^0_{BB}$  and  $\tau^0_{q}$ are the regular diffusion and relaxation time. In both cases, if the relaxation times depend on the first-order coefficient, one must be careful not to overcount the contributions.

More sophisticated approaches also evolve the fluctuations themselves. This can be done 
through additional slow modes for the critical correlators, as in
Hydro+~\cite{Stephanov:2017ghc} and Hydro++~\cite{Du:2020bxp}, or through
stochastic noise added to the equations of motion~\cite{Kapusta:2011gt}.  This is done because the regular hydrodynamics is fully deterministic and cannot capture the out-of-equilibrium evolution of the critical fluctuations.

\section{Hydrodynamics applicability}\label{sec:hydrodynamics-applicability}

The validity of the hydrodynamic description, as mentioned before, depends on the
separation of the macroscopic and microscopic scales, which defines the Knudsen
number, but this is not the only criterion. The dissipative corrections add new constraints on hydrodynamic validity, as well as concerns
about causality and stability.

\subsection{Inverse Reynolds and Knudsen numbers}\label{subsec:inverse-reynolds-knudsen-numbers}

The introduction of the relaxation times gives a natural measure of the scales
involved in the microscopic processes. It is thus possible to write an explicit
expression for the Knudsen number, which compares the relaxation time
(microscopic) to the thermodynamic force (macroscopic) for each one of the
dissipative currents,
\begin{equation}
    \mathrm{Kn}_{\Pi} \equiv \tau_{\Pi}\,\bigl|\theta\bigr| \ , \qquad
    \mathrm{Kn}_{q_X} \equiv \tau_{q_X}\sqrt{\bigl|I_X^{\mu}\,I_{X,\mu}\bigr|} \ , \qquad
    \mathrm{Kn}_{\pi} \equiv \tau_{\pi}\sqrt{\bigl|\sigma^{\mu\nu}\sigma_{\mu\nu}\bigr|} \ ,
    \label{eq:knudsen}
\end{equation}
where $I_X^{\mu} \equiv \nabla^{\langle\mu\rangle}\alpha_X$. As defined before,
the inverse Reynolds numbers are given by the ratios between the dissipative
currents and the corresponding ideal fields,
\begin{equation}
    \mathrm{R}^{-1}_{\Pi} = \frac{|\Pi|}{P} \ , \qquad
    \mathrm{R}^{-1}_{q_X} = \frac{\sqrt{\bigl|q_X^{\mu}\,q_{X,\mu}\bigr|}}{|n_X|} \ , \qquad
    \mathrm{R}^{-1}_{\pi} = \frac{\sqrt{\bigl|\pi^{\mu\nu}\pi_{\mu\nu}\bigr|}}{P} \ .
    \label{eq:inv-reynolds2}
\end{equation}

Given the dissipative fluid formulation, both the inverse Reynolds and Knudsen
numbers are parameters that the DNMR theory expands in, and thus are assumed to
be small. A large Knudsen implies both the microscopic scale and macroscopic
scale are similar, and that the DNMR theory should not be applied. In a similar way, a large inverse Reynolds shows that the dissipative fields -- which are assumed to
be a small correction -- are actually large contributions, and violate the
hypothesis behind the theory. Therefore, the set of parameters in
\cref{eq:knudsen} and \cref{eq:inv-reynolds2} can be used to quantify the
dissipative hydrodynamics applicability.

\subsection{Causality and stability}
\label{subsec:causality-stability}

As discussed before, the Landau theory is acausal and unstable: information propagates faster than light, and the acausality generates instabilities in the fluid. The relaxation times are introduced to restore causality; however, this alone does not guarantee causality.

Bounds on the transport coefficients are needed to limit the propagation speed. In the linear regime, i.e., assuming linear perturbations around the equilibrium, simple bounds on the relaxation times are enough to ensure causality \cite{Hiscock:1983zz,Olson:1990rzl,Pu:2009fj} . As an example, for the linear stability considering only shear, it can be shown that the theory is causal and stable if \cite{Pu:2009fj,Denicol:2008ha}
\begin{equation}
    \tau_\pi \geq  \frac{4}{3} \frac{\eta}{\varepsilon+P} \frac{1}{(1-c^2_s)}, 
\end{equation}
which also requires $c^2_s < 1$, and in the conformal limit reduces to $ \tau_\pi \geq  2\eta / (\varepsilon+P)$. Thus, it can be automatically satisfied by an appropriate choice of $\tau_\pi$ .

However, in real simulations of the quark-gluon plasma, the system is not actually close to equilibrium \cite{Chiu:2021muk,Plumberg:2021bme,ExTrEMe:2023nhy}, and the linearized approach cannot describe the system, which then needs a new set of inequalities to determine the causality \cite{Bemfica:2020xym}.

For a fluid at zero chemical potential, the derived conditions \cite{Bemfica:2020xym} are split into necessary and sufficient, listed in \cref{app:causality}. These can be evaluated for each fluid piece in a simulation as: 
\begin{itemize}
    \item \textbf{Acausal}: at least one of the necessary conditions is violated.
    \item \textbf{Indeterminate}: all necessary conditions are satisfied, but at least one of the sufficient conditions is violated.
    \item \textbf{Causal}: all necessary and sufficient conditions are satisfied.
\end{itemize}
Recently, by using these conditions, it was shown that the large initial dissipative currents make large regions of the fluid acausal in the initial times for higher energies \cite{ExTrEMe:2023nhy,Plumberg:2021bme}, raising questions about the hydrodynamical applicability in the early stages of the quark-gluon plasma evolution.
\chapter{Smoothed particle hydrodynamics: \texorpdfstring{\ccake{}}{CCAKE}}\label{ch:smoothed-particle-hydrodynamics}

The hydrodynamic equations need to be solved numerically for heavy-ion collisions, which is done through hydrodynamic simulations. There are two main methods for simulating hydrodynamic evolution: the Lagrangian and Eulerian ones.

In the Eulerian case, a fixed grid in space is constructed, and the fluid is considered as moving between the grid cells, and all the relevant quantities are calculated at the grid points. Most of the numerical simulations for heavy-ion collisions adopt the Eulerian formalism, such as \music{} \cite{Schenke:2010nt,Schenke:2010rr,Denicol:2018wdp}, vHLLE \cite{Karpenko:2013wva}, iEBE-VISHNU \cite{Shen:2014vra}, BEShydro \cite{Du:2019obx}, and CLVisc \cite{Wu:2021fjf}.

In the Lagrangian case, on the other hand, the fluid is divided into several
pieces, and the simulation tracks each piece as it moves instead of looking at
a fixed grid, and the quantities are calculated for each piece of the fluid, called SPH particles.
The most famous Lagrangian algorithm is the smoothed particle hydrodynamics
(SPH) \cite{Lucy:1977zz,Gingold:1977sh}, originally developed for astrophysical problems, but it can be used to simulate any kind of hydrodynamics, including
relativistic hydrodynamics.   The SPH method offers multiple advantages for
relativistic heavy-ion collision simulations. First, the hydrodynamics is
solved only in regions where fluid exists; thus, SPH is efficient for
simulating the rapidly expanding and dilute QGP. Moreover, the time derivatives
in the equations of motion are calculated explicitly, which avoids hiding
instabilities as in Eulerian schemes \cite{Gavassino:2025bsn}. Furthermore, the
main feature of the SPH is the exact conservation of momentum and charges (in
our case, BSQ charges) carried by the SPH particles. The SPH method in heavy-ion collisions traces back to NeXSPheRIO
\cite{Aguiar:2000hw,Hama:2004rr}, the first code to run event-by-event
simulations, which was developed and used extensively for the Brazilian community of Heavy-Ion collisions. SPH is also employed in the $(2+1)$D v-USPhydro
\cite{Noronha-Hostler:2013gga,Noronha-Hostler:2014dqa} and in its extension to
conserved charges, \ccake{} \cite{Plumberg:2024leb}, as well as in the PRAIA code
currently under development (to appear). \ccake{} is the main hydrodynamic code
developed and used in this work, and its upgrade to the new version, 2.0, was
one of the central efforts of this thesis.%
\footnote{The author was one of the main developers responsible for the upgrade
of \ccake{} to version 2.0, in particular for the items listed below.}

In the upgraded version, we rewrote most of the code around a new architecture
that supports parallel execution on both CPUs and GPUs and accommodates the
generalized equations. On top of it, we implemented the $(3+1)$D equations of
motion in the full DNMR formalism and added the Israel-Stewart equations for the
BSQ diffusion. The code was further generalized to support both hyperbolic and
Cartesian coordinates; source terms were included to account for jet-medium
interactions, dynamical initialization was implemented, and adaptive resolution
was introduced. Most of these features are essential to investigating the Beam
Energy Scan physics and the QCD critical point. We were also involved in the
performance optimization of \ccake{} 2.0 and in the development of the
aforementioned NuclearConfectionery framework, which ties \ccake{} 2.0 to the
remaining simulation stages. This chapter presents the details of the code
implementation and formalism, the code features, and the results of the
numerical checks, which constitute by themselves some of the main results of
this thesis. Part of the results and text were published in the \ccake{} 2.0 paper
\cite{Pala:2025qoa} and are reproduced or adapted here.

The chapter defines the SPH method and the implementation used in \ccake{}, then gives an overall view of the code structure and features, followed by the code validation against analytical models and convergence tests. 

\section{Smoothed particle hydrodynamics}\label{sec:smoothed-particle-hydrodynamics}

To define the SPH method mathematically, let $A$ be any desired field, which can be written as 
\begin{equation}
\label{eq:dirac}
    A(\vec{r}) = \int_V  A(\vec{r '})\delta (\vec{r '}-\vec{r})\; \diff V,
\end{equation}
where $V$ is any volume that contains $r$ and $\delta(\vec{r})$ is the three-dimensional Dirac $\delta$ function. The first step in the SPH method is to approximate the $\delta$ function by $W(\vec{r},h)$, called the kernel function, which obeys
\begin{align}
\label{eq:kerprop}
\int_V W(\vec{r},h) \; \diff V &= 1 ,\\
\lim_{h \to 0} W(\vec{r},h) &= \delta(\vec{r}),
\end{align}
such that as the smoothing length $h$ decreases, $W$ gets closer to the Dirac $\delta$. 

Then, the integral \cref{eq:dirac} can be written using the kernel as
\begin{equation}
\label{eq:kerint}
    A(\vec{r}) 	\approx \int_V  A(\vec{r '})W(\vec{r '}-\vec{r},h)\;\diff V,
\end{equation}
which by discretizing the integral \cref{eq:kerint} as a sum over $N$ elements $i$ with volume $\Delta V_i$ becomes
\begin{equation}
    \label{eq:sph}
    A(\vec{r}) 	\approx \sum_{i=1}^{N} A(\vec{r}_i)W(\vec{r}_i-\vec{r},h)\Delta V_i .
\end{equation}
The discrete pieces of the fluid are identified as the ``SPH particles'', and the continuous field at any point can be obtained by the SPH sum defined by \cref{eq:sph}.

\begin{figure}[!ht]
\centering
\includegraphics[width=.85\linewidth]{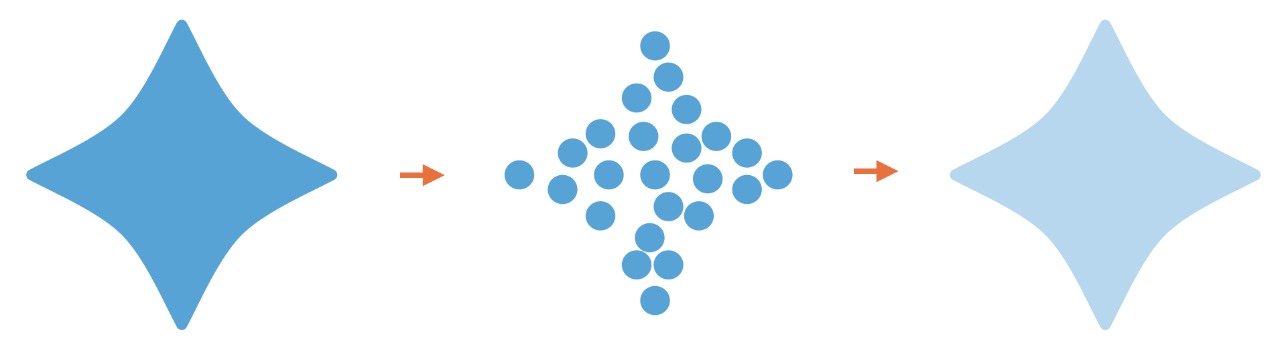}
    \captionsetup{font=footnotesize}
\caption[SPH space discretization]{In SPH, the continuous fluid distributed in space is discretized into SPH particles; then the particles evolve and are smoothed, obtaining a continuous solution again.}
\label{fig:sph}
\end{figure}

More usually, the volume dependence is eliminated by introducing some density, which in the classical SPH is the mass density $\rho_i = m_i/\Delta V_i$, and writing the SPH approximation as
\begin{equation}
    \label{eq:sph-fund}
     A(\vec{r}) = \sum_{i=1}^{N} \frac{m_i}{\rho_i}A(\vec{r}_i)W(\vec{r}_i-\vec{r},h) .
\end{equation}

The evolution of the fluid in time is obtained then by tracking each SPH particle, which evolves following its own equations of motion\footnote{In the classical SPH, each particle simply follows a Newton $F=ma$ equation, since they are Lagrangian objects.} that will depend on the smoothed field in the vicinity of the particle. Thus, the kernel defines the neighborhood in which the smoothed fields are evaluated and which particles contribute to the SPH sum.

Consequently, the spatial derivatives of the fields will depend only on the derivatives of the kernel
\begin{equation}
    \label{eq:sph-derivative}
     \partial_k\, A(\vec{r}_a) = \sum_{b=1}^{N} \frac{m_b}{\rho_b}A(\vec{r}_b)\, \partial_k W(\vec{r}_a-\vec{r}_b,h) ,
\end{equation}
which makes evaluating the derivatives trivial since the kernel derivatives are usually analytical.

\subsection{Kernel function}\label{subsec:kernel-function}

Any function that obeys the relations in \cref{eq:kerprop} can be used as a kernel. The simplest choice would be a Gaussian; however, since its support is infinite, one must introduce hard cuts in the function, which can cause instabilities.

\subsubsection{Splines}\label{subsubsec:splines}

The main kernel used in SPH is the cubic spline kernel, which is also \ccake{}'s default kernel. It was defined in \cref{ch:initial-conditions-pre-equilibrium}, but it will be redefined here for completeness: Considering $h$ as the smoothing length, the cubic spline is defined as 
\begin{equation}
W(r, h) =
\begin{cases}
\sigma_d \left( 1 - \frac{3}{2} q^2 + \frac{3}{4} q^3 \right) & \mathrm{if\ } 0 \leq q \leq 1, \\
\sigma_d \frac{1}{4} (2 - q)^3 & \mathrm{if\ } 1 < q \leq 2, \\
0 & \mathrm{if\ } q > 2,
\end{cases}
\end{equation}
where $q = \frac{r}{h}$, and $\sigma_d$ is the normalization constant for dimension $d$ such that $\sigma_1$ = $\frac{2}{3h}$, $\sigma_2$ = $\frac{10}{7\pi h^2}$ and $\sigma_3$ = $\frac{1}{\pi h^3}$. Thus, in the cubic spline, only particles within a distance $2h$ will contribute to the SPH sum. The distances are defined by
\begin{equation}
    r_{ij} = \sqrt{\sum^D_d (x^d_i - x^d_j)^2}.
\end{equation}

\begin{figure}[!ht]
    \centering
    \includegraphics[width=\linewidth]{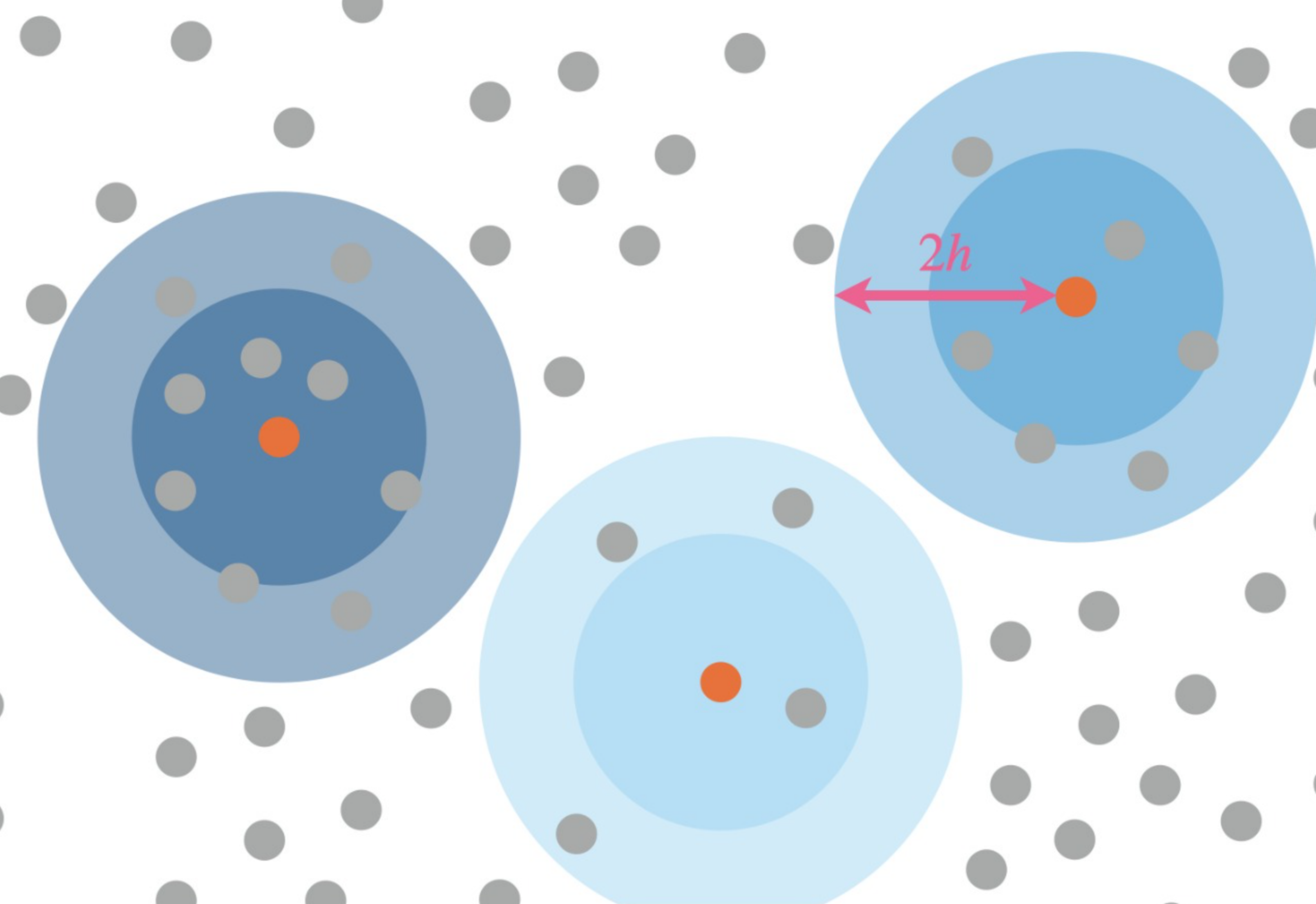}
    \captionsetup{font=footnotesize}
    \caption[Spline illustration]{Illustration showing the SPH method with the cubic spline kernel. In orange, there is the point where the desired quantity is calculated. Each particle in a disk of radius $2h$ contributes to the total value, and the ones inside the $1h$ circle contribute more.}
    \label{fig:kernel}
\end{figure}

\begin{figure}[!ht]
    \centering
    \includegraphics[width=\linewidth]{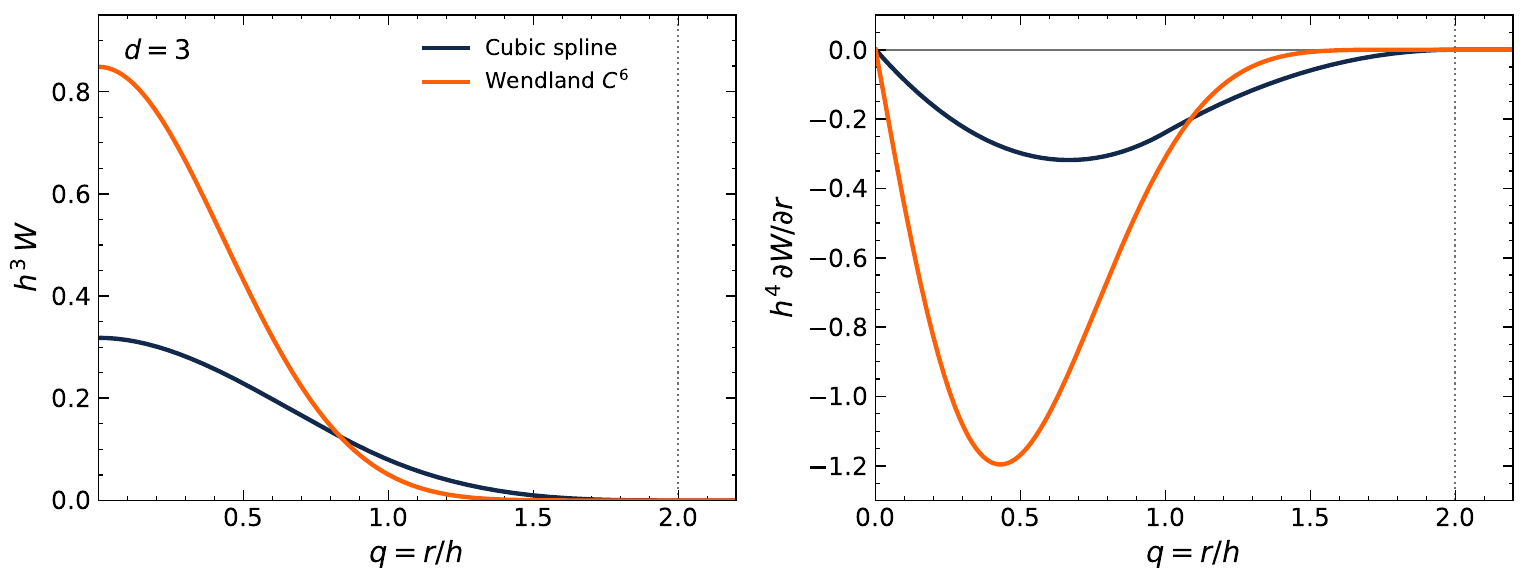}
    \captionsetup{font=footnotesize}
    \caption[Cubic spline and Wendland kernel]{On the left-hand side, plot of the rescaled cubic spline and Wendland kernel as a function of the reduced distance $q$. On the right-hand side, their derivatives are shown.}
    \label{fig:kernel-function}
\end{figure}

The  gradient of the cubic spline is given by
\begin{equation}
\nabla W(r, h) = \frac{\sigma_d}{h} \cdot
\begin{cases}
\left( -3q + \frac{9}{4} q^2 \right) \frac{\vec{r}_i - \vec{r}_j}{r} & \mathrm{if\ } 0 \leq q \leq 1, \\
-\frac{3}{4} (2 - q)^2 \frac{\vec{r}_i - \vec{r}_j}{r} & \mathrm{if\ } 1 < q \leq 2, \\
0 & \mathrm{if\ } q > 2,
\end{cases}
\end{equation}
which are used directly in the SPH derivative. Both the cubic spline and its derivative are plotted in \cref{fig:kernel-function}.

For  the relativistic SPH (which will be defined later in the section), in hyperbolic coordinates, it is also possible to factorize the kernel for $3+1D$ simulations as
\begin{equation}
    W(r,h) = W^{2D}(r_\perp,h_\perp) \, W^{1D}(\eta, h_\eta),
\end{equation}
where it can have different smoothing scales for the different directions, which is useful due to the hyperbolic non-trivial metric and distances. 

\subsubsection{Particle pairing instability and the Wendland kernel}\label{subsubsec:particle-pairing-instability-wendland-kernel}

The cubic spline kernels often exhibit the pairing instability, where close enough particles will clump together, causing a resolution loss \cite{Price:2010hv}. This is caused by the spline derivative going to zero at small separations , which suppresses the repulsion between SPH particles. The pairing instability is considered a benign one, in the sense that it only reduces the effective particle number without introducing numerical errors. 

Nevertheless, it is possible to avoid this kind of instability by switching to a kernel belonging to the Wendland family of functions \cite{wendland1995}, which does not suffer from particle pairing instability \cite{Dehnen:2012kq}. Thus, the Wendland-$C^6$ kernel is also implemented in \ccake{} 2.0,
defined for $d \geq 2$ by
\begin{equation}
W(r, h) =
\begin{cases}
\sigma_d \left( 1 - \dfrac{q}{2} \right)^{8}
\left( 1 + 4q + \dfrac{25}{4} q^2 + 4 q^3 \right) & \mathrm{if\ } 0 \leq q \leq 2, \\[2ex]
0 & \mathrm{if\ } q > 2,
\end{cases}
\end{equation}
and, in one dimension, by
\begin{equation}
W(r, h) =
\begin{cases}
\sigma_1 \left( 1 - \dfrac{q}{2} \right)^{7}
\left( 1 + \dfrac{7}{2}q + \dfrac{19}{4} q^2 + \dfrac{21}{8} q^3 \right)
& \mathrm{if\ } 0 \leq q \leq 2, \\[2ex]
0 & \mathrm{if\ } q > 2,
\end{cases}
\end{equation}
where $q = r/h$ and the normalization constants are
$\sigma_1 = \frac{55}{64h}$, $\sigma_2 = \frac{39}{14\pi h^2}$ and
$\sigma_3 = \frac{1365}{512\pi h^3}$, and the same factorization for $3+1D$ can be applied. The comparison between Wendland and Cubic Spline is shown in \cref{fig:kernel-function}.

\subsection{Numerical accuracy}\label{subsec:numerical-accuracy}

The accuracy of the SPH description depends on both the particle number and the
smoothing length, especially on the average number of neighbors they determine.
The precision of the discretization increases with the average number of neighbors
$N_\mathrm{nb}$, but so does the computational cost, which depends on
neighbor-searching algorithms. Furthermore, the parameter $h$ sets the resolution scale for the SPH. Thus, an
increase in neighbor count by increasing $h$ alone will over-smooth the initial
condition and any structure smaller than $h$.

The standard procedure is then to define a target average number of neighbors, which should be large enough for accuracy but computationally reasonable. For a given number of neighbors, the resolution can be improved by increasing the number of particles and decreasing $h$ in a way that keeps $N_\mathrm{nb}$ approximately constant, and the resolution can also be made adaptive \cite{evrard1988,Hernquist:1988zk,Springel:2001qb}. %

The errors in the SPH approximation can be quantified by looking at the fundamental definitions in \cref{eq:sph-fund} and \cref{eq:sph-derivative}. If the field in the sum is taken as a constant, the SPH must satisfy 
\begin{align}
    \notsobigsum_j \frac{m_j}{\rho_j}\, W(\vec{r}_i - \vec{r}_j, h) &= 1,
    \label{eq:sph-err-zeroth} \\[1ex]
    \notsobigsum_j \frac{m_j}{\rho_j}\,\partial_k W(\vec{r}_i - \vec{r}_j, h) &= 0.
    \label{eq:sph-err-first}
\end{align}
The first equation is known as the partition of unity, which is only approximately satisfied in the simulations,  and it is a measure of the errors in the interpolation itself. The second equation is also only approximately satisfied, and measures
the errors in the discretized gradient, which can generate numerical forces between SPH particles.

The partition of unity error can be corrected by introducing the Shepard normalization \cite{shepard1968,Price:2010hv}
\begin{equation}
    \langle A \rangle_i = \frac{\sum_j \frac{m_j}{\rho_j} A_j\, W_{ij}}
                               {\sum_j \frac{m_j}{\rho_j}\, W_{ij}},
    \label{eq:shepard}
\end{equation}
which removes the deviations by construction but makes the code slower. A similar correction can be made in the derivative where the error is just subtracted, but this violates the momentum conservation in the SPH \cite{bonetlok1999,Price:2010hv}. Alternative approaches have been developed \cite{Inutsuka:2002vd,Garcia-Senz:2011ikt,Hopkins:2014qka,Frontiere:2016ckw} but not yet tested in heavy-ion collisions, and improvement of the SPH description is an active area of research in classical fluid dynamics and astrophysics.

\subsection{Relativistic SPH}\label{subsec:relativistic-sph}

The SPH formulation can also be generalized for the relativistic case for a general metric. We start by defining $Q$ as an extensive quantity in the fluid rest frame, which has density
\begin{equation}
    q = \frac{\diff Q}{\diff V},
\end{equation}
or in the laboratory frame
\begin{equation}
\label{eq:refconv}
    q^* = q u^0\sqrt{-g},
\end{equation}
in which the superscript $*$ labels the quantity as measured in the laboratory frame. From \cref{eq:sph}, it is possible to define the relativistic SPH sum as 
\begin{equation}
    q_a^* =  \sum_{b=1}^{N} q^*(\vec{r}_b)W(\vec{r}_a-\vec{r}_b,h)\Delta V^*_b .
\end{equation}

In the classical SPH, the volume dependence was removed by introducing the mass, which was conserved in that scenario. Now, since the mass is not conserved, we take $M$ as any conserved quantity in the system and write
\begin{equation}
\label{eq:quan-sph}
    \Delta V^*_j  = \frac{m_j}{\sigma^*_j},
\end{equation}
where $\sigma^*_j$ is the density of $M$ and $m_j$ is the $M$ fraction of particle $j$. Then 
\begin{equation}
    q_a^* = q^*(\vec{r}_a) = \sum_{b=1}^{N} m_b \frac{q^*_b}{\sigma^*_b} W(\vec{r}_a-\vec{r}_b,h).
\end{equation}
Then for $\sigma^*$,
\begin{equation}
\label{eq:sigmastar}
    \sigma_a^*=  \sum_{b=1}^{N} m_b  W(\vec{r}_a-\vec{r}_b,h),
\end{equation}
and
\begin{equation}
    M_\mathrm{tot} = \sum_{b=1}^{N} m _b .
\end{equation}

There are different choices for the conserved quantity used in the SPH description. As mentioned before, in a relativistic system, mass is not conserved, and neither is the energy of each fluid element, so they cannot be used. The conserved charges of the quantum numbers (BSQ) also show problems since the system can have zero charge, which would break the description \footnote{Baryon charge is used as the conserved charge in astrophysical simulations, where it is never close to zero.} . For ideal hydrodynamics, it is possible to use the entropy, and it is what was done in NeXSPheRIO \cite{Aguiar:2000hw,Hama:2004rr}. However, once the dissipative currents are present, entropy is no longer conserved.

A natural quantity that arises from the SPH itself is the particle number, which is held constant. By doing this, the total conserved quantity becomes
\begin{equation}
    M_\mathrm{tot} = \sum_{b=1}^{N_\mathrm{SPH}} m _b = N_\mathrm{SPH}.
\end{equation}
By requiring equal mass for the SPH particles \footnote{There are different possible choices of mass for the SPH, all of which describe the same physics but have different numerical properties. The equal mass choice is done since it improves stability \cite{Price:2010hv,monaghan2005}. }, the only possible mass is
\begin{equation}
    m_b = 1 \;\;\; \forall b,
\end{equation}
and then the specific density
\begin{equation}
    \sigma^*_b = \frac{1}{V^*_b},
\end{equation}
is just the inverse of the particle volume in the laboratory frame.

\subsubsection{Derivatives in relativistic SPH}%
\label{subsubsec:derivatives-relativistic-sph}

\cref{eq:sph-derivative} applied for the relativistic case is
\begin{equation}
\label{eq:sphderivativerel}
    \partial_k q_a^*=  \sum_{b=1}^{N} m _b \frac{q^*_b}{\sigma^*_b} \partial_k W(\vec{r}_a-\vec{r}_b,h) =  \sum_{b=1}^{N} m_b \frac{q^*_b}{\sigma^*_b} \partial_k W_{ab}.
\end{equation}
It is possible to rewrite this expression 
by expanding $q^*_a$ as
\begin{equation}
\partial_k q^*_a = \frac{1}{(\sigma^*_a)^n} \partial_k\left[q_a^* (\sigma^*_a)^n \right] - n \frac{q_a^*}{\sigma_a^*} \partial_k \sigma^*_a.
\end{equation}
The first term can be written using the SPH sum as
\begin{equation}
    q^*_a (\sigma^*_a)^n  = \sum_{b=1}^{N} m _b q^*_b(\sigma^*_b)^{n-1} W(\vec{r}_a-\vec{r}_b,h),
\end{equation}
which allows us to obtain the generalized SPH derivative
\begin{equation}
\label{eq:generalsphderivative}
    \partial_k q^*_a = \sum^N_{b=1} m_b \left[q^*_b \frac{(\sigma^*_b)^{n-1}}{(\sigma^*_a)^{n}} - n \frac{q^*_a}{\sigma^*_a}\right]\partial_k W_{ab},
\end{equation}
where $n$ is a parameter that governs the properties of the derivative. The choice $n=0$ recovers the standard SPH derivative; for $n=-1$, the pairwise term is symmetric under the exchange $a \leftrightarrow b$, so the pairwise forces are antisymmetric and momentum is conserved, which is convenient for evaluating forces. The case $n=1$ is the opposite: the pairwise term is antisymmetric under $a \leftrightarrow b$ (a difference), so the derivative of a constant field vanishes, making it suitable when contracted with another vector to form a scalar.
\subsection{Equations of motion}%
\label{subsec:equations-motion}

To solve the equations of motion defined in \cref{sec:equations-motion} for the dissipative case with a source term, it is necessary to evolve the thermodynamical fields, the dissipative currents together with the velocity and position of each SPH particle.
Given that the SPH representation is 
\begin{equation}
\label{eq:rel-sph-sum}
A(\vec{r},\tau)=\sum_{b=1}^{N_\mathrm{SPH}}m_{b }\frac{1}{u^0_b \sqrt{-g} }\left( \frac{A }{\sigma }\right) _{b }W[\vec{r}-%
\vec{r}_{b}(\tau);h]\,,
\end{equation}
a natural choice of dynamical variables in the SPH method is
\begin{equation}
\phi_a = \left\{ \vec{r},\vec{u},\left( \frac{s}{\sigma }%
\right),\left( \frac{\Pi }{\sigma }\right),\left( \frac{\pi^{\mu\nu} }{\sigma }\right) ,\left( \frac{n_X }{\sigma }\right),\left( \frac{q^\mu_X }{\sigma }\right)\right\}_{a },\label{eq:dynamicalvariables}
\end{equation}
where $a=1,\ldots,N_\mathrm{SPH}$ indicates the SPH particle carrying these quantities. Since $\sigma = 1/V$, the thermodynamic variables chosen in \ccake{} are the entropy density and charge densities. This is done because it is possible to interpret
\begin{equation}
    S_a= \left( \frac{s}{\sigma} \right)_a,
\end{equation}
as the total (extensive) entropy carried by each SPH particle, which is conserved exactly in the absence of dissipation. A similar understanding can be applied to the other quantities.

Due to the Lagrangian nature of SPH, we need to calculate
\begin{equation}
    \ddt{\phi_a}
     \label{eq:na}
\end{equation}
for each one of the dynamical variables. The diffusion couples the four-velocity and the charge current; thus, to solve the equations, we write for $s/\sigma$, $q^\mu_X/\sigma$, $\Pi/\sigma$, and $\pi^{\mu \nu}/\sigma$ \footnote{This is done discarding the coupling between diffusion derivative and shear/bulk derivatives in the DNMR equations.}
\begin{align}
\label{eq:genform}
    \ddt{} \left( \frac{s}{\sigma}\right)_a&= M^{ S }_{j ; a}\ddt{u^j} +  R^{ S }_{b ; a} \ddt{N_b} + F^S_{a},\\
   \ddt{} \left( \frac{\Pi }{\sigma }\right)_a&= M^{ \Pi }_{j ; a}\ddt{u^j} +  R^{ \Pi }_{b ; a} \ddt{N_b} + F^\Pi_{a},\\
    \ddt{} \left( \frac{q^\mu_X }{\sigma }\right)_{a } &= M^{\mu  ; q }_{j ; a}\ddt{u^j} +  R^{\mu   ; q }_{b ; a} \ddt{N_b} + F^{\mu ; q}_{a},\\
     \ddt{}\left( \frac{\pi^{\mu\nu} }{\sigma }\right)_a &= M^{\mu \nu  ; \pi }_{j ; a}\ddt{u^j} +  R^{\mu \nu  ; \pi }_{b ; a} \ddt{N_b} + F^{\mu \nu; \pi}_{a},
\end{align}
and in a similar way for vectors and scalars, or quantities that do not depend on the charge index. Substituting the charge and flow equations, 
\begin{align}
\label{eq:nbmatrix}
     R^{a}_{b}\ddt{N_b} &=  M^{a }_{j}\ddt{u^j} + F^{a}\\
     M^{i}_{j}\ddt{u^j} &=  R^{i }_{b}\ddt{N_b} + F^{i}.
\end{align}
 We invert the first equation and substitute it into the second
 \begin{equation}
      M^{i}_{j}\ddt{u^j} = R^i_b \left( (R^{a}_{b})^{-1} M^a_j \ddt{u^j} + (R^{a}_{b})^{-1} F_a\right) +F^i.
 \end{equation}
Then the four-acceleration is given by 
\begin{equation}
\label{eq:unugeneral}
\ddt{u^i} =\underbrace{\Big(M^{i}{}_{j}-R^{i}{}_{b}\,(R^{-1})^{b}{}_{a}\,M^{a}{}_{j}\Big)^{-1}}_{\displaystyle (\mathcal{M}^{i}{}_{j})^{-1}}
\;\underbrace{\Big(R^{j}{}_{b}\,(R^{-1})^{b}{}_{a}\,F^{a}+F^{j}\Big)}_{\displaystyle \mathcal{F}^{j}}.
\end{equation}

Once the $\ddt{u^i}$ is determined, it can be substituted back in \cref{eq:nbmatrix}, and used together with $\ddt{N_b}$ to determine the other equations. Therefore, the objective of the calculations is to determine the matrices $M, R$ and the vectors $F$ analytically, and this is done in \cref{app:sph-eom}. The idea of writing the equations in this formalism comes from \cite{Denicol:2008ha}, where $\mathcal{M}$ is understood as a generalized mass and $\mathcal{F}$ as a generalized force.

The SPH dependence on neighbors will appear through $\sigma^*$ and in the spatial derivatives in the $F$ vectors. The gradients that \ccake{} evaluates are of two kinds, the symmetric ($n=-1$)
\begin{align}
\label{eq:gradp}
  (\partial_i p)_a &= \sigma^*_a \sum_{b=1}^{N_\mathrm{SPH}} m_b
    \left[\frac{p_a}{(\sigma^*_a)^2}+\frac{p_b}{(\sigma^*_b)^2}\right]\partial_i W_{ab},\\
  (\partial_i \Pi)_a &= \sigma^*_a \sum_{b=1}^{N_\mathrm{SPH}} m_b
    \left[\frac{\Pi_a}{(\sigma^*_a)^2}+\frac{\Pi_b}{(\sigma^*_b)^2}\right]\partial_i W_{ab},\\
  (\partial_j \pi^{ij})_a &= \sigma^*_a \sum_{b=1}^{N_\mathrm{SPH}} m_b
    \left[\frac{\pi^{ij}_a}{(\sigma^*_a)^2}+\frac{\pi^{ij}_b}{(\sigma^*_b)^2}\right]\partial_j W_{ab},\\
  (v^j\partial_j \pi^{0i})_a &= \sigma^*_a\, v^j_a \sum_{b=1}^{N_\mathrm{SPH}} m_b
    \left[\frac{\pi^{0i}_a}{(\sigma^*_a)^2}+\frac{\pi^{0i}_b}{(\sigma^*_b)^2}\right]\partial_j W_{ab},\\
  (\partial_j q^{j}_X)_a &= \sigma^*_a \sum_{b=1}^{N_\mathrm{SPH}} m_b
    \left[\frac{q^{j}_{X,a}}{(\sigma^*_a)^2}+\frac{q^{j}_{X,b}}{(\sigma^*_b)^2}\right]\partial_j W_{ab},\\
  (v^j\partial_j q^{0}_X)_a &= \sigma^*_a\, v^j_a \sum_{b=1}^{N_\mathrm{SPH}} m_b
    \left[\frac{q^{0}_{X,a}}{(\sigma^*_a)^2}+\frac{q^{0}_{X,b}}{(\sigma^*_b)^2}\right]\partial_j W_{ab},
\end{align}
and the antisymmetric ($n=1$)
\begin{align}
\label{eq:gradv}
  (\partial_i v^j)_a &= \frac{1}{\sigma^*_a}\sum_{b=1}^{N_\mathrm{SPH}} m_b\,
    (v^j_b-v^j_a)\,\partial_i W_{ab},\\
  (\partial_i \alpha_X)_a &= \frac{1}{\sigma^*_a}\sum_{b=1}^{N_\mathrm{SPH}} m_b\,
    (\alpha_{X,b}-\alpha_{X,a})\,\partial_i W_{ab},\\
  (\partial_i \varepsilon)_a &= \frac{1}{\sigma^*_a}\sum_{b=1}^{N_\mathrm{SPH}} m_b\,
    (\varepsilon_b-\varepsilon_a)\,\partial_i W_{ab},
\end{align}
with $X\in\{B,S,Q\}$. Once all the required SPH terms are computed, the $M$,$R$ and $F$s are calculated, and all of the total derivatives obtained, which then can be integrated numerically in time to evolve the system.

\subsubsection{Exact conservation}%
\label{subsubsec:exact-conservation}

The exact conservation feature of the SPH can easily be seen from the equations of \cref{app:sph-eom}. In the absence of dissipative currents, the entropy and charge conservation equations are
\begin{align}
    \ddt{S}_i &= 0,\\
    \ddt{N_X}_i &= 0.
\end{align}
Thus, due to SPH Lagrangian nature, the extensive entropy and charge of each SPH particle are carried with it, and remain constant during the whole evolution.

The energy, on the other hand, is not exactly conserved since it needs to be obtained from the numerical integration in time. However, it is expected that the violation should be small, and the energy conservation violation is a test for the numerical accuracy.

\section{Code structure}\label{sec:code-structure}

\ccake{} 2.0 is written in C++ and follows an object-oriented design, in which each
class performs a well-defined task.
The SPH sums (which require looping over the neighbors of every particle), the
equations of motion, the equation of state, the transport coefficients, and the
input and output routines are each handled by their own class, so that any of them
can be swapped out or modified without touching the rest of the code.

The code is built on top of the Kokkos~\cite{9485033,CarterEdwards20143202} and
Cabana~\cite{Slattery2022,sam_reeve_2024_13844527} libraries, which allow us to
parallelize the execution on both CPUs and GPUs, making the
code performance portable.
Kokkos provides an abstraction layer that allows the same code to be written for CPUs and GPUs and is responsible for the memory allocation on the different devices. Cabana is a library built on top of Kokkos, and provides the memory structure that represents the SPH particles, as well as the neighbor searching and neighbor
sums parallel algorithms, which are the most time-consuming operations in an SPH code.

\subsection{Simulation loop}\label{subsec:simulation-loop}

\ccake{} 2.0 starts by reading the initial fields provided by the initial state module, and uses them to allocate the SPH particles with their relevant values for the dynamical fields. Then the system enters the main loop: Given the extensive quantities, the next step is to calculate the SPH sums using \cref{eq:sigmastar} and \cref{eq:rel-sph-sum}  to determine the laboratory frame densities, which are then converted to their LRF value using \cref{eq:refconv}. The intensive dissipative currents are obtained by multiplying their extensive version by $\sigma$.

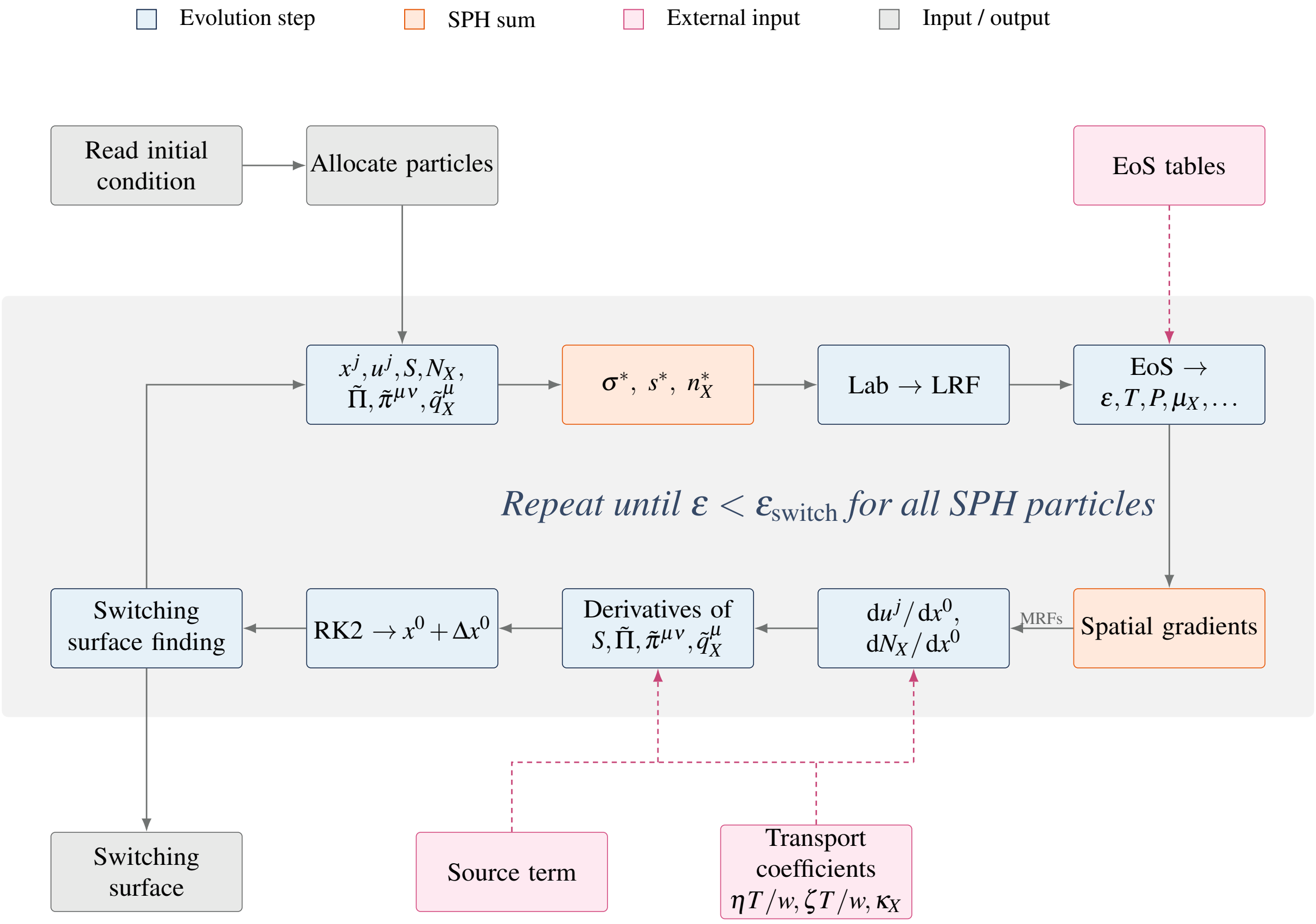
\begin{figure}[h!]
  \centering
  \definecolor{palOrange}{HTML}{FF5F05}
  \definecolor{palNavy}{HTML}{13294B}
  \definecolor{palCyan}{HTML}{009FD4}
  \definecolor{palLightBlue}{HTML}{8FC1DE}
  \definecolor{palGrey}{HTML}{707372}
  \definecolor{palPink}{HTML}{FA5896}
  \resizebox{\textwidth}{!}{%
  \begin{tikzpicture}[
    stage/.style = {draw=palNavy, fill=palLightBlue!22, rounded corners=2pt,
                    align=center, text width=30mm, minimum height=13mm,
                    inner sep=2pt, font=\normalsize, line width=0.4pt},
    sph/.style   = {stage, draw=palOrange!90!black, fill=palOrange!14},
    ext/.style   = {stage, draw=palPink!85!black, fill=palPink!13},
    io/.style    = {stage, draw=palGrey!90!black, fill=palGrey!16},
    flow/.style  = {-{Latex[length=2.2mm]}, draw=palGrey, line width=0.7pt},
    feed/.style  = {flow, draw=palPink!80!black, dash pattern=on 2.4pt off 2pt},
  feedline/.style = {draw=palPink!80!black, dash pattern=on 2.4pt off 2pt,
                  line width=0.7pt},
    albl/.style  = {font=\scriptsize, text=palGrey!90!black, inner sep=1.5pt},
  ]
  \node[io]  at (0,3.6)    (read)  {Read initial condition};
  \node[io]  at (4.2,3.6)  (alloc) {Allocate particles};
  \node[ext] at (16.8,3.6) (eost)  {EoS tables};
  \node[stage] at (4.2,0)  (var)    {$x^j,u^j,S,N_X,$\\ $\tilde\Pi,\tilde\pi^{\mu\nu},\tilde q^{\mu}_X$};
  \node[sph]   at (8.4,0)  (smooth) {$\sigma^*,\ s^*,\ n_X^*$};
  \node[stage] at (12.6,0) (lrf)    {Lab $\rightarrow$ LRF};
  \node[stage] at (16.8,0) (eos)    {EoS $\rightarrow$\\ $\varepsilon,T,P,\mu_X,\ldots$};
  \node[sph]   at (16.8,-4.0) (grad) {Spatial gradients};
  \node[stage] at (12.6,-4.0) (dudt) {$\diff u^j/\diff x^0,$\\ $\diff N_X/\diff x^0$};
  \node[stage] at (8.4,-4.0)  (der)  {Derivatives of\\ $S,\tilde\Pi,\tilde\pi^{\mu\nu},\tilde q^{\mu}_X$};
  \node[stage] at (4.2,-4.0)  (rk)   {RK2 $\rightarrow x^0+\Delta x^0$};
  \node[stage] at (0,-4.0)    (fo)   {Switching\\ surface finding};
  \node[io]  at (0,-8.0)    (surf)  {Switching surface};
  \node[ext] at (6.0,-8.0)  (src)   {Source term};
  \node[ext] at (11.0,-8.0) (tcoef) {Transport coefficients\\ $\eta T/w,\zeta T/w,\kappa_X$};
  \foreach \a/\b in {read/alloc, alloc/var, var/smooth, smooth/lrf, lrf/eos,
                     eos/grad, dudt/der, der/rk, rk/fo, fo/surf}
    \draw[flow] (\a) -- (\b);
  \draw[flow] (grad) -- node[albl, above] {MRFs} (dudt);
  \draw[flow] (fo.north) |- (var.west);
  \draw[feed] (eost)  -- (eos);
  \draw[feedline] (src.north)   -- (6.0,-6.2) -- (12.6,-6.2);
  \draw[feedline] (tcoef.north) -- (11.0,-6.2);
  \draw[feed] (8.4,-6.2)  -- (der.south);
  \draw[feed] (12.6,-6.2) -- (dudt.south);
  \begin{scope}[on background layer]
    \node[fill=palGrey!9, rounded corners=3pt, inner sep=8mm,
          fit=(var)(eos)(grad)(fo)] (loop) {};
  \end{scope}
  \node[font=\Large\itshape, text=palNavy!85] at (11.2,-2.0)
    {Repeat until $\varepsilon < \varepsilon_{\mathrm{switch}}$ for all SPH particles};
  \foreach \x/\c/\f/\l in {0/palNavy/palLightBlue!22/{Evolution step},
                           4.4/palOrange!90!black/palOrange!14/{SPH sum},
                           8.0/palPink!85!black/palPink!13/{External input},
                           12.2/palGrey!90!black/palGrey!16/{Input / output}}{
    \node[draw=\c,fill=\f,line width=0.5pt,minimum size=3.2mm,inner sep=0pt] at (\x,6.0) {};
    \node[font=\small,anchor=west] at (\x+0.4,6.0) {\l};}
  \end{tikzpicture}}
  \captionsetup{font=footnotesize}
  \caption{ \ccake{} 2.0 structure and main loop.}
  \label{fig:ccake-structure}
\end{figure}

Then, the EoS is used to determine all of the other thermodynamic variables from $\{s,n_X\}$. After this, all of the spatial gradients are calculated using the SPH following \cref{eq:gradp} and~\labelcref{eq:gradv} and used in the $M$, $R$ and $F$ calculations described in \cref{app:sph-eom} together with the source terms \footnote{Both source terms coming from dynamical initialization and jet-medium interaction are added in the same way.} and transport coefficients. Afterwards, those are used to determine the four-acceleration and charge derivatives. The derivatives are then used to calculate the dynamical variables in the next time step using a second-order Runge-Kutta method
\begin{align}
    \phi^{(1)} &= \phi^{\,n} + \frac{\Delta x^0}{2}\,\dot{\phi}^{\,n}, \\
    \phi^{\,n+1} &= \phi^{\,n} + \Delta x^0\,\dot{\phi}^{(1)},
\end{align}
where $\Delta x^0$ is the time step and the equation is true for all of the fields $\phi$ defined in \cref{eq:dynamicalvariables}. 

For the steps mentioned above, the EoS is required to be passed as an external input, which is usually done by providing an EoS table. The code also requires the source term list and the transport coefficients. For the transport coefficients, the code has a class that handles any of them that has an analytical expression, but it is also possible to provide them as an extra column in the EoS table when there is no analytical expression. Some equations of state have an analytical expression, such as the conformal, which are handled directly by a dedicated class instead of relying on a table. The same is true for source terms, since some of the models have analytical expressions that can be evaluated in real-time. 

\begin{figure}[!ht]
    \centering
    \includegraphics[width=0.83\linewidth]{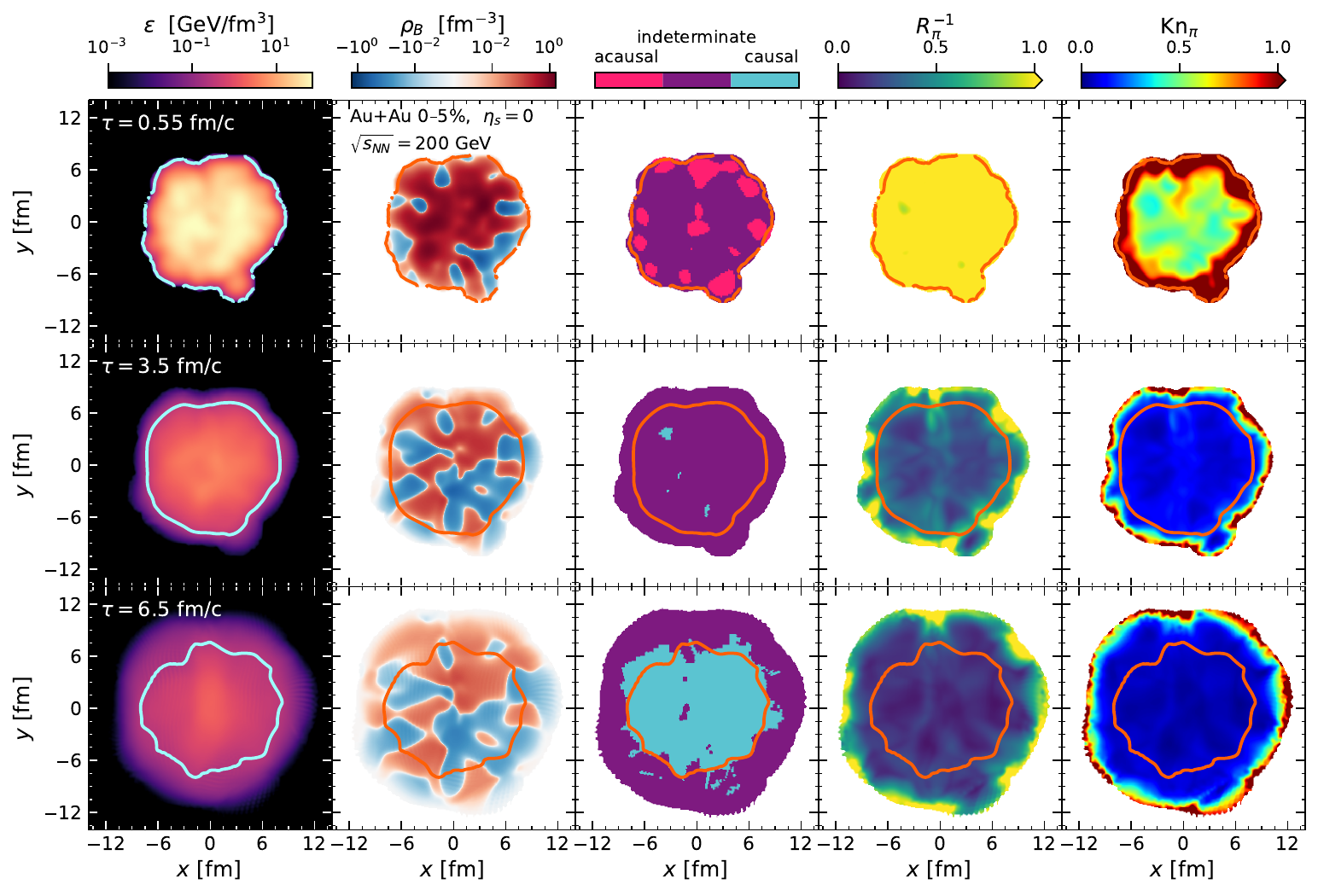}
    \captionsetup{font=footnotesize}
    \caption[Hydrodynamical evolution]{ \ccake{} 2.0 hydrodynamical evolution at $\eta_s = 0$ using a smeared \ampt{} initial condition and Holography + QvdW HRG EoS. The first column shows the energy density, the second the baryon charge, the third the non-linear causality status. The fourth and fifth show the shear inverse Reynolds and Knudsen numbers. The switching surface is highlighted in all panels.}
    \label{fig:ccake-evo}
\end{figure}

After this, the SPH particles that froze out in this time step are determined, and the system is considered advanced by one time step. This loop repeats until all of the SPH particles are considered switched, and the switching surface is written as its final output. There are other optional outputs that \ccake{} 2.0 can produce, such as the spatial profile for each time step and the energy/charge/entropy status. Furthermore, the code also calculates the Knudsen number, inverse Reynolds and the non-linear causality constraints defined in \cref{sec:hydrodynamics-applicability} each time step and can output this information for hydrodynamics validity diagnosis. An output example is shown in \cref{fig:ccake-evo}.

The main loop of the code is illustrated in \cref{fig:ccake-structure}, and the subsequent subsections describe in more detail some of the substeps implemented in \ccake{} 2.0.

\subsection{Initialization}\label{subsec:initialization}

The profiles from the initial condition module must be transformed into SPH particles to initialize the dynamics. Most of the initial conditions will output their information -- the initial fields or initial energy-momentum tensor/charge currents -- into a spatial grid at the initial time. If the IC is in terms of the initial fields, each grid point above a threshold energy density will be transformed into an SPH particle, sharing its position and getting attributed the fields from the grid point. Grid points below the threshold energy density are discarded, and the effects on observables are small since they are below the switching energy. 
\subsubsection{Landau-Matching}

If the initial condition is in terms of the energy-momentum tensor and charge currents, it is necessary to apply the Landau matching procedure before this to get the fields. The first step is to diagonalize the $T^{\mu\nu}$ to extract the energy and four-velocity, which are its eigenvalues and eigenvectors in the Landau frame. The other quantities can be obtained from their definition; thus, the Landau matching can be summarized as 
\begin{subequations}\label{eq:landau-matching}
\begin{align}
    u_\mu T^{\mu\nu} &= \varepsilon\, u^\nu\,, \qquad u_\mu u^\mu = 1\,,
        \label{eq:matching-eigen}\\[2pt]
    n_X &= u_\mu N^\mu_X\,,
        \label{eq:matching-charge}\\[2pt]
    q^\mu_X &=  N^\mu_X - n_X u^\mu\,,
        \label{eq:matching-diffusion}\\[2pt]
    \Pi &= \frac{\varepsilon - T^\alpha_\alpha}{3} - P(\varepsilon,n_X)\,,
        \label{eq:matching-bulk}\\[2pt]
    \pi^{\mu\nu} &= T^{\mu\nu}
        + \frac{u^\mu u^\nu}{3}\left(T^\alpha_\alpha - 4\varepsilon\right)
        + \frac{1}{3}\left(\varepsilon - T^\alpha_\alpha\right) g^{\mu\nu}\,.
        \label{eq:matching-shear}
\end{align}
\end{subequations}
The pressure in the matching needs to be calculated using the equation of state \footnote{The only piece done in \ccake{} is the bulk calculation, which depends on the EoS. The other fields are obtained before using an auxiliary code.}. Then, each grid point will become one SPH particle carrying the properties obtained from the Landau matching. 

\subsubsection{Freeze-in}

The Landau matching procedure can produce a large initial bulk pressure and shear tensor, which can make the evolution unstable. To avoid this, we also have the option to initialize from the so-called "freeze-in" procedure \cite{Gardim:2011qn} . In this procedure, we discard the initial dissipative fields but conserve the energy-momentum and charge flux across the isotime $\tau=\tau_0$ surface. First, we match the quantities that need to be continuous to an ideal fluid
\begin{subequations}\label{eq:freeze-in}
\begin{align}
    T^{\tau\tau} &= (\varepsilon + P)\,(u^\tau)^2 - P\,,
        \label{eq:freezein-energy}\\[2pt]
    T^{\tau i} &= (\varepsilon + P)\,u^\tau u^i\,, \qquad i = x, y, \eta_s\,,
        \label{eq:freezein-momentum}\\[2pt]
    N^\tau_X &= n_X\, u^\tau\,,
        \label{eq:freezein-charge}
\end{align}
\end{subequations}
with $P = P(\varepsilon, n_X)$ from the equation of state.  The initial fields are then obtained by solving 
\begin{equation}
    \varepsilon = T^{\tau\tau} - v M\,, \qquad
    v = \frac{M}{T^{\tau\tau} + P(\varepsilon, n_X)}\,, \qquad
    n_X = N^\tau_X \sqrt{1 - v^2}\,,
    \label{eq:freezein-solution}
\end{equation}
iteratively, where $M = \sqrt{(T^{\tau x})^2 + (T^{\tau y})^2 + \tau_0^2 (T^{\tau\eta})^2}$ and $v$ is the flow velocity. The four-velocity is then $u^\tau = 1/\sqrt{1 - v^2}$ and $u^i = u^\tau v\, T^{\tau i}/M$.

The grid points are then converted to SPH particles following the same procedure described for the Landau-Matching.

\subsubsection{Source term}\label{subsubsec:source-term}

Some initial conditions at lower energies are initialized dynamically through the addition of the source terms in the equations of motion \cref{eq:tmunuhydrocon}. In addition, the source term also accounts for the jet-medium interaction. 

For some initial condition models, the sources are point-like particles (such as \ampt{} partons or \smsh{} hadrons) that are fully absorbed by the medium once they are considered thermalized. Thus, \ccake{} 2.0 takes as input a list with all the deposition times and positions, as well as the particle four-momentum and charge. Then, the source terms in the equations of motion are given by
\begin{align}
\label{eq:source-term}
    j^{\mu}(x_i^0, \vec{r}_i) &=
    \sum_{j=\mathrm{sources}}^{x^0 - \Delta x^0 < x_j^0 \leq x^0}
    \frac{\mathcal{K}}{\sqrt{-g}}\, \frac{p^\mu_j}{\Delta x^0}\,
    W(\vec{r}_i - \vec{r}_j, h_{\mathrm{source}}), \\
    \rho_X(x_i^0, \vec{r}_i) &=
    \sum_{j=\mathrm{sources}}^{x^0 - \Delta x^0 < x_j^0 \leq x^0}
    \frac{1}{\sqrt{-g}}\, \frac{q_{X,j}}{\Delta x^0}\,
    W(\vec{r}_i - \vec{r}_j, h_{\mathrm{source}}),
\end{align}
where $W = W^{2D}W^{1D}$ is the same SPH kernel, and this is calculated by looping over all sources present at time $x^0$ and added to each SPH particle $i$ within the $2h_{\mathrm{source}}$ distance from the source. The term $\Delta x^0$ is the time step, and thus it is considered that all of the four-momentum $p^\mu_j$ and charge $q_{X,j}$ of the source $j$ are deposited in a single time step. The term $\mathcal{K}$ is the initial condition normalization.

For numerical stability, some fraction of the fluid must already exist at the start of the simulation before adding source terms. For \ampt{} and \smsh{}, the procedure is to initialize the initial condition regularly through smearing at some time $x^0$ where at least $\sim 10-20\%$ of the matter has been deposited. In addition, \ccake{} 2.0 has the option of dividing the source energy deposition into more timesteps\footnote{In this mode the charge is always deposited only at the final timestep.}, and we found that diluting it into $4$ timesteps improves the overall stability of the code. For a stable source term, it is also required that $h_\mathrm{source} > h_{\mathrm{SPH}}$, where $h_{\mathrm{SPH}}$ is the smoothing length used throughout the simulation.

It can also happen that at the time that the source term should be deposited, there is no matter around to absorb it, and as opposed to grid codes, it is not possible to initialize fluid when there are no SPH particles around. Therefore, in \ccake{} 2.0 if no particle is around, the source is delayed until at least some SPH particles arrive at the source position. Moreover, these sources deposited at the edge of the fluid usually do not have many SPH particles around them, and the partition of unity condition (\cref{eq:sph-err-zeroth}) is not true. Thus, the Shepard renormalization defined in \cref{eq:shepard} is applied to the source kernel to ensure the energy-momentum and charge conservation.

The same prescription for the dynamical initialization source term is applied to the jet-medium interaction. For each time step, the jet energy loss model needs to provide the total energy lost in the time step $\Delta E_{x^0_j}$ and the jet direction; then, the deposited momentum in hyperbolic coordinates will be given by 
\begin{equation}
\label{eq:jet-p}
    p^\mu_j = \left( \Delta E_{x^0_j},\;
      \Delta E_{x^0_j}\,\frac{\cos\phi_j}{\cosh(y_j-\eta_{s,j})},\;
      \Delta E_{x^0_j}\,\frac{\sin\phi_j}{\cosh(y_j-\eta_{s,j})},\;
      \Delta E_{x^0_j}\,\frac{\tanh(y_j-\eta_{s,j})}{\tau} \right)
\end{equation}
where $\phi_j$ and $y_j$  are the azimuthal angle and rapidity of the jet and
$\eta_{s,j}$\footnote{The Cartesian coordinates expression can be obtained by making
$\eta_{s,j} = 0$ and $\tau = 1$.} is its space-time rapidity.

\subsection{Equation of state }\label{subsec:equation-state}

Since \ccake{} evolves $s,n_X$, it needs to determine the remaining thermodynamic
quantities from the equation of state, which must be provided externally as a table.
These tables are usually tabulated in terms of $T,\mu_X$, so they have to be inverted
before use. In \ccake{}~2.0 there are two options for handling this:
\begin{itemize}
    \item \textbf{Online inverter.--}
        The table is kept on its original $\left\{T,\mu_X\right\}$ grid and, for each
        SPH particle at each time step, a root-finder solves for the $T,\mu_X$
        corresponding to the local $s,n_X$. This is numerically precise, but
        time-consuming compared to the offline inverter.\footnote{This can also be
        done for a 2D table as an option.}
    \item \textbf{Offline inverter.--}
        The \ccake{}~2.0 package includes a separate code that takes the EoS on a
        fixed grid of $\left\{T,\mu_X\right\}$ and inverts it onto a regular grid in
        $\left\{s,n_X\right\}$ by calling the Online root-finder in those points. This conversion is done once, and the inverted table
        can then be run within \ccake{}~2.0, which uses an interpolator to get the
        necessary quantities. This option is much faster than the online inverter, but
        the interpolation introduces additional numerical error.
\end{itemize}

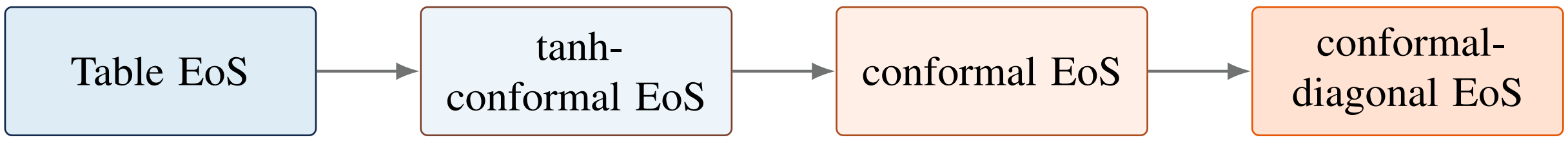
\begin{figure}[h!]
  \centering
  \definecolor{palOrange}{HTML}{FF5F05}
  \definecolor{palNavy}{HTML}{13294B}
  \definecolor{palLightBlue}{HTML}{8FC1DE}
  \definecolor{palGrey}{HTML}{707372}
  \resizebox{\textwidth}{!}{%
  \begin{tikzpicture}[
    eos/.style = {draw, rounded corners=2pt, align=center,
                  text width=30mm, minimum height=13mm, inner sep=2pt,
                  font=\normalsize, line width=0.5pt},
    flow/.style = {-{Latex[length=2.4mm]}, draw=palGrey, line width=0.8pt},
  ]
  \node[eos, draw=palNavy,             fill=palLightBlue!30] at (0,0)    (a) {Table EoS};
  \node[eos, draw=palNavy!55!palOrange, fill=palLightBlue!16] at (4.2,0) (b) {tanh-conformal EoS};
  \node[eos, draw=palOrange!65!palNavy, fill=palOrange!10]   at (8.4,0)  (c) {conformal EoS};
  \node[eos, draw=palOrange!90!black,   fill=palOrange!18]   at (12.6,0) (d) {conformal-diagonal EoS};
  \foreach \x/\y in {a/b, b/c, c/d} \draw[flow] (\x) -- (\y);
  \end{tikzpicture}}
   \captionsetup{font=footnotesize}
  \caption[Backup EoS]{Backup EoS sequence illustration.}
  \label{fig:eos-chain}
\end{figure}

Equations of state from different models have different ranges of validity, as discussed in \cref{ch:qcd-phase-diagram}. The initial condition models, however, often produce large $\mu_X/T$, which are not in the underlying EoS range of validity. Thus, to circumvent this problem \ccake{} has implemented a backup equation of state chain \cite{Plumberg:2024leb}, illustrated in \cref{fig:eos-chain}, which is triggered if a  $s,n_X$ point is out of the EoS table range\footnote{It is also possible to turn on backup for other criteria, such as forcing backup if $c^ 2_s$ <0. }. 

For a given $s,n_X$, the root-finding algorithm tries to find a solution in the
given EoS table. If not possible, it moves to the tanh-conformal, which is given by
\begin{equation}
    P_\mathrm{tc} = \frac{1}{2} A_0 T_0^4
    \left[1 + \tanh\!\left(\frac{T-T_c}{T_s}\right)\right]
    \left[\left(\frac{T}{T_0}\right)^{2}
    + \sum_{X}\left(\frac{\mu_X}{\mu_{X,0}}\right)^{2}\right]^{2},
\end{equation}
where $T_c = 220$~MeV, $T_s = 120$~MeV, and
\begin{equation}
\label{eq:tc-params}
    A_0 \equiv \frac{P_{T,0}}{T_\mathrm{scale}^4}, \quad
    T_0 \equiv 1~\mathrm{fm}^{-1}, \quad
    \mu_{X,0} \equiv \frac{A_0^{1/4}\,T_0\,\mu_{X,\max}}
    {\sqrt{\sqrt{P_{X,\max}} - \sqrt{P_{T,0}}}},
\end{equation}
with $T_\mathrm{scale} = 1.1\,T_\mathrm{FO}$ and
\begin{align}
    P_{T,0}     &\equiv P_\mathrm{table}(T_\mathrm{scale}, \vec{0}), \nonumber\\
    P_{B,\max}  &\equiv P_\mathrm{table}(T_\mathrm{scale}, \mu_{B,\max}, 0, 0), \nonumber\\
    P_{S,\max}  &\equiv P_\mathrm{table}(T_\mathrm{scale}, 0, \mu_{S,\max}, 0), \\
    P_{Q,\max}  &\equiv P_\mathrm{table}(T_\mathrm{scale}, 0, 0, \mu_{Q,\max}). \nonumber
\end{align}
If no solution is found, it then goes to the conformal
\begin{equation}
\label{eq:eos-conformal}
    P_\mathrm{c} = A_0 T_0^4
    \left[\left(\frac{T}{T_0}\right)^{2}
    + \sum_{X}\left(\frac{\mu_X}{\mu_{X,0}}\right)^{2}\right]^{2},
\end{equation}
where the parameters are again given by \cref{eq:tc-params}. Finally, if the
conformal does not present a solution, it moves to the conformal-diagonal
\begin{equation}
    P_\mathrm{cd} = A_0 T_0^4
    \left[\left(\frac{T}{T_0}\right)^{4}
    + \sum_{X}\left(\frac{\mu_X}{\mu_{X,0}}\right)^{4}\right],
\end{equation}
where $A_0$ and $T_0$ are as above and
$\mu_{X,0} \equiv T_0\,\mu_{X,\max}\left[A_0/(P_{X,\max}-P_{T,0})\right]^{1/4}$,
and it is guaranteed to have a solution if
\begin{equation}
    \varepsilon \geq \varepsilon_{\min}(n_X) \equiv
    \frac{3}{4\cdot 2^{2/3}\left(A_0T_0^4\right)^{1/3}}
    \sum_{X}\left(\mu_{X,0}\,|n_X|\right)^{4/3}.
\end{equation}
In addition, the conformal and conformal-diagonal EoS listed above have $\varepsilon =3P$ by construction, while the tanh-conformal does not, due to the temperature scales in the $\tanh$ factor.

Currently, three main EoS are used in \ccake{} 2.0 runs. The default one is the
4D-Taylor ~\cite{Plumberg:2024leb} coming from the lattice expanded in Taylor series, which has all three $BSQ$
charges, but it is only reliable in the $\mu/T \leq 2.5$ region. The 4D-Taylor has a table range of
$T \in [0, 600]~\mathrm{MeV}$ and $\mu_X \in [-450, 450]~\mathrm{MeV}$ for
$X = B, S, Q$. There is also the 4D-TExS EoS\cite{Kahangirwe:2024cny}, which is lattice-based using the $T'$ expansion scheme and has a larger range in chemical potential, valid $\mu/T \leq 3.5$ and with a table range of
$T \in [0, 800]~\mathrm{MeV}$ and $\mu_X \in [-800, 800]~\mathrm{MeV}$ for
$X = B, S, Q$. Moreover, we also have the merged QvdW + EMD Holography described in \cref{subsec:holography}, which is $2D$ and includes a critical point\footnote{It is also possible to use the Holography variants, with the critical point in different positions.}, and has no $\mu/T$ limitation with an extended table range of $T \in [0, 600]~\mathrm{MeV}$ and $\mu_B \in [-1000, 1000]~\mathrm{MeV}$. 
 
Since \ccake{} 2.0 evolves $s,n_X$, the system can enter the gap in $(s,n_B)$ caused by the first-order transition discontinuity (shown in \cref{fig:holography-phase-transition}) for the merged holography EoS. If one uses the root-finder algorithm naively, no solution would be found, and the system would move to backup. Thus, \ccake{} 2.0 identifies the first-order line and uses the metastable and unstable branches of the EoS to fill this region, which needs to be provided as a separate table. In the Online inverter, this is done by finding the nearest points in the provided gap table and interpolating, while for the offline inverter this region has additional challenges which are addressed in \cite{Jahan:2026hvs}.

\subsection{Jet energy loss}\label{subsec:jet-energy-loss}

\ccake{} 2.0 has the BBMG \cite{Betz:2014cza,Noronha-Hostler:2016eow} jet-energy loss model built in. This is a parametric model where the jet is assumed to be a parton moving at light speed in a straight-line trajectory, with energy loss in hyperbolic coordinates given by
\begin{equation}
\label{eq:bbmg}
    \frac{\diff E}{\diff L} = 
    \frac{\diff P}{\diff \tau} = -\kappa\,
P^a(\tau) \,\tau^z\, T^c \,\zeta_q\, \Gamma_\mathrm{flow},
\end{equation}
where $\kappa$ is the jet-medium coupling constant. The term $P^a$ controls the jet energy-loss momentum dependence by the exponent $a$ and $\tau^z$ the path length dependence, and both can be chosen freely. The temperature parameter is constrained by dimensional analysis as $c=2+z-a$, and the temperature of the medium must be calculated exactly at the jet position.  Since the partons have small mass, $E \simeq P$.

The term $\zeta_q$ can be included to add fluctuations in the energy loss and $\Gamma_{\mathrm{flow}}$ is the correction due to the background flow velocity given by 
\begin{equation}
        \Gamma_{\mathrm{flow}} = \frac{P^\mu u_\mu}{P^0},
    \label{eq:flow-factor}
\end{equation}
where $u_\mu$ is the fluid four-velocity exactly at the jet position. Both $u_\mu$ and $T$ are obtained by using the SPH sum defined in \cref{eq:rel-sph-sum} at the jet position.

Given the initial jet momentum and position, which can be sampled by Pythia (\cref{sec:jet-initialization}), the energy lost each time step follows from \cref{eq:bbmg}, and thus it can be used directly as a source term as defined in \cref{eq:source-term} and \cref{eq:jet-p}. The jet energy budget is tracked, and it stops once it has lost all of its energy or reaches a decoupling temperature (chosen as $150$~MeV), whichever happens first. Furthermore, any jet model can be coupled to \ccake{} 2.0 as long as it provides the energy loss and the jet trajectory, which will then follow the same procedure.

One of the main advantages of the BBMG model is that it can be executed simultaneously with hydrodynamics. Therefore, it is possible to perform simulations where the jet affects the medium and the medium affects the jet in real time, while most of the other models require executing hydrodynamics twice \footnote{In these models, one runs hydrodynamics first to get the thermodynamics evolution, then the jet evolution is performed, and then hydrodynamics is re-run adding the jet energy loss as a source term.}.  Moreover, the BBMG model allows us to explore different kinds of physical models by varying the parameters, and see their effects on observables.

\subsection{Switching surface}\label{subsec:switching-surface}

The constant $\varepsilon = \varepsilon_{\mathrm{switch}}$ switching surface is determined by
\begin{equation}
\label{eq:switching-surface}
    \varepsilon_{\mathrm{switch}} =  \varepsilon \left( x = (x^0,x^1,x^2,x^3)\right),
\end{equation}
and it is determined in the code by tracking the SPH particles' energy. If the SPH particle energy drops \footnote{Particles that start below the switching energy do not contribute to the switching surface, but are needed for numerical stability.} below $\varepsilon_{\mathrm{switch}}$, it is considered switched and contributes to the switching surface. Since this happens between timesteps, the switching energy of the SPH particle will be chosen as the one closest to $\varepsilon_{\mathrm{switch}}$. In addition, the SPH particle can also be frozen if there are no neighbors.

\begin{figure}[!h]
    \centering
    \includegraphics[width=0.65\linewidth]{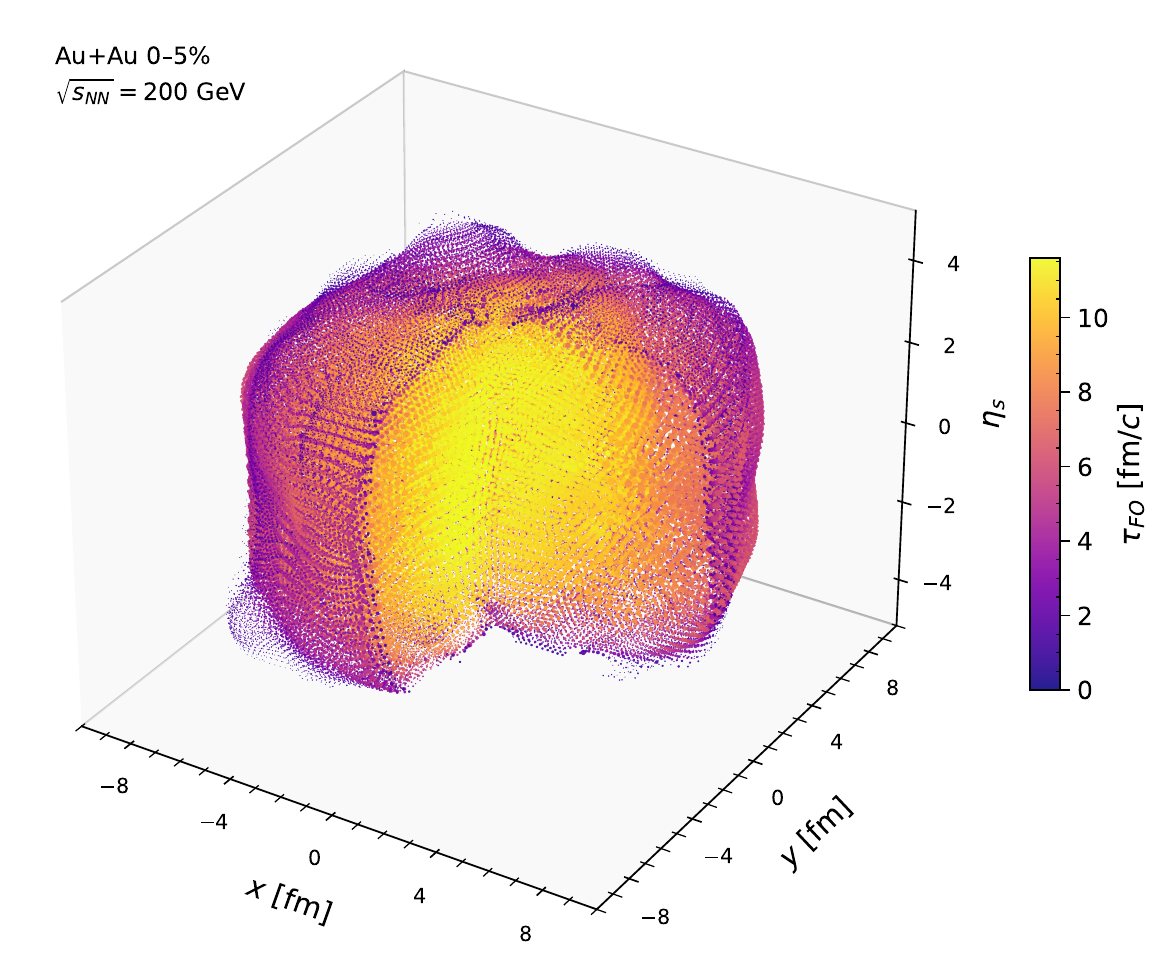}
    \captionsetup{font=footnotesize}
    \caption[Switching surface]{ Projection of \ccake{} 2.0 $3+1$D switching surface using a smeared \ampt{} initial condition and Holography + QvdW HRG EoS. The switching time is represented by the color; the dot size is related to its $|\diff\sigma_\mu|_k $. A cut was made to show the internal points. }
    \label{fig:ccake-switching-surface}
\end{figure}

Each frozen SPH particle will be a point in the surface, with normal volume $\diff \sigma_\mu$. To calculate this, one starts by writing  
\begin{equation}
    \diff \sigma_\mu = |\diff \sigma_\mu| n_\mu,
\end{equation}
where $n_\mu$ is the normal vector to the surface.
Since the surface is given by \cref{eq:switching-surface}, the orthogonal vectors can be calculated by the gradient of this surface. Then, normalizing
\begin{equation}
\label{eq:fonormal}
    n_\mu = \frac{N_\mu}{\sqrt{|N_\mu N^\mu|}}=- \frac{\partial_\mu \varepsilon (x)}{ \sqrt{|\partial_\nu \varepsilon (x) \partial^\nu \varepsilon (x)|}},
\end{equation}
where the $-$ sign is chosen so that the vectors always point ``outwards'', and the derivatives are calculated using the SPH method.
And then, the norm $|\diff\sigma_\mu|$, for SPH particle $k$, is \cite{andraderone2011}:
\begin{equation}
    |\diff\sigma_\mu|_k =  \frac{m_k}{\sigma_k |u^\mu_k (n_{\mu})_k|}.
\end{equation}
With these two quantities, it is then possible to construct the switching surface element $d\sigma_\mu$, which is then used in the next stage of the simulation. An example surface is shown in \cref{fig:ccake-switching-surface}.

\section{Validation}\label{sec:validation}

\ccake{} 2.0 went through extensive validation to check its physics implementation and numerical accuracy, as well as to determine the optimal numerical parameters for the simulations. In addition, possible sources of errors were investigated. Here the tests that we performed are presented.

\subsection{Analytical solution comparisons}\label{subsec:analytical-solution-comparisons}

A reliable way of checking the code validity is to compare the simulated results to well-known analytical models. Here we show the comparison with different models to test different pieces of the code, with the different numerical configurations summarized in \cref{tab:analytic-checks}.

In all of the comparisons, the equation of state used is the conformal defined in \cref{eq:eos-conformal} taking $T_0 = \mu_{X,0} = 1$ and $A_0 = 4.633$. One can also disable the charge if not needed by taking $\mu_X \to 0$ in the EoS. In addition, all of the initial conditions are the respective analytical solutions calculated at the initial time.

\begin{table}[h!]
\centering
\small
\captionsetup{font=footnotesize}
\caption[Parameters for the comparison with analytical models]{Numerical parameters for the comparison with analytical models. All simulations use the cubic spline kernel.}
\label{tab:analytic-checks}
\begin{tabular*}{\textwidth}{@{\extracolsep{\fill}}lccc@{}}
\toprule
 & Bjorken & Landau--Khalatnikov & BSQ viscous Gubser \\
\midrule
Coordinates                       & Milne, 1+1D          & Cartesian, 1+1D                & Milne, 2+1D \\
Shear viscosity                   & ideal                & ideal                          & $\eta/s=0.2$ \\
Conserved charges                 & none                 & none                           & $B$ \\
Peak $\varepsilon_0$ [GeV/fm$^3$] & 10                   & 10                             & 7.64 \\
Particle spacing                  & $\Delta\eta_s=0.005$ & $\Delta z=1.0\times10^{-4}$~fm & $\Delta x=\Delta y=0.05$~fm \\
SPH particles                     & 1\,601               & 20\,010                        & 40\,401 \\
Smoothing length $h$              & 0.1                  & 0.028~fm                       & 0.1~fm \\
Time step                         & 0.001~fm             & 0.01~fm                        & 0.001~fm \\
Initial time                       & 1~fm             & 0~fm                        & 1~fm \\
\bottomrule
\end{tabular*}
\end{table}

\subsubsection{Bjorken}\label{subsubsec:bjorken}

The first numerical check is the comparison to the Bjorken model \cite{Bjorken:1982qr}, which is the simplest model possible for the longitudinal expansion in hyperbolic coordinates. The Bjorken solution is to take $u^\mu = (1,0,0,0)$ and $\theta = 1/\tau$ in the equations of motion (\cref{eq:eq-motion1}), which yields for the energy density of a conformal fluid
\begin{equation}
    \varepsilon (\tau) = \varepsilon_0 \left(\frac{\tau_0}{\tau}\right)^{4/3},
\end{equation}
assuming an infinite fluid in $\eta_s$, and thus boost invariant.

\begin{figure}[!ht]
    \centering
    \includegraphics[width=\linewidth]{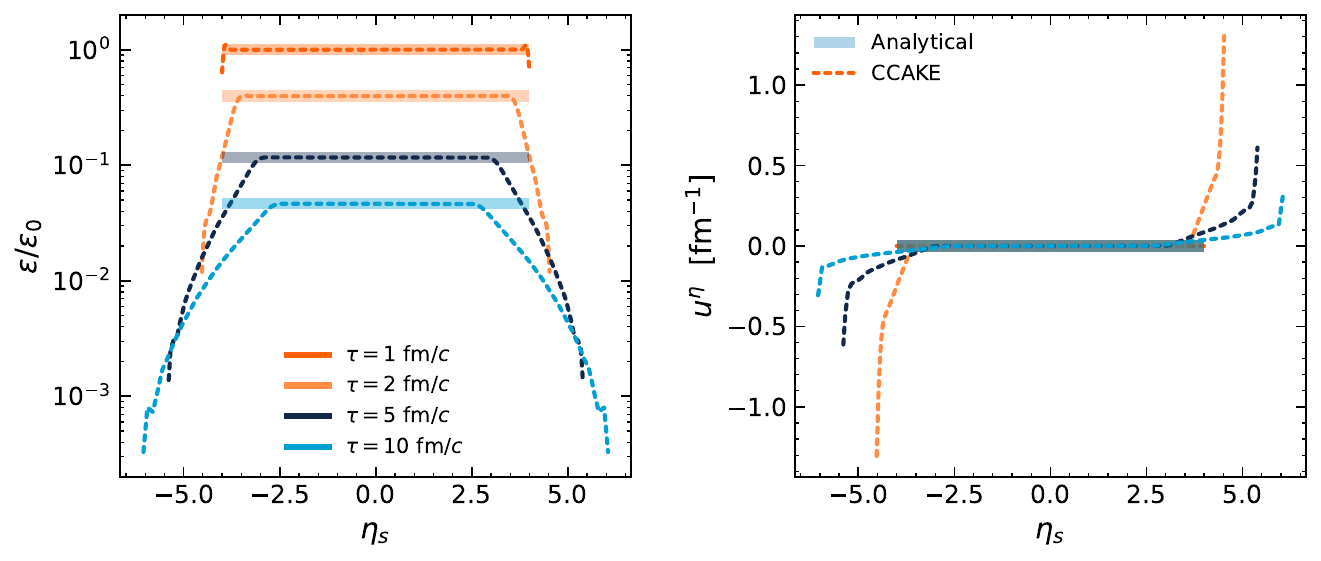}
    \captionsetup{font=footnotesize}
    \caption[Bjorken solution]{Comparison between the Bjorken model analytical results and the \ccake{} 2.0 simulation. }
    \label{fig:bjorkensol}
\end{figure}

The comparison can be found in figure ~\cref{fig:bjorkensol}, where it is possible to see the agreement between the \ccake{} 2.0 simulated results and the analytical solution for both $\varepsilon$ and $u^\eta$. At the edges, the code does not match the solution, but this is expected, since the fluid in the simulation is not infinite.

\subsubsection{Landau--Khalatnikov}\label{subsubsec:landau-khalatnikov}

The Landau--Khalatnikov solution \cite{Landau:1953wku,Belenkij:1955pgn,khalatnikov1954} is used to test the ideal longitudinal expansion in Cartesian coordinates. The solution consists initially of the relativistic Riemann Simple Wave, a rarefaction wave that propagates with a speed of $c_s$. Once the simple wave reaches the center of the fluid, the solution is matched to the Landau--Khalatnikov solution  \cite{Wong:2014sda}.

For a fluid starting with homogeneous energy density in a $2l$ size box, we define \begin{equation}
\label{eq:psi2}
    \psi =\ln{\left[\left(\frac{\varepsilon}{\varepsilon_0}\right)^{\frac{c_s^2}{1+c_s^2}}\right]},
\end{equation} and assuming $\varepsilon c_s^2 = P$ we can write the relativistic simple wave solution as
\begin{align}
\label{eq:simplewave-xt}
    \frac{x}{t} &= \frac{\tanh(-\psi / c_s) - c_s}{1 - \tanh(-\psi / c_s) c_s}, \\
\label{eq:simplewave-v}
     v &= \tanh{\left(-\frac{\psi}{c_s}\right)},
\end{align}
where $x = z-l$.

Then for each point $z$, for a given time $t$, we invert the equation to find $\varepsilon(z,t)$ and use it to calculate the velocity $v(z,t)$. This is valid for all the fluid until the wave reaches the center of the fluid at $t_l = l/c_s$. After this, the Landau--Khalatnikov solution is given by
\begin{equation}
\label{eq:landaukhalatnikov}
    \begin{cases}
        x = e^{-\psi}\left(\frac{\partial \chi}{\partial \psi} \sinh{y}-\frac{\partial \chi}{\partial y}\cosh{y}\right)\\
    t = e^{-\psi}\left(\frac{\partial \chi}{\partial \psi} \cosh{y}-\frac{\partial \chi}{\partial y}\sinh{y}\right)
    \end{cases},
\end{equation}    
where $y=\operatorname{arctanh} v$ and 
\begin{equation}
    \label{eq:chi}
    \chi(\psi,y) = -l\sqrt{3}e^\psi \int_{y/\sqrt{3}}^{-\psi} e^{2\psi'}I_0\left[\sqrt{\psi'^2-\frac{y^2}{3}}\right]d\psi',
\end{equation}
with $I_0$ being the modified Bessel function of the first kind. This expression is valid for $c_s^2 = 1/3$, which is the case of the conformal EoS used here (see \cite{Wong:2014sda} for general $c_s$). Then, this system is solved numerically following the method described in \cite{Wong:2014sda}. 

The Landau--Khalatnikov solution is only applicable for the central portions of the fluid, and the simple wave solution must be applied at the edges. Thus, the full solution is obtained by combining them.
For $t \leq l/c_s$, the solution \labelcref{eq:simplewave-xt,eq:simplewave-v} describes the whole fluid evolution; for $t > l/c_s$, we use \labelcref{eq:landaukhalatnikov} where $y < -\psi/c_s$ , and the simple wave \labelcref{eq:simplewave-xt,eq:simplewave-v} where $y \geq -\psi/c_s $.

\begin{figure}[!ht]
    \centering
    \includegraphics[width=\linewidth]{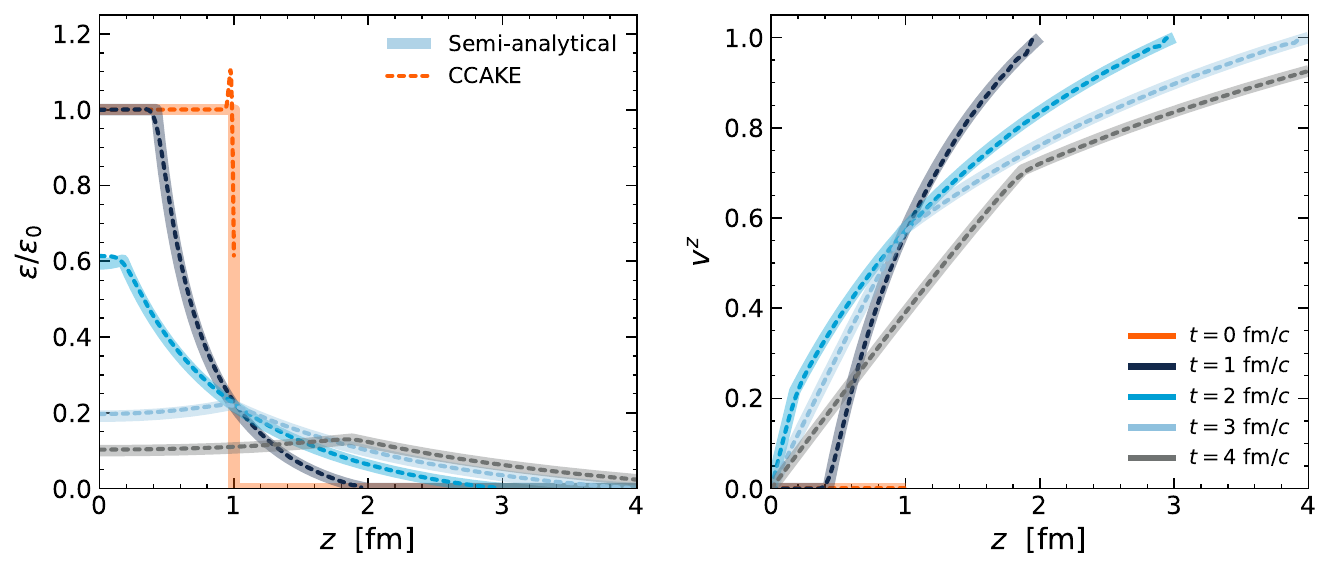}
    \captionsetup{font=footnotesize}
    \caption[Landau–Khalatnikov solution]{Comparison between the Landau–Khalatnikov solution model analytical results and the \ccake{} 2.0 simulation. }
    \label{fig:landau}
\end{figure}

The comparison between \ccake{} 2.0 and analytical solution can be found in \cref{fig:landau}. It is possible to observe that the numerical result has excellent agreement with the Landau--Khalatnikov solution, but it has some difficulty reproducing the matching region where there is a peak. There is also a mismatch in the initial time step, since the analytical profile is a sharp step at the slab edge, which SPH necessarily smooths over a distance of order $h$.

\subsubsection{Viscous charged Gubser}\label{subsubsec:viscous-charged-gubser}

The Gubser solution \cite{Gubser:2010ze} is commonly used as a benchmark for the fluid $2D+1$ transverse expansion. This model was recently generalized for both shear viscosity and finite chemical potentials \cite{Ingles:2025yrv}, and thus can be used to test the $2D+1$ transverse expansion in the presence of charges and shear viscosity. 

The Gubser solution is defined in de Sitter coordinates $(\rho,\theta)$ which  is defined as (mostly-plus convention), $d\hat s^2 = \diff s^2/\tau^2 = -d\rho^2 + \cosh^2\rho\left(\diff \theta^2 + \sin^2\theta\, \diff \phi^2\right) + \diff \eta_s^2$, with
\begin{equation}
    \sinh\rho = -\frac{1-q^2\tau^2+q^2r^2}{2q\tau}, \qquad
    \tan\theta = \frac{2qr}{1+q^2\tau^2-q^2r^2},
\end{equation}
and any hatted quantities relate to the Milne ones by $Q = \hat Q/\tau^{d_Q}$, with $d_Q$ the mass dimension of $Q$. In these coordinates, the equations of motion are \cite{Gubser:2010ui,Ingles:2025yrv,Marrochio:2013wla}
\begin{subequations}
\label{eq:eos2-evol}
\begin{align}
    \frac{1}{\hat T}\frac{\diff \hat T}{\diff \rho} &= \left[\frac{1}{3}\left(\hat{\bar\pi} - 2\right) + \hat{\bar\pi}\sum_X\left(\frac{\hat\mu_X}{\hat T}\right)^2\right]\tanh\rho, \label{eq:eos2-evol-t}\\
    \frac{1}{\hat\mu_X}\frac{\diff \hat\mu_X}{\diff \rho} &= -\frac{2}{3}\left(1 + \hat{\bar\pi}\right)\tanh\rho, \label{eq:eos2-evol-mu}\\
    \frac{\diff \hat{\bar\pi}}{\diff \rho} &= \frac{4}{3c_\pi}\tanh\rho - \frac{\hat{\bar\pi}}{\hat\tau_\pi} - \frac{4}{3}\hat{\bar\pi}^2\tanh\rho, \label{eq:eos2-evol-pi}
\end{align}
\end{subequations}
where $\hat\pi \equiv \hat\pi^{\eta_s}{}_{\eta_s}$, $\hat{\bar\pi} \equiv \hat\pi/(\hat\varepsilon + \hat P)$, and $\hat\tau_\pi = \tau_\pi/\tau = c_\pi(\eta/s)\big/\big[\hat T\big(1+\sum_X(\hat\mu_X/\hat T)^2\big)\big]$. The non-zero second-order coefficients are
\begin{equation}
    \tau_\pi = c_\pi\frac{\eta}{\varepsilon+P}, \qquad \delta_{\pi\pi} = \frac{4}{3}\tau_\pi.
\end{equation}
In Milne coordinates, the Gubser flow velocity is $u^\tau = \cosh\kappa$, $u^r = \sinh\kappa$, with
\begin{equation}
    \tanh\kappa = \frac{2q^2\tau r}{1+q^2\tau^2+q^2r^2},
\end{equation}
where $q$ is a scale parameter usually taken as $1~\mathrm{fm}^{-1}$.

For the final profiles, the equations are solved by numerical integration and converted to hyperbolic coordinates. The details of the solution derivation and conversion can be found in \cite{Ingles:2025yrv}.

\begin{figure}[!ht]
    \centering
    \includegraphics[width=\linewidth]{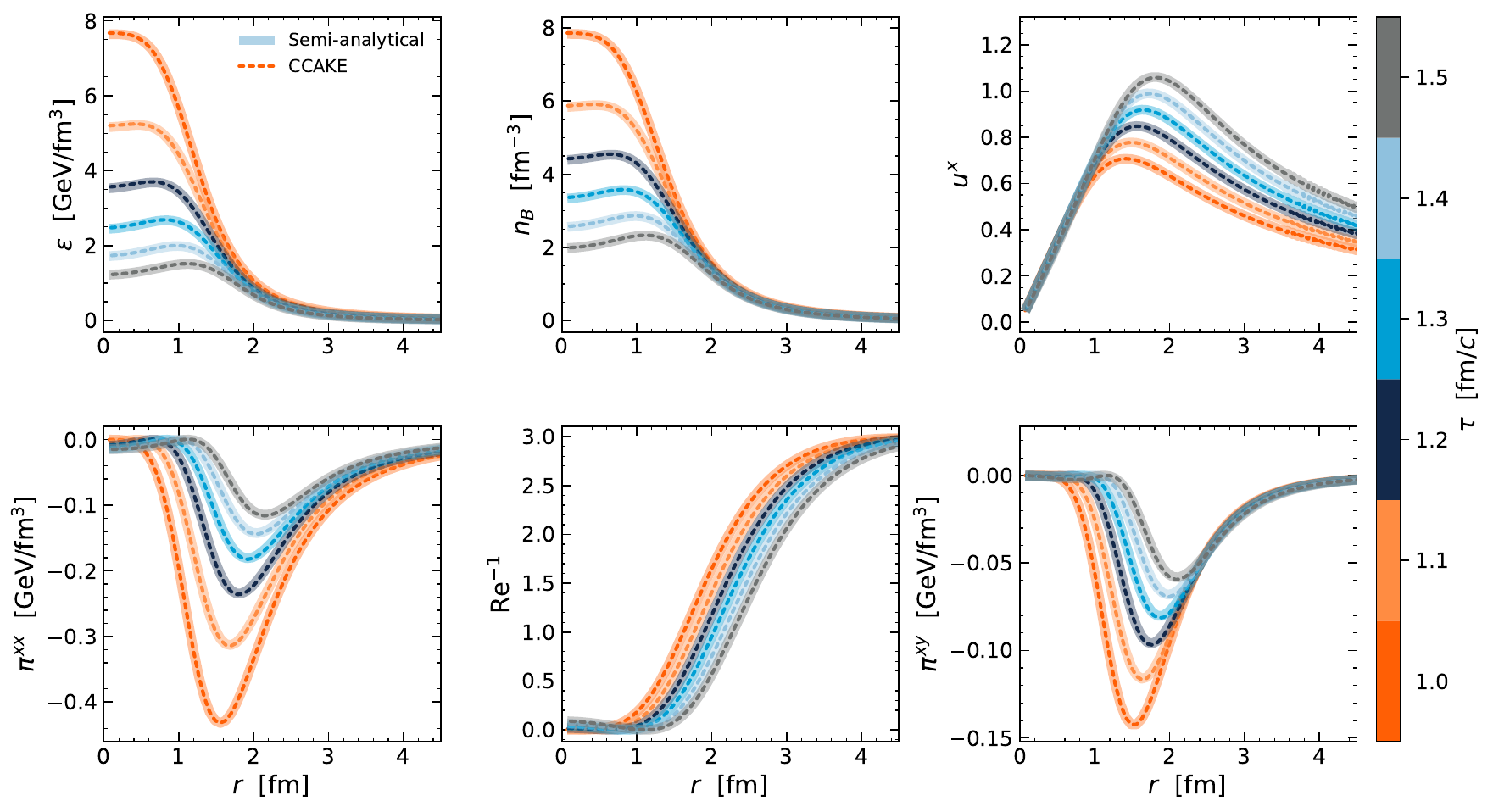}
    \captionsetup{font=footnotesize}
    \caption[Viscous charged Gubser solution]{Comparison between the Viscous charged Gubser solution model analytical results and the \ccake{} 2.0 simulation. }
    \label{fig:gubser-profiles}
\end{figure}

The comparison between \ccake{} 2.0 and the Gubser model can be found in \cref{fig:gubser-profiles}, and was done taking $c_\pi = 5$ and $\eta/s = 0.2$ and $q=1~\mathrm{fm}^{-1}$. The results show an excellent agreement between the \ccake{} 2.0 model and the (semi) analytical solution, with small deviations appearing for the shear stress at later times. The simulation is run until switching.

Furthermore, the Gubser model also produces a non-trivial switching surface. In \cref{fig:gubser-surface} we show the comparison between the switching surface and normal vectors calculated with \ccake{} 2.0 and the ones obtained semi-analytically. It is possible to see a perfect match in the shape, while the normal vectors have small deviations near $r \simeq 1.7$. These deviations happen because the denominator in \cref{eq:fonormal} becomes small, amplifying any numerical deviations.  
\clearpage
\noindent
\begin{minipage}{\linewidth}
    \centering
    \includegraphics[width=0.6\linewidth]{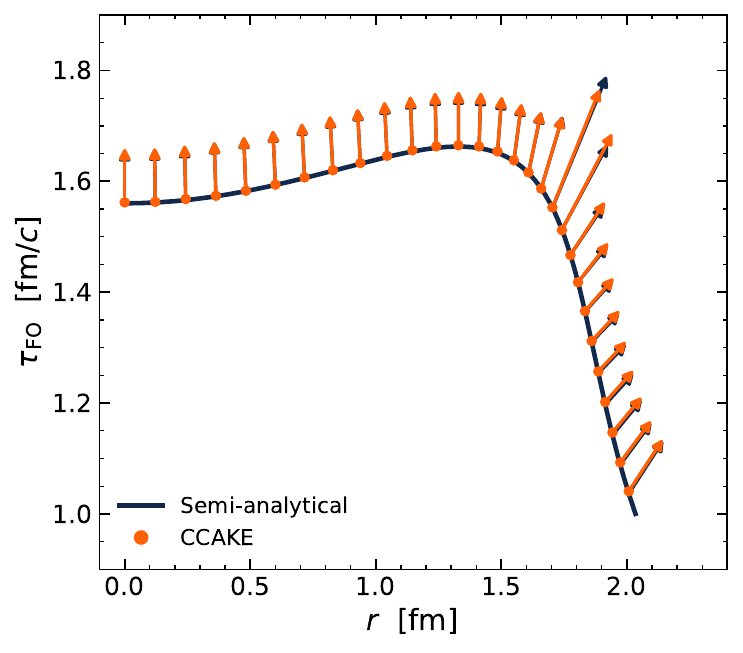}
    \captionsetup{font=footnotesize}
    \captionof{figure}[Viscous charged Gubser switching surface]{Comparison between the viscous charged Gubser switching surface and normal vectors and the ones generated by \ccake{} 2.0 simulation.}
    \label{fig:gubser-surface}
\end{minipage}
\clearpage
\subsection{Convergence}\label{subsec:convergence}

The analytical checks, as indicated in \cref{tab:analytic-checks}, were performed using a high number of SPH particles and a smaller $h$, which guarantees the numerical accuracy. However, the execution time and memory usage scale with the number of particles and can become unfeasible since for real observables many simulations are needed. 

Thus, it is of our interest to determine the minimum number of SPH particles possible that ensures the convergence of the physical observable. The observables only depend on the switching surface, and are dominated by the high-energy regions where more particles are emitted. Therefore, it is expected that fewer SPH particles are needed when compared to the simulations used for analytical solutions, which need to describe the dilute region of the fluid. 

The convergence checks are obtained by running the simulation for a single event with the same physical parameters, but varying the number of SPH particles and the smoothing length. The number of SPH particles is changed by changing the initial condition grid spacing; thus, the results are shown for different transverse spacing $\Delta x_x$, which is always the same for $x$ and $y$ and the longitudinal spacing $\Delta x_\eta$. The simulation chain used is the full $3+1D$ \ampt{} + \ccake{} 2.0 + BQSSampler + \smsh{}, and the physical parameters can be found in \cref{tab:convergence}. For each plot, $10$k particlizations were made to reduce numerical noise from particle sampling. The full convergence discussion can be found in \cite{Pala:2025qoa}.

\begin{table*}[h!]
\centering
\captionsetup{font=footnotesize}
\caption[Parameters used in the grid-convergence simulations]{Parameters used in the grid-convergence simulations. The parametrizations from particlization and afterburner are discussed in \cref{ch:particlization-afterburner}.}
\label{tab:convergence}
\small
\begin{tabular*}{\textwidth}{@{}
  l@{\hspace{0.8em}}l
  @{\extracolsep{\fill}\hspace{2em}}
  l@{\extracolsep{0pt}\hspace{0.8em}}l
@{}}
\toprule
\multicolumn{2}{@{}l@{}}{\textit{Initial state (\ampt{} + smearing)}} &
\multicolumn{2}{@{}l@{}}{\textit{Hydrodynamics (\ccake{})}} \\
\cmidrule(r){1-2}\cmidrule(l){3-4}
Collision system         & Au+Au                & Equation of state & 4D-Taylor \\
$\sqrt{s_{NN}}$          & $200\ /\ 19.6$~GeV   & Charges $B,S,Q$   & off  \\
Normalization $K$        & $2.0$                & Shear $\eta/s$    & $0.08$ \\
$\sigma_r,\ \sigma_\eta$ & $1.4\ /\ 1.0$~fm     & Bulk $\zeta/s$    & \cref{eq:general_bulk} $A=1.676$, $p=2$ \\
$\tau_0$                 & $0.4\ /\ 1.3$~fm/$c$ & Baryon diffusion  & off \\
                         &                      & Time step         & $0.05$~fm/$c$ \\
\addlinespace
\multicolumn{4}{@{}l@{}}{\textit{Particlization (BQSSampler) + afterburner (\smsh{}})} \\
\cmidrule{1-4}
Switching energy density $\varepsilon_{\mathrm{switching}}$ & $0.266$~GeV/$\mathrm{fm}^3$ & $\delta f$ corrections & 14-moments (Grad) \\
Oversampling $N_s$                 & $10^4$    & Afterburner            & \smsh{} -- decays only \\
\bottomrule
\end{tabular*}
\end{table*}

All of the convergence plots have a bottom panel with the $\%$ error for the observable $\mathcal{O}$
\begin{equation}
    \Delta \left[\%\right] \equiv 100\times\frac{|\mathcal{O}_{\Delta x_i>\mathrm{cont}}(m)-\mathcal{O}_\mathrm{cont}(m)|}{\langle \mathcal{O}\rangle}
\end{equation}
where $m$ is whatever variable is along the $x$-axis, and we choose $\mathcal{O}_\mathrm{cont}$ to be the finest grid-size possible and normalize by the average $\langle \mathcal{O}\rangle =\sum_m \mathcal{O}(m)/N_m$.

\subsubsection{Higher-energies}\label{subsubsec:higher-energies}

In higher-energy events  more grid points will be above the threshold energy, which will then generate more SPH particles. Thus, we split the convergence for higher energies and lower energies. Here we analyze one $\sqrt{s_{NN}} = 200$~GeV event for a mid-central collision.

\begin{figure}[!h]
    \centering
    \includegraphics[width=\linewidth]{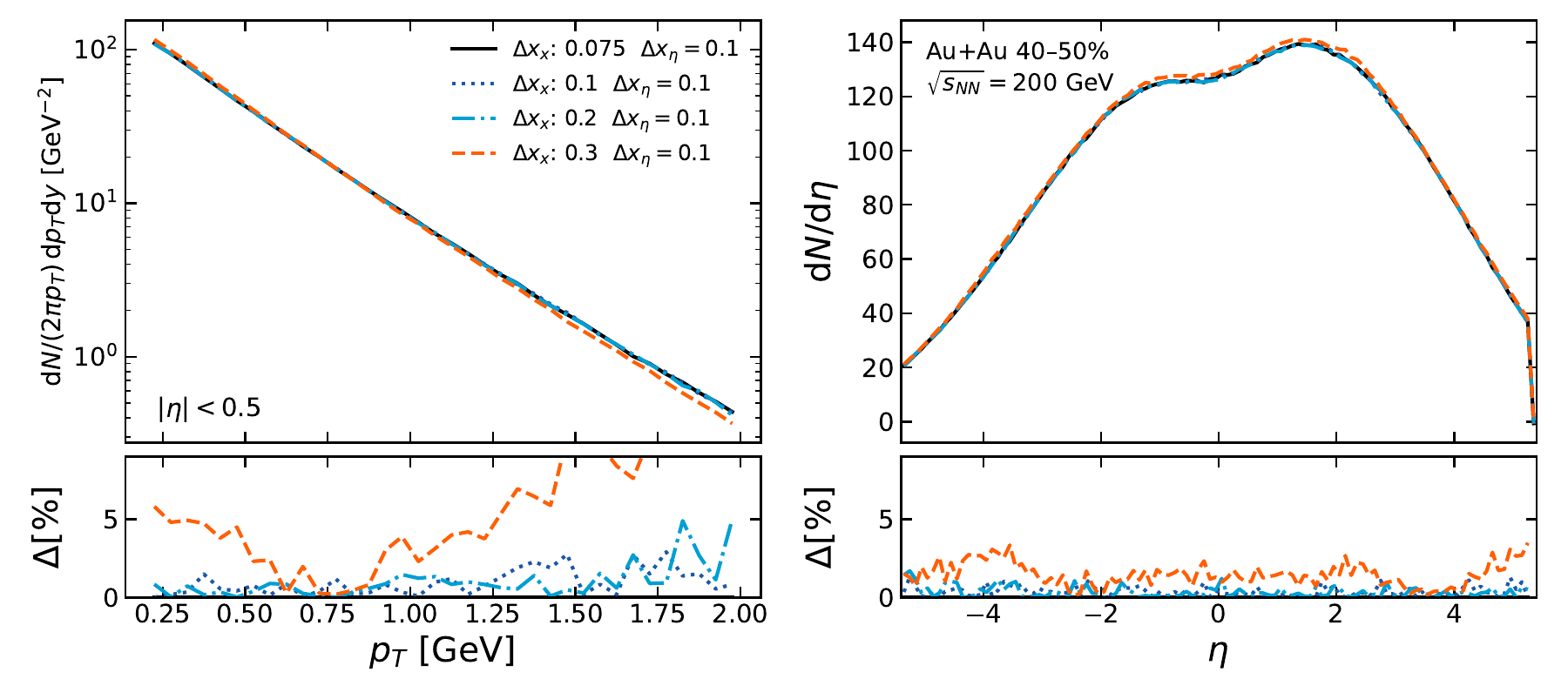}
    \captionsetup{font=footnotesize}
    \caption[$\Delta x_x$ convergence for  mid-rapidity $p_T$ spectra and the pseudo-rapidity distribution]{ Grid size convergence test for $\Delta x_{x} \;[\mathrm{fm}]$ while holding $\Delta x_{\eta}=0.1$  fixed. The mid-rapidity spectra in $p_T$ are shown on the left, and the pseudorapidity distribution is shown on the right.}
    \label{fig:conv200-dxx-spectra}
\end{figure}

We first check the effects of varying  $\Delta x_x$ in the mid-rapidity $p_T$ spectra and the pseudo-rapidity distribution (\cref{fig:conv200-dxx-spectra}), keeping $h=0.3$~fm constant. It is possible to observe that the differential spectra converge for $\Delta x_x \leq 0.2$~fm, while the $\Delta x_x = 0.3$~fm shows an overall $5\%$ deviation. The pseudo-rapidity distribution is mostly insensitive to this parameter and shows a $3\%$ error when using the largest grid.  

\begin{figure}[!h]
    \centering
    \includegraphics[width=0.6\linewidth]{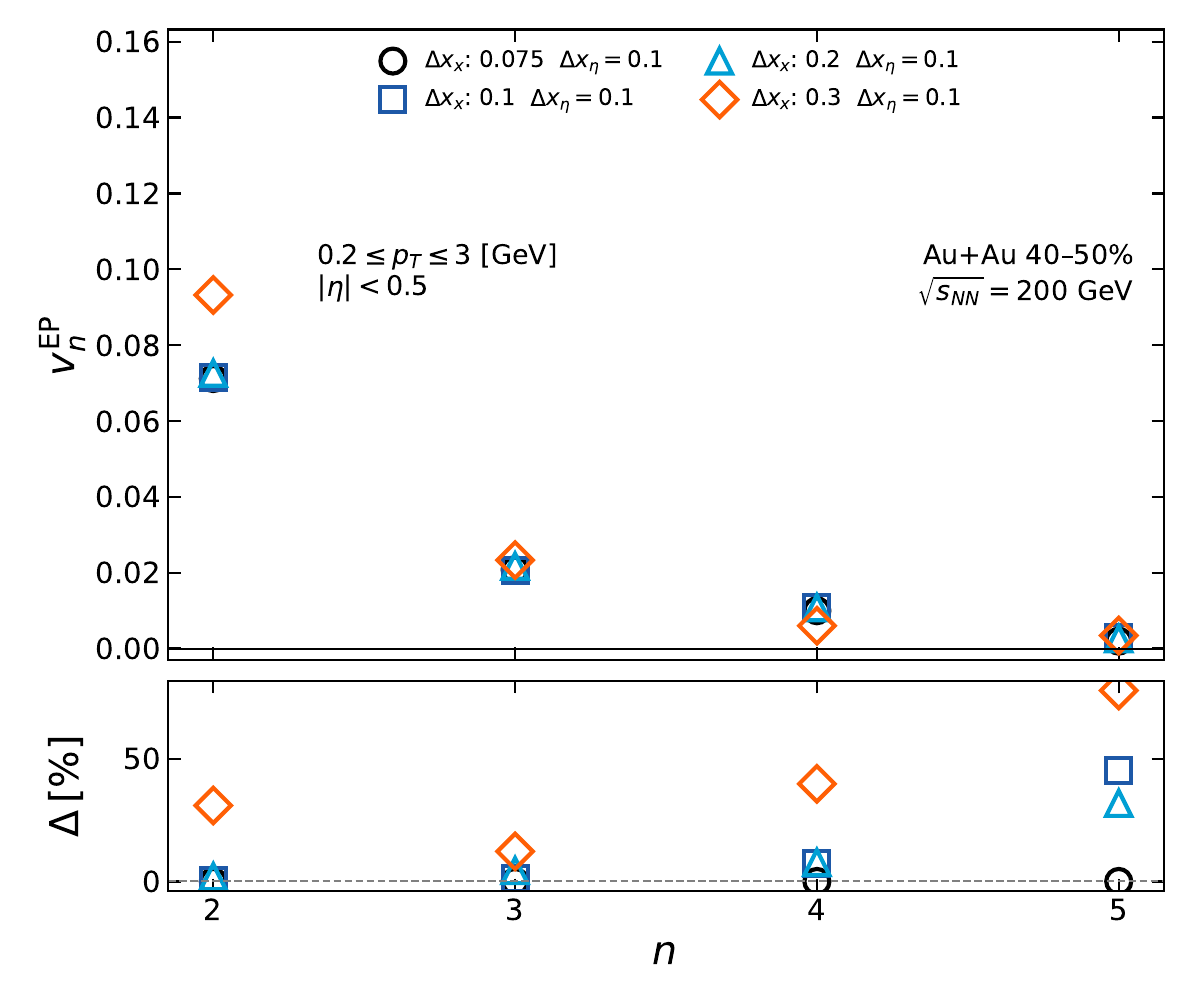}
    \captionsetup{font=footnotesize}
    \caption[$\Delta x_x$ convergence for  integrated flow]{ Grid size convergence test for $\Delta x_{x} \;[\mathrm{fm}]$ while holding $\Delta x_{\eta}=0.1$  fixed. The integrated flow harmonics are shown for $n=2$--$5$. }
    \label{fig:conv200-dxx-intvn}
\end{figure}

Next, we compare the integrated flow $v_2$ --- $v_5$ for the different spacings in \cref{fig:conv200-dxx-intvn}. The $\Delta x_x = 0.3$~fm shows a large ($\sim 30\%$) error even for $v_2$ and has an overall larger error. For $v_4$,  $\Delta x_x \geq 0.1$~fm starts to deviate, showing a $10\%$ difference. $v_5$ is too small and too sensitive to sampling statistics, and no information can be obtained. Therefore, the solution for $v_2$ and $v_3$ converges for $\Delta x_x = 0.2$~fm, but indicates that finer grids might be necessary for higher-order flow.

\begin{figure}[!h]
    \centering
    \includegraphics[width=0.95\linewidth]{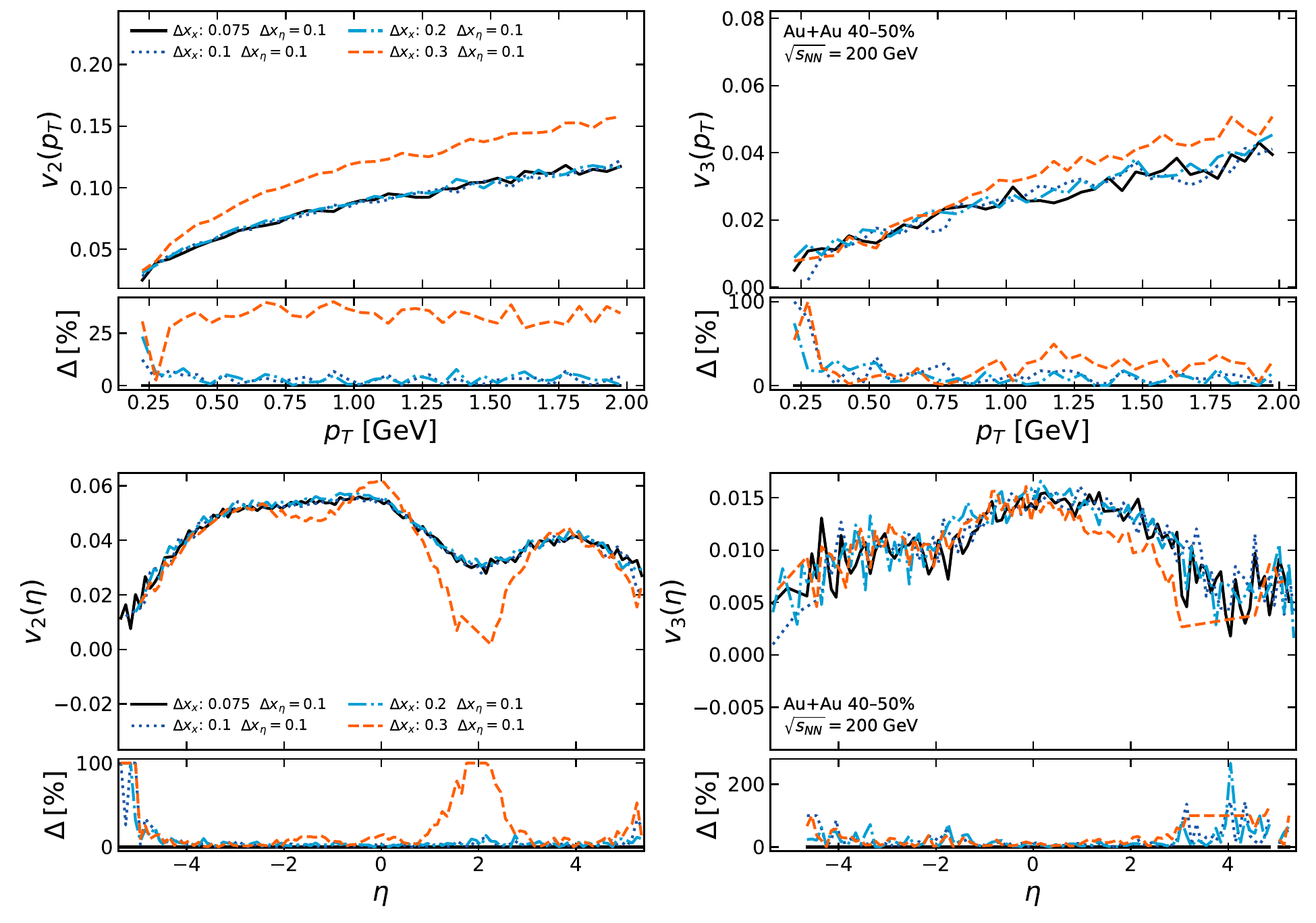}
    \captionsetup{font=footnotesize}
    \caption[$\Delta x_x$ convergence for  differential flow]{  Grid size convergence test for $\Delta x_{x} \;[\mathrm{fm}]$ while holding $\Delta x_{\eta}=0.1$  fixed. The differential flow harmonics in $p_T$ and $\eta$ are shown for $n=2$--$3$. }
    \label{fig:conv200-dxx-diffvn}
\end{figure}

We also check the differential flow  $v_n(p_T)$ and $v_n(\eta)$ in \cref{fig:conv200-dxx-diffvn} for $n=2,3$. For all the plots shown in the figure, it is clear that $\Delta x_x = 0.3$~fm shows large deviations, reaching $\sim 25\%$ for $v_2(p_T)$ and almost $100\%$ for $v_2(\eta)$ at $\eta = 2$. Moreover, the plots show that $\Delta x_x \leq 0.2$ is enough for convergence. 

\begin{figure}[!h]
    \centering
    \includegraphics[width=\linewidth]{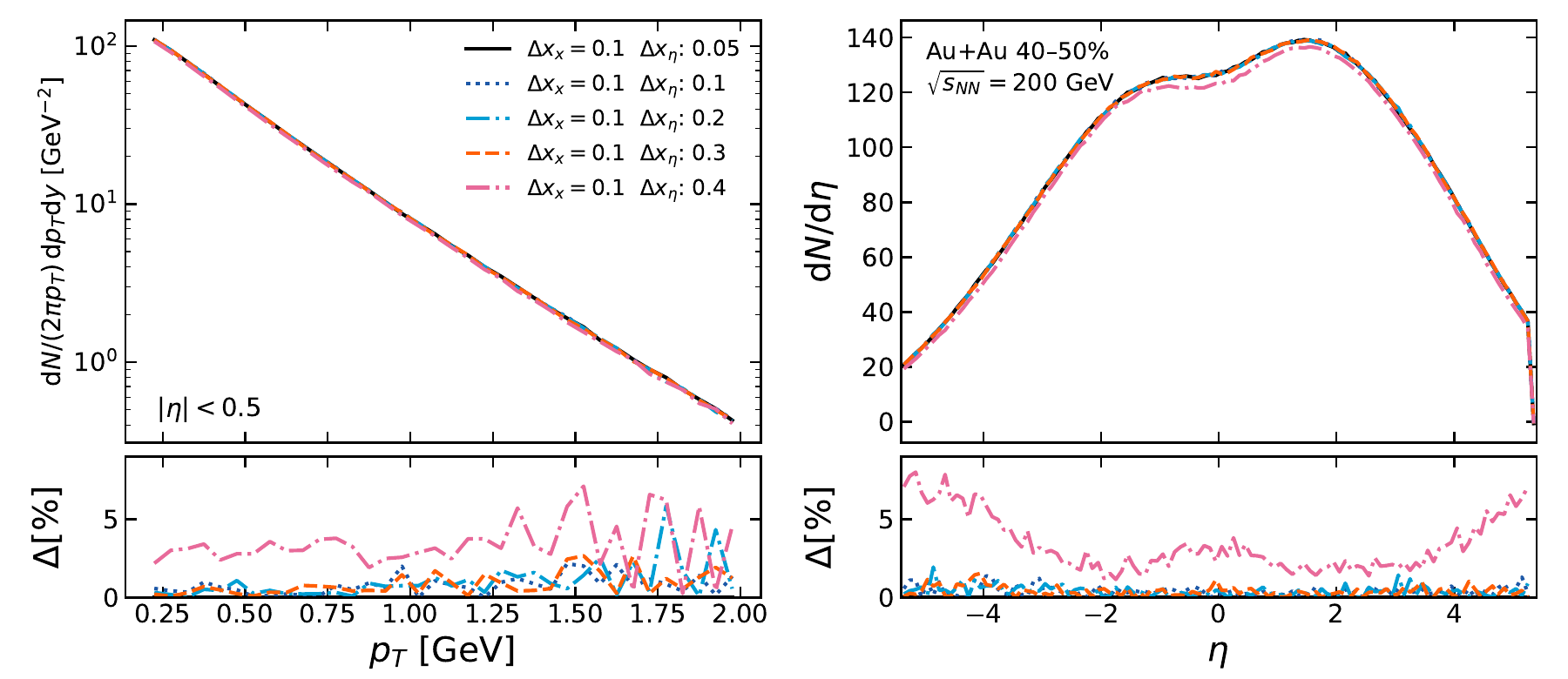}
    \captionsetup{font=footnotesize}
    \caption[$\Delta x_\eta$ convergence for mid-rapidity $p_T$ spectra and the pseudo-rapidity distribution]{Grid size convergence test for $\Delta x_{\eta}$ while holding $\Delta x_{x}=0.1$~fm fixed. The mid-rapidity $p_T$ spectra are shown on the left, and the pseudorapidity distribution is shown on the right.}
    \label{fig:conv200-dxeta-spectra}
\end{figure}

We repeat the same tests but vary $\Delta x_\eta$, keeping $h=0.3$~fm. In \cref{fig:conv200-dxeta-spectra} the comparison for mid-rapidity $p_T$ spectra and the pseudo-rapidity distribution is shown. There, it is possible to see that the spectra barely move, while the pseudo-rapidity distribution shows a $\sim 5\%$ error for the largest point $\Delta x_\eta = 0.4$. Both distributions converge if $\Delta x_\eta \leq 0.3$.

\begin{figure}[!h]
    \centering
    \includegraphics[width=\linewidth]{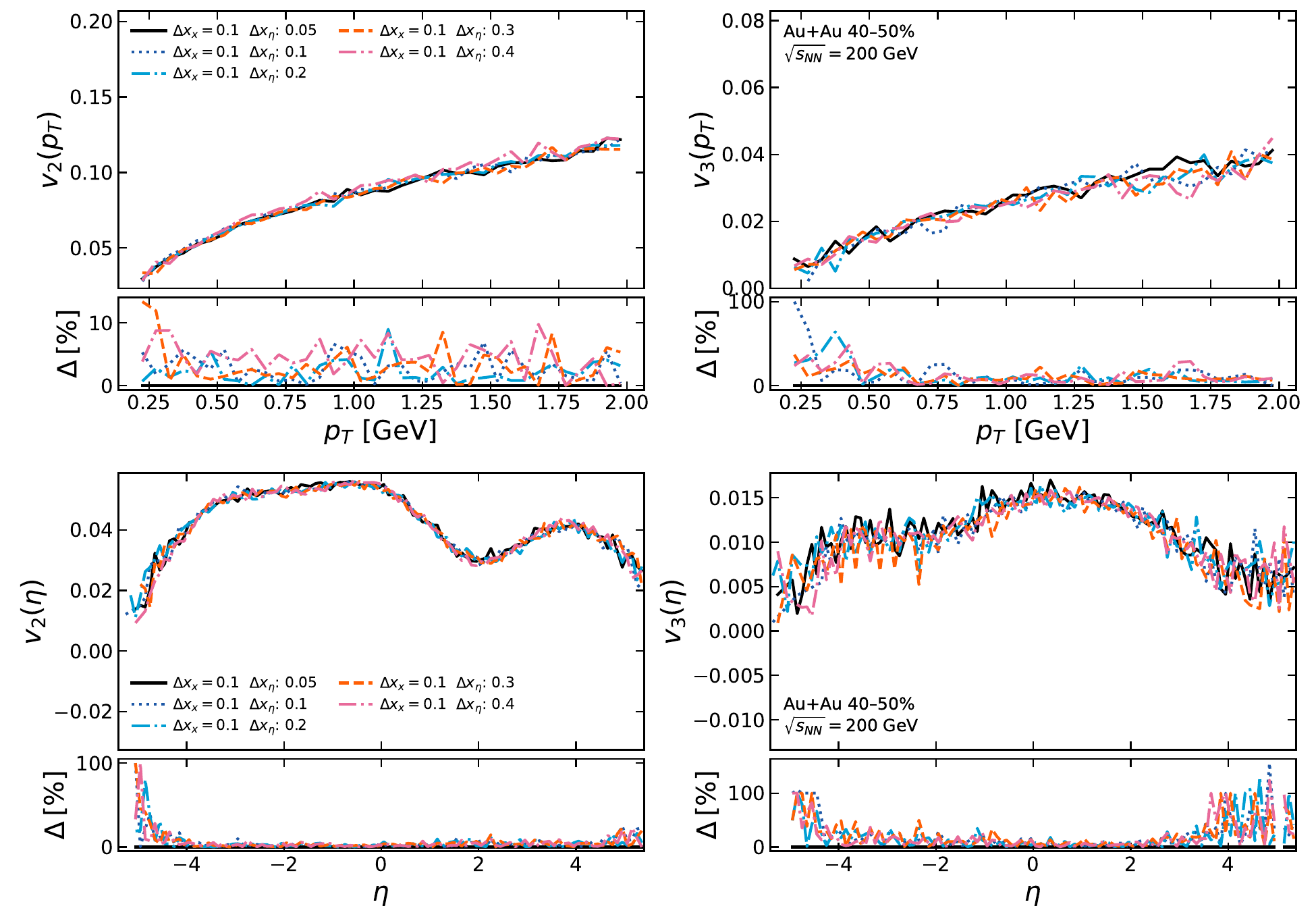}
    \captionsetup{font=footnotesize}
    \caption[$\Delta x_\eta$ convergence for differential flow]{Grid size convergence test for $\Delta x_{\eta}$ while holding $\Delta x_{x}=0.1$~fm fixed. The differential flow harmonics in $p_T$ (top) and $\eta$ (bottom) are shown for $n=2$--$3$.}
    \label{fig:conv200-dxeta-diffvn}
\end{figure}

\begin{figure}[!h]
    \centering
    \includegraphics[width=0.6\linewidth]{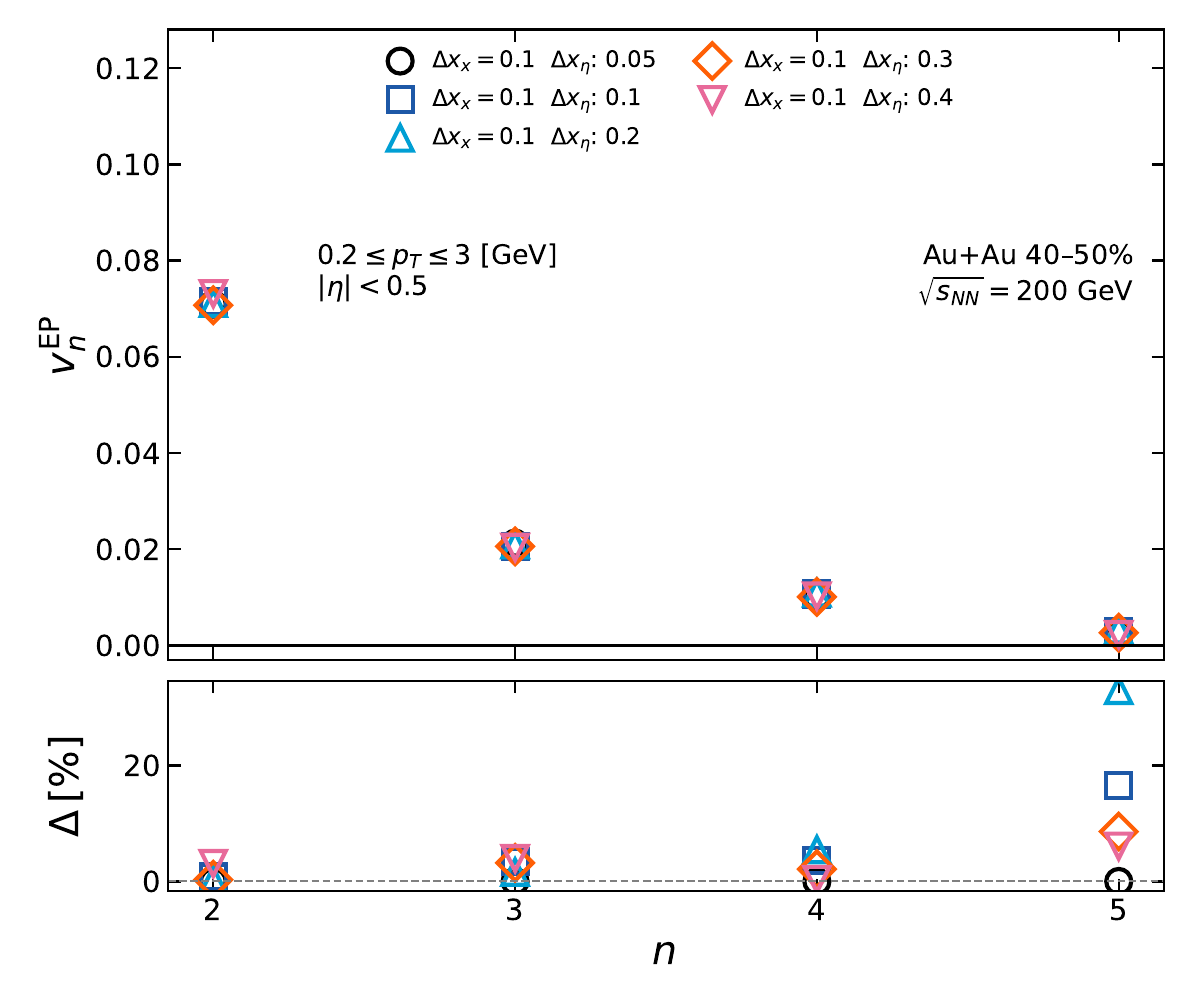}
    \captionsetup{font=footnotesize}
    \caption[$\Delta x_\eta$ convergence for integrated flow]{Grid size convergence test for $\Delta x_{\eta}$ while holding $\Delta x_{x}=0.1$~fm fixed. The integrated flow harmonics are shown for $n=2$--$5$.}
    \label{fig:conv200-dxeta-intvn}
\end{figure}

The integrated flow in \cref{fig:conv200-dxeta-intvn} shows almost no sensitivity to the longitudinal grid size, with the largest errors for $n<4$ being at most $5\%$. The larger harmonics show no clear ordering, indicating that the error is statistical. A similar conclusion can be made for the differential flow shown in $p_T$ and $\eta$ in \cref{fig:conv200-dxeta-diffvn}, where all the grid sizes are overlapping and bumpy due to statistical fluctuations.

Therefore, for the higher energies, convergence can be obtained with $\Delta x_x \leq 0.2$~fm and $\Delta x_\eta \leq 0.3$ for most of the observables. For higher-order harmonics, a finer grid of $\Delta x_x \leq 0.1$~fm and $\Delta x_\eta \leq 0.1$ is recommended. 

\subsubsection{Lower-energies}\label{subsubsec:lower-energies}

For the low-energy scenario, we choose an event with  $\sqrt{s_{NN}} = 19.6$~GeV and calculate the same observables as the 200~GeV scenario. Here we also vary the smoothing length to check its effects.  All of the different $h$ scenarios are executed with all the possible grid sizes, due to the relation between SPH particle number and smoothing length.

\begin{figure}[!ht]
    \centering
    \includegraphics[width=\linewidth]{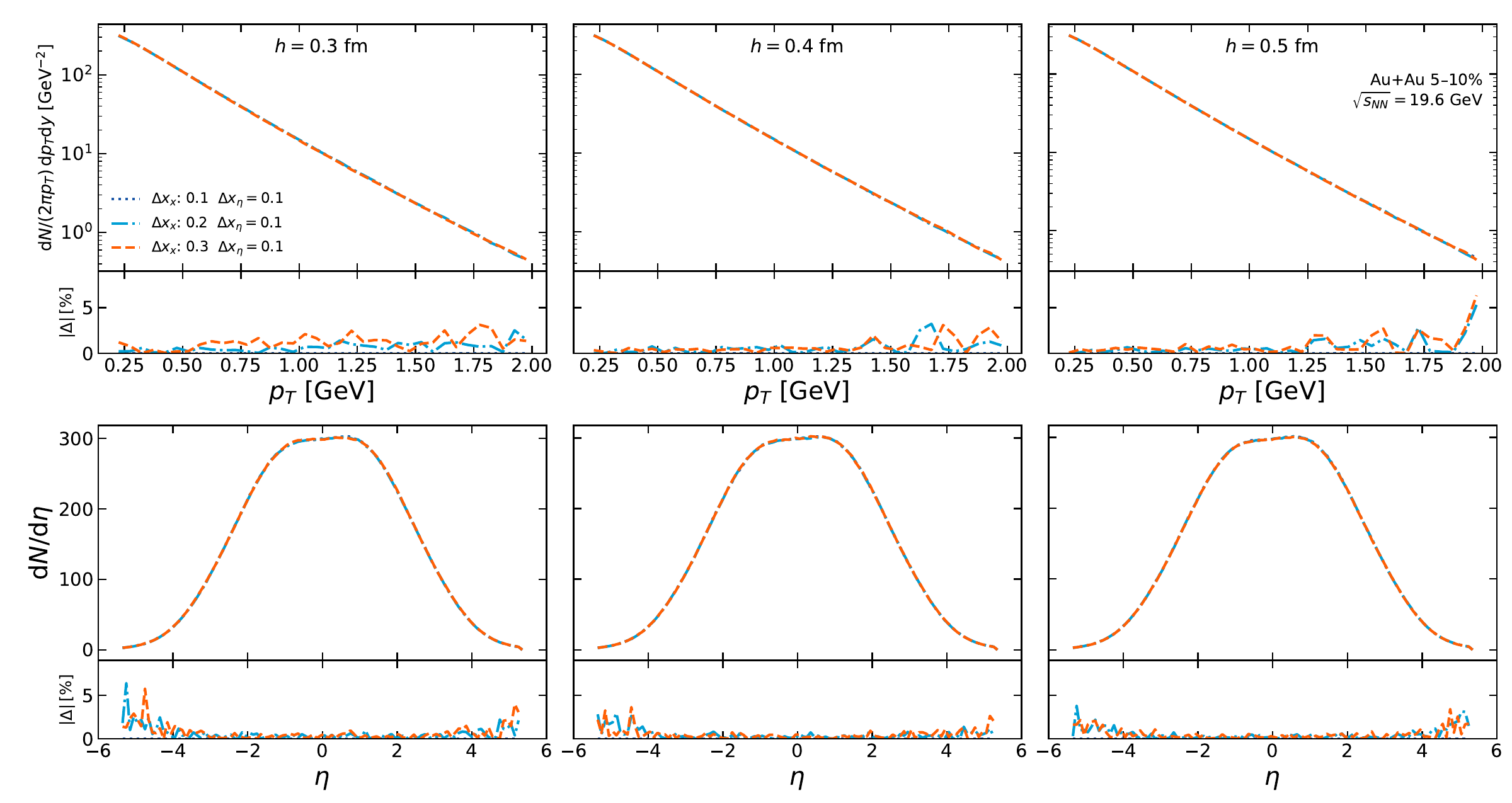}
    \captionsetup{font=footnotesize}
    \caption[$\Delta x_x$ and $h$ convergence for spectra at $\sqrt{s_{NN}}=19.6$~GeV]{Grid size convergence test at $\sqrt{s_{NN}}=19.6$~GeV for $\Delta x_{x}$ while holding $\Delta x_{\eta}=0.1$ fixed. The mid-rapidity $p_T$ spectra are shown in the top row and the pseudorapidity distribution in the bottom row. The columns correspond to smoothing lengths $h=0.3$, $0.4$, and $0.5$~fm.}
    \label{fig:conv19p6-dxx-spectra}
\end{figure}
\begin{figure}[!ht]
    \centering
    \includegraphics[width=\linewidth]{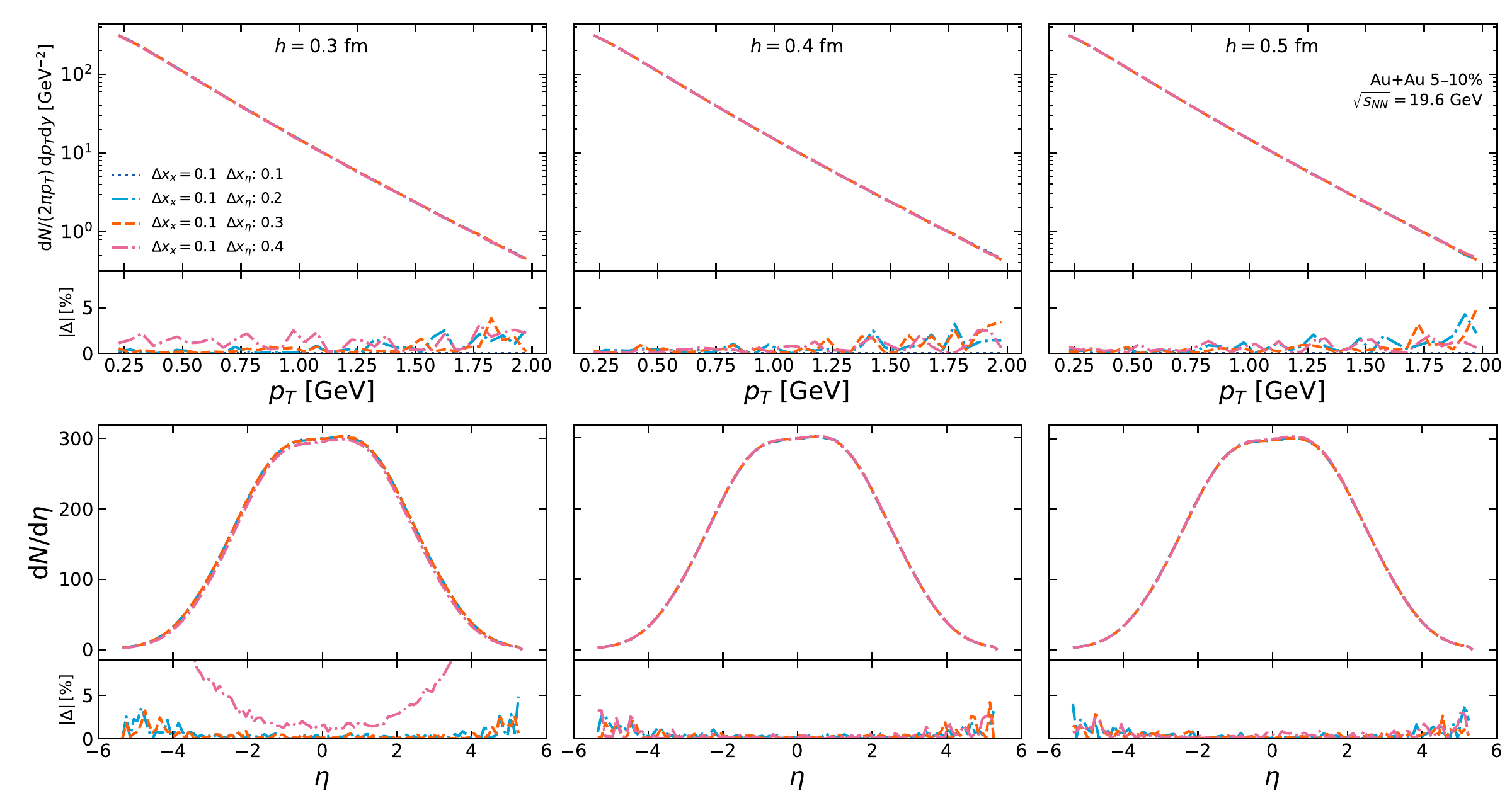}
    \captionsetup{font=footnotesize}
    \caption[$\Delta x_\eta$ and $h$ convergence for spectra at $\sqrt{s_{NN}}=19.6$~GeV]{Grid size convergence test at $\sqrt{s_{NN}}=19.6$~GeV for $\Delta x_{\eta}$ while holding $\Delta x_{x}=0.1$~fm fixed. The mid-rapidity $p_T$ spectra are shown in the top row and the pseudorapidity distribution in the bottom row. The columns correspond to smoothing lengths $h=0.3$, $0.4$, and $0.5$~fm.}
    \label{fig:conv19p6-dxeta-spectra}
\end{figure}

\newpage
In \cref{fig:conv19p6-dxx-spectra}, both the effects of varying $\Delta x_x$ and $h$ are compared for the mid-rapidity $p_T$ spectra and the pseudo-rapidity distribution. The figure shows that neither observable is sensitive to the grid spacing or to the smoothing length. We also do the same comparison for different $h$ but changing $\Delta x_\eta$ (\cref{fig:conv19p6-dxeta-spectra}), and the same conclusion holds.

\begin{figure}[h!]
\includegraphics[width=\linewidth]{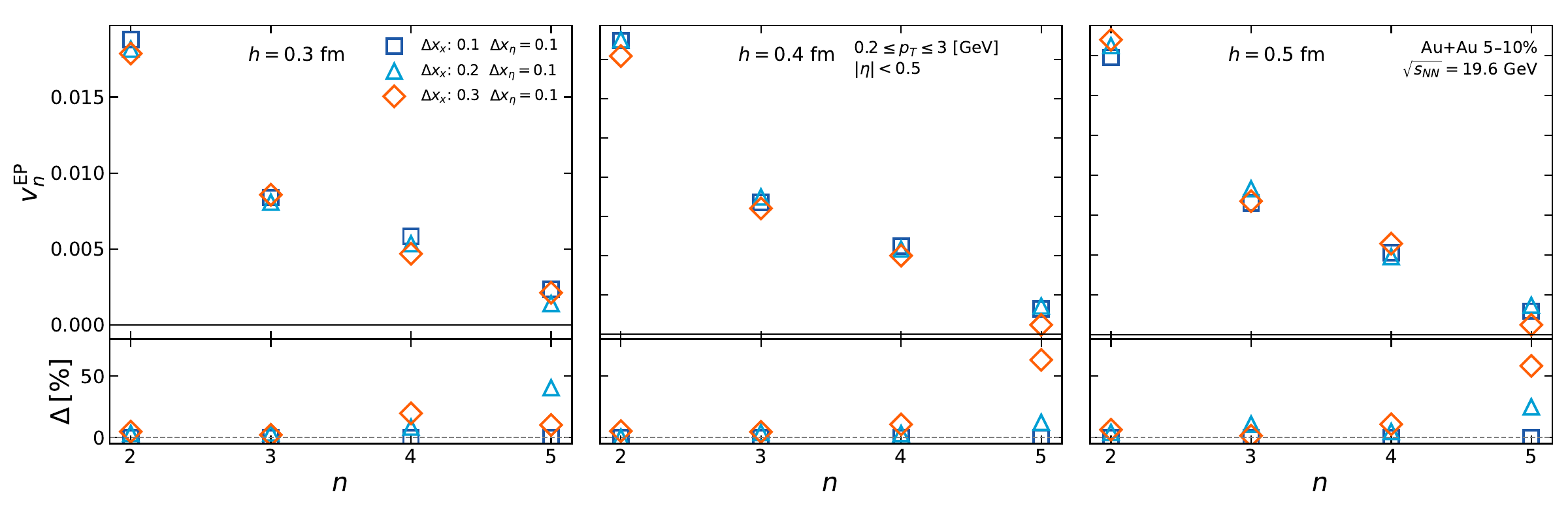}\\
 \includegraphics[width=\linewidth]{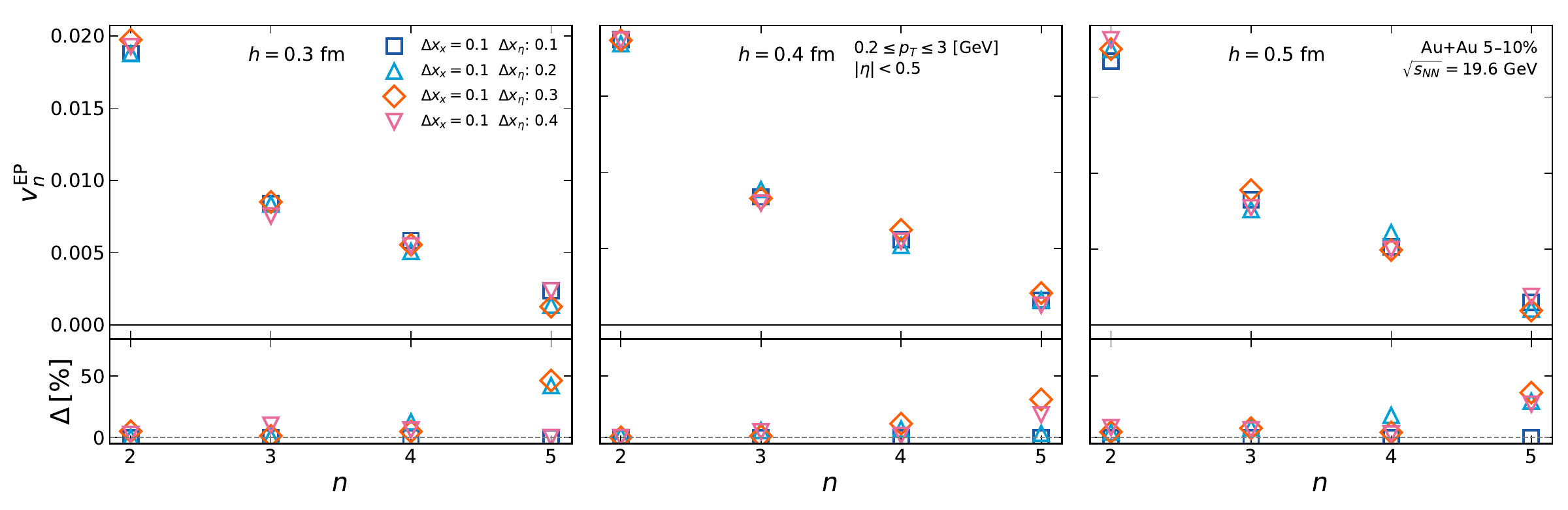}
 \captionsetup{font=footnotesize}
    \caption[$\Delta x_x$, $\Delta x_\eta$ and $h$ convergence for integrated flow at $\sqrt{s_{NN}}=19.6$~GeV]{Grid size convergence test at $\sqrt{s_{NN}}=19.6$~GeV for $\Delta x_{x}$ while holding $\Delta x_{\eta}=0.1$ fixed (top) and for $\Delta x_{\eta}$ while holding $\Delta x_{x}=0.1$~fm fixed (bottom). The integrated flow harmonics are shown for $n=2$--$5$. The columns correspond to smoothing lengths $h=0.3$, $0.4$, and $0.5$~fm.}\label{fig:19p6vn}
\end{figure}

We also compare the integrated flow for different $h$, varying $\Delta x_x$ and  $\Delta x_\eta$, with the results shown in \cref{fig:19p6vn}. Changing $\Delta x_x$ shows a systematic increase in the flow for $n\geq 4$ in all $h$ scenarios. For the $\Delta x_\eta $ case, the $\Delta x_\eta = 0.4$ shows deviations for $v_3$ in the $h=0.3$~fm scenario and for $v_2$ in the $h=0.5$~fm case. Overall, the $h=0.5$~fm shows more sensitivity to the different grid sizes and a lower flow even for the finer grids, indicating that $h=0.5$ might be over-smoothing the event.

Thus, the grid  $\Delta x_x \leq 0.2$~fm and $\Delta x_\eta \leq 0.3$ also works for the lower energy using $h=0.3$~fm. A general parametrization for all energies can be taken as $\Delta x_x = 0.2$~fm ,  $\Delta x_\eta = 0.25$ and $h=0.3$~fm . This should reproduce the observables  while minimizing the computational resources.

\subsection{Energy conservation}\label{subsec:energy-conservation}

As pointed out in \cref{subsubsec:exact-conservation}, the energy is not conserved exactly but rather obtained from the numerical integration, and thus can be used as an additional check for the code accuracy.

The energy at initial time is given by
\begin{equation}
  E_0=\int \diff^3 x\,\sqrt{-g}\,T^{00}\Big|_{t_0}=\sum_a\frac{m_a\sqrt{-g}}{\sigma^*_a}\,T^{00}_a\Big|_{t_0}.
\end{equation}
From \cref{sec:equations-motion}, the equation for energy conservation can be written as 
\begin{equation}
  \frac{1}{\sqrt{-g}}\partial_\mu\left(\sqrt{-g}\,T^{\mu0}\right)+\Gamma^0_{\lambda\mu}T^{\lambda\mu}=0,
\end{equation}
thus, for non-trivial metrics the conservation equation has an extra term . 
For hyperbolic coordinates, the metric term reduces to $\tau T^{33}$
and the integrated conservation equation becomes \cite{Plumberg:2024leb}
\begin{equation}
   \ddt{} \int  \diff^3 x\, (\tau T^{00})  +  \int  \diff^3 x \, \tau^2 T^{33}  = 0.
\end{equation}

Therefore, the conservation of energy requires
\begin{equation}
 \int  \diff^3 x\, (\tau T^{00})  + \int \, \diff \tau \, dE_z(\tau) =E_0 ,
\end{equation}
where we integrate the last term numerically in the RK2 step and have defined
\begin{equation}
    dE_z(\tau) = \int  \diff^3 x \, \tau^2 T^{33} = \sum_a\frac{m_a\tau^2}{\sigma^*_a}\,T^{33}_a.
\end{equation}
For Cartesian coordinates, this term vanishes and we get the conservation of $T^{00}$.

\begin{figure}[!h]
    \centering
    \includegraphics[width=0.7\linewidth]{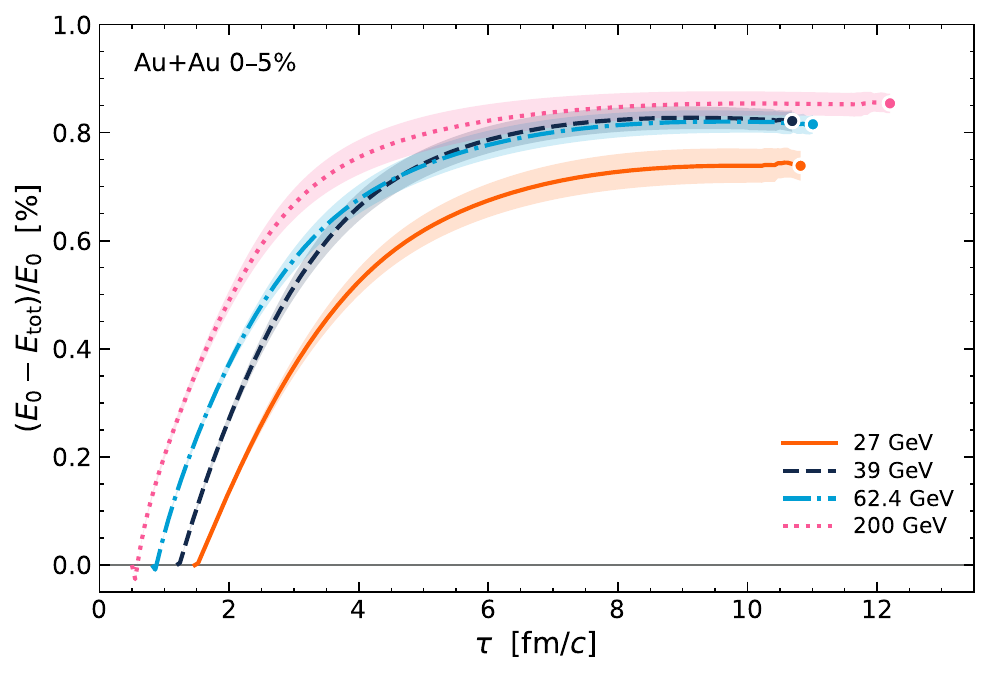}
    \captionsetup{font=footnotesize}
    \caption[Energy conservation]{The figure shows the percentage of energy conservation violation as a function of time for different beam energies in $3+1D$ \ccake{} 2.0 simulations.  }
    \label{fig:energy-conservation}
\end{figure}

In \cref{fig:energy-conservation} we compare the percentage of the energy conservation violation as a function of time for $3+1D$ equations simulated using  \ampt{} + \ccake{} 2.0 + BQSSampler + \smsh{} for different beam energies, with shear and bulk viscosities using the merged holography EoS. The result is the average over 20 events for each beam energy. It is possible to observe that the maximum energy conservation violation is around $0.8\%$, indicating great numerical precision. When comparing between energies, there is a $\sim 15\%$ difference between $\sqrt{s_{NN}} = 200$~GeV and $\sqrt{s_{NN}} = 27$~GeV, probably caused by the different initial time and fireball lifetime.

\subsection{Backup EoS contamination}\label{subsec:backup-eos-contamination}

The out-of-bound SPH particles trigger the backup EoS, as discussed in \cref{subsec:equation-state}, and a large fraction of backup usage will change the system dynamics. Even though the EoS are matched in $s$ and $n_X$, the backup will have different $T$ and $\mu_X$ for the same $(s,n_X)$, shifting the switching surface properties. This propagates to the observables, changing their values, which we call backup EoS contamination. 

\begin{figure}[!ht]
    \centering
    \includegraphics[width=0.7\linewidth]{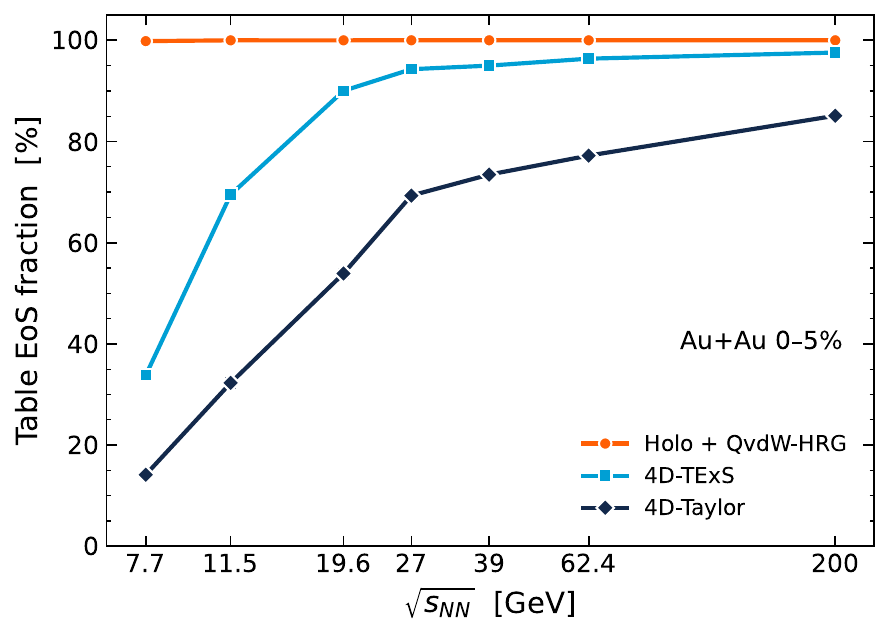}
    \captionsetup{font=footnotesize}
    \caption[EoS table usage]{The figure shows the percentage of SPH particles that are inside the given table range of validity. We compare the Holography + QvdW HRG, 4D-TExS, and 4D-Taylor on the Smeared \ampt{} initial condition. For the 4D-TExS and 4D-Taylor, all BSQ charges are read from the initial condition, while for the Holography + QvdW HRG only the baryon charge is included. }
    \label{fig:eos-table-fraction}
\end{figure}

This is caused by large chemical potentials and thus correlated with the beam energy, and it is expected that the lower beam-energy events will be more contaminated than the higher ones. \Cref{fig:eos-table-fraction} shows the fraction of SPH particles inside the table EoS range of validity at the initial condition. 

For $\sqrt{s_{NN}} = 200$~GeV, the 4D-Taylor EoS describes $\sim 80\%$ of the SPH particles, but some large-density regions are still out of range. The $4D$-TExS and Holography + QvdW-HRG, on the other hand, are almost at $100\%$ coverage for $\sqrt{s_{NN}} = 200$~GeV. As the energy decreases, more SPH particles go to the backup for both  4D-TExS and 4D-Taylor; however, the 4D-TExS stays above $90\%$ until $19.6$~GeV. At $7.7$~GeV, most of the fluid is out of bounds for these EoS, reaching only $\sim 30\%$ inside the range for the 4D-TExS and $\sim 15 \%$ for the 4D-Taylor, indicating that these are not reliable for the lower energies.

The holography + QvdW, on the other hand, stays at almost $100\%$ validity for all the energies due to its extended range and no $\mu/T$ restrictions, and does not cause backup EoS contamination. Thus, it is the EoS adopted for the Beam Energy Scan simulations.
\chapter{Particlization and afterburner}\label{ch:particlization-afterburner}

The next stage is to convert the switching surface from the fluid to particles using particlization, and then to evolve the system using the particle description in the afterburner. This chapter introduces the theory behind the conversion. It also presents the code BQSSampler, which I developed as part of the NuclearConfectionery framework to sample \ccake{} 2.0 surfaces, including a convergence test. It also briefly covers the hadronic afterburner, responsible for decays and scatterings, which is the last step of the simulation. 

The particlization needs the switching surface as an input, as well as a particle properties table, containing all the hadrons that should be produced as well as their information, such as mass, charge, spin, PDG code, etc.

\section{Cooper-Frye prescription}\label{sec:cooper-frye-prescription}

The invariant yield for each species $i$ can be calculated from the switching surface using the Cooper--Frye prescription \cite{Cooper:1974mv} 
\begin{equation}
\label{eq:cooper-frye}
E \frac{\diff ^3 N_i}{\diff k^3} \left(k^\mu\right) =\int_{\sigma} k^\nu \diff ^3 \sigma_\nu (x^\mu) (f_{0i}(x^\mu,k) + \delta f_i(x^\mu,k^\mu)),
\end{equation}
where $\diff ^3\sigma_\nu$ is the infinitesimal freeze-out surface element, $k^\mu$ the momentum, and $f_{0i}$ the equilibrium distribution 
\begin{equation}
   f_{0i}({\vec{k}})=  \frac{g_i}{(2\pi)^3} \frac{1}{\exp\left((u(x)\cdot k- \sum_q q_i\mu_q(x))/T\right) \pm 1 },
\end{equation}
with  $+1$ for fermions and to $-1$ for bosons,  $u$  is the surface four-velocity, $g_i $ the spin degeneracy and $q_i=B_i,S_i,Q_i$ the charges of species $i$.

\subsection{Out-of-equilibrium corrections}\label{subsec:out-of-equilibrium-corrections}

The $\delta f_i$ are the corrections arising from out-of-equilibrium processes. Each one of the dissipative currents generates a correction term. The exact form of these coefficients depends on the microscopic approach used to evaluate the out-of-equilibrium corrections. 

The most common approaches are the ones coming from the $14$-moment (Grad) expansion and the Chapman--Enskog formalism. For $N_{\mathrm{charges}}$ conserved charges, the $14$-moment correction for species $i$ generalizes to the $10+4N_{\mathrm{charges}}$ \cite{Monnai:2010qp} as 
\begin{equation}
\begin{split}
  \delta f^{10+4N_{\mathrm{charges}}}_i = f_{0,i} \bar{f}_{0,i} \Big[
    &c_T m_i^2 + q^X_i \big(c^X_B(u {\,\cdot\,}k) {+} c_q^{X\; \langle\mu\rangle} k_{\langle\mu\rangle}\big) \\
    &+ c_E (u {\,\cdot\,}k)^2 + c_Q^{\langle\mu\rangle} (u {\,\cdot\,}k) k_{\langle\mu\rangle}
     + c_\pi^{\langle\mu\nu\rangle} k_{\langle\mu} k_{\nu\rangle} \Big]\,,
\end{split}
\end{equation}
where $m_i$ is the mass of species $i$, $k^\mu$ its on-shell four-momentum, $\bar{f}_{0,i} = 1 \mp f_{0,i}$ for fermions (bosons), and the $c$ coefficients are thermodynamic integrals, defined and derived in \cref{app:deltaf}.

For the Chapman--Enskog, the first-order relaxation time approximation is used, yielding 
\begin{equation}
\label{eq:chapman-enskog}
\begin{split}
  \delta f^{\mathrm{CE}}_i & = f_{0,i} \bar{f}_{0,i}\bigg[\Pi \beta^{-1}_\Pi\bigg(q^X_i \mathcal{G}^X + \frac{(u{\,\cdot\,}k)\mathcal F}{T^2} + \frac{(-k \cdot \Delta \cdot k)}{3(u{\,\cdot\,}k)T}\bigg)
\\
  & + q^\mu_X k_{\langle\mu\rangle} (\beta^{-1}_q)^{XY}\bigg(\frac{n_Y}{\varepsilon{+} P_0} - \frac{q^Y_i}{u{\,\cdot\,}k}\bigg) + \beta^{-1}_\pi\frac{\pi_{\mu\nu} k^{\langle\mu} k^{\nu\rangle}}{2 (u{\,\cdot\,}k)T} \bigg]\,,
\end{split}
\end{equation}
where $\beta_\Pi$, $(\beta_q)^{XY}$, $\beta_\pi$, $\mathcal{G}^X$, and $\mathcal{F}$ are coefficients calculated from thermodynamic integrals, defined and derived in \cref{app:deltaf}. There are other formulations for the corrections, such as the Pratt-Bernhard-Torrieri (PTB) \cite{Pratt:2010jt,Bernhard:2018hnz} and the Maximum-Entropy \cite{Everett:2021ulz}, which are not used in this work.

It is possible to calculate the distribution $E \diff^3 N_{i}/\diff k^3$ exactly. To do so, one needs to construct a 3D grid of spatial momenta and evaluate the integral for each grid point for each species. The computational cost starts to add up once this integral is evaluated for all species in the HRG. 

\section{BQSSampler}\label{sec:bqssampler}

To couple the hydrodynamic simulation to a hadronic transport model, the full information about the particle is needed rather than its distribution. This can be obtained by a Monte-Carlo sampling procedure, where the Cooper--Frye distribution in \cref{eq:cooper-frye} is understood as the probability distribution of species $i$ having a momentum $k^\mu$. For the BQSSampler, we generalized the method done in ~\cite{McNelis:2019auj,Shen:2014vra} to take into account all the charges in the momentum sampling and in the $\delta f$ corrections, as well as corrections for all the BSQ diffusion components \footnote{The sampler also has a mode for exact conservation, which is described in \cite{Pala:2025qoa}.}.
\newpage
First, we interpret the integrand in \cref{eq:cooper-frye} for each fluid cell as a phase-space probability density, which is then used to sample particles that follow the Cooper-Frye distribution in each cell. 
Here we outline the sampling algorithm.

\subsection{Negative contributions}\label{subsec:negative-contributions}
        The Cooper--Frye distribution allows negative contributions to the particle distributions for specific particles and cells. These negative contributions occur for two reasons: a.) spacelike surface element $|p^\nu \diff^3 \sigma_\nu| <0$, which indicates that a particle is moving into the fluid, or b.) $f_{0i}+\sum_\lambda \delta f_{i,\lambda} <0 $ (with $\lambda=\{\pi^{\mu\nu},\Pi,J^\mu\}$) which may occur at large $p_T$ when out-of-equilibrium corrections are too large. When calculating the analytical integral, this effect is already taken into account; however, it breaks the probability interpretation needed for sampling.
        One way to handle this is modifying  the Cooper--Frye formula by adding a step function : 
        \begin{equation}
        \label{eq:mod-cooper-frye}
        E \frac{\diff ^3 N_i}{\diff k^3} \left(x^\mu,k^\mu\right) =\int_{\sigma} k^\nu \diff ^3 \sigma_\nu f_{i}(x^\mu,k) \Theta (f_{i}(x^\mu,k)) \Theta(k^\nu \diff ^3 \sigma_\nu).
        \end{equation}
        Thus, we only sample the outgoing particles, and the sampling procedure will not reproduce the analytical Cooper-Frye exactly, but rather the one where only positive contributions are considered.

        In addition, the out-of-equilibrium correction $\delta f_i$ contains the shear, bulk, and BSQ diffusion contributions. Since $\delta f_i$ is obtained from a truncated expansion, it can become comparable to or larger than $f_{0i}$ at extreme momenta or in regions with large gradients, which would produce negative or unphysically large phase-space densities. We therefore regulate the total correction,
        \begin{equation}
        \label{eq:regulator}
        \delta f_{i,\mathrm{reg}} =
        \max\!\Big(-f_{0i},\,\min\big(f_{0i},\;
        \delta f_i \Big),
        \end{equation}
        which guarantees $\delta f_{i,\mathrm{reg}} \leq f_{0i}$.

\subsection{Particle number sampling}\label{subsec:particle-number-sampling}
        First, we need to sample the total number of particles emitted from each particle cell. The  average number of hadrons of species $i$ emitted from freeze-out cell $a$ is given by
        \begin{equation}
        \label{eq:sampled-n-i}
         \Delta N_{a,i}
         = \int_k
           k^\nu \diff^3\sigma_{a,\nu}\,
           \Big(f_{0i}(x_a,k) + \delta f_{i,\mathrm{reg}}(x_a,k)\Big)\,
           \Theta\!\left(k^\nu \diff^3\sigma_{a,\nu}\right),
        \end{equation}
        where 
        \begin{equation}
        \label{eq:measure}
        \int_k = g_i \int \frac{\diff^3 k}{(2\pi\hbar)^3\,k^0}.
        \end{equation}
       The total average number of hadrons emitted from cell $a$ is the sum over species,
        \begin{equation}
        \label{eq:sampled-n}
        \Delta N_{a} \equiv \sum_{i=\pi,K,\dots} \Delta N_{a,i}.
        \end{equation}

        The $\Theta(k\cdot\diff^3\sigma)$ term in \cref{eq:sampled-n-i} makes the evaluation of the integral difficult \cite{McNelis:2019auj} since it constrains the integration boundary. The strategy then is to sample from an envelope function which bounds the Cooper--Frye integrand from above, and filter the proposals afterwards.

        This can be constructed by using \cite{Pratt:2010jt}
        \begin{equation}
        \label{eq:pointwise-bound}
        k\cdot \diff^3\sigma\;\Theta(k\cdot \diff^3\sigma)\,\big(f_{0i} + \delta f_{i,\mathrm{reg}}\big)
        \;\le\; 2\,|\diff^3\sigma|\,(u\cdot k)\,f_{0i} .
        \end{equation}
        where 
        \begin{equation}
        \label{eq:dsigma-norm}
        |\diff^3\sigma| 
        = |u\cdot \diff^3\sigma| + \sqrt{(u\cdot \diff^3\sigma)^2 - \diff^3\sigma\cdot \diff^3\sigma}\,,
        \end{equation}
        and cells with $u^\nu \diff^3\sigma_\nu \leq 0$ are discarded before sampling. The envelope is then obtained by integrating over momentum
        \begin{align}
        \label{eq:upper-n}
        \Delta N_{a,i}^{\mathrm{max}}
        &\equiv
        2\,\,|\diff^3\sigma_a| \int_k (u\cdot k)\, f_{0i}
        \;=\; 2\,|\diff^3\sigma_a|\; n_{0i}(T,\mu_B,\mu_S,\mu_Q) \nonumber\\
        &= \frac{\Lambda_a\, |\diff^3\sigma_a|\, g_i}{\pi^2 \hbar^3} \int^\infty_0 \frac{k^2_{\mathrm{LRF}} \,  \diff k_{\mathrm{LRF}} }{\exp\left[\dfrac{\sqrt{k^2_{\mathrm{LRF}} + m_i^2}- \sum_q q_i\mu_q(x_a)}{T(x_a)}\right]\pm 1}\,,
        \end{align}
        which guarantees that
        \begin{align}
        \label{eq:reduced-yield}
        \Delta N_{a,i} \;\le\; \Delta N_{a,i}^{\mathrm{max}}.
        \end{align}
        The LRF subscript indicates that the quantity is calculated in the local rest frame \footnote{The $|\diff^3\sigma_a| $ is usually calculated in $\mathrm{fm}^{3}$ by the hydrodynamic codes, while the momentum integral yields a  $\mathrm{GeV}^3$ density. Thus, it is then necessary to convert the final $n_{0i}$ to $\mathrm{fm}^{-3}$ to make $\Delta N$ dimensionless.}.   When executing the sampling in $2+1D$, it is necessary to add an extra multiplicative term 
        \begin{equation}
            |\diff^3\sigma_a| \to 2y_{\mathrm{max} }  |\diff^3\sigma_a| ,
        \end{equation}
        where $y_\mathrm{max}$ is a parameter that controls the surface extension in rapidity.
        
      Then, we draw the total number of hadrons emitted from cell $a$ from a single Poisson distribution with mean $\Delta N^{\mathrm{max}}_{a}$. The species of each hadron is then drawn independently with probability $\Delta N^{\mathrm{max}}_{a,i}/\Delta N^{\mathrm{max}}_{a} $.  This procedure overestimates the produced particle number, since it samples on the envelope function, which is removed after momentum sampling.
       
\Cref{eq:upper-n} uses the ideal-gas density $n_{0i}$. The sampler also includes the option to sample the QvdW-HRG multiplicities. For this, the density used for this calculation is the one defined in \cref{eq:qvdw,eq:qvdw-linear}~\cite{Vovchenko:2017zpj,Vovchenko:2016rkn}. If considering only the (anti)baryon interactions with universal $a$ and $b$, \cref{eq:qvdw-linear} reduces to $n_i=(1-b\,n_B)\,n_i^*$ for each baryon species, and the sampling can be done by replacing $n_{0i}$ in \cref{eq:upper-n}, similarly to the FIST sampler~\cite{Vovchenko:2020kwg,Vovchenko:2021kxx}.

In addition,  there is an option in the sampler where the $(T,\mu_B)$ of each cell can be replaced by the state $(T',\mu_B')$ at which the sampler's gas reproduces the hydrodynamic $\varepsilon$ and $n_B$ of that cell, and all subsequent steps then use $(T',\mu_B')$. This can be used to enforce strangeness neutrality in an equation of state in which this condition is absent.

\subsection{Momentum sampling}\label{subsec:momentum-sampling}
        For a sampled particle particle $\left\{i\right\}$ , the momentum needs to be determined in the LRF from the true local momentum distribution:
        \begin{align}
        Q_i(\vec{k})
          = \frac{2|\diff^3\sigma| \, f_{0i}(\vec{k})}
            {\Delta N_{a,i,\mathrm{max}}}.
        \end{align}
        However, sampling the equilibrium distribution directly is difficult, so we use the acceptance-rejection method instead. We start by drawing a random variable $\vec{r}$ from a known probability density $R_i(\vec{r})$  that is easy to sample. The true momentum distribution can be recovered by accepting only some of the  samples with probability
        \begin{equation}
                    w_i(\vec{k}) =\frac{ Q_i(\vec{k})}{C R_i(\vec{r})},
        \end{equation}
         where $C$ is a normalization constant that is chosen in a way that
        $C\,R_i(\vec{r}) \ge Q_i(\vec{k})$ for all $\vec{k}$, which guarantees that the probability lies in the interval $[0,1]$.
        The distributions are then related by
        \begin{equation}
          Q_i(\vec{k})\,\diff^3 k
          = C \times R_i(\vec{r})\,d^3r
          \times w_i(\vec{k}).
        \end{equation}
        If the sampled momentum fails the acceptance step, it is redrawn until accepted, and the procedure is repeated for each hadron sampled in the previous step.

\begin{figure}[ht!]
            \
            \centering
                     \captionsetup{font=footnotesize}
                     \includegraphics[width=0.45\linewidth]{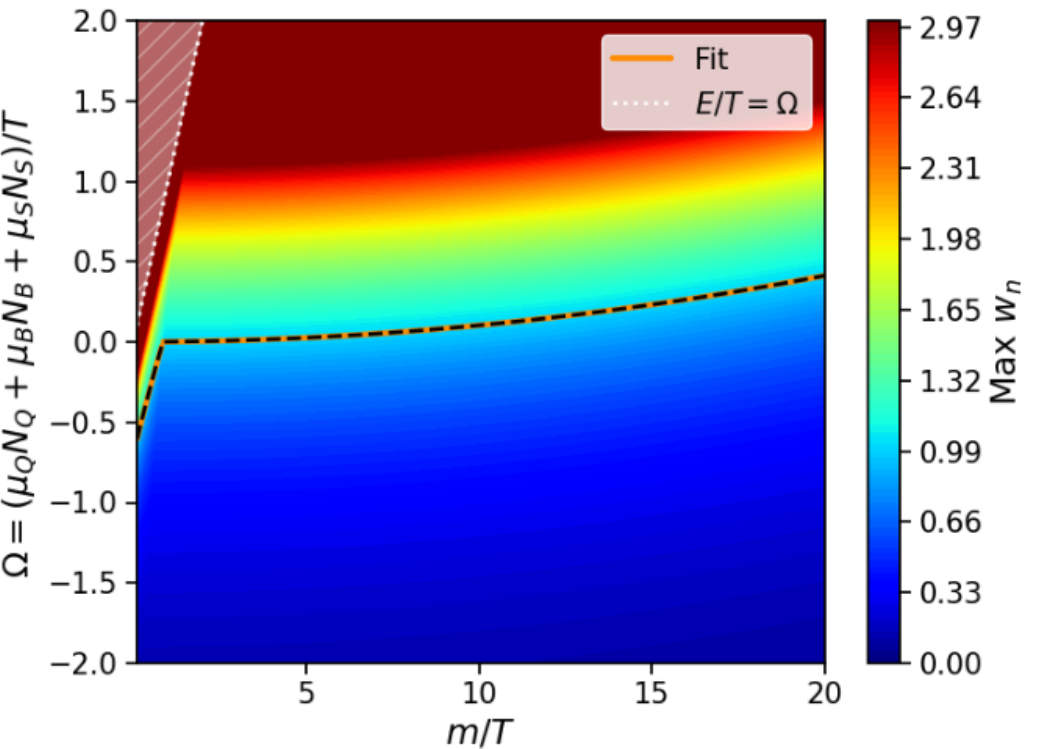}
                 \includegraphics[width=0.49\linewidth]{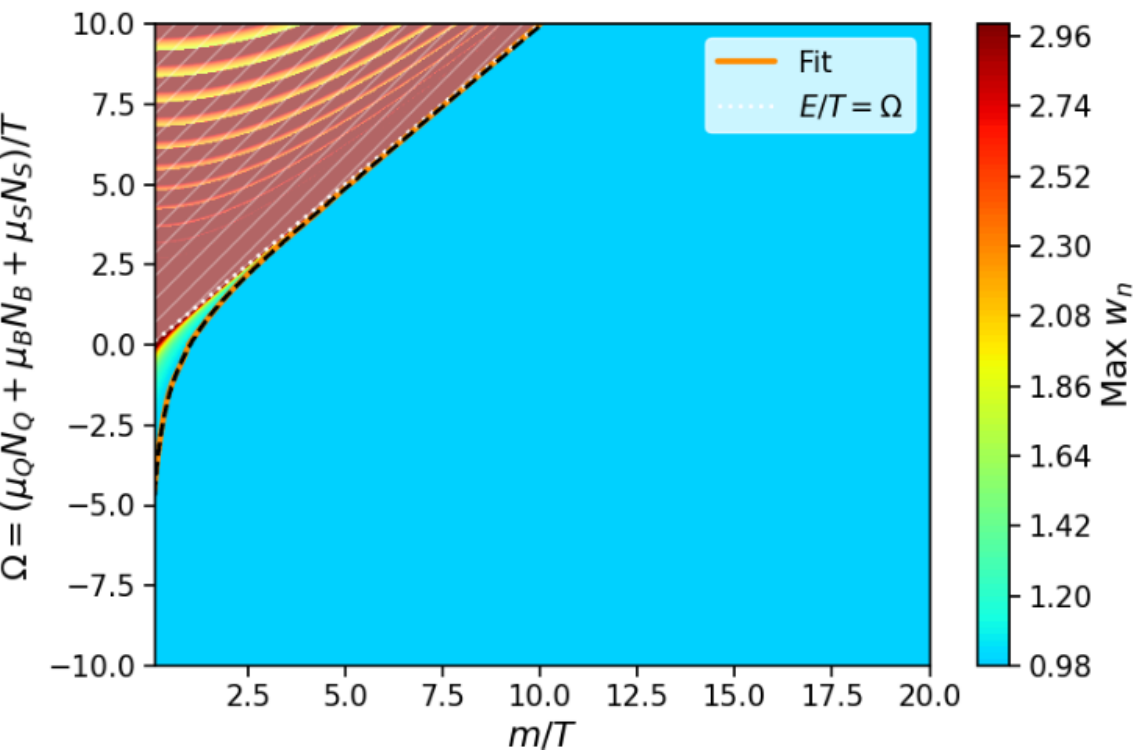}
                \caption[Sampling weights]{Maximum weight value for any momenta $k$ in the $(m/T, \Omega = \sum_q q_i\mu_q /T)$ plane.
                }
                \label{fig:sampling-weight}
            \end{figure}

        Since the hadron needs to be resampled until accepted, a small acceptance probability will require too many resamples and will slow down the process. Therefore, it is desirable to choose $R_i(\vec{r})$ in a way that makes the acceptance probability as close to one as possible. This optimal choice is heavily dependent on the $\bar m_i = m_i/T$ of the particle being sampled \cite{Pang:2018zzo}, thus we split the choice for different $\bar m_i$ scenarios
        :
        \begin{itemize}
        \item \textbf{Light hadrons ($\bar m_i \leq 1.67$):}     
            For light hadrons the most efficient distribution is the massless           Boltzmann distribution
            \begin{align}
                R_i(\vec{k}) \propto \exp{(-k/T)}\, k^2 ,
            \end{align}
            where $\vec{k}$ is written in spherical coordinates
            \begin{align}
                k_x &= k \sin\theta \cos\phi, \\
                k_y &= k \sin\theta \sin\phi, \\
                k_z &= k \cos\theta .
            \end{align}
            This is sampled by using the trick in \cite{Pratt:2010jt}, where three random           numbers $r_1, r_2, r_3$ are sampled from an uniform distribution in          $(0,1]$ and related to the momentum components as
            \begin{align}
                k &= -T \ln\left(r_1 r_2 r_3\right),            \label{eq:pratt-k} \\
                \cos\theta &= \frac{\ln\left(r_1/r_2\right)}            {\ln\left(r_1 r_2\right)},          \label{eq:pratt-costheta} \\
                \phi &= 2\pi \left( \frac{\ln\left(r_1          r_2\right)}{\ln\left(r_1 r_2 r_3\right)}            \right)^2 . \label{eq:pratt-phi}
            \end{align}
            
            The acceptance weight correcting the massless proposal to the true distribution generalized for multiple charges is
            \begin{equation}
              w_l(\vec{k})
              = \frac{e^{k/T}}{e^{{E/T}- \sum_q q_i\mu_q /T} - 1},
              \qquad E = \sqrt{k^2 + m_i^2}.
              \label{eq:weight-pi-k}
            \end{equation}
           
            For the pions, which have the lowest mass, \cref{eq:weight-pi-k} can be larger than one for high-chemical potentials \footnote{For pions, only $\mu_Q$ contributes to this.}. To correct this, we renormalize the weight whenever $w_l(\vec{k}) \geq 1$ for any $k=|\vec{k}|$ for a given $(m_i/T,\sum_q q_i\mu_q /T) $. The renormalization is done by dividing the weight by the largest $w_l$ allowed by the given $(m_i/T,\sum_q q_i\mu_q /T) $ . The region in the  $(m_i/T,\sum_q q_i\mu_q /T) $ plane where this might happen is numerically determined, looping over all possible momenta for each pair $(m_i/T,\Omega_i  =\sum_q q_i\mu_q /T) $, and the maximum value for the pair is also determined in the same way and stored in a table. If a given $(m_i/T,\Omega_i  =\sum_q q_i\mu_q /T) $ is in the region where the weight might exceed one, the renormalization is triggered, and the maximum is interpolated from the table. The regions of the plane and the maximum values are illustrated in \cref{fig:sampling-weight}.
        
        \item \textbf{Heavy Hadrons ($\bar m_i > 1.67$):}
            For heavy hadrons, it is more efficient to sample the distribution in energy
            \begin{align}
               R_i(E_i)\,dE_i \propto \exp{( \sum_q q_i\mu_q /T  - E_i/T)} \,E_i^2\,dE_i,
            \end{align}
            which is sampled using the same procedure as in \cite{Pang:2018zzo,McNelis:2019auj}. By using $E_i = m_i + K_i$, we can also write an envelope for the distribution
\begin{align}
    \label{eq:heavy-bound}
    E_i^2\, e^{-E_i/T} \propto \left( m_i^2 + 2 m_i K_i + K_i^2 \right) e^{-K_i/T},
\end{align}
where the chemical potential term is omitted since it is a constant for a particle species in a given cell. The right-hand side consists of three Gamma distributions in $K_i$ with relative weights
$m_i^2 : 2 m_i T : 2T^2$. We then choose one of them, with probability given by the respective weight, and sample the Gamma distributions with a  trick similar to the one done for the light hadrons
\begin{align}
    m_i^2\, e^{-K_i/T}   &: \quad K_i = -T \ln r_1, \\
    2m_iK_i\, e^{-K_i/T} &: \quad K_i = -T \ln \left(r_1 r_2\right), \\
    K_i^2\, e^{-K_i/T}   &: \quad K_i = -T \ln \left(r_1 r_2 r_3\right),
\end{align}
where $r_i$ are drawn from an uniform $[0,1)$ distribution. The momentum $k$ is then calculated from $K_i$, and the directions are drawn in the same way as in \crefrange{eq:pratt-costheta}{eq:pratt-phi} .

            The final acceptance weight is then 
            \begin{equation}
              w_i(\vec{k})
              =  \frac{k}{E_i} \frac{e^{{E_i/T}- \sum_q q_i\mu_q /T}}{e^{{E_i/T}- \sum_q q_i\mu_q /T} \pm 1},
              \qquad E_i = \sqrt{k^2 + m_i^2},
              \label{eq:weight-heavy-hadrons-k}
            \end{equation}
            with  $+1$ for fermions and $-1$ for bosons, and accounts for both the quantum statistics and the envelope used in \cref{eq:heavy-bound}.
            It is also possible for this weight to be negative at very high chemical potentials, and thus the same algorithm from the light hadron sampling is used. The maximum value and allowed region for heavy hadrons can be found on the right-hand side of \cref{fig:sampling-weight}.
            \end{itemize}
            
  \subsection{Final particle distribution}\label{subsec:final-particle-distribution}
        Once we have the momentum, we can decide to accept or discard the particle to recover the original Cooper--Frye distribution, which corrects for the excess caused by using the average maximum value instead of the actual distribution.
        The acceptance weight is
        \begin{equation}
          w_{\mathrm{keep},i}(k)
          = \underbrace{\frac{k \cdot \diff^3\sigma \,
          \Theta(k \cdot \diff^3\sigma)}{(u \cdot k)|\diff^3\sigma|}}_{w_{\diff\sigma}}
          \times
          \underbrace{\frac{1}{2}\left(1 + \frac{\delta f_{i}}{f_{0i}}\right)}_{w_{\delta f}}\,,
          \label{eq:sampling-weight}
        \end{equation}
        and the momentum is converted from LRF to the laboratory frame after acceptance. 

The final step is to assign each particle a position, which is requested for the afterburner. Each particle is placed at the position of the surface cell from which it was sampled \footnote{The output needs to be in Cartesian coordinates.}. Optionally, a small uniform random shift $\delta\in[-\delta_{\max},\delta_{\max}]$ can be added to $x$, $y$, and $z$ so that particles from the same cell do not have identical positions; this is recommended when hadronic rescatterings are enabled in \smsh{}.  In $(2+1)$D hyperbolic coordinates, the surface does not carry an $\eta_s$ coordinate, so we draw the momentum rapidity $y_p$ uniformly in $[-y_{\max},y_{\max}]$ and obtain $\eta_s = y_p - \mathrm{asinh}(\tau p^{\eta}/m_T)$.

 Since this is a random process, natural fluctuations arise from the sampling procedure. Moreover, the true Cooper-Frye distribution can only be achieved if the process is repeated several times. For this reason, we also do oversampling, where the same switching surface is sampled several times and the final result is the average over all samples. Therefore, the final output of the sampling, for each one of the oversamples, is a complete list of particles containing the species information, the 
momenta and position. 

This list of particles is then fed to the afterburner, which does the decays and re-scatterings. However, it is possible to calculate the observables using the sampled particles if desired, since the particle list contains all of the necessary information. As an example, the average number of charged particles for a single event $\left\{\mathrm{ev}\right\}$ is calculated by taking the average over all  $N_{\{s\}}$ samples from the same surface
\begin{equation}
    \langle N_\mathrm{ch}\rangle ^{\left\{\mathrm{ev}\right\}}= \frac{1}{N_{\{s\}}}\sum_i\Theta\left(|Q_i|-\tfrac{1}{2}\right) 
\end{equation}
where the Heaviside function selects only the charged particles and the sum runs over all produced particles in the file. Thus, the event ensemble average is the double average
\begin{equation}
    \langle  \langle N_\mathrm{ch}\rangle \rangle =\frac{1}{N_{\left\{\mathrm{ev}\right\}}}\sum_{\left\{\mathrm{ev}\right\}}^{N_{\left\{\mathrm{ev}\right\}}} \langle N_\mathrm{ch}\rangle ^{\left\{\mathrm{ev}\right\}}
\end{equation}
where $N_{\left\{\mathrm{ev}\right\}}$ is the number of events.  The same double average process can be done after decays and re-scattering.
 
\subsection{Sampling convergence}\label{subsec:sampling-convergence}

\begin{figure}[ht!]
    \centering
    \captionsetup{font=footnotesize}
    \includegraphics[width=0.93\linewidth]{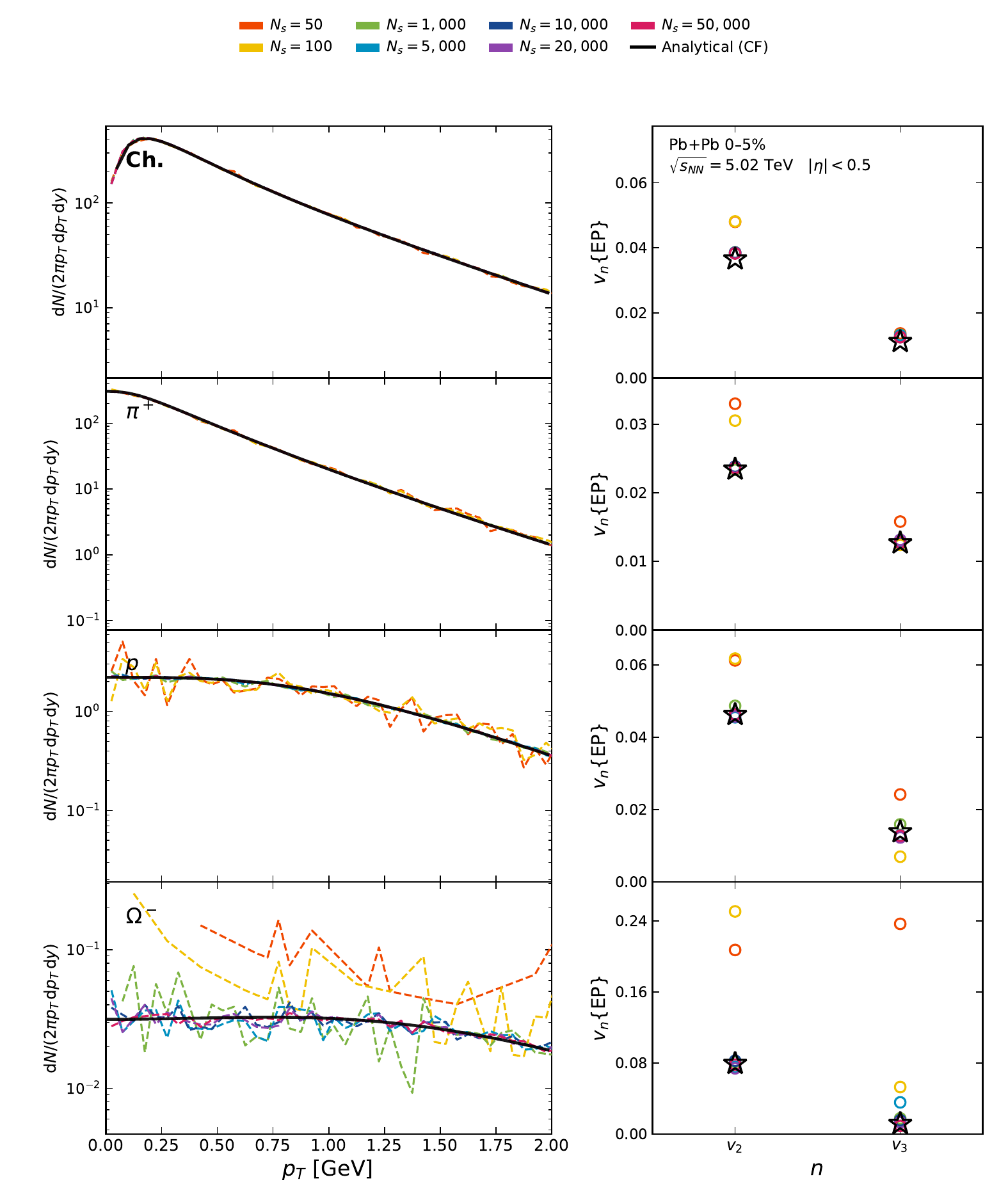}
\caption[Sampling convergence]{Convergence check for a Pb+Pb event, comparing several values of the particle sample number against the analytical Cooper--Frye result (solid black line on the left, star marker on the right). All results shown are for directly produced particles, i.e., no resonance decays are included. The convergence is heavily dependent on the particle mass. 
In the rows we compare all charged particles, pions, protons, and Omega baryons. The column compares the particle spectra (left) vs. the integrated particle flow (right) for both elliptical and triangular flow.
}
    \label{fig:sampling-convergence}
\end{figure}

A minimum number of samples is required to determine observables without sampling noise. This minimum number of samples also depends on the observable that is being determined. In \cref{fig:sampling-convergence} we show the convergence results for transverse momentum spectra and flow. There, we compare the observables calculated for a single event with the analytical Cooper-Frye (positive contributions only) and the ones sampled by BQSSampler for different numbers of samples.  

In the first row, we check the total charged particle observables, and find that even for $N_s = 50$ we already get a smooth spectrum. Thus, if one is interested only in charged particle observables, it is common to use $N_s = 200$, which will be way above the limit required for convergence. For pions, it is possible to see that $N_s = 100$ is required for smoothness, and so the $200$ samples will also guarantee the pion convergence in the system used in the simulation. For protons, which are produced less at higher energies, at least $1000$ samples are required for both flow and spectra. For $\Omega^{-}$, which are rarely produced, we need $N_s = 10000$ for a smooth profile and flow convergence. Moreover, the BQSSampler reproduces the continuous Cooper-Frye in the large sample limit, validating the code.

Therefore, it is possible to notice the correlation between the number of produced particles of species $i$ and the statistics required for convergence. For smaller systems at the same energy, such as $O$+$O$, more samples will be needed since a smaller sampler produces fewer particles. The same observation can be made for lower energies, where the particle production is also lower.

Using this information, we can estimate an approximate number for the number of samples needed for a determined particle species as 
\begin{equation}\label{eq:ncon}
     N_{\left\{s\right\}}^\mathrm{con}\sim \frac{10^4}{\langle\langle N_i\rangle \rangle},
\end{equation}
which will then change based on the desired particle, energy and system. 

\section{\texorpdfstring{\smsh{}}{SMASH}}\label{sec:smash}

\smsh{} is a code that solves the Boltzmann equation \cref{eq:boltzmann}, and can be used for full hadron gas simulations, as an initial condition model\cite{Schafer:2021csj,Goes-Hirayama:2025nls} and as an afterburner in the so-called ``cascade mode''. In this mode, the force in the Boltzmann equation is taken as zero, and it reduces to 
\begin{equation}
    p^\mu \partial_\mu f_i = C^i_{\mathrm{coll}}.
\end{equation}
The collision term $ C^i_{\mathrm{coll}}$ takes into account decays, 2-particle inelastic and elastic scattering, and resonance excitation.

\smsh{} solves the equation by the cascade method, so particle are considered to move in a straight-line trajectory until one of these process happens. For the collisions\footnote{Collisions can be turned off, making \smsh{} responsible only for resonances and decays.}, two particle  $a$ and $b$ may collide if
\begin{equation}
    d_{trans} < \sqrt{ \frac{\sigma_{tot}}{\pi}},
\end{equation}
where 
\begin{equation}
    d^2_{trans} = (\vec{r}_a-\vec{r}_b)^2 - \frac{\left((\vec{r}_a-\vec{r}_b) \cdot(\vec{p}_a-\vec{p}_b)\right)^2}{(\vec{p}_a-\vec{p}_b)^2}.
\end{equation}
After a long enough time, particles stop interacting, reaching the kinetic freeze-out. The final result from \smsh{} is a list of particles containing the particle species (and its information like mass, charge, etc.) and its four-momentum,  and with this, it is possible to calculate the observables described in the previous section.

\smsh{} takes as input the list of particles generated by the sampler,
together with a particle properties table, which should be the same as that used in the sampler. In addition, a list for the decay process is needed, where the decay channels and branching ratios of every
resonance must be specified. Since the collisions only consider two-hadron scattering, processes that are $2\to N$ where $N>2$ do not have their counterpart $N \to 2$, which can lead to distortions. This is especially important when calculating protons and antiprotons, where this kind of reaction happens but the inverse is not available, leading to a depletion of the antiprotons \cite{Garcia-Montero:2021haa}. Here, we adopt the fix proposed in \cite{Garcia-Montero:2021haa}, where additional processes are included in the decays list to account for this effect.
\chapter{Diffusion effects on conserved charge fluctuations}\label{ch:diffusion-fluctuations}

In this chapter, I apply the framework developed in this thesis to study the effects of the critical point and of baryon diffusion on the hydrodynamical evolution and the observables. Furthermore, we investigate how the fluid evolves in the vicinity of the critical point and its switching surface.

\section{Simulation setup}\label{sec:simulation-setup}

For the simulation chain, the NuclearConfectionery chain with Smeared \ampt{} + \ccake{} 2.0 + BQSSampler + \smsh{} is used for full $3+1$D simulations. The equation of state is the merged QvdW\,+\,holography one in two different versions: one with the critical point at $T_c = 126~\mathrm{MeV}$ and $\mu^c_B = 598~\mathrm{MeV}$, and one with $T_c = 100~\mathrm{MeV}$ and $\mu^c_B = 1000~\mathrm{MeV}$. The last one is a numerical trick used to remove the critical point by placing it exactly at the last $\mu_B$ cell, and thus, it is used as the non-critical baseline. The equation of state with the critical point also contains the unstable and metastable phases, which the system can go through during the simulation.  The simulations are executed for 7 different beam energies (listed in \cref{tab:diff-energy}) from the Beam Energy Scan, for the 0--5\% centrality class.

\begin{table*}[h]
\centering
 \captionsetup{font=footnotesize}
\caption[Initial condition parameters]{Per-energy parameters of the initial conditions.}
\label{tab:diff-energy}
\small
\begin{tabular*}{\textwidth}{@{\extracolsep{\fill}}rrlrrr}
\hline
$\sqrt{s_{NN}}$ [GeV] & $\tau_0$ [fm/$c$] & late partons & $K$ & $\sigma_r$ [fm] & $\sigma_\eta$ \\
\hline
7.7  & 1.70 & source term     & 1.138 & 0.70 & 1.00 \\
11.5 & 1.00 & source term     & 1.146 & 1.30 & 1.00 \\
19.6 & 1.50 & back-propagated & 1.343 & 1.30 & 1.00 \\
27   & 1.47 & back-propagated & 1.081 & 1.02 & 1.45 \\
39   & 1.19 & back-propagated & 1.355 & 1.00 & 1.15 \\
62.4 & 0.81 & back-propagated & 1.313 & 1.12 & 1.40 \\
200  & 0.50 & back-propagated & 1.100 & 1.30 & 1.40 \\
\hline
\end{tabular*}
\end{table*}

The initial condition parameters are specified in \cref{tab:diff-energy}. As shown in this table, for the lower energies we initialize the initial condition dynamically using source terms, while for the others we back-propagate. For all energies we use for each parton $\eta^{\mathrm{parton}}_s = y^{\mathrm{parton}}$.

The parameters in  \cref{tab:diff-energy} are tuned to reproduce the experimental data. The normalization controls the pion yield, $\sigma_\eta$ the net-proton $dN/dy$ and $\sigma_r$ the flow observables. The initial time is related to several observables and is chosen in a way to improve the agreement with the experimental data. For the energies where the late partons are back-propagated, the minimum allowed initial time is the passing time, while for the ones using source terms this is not necessary. The source-term-specific parameters are listed in \cref{tab:source-parameters}.

\begin{table}[h]
  \centering
  \captionsetup{font=footnotesize}
  \caption[Source term parameters]{Source-term parameters for the energies that use them.}
  \label{tab:source-parameters}
  \footnotesize
  \begin{tabular*}{\textwidth}{@{\extracolsep{\fill}}cccc}
    \toprule
    $\sqrt{s_{NN}}$ [GeV] & $\sigma_r$ [fm] & $\sigma_\eta$ & Deposition steps \\
    \midrule
    7.7  & 1.4 & 1.0 & 4 \\
    11.5 & 1.5 & 1.0 & 4 \\
    \bottomrule
  \end{tabular*}
\end{table}

In addition, we also compare the effects of turning the diffusion on in the critical scenario. Thus, each energy has the same events simulated for three different hydrodynamic evolution scenarios: non-critical baseline ($T_c = 85~\mathrm{MeV}$, $\mu^c_B = 1000~\mathrm{MeV}$), critical point ($T_c = 126~\mathrm{MeV}$, $\mu^c_B = 598~\mathrm{MeV}$) and critical point ($T_c = 126~\mathrm{MeV}$, $\mu^c_B = 598~\mathrm{MeV}$) + baryon diffusion. Each scenario was run on up to 1000 events per energy for the lower energies and 500 events for  higher-energies, and the numbers of events used in the analysis are shown in \cref{tab:diff-events}.

\begin{table}[h]
\centering
\captionsetup{font=footnotesize}
\caption[Number of events]{Number of events used in the analysis for each scenario.}
\label{tab:diff-events}
\footnotesize
\begin{tabular*}{\textwidth}{@{\extracolsep{\fill}}rrrr}
\hline
$\sqrt{s_{NN}}$ [GeV] & Non-critical baseline & Critical point & Critical point + diffusion \\
\hline
7.7  & 964 & 959 & 951 \\
11.5 & 980 & 982 & 983 \\
19.6 & 998 & 918 & 500 \\
27   & 497 & 497 & 497 \\
39   & 494 & 491 & 492 \\
62.4 & 499 & 499 & 497 \\
200  & 498 & 495 & 487 \\
\hline
\end{tabular*}
\end{table}

\subsection{Centrality classification}\label{subsec:diff-centrality}
The centrality selection is done to mimic the experimental centrality selection done in the experiment. For each beam energy, we generate $10^5$ minimum-bias full \ampt{} events and calculate RefMult3X, the number of charged hadrons in $|\eta| < 1.6$ excluding protons and antiprotons. The 0--5\% class corresponds to the 5\% of events with the largest RefMult3X and so on. Then, the events used are drawn from the original pool for a given centrality class.

\subsection{Hydrodynamics parameters}\label{subsec:diff-hydro-parameters}

The shear viscosity is the piecewise one which increases with $\mu_B$, discussed in \cref{eq:bayesian-mub-shear}, with relaxation time from \cref{eq:tau-shear-general},
\begin{equation}
  \frac{\eta T}{\varepsilon+P} =
  \begin{cases}
    \eta_0 + (\eta_2-\eta_0)\,\dfrac{\mu_B}{0.2~\mathrm{GeV}}, & \mu_B \le 0.2~\mathrm{GeV},\\[3mm]
    \eta_2 + (\eta_4-\eta_2)\,\dfrac{\mu_B-0.2~\mathrm{GeV}}{0.2~\mathrm{GeV}}, & 0.2 < \mu_B < 0.4~\mathrm{GeV},\\[3mm]
    \eta_4, & \mu_B \ge 0.4~\mathrm{GeV},
  \end{cases}
  \qquad
  \tau_\pi = b_\pi\,\frac{\eta}{\varepsilon+P}.
  \label{eq:setup-shear}
\end{equation}
The different $\eta$ coefficients are tuned to reproduce the experimental charged particle $v_n\{2\}$ and $v_n\{3\}$ across the different energies, and the values used can be found in \cref{tab:setup-transport}.

The bulk viscosity is taken as the general expression of \cref{eq:general_bulk}, with relaxation time given by \cref{eq:tau-bulk-general},
\begin{equation}
  \frac{\zeta T}{\varepsilon+P} = A\left(\frac{1}{3}-c_s^2\right)^{p},
  \qquad
  \tau_\Pi = b_\Pi\,\frac{\zeta}{\left(\frac{1}{3}-c_s^2\right)^{p}(\varepsilon+P)}.
  \label{eq:setup-bulk}
\end{equation}
The $A$ parameter is chosen to reproduce the pion mean transverse momentum. The $p$ parameter has almost no effect on the observables, but it can change the numerical stability, and the same applies for $b_\Pi$. The parameters chosen are shown in \cref{tab:setup-transport}, together with the second-order transport coefficients, which are chosen as the Minimum Israel-Stewart set of \cref{eq:min-israel-stewart}.

\begin{table*}[h!]
  \centering
  \captionsetup{font=footnotesize}
  \caption[Transport coefficients table]{Coefficients of the transport setup used in the CP scenarios, including the second-order ones.}
  \label{tab:setup-transport}
  \begin{tabular*}{\textwidth}{@{\extracolsep{\fill}} ll ll @{}}
    \toprule
    \multicolumn{2}{c}{Shear} & \multicolumn{2}{c}{Bulk} \\
    \cmidrule(lr){1-2} \cmidrule(lr){3-4}
    Coefficient & Value & Coefficient & Value \\
    \midrule
    $\eta_0$ & $0.1014$ & $A$ & $2.6$ \\
    $\eta_2$ & $0.169$  & $p$ & $2$ \\
    $\eta_4$ & $0.39$   & $b_\Pi$ & $0.25$ \\
    $b_\pi$  & $5$      & $\delta_{\Pi\Pi}/\tau_\Pi$ & $1$ \\
    $\delta_{\pi\pi}/\tau_\pi$ & $4/3$ & & \\
    $\tau_{\pi\pi}$, $\lambda_{\pi\Pi}$, $\varphi_6$, $\varphi_7$ & $0$
      & $\lambda_{\Pi\pi}$, $\varphi_1$, $\varphi_3$ & $0$ \\
    \bottomrule
  \end{tabular*}
\end{table*}

The diffusion, when turned on, is the one from holography \cite{Rougemont:2015ona}
(shown in \cref{fig:holodiff}), with the Cattaneo relaxation time of \cref{eq:tau-q-cattaneo},
\begin{equation}
  \tau_q = \frac{\kappa_{BB}}{T\,\chi_{BB} \, c_s^2},
  \label{eq:setup-diffusion}
\end{equation}
and we use the Israel-Stewart form of the diffusion equation, with $\delta_{qq} = \tau_q$.

\enlargethispage{\baselineskip}
Furthermore, we add the critical scaling for bulk and diffusion (discussed in \cref{subsubsec:critical-scaling}). Since the QvdW\,+\,holography EoS does not provide the correlation length, we estimate the ratio appearing in \cref{eq:crit-scaling-bulk,eq:crit-scaling-diffusion} by using
\begin{equation}
    \frac{\xi}{\xi_0} = \sqrt{\frac{\chi_{BB}}{\chi_{BB}^{\mathrm{nc}}}},
    \label{eq:setup-xi}
\end{equation}
where $\chi_{BB}$ is read from the EoS table and $\chi_{BB}^{\mathrm{nc}}$ is calculated numerically by removing the critical structure in $\chi_{BB}$.

\subsection{Switching and particlization}\label{subsec:diff-switching-particlization}

We choose a constant switching energy density of $\varepsilon_{\mathrm{switching}} \approx 0.258~\mathrm{GeV/fm}^3$, which is equivalent to $\varepsilon(T = 150~\mathrm{MeV}, \mu_B = 0~\mathrm{MeV})$ in the chosen EoS.  The QvdW\,+\,holography EoS does not have $S$ and $Q$ charges and does not keep track of any chemical potential related to those. Thus -- to ensure strangeness neutrality and the correct charge ratios in the final particles --  for a given $\varepsilon,n_B$ in the surface, we recalculate the chemical potential and temperatures using the QvdW-HRG EoS to enforce $n_S = 0$ and $n_Q = 0.4\, n_B$. Additionally, when sampling baryons, we use the shifted potential caused by the interactions in the QvdW-HRG model (described in \cref{eq:qvdw}) to ensure that the sampled particles and the matched QvdW-HRG are describing the hadronic system. 

We perform $N_s = 500$ samples for each switching surface, and we use the Grad (14-moment) formalism for the shear, bulk, and diffusion $\delta f$ corrections. After sampling, the particles go through the full \smsh{} simulation, which includes the extra resonances to account for the $5\pi \to p\, \bar p$ process, which is needed to conserve baryon charge.

\section{Thermodynamic trajectories}\label{sec:thermodynamic-trajectories}

\begin{figure}[h!]
\centering
  \captionsetup{font=footnotesize}
\includegraphics[width=0.95\textwidth]{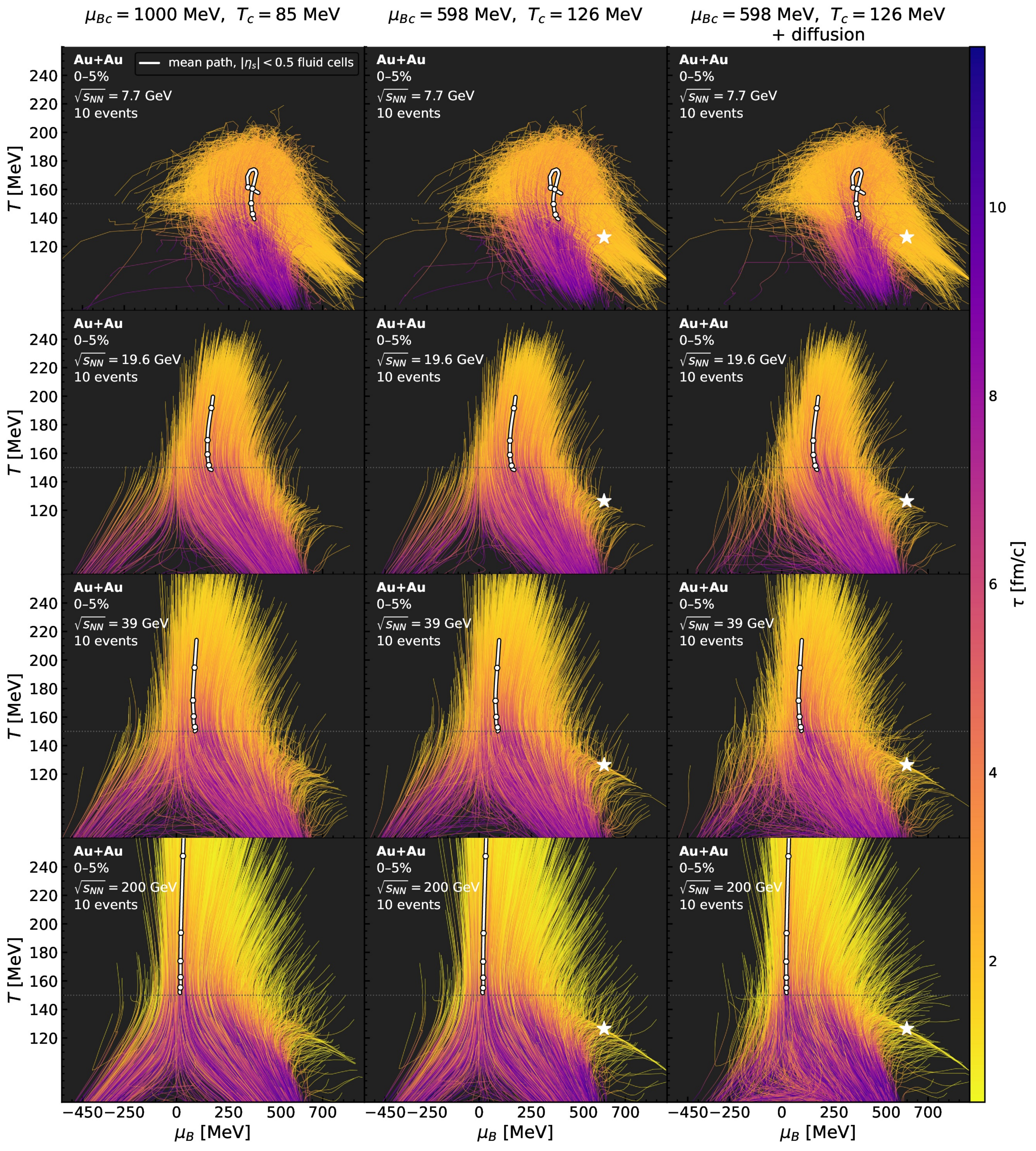} %
\caption[Trajectories of fluid cells in the $(\mu_B, T)$ plane]{Trajectories of fluid cells in the $(\mu_B, T)$ plane for the three scenarios and several energies, colored by simulation time, with the event-averaged path in white. The different rows are the different energies, the different columns are the different scenarios.}
\label{fig:diff-traj}
\end{figure}

The first output that we can analyse is how the fluid behaves near the critical point and how the diffusion affects the fluid trajectory. Since the SPH is a Lagrangian method, we can track the evolution of each SPH particle in the phase diagram. We track the SPH particles of 10 different events for different energies, and plot their movement across the phase diagram during the dynamical evolution for $4$ different beam energies and all spatial rapdities in \cref{fig:diff-traj}. The first column shows the trajectories in the absence of the critical point, the middle one with the critical point and the last one with the critical point and diffusion.

First, we compare the first row, which contains the $\sqrt{s_{NN}} = 7.7$~GeV events. It is possible to see that, due to the lower energy, the trajectories are all shifted to positive chemical potential, reaching up to $\mu_B \approx 800~\mathrm{MeV}$. We can also note that a considerable number of trajectories pass through the critical point and the first-order phase transition, most of them at early times (indicated by the colormap). However, the average trajectory (shown in white) at mid-rapidity is not that close to the critical point\footnote{The re-heating and loop in the trajectory is caused by the source terms, which are dumping energy and charge in the initial timesteps.}. The diffusion effects are hard to see, since the shifted trajectories are at the centre of the phase diagram, but some effects on the average trajectory can be observed, where diffusion moves the end towards lower $\mu_B$ values.  

As we increase the energy, we see that the trajectory's initial temperature increases, while the average $\mu_B$ moves to zero. The diffusion effects also become clearer as the energy increases since the high chemical potential regions get less crowded. By looking at the third column, we see that the diffusion slightly distorts the shape of the trajectory plot and moves the system to zero chemical potential. Moreover, we note that fewer trajectories reach the critical region as the energy increases, but even for $\sqrt{s_{NN}} = 200$~GeV some trajectories are going through the first-order line. As we will see later in \cref{subsec:diff-switching-surfaces}, these regions are related to high $|\eta_s|$ SPH particle trajectories.  

For these energies, where the number of trajectories is lower around the critical point, its effect and the first-order line effects become clearer on the trajectories. It is possible to see, when comparing the first and the second column, that the trajectories tend to clump in the first-order and critical region, making them bend slightly at the critical point. However, no clear critical lensing effect is observed, which would require an adjustable strength of the critical region (as discussed in \cite{Dore:2022qyz}).

\begin{figure}[h]
\centering
\captionsetup{font=footnotesize}
\includegraphics[width=\textwidth]{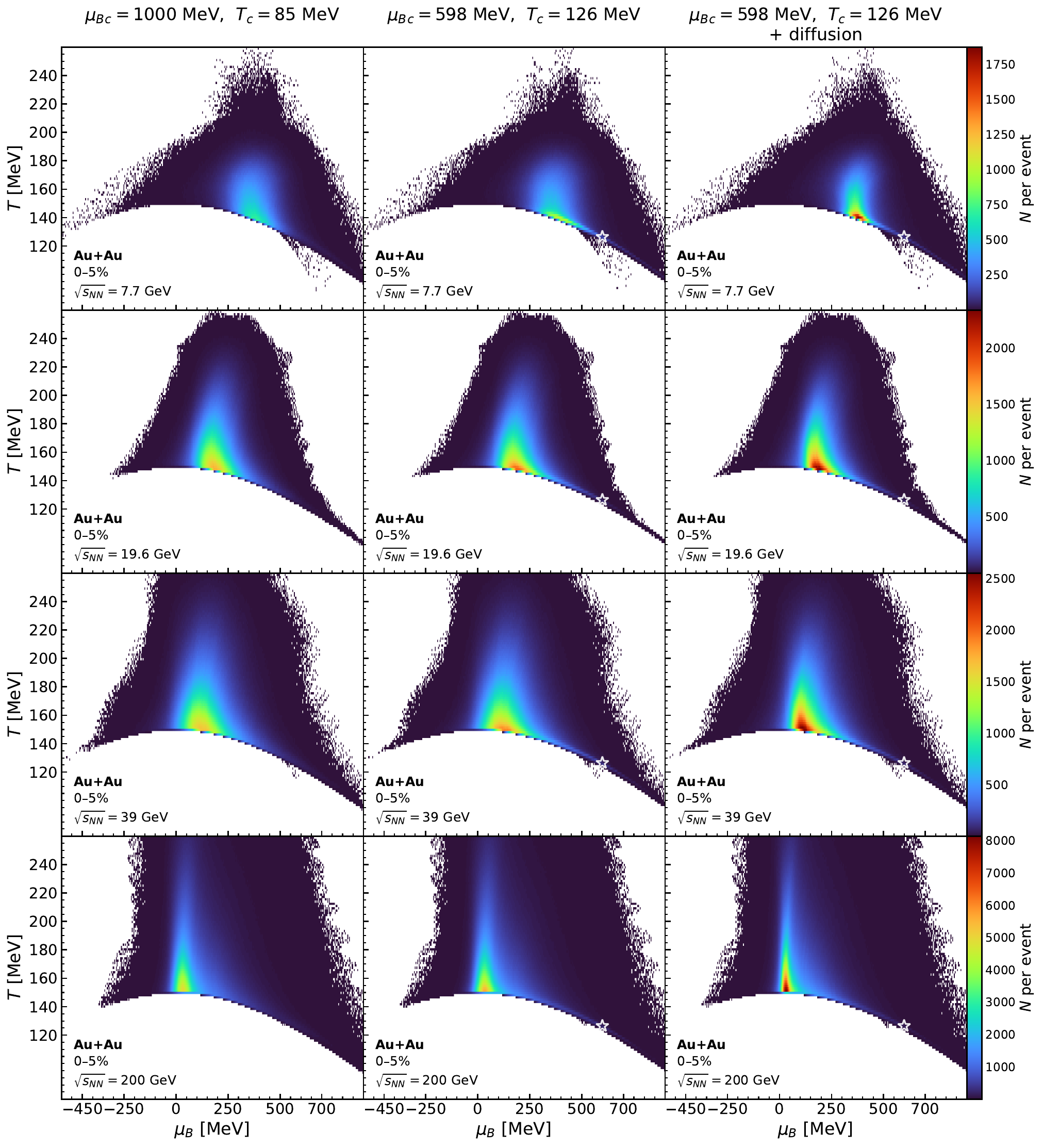} %
\caption[Density of fluid cells in the $(\mu_B, T)$ plane during the evolution]{Density of fluid cells in the $(\mu_B, T)$ plane during the evolution. The different rows are the different energies, the different columns are the different scenarios.}
\label{fig:diff-heat}
\end{figure}

In \cref{fig:diff-heat} we plot the $2$D histogram of the SPH particles in the $T,\mu_B$ plane across all time steps from the same events from \cref{fig:diff-traj}. This is calculated by reading the SPH particles' $T,\mu_B$ for every time step and for all events, and binning them in the $T,\mu_B$ plane if the energy is above the switching energy. Thus, the bright regions on the plot indicate where the SPH particles concentrate and spend more time in their evolution. 

By looking at the first row for $\sqrt{s_{NN}} = 7.7$~GeV and the first two columns, we can clearly see that the critical point increases the particle density in the critical region right after the critical point line as well as at the first-order line. The third column shows the diffusion effects, and we can see that it compresses the light blue region into a narrower $\mu_B$ range, but removes particles from the first-order line.  As the energy increases, we can see that the time spent near the critical point decreases, and for $\sqrt{s_{NN}} = 200$~GeV the first two columns are almost identical. The diffusion effect is similar for all the energies, reducing the spread in $\mu_B$.

\subsection{Switching surfaces}\label{subsec:diff-switching-surfaces}

\begin{figure}[h]
\centering
\captionsetup{font=footnotesize}
\includegraphics[width=0.86\textwidth]{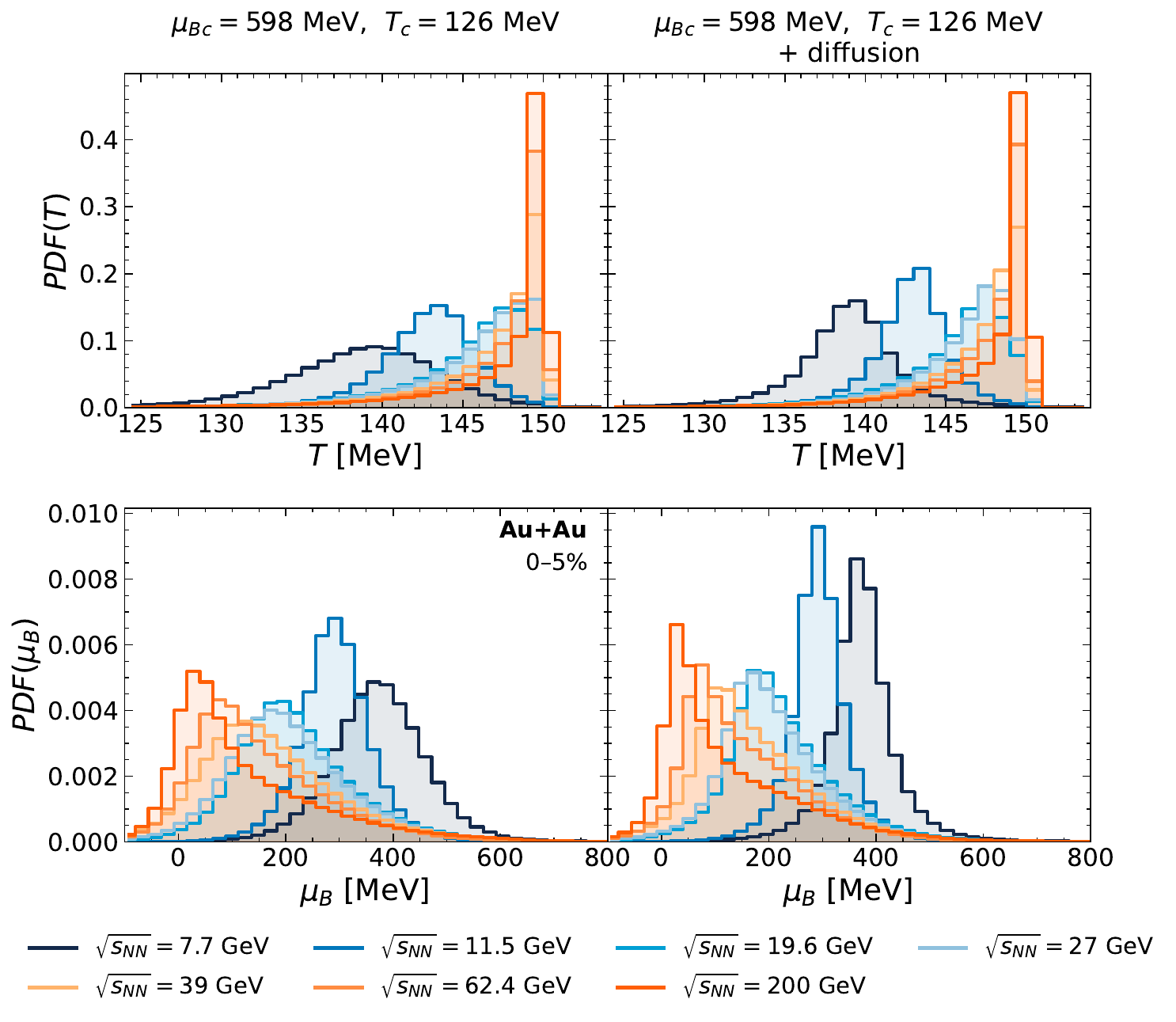} %
\caption[Switching surface probability distributions of $T$ and $\mu_B$]{Probability distributions of $T$ and $\mu_B$ on the switching surface for the critical scenario. The top panels show the temperature distribution and the bottom one the chemical potential distribution. The different columns compare the with- and without-diffusion scenarios.}
\label{fig:diff-switching-pdf}
\end{figure}

Next, we also analyse the switching surfaces produced by the hydrodynamic stage. In \cref{fig:diff-switching-pdf} we plot the probability distribution function in $T$ and $\mu_B$ on the switching surface.

In \cref{fig:diff-switching-pdf}, it is possible to see that as the energy decreases, the average $\mu_B$ gets higher and the $T$ distribution gets wider. By looking at the second column, we can check the effects of diffusion on the surface. The average value of the distributions remains more or less the same, but diffusion makes the distribution thinner with a more well-defined peak.

\begin{figure}[h!]
\centering
\captionsetup{font=footnotesize}
\includegraphics[width=0.9\textwidth]{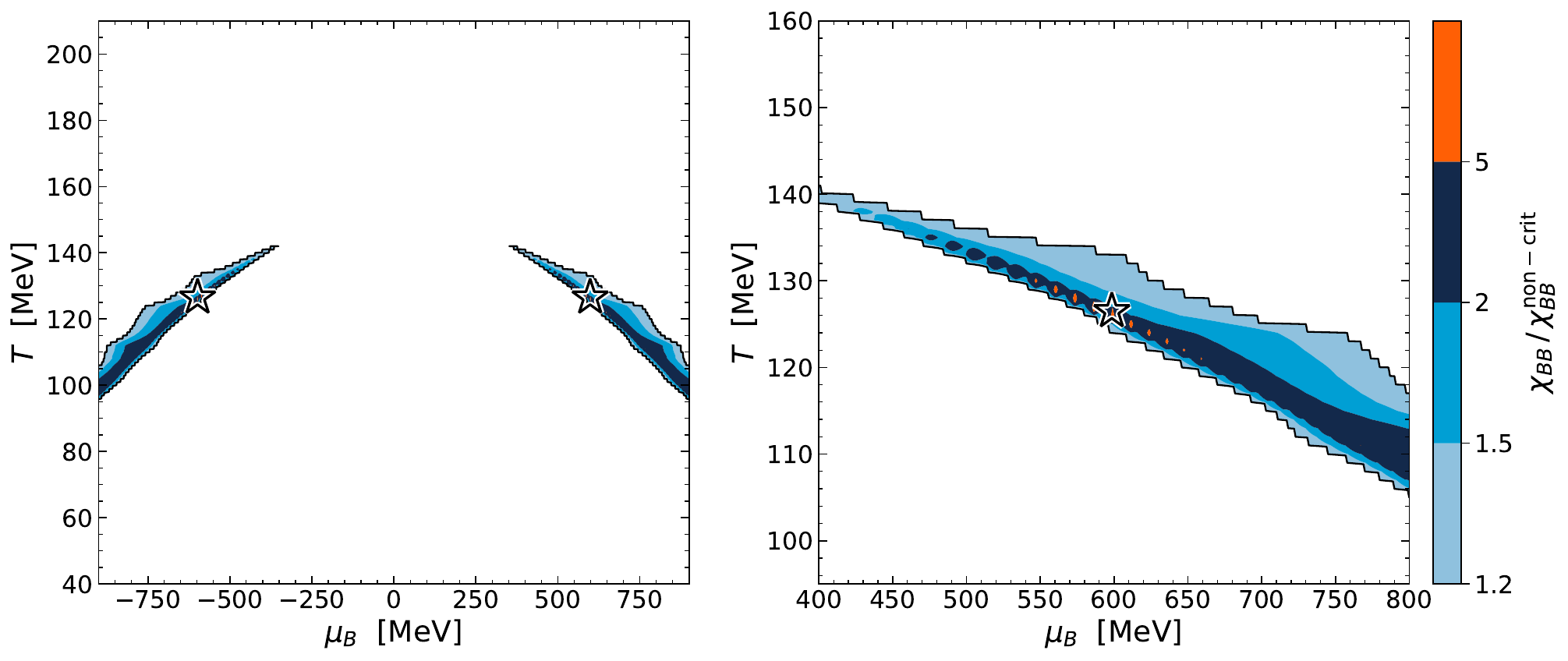}
\caption[$\chi_{BB}$ enhancement region]{Figure showing the regions of the phase diagram where $\chi_{BB}$ is enhanced by at least $20\%$. SPH particles that are in these regions of the phase diagram are considered Near-CP. On the left-hand side, the full diagram is shown; on the right-hand side, we show a zoom in the critical region.}
\label{fig:cp-region}
\end{figure}

\begin{figure}[h!]
\centering
\captionsetup{font=footnotesize}
\includegraphics[width=0.9\textwidth]{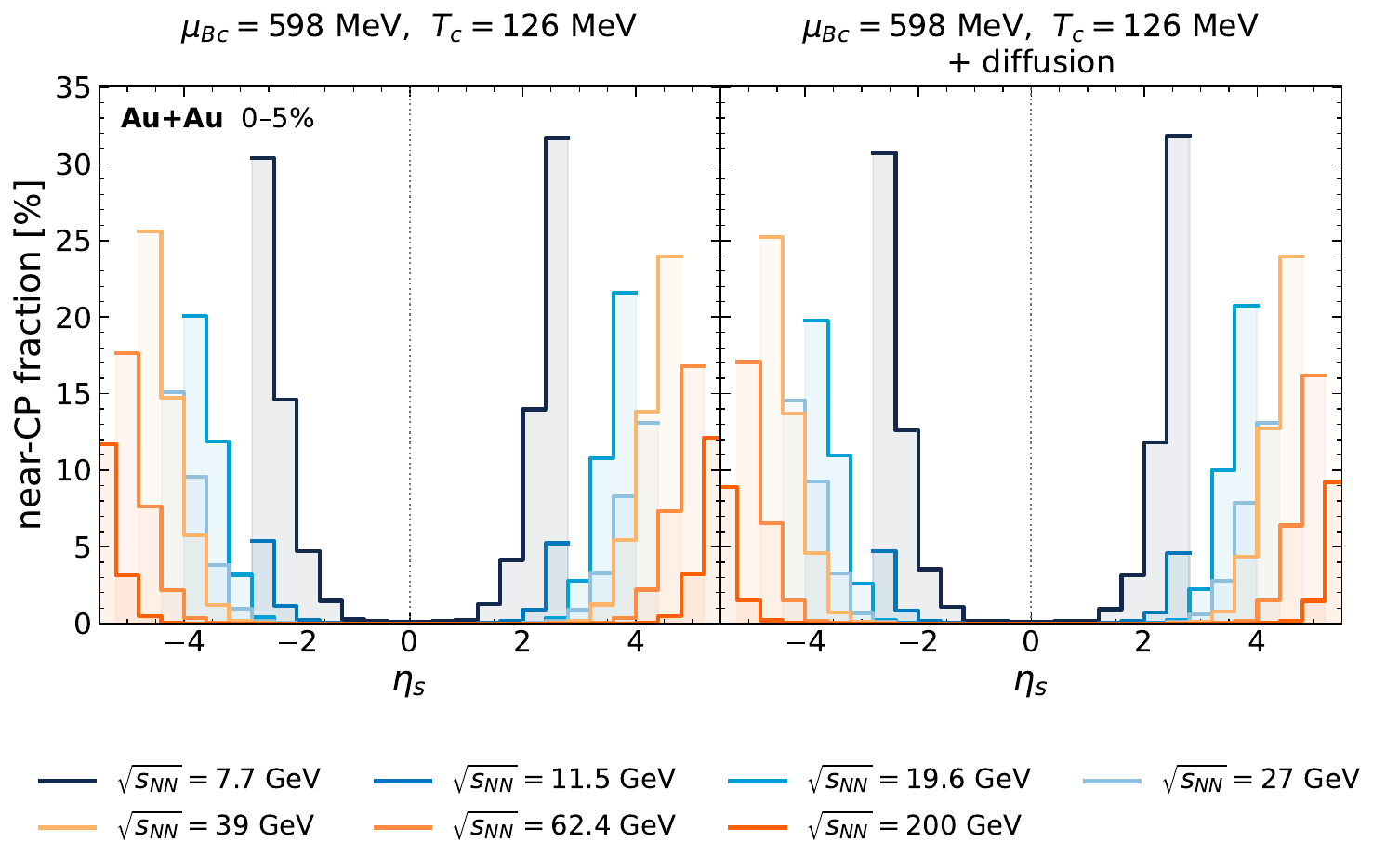}
\caption[Near-critical-point fluid elements]{Space-time rapidity of the switching-surface cells close to the critical point, without (left) and with (right) diffusion.}
\label{fig:diff-near-cp-eta}
\end{figure}

We also check how close the cells are to the critical point in the switching surface. For this, we check the percentage of fluid pieces that have at least a $20\%$ enhancement in $\chi_{BB}$ (excluding the QvdW-HRG critical point region), and define them as ``Near-CP''. This region is illustrated in \cref{fig:cp-region}.

In \cref{fig:diff-near-cp-eta}, we plot the Near-CP fraction as a function of the spatial rapidity. In the figure, it is possible to observe that for all energies, there is no Near-CP fluid at mid-rapidity. For $\sqrt{s_{NN}} = 7.7$~GeV, the peak is around $|\eta_s| \approx 2$, where about $30\%$ of the cells are in the critical region. As the energy increases, we can see that the peak fraction decreases and moves more to the forward/backward spatial rapidities. However, even for $\sqrt{s_{NN}} = 200$~GeV we still see around $\sim 12\%$ of the particles in this region for $|\eta_s| \sim 4.5$. When comparing with the diffusion scenario, we see that the picture stays the same for all beam energies.

\section{Bulk observables}\label{sec:diff-bulk-observables}

Using the simulation chain and data produced above, we first calculate the bulk observables and compare them to experimental data to validate the simulations, as well as to see the effects of the critical point and diffusion on these observables.

\begin{figure}[h!]
\centering
\captionsetup{font=footnotesize}
\includegraphics[width=0.95\textwidth]{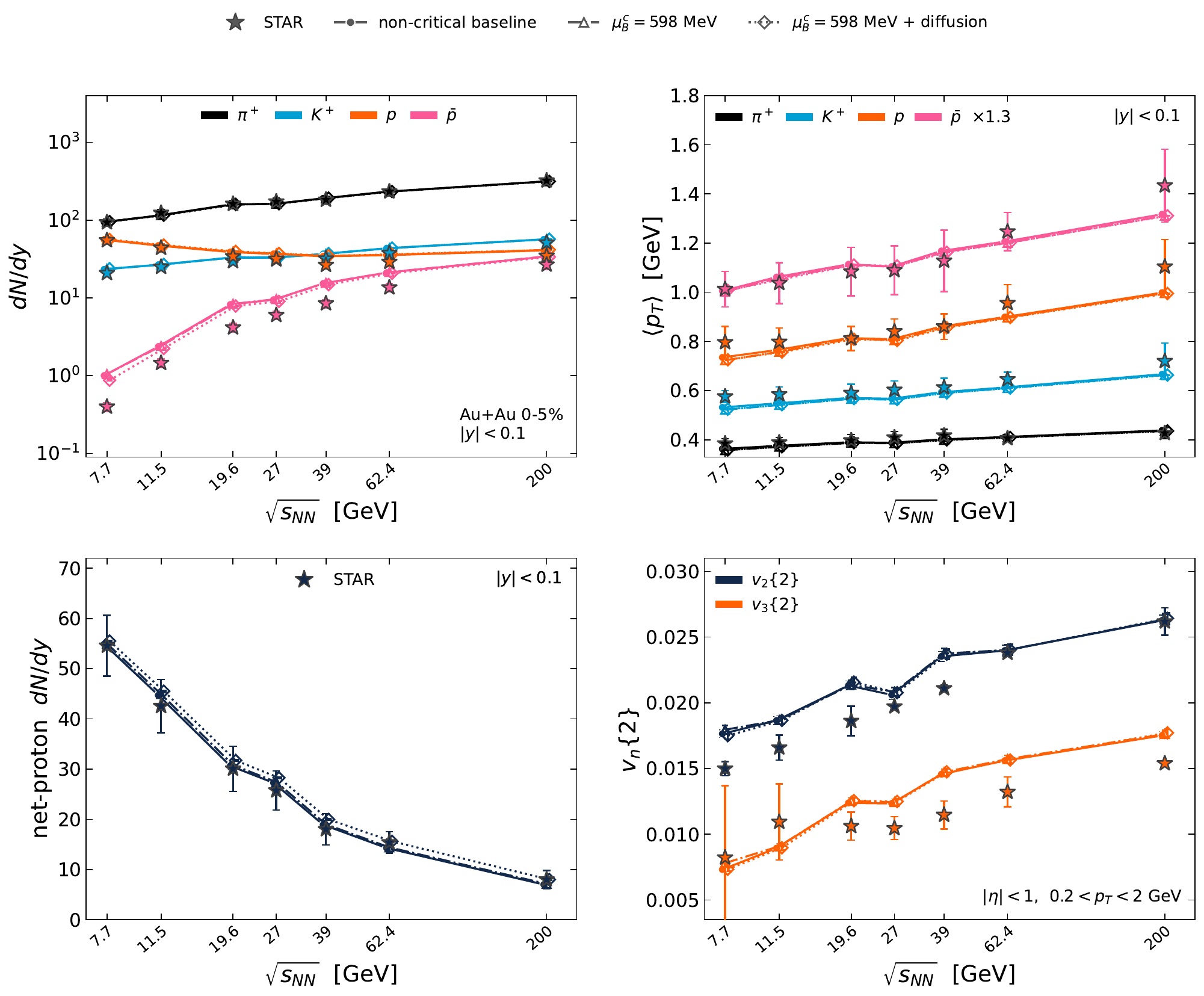}
\caption[Bulk observables]{In the figure, we compare the results from the simulation chain to the data. The data is represented by the star marker, and the different line styles are the different scenarios. On the top left, we have the identified particle multiplicities at mid-rapidity compared to STAR data from \cite{STAR:2017sal} for $7.7$--$39$~GeV and \cite{STAR:2008med} for $62.4$ and $200$~GeV, on the top right, the $\langle p_T \rangle$ for identified particles from the same measurements. The bottom left shows the net-proton multiplicity at mid-rapidity, and the bottom right shows the integrated flow $v_n\{2\}$ and $v_n\{3\}$ compared to \cite{STAR:2017idk} for $v_2\{2\}$ and \cite{STAR:2016vqt} for $v_3\{2\}$. The $p$ and $\bar p$ data from STAR include the particles produced by weak decays, which are added in a post-processing step.}
\label{fig:integrated-obs} 
\end{figure}

In \cref{fig:integrated-obs} we compare the integrated observables to STAR data. In the top left, we see the identified particle multiplicities at mid-rapidity. It is possible to see that the chosen parametrization has excellent agreement for the $\pi^+$, $ K^+$, and $p$ multiplicities, and no effect of diffusion or the critical point can be seen. For $\bar p$, the model describes the data for higher energies, and starts to deviate as the energy decreases. The deviations are small, and it is possible to see that the diffusion has a small effect for the lower energies and helps approach the data. On the bottom left, the net-proton multiplicity is shown, where we observe the match between the experimental data and the simulation model as well as the effect of diffusion, which increases the net proton at mid-rapidity for all energies by $\sim 0.5$ units on average. The $\langle p_T \rangle$ panel on the top right also shows excellent agreement with data, and no visible effects of the critical point or the diffusion can be seen. The bottom right figure shows the charged particle integrated flow. There, we observe that the model has an overall good agreement with experimental data; however, it overestimates $v_2\{2\}$ for lower energies and $v_3\{2\}$ for higher energies.  For $\sqrt{s_{NN}} = 7.7$~GeV, where protons are a high fraction of the charged particles at mid-rapidity, we see small effects caused by the diffusion and the critical point, which are not large enough to distinguish the curves. 

\begin{figure}[h!]
\centering
\captionsetup{font=footnotesize}
\includegraphics[width=1\textwidth]{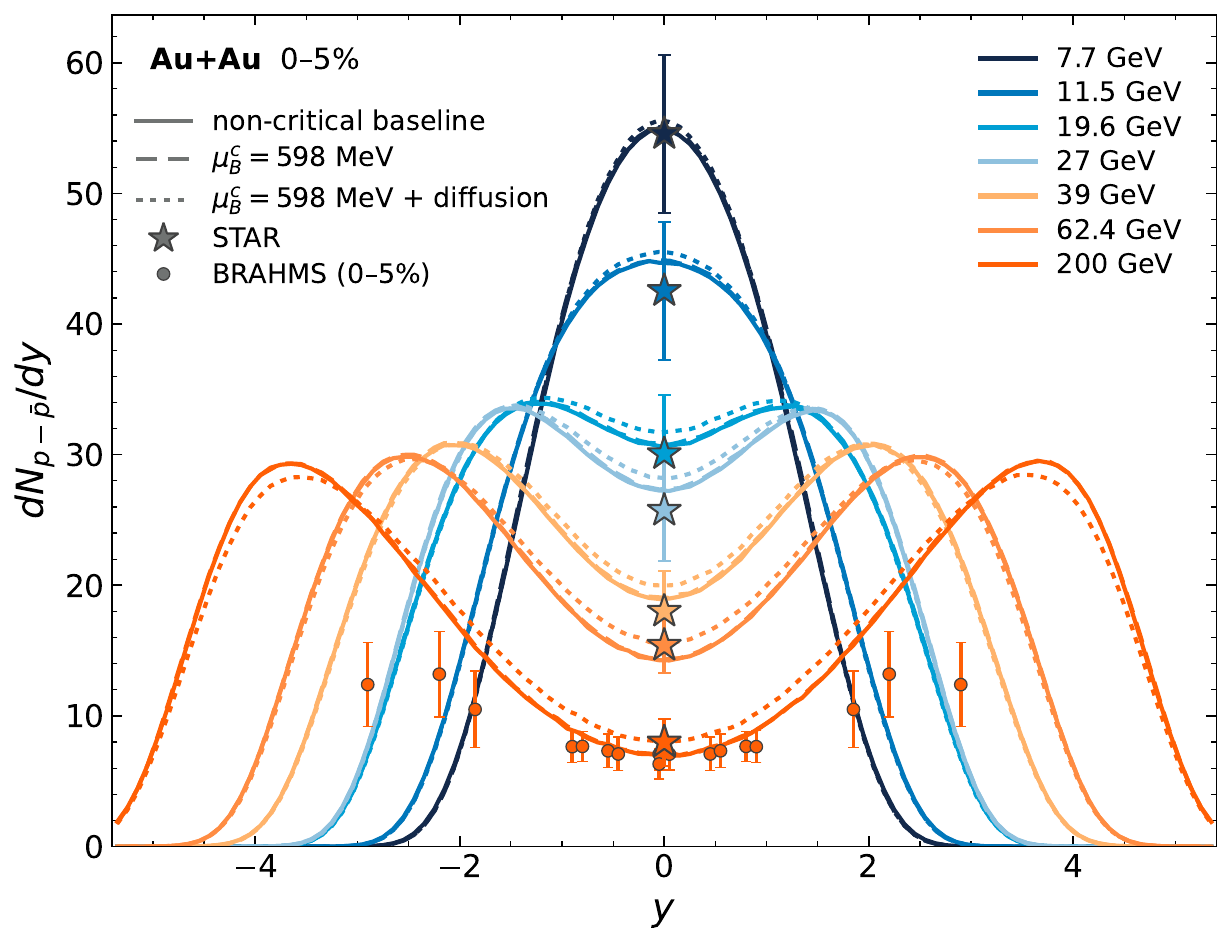}
\caption[Net-proton distribution]{Figure showing the net-proton $dN/dy$ as a function of the rapidity $y$ for several energies. We show the curves for the three scenarios, experimental data from STAR for mid-rapidity (\cite{STAR:2017sal} for $7.7$--$39$~GeV, \cite{STAR:2008med} for $62.4$ and $200$~GeV) and from BRAHMS (\cite{BRAHMS:2003wwg}).}
\label{fig:net-proton-dndy} 
\end{figure}

\Cref{fig:net-proton-dndy} shows the net-proton distribution as a function of rapidity for the different scenarios. Here it is possible to see the agreement with the experimental data for all energies at mid-rapidity as well as the good agreement with BRAHMS data for the most central rapidities at $\sqrt{s_{NN}} = 200$~GeV. At large forward and backward rapidities, the model overshoots the proton production. Here the diffusion effects are clearer, where it is possible to see that the mid-rapidity net proton increases by moving the charge from the forward/backward regions to the central one.

\begin{figure}[h!]
\centering
\captionsetup{font=footnotesize}
\includegraphics[width=\textwidth]{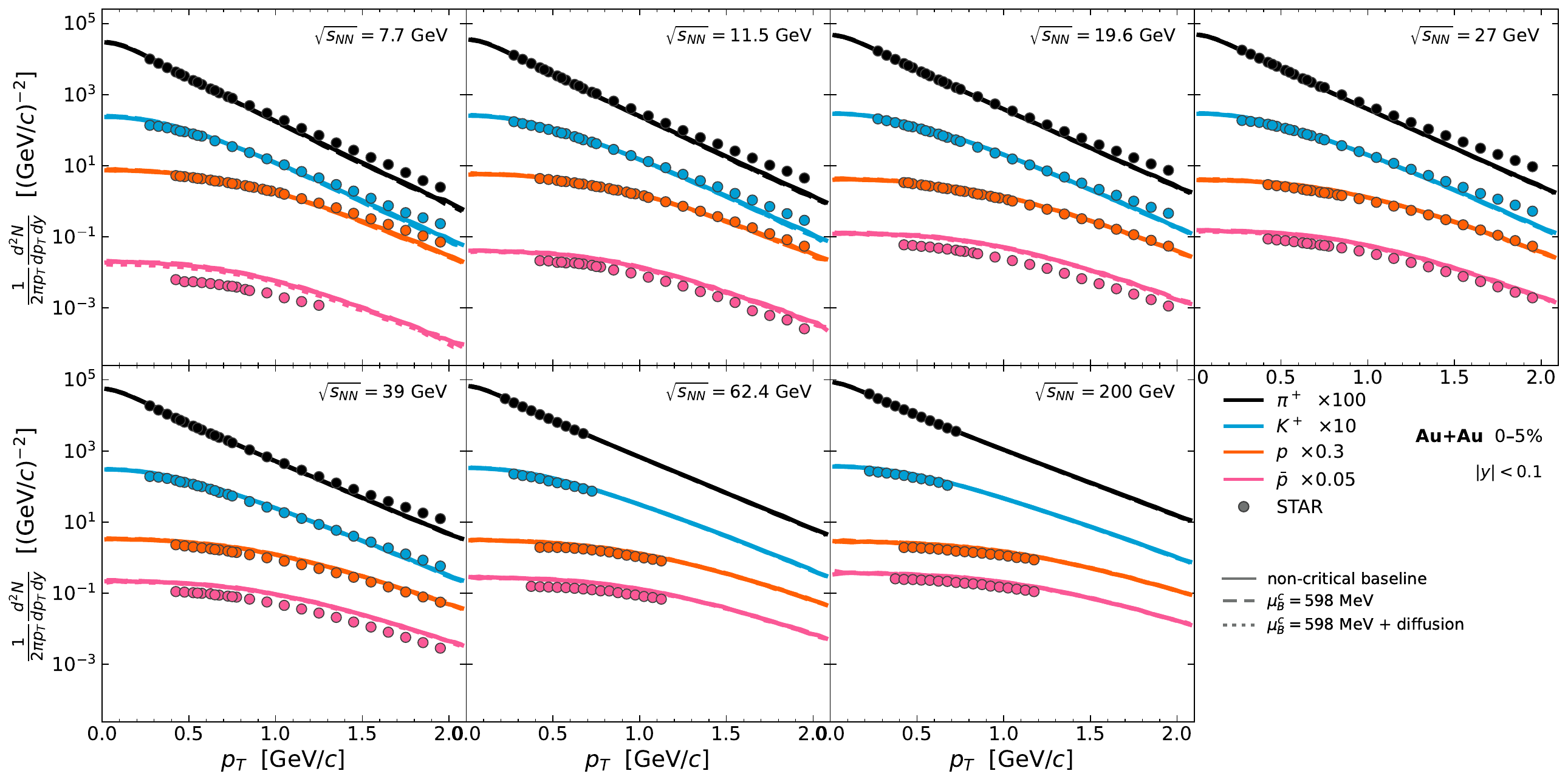}
\caption[Identified spectra]{In the figure, we compare the results from the simulation chain to the data for the differential $p_T$ spectra at mid-rapidity. The $\pi^+$, $p$ and $\bar p$ data are taken from \cite{STAR:2017sal} for $7.7$--$39$~GeV and \cite{STAR:2008med} for $62.4$ and $200$~GeV; the $K^+$ data taken from \cite{STAR:2017sal} for $7.7$--$39$~GeV, \cite{STAR:2008med} at $62.4$~GeV and \cite{STAR:2003jwm} at $200$~GeV. Each species is scaled by the factor given in the legend.}
\label{fig:identified-spectra} 
\end{figure}

In \cref{fig:identified-spectra} we compare the model and experimental data for the differential $p_T$ spectra for identified particles. We see excellent agreement for $\pi^+$ and $K^+$ in the low $p_T$ region, but it starts to deviate from the data in the high $p_T$ region. The $p$ spectrum matches the data in shape, but it is up to $33\%$ above the data at the highest energies. For $\bar p$, we see a qualitative agreement in shape, but an overall overproduction that decreases with energy. The diffusion effects are small but slightly visible on $\bar p$ for the lower energies, reaching at most $15.5\%$ at $\sqrt{s_{NN}} = 7.7$~GeV. 

With the chain validated and reproducing the main observables, we proceed to the cumulant calculation.

\section{Cumulant calculation method}\label{sec:cumulant-method}

For calculating cumulants, a substantial amount of statistics is necessary. This scales with the cumulant order, since higher-order cumulants contain information about the tails of the distribution, requiring a large amount of events to probe this region. To calculate $C_2$, around $10^3$ events\footnote{Each event corresponds to one full simulation without oversampling.} are needed, and for $C_4$, around $10^6$ are necessary \cite{Pandav:2018bdx}, and $(3+1)D$ hydrodynamic events require a large amount of computational time to be simulated.

To overcome this situation, we use the method developed in \cite{renan,Hirayama:2022jhv}, which takes advantage of the oversampling procedure. We first consider that in a hybrid simulation, the initial condition and the particlization are stochastic processes, while the hydrodynamics is fully deterministic. Therefore, the sources of fluctuations that contribute to the cumulants come from these two stochastic processes. This allows us to write the moment generating function of \cref{eq:mgf} using a two-step average
\begin{equation}
\label{eq:two-step-average}
    \langle e^{zM}\rangle_{\mathrm{events}} = \left \langle \langle e^{zM}\rangle_{\mathrm{P}} \right \rangle_{\mathrm{IC}},
\end{equation}
where $z$ is the auxiliary variable and $M$ the multiplicity.

The inner average is the average over multiple particlizations on the same initial condition, and can be modeled analytically to reduce the noise from sampling. The outer average is the average over all the initial conditions from the same centrality class.

\subsection{Acceptance corrections}\label{subsec:acceptance-corrections}

The sampling procedure assumes that all the particle emissions are independent and follow the Poisson distribution. Thus, the total baryon number varies by sample, and the sampling procedure can be thought of as done in the grand-canonical ensemble, where the particles are being exchanged with the medium. In a collision, however, the baryon number is exactly conserved, and the particles inside the acceptance are only a part of the system. The acceptance corrections restore the fluctuations of a single sample, including the effect of the conservation laws.

\subsubsection{Binomial acceptance}\label{subsubsec:binomial-acceptance}

By assuming that the particles are emitted independently\footnote{Decays can also induce correlations, but they are neglected in this work.}, it is possible to model the distribution of particles originating from the same switching surface as a binomial, with the probability of being inside the phase space window given by
\begin{equation}
\label{eq:binomial-probability}
    \alpha = \frac{\bar M}{M^{\mathrm{tot}}},
\end{equation}
where $\bar M$ is the (averaged over samples) multiplicity inside the desired phase space window, and $M^{\mathrm{tot}}$ is the (averaged over samples) total multiplicity. Thus, the inner average can be written as
\begin{equation}
    \langle e^{zM}\rangle_{\mathrm{P}} = \sum^{M^{\mathrm{tot}}}_{M=0} e^{zM} P(M^{\mathrm{tot}}, M) = \sum^{M^{\mathrm{tot}}}_{M=0} e^{zM} \binom{M^{\mathrm{tot}}}{M} \alpha^M (1-\alpha)^{M^{\mathrm{tot}}-M} = \left(1-\alpha+\alpha e^z\right)^{M^{\mathrm{tot}}},
\end{equation}
where $M$ is the number of particles inside the window. Then, rewriting using \cref{eq:binomial-probability}
\begin{equation}
    \langle e^{zM}\rangle_{\mathrm{P}} = \left(1-\alpha+\alpha e^z\right)^{\bar M / \alpha}.
\end{equation}
It is also important to notice that, even though the cumulants are calculated in a mid-rapidty slice, it depends on the full proton and anti-proton distribution though $\alpha$.

This process can be done for protons and antiprotons. For net protons, the moment generating function is obtained by using both the proton and antiproton distributions
\begin{equation}
    \left\langle e^{z(N_+ - N_-)}\right\rangle_{\mathrm{P}} = \left(1-\alpha_++\alpha_+ e^z\right)^{\bar N_+ / \alpha_+} \left(1-\alpha_-+\alpha_- e^{-z}\right)^{\bar N_- / \alpha_-},
\end{equation}
where $\bar N_+$ is the proton multiplicity inside the phase space, $\alpha_+ = \bar N_+ / N^{\mathrm{tot}}_+$, with $N^{\mathrm{tot}}_+$ being the total proton multiplicity. The quantities $\bar N_-$, $\alpha_-$ are the equivalent of $\bar N_+$ and $\alpha_+$ for antiprotons. With the moment generating functions from the inner average, it is possible to write expressions for the moments and then the cumulants as a function of the outer average. As an example, for $C_2$ of net protons:
\begin{equation}
\label{eq:c2-binomial}
    C_2^{p-\bar p}= \left \langle \left(\bar N_+ - \bar N_-\right)^2 \right \rangle_{\mathrm{IC}} -\left \langle \left(\bar N_+ - \bar N_-\right ) \right \rangle_{\mathrm{IC}}^2 + \left \langle (1-\alpha_{+}) \bar N_{+}\right \rangle_{\mathrm{IC}} + \left \langle (1-\alpha_{-}) \bar N_{-}\right \rangle_{\mathrm{IC}},
\end{equation}
where the outer average is just an average over all the initial conditions, and this can be done for all cumulants. The first two terms are the event-by-event fluctuation of the mean net-proton number, and the last two are the binomial fluctuation of a single sample. 

We also calculate the factorial cumulants $\kappa_n$ by replacing $e^z$ with $1+s$ in the generating function (as discussed in \cref{subsubsec:factorial-cumulants}). The inner average becomes
\begin{equation}
\label{eq:fact-mgf-binomial}
    \left\langle (1+s)^{M} \right\rangle_{\mathrm{P}} = \left(1+\alpha s\right)^{\bar M / \alpha}.
\end{equation}
Then, we can construct the factorial moments
\begin{equation}
\label{eq:fact-moments-binomial}
    F_n = \left\langle \left\langle M(M-1)\cdots(M-n+1) \right\rangle_{\mathrm{P}} \right\rangle_{\mathrm{IC}} = \left\langle \prod_{k=0}^{n-1} \left(\bar M - k\,\alpha\right) \right\rangle_{\mathrm{IC}}.
\end{equation}
These are used to construct the factorial cumulants. For example, 
\begin{equation}
\label{eq:kappa2-binomial}
    \kappa_2 = F_2 - F_1^2 = \left\langle \bar M^2 \right\rangle_{\mathrm{IC}} - \left\langle \bar M \right\rangle_{\mathrm{IC}}^2 - \left\langle \alpha \bar M \right\rangle_{\mathrm{IC}}.
\end{equation}
It is also possible to use the regular cumulants to construct the factorial cumulants: $\kappa_2 = C_2 - C_1$, $\kappa_3 = C_3 - 3C_2 + 2C_1$ and $\kappa_4 = C_4 - 6C_3 + 11C_2 - 6C_1$. This can then be done for protons or antiprotons by replacing $M$, $\bar M$ and $\alpha$ with $N_\pm$, $\bar N_\pm$ and $\alpha_\pm$, respectively.

\subsubsection{\texorpdfstring{Single-$\alpha$ binomial}{Single-alpha binomial}}\label{subsubsec:single-alpha-binomial}

Keeping $N^{\mathrm{tot}}_\pm$ fixed means that the binomial acceptance conserves the number of protons and the number of antiprotons separately, which can have effects on the cumulants. This is especially true for the ratio $C_3/C_1$.

An alternative to this is to formulate a binomial distribution where protons and antiprotons share a single acceptance probability,
\begin{equation}
\label{eq:alpha-combined}
    \alpha_c = \frac{\bar N_+ + \bar N_-}{N^{\mathrm{tot}}_+ + N^{\mathrm{tot}}_-},
\end{equation}
keeping the mean multiplicities $\bar N_\pm$, which will be used in \cref{fig:cumulant-ratios-single-alpha} to improve the $C_3/C_1$ ratio. 

\subsection{Bin width corrections}\label{subsec:bin-width-corrections}

The size of the system is strongly correlated with the centrality class, and even in narrow centrality classes the size fluctuations can have a strong effect on the cumulants (\cref{eq:cumu-volume}). To reduce this, STAR uses the centrality bin width correction (CBWC) \cite{Luo:2013bmi}. This correction consists of calculating the cumulants in bins of unit multiplicity inside the same centrality class and averaging them, weighted by the number of events. As an example, for $\sqrt{s_{NN}} = 7.7$~GeV the 0--5\% class consists of events with RefMult3X ranging from 471 to 621, and thus would have 151 unit bins. Since the experiment consists of millions of events, each unit bin has enough events to have precise results.

In our simulations, using unit bins would introduce too much numerical noise. Thus, instead of unit bins, we use $0.25\%$ centrality bins, which correspond on average to $\sim 15$ units for the given centrality-defining multiplicity, and are fine enough to reproduce most of the data, but have enough events for the calculations. We compare the different choices in \cref{subsec:cbwc-effects}.

\section{Conserved charge cumulants}\label{sec:diff-conserved-charge-cumulants}

Using the parametrization and the methods described above, we use the simulation chain to calculate the conserved charge cumulants for the different scenarios and compare to experimental data. The experimental data is from STAR BES-I \cite{STAR:2021iop} and BES-II \cite{STAR:2025zdq}, which are calculated in a $|y| < 0.5$ and $0.4 < p_T < 2.0$~GeV/$c$ window. In all figures shown here, the lower panels compare the critical scenarios to the non-critical baseline using 
\begin{equation}
  \Delta = \frac{X - X^{\mathrm{nc}}}{\left|X^{\mathrm{nc}}\right|},
  \label{eq:pad-relative-difference}
\end{equation}
where $X$ is the quantity shown in the upper panel for a given scenario and $X^{\mathrm{nc}}$ is the same quantity for the non-critical baseline, with uncertainties calculated directly by jackknife on this difference. For the factorial cumulants, we compare only the difference
\begin{equation}
  \delta = X - X^{\mathrm{nc}},
  \label{eq:pad-difference}
\end{equation}
since the values are close to zero, which would make the ratio diverge.

\begin{figure}[h!]
\centering
\captionsetup{font=footnotesize}
\includegraphics[width=\textwidth]{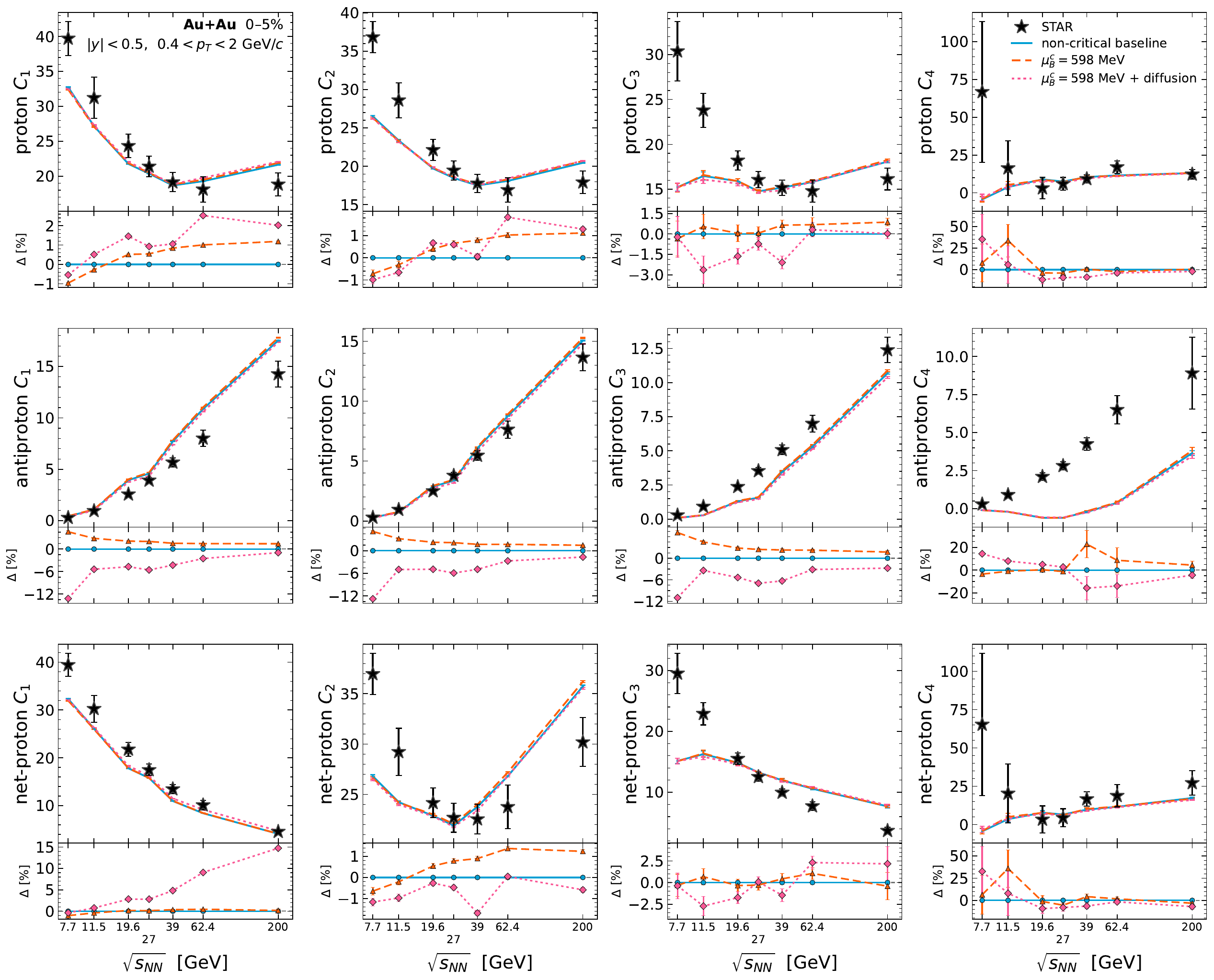} %
\caption[Net-proton, proton and antiproton cumulants]{Cumulants $C_1$ to $C_4$ of the proton (top), antiproton (middle) and net-proton (bottom) as a function of the beam energy compared to STAR data \cite{STAR:2021iop}. The different line styles represent the different scenarios. The lower panels show the relative difference to the non-critical baseline.}
\label{fig:cumulants-absolute}
\end{figure}

In \cref{fig:cumulants-absolute} we show the cumulants from $C_1$ to $C_4$ for the binomial acceptance for protons, antiprotons and net-protons. The model follows the energy dependence of the data for the three species. For protons, the model describes the data for the mid-energies and deviates from the data for the lowest and the highest energies, but captures the overall trend. The effects of the critical point are small, reaching at most $\pm 1\%$, and are present for all energies. The diffusion shows the same pattern, and affects the higher energies more, where it reaches $2\%$. The same observations can be made for proton $C_2$, where the data is described moderately well for mid-energies, and the model captures the overall behavior, and the critical point and diffusion effects are similar to $C_1$. For $C_3$, the binomial acceptance correction fails to describe the cumulant behavior, and no critical point effect is observed, while diffusion reaches $\sim -3\%$ for $\sqrt{s_{NN}} = 11.5$~GeV and $\sqrt{s_{NN}} = 39$~GeV. For $C_4$, the model describes the data except for $\sqrt{s_{NN}} = 7.7$~GeV, and any diffusion and critical point effects are compatible with the error bar.

For antiprotons, the behavior is similar for $C_1$, $C_2$ and $C_3$, where the agreement between model and data is overall good but starts to deviate for the higher energies. The effects of the critical point and diffusion are small in absolute value, but enhanced in the $\%$ plot for $\sqrt{s_{NN}} = 7.7$~GeV since the value is close to zero. When looking at the $C_4$ panel, we see that the model does not match the STAR values. 

On the scale of the upper panels, the three scenarios are on top of each other, and the differences can only be seen in the lower panels. The critical point changes the mean net-proton number by at most $1\%$. The diffusion has a larger effect: it increases the net-proton $C_1$ as the energy increases, reaching $15\%$ at $\sqrt{s_{NN}} = 200$~GeV, which is the same effect seen in \cref{fig:net-proton-dndy}, and it reduces the antiproton cumulants by $13\%$ at $\sqrt{s_{NN}} = 7.7$~GeV and by $1\%$ at $200$~GeV. For the net-proton and proton $C_2$ and $C_3$, the differences are of a few percent, and for $C_4$ they are compatible with zero for most of the energies. For net-protons $C_1$, the difference cancels for the higher energies, where the model has excellent agreement. As the energy decreases, the simulation under-predicts $C_1$. The diffusion effects are clearer for net-proton $C_1$, and increase with energy, reaching $15\%$ at the top energy. For $C_2$, the model describes the central energies and captures the overall behavior, and critical point and diffusion effects fluctuate around $1\%$. For the net-proton $C_3$, as for the proton, the model cannot describe the data, while for $C_4$ we have an excellent agreement except at $\sqrt{s_{NN}} = 7.7$~GeV. For both, the diffusion and critical point effects are compatible within the error bar. 

\begin{figure}[h!]
\centering
\captionsetup{font=footnotesize}
\includegraphics[width=\textwidth]{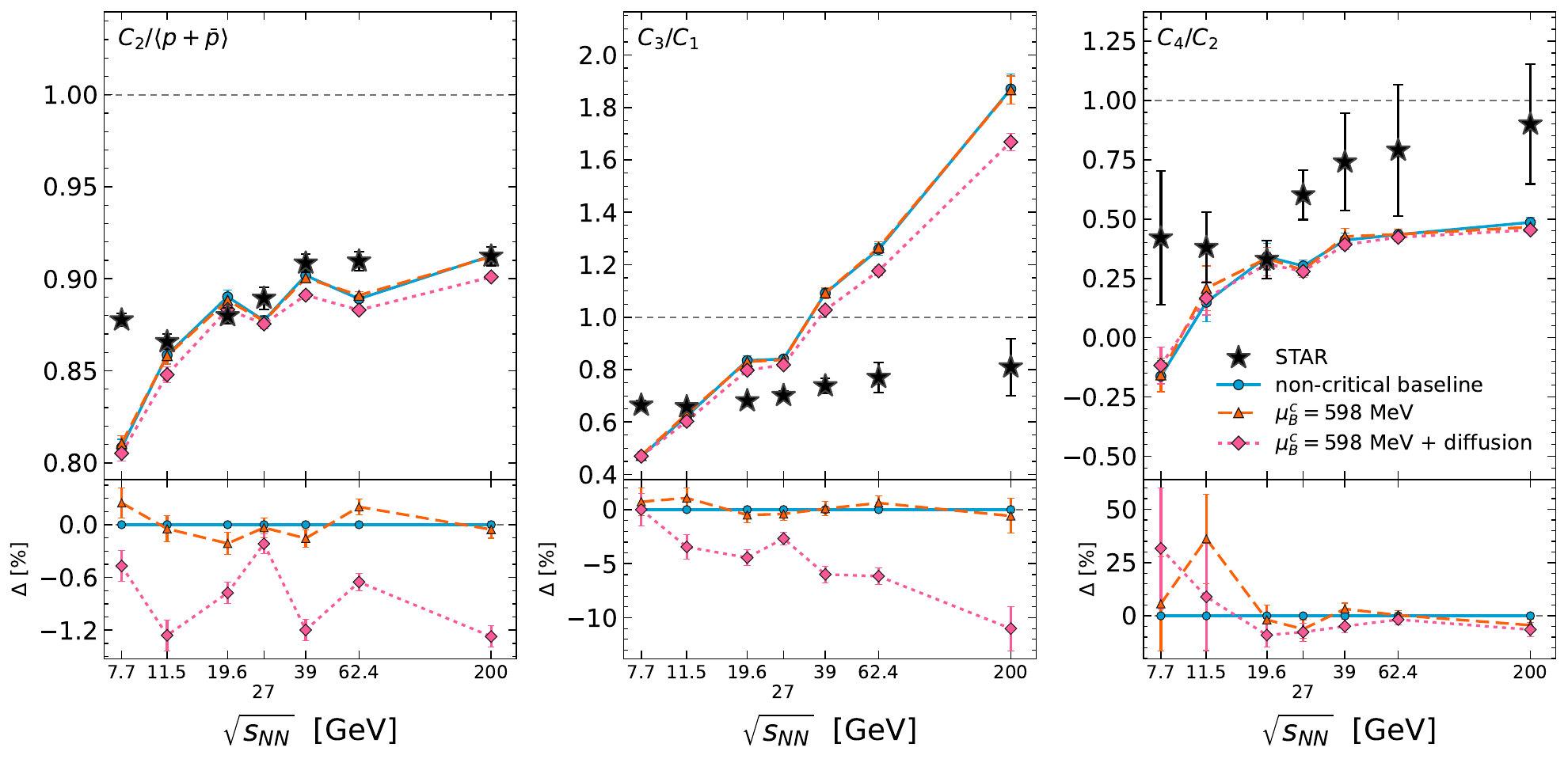} %
\caption[Net-proton cumulant ratios with the binomial acceptance]{Net-proton cumulant ratios $C_2/\langle p + \bar p\rangle$, $C_3/C_1$ and $C_4/C_2$ as a function of the beam energy for the binomial acceptance, compared to STAR data \cite{STAR:2021iop,STAR:2025zdq}. The lower panels show the relative difference to the non-critical baseline.}
\label{fig:cumulant-ratios-binomial}
\end{figure}

We also calculate the cumulant ratios, shown in \cref{fig:cumulant-ratios-binomial}, where some of the error and fluctuations cancel. We first look at the $C_2/\langle p +\bar p\rangle$ ratio, where we see that the model describes the data when there is no diffusion for all energies except the lowest one, where it fails. On this ratio, the critical point effects are small, fluctuating around $0.3\%$. The diffusion effects, on the other hand, are visible and consistently shift the ratio down, fluctuating around a $-1\%$ effect. For the $C_3/C_1$ ratios, as for $C_3$, the model cannot describe the measured behavior, but it is still interesting to observe that the diffusion effects increase with the energy, reaching $-10\%$ for $\sqrt{s_{NN}} = 200$~GeV. For the $C_4/C_2$ ratios, the simulation shows small deviation from data, and the critical point and diffusion effects are compatible in the error bars. 

\begin{figure}[h!]
\centering
\captionsetup{font=footnotesize}
\includegraphics[width=\textwidth]{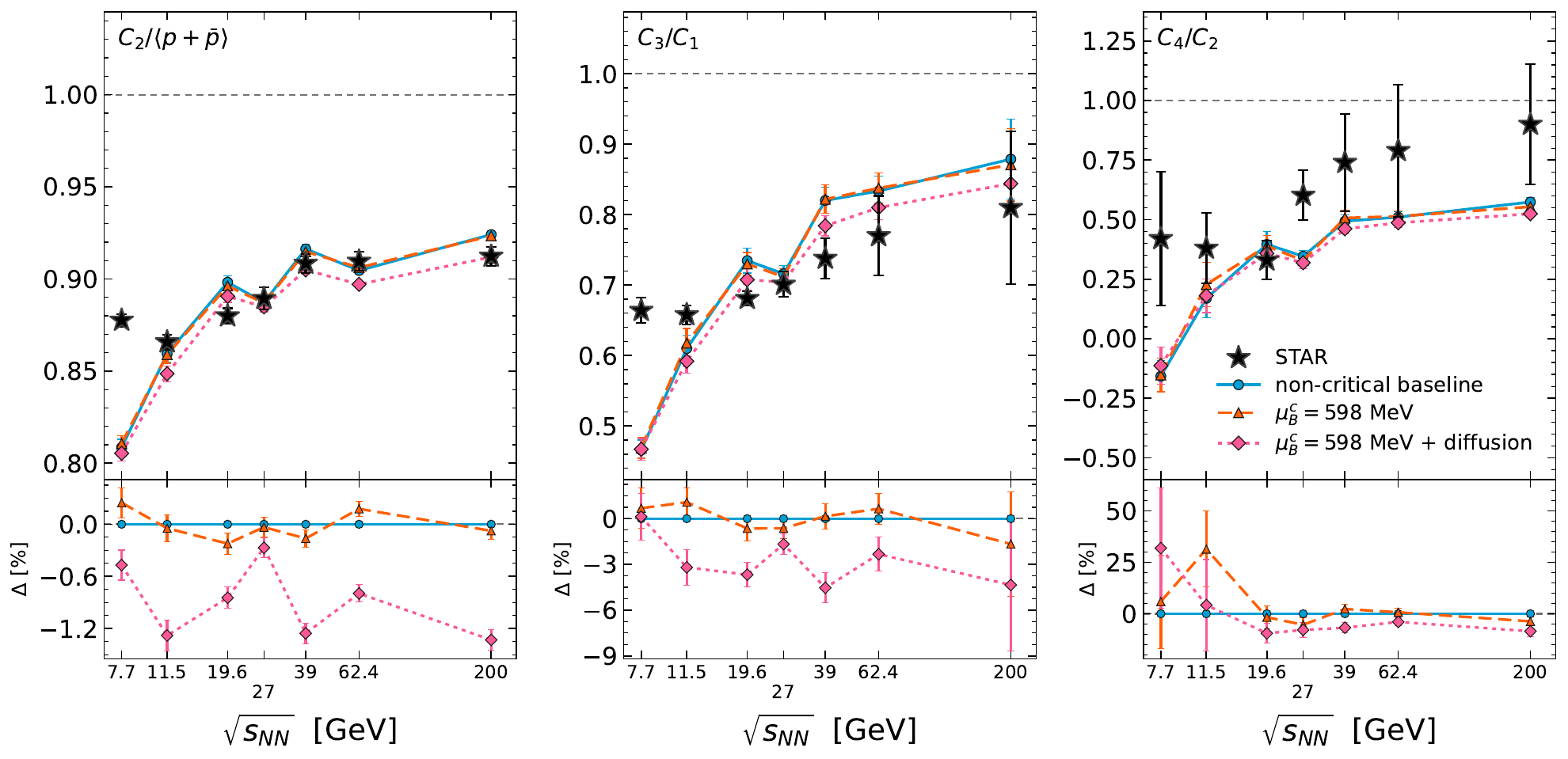} %
\caption[Net-proton cumulant ratios with the single-$\alpha$ binomial]{Net-proton cumulant ratios $C_2/\langle p + \bar p\rangle$, $C_3/C_1$ and $C_4/C_2$ as a function of the beam energy for the single-$\alpha$ binomial acceptance, compared to STAR data \cite{STAR:2021iop,STAR:2025zdq}. The lower panels show the relative difference to the non-critical baseline.}
\label{fig:cumulant-ratios-single-alpha}
\end{figure}

In \cref{fig:cumulant-ratios-single-alpha} we show the ratios calculated using a single-$\alpha$ binomial. When comparing to the binomial, we see a small shift in $C_2/\langle p + \bar p \rangle$ ratios, which improves the agreement between the diffusion case and the data. We see that the single-$\alpha$ binomial is capable of describing the  $C_3/C_1$ ratios, which was not true for the regular binomial, and slightly improves the $C_4/C_2$ ratios. The diffusion and critical point effects are the same on $C_2/\langle p + \bar p \rangle$ and $C_4/C_2$. For $C_3/C_1$, the diffusion effect decreases.

\subsection{Factorial cumulants}\label{subsec:diff-factorial-cumulants}

We also calculate the factorial cumulant ratios $\kappa_2/\kappa_1$, $\kappa_3/\kappa_1$ and $\kappa_4/\kappa_1$ for protons and antiprotons and compare to STAR data \cite{STAR:2021iop}. All of the figures show the absolute difference $\delta$ and use the binomial acceptance\footnote{The $\alpha$-binomial acceptance was tested and shows almost no difference in the factorial cumulant ratios.}. 

\begin{figure}[h!]
\centering
\captionsetup{font=footnotesize}
\includegraphics[width=\textwidth]{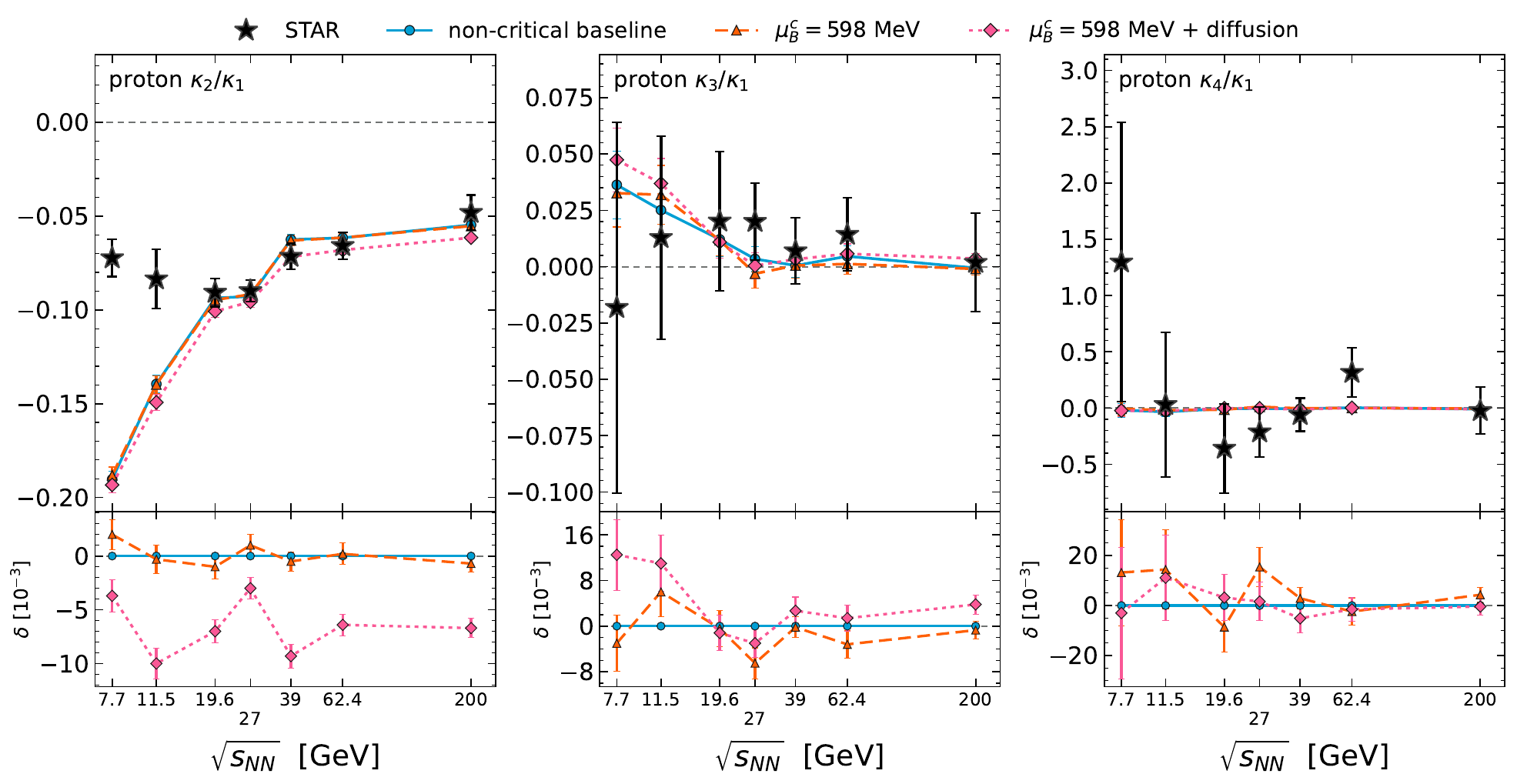} %
\caption[Proton factorial cumulant ratios with the binomial acceptance]{Proton factorial cumulant ratios $\kappa_2/\kappa_1$, $\kappa_3/\kappa_1$ and $\kappa_4/\kappa_1$ as a function of the beam energy compared to STAR data \cite{STAR:2021iop}. The lower panels show the difference to the non-critical baseline.}
\label{fig:factorial-p-binomial}
\end{figure}

\Cref{fig:factorial-p-binomial} shows the ratios for protons. On the first panel, for $\kappa_2/\kappa_1$, we see that the model reproduces the experimental data very well for intermediate and higher energies, but fails for $\sqrt{s_{NN}} = 7.7$ and $11.5$~GeV. We see no critical point effect, but a small diffusion one. For both $\kappa_3/\kappa_1$ and $\kappa_4/\kappa_1$ we are able to describe the experimental data, but found no critical point effects. When diffusion is turned on, we have a $0.016$ shift in $\kappa_3/\kappa_1$ for $\sqrt{s_{NN}} = 7.7$~GeV larger than the error bar. The other energies for $\kappa_3/\kappa_1$ and $\kappa_4/\kappa_1$ show no sensitivity to diffusion.  

\begin{figure}[h!]
\centering
\captionsetup{font=footnotesize}
\includegraphics[width=\textwidth]{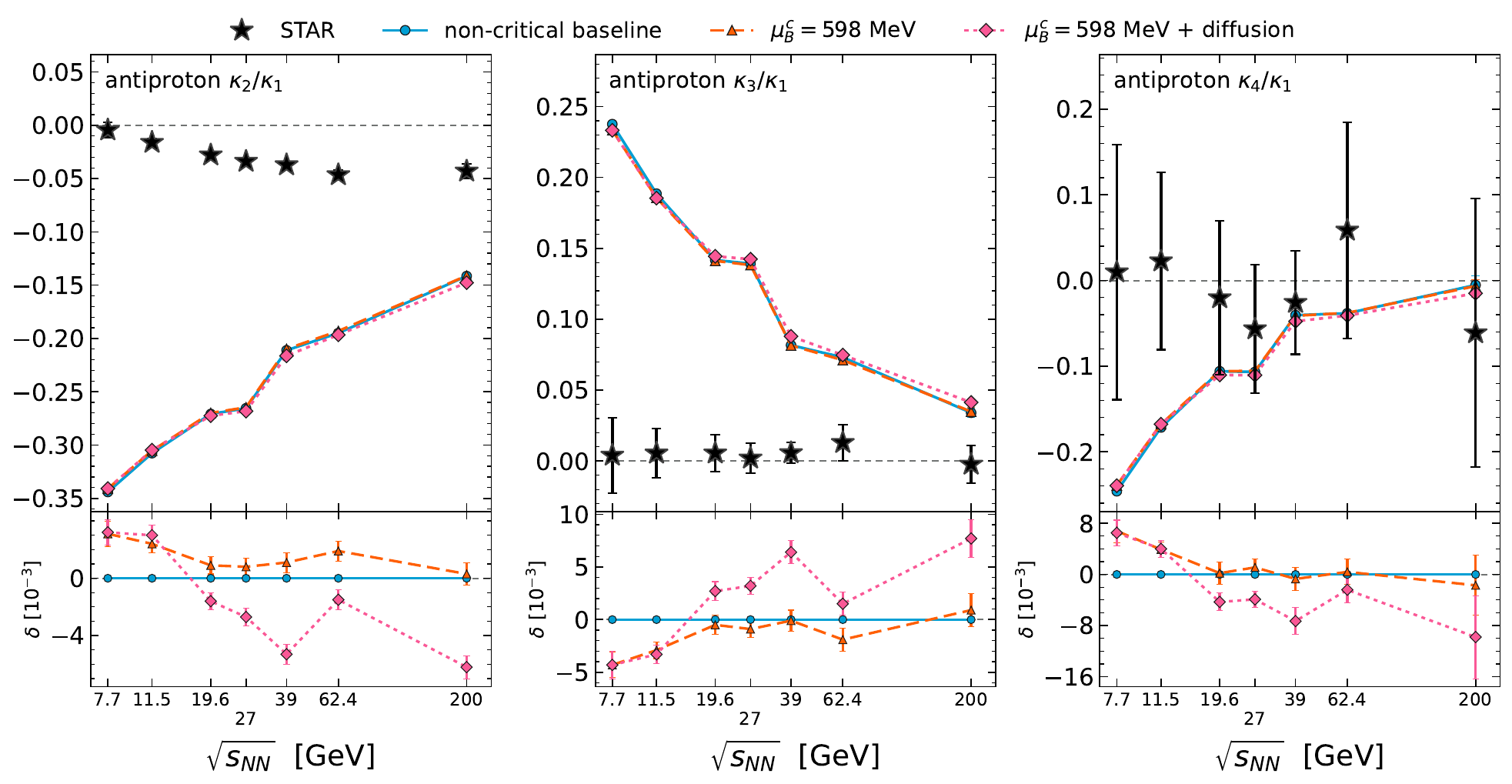} %
\caption[Antiproton factorial cumulant ratios with the binomial acceptance]{Antiproton factorial cumulant ratios $\kappa_2/\kappa_1$, $\kappa_3/\kappa_1$ and $\kappa_4/\kappa_1$ as a function of the beam energy compared to STAR data \cite{STAR:2021iop}. The lower panels show the difference to the non-critical baseline.}
\label{fig:factorial-pbar-binomial}
\end{figure}
\newpage
The antiproton ratios are shown in \cref{fig:factorial-pbar-binomial}. Here we see that the model fails for $\kappa_2/\kappa_1$ and $\kappa_3/\kappa_1$, and can only describe the intermediate to high energies in $\kappa_4/\kappa_1$. On all of the ratios, for $\sqrt{s_{NN}} = 7.7$ and $11.5$~GeV, we observe a small $0.004$ to $0.008$ difference due to the inclusion of the critical point. The diffusion also shows small effects for the intermediate and higher energies, ranging from a $0.004$ to $0.008$ difference.

\subsection{CBWC effects}\label{subsec:cbwc-effects}

\begin{figure}[h!]
\centering
\captionsetup{font=footnotesize}
\includegraphics[width=\textwidth]{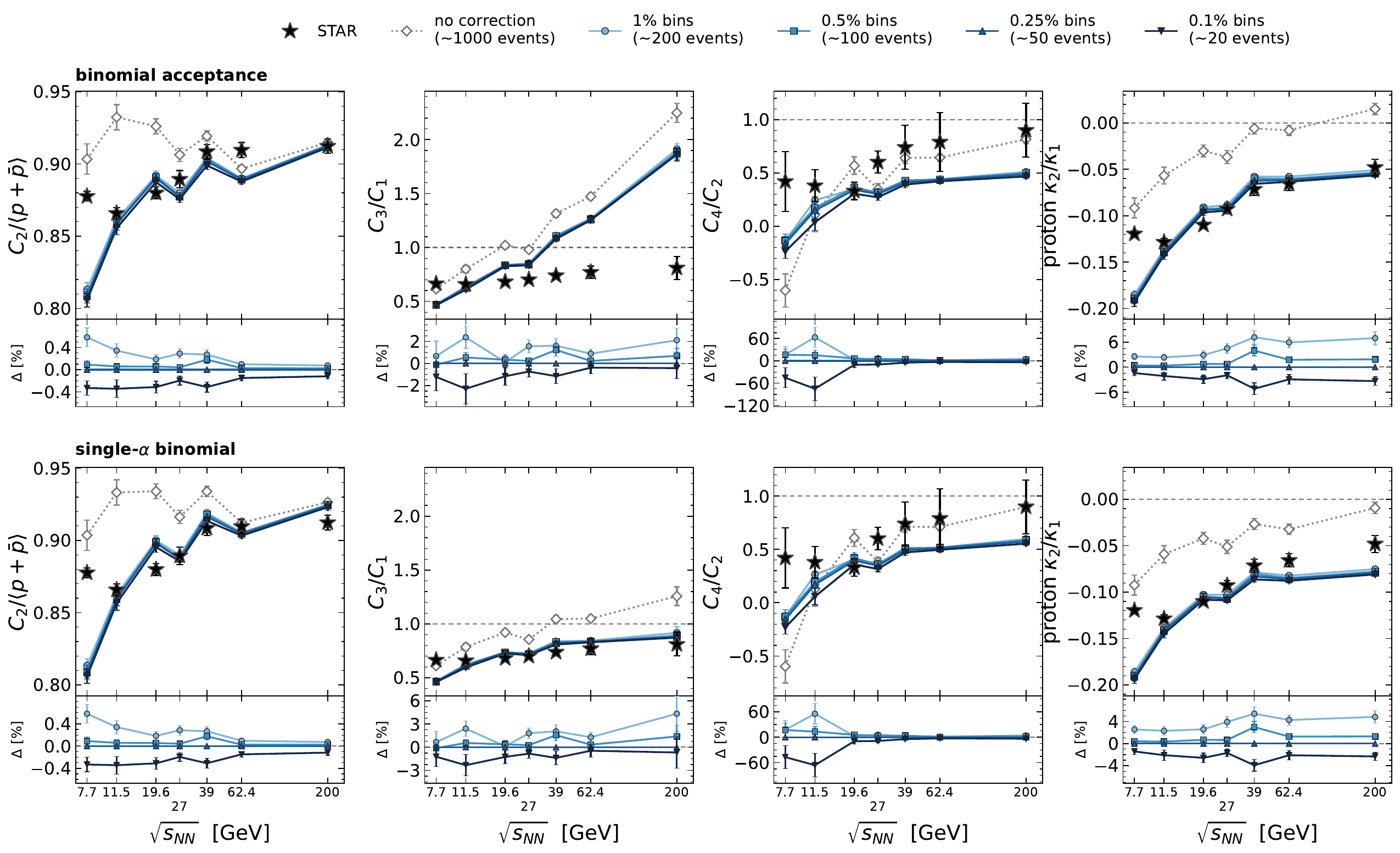} %
\caption[Effect of the centrality bin width correction]{Net-proton cumulant ratios and proton $\kappa_2/\kappa_1$ of the non-critical baseline with different centrality bins used for CBWC, compared to STAR data \cite{STAR:2021iop,STAR:2025zdq} and to the no-CBWC scenario. The top row shows the binomial acceptance, and the bottom row shows the single-$\alpha$ binomial. We also include in the legend how many events each bin has on average.}
\label{fig:cbwc-binwidth}
\end{figure}

We also check the effects of the different choices of bin-width correction explained in \cref{subsec:bin-width-corrections}. For this, we calculate the cumulants for the non-critical baseline using bins of $1\%$, $0.5\%$, $0.25\%$, and $0.1\%$, compared to the no-correction scenario. The result is shown in \cref{fig:cbwc-binwidth} for both binomial acceptance correction and single-$\alpha$ binomial.

In \cref{fig:cbwc-binwidth} we see the comparison for the net-proton cumulant ratios and proton factorial cumulant ratios. In all panels, we can see that the CBWC has the overall effect of reducing the ratio values (except for $C_4/C_2$ at $\sqrt{s_{NN}} = 7.7$~GeV), and as the bin width decreases, the ratio also decreases. However, the difference between the different CBWC bins is small. It is also possible to see that the CBWC is needed to reproduce the data, especially for the factorial cumulants.

\subsection{\texorpdfstring{$p_T$ correlation}{pT correlation}}\label{subsec:diff-pt-correlation}

We also do the critical point and diffusion comparisons for the $p_T$ correlator (discussed in \cref{subsubsec:mean-correlations}) which is also expected to be sensitive to the critical point. For this, we use the same CBWC that was done for the cumulants.

\begin{figure}[h!]
\centering
\captionsetup{font=footnotesize}
\includegraphics[width=0.75\textwidth]{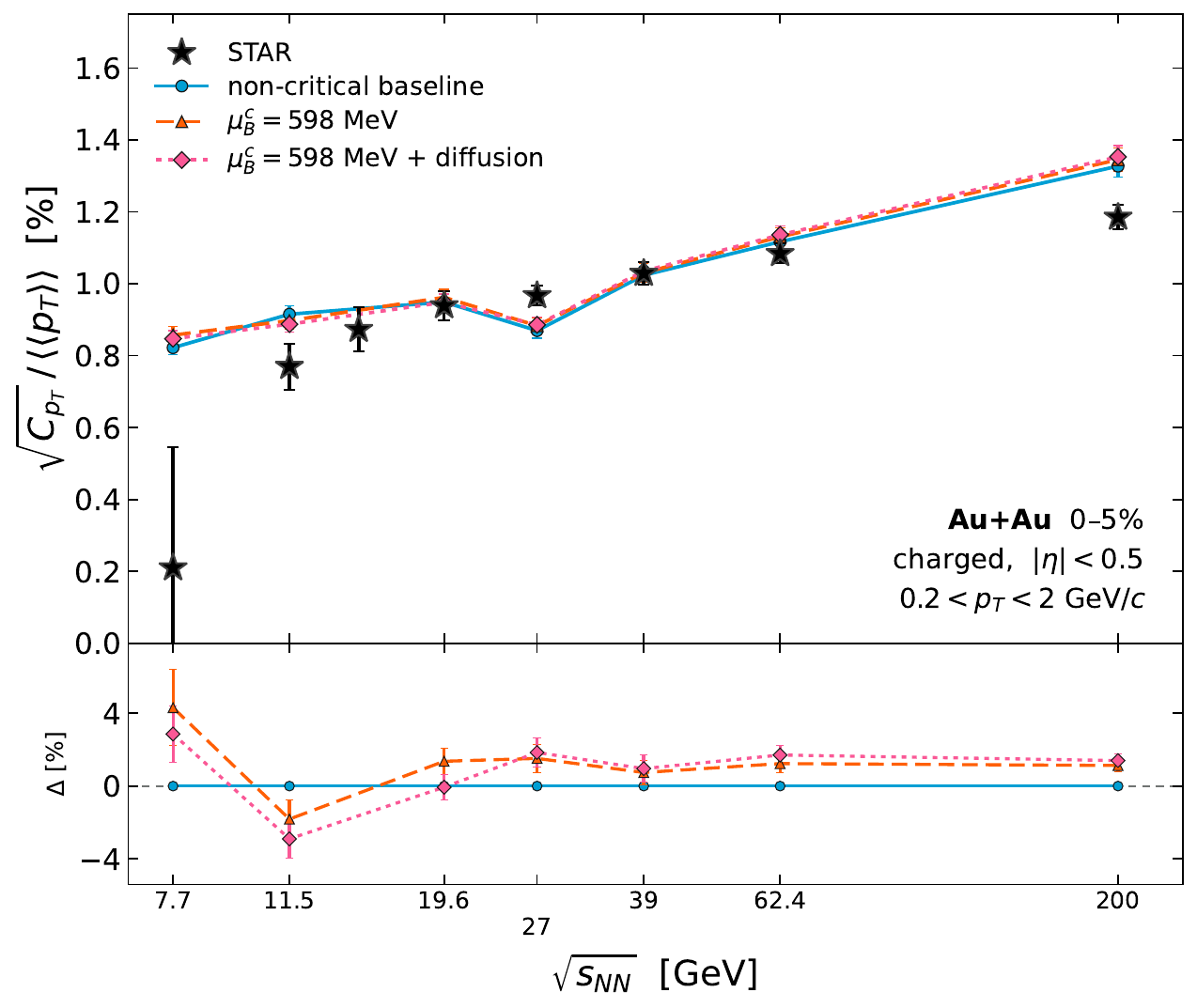} %
\caption[Transverse momentum correlator]{Transverse momentum correlator $\sqrt{C_{p_T}}/\langle\langle p_T\rangle\rangle$ of charged particles as a function of the beam energy for the three scenarios, compared to STAR \cite{STAR:2019dow}. The lower panel shows the relative difference to the non-critical baseline.}
\label{fig:pt-correlator}
\end{figure}

\Cref{fig:pt-correlator} shows the results for $\sqrt{C_{p_T}}/\langle\langle p_T\rangle\rangle$ for the three scenarios. We can see that the model has good agreement with the experimental data and captures the overall behavior measured by STAR. The largest deviations are for $\sqrt{s_{NN}} = 7.7$~GeV, where the simulation fails to reproduce the dip observed in the data. When comparing the different scenarios, for $\sqrt{s_{NN}} = 7.7$~GeV we see that the presence of the critical point increases the value of the correlation by $\sim 4\%$. However, this still has a large error bar, and no large critical effects were found.

\chapter{Conclusions and outlook}\label{ch:conclusions}
Throughout this thesis, we investigated the effects of the critical point and baryon diffusion on the hydrodynamic evolution of the quark-gluon plasma, and how they are imprinted on the final-state observables. To this end, we also developed a numerical framework capable of tackling these problems. Therefore, the two main results of this work are presented below. 

\section{The numerical framework}

The first result is the development and tuning of the numerical framework used for the simulations. We discussed how to model the initial conditions and pre-equilibrium stages for different scenarios, and applied these models to study nuclear deformation and pre-equilibrium effects in \cref{ch:initial-conditions-pre-equilibrium}. Then, we showed how \ccake{} 2.0, presented in \cref{ch:smoothed-particle-hydrodynamics}, was
extended from the original code in the directions required by the Beam Energy
Scan. These include the full $3+1$D evolution in both Cartesian and hyperbolic coordinates, dynamical initialization
through source terms, phenomenological critical scaling of the transport coefficients, and the evolution of the charge diffusion, all leveraging the Smoothed Particle Hydrodynamics method for exact conservation and parallelization. In addition, an extensive validation of the code was performed: its results were compared against analytical and semi-analytical solutions, submitted to convergence and
energy-conservation tests, and checked for contamination from the backup
equation of state (\cref{sec:validation}). Together, these tests establish the reliability of the code.

After that, we presented the BQSSampler particlization module (\cref{ch:particlization-afterburner}), which generalizes Cooper-Frye sampling to the BSQ charges,
both in the momentum sampling and in the $\delta f$ corrections for bulk, shear, and diffusion, together with its convergence checks. All these components, combined with \smsh{}, are coupled in the \textsc{NuclearConfectionery} framework, which handles all the simulation stages. The framework also allows us to simulate the jet-medium interaction, switch between different initial condition models, and store the final-state information in an optimized format.

Moreover, we showed that the \textsc{NuclearConfectionery} framework coupled with the QvdW HRG + Holography EoS is capable of reproducing the bulk observables at all seven analyzed BES energies, as well as the cumulant ratios and $p_T$ correlators at most of them, using the methods of \cref{sec:cumulant-method}.

\section{The critical point and baryon diffusion}\label{sec:conclusions-cp}

In \cref{ch:diffusion-fluctuations}, the \textsc{NuclearConfectionery} framework was applied to central Au+Au collisions
at the seven Beam Energy Scan energies where STAR measurements are available.
After tuning the model parameters, we showed that it describes the measured identified-particle multiplicities, mean transverse
momenta, anisotropic flow, and net-proton rapidity distributions from $\sqrt{s_{NN}}=7.7$ GeV to $\sqrt{s_{NN}} = 200$ GeV. The simulations were performed for three scenarios: a non-critical baseline, the critical point predicted by the QvdW HRG + Holography EoS, and this critical point together with baryon diffusion.

We took advantage of the Lagrangian nature of SPH to study the fluid evolution near the critical point, since the
trajectory of each fluid element in the phase diagram can be followed exactly. This analysis showed that the critical point slightly bends the trajectories, and that the inclusion of the critical point and the first-order transition line causes some pieces of the fluid to spend more time in the critical region. On the switching surface, the fluid elements close to the critical point are concentrated at forward and backward space-time rapidities for all energies, 
peaking around $|\eta_s| \approx 2$ at $\sqrt{s_{NN}} = 7.7$~GeV and moving to larger $|\eta_s|$ as the energy increases.

Subsequently, we calculated the cumulants for the three scenarios and compared the effects of the critical point and of diffusion using the method of \cref{sec:cumulant-method}. First, we saw that the model describes the experimental data well at most energies, failing mostly at the lowest one. Compared to the non-critical baseline, the critical point has no significant effect on the cumulants, factorial cumulants, and transverse momentum correlator, with differences of at most $4\%$. This lack of sensitivity can be attributed to two causes:  the first is the region where the observables are calculated; as discussed before, the near-critical fluid elements are found at large space-time rapidities, while the observables are measured at midrapidity, which reduces the overall effect.

The second is that the critical point has no significant effect on the cumulant ratios, 
indicating that these observables are not sensitive to the modified evolution near the critical point. This is observed even though they have a dependence on all protons/antiprotons through the acceptance probability $\alpha$, including those emitted from the forward and backward rapidity regions. It is important to note that our hydrodynamics is fully deterministic, and cannot evolve the dynamical fluctuations \footnote{Several frameworks have been developed to evolve
fluctuations dynamically. One example is the aforementioned Hydro+~\cite{Stephanov:2017ghc,
Rajagopal:2019xwg, Du:2020bxp}, which adds slow non-hydrodynamic modes
describing the relaxation of critical fluctuations.}. Thus, any critical effect must come from the bulk evolution itself.

Baryon diffusion, on the other hand, has a clearer (yet small) effect. Comparing the bulk observables, we see that diffusion moves baryon charge from large $|y|$ toward midrapidity. This directly affects $C_1$, the mean (net-)proton number, as well as all ratios involving $C_1$ or $\langle p +\bar p \rangle$. In most cases, diffusion pushes these ratios down, with a larger effect at higher energies, reaching $\sim 10\%$ for $C_3/C_1$. The factorial cumulant ratios also show some sensitivity to diffusion, which shifts them for both protons and antiprotons.

\section{Outlook}\label{sec:conclusions-outlook}

These results open several possibilities to extend the investigation of critical point effects and to improve the model used to simulate them. First, we plan to simulate even lower energies, where the near-critical regions are closer to midrapidity; however, this poses challenges related to the validity of the EoS, since the chemical potentials are even larger. Moreover, we aim to improve the description of the fluid evolution across the first-order phase transition and to evolve fluctuations in the code, which could enhance the critical effects on the observables.

\begingroup
\singlespacing
\makeatletter
\let\old@thebibliography\thebibliography
\renewcommand{\thebibliography}[1]{%
  \old@thebibliography{#1}%
  \setlength{\itemsep}{\baselineskip}%
  \setlength{\parsep}{0pt}}
\makeatother
\bibliographystyle{unsrt}
\bibliography{references}
\endgroup

\appendix
\chapter{Causality conditions}\label{app:causality}

The nonlinear causality conditions mentioned in \cref{subsec:causality-stability}, which are evaluated
for each fluid cell by \ccake{} 2.0 at every time step, are shown here. The conditions are derived for Israel--Stewart-like theories at zero chemical potential  \cite{Bemfica:2020xym} \footnote{The conditions are derived in the mostly-plus metric.}.

\section{Assumptions and notation}\label{sec:causality-assumptions}

First, $\Lambda_\alpha$ are defined as the eigenvalues of $\pi^{\mu}_{\ \nu}$, which must follow 
\begin{equation}\label{eq:causality-eigenvalues}
    \Lambda_0 = 0 , \qquad \Lambda_1 + \Lambda_2 + \Lambda_3 = 0 .
\end{equation}
They are ordered as $\Lambda_1 \leq \Lambda_2 \leq \Lambda_3$, with
$\Lambda_1 \leq 0 \leq \Lambda_3$.  The causality conditions needed for the transport coefficients and relaxation times
\begin{equation}\label{eq:causality-a1}
    \tau_\Pi,\ \tau_\pi > 0 , \qquad
    \eta,\ \zeta,\ \tau_{\pi\pi},\ \delta_{\Pi\Pi},\ \lambda_{\Pi\pi},\
    \delta_{\pi\pi},\ \lambda_{\pi\Pi} 0 ,
\end{equation}
for the fluid variables,
\begin{equation}\label{eq:causality-a2}
    \varepsilon > 0 , \qquad P \geq 0 , \qquad \varepsilon + P + \Pi > 0 , \qquad \ c_s^2 \geq,
\end{equation}
and also
\begin{equation}\label{eq:causality-a3}
    \varepsilon + P + \Pi + \Lambda_a > 0 , \qquad a = 1,2,3 .
\end{equation}

\section{Necessary conditions}\label{sec:causality-necessary}

The necessary conditions are 
\begin{subequations}\label{eq:causality-necessary}
\begin{align}
    &(2\eta + \lambda_{\pi\Pi}\Pi) - \tfrac{1}{2}\tau_{\pi\pi}|\Lambda_1| \geq 0 ,
    \label{eq:causality-nec-a}\\[2pt]
    &\varepsilon + P + \Pi - \frac{1}{2\tau_\pi}(2\eta + \lambda_{\pi\Pi}\Pi)
      - \frac{\tau_{\pi\pi}}{4\tau_\pi}\Lambda_3 \geq 0 ,
    \label{eq:causality-nec-b}\\[2pt]
    &\frac{1}{2\tau_\pi}(2\eta + \lambda_{\pi\Pi}\Pi)
      + \frac{\tau_{\pi\pi}}{4\tau_\pi}(\Lambda_a + \Lambda_d) \geq 0 ,
    \label{eq:causality-nec-c}\\[2pt]
    &\varepsilon + P + \Pi + \Lambda_a - \frac{1}{2\tau_\pi}(2\eta + \lambda_{\pi\Pi}\Pi)
      - \frac{\tau_{\pi\pi}}{4\tau_\pi}(\Lambda_d + \Lambda_a) \geq 0 ,
    \label{eq:causality-nec-d}\\[2pt]
    &\frac{1}{2\tau_\pi}(2\eta + \lambda_{\pi\Pi}\Pi)
      + \frac{\tau_{\pi\pi}}{2\tau_\pi}\Lambda_d
      + \frac{1}{6\tau_\pi}\big[2\eta + \lambda_{\pi\Pi}\Pi
        + (6\delta_{\pi\pi} - \tau_{\pi\pi})\Lambda_d\big] \nonumber\\
    &\qquad + \frac{\zeta + \delta_{\Pi\Pi}\Pi + \lambda_{\Pi\pi}\Lambda_d}{\tau_\Pi}
      + (\varepsilon + P + \Pi + \Lambda_d)c_s^2 \geq 0 ,
    \label{eq:causality-nec-e}\\[2pt]
    &\varepsilon + P + \Pi + \Lambda_d - \frac{1}{2\tau_\pi}(2\eta + \lambda_{\pi\Pi}\Pi)
      - \frac{\tau_{\pi\pi}}{2\tau_\pi}\Lambda_d
      - \frac{1}{6\tau_\pi}\big[2\eta + \lambda_{\pi\Pi}\Pi
        + (6\delta_{\pi\pi} - \tau_{\pi\pi})\Lambda_d\big] \nonumber\\
    &\qquad - \frac{\zeta + \delta_{\Pi\Pi}\Pi + \lambda_{\Pi\pi}\Lambda_d}{\tau_\Pi}
      - (\varepsilon + P + \Pi + \Lambda_d)c_s^2 \geq 0 ,
    \label{eq:causality-nec-f}
\end{align}
\end{subequations}
where the conditions \labelcref{eq:causality-nec-c,eq:causality-nec-d} hold for $a \neq d$ and the conditions
\labelcref{eq:causality-nec-c,eq:causality-nec-d,eq:causality-nec-e,eq:causality-nec-f}
must be true for $a,d = 1,2,3$.

\section{Sufficient conditions}\label{sec:causality-sufficient}

The sufficient conditions are
\begin{subequations}\label{eq:causality-sufficient}
\begin{align}
    &(\varepsilon + P + \Pi - |\Lambda_1|) - \frac{1}{2\tau_\pi}(2\eta + \lambda_{\pi\Pi}\Pi)
      - \frac{\tau_{\pi\pi}}{2\tau_\pi}\Lambda_3 \geq 0 ,
    \label{eq:causality-suf-a}\\[2pt]
    &(2\eta + \lambda_{\pi\Pi}\Pi) - \tau_{\pi\pi}|\Lambda_1| > 0 ,
    \label{eq:causality-suf-b}\\[2pt]
    &\tau_{\pi\pi} \leq 6\delta_{\pi\pi} ,
    \label{eq:causality-suf-c}\\[2pt]
    &\frac{\lambda_{\Pi\pi}}{\tau_\Pi} + c_s^2 - \frac{\tau_{\pi\pi}}{12\tau_\pi} \geq 0 ,
    \label{eq:causality-suf-d}\\[2pt]
    &\frac{1}{3\tau_\pi}\big[4\eta + 2\lambda_{\pi\Pi}\Pi
        + (3\delta_{\pi\pi} + \tau_{\pi\pi})\Lambda_3\big]
      + \frac{\zeta + \delta_{\Pi\Pi}\Pi + \lambda_{\Pi\pi}\Lambda_3}{\tau_\Pi}
      + |\Lambda_1| + \Lambda_3 c_s^2 \nonumber\\
    &\qquad + \frac{\dfrac{12\delta_{\pi\pi} - \tau_{\pi\pi}}{12\tau_\pi}
        \left(\dfrac{\lambda_{\Pi\pi}}{\tau_\Pi} + c_s^2
              - \dfrac{\tau_{\pi\pi}}{12\tau_\pi}\right)(\Lambda_3 + |\Lambda_1|)^2}
        {\varepsilon + P + \Pi - |\Lambda_1|
         - \dfrac{1}{2\tau_\pi}(2\eta + \lambda_{\pi\Pi}\Pi)
         - \dfrac{\tau_{\pi\pi}}{2\tau_\pi}\Lambda_3}
      \leq (\varepsilon + P + \Pi)(1 - c_s^2) ,
    \label{eq:causality-suf-e}\\[2pt]
    &\frac{1}{6\tau_\pi}\big[2\eta + \lambda_{\pi\Pi}\Pi
        + (\tau_{\pi\pi} - 6\delta_{\pi\pi})|\Lambda_1|\big]
      + \frac{\zeta + \delta_{\Pi\Pi}\Pi - \lambda_{\Pi\pi}|\Lambda_1|}{\tau_\Pi} \nonumber\\
    &\qquad + (\varepsilon + P + \Pi - |\Lambda_1|)c_s^2 \geq 0 ,
    \label{eq:causality-suf-f}\\[2pt]
    &1 \geq \frac{\dfrac{12\delta_{\pi\pi} - \tau_{\pi\pi}}{12\tau_\pi}
        \left(\dfrac{\lambda_{\Pi\pi}}{\tau_\Pi} + c_s^2
              - \dfrac{\tau_{\pi\pi}}{12\tau_\pi}\right)(\Lambda_3 + |\Lambda_1|)^2}
        {\left[\dfrac{1}{2\tau_\pi}(2\eta + \lambda_{\pi\Pi}\Pi)
               - \dfrac{\tau_{\pi\pi}}{2\tau_\pi}|\Lambda_1|\right]^{2}} ,
    \label{eq:causality-suf-g}\\[2pt]
    &\frac{1}{3\tau_\pi}\big[4\eta + 2\lambda_{\pi\Pi}\Pi
        - (3\delta_{\pi\pi} + \tau_{\pi\pi})|\Lambda_1|\big]
      + \frac{\zeta + \delta_{\Pi\Pi}\Pi - \lambda_{\Pi\pi}|\Lambda_1|}{\tau_\Pi}
      + (\varepsilon + P + \Pi - |\Lambda_1|)c_s^2 \nonumber\\
    &\qquad \geq
      \frac{(\varepsilon + P + \Pi + \Lambda_2)(\varepsilon + P + \Pi + \Lambda_3)}
           {3(\varepsilon + P + \Pi - |\Lambda_1|)}
      \left[1 + \frac{2\left(\dfrac{1}{2\tau_\pi}(2\eta + \lambda_{\pi\Pi}\Pi)
             + \dfrac{\tau_{\pi\pi}}{2\tau_\pi}\Lambda_3\right)}
             {\varepsilon + P + \Pi - |\Lambda_1|}\right] .
    \label{eq:causality-suf-h}
\end{align}
\end{subequations}
The condition \labelcref{eq:causality-suf-h} can be dropped if
$\delta_{\pi\pi} = \tau_{\pi\pi} = 0$.

\chapter{SPH equations of motion}\label{app:sph-eom}

\section{The SPH equations of motion}\label{sec:sph-preliminaries}

\subsection{Relating the covariant and the total derivative}\label{subsec:sph-covariant-total-derivative}
Expanding the comoving derivative of a vector field, DA=uA, and using
$u^\mu = u^0 \diff x^\mu/\diff x^0$,
\begin{align}
D A^\mu = u^0 \ddt{A^\mu} + u^\nu \Gamma_{\nu\sigma}^\mu\,A^\sigma\,,
\label{eq:sph-mat-derivative-vector}
\end{align}
and for a rank-two tensor
\begin{align}
D A^{\mu\nu} = u^0 \ddt{A^{\mu\nu}} + u^\rho\Gamma_{\rho\sigma}^\mu A^{\sigma \nu} + u^\rho\Gamma_{\rho\sigma}^\nu A^{\mu \sigma}\,.
\label{eq:sph-mat-derivative-tensor}
\end{align}
We can use this to write the temporal component of the covariant derivative as
\begin{align}
\nabla_0 A^\mu = \ddt{A^\mu} - v^i\partial_i A^\mu +  \Gamma_{0\sigma}^\mu A^\sigma\,,
\label{eq:sph-nabla0-vector}
\end{align}
\begin{align}
\nabla_0 A^{\mu\nu} = \ddt{A^{\mu\nu}} - v^i\partial_iA^{\mu\nu} +  \Gamma_{0\sigma}^\mu A^{\sigma\nu} +  \Gamma_{0\sigma}^\nu A^{\mu \sigma}\,.
\label{eq:sph-nabla0-tensor}
\end{align}

\subsection{The expansion rate}\label{subsec:sph-expansion-rate}
One of the most important quantities in the SPH is the expansion rate
\begin{align}
    \theta = \nabla_\mu u^\mu\,.\end{align}
Using A=(-gA)/-g, one can also
write it as
\begin{align}
    \theta = \partial_\mu u^\mu + u^0\ddt{} \ln \sqrt{-g},
\end{align}
where we used
\begin{align}
u^\mu \partial_\mu = u^0 \partial_0 + u^i\partial_i = u^0 \ddt{}
\label{eq:sph-cartesian-mat-derivative}
\end{align}

The conserved quantity density $\sigma=1/V$ of \cref{eq:quan-sph} follows
\begin{equation}
\label{eq:sph-conserv}
    \nabla_\mu (\sigma u^\mu) = 0,
\end{equation}
which can be rewritten as 
\begin{align}
    u^\mu \nabla_\mu \sigma + \sigma \theta = 0\,.
\end{align}
This allows us to write the expansion rate as a function of the specific density
\begin{align}
    \begin{aligned}
        \theta & = u^0 \sigma \ddt{}\left(\frac{1}{\sigma}\right)\, .
    \end{aligned}
    \label{eq:sph-expansion-rate}
\end{align}

\subsubsection{Evolution of the auxiliary density}\label{subsubsec:sph-evolution-auxiliary-density}

Now we need to calculate the derivatives. From \cref{eq:refconv}, one obtains
\begin{align}
\ddt{}\left(\frac{1}{\sigma}\right) =
 \frac{u^0}{\sigma^*}\ddt{\sqrt{-g}}
+\frac{\sqrt{-g}}{\sigma^*}\ddt{u^0}
+u^0\sqrt{-g}\ddt{} \left(\frac{1}{\sigma^*}\right)
\label{eq:sph-evo-aux-density}
\end{align}
Thus, we need to compute the time derivatives of u0 and the
derivative of $1/\sigma^*$. For $u^0$, one starts from the constraint $u^\mu u_\mu = u^\mu u^\nu g_{\mu\nu} = 1$, and differentiate it 
\begin{align}
    2\, u_\nu \ddt{u^\nu} + u^\mu u^\nu \ddt{g_{\mu\nu}} = 0 \,,
\end{align}
and by separating the temporal from the spatial components  we find
\begin{align}
\begin{aligned}
\ddt{u^0} & = -\frac{u_j}{u_0} \ddt{u^j} + \mathcal{G}_u\\
\mathcal{G}_u & = -\frac{u^\mu u^\nu}{2 u_0}\ddt{g_{\mu\nu}}
\end{aligned}\label{eq:sph-time-derivative-u0}
\end{align}
where $\mathcal{G}_u$ is non-zero only when the metric depends on the coordinates.

For the derivative of $1/\sigma^*$, we begin with \cref{eq:sph-conserv} written for $\sigma^*$
\begin{equation}
\partial\sigma^*/\partial x^0 + \vec \nabla \cdot (\sigma^*\vec v) = 0.
\end{equation}
We will use the property
$\diff/\diff x^0 = \partial/\partial x^0 +\vec v  \cdot \vec \nabla$
and after a small algebra, one arrives at
\begin{align}
    \sigma^*\ddt{}\left(\frac{1}{\sigma^*}\right) =
    \vec \nabla \cdot \vec v \,.
\end{align}
Therefore the derivative is
\begin{align}
\begin{aligned}
\ddt{}\left(\frac{1}{\sigma}\right) = &
     \frac{u^0}{\sigma^*}\ddt{\sqrt{-g}}
+ \frac{\sqrt{-g}}{\sigma^*} \mathcal{G}_u
- \frac{\sqrt{-g}}{u_0\sigma^*} u_j\ddt{u^j}
+\frac{u^0\sqrt{-g}}{\sigma^*}\vec \nabla \cdot \vec v
\end{aligned}
\label{eq:sph-evo-specific-density}
\end{align}

Combining \cref{eq:refconv,eq:sph-evo-specific-density,eq:sph-expansion-rate}, one gets
\begin{align}
\label{eq:sph-expansion-rate-sph}
\begin{aligned}
\mathcal{G}_\Theta & = \mathcal{G}_u + u^0\ddt{}\ln\sqrt{-g} =
u^0\ddt{}\ln\sqrt{-g} - \frac{u^\mu u^\nu}{2 u_0}\ddt{g_{\mu\nu}}\\
\Theta & = u^0 \vec \nabla \cdot \vec v
- \frac{u_j}{u_0}\ddt{u^j} + \mathcal{G}_\Theta
\end{aligned}
\end{align}

\section{Equations of motion}\label{sec:sph-equations-motion}

The hydrodynamic hypothesis requires that the system obeys the conservation
equations of \cref{eq:tmunuhydrocon}, with the energy-momentum tensor and the charge
currents decomposed as in \cref{eq:conserv-line1,eq:conserv-line2}. For the SPH
equations it is convenient to group that decomposition as
\begin{align}
    T^{\mu\nu} & = (\varepsilon+P+\Pi)u^\mu u^\nu - g^{\mu\nu}(P+\Pi) + \pi^{\mu\nu}\,,\\
    N^\mu_X & = n_X u^\mu + q_X^\mu\,.
\end{align}
As in the rest of this work, we adopt the Landau frame of
\cref{subsec:local-rest-frame}, so that energy diffusion is absent but the charges can
diffuse around the system.

\subsection{General procedure}\label{subsec:sph-general-procedure}

The dynamical variables, the quantities we need to write equations for and the general
form of those equations were given in
\cref{eq:dynamicalvariables,eq:na,eq:genform,eq:nbmatrix,eq:unugeneral}, where the
letters $X,Y,Z,\dots$ are used for the charge index, and $i,j,k ...$ are the spatial
indexes. When a charge diffusion is non-zero, it couples the charge conservation
equations with all the other equations. Therefore, the objective of the calculations
that follow is to determine the matrices $M, R$ and the vectors $F$.

\subsection{Charge production}\label{subsec:sph-charge-production}
One of the advantages of the SPH method is that, in the absence
of dissipation, the charge will be exactly conserved. We will show
this by finding the equation of motion for $\diff N_X/\diff x^0$
and showing that, in the absence of the diffusion current and of
external sources, this derivative will be zero.

We start from the conservation equation
$\nabla_\mu (n u^\mu_X + q^\mu_X) = \rho_X$.
After opening up this equation, one arrives at
\begin{align*}
    n\Theta + Dn + \nabla_\mu q^\mu = \rho\,.
\end{align*}
We will use \cref{eq:sph-expansion-rate} to replace $\theta$
by derivatives of $\sigma$ and define the total charge carried
by an SPH particle as $N_X = n_X /\sigma$. After a small algebra,
one arrives at
\begin{align}
\label{eq:sph-charge-production}
    u^0 \sigma \ddt{N_X} = \rho - \nabla_\mu q^\mu_X\,.
\end{align}
Notice that in the absence of a source term and of diffusion currents,
charges carried by an SPH particle are exactly conserved and does not
need to be evolved.

\subsubsection{Divergence of diffusion current}
\label{subsubsec:sph-div-diffusion}

The diffusion term
\begin{align}
    \nabla_\mu q_X^\mu &= \frac{1}{\sqrt{-g}}\partial_\mu \left(\sqrt{-g}q_X ^\mu\right) \\ &=  \partial_\mu q_X^\mu + \frac{q_X^\mu}{\sqrt{-g}}\partial_\mu \sqrt{-g} = \partial_0 q_X^0 +\partial_i q_X^i + \frac{q_X^\mu}{\sqrt{-g}}\partial_\mu \sqrt{-g} \\&= \ddt{q_X^0} - v^j\partial_j q_X^0 +\partial_i q_X^i + \frac{q_X^\mu}{\sqrt{-g}}\partial_\mu \sqrt{-g}
\end{align}

Using the general formalism \labelcref{eq:genform}
\begin{equation}
\label{eq:sph-genform-diffusion}
    \ddt{q^{\mu}_X} = M^{\mu   ; q_X }_{j }\ddt{u^j} +  R^{\mu  ; q_X }_{Y } \ddt{N_Y} + F^{\mu; q_X},
\end{equation}
we can write
\begin{align}
    u^0 \sigma \ddt{N_X} = \rho  - M^{0   ; q_X }_{j }\ddt{u^j} -  R^{0  ; q_X }_{Y } \ddt{N_Y} - F^{0; q_X} + v^j\partial_j q_X^0 - \partial_i q_X^i - \frac{q_X^\mu}{\sqrt{-g}}\partial_\mu \sqrt{-g}.
\end{align}

Reorganizing, we can write
\begin{equation}
    R^{X}_{Y}\ddt{N_Y} =  M^{X }_{j}\ddt{u^j} + F^{X} ,
\end{equation}
where
\begin{align}
    \label{eq:sph-radna}
    R^{X}_{Y} &= u^0 \sigma \delta^X_Y -  R^{0  ; q_X }_{Y },\\
    M^X_j &=  - M^{0   ; q_X }_{j },\\
    \label{eq:sph-fadna}
    F^X &= \rho - F^{0; q_X} + v^j\partial_j q_X^0 - \partial_i q_X^i - \frac{q_X^\mu}{\sqrt{-g}}\partial_\mu \sqrt{-g},
\end{align}
and the quantities $M^{0   ; q_X }_{j }$,  $ R^{0  ; q_X }_{Y }$ and $ F^{0; q_X}$ comes from diffusion equation, and will be calculated in \cref{sec:sph-diffusion-multiple-charges}.

When there is only one conserved charge, $R^{0  ; q_X }_{Y } =R^{0;q} $ is a scalar, and then we can simply write

\begin{align}
\label{eq:sph-charge-production-sph}
     \ddt{N} =M^{N}_j \ddt{u^j}+ F^{N}\,,
\end{align}
where
\begin{align}
    M^{N}_j &=  -\frac{1}{R^{0;q}} M^{0   ; q }_{j },\\
    F^N &=( \rho - F^{0; q} + v^j\partial_j q^0 - \partial_i q^i - \frac{q^\mu}{\sqrt{-g}}\partial_\mu \sqrt{-g})/R^{0\;q_X},
\end{align}
and the substitution in \cref{eq:unugeneral} becomes trivial, since all quantities related to $N$ will be scalars.
\subsection{Entropy production equation}
\label{subsec:sph-entropy-production}

Let us start by contracting the energy-momentum continuity equation of
\cref{eq:tmunuhydrocon} with the vector
$u_\nu$. One gets, after some algebra
\begin{align}
    u_\nu \nabla_\mu T^{\mu\nu} = D\varepsilon + (\varepsilon+P+\Pi)\Theta - \pi^{\mu\nu}\nabla_\mu u_\nu = u_\mu j^\mu\,.
    \label{eq:sph-longitudinal-emt-conservation}
\end{align}
From the first thermodynamic law, one is able to write $d\varepsilon = T \diff s + \mu_X \diff n_X$. Hence $D\varepsilon = T D s + \mu_X D n_X$. The final equation becomes
\begin{align*}
   T D s + \mu_X D n_X = u_\mu j^\mu - (\varepsilon+P+\Pi)\Theta + \pi^{\mu\nu}\nabla_\mu u_\nu\,.
\end{align*}
In this case, since the derivative $D$ is acting on Lorentz scalars, $D = u^\mu \partial_\mu$ and we have, recovering \cref{eq:sph-cartesian-mat-derivative}
\begin{align*}
     u^0 T \ddt s + u^0 \mu_X \ddt  n_X = u_\mu j^\mu - (\varepsilon+P+\Pi)\Theta + \pi^{\mu\nu}\nabla_\mu u_\nu\,.
\end{align*}
Because $\varepsilon+P = sT + \mu_X n_X$ and using \cref{eq:sph-expansion-rate},
we can use the chain rule to write the term proportional to the expansion rate as
a derivatives of $dS/dx^0$ and $dN_X/dx^0$, where $S = s/\sigma$ and $N_X = n_X/\sigma$.
Of course, this will bring extra terms, which exactly cancels the LHS. After rearranging, one gets
\begin{align}
     u^0 \sigma T \ddt S + u^0 \sigma \mu_X \ddt{N_X} = u_\mu j^\mu - \Pi \Theta + \pi^{\mu\nu}\nabla_\mu u_\nu\,.
\end{align}

\subsubsection{Covariant derivative of the 4-velocity}\label{subsubsec:sph-covariant-derivative-4velocity}

In several places we will have to deal with terms like $\nabla_\mu u_\nu$. The entropy
production equation is only one such instance. Often, these originally appears
as $u_\nu \nabla_\mu \pi^{\mu \nu}$. The issue is that we will have to take into
account that some components of $\pi^{\mu\nu}$ are not independent of each other,
with the relationship between them being more involved than the relationship between
$u^0$ and its other remaining components. Therefore, it is easier to exploit
the constraint $u_\mu \pi^{\mu\nu} = 0$ and write
$ u_\nu \nabla_\mu \pi^{\mu\nu} = -\pi^{\mu\nu}\nabla_\mu u_\nu$ and deal with $\nabla_\mu u_\nu$.

Since we want to work with derivatives of contravariant components of the
vector and since the metric is a constant from the point of view of
the covariant derivative, we rewrite it as
$\pi^{\mu\nu} \nabla_\mu u_\nu = \pi^\mu_{\,\nu} \nabla_\mu u^ \nu$.
We split this sum as a term which depends on $\nabla_0 u^ \nu$ and another
which depends on $\nabla_i u^\nu$. We use \cref{eq:sph-nabla0-vector} and write
\begin{align*}
    \nabla_0 u^\nu = \ddt{u^\nu} -v^k\partial_k u^\nu + \Gamma^\nu_{0\sigma} u^ \sigma
\end{align*}
Because we know from \cref{eq:sph-time-derivative-u0} the derivative of $u^0$, we may
generalize it as
\begin{align}
\label{eq:sph-unu}
    \ddt{u^ \nu} = \left(\delta^\nu_k - \delta^\nu_0 \frac{u_k}{u_0}\right)\ddt{u^k} + \delta^\nu_0 \mathcal{G}_u\,.
\end{align}
We also expand the covariant derivative of the spatial components and after some
algebra, we obtain the final result as
\begin{align}
     \pi^{\mu \nu} \nabla_\mu u_\nu = M^{\pi u}_i \ddt u^i + F^{\pi u},
     \label{eq:sph-shear-viscous-contraction}
 \end{align}
 where
 \begin{align}
    \label{eq:sph-mpiu}
     M^{\pi u}_i & = \pi^0_{\,i}-\pi^0_{\,0} \frac{u_i}{u_0}  \\
     \label{eq:sph-fpiu}
 F^{\pi u}  & =   \pi^0_{\,0}\mathcal{G}_u +
\left(\pi^i_{\,\mu}-v^i\pi^0_{\,\mu}\right)\partial_i u^\mu
 + \pi^\sigma_{\,\mu} \Gamma^\mu_{\sigma\nu}u^\nu,
 \end{align}
 which will be useful later.

\subsubsection{SPH entropy production equation with diffusion}\label{subsubsec:sph-entropy-production-diffusion}
At last, we return to the entropy production expression, inserting the above
result and obtain
\begin{align}
\label{eq:sph-dsdnrewr}
    \ddt S  = M^{S}_j \ddt{u^j} + F^{S} + R^S_X \ddt{N_X},
\end{align}
where
\begin{align}
    M^S_j & = - \left[\left(\pi^0_{\,0}-\Pi\right) \frac{u_j}{u_0} - \pi^0_{\,j}\right]\frac{1}{\sigma u^0T} \\
    F^{S} & = \left[ \begin{aligned} &
    u_\mu j^\mu
    + \left(\pi^k_{\,\mu}-v^k\pi^0_{\,\mu}\right)\partial_k u^\mu
    - u^0\Pi \vec \nabla \cdot \vec v
         \\
        &
        + \pi^\sigma_{\,\mu} \Gamma^\mu_{\sigma\nu}u^\nu - \Pi u^0 \ddt{\ln \sqrt{-g}}
        + (\pi^0_{\,0}-\Pi)\mathcal{G}_u
        \end{aligned}\right]\frac{1}{u^0 \sigma T}\\
    R^S_X & = - \mu_X/T
\end{align}

\subsection{Momentum conservation equation}\label{subsec:sph-momentum-conservation}

To obtain the next set of equations, we will return to the energy-momentum
conservation law of \cref{eq:tmunuhydrocon}, $\nabla_\beta T^{\mu \beta} =  j^\mu$. Then, we can write
\begin{align}
    \begin{aligned}
    \nabla_\nu T^{\mu \nu}  =
    (w+P) D u^\mu + u^\mu D(w+\Pi) + u^\mu (w+\Pi) \Theta= {} & j^\mu + \nabla^\mu(P+\Pi) \\
     -\; &  \nabla_\beta \pi^{\mu \beta}
\end{aligned}
\end{align}
We need to evolve it only for the space components, i.e.~$\mu = j$.
Let us concern ourselves with the term $\nabla^i(P+\Pi)$. Since these
are Lorentz scalars we can write them as
$\nabla^i(P+\Pi) = g^{i0} \partial_0(P+\Pi) + g^{ij}\partial_j(P+\Pi)$.
Using $\partial_0 = \diff/\diff x^0 - (u^k/u^0)\partial_k$, one arrives at
\begin{align*}
    \nabla^i(P+\Pi) = g^{0i} \ddt{}(P+\Pi) + (g^{ij}-g^{0i} v^j)\partial_j(P+\Pi)\,.
\end{align*}

To simplify, we assume that $g^{0i}$ is zero, otherwise, we would need to be concerned with the pressure derivative and its thermodynamics derivatives.
We also use \cref{eq:sph-mat-derivative-vector} and write
\begin{align*}
(w+\Pi)u^0\ddt{u^i} + (u^0 u^i)\ddt{}(w+\Pi) + u^i (w+\Pi) \Theta = {} &
    j^\mu
    + g^{ij}\partial_j(P+\Pi) \\
     -\; &  \nabla_\beta \pi^{i \beta}- (w+\Pi)u^\alpha u^\beta \Gamma_{\alpha\beta}^i
\end{align*}

In general, we are evolving extensive quantities. But here we have the derivative
of an intensive quantity (bulk pressure). There is a general way to deal with
these. Consider $a$ the intensive quantity and $A$ its extensive form. We relate
the time derivative of these as
$\diff a/\diff x^0 = -a \sigma\, \diff(1/\sigma)/\diff x^0 + \sigma\, \diff A/\diff x^0 = -(a/u^0)\Theta + \sigma\, \diff A/\diff x^0$,
and because we know the expression for $\Theta$ from \labelcref{eq:sph-expansion-rate-sph}
\begin{align}
    \ddt a = \sigma \ddt A +\frac{a}{u^0}\frac{u_j}{u_0}\ddt{u^j} - a \vec \nabla \cdot \vec v - \frac{a}{u^0}\mathcal{G}_\Theta\,.
    \label{eq:sph-intensive2extensive}
\end{align}
For the Bulk and shear case, we will suppose that their respective equations of motion
can be written as
\begin{align}
    \ddt{\tilde \Pi} & = M_j^{\tilde \Pi} \ddt{u^j} + R^{\tilde \Pi}_Y \ddt{N_Y} + F^{\tilde \Pi}\,, \\
    \ddt{\tilde \pi^{0i}} & = M_j^{i,\,\tilde \pi} \ddt{u^j} +  R^{i,\,\tilde \pi}_Y \ddt{N_Y} + F^{i,\,\tilde \Pi}\,.
\end{align}
And thus we will relate to the derivatives appearing in these equations as
\begin{align*}
    \ddt{\Pi} & = M_j^{\Pi} \ddt{u^j} + R^{ \Pi}_Y \ddt{N_Y} + F^{ \Pi}\,, \\
    \ddt{\pi^{0i}} & = M_j^{i,\, \pi} \ddt{u^j}+  R^{i,\, \pi}_Y \ddt{N_Y} + F^{i,\, \pi}\,,
\end{align*}
where
\begin{align}
    M_j^{\Pi} & = \sigma  M_j^{\tilde \Pi} + \frac{\Pi}{u^0}\frac{u_j}{u_0} \\
    F_j^{\Pi} & = \sigma  F^{\tilde \Pi} + \Pi \vec \nabla \cdot \vec v - \frac{\Pi}{u_0} \mathcal{G}_\Theta \\
    R^{ \Pi}_Y &= \sigma R^{\tilde \Pi}_Y \\
    M_j^{0i,\, \pi} & = \sigma  M_j^{0i,\, \tilde \pi} + \frac{\pi^{0i}}{u^0}\frac{u_j}{u_0} \\
    F^{0i,\, \pi} & = \sigma  F^{0i,\, \tilde \pi} + \pi^{0i} \vec \nabla \cdot \vec v - \frac{\pi^{0i}}{u_0} \mathcal{G}_\Theta\\
    R^{0i,\, \pi}_Y &= \sigma R^{0i,\, \tilde \pi}_Y
\end{align}
We will also write the derivative of the enthalpy density as
\begin{align}
\label{eq:sph-dpdt}
    \ddt{w} & = M_j^{w} \ddt{u^j} +R^{ w}_Y \ddt{N_Y}  + F^{w}\,
\end{align}
It remains to determine $M_j^P$ and $F^P$. We start by computing
the pressure derivative as
$\diff w = (\partial w/\partial s)\, \diff s + (\partial w/\partial n_X)\, \diff n_X$.

We return to \cref{eq:sph-intensive2extensive} to write the derivatives of entropy and charge
 density as derivatives of the total charge and entropy. We then use \labelcref{eq:sph-dsdnrewr} to obtain
\begin{align}
    M^w_j  &= \left(\frac{s}{u^0} \frac{\partial w}{\partial s}+ \frac{n}{u^0} \frac{\partial w}{\partial n}\right) \frac{u_j}{u^0}
    + \sigma \left(\frac{\partial w}{\partial s}M^S_j\right)\,,\\
   F^w & =  -\left(\frac{s}{u^0} \frac{\partial w}{\partial s}+ \frac{n}{u^0} \frac{\partial w}{\partial n}\right)\left(u^0\vec \nabla \cdot \vec v + \mathcal{G}_\Theta\right)
   + \sigma\left(\frac{\partial w}{\partial s} F^S \right)\\
   R^w_Y &= \sigma \frac{\partial w}{\partial n_Y} +  \sigma \frac{\partial w}{\partial s}R^S_Y
\end{align}
we turn to the coupling with the shear viscous ternsor. The term $\pi^{\alpha\beta}\nabla_\alpha u_\beta$
is given by \cref{eq:sph-shear-viscous-contraction,eq:sph-mpiu,eq:sph-fpiu}. Therefore, the
last step is to  deal with $\nabla_\beta \pi^{\beta i} = \nabla_0 \pi^{0 i} + \nabla_k \pi^{k i}$.
By using \cref{eq:sph-nabla0-tensor} and after some rearranging of the Christoffel symbols to write them in
a covariant form, one obtains
\begin{align}
    \nabla_\beta \pi^{i\beta} =  \ddt{\pi^{0i}}
    - v^k\partial_k \pi^{0i} + \partial_k \pi^{i k}
    + \Gamma_{\rho \sigma}^\rho \pi^{i\sigma} + \Gamma_{\rho \sigma}^i \pi^{\rho \sigma}\,.
\end{align}

As usual, we split the time $\pi^{0i}$ as described above and write the equation
of motion for the SPH particle as
\begin{align}
    M^{i,\, u}_j \ddt{u^j} =R^{i\, u }_Y \ddt{N_Y}+ F^{i,\, u}\,\,.
\label{eq:sph-momentum-conservation}
\end{align}
where we have defined
\begin{align}
\begin{aligned}
 M^{i,\, u}_j = {} & u^0 (w+\Pi)\delta^i_j
     + M^{0i,\,\pi}_j
    + u^i u^0\left(M_j^w + M_j^\Pi\right)  -\frac{u^i u_j}{u_0} (w+\Pi)\\
     F^{i,\,u} = {} & j^i
    + g^{ij}\partial_j(P+\Pi) + v^k\partial_k \pi^{0i} - \partial_k \pi^{i k}\\
    & - u^i u^0 \left(F^w+F^\Pi \right) -u^i(w+\Pi)(u^0 \vec \nabla \cdot \vec v + \mathcal{G}_\Theta) -  F^{0i,\, \pi} \\
    & - (w+\Pi)u^\alpha u^\beta \Gamma_{\alpha\beta}^i
    - \Gamma_{\rho \sigma}^\rho \pi^{i\sigma} - \Gamma_{\rho \sigma}^i \pi^{\rho \sigma} \\
   R^{i\, u }_Y = {} & -u^iu^0 (R^w_Y+R^\Pi_Y)- R^{i0, \pi}_Y
\end{aligned}
\end{align}

 Then, using \cref{eq:unugeneral}, the four acceleration is
 \begin{equation}
 \label{eq:sph-unugeneral-momentum}
     \ddt{u^i} = (M^{i\,u}_j - R^{i\,u}_Y (R^X_Y)^{-1} M^X_j)^{-1}  ( R^{i\,u}_Y (R^{X}_{Y})^{-1} F^X +F^{i\,u} ) = \mathcal{M}^i_j \mathcal{F}^i ,
 \end{equation}
 where $R^X_Y$, $M^X_j$ and $F_X$ are given by equations  (\labelcref{eq:sph-radna}-\labelcref{eq:sph-fadna}).

 When there is no conserved charge variation (due to the absence of diffusion and external sources), the equation simplifies to
  \begin{equation}
 \label{eq:sph-unusimpl}
     \ddt{u^i} = (M^{i\,u}_j)^{-1} F^{i\,u}  = \mathcal{M}^i_j \mathcal{F}^i .
 \end{equation}
\subsection{Bulk pressure evolution}\label{subsec:sph-bulk-pressure-evolution}
In DNMR, which incorporates second order corrections, the bulk pressure obeys
\cref{eq:dnmr-bulk}, with $\mathcal{R}$ given by \cref{eq:dnmr-R} and the $\mathcal{J}$ of
\cref{eq:dnmr-J} written here as
\begin{align}
\mathcal{J} & = -\ell_{\Pi q} \nabla^{\langle\mu\rangle} q_\mu
                -\tau_{\Pi q} q_\mu \nabla^{\langle\mu\rangle} P
                -\delta_{\Pi \Pi} \Pi \Theta
                - \lambda_{\Pi q} q_\mu \nabla^{\langle\mu\rangle} (\mu/T) \nonumber \\
 & \phantom{=}\; - \lambda_{\Pi \pi} \pi^{\mu \nu}\sigma_{\mu \nu}\,.
\end{align}
Besides the reasons given in \cref{subsec:dnmr-formalism}, the $\mathcal{K}$ terms are
squared in the time derivatives and would pose an additional challenge for
solving the system of equations. Because of this, among other
reasons, we avoid its usage.

To write these equations in SPH terms, we set
$\tilde \Pi = \Pi/\sigma$. To simplify, we define the shorthand $\tilde \zeta \equiv \zeta + (\delta_{\Pi \Pi} -\tau_\Pi)\Pi$
and after some algebra, using \cref{eq:sph-expansion-rate-sph}, we write
\[
\begin{aligned}
u^0 \tau_\Pi \sigma \ddt{\tilde \Pi} + \Pi & =
     \tilde \zeta \frac{u_j}{u_0} \ddt{u^j}
    -\tilde \zeta\left( u^0\vec \nabla \cdot \vec v + \mathcal{G}_\Theta \right)
     -  \lambda_{\Pi \pi} \pi^{\mu \nu}\sigma_{\mu \nu} \\
 &\phantom{=}\;
-\ell_{\Pi q_X} \nabla_\mu q^\mu_X
-\tau_{\Pi q_X} q^\mu_X \nabla_\mu P
-\lambda_{\Pi q} q_\mu \nabla^{\langle\mu\rangle} (\mu/T)
+\mathcal{R}\,.
\end{aligned}
\]
Ignoring the diffusion coupling,  we still need to take care of the term
$\pi^{\mu\nu} \sigma_{\mu\nu}$.

\subsubsection{Shear tensor contracted with viscous shear tensor}\label{subsubsec:sph-shear-contracted}

Let us consider the shear tensor
\[
\sigma^{\mu \nu} = \frac{1}{2}\left(\nabla^{\langle\mu\rangle} u^\nu + \nabla^{\langle\nu\rangle} u^\mu\right) - \frac{\Delta^{\mu \nu}}{\Delta^\lambda_\lambda}\Theta\,.
\]
What we want to consider is the term $\pi_{\mu \nu}\sigma^{\mu\nu}$. Since $\nabla^{\langle\mu\rangle} \equiv \Delta^{\mu \nu}\nabla_\nu$, then $\pi_{\sigma \mu}\nabla^{\langle\mu\rangle} = \pi_\sigma^\nu \nabla_\nu$. Substituting this property in the equation above and remembering that $\pi^\mu_\mu = 0$, we obtain that
\[
\pi_{\mu \nu}\sigma^{\mu\nu} = \pi_{\mu \nu} \nabla^\mu u^\nu = \pi^{\mu \nu} \nabla_\mu u_\nu
\]

We see that in fact, we already computed such quantity in
\cref{eq:sph-shear-viscous-contraction}. We then insert the
aforementioned equation in our equation of movement for bulk
pressure and see that, indeed we can write it as
\begin{align}
    \ddt{\tilde \Pi} = M_j^{\tilde \Pi} \ddt{u^j}+F^{\tilde \Pi}\,,
\end{align}
where
\begin{align}
     M_j^{\tilde \Pi} = \frac{1}{\sigma u_0 \tau_\Pi} \left(
     \tilde \zeta \frac{u_j}{u_0} - \lambda_{\Pi\pi} M_j^{\pi u}
     \right)+\mathrm{Diffusion \; terms}\,.
\end{align}
and
\begin{align}
     F^{\tilde \Pi} = \frac{-1}{\sigma u_0 \tau_\Pi}\left[
     \tilde\zeta \left(u^0 \vec \nabla v + \mathcal{G}_\Theta \right) + \Pi + \lambda_{\Pi \pi} F^{\pi u}
     - \mathcal{R}\right] + \mathrm{Diffusion \; terms}\,.
\end{align}

\subsection{Viscous shear tensor evolution}\label{subsec:sph-viscous-shear-evolution}

The equation for shear is similar to the Bulk equation, with the added caveat
that the tensorial structure makes the calculation lengthier. The shear tensor obeys \cref{eq:dnmr-shear}, with $\mathcal{R}^{\mu\nu}$
given by \cref{eq:dnmr-R} and the $\mathcal{J}^{\mu\nu}$ of \cref{eq:dnmr-J} written here as
\[
\begin{aligned}
    \mathcal{J}^{\mu \nu} = {}
& + 2\tau_\pi \Delta^{\mu \nu}_{\;\alpha \beta} \pi_\lambda^{ \alpha}\omega^{\beta \lambda}
- \delta_{\pi \pi} \pi^{\mu \nu} \Theta
- \tau_{\pi \pi} \Delta^{\mu \nu}_{\;\alpha \beta} \pi^{\lambda \alpha} \sigma_\lambda^{\beta}
+ \lambda_{\pi \Pi} \Pi \sigma^{\mu \nu}  \\
& - \tau_{\pi q} \Delta^{\mu \nu}_{\;\alpha \beta} q^{\alpha} \nabla^{\beta} P
 + \ell_{\pi q} \Delta^{\mu \nu}_{\;\alpha \beta} \nabla^{\alpha} q^{\beta}
+ \lambda_{\pi q} \Delta^{\mu \nu}_{\;\alpha \beta} q^{\alpha} \nabla^{\beta}\left(\mu/T\right)
\end{aligned}
\]
Once again, we ommit the terms $\mathcal{K}^{\mu\nu}$ for the same
reasons as before. Here, the projector operator $ \Delta^{\mu\nu}_{\quad \alpha\beta}$
is the symmetric traceless projector defined in the Conventions.
Since $ \Delta^{\mu\nu}_{\quad \alpha\beta} D \pi^{\alpha \beta}$ appears in
the LHS of both equations, it is a good idea to expand it.
\subsubsection{Transverse time derivative of viscous shear tensor}\label{subsubsec:sph-transverse-time-derivative}

We start by writing $\Delta^\mu_\alpha D\pi^{\alpha\beta}$. By using that
the shear viscous tensor is orthogonal to the four-velocity, one arrives at
\[
\Delta^\mu_\alpha D \pi^{\alpha \beta} = D\pi^{\mu\beta}
+u^\mu\pi^{\alpha\beta}Du_\alpha\,.
\]
By applying this expression twice, one gets
\[
\Delta^\nu_\beta \Delta^\mu_\alpha D \pi^{\alpha \beta} =
D\pi^{\mu\nu} + u^\mu\pi^{\alpha\nu}Du_\alpha
+ u^\nu\pi^{\alpha\mu}Du_\alpha\,.
\]
On another hand, if we return to the expression for
$\Delta^\mu_\alpha D \pi^{\alpha \beta}$ and multiply both sides by
$g_{\mu\beta}$, we obtain that $\Delta_{\alpha\beta}D\pi^{\alpha\beta}=0$.
Since $\Delta^\nu_\beta \Delta^\mu_\alpha D \pi^{\alpha \beta}$ is symmetric
by the swap $\mu \leftrightarrow \nu$, we have that
\[
\Delta^{\mu \nu}_{\quad\alpha\beta}D\pi^{\alpha \beta} = \Delta^\nu_\beta \Delta^\mu_\alpha D \pi^{\alpha \beta} = D\pi^{\mu\nu}+\left(u^\mu\pi^{\alpha\nu}+u^\nu\pi^{\alpha\mu}\right)Du_\alpha\,.
\]
We now use \cref{eq:sph-mat-derivative-vector,eq:sph-mat-derivative-tensor,eq:sph-time-derivative-u0}. We will also introduce the notation
\begin{align}
    A^{(\mu}B^{\nu)} = A^\mu B^\nu + A^\nu B^\mu\,.
\end{align}
Then, we may write
\begin{align}
    \Delta^{\mu \nu}_{\quad\alpha\beta}D\pi^{\alpha \beta} = u^0\frac{d\pi^{\mu\nu}}{dx^0}+ M^{\mu \nu \,\,D}_j \ddt u^j + F^{\mu \nu \, \, D},
\end{align}

where
\begin{align}
 M^{\mu \nu,\,D}_j & = u^0 u^{(\mu}\pi^{\nu)}_{\;\alpha}\left(\delta^\alpha_j -  \delta^\alpha_0 \frac{u_j}{u_0}\right) \\
 F^{\mu \nu \, \, D} & = u^0u^{(\mu}\pi^{\nu)}_{\;0} \mathcal{G}_u + u^{(\mu}\pi^{\nu)}_{\;\alpha}u^\rho u^\sigma \Gamma_{\rho \sigma}^\alpha
 + u^\alpha\pi^{\beta (\mu} \Gamma_{\alpha \beta}^{\nu)}
\end{align}

Compared to the bulk term, now we have a dependence on the
derivative of the four-velocity even before we start evaluating the RHS,
arising simply from the presence of the projector. However, as in the bulk
pressure case, we have the term $\diff \pi^{\mu\nu}/\diff x^0$ present.

\subsubsection{The scaled viscous shear tensor}\label{subsubsec:sph-scaled-shear}

We define
the scaled viscous shear tensor by
$\tilde \pi^{\mu\nu} = \pi^{\mu\nu}/\sigma$ as usual and insert this
definition inside the derivatives of the viscous shear tensor.
At the same time, one recovers \cref{eq:sph-expansion-rate}
and after some algebra, we get (below we display only the
relevant terms, with the remaining being represented by
``\dots'')
\[
\sigma \tau_\pi u^0 \ddt{\tilde \pi^{\mu\nu}} + \dots =
-u^0 \sigma \pi^{\mu\nu}(\delta_{\pi\pi}-\tau_\pi)\ddt{\sigma^{-1}} + \dots
\]
From now on, we will define $\tilde \delta_{\pi\pi} = \delta_{\pi\pi} - \tau_\pi $ \footnote{This term is necessary for stability, where $\delta_{\pi \pi} = \frac{4}{3} \tau_\pi$}.
We use \cref{eq:sph-evo-specific-density,eq:refconv}
\[
\begin{aligned}
    \sigma \tau_\pi u^0 \ddt{\tilde \pi^{\mu\nu}} & + \dots =
    &- \pi^{\mu\nu} \tilde \delta_{\pi\pi} \left[
 u^0 \vec \nabla \cdot \vec v
- \frac{u_j}{u_0}\ddt{u^j} +\mathcal{G}_\Theta  \right]
\end{aligned}
\]

where we defined
\begin{align}
    M^{\mu \nu, \, \delta_{\pi\pi}}_j  & = - \pi^{\mu \nu } \frac{u_j}{u_0} \\
    F^{\mu \nu, \,\delta_{\pi\pi}} & = \pi^{\mu \nu} \left( \mathcal{G}_\Theta + u^0\vec \nabla \cdot \vec v\right)\,.
\end{align}

We have essentially three terms to deal with: Terms proportional to
$\sigma^{\mu\nu}$, one term proportional to
$\Delta^{\mu \nu}_{\;\alpha \beta} \pi_\lambda^{ \alpha}\omega^{\beta \lambda}$
and another to
$\Delta^{\mu \nu}_{\;\alpha \beta} \pi^{\lambda \alpha} \sigma_\lambda^{\beta}$

\subsubsection{Shear viscous tensor contracted with vorticity and shear tensor}

The terms $\Delta^{\mu \nu}_{\;\alpha \beta} \pi_\lambda^{ \alpha}\omega^{\beta \lambda}$  and $\Delta^{\mu \nu}_{\;\alpha \beta} \pi^{\lambda \alpha} \sigma_\lambda^{\beta}$  will have very similar structure. For start, both terms contains the structure $\Delta^{\mu \nu}_{\;\alpha \beta} \pi_\lambda^\alpha$. Using the property that  $\Delta^\mu_\alpha \pi^{\alpha\nu} = \pi^{\mu\nu}$, we write it as
\begin{align}
\Delta^{\mu \nu}_{\;\alpha \beta} \pi_\lambda^\alpha=\frac{1}{2}\left(
\pi^\mu_\lambda\Delta^\nu_\beta+\pi^\nu_\lambda\Delta^\mu_\beta\right)-\frac{\Delta^{\mu\nu}}{\Delta^\alpha_\alpha}\pi_{\beta\lambda}
\label{eq:sph-common-term-shear-visc}
\end{align}

Let us recap the definitions of the vorticity, given in
\cref{subsec:dnmr-formalism}, and of the shear tensor, \cref{eq:shear-tensor}.
Hence, it is worth considering the quantity $\Delta^\nu_\beta\pi^\mu_\lambda\left(\nabla^{\langle\beta\rangle} u^\lambda \pm \nabla^{\langle\lambda\rangle} u^\beta \right)/2$. We will use for that the properties that $\Delta^\mu_\sigma\Delta^{\sigma\nu} = \Delta^{\mu\nu}$ and $\Delta^\mu_\sigma\Delta^{\sigma\nu} = \Delta^{\mu\nu}$ and $\Delta^\mu_\sigma \nabla_\nu u^\sigma = \nabla_\nu u^\mu$ and get that
\[
\begin{aligned}
\frac{\Delta^\nu_\beta\pi^\mu_\lambda\left(\nabla^{\langle\beta\rangle} u^\lambda \pm \nabla^{\langle\lambda\rangle} u^\beta \right)}{2} & =
\frac{1}{2}\left(
    \Delta^{\nu\alpha}\pi^\mu_\lambda \nabla_\alpha u^\lambda
    \pm \pi^{\mu \alpha }\nabla_\alpha u^\nu
    \right) \\ & =
\frac{1}{2}\left(
    g^{\nu\alpha}\pi^\mu_\lambda \nabla_\alpha u^\lambda - u^\nu \pi^\mu_\lambda D u^\lambda
    \pm\pi^{\mu \alpha }\nabla_\alpha u^\nu
\right)\,.
\end{aligned}
\]
It remains to take care of the third term in \cref{eq:sph-common-term-shear-visc}. Vorticity is anti-symetric in the indices $\beta$, $ \lambda$, hence when contract it with the symmetric viscous shear tensor $\pi_{\beta \lambda}$, it will yield zero.
For the shear tensor, we will have symmetric terms and a factor two will arise. The
result is that the contributions of the third term in the aforementioned equations are
\[
\begin{aligned}
\frac{\pi_{\beta \lambda}\left(\nabla^{\langle\beta\rangle} u^\lambda - \nabla^{\langle\lambda\rangle} u^\beta \right)}{2} & = 0 \\
\frac{\pi_{\beta \lambda}\left(\nabla^{\langle\beta\rangle} u^\lambda + \nabla^{\langle\lambda\rangle} u^\beta \right)}{2} &
    = \pi_{\beta \lambda}\nabla^{\langle\beta\rangle} u^\lambda
    = \pi^\beta_\lambda \nabla_\beta u^\lambda \,.
\end{aligned}
\]

Lastly, we need to compute the terms proportional to $\Theta$ in $\sigma^{\mu\nu}$.
These terms are fairly simple and results in $\Delta^{\beta \lambda}\Delta^\nu_\beta \pi^\mu_\lambda = \pi^{\mu \nu}$ and $\Delta^{\beta \lambda}\pi_{\beta_\lambda} = 0$
(because the viscous shear tensor is traceless).

Now we are ready to adjust the pieces and obtain, grouping some terms to deal with individual blocks,
\[
\begin{aligned}
\Delta^{\mu \nu}_{\;\alpha \beta} \pi_\lambda^{ \alpha}\omega^{\beta \lambda} & = \frac{1}{4}\left(
    g^{\nu\alpha}\pi^\mu_\lambda
  + g^{\mu\alpha}\pi^\nu_\lambda
\right)\nabla_\alpha u^\lambda -\frac{1}{4}\left(
    u^\nu \pi^\mu_\lambda
  + u^\mu \pi^\nu_\lambda
 \right) D u^\lambda -\frac{1}{4}\left(
    \pi^{\mu \alpha }\nabla_\alpha u^\nu
   +\pi^{\nu \alpha }\nabla_\alpha u^\mu
  \right) \\
\Delta^{\mu \nu}_{\;\alpha \beta} \pi_\lambda^{ \alpha}\sigma^{\beta \lambda} & = \frac{1}{4}\left(
    g^{\nu\alpha}\pi^\mu_\lambda
  + g^{\mu\alpha}\pi^\nu_\lambda
\right)\nabla_\alpha u^\lambda -\frac{1}{4}\left(
    u^\nu \pi^\mu_\lambda
  + u^\mu \pi^\nu_\lambda
\right) D u^\lambda +\frac{1}{4}\left(
    \pi^{\mu \alpha}\nabla_\alpha u^\nu
  + \pi^{\nu \alpha }\nabla_\alpha u^\mu
\right) \\
& -\frac{\Delta^{\mu\nu}}{\Delta^\alpha_\alpha}\pi^{\beta \lambda} \nabla_\beta u_\lambda
  -\frac{\pi^{\mu\nu}}{\Delta^\alpha_\alpha}\Theta
\end{aligned}
\]
Hence, it is useful to evaluate the terms in parenthesis individually and bring the pieces together later, using the notation $A^{(\mu}B^{\nu)} \equiv A^\mu B^\nu + A^\nu B^\mu$ (no factor of $1/2$), already used above.
\begin{itemize}
    \item $\vec{\left( g^{\nu\alpha}\pi^\mu_\lambda + g^{\mu\alpha}\pi^\nu_\lambda \right)\nabla_\alpha u^\lambda}$
\end{itemize}
As usual, we separate time derivatives $\nabla_0$ from $\nabla_i$ and then separate derivatives $\nabla_0 u^0$ from $\nabla_0 u^i$. We use \cref{eq:sph-nabla0-vector} to write the equation in terms
of total derivatives and explicitly open the covariant derivative.
Lastly we use \cref{eq:sph-time-derivative-u0} to get rid of the
time derivative of $u^0$. After rearranging some terms and identifying some places where we can recover covariance
\begin{align}
\begin{aligned}
g^{\alpha(\mu}\pi^{\nu)}_\lambda \nabla_\alpha u^\lambda = {}&
\left(
g^{0(\mu}\pi^{\nu)}_j - g^{0(\mu}\pi^{\nu)}_0 \frac{u_j}{u_0}
\right)\ddt{u^j}
+ g^{0(\mu}\pi^{\nu)}_0\mathcal{G}_u \\
- & v^j\partial_j u^\alpha g^{0(\mu}\pi^{\nu)}_\alpha
+  g^{i(\mu}\pi^{\nu)}_\alpha \partial_i u^\alpha
+\Gamma_{\beta\sigma}^\alpha u^\sigma g^{\beta(\mu}\pi^{\nu)}_\alpha
\end{aligned}
\end{align}

\begin{itemize}
    \item $\vec{\left(u^\nu \pi^\mu_\lambda + u^\mu \pi^\nu_\lambda \right) D u^\lambda}$
\end{itemize}
 This is a somewhat simpler term to deal with. One has to employ
 \cref{eq:sph-mat-derivative-vector} separately for the terms that
 are derivatives of $u^0$ and $u^j$,
followed by \cref{eq:sph-time-derivative-u0}, which results in, after some
rearranging
\begin{align}
\begin{aligned}
 u^{(\mu} \pi^{\nu)}_\lambda D u^\lambda = {} & \left[
 u^{(\mu} \pi^{\nu)}_j - u^{(\mu} \pi^{\nu)}_0\frac{u_j}{u_0}
\right]u^0\ddt{u^j} + u^{(\mu} \pi^{\nu)}_0u^0\mathcal{G}_u
 -u^{(\mu} \pi^{\nu)}_\alpha u^\rho \Gamma^\alpha_{\rho\sigma}u^\sigma
 \end{aligned}
\end{align}

\begin{itemize}
    \item $\vec{\pi^{\mu \alpha}\nabla_\alpha u^\nu +\pi^{\nu \alpha }\nabla_\alpha u^\mu}$
\end{itemize}

The first thing to notice is that the two terms here are the symmetric in $\mu$ and $\nu$. Hence it is sufficient to expand $\pi^{\mu \alpha }\nabla_\alpha u^\nu$ and symmetrize in the final step. The procedure is exactly the same,
by using \cref{eq:sph-nabla0-vector}.
Now, the time derivative needs to be replaced by
\cref{eq:sph-time-derivative-u0} when $\nu \neq 0$. The way this is
accomplished in this expression is by using \cref{eq:sph-unu}.
Hence, the final expression will be
\begin{align}
\begin{aligned}
\pi^{\alpha (\mu}\nabla_\alpha u^{\nu)} = &
\left(
\pi^{0 (\mu} \delta^{\nu)}_j - \pi^{ 0 (\mu } \delta^{\nu)}_0\frac{u_j}{u_0}
\right)\ddt{u^j} +\left(
\pi^{k (\mu} - v^k\pi^{0(\mu} \right)\partial_k u^{\nu)} \\
+ &\, {}\pi^{\rho(\mu}\Gamma^{\nu)}_{\rho\sigma} u^\sigma + \pi^{0(\mu}\delta^{\nu)}_0\mathcal{G}_u\,.
\end{aligned}
\end{align}

We have enough elements to piece together the vorticity term, which we write as $\Delta^{\mu \nu}_{\;\alpha \beta} \pi_\lambda^{ \alpha}\omega^{\beta \lambda} = M^{\mu \nu \,\, \Delta\omega}_j \ddt{u^j} + F^{\mu \nu \,\,\Delta \omega}$, where
\begin{align}
    M^{\mu \nu \,\, \Delta\omega}_j = \frac{1}{4}\left(
g^{0(\nu}\pi^{\mu)}_j - g^{0(\mu}\pi^{\nu)}_0\frac{u_j}{u_0}
-u^{(\mu} \pi^{\nu)}_j u^0 +\frac{u_j}{u_0} u^{(\mu} \pi^{\nu)}_0 u^0
-\pi^{0(\mu} \delta^{\nu)}_j + \pi^{0(\mu} \delta^{\nu)}_0 \frac{u_j}{u_0}
\right)
\end{align}
\begin{align}
    \begin{aligned}
      F^{\mu \nu \,\,\Delta \omega}=  -\,&\frac{1}{4}\left(v^j\partial_j u^\alpha g^{0(\mu} \pi^{\nu)}_\alpha - \partial_i u^\alpha g^{i(\mu }\pi^{\nu)}_\alpha+\pi^{k (\mu}\partial_k u^{\nu)} - v^k\pi^{0(\mu} \partial_k u^{\nu)}\right)\\
+\,&\frac{1}{4}\left(
 g^{0(\mu}\pi^{\nu)}_0 - u^{(\mu} \pi^{\nu)}_0 u^0 - \pi^{0(\mu}\delta^{\nu)}_0
\right)\mathcal{G}_u \\+\,&\frac{1}{4}
\left(
\Gamma_{\rho\sigma}^\alpha u^\sigma  g^{\rho(\mu} \pi^{\nu)}_\alpha + u^{(\mu} \pi^{\nu)}_\alpha u^\rho \Gamma^\alpha_{\rho\sigma}u^\sigma - \pi^{\rho(\mu}\Gamma_{\rho\sigma}^{\nu)} u^\sigma
\right)
    \end{aligned}
\end{align}

Similarly, for sigma, where the last two terms were already dealt with in \cref{eq:sph-shear-viscous-contraction,eq:sph-expansion-rate}, we can write $\Delta^{\mu \nu}_{\;\alpha \beta} \pi_\lambda^{ \alpha}\sigma^{\beta \lambda} = M^{\mu \nu \,\, \Delta \sigma }_j \ddt{u^j} + F^{\mu \nu \,\, \Delta \sigma}$, where
\begin{align}
    \begin{aligned}
    M^{\mu \nu \,\, \Delta \sigma }_j =\frac{1}{4}\left[
g^{0(\nu}\pi^{\mu)}_j - g^{0(\mu}\pi^{\nu)}_0\frac{u_j}{u_0}
-u^{(\mu} \pi^{\nu)}_j u^0 +\frac{u_j}{u_0} u^{(\mu} \pi^{\nu)}_0 u^0 \right. \\
\left.
-\frac{4\Delta^{\mu\nu}}{\Delta^\alpha_\alpha}\left(\pi^0_{\,j}-\pi^0_{\,0} \frac{u_j}{u_0} \right)
+\pi^{0(\mu} \delta^{\nu)}_j +\left(- \pi^{0(\mu} \delta^{\nu)}_0
+ 4 \frac{\pi^{\mu\nu}}{\Delta^\alpha_\alpha}\right)\frac{u_j}{u_0}
\right]
    \end{aligned}
\end{align}
\begin{align}
    \begin{aligned}
      F^{\mu \nu \,\, \Delta \sigma}=  -\,&\frac{1}{4}\left[v^j\partial_j u^\alpha g^{0(\mu} \pi^{\nu)}_\alpha - \partial_i u^\alpha g^{i(\mu }\pi^{\nu)}_\alpha\right. \\
& \left. + \frac{4\Delta^{\mu\nu}}{\Delta^\alpha_\alpha} \left(
    \pi^i_{\,\sigma}-v^i\pi^0_{\,\sigma}
    \right)\partial_i u^\sigma
-\pi^{k (\mu}\partial_k u^{\nu)} + v^k\pi^{0(\mu} \partial_k u^{\nu)}\right]\\
+\,&\frac{1}{4}\left(
 g^{0(\mu}\pi^{\nu)}_0 - u^{(\mu} \pi^{\nu)}_0 u^0 + \pi^{0(\mu}\delta^{\nu)_0 } -\frac{4\Delta^{\mu\nu}}{\Delta^\alpha_\alpha}\pi^0_{\,0}
\right)\mathcal{G}_u \\+\,& \frac{1}{4}
\left(
\Gamma_{\rho\sigma}^\alpha u^\sigma  g^{\rho(\mu} \pi^{\nu)}_\alpha + u^{(\mu} \pi^{\nu)}_\alpha u^\rho \Gamma^\alpha_{\rho\sigma}u^\sigma + \pi^{\rho(\mu}\Gamma_{\rho\sigma}^{\nu)} u^\sigma
-\frac{4\Delta^{\mu\nu}}{\Delta^\alpha_\alpha} \pi^\sigma_{\,\rho} \Gamma^\rho_{\sigma\nu}u^\nu
\right) \\
&   -\frac{\pi^{\mu\nu}}{\Delta^\alpha_\alpha}\left(
u^0\ddt{\ln \sqrt{-g}}
+ \mathcal{G}_u
+u^0\vec \nabla \cdot \vec v
\right)
    \end{aligned}
\end{align}
\subsubsection{Shear tensor}\label{subsubsec:sph-shear-tensor}

Lastly, we also have the shear tensor $\sigma^{\mu\nu}$, which appears by
itself. We can expand the projectors in its definition and, as to allow one to write the expression in terms of the total derivative,
bring the covariant derivative index down using the metric
\[
    \sigma^{\mu\nu} = \frac{1}{2}\left(g^{0(\mu} \nabla_0 u^{\nu)}
                                        + g^{j(\mu} \nabla_j u^{\nu)}\right)
    -\frac{1}{2}u^{(\mu} Du^{\nu)} -\frac{\Delta^{\mu\nu}}{\mathcal{D}}\Theta\,,
\]
and then we are ready to employ \cref{eq:sph-mat-derivative-vector,eq:sph-nabla0-vector,eq:sph-unu,eq:sph-expansion-rate,eq:sph-evo-specific-density} one gets $\sigma^{\mu\nu} = M^{\mu \nu \,\, \sigma}_j \ddt{u^j} + F^{\mu \nu \,\, \sigma}$, with

\begin{align}
\label{eq:sph-msigma}
    M^{\mu \nu \,\, \sigma} =  \frac{1}{2}\left[\left(
                                        g^{0(\mu}- u^0 u^{(\mu}
                                        \right)\left(
                                        \delta^{\nu)}_j - \delta^{\nu)}_0 \frac{u_j}{u_0}
                                        \right)
    + 2\frac{\Delta^{\mu\nu}}{\Delta^\lambda_\lambda}\frac{u_j}{u_0}
    \right]
\end{align}
\begin{align}
\label{eq:sph-fsigma}
\begin{aligned}
    F^{\mu \nu \,\, \sigma} =   - & \frac{1}{2}\left(v^j g^{0(\mu}-g^{j(\mu}\right) \partial_j u^{\nu)}
    - \frac{\Delta^{\mu\nu}}{\Delta^\lambda_\lambda} \left[
        + u^0\ddt{\ln \sqrt{-g}}
+ \mathcal{G}_u
+u^0\vec \nabla \cdot \vec v
    \right] \\
    - & \frac{1}{2} \left(
    -u^\sigma g^{\rho(\mu}  + u^\rho u^\sigma u^{(\mu}
    \right)\Gamma_{\rho\sigma}^{\nu)}+ \frac{1}{2} \left(
                                        g^{0(\mu}- u^0 u^{(\mu}
                                        \right) \delta^{\nu)}_0 \mathcal{G}_u
\end{aligned}
\end{align}
\subsubsection{\texorpdfstring{$\mathcal{R}$ terms}{mathcalR terms}}

we have
\begin{align}
    \mathcal{R} =  \varphi_6 \Pi \pi^{\mu\nu}
             + \varphi_7 \Delta^{\mu\nu}_{\quad\alpha\beta} \pi^{\lambda \alpha }  \pi_\lambda^{\;\beta}
			 + \varphi_8 \Delta^{\mu\nu}_{\quad\alpha\beta} q^\alpha q^\beta
\end{align}

The first term is trivial, and we will deal with the diffusion terms later. Therefore, we only need to be concerned with the $\phi_7$ term. Using \cref{eq:sph-common-term-shear-visc}

\[
\Delta^{\mu\nu}_{\quad\alpha\beta} \pi^{\lambda \alpha }  \pi_\lambda^{\;\beta} = \frac{1}{2}\left(
\pi^{\mu\lambda}\Delta^\nu_\beta\pi_\lambda^{\;\beta}+\pi^{\nu\lambda}\Delta^\mu_\beta\pi_\lambda^{\;\beta}\right)-\frac{\Delta^{\mu\nu}}{\Delta^\alpha_\alpha}\pi^{\beta \lambda}\pi_{\beta\lambda}.
\]
Using that
\[
\Delta^\nu_\beta \pi^\beta_\lambda = \pi^\nu_\lambda
\]
we find
\begin{equation}
    \Delta^{\mu\nu}_{\quad\alpha\beta} \pi^{\lambda \alpha }  \pi_\lambda^{\;\beta} = \pi^{\mu \lambda} \pi^\nu_\lambda - \frac{\Delta^{\mu \nu}}{\Delta^\alpha_\alpha} \pi^\lambda_\beta \pi^\beta_\lambda
\end{equation}
\subsubsection{Putting the pieces together}\label{subsubsec:sph-putting-together}

Using the matrix formalism
\[
\begin{aligned}
\sigma \tau_\pi u^0 \ddt{\tilde \pi^{\mu\nu}}= \\-
\left[\tau_\pi  \left( M^{\mu \nu  \, \, D}_j
              +\frac{ \tilde \delta_{\pi\pi}}{\tau_\pi}M^{\mu \nu \, \, \delta_{\pi\pi}}_j
        -2M^{\mu \nu \, \, \Delta\omega}_j    \right) + \tau_{\pi \pi}M^{\mu \nu \, \, \Delta\sigma}_j  - (2\eta+\lambda_{\pi \Pi}\Pi)M^{\mu \nu \, \, \sigma}_j \right]\ddt{u^j}  \\
- \pi^{\mu \nu }-\tilde \delta_{\pi\pi} F^{\mu \nu\, \,\delta_{\pi\pi}}
-\tau_\pi F^{\mu \nu \, \, D} +2\tau_\pi F^{\mu \nu \, \, \Delta \omega}
-\tau_{\pi \pi}F^{\mu \nu \, \, \Delta\sigma} +  (2\eta+\lambda_{\pi \Pi}\Pi)F^{\mu \nu \, \, \sigma}\\
- \tau_{\pi q} \Delta^{\mu \nu}_{\;\alpha \beta} q^{\alpha} \nabla^{\beta} P
 + \ell_{\pi q} \Delta^{\mu \nu}_{\;\alpha \beta} \nabla^{\alpha} q^{\beta}
+ \lambda_{\pi q} \Delta^{\mu \nu}_{\;\alpha \beta} q^{\alpha} \nabla^{\beta}\left(\mu/T\right)+\mathcal{R}^{\mu\nu}\\
\end{aligned}
\]

\subsubsection{Choosing components to evolve}\label{subsubsec:sph-components-shear}

It is important to notice that, due to the constraints
in the viscous shear tensor, one does not need to evaluate
the derivatives for all components, making computations more
efficient. Indeed, one needs to compute only 5 derivatives.
However, the choice is not unique.

We choose to evolve the components $\pi^{11}$, $\pi^{12}$, $\pi^{22}$, $\pi^{31}$ and $\pi^{32}$. Now, we need to calculate the other components, remembering that $\pi^{\mu \nu}$ is symmetric.

From the null trace condition
\begin{equation}
    \pi^\mu_\nu =0
\end{equation}
\begin{align}
    \begin{aligned}
    &g_{33}\pi^{33} + 2 g_{30} \pi^{30}  =  \\
    &- (g_{00}\pi^{00} + g_{11}\pi^{11}  +g_{22}\pi^{22} + 2 g_{21} \pi^{12} + 2 g_{31} \pi^{31}+  2 g_{32} \pi^{32} + 2g_{01} \pi^{01} +2g_{02} \pi^{02}).
    \end{aligned}
\end{align}
From the orthogonality
\begin{equation}
    u_\mu \pi^{\mu \nu} = 0
\end{equation}
\begin{equation}
\label{eq:sph-pi0j}
    \pi^{0j} = -\frac{u_i}{u_0} \pi^{ij},
\end{equation}
then, substituting back in the null trace equation,
\begin{align}
\begin{aligned}
  \pi^{33}  = -\frac{1}{g_{33} - 2 \frac{u_3}{u_0} g_{03}} \left[g_{00}\pi^{00} + \left(g_{11} - 2g_{01} \frac{u_1}{u_0} \right)\pi^{11} + \left(g_{22} - 2g_{02} \frac{u_2}{u_0} \right)\pi^{22} \right. \\  + \left(2g_{21} - 2g_{02} \frac{u_1}{u_0} -2g_{01}\frac{u_2}{u_0}\right) \pi^{12} + \left(g_{31} - 2 g_{01} \frac{u_3}{u_0} - 2 g_{30} \frac{u_1}{u_0}\right) \pi^{31} \\ \left.+ \left( g_{32} - 2g_{02} \frac{ u_3}{u_0} - 2 g_{30} \frac{u_2}{u_0} \right) \pi^{32}\right].
\end{aligned}
\end{align}

To calculate $\pi^{00}$, we can contract the orthogonality equation with the four-velocity
\begin{align}
    u_\mu u_\nu \pi^{\mu\nu} = 0\\
    u^2_0 \pi^{00} + u_i u_j \pi^{ij} + u_i u_0 \pi^{i0} + u_0 u_i \pi^{0i}= 0,
\end{align}
we then substitute \cref{eq:sph-pi0j} and use the symmetry property and find
\begin{equation}
    \pi^{00} = \frac{u_j u_i}{u^2_0}  \pi^{ij}.
\end{equation}

The left components can be obtained using the symmetry of the shear viscosity tensor.

\section{Diffusion with multiple charges}
\label{sec:sph-diffusion-multiple-charges}
When there is more than one conserved charge, we follow \cite{Fotakis:2022usk}.
The DNMR equations for the diffusion generalize \cref{eq:dnmr-diffusion} to
\begin{equation}
    \tau^{X\;Y}_{q} \Delta^\mu_\nu Dq_Y^\nu + q_X^\mu = \kappa^{X\;Y} \nabla^{\langle\nu\rangle} \alpha_Y  + \mathcal{J_X^\mu} + \mathcal{K_X^\mu} + \mathcal{R_X^\mu},
\end{equation}
where
\begin{align}
    \mathcal{J_X^\mu} &= -\tau^{X\;Y}_{q}q^Y_\nu w^{\nu \mu} - \delta^{X\;Y}_{qq} q_Y^\nu \Theta - l^{X}_{q\Pi } \nabla^{\langle\nu\rangle} \Pi + l^X_{q\pi} \Delta^{\mu\nu} \nabla^{\langle\lambda\rangle} \pi_{\lambda_\nu} + \tau^{X}_{q\Pi}\Pi \nabla^{\langle\mu\rangle} P \\   &  - \tau^X_{q \pi} \pi^{\mu}_{\nu} \nabla^{\langle\nu\rangle} P -\lambda^{X\;Y}_{qq}q^Y_\nu \sigma^{\mu\nu} + \lambda^{X\;Y}_{q\Pi} \Pi \nabla^{\langle\mu\rangle} \alpha_Y - \lambda^{X\;Y}_{q\pi}\pi^\mu_\nu \nabla^{\langle\nu\rangle} \alpha_Y, \\
    \mathcal{R_X^\mu} &= \phi^{X\;Y}_4 q^Y_\nu \pi^{\mu\nu} + \phi^{X\;Y}_5 \Pi q_Y^\mu.
\end{align}
The $\mathcal{K}$ terms are ignored, as before. The coefficients $l_{q\pi}$ and
$l_{q\Pi}$ are assumed to be zero \cite{Denicol:2018wdp}, to simplify the calculations.

\subsubsection{\texorpdfstring{$ \tau^{X\;Y}_q \Delta^\mu_\nu Dq_Y^\nu$}{tauXYq Deltamunu DqYnu}}

Hiding the charge index,
\begin{align}
     \Delta^\mu_\nu Dq^\nu = D q^\mu - u^\mu u_\nu D q^\nu = Dq^\mu + u^\mu q_\nu D u^\nu = u^0 \ddt{q^\mu}\\  + u^\mu q_\nu D^\nu + u^\nu \Gamma^\mu_{\nu \sigma} q^\sigma.
\end{align}
The first term can be written using the extensive $\tilde{q}^\mu = q^\mu/\sigma$
\begin{equation}
  u^0  \ddt{q^\mu} = - q^\mu \Theta + \sigma u^0 \ddt{\tilde{q}^\mu}.
\end{equation}
The second term is, using \cref{eq:sph-mat-derivative-vector} together with \cref{eq:sph-unu},
\begin{equation}
    q_\nu D u^\nu  =  u^0 \left(q_k - q_0 \frac{u_k}{u_0}\right) \ddt{u^k} + u^0 q^0 \mathcal{G}_u + q_\mu u^\nu \Gamma^\mu_{\nu \sigma} u^\sigma.
\end{equation}

We can write this as, with the charge index,
\begin{equation}
    \tau^{X\;Y}_q \Delta^\mu_\nu Dq_Y^\nu =  \tau^{X\;Y}_q \sigma u^0 \ddt{\tilde{q_Y}^\mu} -\tau^{X\;Y}_q q_Y^\mu  \Theta +   \tau^{X\;Y}_q M^{\mu \; \Delta D}_{Y\;k} \ddt{u^k} + \tau^{X\;Y}_q F_Y^{\mu \;\Delta D },
\end{equation}
with
\begin{align}
    M^{\mu \; \Delta D}_{X\;k} &= u^\mu u^0 \left(q_{X\;k} - q_{X\;0} \frac{u_k}{u_0}\right)\\
     F^{\mu \;\Delta D }_Y &= u^\mu u^0 q_Y^0 \mathcal{G}_u + u^\mu q_{Y\;\alpha} u^\nu \Gamma^\alpha_{\nu \sigma} u^\sigma  + u^\nu \Gamma^\mu_{\nu \sigma} q_Y^\sigma \\
\end{align}
where the $\Theta$ term was left out from the masses and matrices since it will be combined with other $\Theta$ terms later.

\subsubsection{\texorpdfstring{$ \nabla^{\langle\nu\rangle} \alpha_Y$}{nablanuperp alphaY}}

The term $ \nabla^{\langle\nu\rangle} \alpha_Y$ can be written as
\begin{align}
    \nabla^{\langle\mu\rangle} \alpha_Y &= \Delta^\mu_\nu d^\nu \alpha_Y =  d^\mu \alpha_Y - u^\mu D\alpha =  g^{\mu0} \partial_0 \alpha_Y + g^{\mu i} \partial_i \alpha_Y  - u^\nu u^0  \ddt{\alpha_Y} \\ &=(g^{\mu 0} - u^\mu u^0) \ddt{\alpha_Y} + \left(g^{\mu k} - g^{\mu 0} \frac{u^k}{u^0}\right) \partial_k \alpha_Y.
\end{align}

Then, we need to determine $\ddt{\alpha_Y}$
\begin{equation}
\begin{aligned}
    \ddt{\alpha_Y} &= \frac{1}{T}\ddt{\mu_Y} - \frac{\mu_Y}{T^2} \ddt{T} \\
    &= \frac{1}{T}\left[\frac{\partial \mu_Y}{\partial s} - \frac{\mu_Y}{T} \frac{\partial T}{\partial s}\right] \ddt{s} + \frac{1}{T}\left[\frac{\partial \mu_Y}{\partial n_Z} - \frac{\mu_Y}{T} \frac{\partial T}{\partial n_Z}\right] \ddt{ n_Z}
\end{aligned}
\end{equation}
Writing it with the extensive quantities and using \cref{eq:sph-dsdnrewr}, we have
\begin{equation}
    \nabla^{\langle\mu\rangle} \alpha_Y = M^{ \mu ;\nabla \alpha}_{Y\;j} \ddt{u^j} + R^{ \mu ;\nabla \alpha}_{Y\;Z}\ddt{N_Z} + A^{ \mu ;\nabla \alpha}_{Y\;\Theta} \Theta + F^{ \mu ;\nabla \alpha}_Y
\end{equation}
with
\begin{align}
    M^{ \mu ;\nabla \alpha}_{Y\;j}  &= (g^{\mu 0} - u^\mu u^0)  \frac{\sigma}{T}\left[\frac{\partial \mu_Y}{\partial s} - \frac{\mu_Y}{T} \frac{\partial T}{\partial s}\right]M^S_j \\
    R^{ \mu ;\nabla \alpha}_{Y\;Z} &= (g^{\mu 0} - u^\mu u^0)\left(\left[\frac{\partial \mu_Y}{\partial s} - \frac{\mu_Y}{T} \frac{\partial T}{\partial s}\right] R^s_Z+ \left[\frac{\partial \mu_Y}{\partial n_Z} - \frac{\mu_Y}{T} \frac{\partial T}{\partial n_Z}\right]\right) \frac{\sigma}{T}\\
    \label{eq:sph-anabla-theta}
     A^{ \mu ;\nabla \alpha}_{Y\;\Theta} &= (g^{\mu 0} - u^\mu u^0)\left(-\frac{1}{u^0} \frac{s}{T}\left[\frac{\partial \mu_Y}{\partial s} - \frac{\mu_Y}{T} \frac{\partial T}{\partial s}\right] -  \frac{1}{u^0} \frac{n_Z}{T}\left[\frac{\partial \mu_Y}{\partial n_Z} - \frac{\mu_Y}{T} \frac{\partial T}{\partial n_Z}\right]\right)\\
     F^{ \mu ;\nabla \alpha}_Y & = (g^{\mu 0} - u^\mu u^0) \frac{\sigma}{T}\left[\frac{\partial \mu_Y}{\partial s} - \frac{\mu_Y}{T} \frac{\partial T}{\partial s}\right] F^S + \left(g^{\mu k} - g^{\mu 0} \frac{u^k}{u^0}\right) \partial_k \alpha_Y
\end{align}
\subsubsection{Final form}\label{subsubsec:sph-final-form}
The equation is
\begin{equation}
    \tau^{ab}_{q} \Delta^\mu_\nu Dq^\nu_Y + q^\mu_X = \kappa^{ab} \nabla^{\langle\nu\rangle} \alpha_Y -\tau^{ab}_{q}q^\mu_Y \Theta.
\end{equation}
Then, using the equations found in previous sections
\begin{align}
    \tau^{ab}_q \sigma u^0 \ddt{\tilde{q}^\mu_Y} -\tau^{ab}_q q^\mu_Y   \Theta &+   \tau^{ab}_q M^{\mu \; \Delta D}_{k\;Y} \ddt{u^k} + \tau^{ab}_q F^{\mu \;\Delta D }_Y +q_X^\mu  = - \tau^{ab}_{q} q_Y^\mu \Theta\\
    &+\kappa^{ab} \left[M^{\mu\, \nabla{\alpha}}_{j\;Y} \ddt{u^j} + R^{\mu\, \nabla{\alpha}}_{Y\;Z }\ddt{N_Z} + A^{\mu\, \nabla{\alpha}}_{\Theta\,Y} \Theta + F^{\mu\, \nabla{\alpha}}_Y\right]\\
\end{align}

we find the following equations, with the transport coefficients being matrices (for a single charge they reduce to scalars),
\begin{align}
    \ddt{\tilde{q}^\mu_Y} = M^{\mu \;\tilde q}_{j\; Y} \ddt{u^j}  + R^{\mu \;\tilde q}_{Y\; Z} \ddt{N_Z} + F^{\mu \;\tilde q}_Y,
\end{align}
where
\begin{align}
   M^{\mu \;\tilde q}_{j\;Y} &=  (\tau^{-1}_q)_{ba}[-\tau^{ab}_qM^{\mu \; \Delta D}_{j\;Y}
   + \kappa^{ab} M^{\mu\, \nabla{\alpha}}_{j\; Y}
   - \kappa^{ab} A^{\mu\; \nabla \alpha}_\Theta u_j/u_0]\frac{1}{\sigma u^0 }\\
   R^{\mu \;\tilde q}_{bc} &= (\tau^{-1}_q)_{ba} \frac{ \kappa^{ab} R^{\mu\, \nabla{\alpha}}_{bc}  }{\sigma u^0}\\
   F^{\mu \;\tilde q}_Y &=  (\tau^{-1}_q)_{ba} [-\tau^{ab}_qF^{\mu \;\Delta D } -q^\mu_Y    +\kappa^{ab}  F_Y^{\mu\, \nabla{\alpha_X}}
   +\kappa^{ab} A^{\mu\; \nabla \alpha}_{\Theta \;Y} ( u^0 \vec \nabla \cdot \vec v + \mathcal{G}_u + u^0\ddt{}\ln\sqrt{-g}) ]\frac{1}{\sigma u^0 }
\end{align}

The intensive version is related to this one by
\begin{align}
    M_{j\;Y}^{\mu \;q} & = \sigma  M_{j\;Y}^{\mu \; \tilde q} + (\tau^{-1}_q)_{ba} \tau^{ab}_q\frac{q_Z^\mu}{u^0}\frac{u_j}{u_0} \\
    F_{j\;Y}^{\mu \;q} & = \sigma  F^{\mu \; \tilde q}_Y  - (\tau^{-1}_q)_{ba} \tau^{ab}_q\frac{q_Y^\mu}{u_0}\left(u^0\nabla \cdot \vec v +  \mathcal{G}_u + u^0\ddt{}\ln\sqrt{-g})\right) \\
    R^{\mu \;q}_{bc} &=  \sigma R^{\mu \; \tilde q}_{bc}
\end{align}
\subsubsection{Choosing components to evolve}\label{subsubsec:sph-components-diffusion}

There are only three independent components on $q^\mu_Y$, since $u_\mu q^\mu_Y=0$.

We choose to evolve the spatial components $q^i$, and the temporal component is related to the others by
\begin{equation}
    q^0_Y = - \frac{u_j}{u_0} q^j_Y.
\end{equation}

The time derivative of the temporal component follows from the spatial ones,
\begin{align}
\begin{aligned}
     \ddt{q^0_Y} = -\frac{u_j}{u_0} \ddt{q^j_Y} - \frac{1}{u_0}\left(q_{Y\,k}- q_{Y\,0} \frac{u_k}{u_0}\right) \ddt{u^k}- \frac{q_{Y\,0}}{u_0} \mathcal{G}_u\\ - \frac{1}{u_0}\, q^\mu_Y u^\nu \ddt{g_{\mu\nu}}
\end{aligned}
\end{align}

\chapter{\texorpdfstring{$\delta f$}{delta f} corrections}\label{app:deltaf}

\section{Definitions}\label{sec:deltaf-definitions}

The conventions listed in the front matter are used throughout: mostly-minus metric,
$u^\mu u_\mu = 1$, the spatial projector $\Delta^{\mu\nu}$ and its symmetric traceless
extension $\Delta^{\mu\nu}_{\alpha\beta}$, the angular-bracket projections
$A^{\langle\mu\rangle}$ and $A^{\langle\mu}B^{\nu\rangle}$, and Latin indices $a,b,c$
for sums over the conserved charges. With these, the energy-momentum tensor decomposes as
\begin{align}
    T^{\mu\nu} = \varepsilon u^\mu u^\nu - (P+\Pi)\Delta^{\mu\nu} + \pi^{\mu \nu}\,.
\end{align}

Within this appendix the derivation is carried out in flat space, so the covariant
derivative is written $\partial_\mu$; the comoving derivative is
$D \equiv \dot{\phantom{x}} \equiv u_\mu \partial^\mu$ and the derivative orthogonal to
the flow is $\nabla^\mu \equiv \Delta^{\mu}_{\ \nu} \partial^\nu$.

\subsection{Equilibrium function}\label{subsec:deltaf-equilibrium-function}

For the $n$-specie, we have

\begin{equation}
\label{eq:deltaf-feq}
 f_{\mathrm{eq},n}(x,p) = \frac{g_n}{\exp\Bigl[\dfrac{p \cdot u(x)}{T(x)} - \sum^{N_{ch}}_{a} q^a_n \alpha_a(x) \Bigr] + \Theta_n} \,,
\end{equation}

\subsection{Momentum integrals}\label{subsec:deltaf-momentum-integrals}

It is usual to decompose the momentum as
\begin{equation}
    p^\mu = (u \cdot p) u^\mu + p^{\langle \mu \rangle}
\end{equation}

And we define the momentum integral as

\begin{equation}
    \int_p = \int \frac{\diff^3 p}{(2\pi \hbar)^3 E}
\end{equation}

It will be necessary to calculate several integrals that are similar

\begin{equation}
    \int_p \;  ... \;(u\cdot p)^K f_{\mathrm{eq},n}\bar{f}_{\mathrm{eq},n}
\end{equation}

where $\bar{f}_{\mathrm{eq},n} = 1 - g_n^{-1} \Theta_n f_{\mathrm{eq},n}$ and K is some integer. Since the momentum only appears in $f$ and $\bar{f}$ as $(u\cdot p)$, we can define
\begin{equation}
    F( u\cdot p) = (u\cdot p)^K f_{\mathrm{eq},n}\bar{f}_{\mathrm{eq},n}.
\end{equation}

Then, it is easy to show that by parity and isotropy (going to the LRF) the following identities
\begin{align}
\label{eq:deltaf-momentum-identities}
    &\int_p p^{\langle \mu \rangle}  F( u\cdot p) &=& 0 \\
    &\int_p  p^{\langle \mu}  p^{\nu \rangle}  F( u\cdot p) &=&0\\
    &\int_p  p^{\langle \mu}  p^{\nu \rangle} p^{\langle \alpha \rangle} F( u\cdot p) &=& 0\\
    &\int_p  p^{\langle \mu \rangle}  p^{\langle \nu \rangle}  F( u\cdot p) &=&
    - \frac{1}{3} \Delta^{\mu \nu }\int_p (-p\cdot\Delta\cdot p) F( u\cdot p)
\end{align}

Since the momentum is not space-dependent, we also have that
\begin{equation}
    \partial_\mu p^\nu = 0
\end{equation}

\subsection{Thermal integrals}\label{subsec:deltaf-thermal-integrals}

We define
\begin{equation}
      J_{kq,n} \equiv \int_p \frac{(u {\,\cdot\,} p)^{k-2q} ({-}p{\,\cdot\,}\Delta{\,\cdot\,}p)^q}{(2q{+}1)!!} f_{\mathrm{eq},n} \bar{f}_{\mathrm{eq},n}\,.
\end{equation}

and then the generalized integrals for multiple charges are
\begin{align}
  \mathcal{J}_{kq} &= \sum_n J_{kq,n}\,,
\\
  \mathcal{N}^a_{kq} &= \sum_n q^a_n J_{kq,n}\,,
\\
  \mathcal{M}^{ab}_{kq} &= \sum_n q^a_n q^b_n J_{kq,n}\,,
\\
  \mathcal{A}_{kq} &= \sum_n m_n^2 J_{kq,n}\,,
\\
  \mathcal{B}^a_{kq} &= \sum_n q^a_n m_n^2 J_{kq,n}\,.
\end{align}

We also have that

\begin{align}
\label{eq:deltaf-thermal-integrals}
    \mathcal{P}_{\mathrm{eq}} &= \frac{1}{3} \sum_n \int_p (-p{\,\cdot\,} \Delta{\,\cdot\,}p) f_{\mathrm{eq},n} \\
    \mathcal{J}_{31} &= (\varepsilon{+}\mathcal{P}_{\mathrm{eq}})T \\
    \mathcal{N}^a_{21} &= n_a T
\end{align}

\section{Grad's 14-moment generalization}\label{sec:deltaf-grad-14-moment}

The original Grad's 14-moment expansion is given by
\begin{equation}
\label{eq:deltaf-14-moment}
  \delta f^{14}_n = f_{\mathrm{eq},n} \bar{f}_{\mathrm{eq},n} \left( b_n c_\mu p^\mu + c_{\mu\nu} p^\mu p^\nu \right)\,,
\end{equation}
where $\bar{f}_{\mathrm{eq},n} = 1 - g_n^{-1} \Theta_n f_{\mathrm{eq},n}$. In this expansion, it is only considered one charge. To generalize this to $N_{ch}$ charges, we follow the ansatz given in \cite{Monnai:2010qp}, and expand in $10+4N$ moments
\begin{equation}
\label{eq:deltaf-14-moment-general}
  \delta f^{10+4N_{ch}}_n = f_{\mathrm{eq},n} \bar{f}_{\mathrm{eq},n} \left( \sum^N_a q_a c^a_\mu p^\mu + c_{\mu\nu} p^\mu p^\nu \right)\,.
\end{equation}
The irreducible form of this can be written as
\begin{equation}
      \delta f^{10+4N}_n  = f_{\mathrm{eq},n} \bar{f}_{\mathrm{eq},n} \Big(c_T m_n^2 + q^a_n \big(c^a_B(u {\,\cdot\,} p) {+} c_V^{a\; \langle\mu\rangle} p_{\langle\mu\rangle}\big)
   + c_E (u {\,\cdot\,}p)^2 + c_Q^{\langle\mu\rangle} (u {\,\cdot\,}p) p_{\langle\mu\rangle} + c_\pi^{\langle{\mu\nu}\rangle} p_{\langle\mu} p_{\nu\rangle} \Big)\,,
\end{equation}
where the charge index is following Einstein summing convention and
\begin{align}
      c^a_B &= u_\mu c^{a\;\mu} \,,
\\
  c_V^{a \; \langle\mu\rangle} &= \Delta^\mu_\nu c^{a \; \nu} \,,
\\
  c_T &= g_{\mu\nu} c^{\mu\nu} \,,
\\
  c_E &= u_\mu u_\nu  c^{{\mu\nu}} \,,
\\
  c_Q^{\langle\mu\rangle} &= u_\alpha \Delta^\mu_\beta c^{\alpha\beta} \,,
\\
  c_\pi^{\langle{\mu\nu}\rangle} &= \Delta^{\mu\nu}_{\alpha\beta} \, c^{\alpha\beta}\,.
\end{align}

We find the cofficients substituting the irreducible expansion in the Landau matching
\begin{subequations}
\label{eq:deltaf-matching}
\begin{align}
  \delta n_a &= \sum_n \int_{p} q_a \, (u {\,\cdot\,} p) \delta f_n = 0 \,,
\\
...
\\
\delta n_{N_{ch}} &= \sum_n \int_{p} q_{N_{ch}} \, (u {\,\cdot\,} p) \delta f_n = 0 \,,
\\
  \delta \varepsilon &= \sum_n \int_{p} (u {\,\cdot\,} p)^2 \delta f_n = 0 \,,
\\
  Q^\mu &= \sum_n \int_{p} (u {\,\cdot\,} p) p^{\langle\mu\rangle} \delta f_n = 0 \,,
\\
  \Pi &= \frac{1}{3} \sum_n \int_{p} (- p {\,\cdot\,} \Delta {\,\cdot\,} p) \delta f_n \,,
\\
  V_a^\mu &= \sum_n \int_{p} q_a \, p^{\langle\mu\rangle} \delta f_n \,,
\\
...
\\
V_{N_{ch}}^\mu &= \sum_n \int_{p} q_{N_{ch}} \, p^{\langle\mu\rangle} \delta f_n \,,
\\
  \pi^{\mu\nu} &= \sum_n \int_{p} p^{\langle\mu} p^{\nu\rangle} \delta f_n \,.
\end{align}
\end{subequations}
where the sum is over the number of resonances, and we have $N_{ch}$ equations for $\delta n_a$ and for $ V_a^\mu$.

By using the rules in \labelcref{eq:deltaf-momentum-identities}, for the scalar sector, we find the system of equations

\begin{align}
    \delta n_a= 0 =&\mathcal{M}^{ab}_{20} c^b_B +\mathcal{B}^a_{10} c_T + \mathcal{N}^a_{30}c_E  \\
    ...&
    \\
    \delta \varepsilon = 0 =&\mathcal{N}^{a}_{30} c^a_B +\mathcal{A}_{20} c_T +\mathcal{J}_{40}c_E\\
    \Pi =&\mathcal{N}^{a}_{31} c^a_B +\mathcal{A}_{22} c_T +\mathcal{J}_{41}c_E
\end{align}

And by solving we find

\begin{align}
c_T
&=
-\frac{
\mathcal J_{40}
- \mathcal N_{30}^{a}(\mathcal M_{20}^{-1})^{ab}\mathcal N_{30}^{b}
}{\Delta}\,\Pi,
\\[6pt]
c_E
&=
\frac{
\mathcal A_{20}
- \mathcal N_{30}^{a}(\mathcal M_{20}^{-1})^{ab}\mathcal B_{10}^{b}
}{\Delta}\,\Pi,
\\[6pt]
c_B^{\,a}
&=
-(\mathcal M_{20}^{-1})^{ab}
\left(
\mathcal B_{10}^{b}\,c_T
+ \mathcal N_{30}^{b}\,c_E
\right),
\end{align}

where
\begin{align}
\Delta
&=
\left(
\mathcal A_{20}
- \mathcal N_{30}^{a}(\mathcal M_{20}^{-1})^{ab}\mathcal B_{10}^{b}
\right)
\left(
\mathcal J_{41}
- \mathcal N_{31}^{a}(\mathcal M_{20}^{-1})^{ab}\mathcal N_{30}^{b}
\right)
\nonumber\\
&\quad
-
\left(
\mathcal J_{40}
- \mathcal N_{30}^{a}(\mathcal M_{20}^{-1})^{ab}\mathcal N_{30}^{b}
\right)
\left(
\mathcal A_{21}
- \mathcal N_{31}^{a}(\mathcal M_{20}^{-1})^{ab}\mathcal B_{10}^{b}
\right).
\end{align}

For the vectors we have

\begin{align}
    Q^\mu = 0 = -\mathcal{N}^a_{31} c^{a\; \langle \mu \rangle}_V  -\mathcal{J}_{41} c^{\langle \mu \rangle}_Q  \\
    V^\mu_a = -\mathcal{M}^{ab}_{21} c^{b\; \langle \mu\rangle}_V  -\mathcal{N}^{a}_{31} c^{\langle \mu \rangle}_Q
\end{align}

Solving it we find

\begin{align}
c_{V}^{a\langle\mu\rangle}
&=
-
\left(
\mathcal M_{21}^{ab}
-\frac{1}{\mathcal J_{41}}\,
\mathcal N_{31}^{a}\mathcal N_{31}^{b}
\right)^{-1}
V_b^{\mu}.
\end{align}

\begin{align}
c_{Q}^{\langle\mu\rangle}=
\frac{1}{\mathcal J_{41}}\,
\mathcal N_{31}^{a}
\left(
\mathcal M_{21}^{ab}
-\frac{1}{\mathcal J_{41}}\,
\mathcal N_{31}^{a}\mathcal N_{31}^{b}
\right)^{-1}
V_b^{\mu}.
\end{align}

The tensor sector remains unchanged.
\begin{equation}
    c_\pi^{\langle{\mu\nu}\rangle} = \frac{\pi^{\mu\nu}}{2\mathcal{J}_{42}}\,
\end{equation}

\section{First-order RTA Chapman--Enskog}\label{sec:deltaf-rta-chapman-enskog}

We do the Chapman--Enskog expansion
\begin{equation}
  f_n =  f_{\mathrm{eq},n} + \sum^\infty_{k=1} \delta f_n^{(k)} = f_{\mathrm{eq},n} + \sum^\infty_{k=1} \epsilon^k h_n^{(k)}\,,
\end{equation}
where $\epsilon$ and $h_n^{(k)}$ are the expansion parameters. It should also satisfy the RTA equation
\begin{equation}
\label{eq:deltaf-rta}
  p^\mu \partial_\mu f_n = - \frac{(u {\,\cdot\,} p)(f_n {-} f_{\mathrm{eq},n})}{\tau_r}\,,
\end{equation}
We take
\begin{equation}
\label{eq:deltaf-transport-coefficients}
  \epsilon = - s^\mu \partial_\mu  = - \dfrac{\tau_r(x)}{u(x) {\,\cdot\,} p}\, p^\mu \partial_\mu
\end{equation}
And then in first-order gradients, we have
\begin{equation}
\label{eq:deltaf-df-rta}
\delta f^{(1)}_n = - s^\mu \partial_\mu f_{\mathrm{eq},n} \,.
\end{equation}

To calculate this derivative, we use the decompositions
\begin{equation}
    \partial_\mu = u_\mu D + \nabla_\mu
\end{equation}
and
\begin{equation}
    \nabla_\mu u_\nu = \sigma_{\mu \nu} + \omega_{\mu \nu} + \frac{1}{3} \Delta_{{\mu\nu}}\theta
\end{equation}
we find

\begin{equation}
    \label{eq:deltaf-df1}
\begin{split}
  \delta f_n^{(1)} = - \tau_r f_{\mathrm{eq},n} \bar{f}_{\mathrm{eq},n} \bigg(q^a_n \dot{\alpha}_a + \frac{(u {\,\cdot\,} p)\,\dot{T}}{T^2} + \frac{(- p {\,\cdot\,} \Delta {\,\cdot\,} p)\theta}{3(u {\,\cdot\,} p)T}
  + \frac{q^a_n p^{\langle\mu\rangle} \nabla_\mu \alpha_a}{u {\,\cdot\,} p} \\- \frac{p^{\langle\mu\rangle} (\dot{u}_\mu {-} \nabla_\mu {\ln} T)}{T} - \frac{\sigma_{\mu\nu} p^{\langle\mu} p^{\nu\rangle}}{(u {\,\cdot\,} p)T}\bigg) \,,
\end{split}
\end{equation}

We now use the ideal conservation laws
\begin{align}
    D n_a &= -n_a \theta \\
    D \varepsilon &= -(\varepsilon+\mathcal{P}_{\mathrm{eq}}) \theta \\
    (\varepsilon +\mathcal{P}_{\mathrm{eq}}) D u^\mu &= \nabla^\mu \mathcal{P}_{\mathrm{eq}}
\end{align}

By using \cref{eq:deltaf-thermal-integrals}, the scalar equations yield the system
\begin{align}
    \dot n_a = -n_a \theta &= \mathcal{N}^a_{20} \frac{\dot T}{T^2} + \mathcal{M}^{ab}_{10} \dot \alpha_b\\
    \dot \varepsilon = -(\varepsilon+\mathcal{P}_{\mathrm{eq}}) \theta  &= \mathcal{J}_{30} \frac{\dot T}{T^2}  + \mathcal{N}^a_{20} \dot \alpha_a
\end{align}
and we find
\begin{align}
    \dot \alpha_a  &= \mathcal{G}^a \theta \\
    \dot T &= \mathcal{F} \theta
\end{align}
where
\begin{align}
\mathcal{F}
&=
-\,T^{2}\,
\frac{
(\varepsilon+\mathcal P_\mathrm{eq})
-\mathcal N^{a}_{20}(\mathcal M_{10}^{-1})^{ab}n_{b}
}{
\mathcal J_{30}
-\mathcal N^{a}_{20}(\mathcal M_{10}^{-1})^{ab}\mathcal N^{b}_{20}
},
\\[10pt]
\mathcal{G}^{a}
&=
-(\mathcal M_{10}^{-1})^{ab}n_{b}
-(\mathcal M_{10}^{-1})^{ab}\mathcal N^{b}_{20}\,
\frac{F}{T^{2}} .
\end{align}

The acceleration equation gives us the relation
\begin{equation}
        \dot u^\mu = \nabla^\mu \ln{T} + \frac{T}{\varepsilon {+} \mathcal{P}_{\mathrm{eq}}} \sum_a n_a \nabla^\mu \alpha_a
\end{equation}

We also use the first-order relations

\begin{align}
  \Pi &\approx - \zeta \theta \,,
\\
  V_a^\mu &\approx \kappa_{ab} \nabla^\mu\alpha_b \,,
\\
  \pi^{\mu\nu} &\approx 2 \eta \sigma^{\mu\nu} \,.
\end{align}

to write

\begin{equation}
\label{eq:deltaf-chapman-enskog}
\begin{split}
  \delta f^{\mathrm{CE}}_n & =  f_{\mathrm{eq},n} \bar{f}_{\mathrm{eq},n}\bigg[\Pi \beta^{-1}_\Pi\bigg(q_a \mathcal{G}^a +\frac{(u {\,\cdot\,} p)\mathcal F}{T^2} + \frac{(-p \cdot \Delta \cdot p)}{3(u {\,\cdot\,} p)T}\bigg)
\\
  & + V_a^\mu p_{\langle\mu\rangle} (\beta^{-1}_V)^{ab}\bigg(\frac{n_b}{\varepsilon{+} \mathcal{P}_{\mathrm{eq}}} - \frac{q^b_n}{u {\,\cdot\,} p}\bigg)+ \beta^{-1}_\pi\frac{\pi_{\mu\nu} p^{\langle\mu} p^{\nu\rangle}}{2 (u {\,\cdot\,} p)T} \bigg]\,,
\end{split}
\end{equation}
  where $\beta_\Pi$, $\beta_V$ and $\beta_\pi$ are the ratios of the dissipative constants and $\tau_R$.

  Using the Landau matching conditions for the bulk, shear, and diffusion together with \cref{eq:deltaf-thermal-integrals}, we find the value of them

  \begin{align}
      \beta_\Pi &= \mathcal{G}^a n_a T + \frac{\mathcal{F}}{T}(\varepsilon+\mathcal{P}_{\mathrm{eq}}) + \frac{5}{3T} \mathcal{J}_{32} \\
      \beta_V^{ab} &= \mathcal{M}^{ba}_{11} - \frac{n_a n_b T}{\varepsilon+\mathcal{P}_{\mathrm{eq}}}\\
       \beta_\pi &= \frac{\mathcal{J}_{32}}{T}
  \end{align}

\section{Equation solving}\label{sec:deltaf-equation-solving}

\subsection{10+4N moments}\label{subsec:deltaf-10-4n-moments}
\subsubsection{Scalar sector}\label{subsubsec:deltaf-scalar-sector}
\begin{align}
0 &= \delta n_a
= \mathcal M_{20}^{ab}\,c_B^{\,b}
+ \mathcal B_{10}^{a}\,c_T
+ \mathcal N_{30}^{a}\,c_E
\end{align}

\begin{align}
\Rightarrow\quad
c_B^{\,a}
&= -(\mathcal M_{20}^{-1})^{ab}
\left(
\mathcal B_{10}^{b}\,c_T
+ \mathcal N_{30}^{b}\,c_E
\right)
\end{align}

\begin{align}
0 &= \delta\varepsilon
= \mathcal N_{30}^{a} c_B^{\,a}
+ \mathcal A_{20}\,c_T
+ \mathcal J_{40}\,c_E
\\
&=
-\mathcal N_{30}^{a}(\mathcal M_{20}^{-1})^{ab}
\left(
\mathcal B_{10}^{b}\,c_T
+ \mathcal N_{30}^{b}\,c_E
\right)
+ \mathcal A_{20}\,c_T
+ \mathcal J_{40}\,c_E
\\
&=
\left(
\mathcal A_{20}
- \mathcal N_{30}^{a}(\mathcal M_{20}^{-1})^{ab}\mathcal B_{10}^{b}
\right)c_T
+
\left(
\mathcal J_{40}
- \mathcal N_{30}^{a}(\mathcal M_{20}^{-1})^{ab}\mathcal N_{30}^{b}
\right)c_E
\end{align}

\begin{align}
\Pi &=
\mathcal N_{31}^{a} c_B^{\,a}
+ \mathcal A_{21}\,c_T
+ \mathcal J_{41}\,c_E
\\
&=
-\mathcal N_{31}^{a}(\mathcal M_{20}^{-1})^{ab}
\left(
\mathcal B_{10}^{b}\,c_T
+ \mathcal N_{30}^{b}\,c_E
\right)
+ \mathcal A_{21}\,c_T
+ \mathcal J_{41}\,c_E
\\
&=
\left(
\mathcal A_{21}
- \mathcal N_{31}^{a}(\mathcal M_{20}^{-1})^{ab}\mathcal B_{10}^{b}
\right)c_T
+
\left(
\mathcal J_{41}
- \mathcal N_{31}^{a}(\mathcal M_{20}^{-1})^{ab}\mathcal N_{30}^{b}
\right)c_E
\end{align}

We can write the system as
\begin{align}
\underbrace{
\begin{pmatrix}
\mathcal A_{20}-\mathcal N_{30}^{a}(\mathcal M_{20}^{-1})^{ab}\mathcal B_{10}^{b}
&
\mathcal J_{40}-\mathcal N_{30}^{a}(\mathcal M_{20}^{-1})^{ab}\mathcal N_{30}^{b}
\\[4pt]
\mathcal A_{21}-\mathcal N_{31}^{a}(\mathcal M_{20}^{-1})^{ab}\mathcal B_{10}^{b}
&
\mathcal J_{41}-\mathcal N_{31}^{a}(\mathcal M_{20}^{-1})^{ab}\mathcal N_{30}^{b}
\end{pmatrix}
}_{\equiv\,\mathbb S}
\begin{pmatrix}
c_T \\[2pt]
c_E
\end{pmatrix}
=
\begin{pmatrix}
0 \\[2pt]
\Pi
\end{pmatrix}
\end{align}

Then we solve by calculating the determinant
\begin{align}
\Delta
&=
\left(
\mathcal A_{20}
- \mathcal N_{30}^{a}(\mathcal M_{20}^{-1})^{ab}\mathcal B_{10}^{b}
\right)
\left(
\mathcal J_{41}
- \mathcal N_{31}^{a}(\mathcal M_{20}^{-1})^{ab}\mathcal N_{30}^{b}
\right)
\nonumber\\
&\quad
-
\left(
\mathcal J_{40}
- \mathcal N_{30}^{a}(\mathcal M_{20}^{-1})^{ab}\mathcal N_{30}^{b}
\right)
\left(
\mathcal A_{21}
- \mathcal N_{31}^{a}(\mathcal M_{20}^{-1})^{ab}\mathcal B_{10}^{b}
\right)
\end{align}

\begin{align}
c_T &= -\frac{
\left(
\mathcal J_{40}
- \mathcal N_{30}^{a}(\mathcal M_{20}^{-1})^{ab}\mathcal N_{30}^{b}
\right)
}{\Delta}\,\Pi,
\qquad
c_E =
\frac{
\left(
\mathcal A_{20}
- \mathcal N_{30}^{a}(\mathcal M_{20}^{-1})^{ab}\mathcal B_{10}^{b}
\right)
}{\Delta}\,\Pi
\end{align}

\begin{align}
c_B^{\,a}
&=
-(\mathcal M_{20}^{-1})^{ab}
\left(
\mathcal B_{10}^{b}\,c_T
+ \mathcal N_{30}^{b}\,c_E
\right)
\end{align}

\subsection{Vector sector}\label{subsec:deltaf-vector-sector}

\begin{align}
0 &= Q^\mu
= -\mathcal N_{31}^{a}\,c_{V}^{a\langle\mu\rangle}
- \mathcal J_{41}\,c_{Q}^{\langle\mu\rangle}
\end{align}

\begin{align}
\Rightarrow\quad
c_{Q}^{\langle\mu\rangle}
&=
-\frac{1}{\mathcal J_{41}}\,
\mathcal N_{31}^{a}\,c_{V}^{a\langle\mu\rangle}
\end{align}

\begin{align}
V_a^{\mu}
&=
-\mathcal M_{21}^{ab}\,c_{V}^{b\langle\mu\rangle}
-\mathcal N_{31}^{a}\,c_{Q}^{\langle\mu\rangle}
\\
&=
-\mathcal M_{21}^{ab}\,c_{V}^{b\langle\mu\rangle}
+\frac{1}{\mathcal J_{41}}\,
\mathcal N_{31}^{a}\mathcal N_{31}^{b}\,
c_{V}^{b\langle\mu\rangle}
\\
&=
-\left(
\mathcal M_{21}^{ab}
-\frac{1}{\mathcal J_{41}}\,
\mathcal N_{31}^{a}\mathcal N_{31}^{b}
\right)
c_{V}^{b\langle\mu\rangle}
\end{align}

Multiplying by the inverse of the effective charge-space operator,
\begin{align}
\left(
\mathcal M_{21}^{ab}
-\frac{1}{\mathcal J_{41}}\,
\mathcal N_{31}^{a}\mathcal N_{31}^{b}
\right)^{-1},
\end{align}

we obtain
\begin{align}
c_{V}^{a\langle\mu\rangle}
&=
-
\left(
\mathcal M_{21}^{ab}
-\frac{1}{\mathcal J_{41}}\,
\mathcal N_{31}^{a}\mathcal N_{31}^{b}
\right)^{-1}
V_b^{\mu}.
\end{align}

Finally, back-substituting into \(c_Q^{\langle\mu\rangle}\),
\begin{align}
c_{Q}^{\langle\mu\rangle}
&=
-\frac{1}{\mathcal J_{41}}\,
\mathcal N_{31}^{a}\,
c_{V}^{a\langle\mu\rangle}
\\
&=
\frac{1}{\mathcal J_{41}}\,
\mathcal N_{31}^{c}
\left(
\mathcal M_{21}^{cb}
-\frac{1}{\mathcal J_{41}}\,
\mathcal N_{31}^{c}\mathcal N_{31}^{b}
\right)^{-1}
V_b^{\mu}.
\end{align}

\subsection{RTA Chapman--Enskog}\label{subsec:deltaf-rta-ce}

\subsubsection{$\mathcal{F}$ and $\mathcal{G}$}\label{subsubsec:deltaf-f-and-g}
\begin{align}
-n_a \theta
&= \mathcal N^a_{20}\frac{\dot T}{T^2} + \mathcal M^{ab}_{10}\dot \alpha_b,
\\
-(\varepsilon+\mathcal P_\mathrm{eq})\theta
&= \mathcal J_{30}\frac{\dot T}{T^2} + \mathcal N^a_{20}\dot \alpha_a .
\end{align}

From the first equation,
\begin{align}
\mathcal M^{ab}_{10}\dot \alpha_b
&=
-n_a\theta-\mathcal N^a_{20}\frac{\dot T}{T^2},
\\
\Rightarrow\quad
\dot \alpha_a
&=
-(\mathcal M_{10}^{-1})^{ab}n_b\,\theta
-(\mathcal M_{10}^{-1})^{ab}\mathcal N^b_{20}\frac{\dot T}{T^2}.
\end{align}

Substituting into the second equation,
\begin{align}
-(\varepsilon+\mathcal P_\mathrm{eq})\theta
&=
\mathcal J_{30}\frac{\dot T}{T^2}
+\mathcal N^a_{20}\dot \alpha_a
\\
&=
\mathcal J_{30}\frac{\dot T}{T^2}
-\mathcal N^a_{20}(\mathcal M_{10}^{-1})^{ab}n_b\,\theta
-\mathcal N^a_{20}(\mathcal M_{10}^{-1})^{ab}\mathcal N^b_{20}\frac{\dot T}{T^2}.
\end{align}

Rearranging,
\begin{align}
\left(
\mathcal J_{30}
-\mathcal N^a_{20}(\mathcal M_{10}^{-1})^{ab}\mathcal N^b_{20}
\right)\frac{\dot T}{T^2}
&=
-\left(
\varepsilon+\mathcal P_\mathrm{eq}
-\mathcal N^a_{20}(\mathcal M_{10}^{-1})^{ab}n_b
\right)\theta,
\end{align}
so
\begin{align}
\dot T &= \mathcal F\,\theta,
\\
\mathcal F
&=
-\,T^{2}\,
\frac{
(\varepsilon+\mathcal P_\mathrm{eq})
-\mathcal N^{a}_{20}(\mathcal M_{10}^{-1})^{ab}n_{b}
}{
\mathcal J_{30}
-\mathcal N^{a}_{20}(\mathcal M_{10}^{-1})^{ab}\mathcal N^{b}_{20}
}.
\end{align}

Finally, inserting $\dot T/T^2=(\mathcal F/T^2)\theta$ back into $\dot\alpha^a$,
\begin{align}
\dot\alpha^{a} &= \mathcal G^{a}\,\theta,
\\
\mathcal G^{a}
&=
-(\mathcal M_{10}^{-1})^{ab}n_{b}
-(\mathcal M_{10}^{-1})^{ab}\mathcal N^{b}_{20}\,
\frac{\mathcal F}{T^{2}}.
\end{align}

\end{document}